\documentclass[11pt]{article}
\usepackage[margin=1in]{geometry}
\usepackage[T1]{fontenc}
\usepackage{lmodern,microtype}
\usepackage{amsmath,amssymb,amsthm,mathtools}
\usepackage{graphicx,booktabs,xcolor,tikz,wrapfig,subcaption}
\usepackage{titletoc,longtable}
\usetikzlibrary{arrows.meta,positioning,calc}
\usepackage[round,authoryear]{natbib}
\usepackage[colorlinks=true,linkcolor=blue!50!black,citecolor=blue!50!black,urlcolor=blue!50!black]{hyperref}
\usepackage[capitalize,nameinlink,noabbrev]{cleveref}
\usepackage{doi}
\usepackage{caption}
\IfFileExists{manuscript/preamble.tex}{\def\manuscriptroot{manuscript/}}{\def\manuscriptroot{}}
\usepackage{array}
\usepackage{longtable}
\newtheorem{theorem}{Theorem}[section]
\newtheorem{lemma}[theorem]{Lemma}
\newtheorem{proposition}[theorem]{Proposition}
\newtheorem{corollary}[theorem]{Corollary}
\theoremstyle{definition}
\newtheorem{definition}[theorem]{Definition}
\crefname{example}{Example}{Examples}
\Crefname{example}{Example}{Examples}
\newtheorem{setup}[theorem]{Setup}
\newtheorem{question}[theorem]{Question}
\crefname{question}{Question}{Questions}
\Crefname{question}{Question}{Questions}
\crefname{setup}{Setup}{Setups}
\Crefname{setup}{Setup}{Setups}
\theoremstyle{remark}
\newtheorem{remark}[theorem]{Remark}

\AddToHook{env/lemma/begin}{\crefalias{theorem}{lemma}}
\AddToHook{env/proposition/begin}{\crefalias{theorem}{proposition}}
\AddToHook{env/corollary/begin}{\crefalias{theorem}{corollary}}
\AddToHook{env/definition/begin}{\crefalias{theorem}{definition}}
\AddToHook{env/setup/begin}{\crefalias{theorem}{setup}}
\AddToHook{env/question/begin}{\crefalias{theorem}{question}}
\AddToHook{env/remark/begin}{\crefalias{theorem}{remark}}
\AddToHook{env/example/begin}{\crefalias{theorem}{example}}
\newtheorem{prediction}{Empirical Prediction}[section]
\crefname{prediction}{Empirical Prediction}{Empirical Predictions}
\Crefname{prediction}{Empirical Prediction}{Empirical Predictions}
\newcommand{\ApprovalMatrix}{\mathbf{A}}
\newcommand{\ApprovalVector}{\mathbf{a}}
\newcommand{\ApprovalPattern}{\mathbf{x}}
\newcommand{\ThresholdVector}{\mathbf{h}}

\newcommand{\Prb}{\mathbb P}
\newcommand{\JR}{\mathrm{JR}}
\newcommand{\PJR}{\mathrm{PJR}}
\newcommand{\EJR}{\mathrm{EJR}}
\newcommand{\FJR}{\mathrm{FJR}}
\newcommand{\FPJR}{\mathrm{FPJR}}
\newcommand{\Core}{\mathrm{core}}
\newcommand{\Pp}{\mathrm{PJR}^{+}}
\newcommand{\Ep}{\mathrm{EJR}^{+}}
\newcommand{\Fp}{\mathrm{FJR}^{+}}
\newcommand{\Cp}{\mathrm{core}^{+}}
\newcommand{\Bblock}{\mathcal B}
\newcommand{\Pblock}{\mathcal P}
\newcommand{\Eblock}{\mathcal E}
\newcommand{\Fblock}{\mathcal F}
\newcommand{\Cblock}{\mathcal C}
\newcommand{\draftnote}[1]{\par\noindent\textcolor{gray}{\textit{Drafting note: #1}}\par}

\DeclareRobustCommand{\certificatebadge}{%
  \texorpdfstring{%
    \begingroup
    \setlength{\fboxsep}{1.5pt}%
    \fcolorbox{black!45}{black!3}{\normalfont\sffamily\scriptsize certificate}%
    \endgroup
  }{certificate}%
}

\definecolor{DeepBlue}{HTML}{1F4E79}
\definecolor{SoftBlue}{HTML}{E8F1FA}
\definecolor{DeepRose}{HTML}{A63D57}
\definecolor{SoftRose}{HTML}{FAEAF0}
\definecolor{DeepGold}{HTML}{927000}
\definecolor{SoftGold}{HTML}{FFF5CC}
\definecolor{DeepGreen}{HTML}{356854}
\definecolor{SoftGreen}{HTML}{EAF4EF}
\definecolor{DeepOrange}{HTML}{A0522D}
\definecolor{SoftOrange}{HTML}{F9EDE5}
\definecolor{DeepPurple}{HTML}{65529A}
\definecolor{SoftPurple}{HTML}{F0ECF8}
\definecolor{DarkGray}{HTML}{333333}

\IfFileExists{supporting_note/macros.tex}{%
}{%
}

\title{When Do Stronger Representation Axioms Reject More Committees?\\[0.5em]
\large Complete Characterization of Rejection Equivalence and Evidence from Real Elections}
\author{%
\begin{tabular}{c@{\hspace{0.7em}}c@{\hspace{0.7em}}c}
Fanchen Bu & Anastasios Karakoulakis & Aristides Gionis \\
\small KAIST & \small KTH Royal Institute of Technology & \small KTH Royal Institute of Technology \\
\small\texttt{boqvezen97@kaist.ac.kr} & \small\texttt{karako@kth.se} & \small\texttt{argioni@kth.se}
\end{tabular}}
\date{}

\begin{document}
\maketitle
\begin{abstract}
In approval-based multi-winner voting, voters approve subsets of candidates, and a committee of candidates is selected to represent the voters' approvals.
Researchers have proposed different \emph{representation axioms} that impose different requirements on which voter groups are entitled to representation and what representation they require.
An axiom \emph{accepts} a committee if the committee satisfies these requirements, and \emph{rejects} it otherwise.
These axioms form a hierarchy: stronger axioms are more demanding and can reject committees that weaker axioms accept, but \emph{how often do these stronger requirements actually lead to additional rejections?}
We study this question through the concept of \emph{additional rejection ratio}: the proportion of a stronger axiom's rejections that a weaker axiom misses.
Two axioms are \emph{relatively rejection-equivalent} (RRE) if their additional rejection ratios over each other tend to zero.

For ten representation axioms, we completely characterize relative rejection-equivalence under homogeneous impartial culture (IC) data, where all approval decisions are independent with a common probability (i.e., the approval density), as the number of voters tends to infinity.
\emph{For any fixed number of candidates, size of committee, approval density, and any pair of the ten axioms (45 pairs in total), our results determine whether they are relatively rejection-equivalent.}
We achieve this comprehensive analysis by first proving equivalences among the axioms and reducing all 45 pairwise comparisons to four representative comparisons.
We then characterize those four comparisons one by one.

Extensive empirical evaluation on 523 real elections shows the practical relevance of our theory.
The empirical results support several qualitative predictions of our theory, e.g., strong agreement among relatively rejection-equivalent axioms and the ordering of how readily stronger axioms add rejections.
\end{abstract}

\section{Introduction}\label{sec:introduction}

Approval-based multi-winner voting {aims to design rules to} select a committee $W$ from a set of \emph{candidates} $C$ based on voters' preferences recorded in an \emph{approval profile} $\ApprovalMatrix$.
Voting \emph{axioms} characterize properties a winning committee should satisfy to be considered a fair and faithful representation of voters' preferences.

The \emph{justified representation} (JR) axiom, introduced by \citet{aziz2017jr}, requires that sufficiently large groups of voters with shared approval interests receive an appropriate share of representation on the committee.
A shortcoming of the JR axiom is that it is too \emph{weak}: it only requires that each sufficiently large group of voters who approve a common candidate contain \emph{at least one} voter who approves \emph{at least one} elected committee member.
Consequently, a committee can satisfy JR by giving only a single seat to a large, highly cohesive group that intuitively deserves more seats.
Moreover, an elected committee member may be approved by only a single member in the group without broad support.
To remedy this weakness, subsequent work has introduced a growing number of \emph{representation axioms} that impose stronger (i.e., more demanding) representation requirements.
A stronger axiom can reject a committee that a weaker one accepts. Yet a {theoretical} worst-case separation leaves a practical question unanswered: \emph{when does a {theoretically} stronger representation axiom actually reject more committees?}

We first {formalize the previous} question.
Given a stronger axiom $\mathcal R_S$, a weaker axiom $\mathcal R_L$, and a joint distribution $\mathcal D$ of approval profiles and committees,
we define the \emph{additional rejection ratio} $\Delta_{\mathcal R_S\mid\mathcal R_L}(\mathcal D)$ as the conditional probability that $\mathcal R_L$ accepts a profile--committee pair given that $\mathcal R_S$ rejects it, whenever the conditioning event has positive probability.
Our question therefore can be formalized as follows: 
{\emph{for a given distribution $\mathcal D$ and given axioms $\mathcal R_S$ and $\mathcal R_L$, when is $\Delta_{\mathcal R_S\mid\mathcal R_L}(\mathcal D)$ negligible and when is it substantial?}}

We study ten {representation} axioms:
justified representation (JR)~\citep{aziz2017jr},
proportional justified representation (PJR)~\citep{sanchezfernandez2017pjr},
proportional justified representation+ (PJR+)~\citep{brill2023robust},
full proportional justified representation (FPJR)~\citep{kalayci2025fpjr},
extended justified representation (EJR)~\citep{aziz2017jr},
extended justified representation+ (EJR+)~\citep{brill2023robust},
full justified representation (FJR)~\citep{peters2021fjr},
full justified representation+ (FJR+)~\citep{teh2026fjrplus},
core~\citep{aziz2017jr}, and
core+~\citep{becker2026core}.
These axioms form {an implication graph, as shown in \cref{fig:hierarchy-axioms}, where an arrow indicates when one axiom implies another one.}

\begin{figure}[t!]
\centering
\begin{subfigure}[t]{0.53\textwidth}
\centering
\resizebox{\linewidth}{!}{\begin{tikzpicture}[
  ax/.style={-{Stealth[length=1.7mm]},semithick,black!75},
  plusax/.style={ax},
  prop/.style={
    draw=black!60,rounded corners=2pt,fill=black!3,
    align=center,minimum width=11mm,minimum height=6mm,
    font=\footnotesize,inner sep=2pt
  },
  Bprop/.style={prop,draw=DeepOrange,fill=SoftOrange,thick},
  Pprop/.style={prop,draw=DeepGreen,fill=SoftGreen,thick},
  Cprop/.style={prop,draw=DeepBlue,fill=SoftBlue,thick},
  Fprop/.style={prop,draw=DeepRose,fill=SoftRose,thick},
  Eprop/.style={prop,draw=DeepGold,fill=SoftGold,thick},
  Hprop/.style={prop,draw=DeepPurple,fill=SoftPurple,thick}
]

\node[Cprop] (core) at (0,0) {$\Core$};
\node[Fprop] (fjr)  at (1.65,0) {$\FJR$};
\node[Eprop] (ejr)  at (3.3,0) {$\EJR$};
\node[Bprop] (pjr)  at (4.95,0) {$\PJR$};
\node[Bprop] (jr)   at (6.6,0) {$\JR$};
\node[Bprop] (fpjr) at (3.3,1.0) {$\FPJR$};

\node[Hprop] (corep) at (0,-1.05) {$\Cp$};
\node[Pprop] (fjrp)  at (1.65,-1.05) {$\Fp$};
\node[Pprop] (ejrp)  at (3.3,-1.05) {$\Ep$};
\node[Bprop] (pjrp)  at (4.95,-1.05) {$\Pp$};

\draw[ax] (core) -- (fjr);
\draw[ax] (fjr) -- (ejr);
\draw[ax] (ejr) -- (pjr);
\draw[ax] (pjr) -- (jr);

\draw[ax] (fjr.north) to[out=90,in=180] (fpjr.west);
\draw[ax] (fpjr.east) to[out=0,in=90] (pjr.north);

\draw[plusax] (corep) -- (fjrp);
\draw[plusax] (fjrp) -- (ejrp);
\draw[plusax] (ejrp) -- (pjrp);

\draw[plusax] (corep) -- (core);
\draw[plusax] (fjrp) -- (fjr);
\draw[plusax] (ejrp) -- (ejr);
\draw[plusax] (pjrp) -- (pjr);
\end{tikzpicture}}
\caption{The ten-axiom hierarchy.}
\label{fig:hierarchy-axioms}
\end{subfigure}\hfill
\begin{subfigure}[t]{0.44\textwidth}
\centering
\resizebox{\linewidth}{!}{\begin{tikzpicture}[
  ax/.style={-{Stealth[length=1.7mm]},semithick,black!75},
  block/.style={draw=black!60,rounded corners=2pt,fill=black!3,
    minimum width=11mm,minimum height=8mm,align=center,
    font=\small,inner sep=2pt},
  Bblocknode/.style={block,draw=DeepOrange,fill=SoftOrange,thick},
  Pblocknode/.style={block,draw=DeepGreen,fill=SoftGreen,thick},
  Cblocknode/.style={block,draw=DeepBlue,fill=SoftBlue,thick},
  Fblocknode/.style={block,draw=DeepRose,fill=SoftRose,thick},
  Eblocknode/.style={block,draw=DeepGold,fill=SoftGold,thick}
]
\node[Cblocknode] (C) at (0,0.75) {$\Cblock$};
\node[Pblocknode] (P) at (0,-0.75) {$\Pblock$};
\node[Fblocknode] (F) at (1.7,0) {$\Fblock$};
\node[Eblocknode] (E) at (3.4,0) {$\Eblock$};
\node[Bblocknode] (B) at (5.1,0) {$\Bblock$};
\draw[ax] (C) -- (F);
\draw[ax] (P) -- (F);
\draw[ax] (F) -- (E);
\draw[ax] (E) -- (B);
\end{tikzpicture}}
\caption{The five remaining RRE blocks.}
\label{fig:hierarchy-blocks}
\end{subfigure}
\par\smallskip
{\small
\(\textcolor{DeepOrange}{\Bblock=\{\JR,\PJR,\Pp,\FPJR\}},
\quad\textcolor{DeepGreen}{\Pblock=\{\Ep,\Fp\}},
\quad\textcolor{DeepBlue}{\Cblock=\{\Core\}},
\quad\textcolor{DeepRose}{\Fblock=\{\FJR\}},
\quad\textcolor{DeepGold}{\Eblock=\{\EJR\}}\).}
\caption{\textbf{Logical implications and universal rejection-equivalence
blocks.}
(a) The ten-axiom hierarchy where relatively rejection-equivalent (RRE) axioms are colored with the same color.
(b) The reduced hierarchy among the five RRE blocks, where we group
two universally equivalent groups $\Bblock$ and $\Pblock$, and set
universally separated core+ aside.
In both subfigures, arrows indicate implications from stronger
axioms or blocks to weaker ones.
See \cref{sec:representation-axioms} for axiom definitions,
\cref{prop:hierarchy} for the formal implication
statement, and \cref{sec:universal-classes} for the universal RRE reductions.}
\label{fig:hierarchy}
\end{figure}

We study the relative rejection behavior for all pairs of axioms listed above.
As a basis for our theoretical analysis, we use the homogeneous impartial culture (IC) data distribution~\citep{szufa2022sample}, where we have $n$ voters, $m$ candidates, and each voter approves each candidate independently with probability $p$.
We consider committee $W$ sampled independently and uniformly from all size-$k$ committees.
This gives us the joint data distribution $\mathcal D = \mathcal D_{n,m,k,p}$ of approval profiles and committees considered in this work.
Under such a distribution, we call a stronger axiom $\mathcal R_S$
\emph{relatively rejection-equivalent} (RRE) with a weaker axiom
$\mathcal R_L$, denoted by
$\mathcal R_S\simeq_{m,k,p}\mathcal R_L$,
if their additional rejection ratio
$\Delta_{\mathcal R_S\mid\mathcal R_L}(\mathcal{D})$ tends to zero as
$n\to\infty$.\footnote{For incomparable axioms, we require both directional
ratios to vanish:
$\Delta_{\mathcal R_S\mid\mathcal R_L}\to0$ and
$\Delta_{\mathcal R_L\mid\mathcal R_S}\to0$.}
After letting $n \to \infty$, we have three parameters: $m$ (number of candidates), $k$ (size of committee), and $p$ (approval density).

\textbf{Overall, our theoretical results give a complete characterization: for any fixed $m$, $k$, $p$, and any pair of the ten axioms (45 axiom pairs in total), our results determine whether the axiom pair is RRE.}

Our theoretical analysis uses a framework for comparing the dominant causes of rejection under the IC data distribution (\cref{sec:analytical-framework}). We show that every axiom’s rejection probability tends to zero, but these probabilities can decay at different rates. We identify the rejection mechanisms whose probabilities decay most slowly and whose events together account for asymptotically all rejection probability. This allows us to compare axioms by focusing on their most likely rejection events, simplifying the analysis.

Our first key theoretical finding is that there are two groups of axioms that are always RRE (\cref{sec:universal-classes}). Specifically, for any fixed $m>k\ge2$ and fixed $p \in (0,1)$, the four ``baseline'' axioms in $\mathcal B=\{\JR,\PJR,\Pp,\FPJR\}$ are pairwise RRE, as are the two ``plus'' axioms in $\mathcal P=\{\Ep,\Fp\}$.
By contrast, core+ is \emph{not} RRE to any of the other nine axioms.
In \cref{fig:hierarchy-axioms}, we highlight the two equivalence classes $\mathcal B$ and $\mathcal P$ in orange and green, respectively, and mark core+ separately in purple.
These results allow us to set core+ aside and reduce the analysis to five RRE blocks, as shown in \cref{fig:hierarchy-blocks}.
This gives at most $\binom{5}{2}=10$ pairwise comparisons to further classify.

Our second key theoretical finding is that several mergers must happen simultaneously (\cref{sec:merger-reduction}).
Our analysis reduces the remaining classification to four
representative pairs: (1) $\Pblock/\Bblock$,
(2) $\Cblock/\Bblock$, (3) $\Eblock/\Bblock$, and
(4) $\Fblock/\Eblock$.
\Cref{tab:pair-reduction} shows how these four comparisons determine rejection-equivalence for all ten pairs.
We then analyze those four representative pairs one by one.

\setlength{\intextsep}{0pt} %
\begin{table}[t]
\centering
\small
\setlength{\tabcolsep}{10pt}
\caption{\label{tab:pair-reduction}\textbf{Reduction of the ten block pairs to four representative
comparisons.} Each pair is RRE if and only if its row's condition holds.
See \cref{thm:equivalent-merger-conditions,prop:fjr-baseline-merger}
for the formal statements and \cref{sec:merger-reduction}
for the reduction arguments.}
\begin{tabular}{@{}ll@{}}
\toprule
Condition & Block pairs \\
\midrule
(1) & $\Pblock/\Bblock$, $\Pblock/\Eblock$, $\Pblock/\Fblock$ \\
(2) & $\Cblock/\Bblock$, $\Cblock/\Eblock$, $\Cblock/\Fblock$ \\
(3) & $\Eblock/\Bblock$ \\
(4) & $\Fblock/\Eblock$ \\
\midrule
(3) and (4) & $\Fblock/\Bblock$ \\
(1) and (2) & $\Pblock/\Cblock$ \\
\bottomrule
\end{tabular}
\end{table}

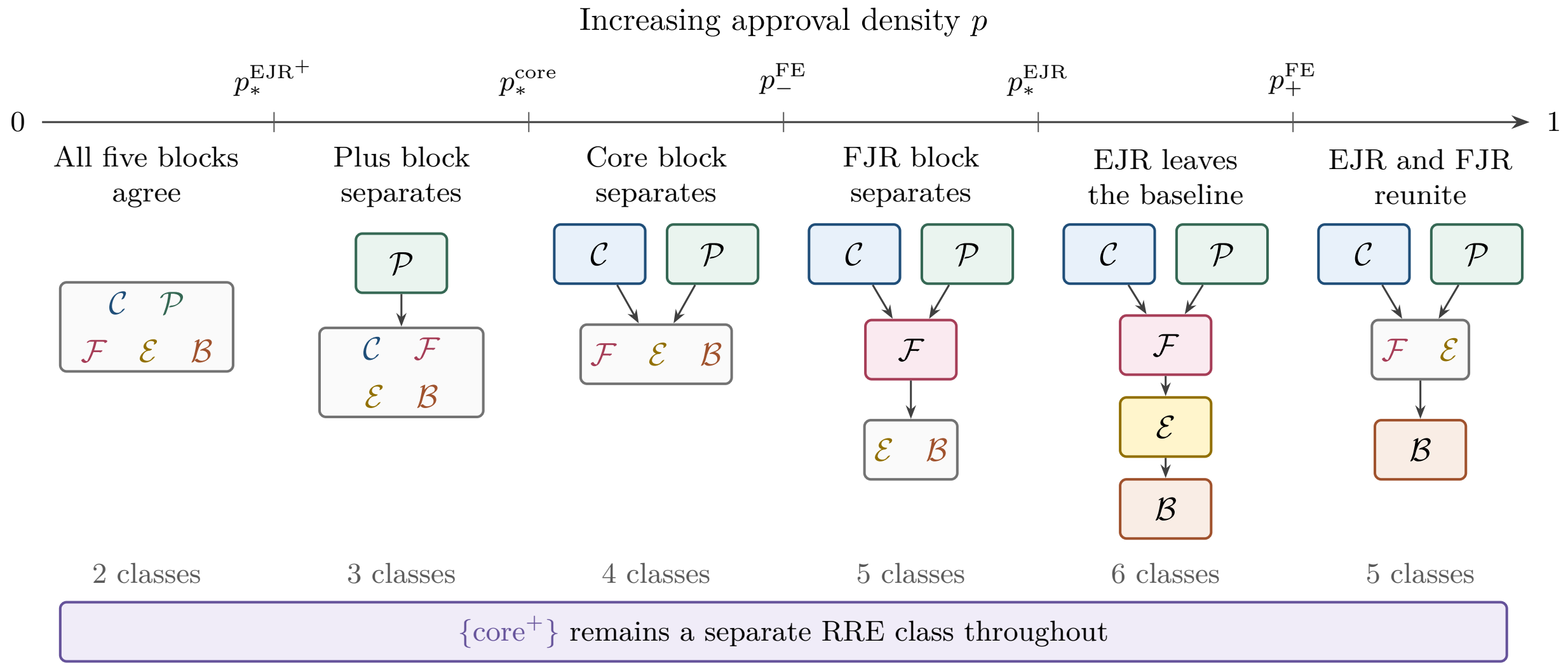
\begin{figure}[t!]
\centering
\resizebox{\linewidth}{!}{\begin{tikzpicture}[
  block/.style={rounded corners=2pt,minimum width=10mm,
    minimum height=6.5mm,inner sep=3pt,font=\small,align=center,thick},
  merged/.style={block,draw=black!55,fill=black!2},
  Cnode/.style={block,draw=DeepBlue,fill=SoftBlue},
  Pnode/.style={block,draw=DeepGreen,fill=SoftGreen},
  Fnode/.style={block,draw=DeepRose,fill=SoftRose},
  Enode/.style={block,draw=DeepGold,fill=SoftGold},
  Bnode/.style={block,draw=DeepOrange,fill=SoftOrange},
  stage/.style={font=\footnotesize,align=center,text width=23mm},
  count/.style={font=\footnotesize,text=black!65},
  axis/.style={-{Stealth[length=2mm]},semithick,black!75},
  ax/.style={-{Stealth[length=1.5mm]},semithick,black!75}
]
\draw[axis] (-1.15,2.45) -- (15.2,2.45);
\node[font=\small] at (7,3.55) {Increasing approval density $p$};
\node[font=\footnotesize,anchor=east] at (-1.2,2.45) {$0$};
\node[font=\footnotesize,anchor=west] at (15.25,2.45) {$1$};
\foreach \x/\label in {
  1.4/{p_*^{\Ep}},
  4.2/{p_*^{\Core}},
  7/{p_-^{\mathrm{FE}}},
  9.8/{p_*^{\EJR}},
  12.6/{p_+^{\mathrm{FE}}}}
{
  \draw[black!65] (\x,2.34) -- (\x,2.56);
  \node[font=\footnotesize,anchor=south] at (\x,2.6) {$\label$};
}

\node[stage] at (0,1.85) {All five blocks\\agree};
\node[merged,minimum width=19mm] at (0,0.2) {
  $\textcolor{DeepBlue}{\Cblock}\quad\textcolor{DeepGreen}{\Pblock}$\\[3pt]
  $\textcolor{DeepRose}{\Fblock}\quad\textcolor{DeepGold}{\Eblock}
    \quad\textcolor{DeepOrange}{\Bblock}$};
\node[count] at (0,-2.5) {2 classes};

\node[stage] at (2.8,1.85) {Plus block\\separates};
\node[Pnode] (s2P) at (2.8,0.9) {$\Pblock$};
\node[merged,minimum width=18mm] (s2CFEB) at (2.8,-0.3) {
  $\textcolor{DeepBlue}{\Cblock}\quad\textcolor{DeepRose}{\Fblock}$\\[3pt]
  $\textcolor{DeepGold}{\Eblock}\quad\textcolor{DeepOrange}{\Bblock}$};
\draw[ax] (s2P) -- (s2CFEB);
\node[count] at (2.8,-2.5) {3 classes};

\node[stage] at (5.6,1.85) {Core block\\separates};
\node[Cnode] (s3C) at (4.98,1) {$\Cblock$};
\node[Pnode] (s3P) at (6.22,1) {$\Pblock$};
\node[merged] (s3FEB) at (5.6,-0.1) {
  $\textcolor{DeepRose}{\Fblock}\quad\textcolor{DeepGold}{\Eblock}
    \quad\textcolor{DeepOrange}{\Bblock}$};
\draw[ax] (s3C) -- (s3FEB);
\draw[ax] (s3P) -- (s3FEB);
\node[count] at (5.6,-2.5) {4 classes};

\node[stage] at (8.4,1.85) {FJR block\\separates};
\node[Cnode] (s4C) at (7.78,1) {$\Cblock$};
\node[Pnode] (s4P) at (9.02,1) {$\Pblock$};
\node[Fnode] (s4F) at (8.4,-0.05) {$\Fblock$};
\node[merged] (s4EB) at (8.4,-1.15) {
  $\textcolor{DeepGold}{\Eblock}\quad\textcolor{DeepOrange}{\Bblock}$};
\draw[ax] (s4C) -- (s4F);
\draw[ax] (s4P) -- (s4F);
\draw[ax] (s4F) -- (s4EB);
\node[count] at (8.4,-2.5) {5 classes};

\node[stage] at (11.2,1.85) {EJR leaves\\the baseline};
\node[Cnode] (s5C) at (10.58,1) {$\Cblock$};
\node[Pnode] (s5P) at (11.82,1) {$\Pblock$};
\node[Fnode] (s5F) at (11.2,0) {$\Fblock$};
\node[Enode] (s5E) at (11.2,-0.9) {$\Eblock$};
\node[Bnode] (s5B) at (11.2,-1.8) {$\Bblock$};
\draw[ax] (s5C) -- (s5F);
\draw[ax] (s5P) -- (s5F);
\draw[ax] (s5F) -- (s5E);
\draw[ax] (s5E) -- (s5B);
\node[count] at (11.2,-2.5) {6 classes};

\node[stage] at (14,1.85) {EJR and FJR\\reunite};
\node[Cnode] (s6C) at (13.38,1) {$\Cblock$};
\node[Pnode] (s6P) at (14.62,1) {$\Pblock$};
\node[merged] (s6FE) at (14,-0.05) {
  $\textcolor{DeepRose}{\Fblock}\quad\textcolor{DeepGold}{\Eblock}$};
\node[Bnode] (s6B) at (14,-1.15) {$\Bblock$};
\draw[ax] (s6C) -- (s6FE);
\draw[ax] (s6P) -- (s6FE);
\draw[ax] (s6FE) -- (s6B);
\node[count] at (14,-2.5) {5 classes};

\node[block,draw=DeepPurple,fill=SoftPurple,
      minimum width=159mm,font=\footnotesize] at (7,-3.15)
  {$\textcolor{DeepPurple}{\{\Cp\}}$ remains a separate RRE class throughout};
\end{tikzpicture}}
\caption{\textbf{Evolution of rejection-equivalence classes as approval density $p$ increases.}
Each snapshot shows the implication graph from \cref{fig:hierarchy-blocks} on an interval between successive thresholds, with RRE blocks grouped.
Arrows indicate logical implications between constituent
representatives, and colors match \cref{fig:hierarchy-blocks}.
Core+ remains separate and is included in the class counts.
Here, we illustrate the case in which all five blocks become distinct at some approval density.
See \cref{sec:density-transitions} for the complete
characterization.}
\label{fig:density-mergers}
\end{figure}

Our third key theoretical finding characterizes when these representative pairs become RRE as approval density varies (\cref{sec:density-transitions}).
For the first three pairs $\Pblock/\Bblock$, $\Cblock/\Bblock$, and $\Eblock/\Bblock$, we use the respective representatives $\mathcal R\in\{\Ep,\Core,\EJR\}$. Whenever separation is possible, there is a unique density threshold $p_*^{\mathcal R}$ such that the two blocks are RRE if and only if $p < p_*^{\mathcal R}$.
The $\Fblock/\Eblock$ comparison exhibits a different pattern.
For some combinations of $k$ and $m$, the two axioms are RRE at every density. 
For all remaining combinations, there are exactly two transition densities $p_-^{\mathrm{FE}}<p_+^{\mathrm{FE}}$: the axioms are not RRE if and only if $p_-^{\mathrm{FE}}\le p\le p_+^{\mathrm{FE}}$.
In other words, they agree at low density, separate over an intermediate
density interval, and reunite at higher density.
We characterize the transition densities for all four representative comparisons and establish their ordering.
\Cref{fig:density-mergers} illustrates the resulting sequence of block separations and reunion as approval density $p$ increases.

Finally, we show that our theoretical results remain useful on real approval profiles (\cref{sec:empirical-results}).
We evaluate all ten axioms on every committee of several sizes in real elections.
\textbf{Our empirical results support several qualitative predictions of the theory.}
First, axioms within the same RRE block show similar rejection behavior, e.g., JR covers most rejections by the other axioms in the baseline block $\mathcal{B}$.
Second, the extent of separation follows the ordering predicted by our theory. Relative to JR, core+ adds the most rejection, followed by FJR+, and then core.
Third, higher approval density is associated with greater
additional rejection over JR for the three axioms core+, FJR+, and core, consistent with the density-dependent separation patterns established by
our theory.

\paragraph{Reproducibility.}
Data, code, and proof certificates (i.e., computer-assisted arithmetic proof) are publicly available~\citep{bu2026rejectionequivalence}.\footnote{\url{https://github.com/bokveizen/rejection-equivalence}}

\section{Related Work}\label{sec:related-work}

\subsection{Representation Axioms}

\citet{aziz2017jr} introduced justified representation (JR) and extended justified representation (EJR) and studied their
relationship with core stability.
Proportional justified representation (PJR) provides an intermediate requirement between JR and EJR
\citep{sanchezfernandez2017pjr}.
Full justified representation (FJR) and full proportional justified representation (FPJR) extend representation guarantees to groups whose
members need not approve the same candidate set
\citep{peters2021fjr,kalayci2025fpjr}.
\citet{brill2023robust} introduced extended justified representation+ (EJR+) and reformulated
the approval-committee specialization of inclusion
proportionality for solid coalitions (IPSC), introduced by
\citet{azizlee2021ipsc}, as proportional justified representation+ (PJR+).
These axioms relax the common-approval requirements of EJR
and PJR and admit polynomial-time verification.
More recently, full justified representation+ (FJR+) and core+ strengthen FJR and core through
fractionally weighted objections
\citep{teh2026fjrplus,becker2026core}.
See \cref{sec:representation-axioms} for definitions of
the ten axioms mentioned above.

\subsection{Empirical Axiom Agreement}
\citet{bredereck2019experimental} study the number and variety of committees satisfying JR, PJR, and EJR, finding that a large fraction of sampled JR committees also satisfy PJR and EJR under several synthetic voting distributions.
\citet{brill2023robust} compare PJR, PJR+, EJR, and EJR+ on uniformly sampled committees in synthetic elections.
They find that PJR+ often adds little restrictiveness over PJR, whereas EJR+ is substantially more demanding in many settings.
Most closely related, \citet{boehmer2026impact} investigate
how JR and EJR+ constrain the committee space in real and
synthetic elections.
They measure accepted-committee fractions and show that
restrictiveness can vary substantially across elections
and committee sizes, and also study the complexity of deciding whether JR and EJR+ accept exactly the same committees on a given profile.
Our contribution is a \emph{complete asymptotic characterization} of relative rejection-equivalence among \emph{all ten axioms} under IC.
Our real-election experiments further extend prior comparisons to \emph{all ten axioms} and test the qualitative patterns predicted by our theory.

\subsection{Probabilistic Analysis of Representation}
\citet{xia2025linear} develops a linear framework for analyzing representation axioms probabilistically.
Under homogeneous IC data distribution, \citet[Corollary~3]{xia2025linear}
shows that, for fixed $m>k\ge2$ and $p\in(0,1)$,
a random voting profile has every size-$k$ committee
satisfying both core and EJR+ with high probability
as $n\to\infty$.
We study the relative rejection behavior: what fraction of a stronger axiom's rejections a weaker axiom misses as $n\to\infty$.

\section{Preliminaries}\label{sec:preliminaries}
\subsection{Approval-Based Multi-winner Voting}\label{sec:prelim-voting}
Let $N=[n]$ be the set of \emph{voters} and $C=[m]$ the set of candidates.
We use bold uppercase letters for matrices and bold lowercase letters for vectors.
Their entries are in ordinary math italic. We generally use uppercase letters
for sets and calligraphic letters for families of sets and other higher-level objects.

An \emph{approval profile matrix} $\ApprovalMatrix\in\{0,1\}^{n\times m}$ has $A_{ic}=1$
if voter $i$ approves candidate $c$.
Voter~$i$'s approval set is $A_i=\{c\in C:A_{ic}=1\}$.
The corresponding \emph{approval vector} $\ApprovalVector_i=(A_{ic})_{c\in C}$
is row~$i$ of $\ApprovalMatrix$.
Given a committee $W\subseteq C$ of size $|W|=k<m$, the \emph{approval utility} of voter~$i$ is $u_i(W)=|A_i\cap W|$.
We call candidates in $W$ \emph{winners} and candidates
in $C\setminus W$ \emph{outsiders}.
Write $M=m-k$ for the number of outsiders.
We use the \emph{Hare quota} $q=n/k$~\citep{hare1859,aziz2017jr}.
For a nonempty voter group $S\subseteq N$, we write
\[
 U_S(W)=W\cap\bigcup_{i\in S}A_i
\]
for the set of winners approved by at least one voter in $S$.

\subsection{Representation Axioms}\label{sec:representation-axioms}
A \emph{representation axiom}, or simply an \emph{axiom},
specifies which committees provide adequate representation
on a given approval profile matrix.

\begin{definition}[Acceptance and rejection]\label{def:acceptance-and-rejection}
An axiom $\mathcal R$ \emph{accepts} a profile--committee pair
$(\ApprovalMatrix,W)$ if the committee $W$ satisfies the requirement of $\mathcal R$ on profile matrix $\ApprovalMatrix$;
otherwise, $\mathcal R$ \emph{rejects} $(\ApprovalMatrix,W)$.
We denote its \emph{rejection set} by
\begin{equation}\label{eq:rejection-set}
F({\mathcal R})
=\{(\ApprovalMatrix,W):\mathcal R\text{ rejects }(\ApprovalMatrix,W)\}.
\end{equation}
When the approval profile matrix $\ApprovalMatrix$ is clear from context, we also say
that axiom $\mathcal R$ accepts or rejects the committee $W$.
\end{definition}

In this work, we consider ten axioms: 
JR~\citep{aziz2017jr},
PJR~\citep{sanchezfernandez2017pjr},
PJR+~\citep{brill2023robust},
FPJR~\citep{kalayci2025fpjr},
EJR~\citep{aziz2017jr},
EJR+~\citep{brill2023robust},
FJR~\citep{peters2021fjr},
FJR+~\citep{teh2026fjrplus},
core~\citep{aziz2017jr}, and
core+~\citep{becker2026core}.
All definitions below refer to a given approval profile matrix $\ApprovalMatrix$
and a committee $W$ of prescribed size $k$.

\paragraph{JR, PJR, and EJR.}
A voter group $S \subseteq N$ is \emph{$\ell$-cohesive} if
$|S|\ge\ell q$ and $|\bigcap_{i\in S}A_i|\ge\ell$.
JR requires $\max_{i\in S}u_i(W)\ge1$ for every $1$-cohesive group, and
EJR requires $\max_{i\in S}u_i(W)\ge\ell$ for every
$\ell$-cohesive group and every $\ell\in[k]$.
PJR instead requires $|U_S(W)|\ge\ell$ for every $\ell$-cohesive~group.

\paragraph{PJR+ and EJR+.}
Consider an integer $\ell\in[k]$, an unelected candidate
$c\in C\setminus W$, and a voter group $S\subseteq N$
such that $|S|\ge\ell q$, and $c\in\bigcap_{i\in S}A_i$.
For every such triple $(\ell,c,S)$, PJR+ requires
$|U_S(W)|\ge\ell$, while EJR+ requires
$\max_{i\in S}u_i(W)\ge\ell$.

\paragraph{FJR and FPJR.}
Consider a voter group $S \subseteq N$, an alternative candidate set $T\subseteq C$ with $1 \le |T| \le k$, and an integer $1 \le \beta \le |T|$ such that $|S|\ge |T|q$, and $u_i(T)\ge\beta$ for every $i\in S$.
For every such triple $(S,T,\beta)$, FJR requires
$\max_{i\in S}u_i(W)\ge\beta$, while FPJR requires $|U_S(W)|\ge\beta$.

\paragraph{Core.}
Consider a nonempty voter group $S\subseteq N$ and an alternative
candidate set $T\subseteq C$ such that
$1\le|T|\le k$, and $|S|\ge|T|q$.
For every such pair $(S,T)$, core requires
$u_i(W)\ge u_i(T)$ for at least one voter $i\in S$.

\paragraph{FJR+ and core+.}
FJR+ and core+ strengthen FJR and core, respectively, by further allowing \emph{fractionally weighted} voters and candidate alternatives. 
Specifically, consider nonnegative voter weights $z_i$, candidate weights $y_c$, and assignments $x_{ic}$ satisfying
\begin{equation}\label{eq:main-fractional-conditions}
\begin{aligned}
 x_{ic}&=0 &&(i\in N,\ c\notin A_i),\\
 0\le x_{ic}&\le y_c &&(i\in N,\ c\in C),\\
 x_{iw}&\le z_i &&(i\in N,\ w\in W),\\
 \sum_{i\in N}z_i&>0,\\
 \sum_{i\in N}z_i&\ge q\sum_{c\in C}y_c.
\end{aligned}
\end{equation}
For every such $(\{x_{ic}\}, \{y_c\}, \{z_i\})$, FJR+ requires there is no integer $\ell \in [k]$ for which both
\begin{equation}\label{eq:main-fjrplus-requirements}
\begin{aligned}
 z_i&=0 &&(i\in N,\ u_i(W)\ge\ell),\\
 \sum_{c\in C}x_{ic}&=\ell z_i &&(i\in N)
\end{aligned}
\end{equation}
hold;
{core+} requires that 
$\sum_{c\in C}x_{ic}\ne(u_i(W)+1)z_i$ for at least one voter $i \in N$.

\paragraph{The axiom family.}
We write
\begin{equation}\label{eq:ten-axiom-set}
    \mathfrak R
=\{\JR,\PJR,\Pp,\FPJR,\EJR,\Ep,\FJR,\Fp,\Core,\Cp\}    
\end{equation}
for the collection of axioms considered in this work.

\subsection{A common linear program for FJR+ and core+}
\label{sec:normalized-fractional-program}

Following the normalization used for FJR+~\citep[Section~3.1]{teh2026fjrplus}, we express both FJR+ and core+ using a common linear program, which will be used in our later proofs.

For any subset of voters $I\subseteq N$ and positive integers
$h_i$ for $i\in I$, write $\ThresholdVector=(h_i)_{i\in I}$ and define
\begin{equation}\label{eq:main-normalized-program}
\begin{aligned}
 \Gamma(I,\ThresholdVector;W)=\max\quad
 &\sum_{i\in I}z_i\\
 \text{subject to}\quad
 &\sum_{c\in C}y_c=1,\\
 &\sum_{c\in A_i}x_{ic}=h_i z_i
 &&(i\in I),\\
 &x_{ic}\le y_c
 &&(i\in I,\ c\in A_i),\\
 &x_{iw}\le z_i
 &&(i\in I,\ w\in W\cap A_i),\\
 &x_{ic},y_c,z_i\ge0.
\end{aligned}
\end{equation}
\begin{proposition}[Normalized acceptance criteria of FJR+ and core+]
\label{prop:normalized-fractional-criteria}
Let $\Gamma$ be the optimum in linear program~\eqref{eq:main-normalized-program}, and put
$I_\ell=\{i\in N:u_i(W)<\ell\}$.
Then
\begin{equation}\label{eq:main-normalized-criteria}
\begin{aligned}
 \text{FJR+ accepts }W
 &\iff
 \Gamma(I_\ell,(\ell)_{i\in I_\ell};W)<q
 \quad\text{for every }\ell\in[k],\\
 \text{core+ accepts }W
 &\iff
 \Gamma(N,(u_i(W)+1)_{i\in N};W)<q.
\end{aligned}
\end{equation}
\end{proposition}
\begin{proof}[Proof]
The full proof is in \cref{app:normalized-fractional-proof} for completeness.
\end{proof}

\paragraph{Notation.}
\Cref{tab:common-notation} summarizes the common notation used throughout
the paper. It also previews the notation introduced in later sections.

\begin{table}[t!]
\centering
\small
\setlength{\tabcolsep}{4pt}
\renewcommand{\arraystretch}{1.05}
\caption{Common notation. Probability comparisons and decay rates are
defined under the fixed-parameter IC setup in \cref{setup:ic}; the
mechanism notation is developed in \cref{sec:analytical-framework}.}
\label{tab:common-notation}
\begin{tabular}{@{}p{0.29\linewidth}p{0.68\linewidth}@{}}
\toprule
Symbol & Meaning\\
\midrule
\multicolumn{2}{@{}l}{\emph{Voting model}}\\
$N=[n]$, $n$ & Voter set and number of voters.\\
$C=[m]$, $m$ & Candidate set and number of candidates.\\
$\ApprovalMatrix$, $A_{ic}$ & Approval profile matrix and approval indicator for voter $i$ and candidate $c$.\\
$A_i$, $\ApprovalVector_i$ & Voter $i$'s approval set and corresponding binary approval vector.\\
$W$, $k=|W|$ & Committee and committee size.\\
$M=m-k$ & Number of outsiders, i.e., candidates in $C\setminus W$.\\
$q=n/k$ & Hare quota.\\
$S\subseteq N$, $T\subseteq C$ & Voter group and alternative candidate set.\\
$u_i(T)=|A_i\cap T|$ & Voter $i$'s approval utility for $T$.\\
$U_S(W)=W\cap\bigcup_{i\in S}A_i$ & Winners collectively approved by $S$.\\
\addlinespace
\multicolumn{2}{@{}l}{\emph{Axioms and fractional assignments}}\\
$\mathcal R$, $\mathfrak R$ & An axiom and the family of ten axioms considered.\\
$F(\mathcal R)$ & Set of profile--committee pairs rejected by $\mathcal R$.\\
$\ell$, $\beta$ & Integer representation levels in the axiom definitions.\\
$z_i$, $y_c$, $x_{ic}$ & Voter weight, candidate weight, and assigned approved weight.\\
$\Gamma(I,\ThresholdVector;W)$ & Optimum of the normalized program \eqref{eq:main-normalized-program} with threshold vector $\ThresholdVector$.\\
\addlinespace
\multicolumn{2}{@{}l}{\emph{Probability model and rejection comparisons (\cref{sec:setup})}}\\
$p\in(0,1)$ & Common approval probability, or approval density.\\
$\mathrm{IC}(n,m,p)$ & Distribution of independent Bernoulli$(p)$ approval entries.\\
$\mathcal D_{n,m,k,p}$ & Joint distribution of the IC profile and a random size-$k$ committee.\\
$f_{\mathcal R}(n,m,k,p)$ & Rejection probability of axiom $\mathcal R$.\\
$\Delta_{\mathcal R_S\mid\mathcal R_L}$ & Fraction of $\mathcal R_S$ rejections accepted by $\mathcal R_L$.\\
$\mathcal R_S\simeq_{m,k,p}\mathcal R_L$ & Relative rejection-equivalence as $n\to\infty$ with $(m,k,p)$ fixed.\\
\addlinespace
\multicolumn{2}{@{}l}{\emph{Rejection mechanisms and rates (\cref{sec:analytical-framework})}}\\
$\ApprovalPattern\in\{0,1\}^m$, $x_c$ & One approval pattern and its approval indicator for candidate $c$.\\
$\ApprovalPattern(T)=\sum_{c\in T}x_c$ & Number of candidates in $T$ approved by pattern $\ApprovalPattern$.\\
$(H,a)$ & Rejection mechanism: qualifying pattern set $H\subseteq\{0,1\}^m$ and required voter fraction $a\in(0,1]$.\\
$E_{H,a,n}$ & Event that at least $\lceil na\rceil$ voters have patterns in $H$.\\
$\eta_H(p)$, or $\eta$ & Probability that one IC approval pattern belongs to $H$.\\
$\mathcal H_{\mathcal R}(W)$ & Finite rejection-mechanism family for $\mathcal R$, with $W$ fixed.\\
$D(a\|\eta)$ & Binary KL divergence, defined in \eqref{eq:binary-kl}.\\
$I_{H,a}(p)=D(a\|\eta_H(p))$ & Mechanism's exponential decay rate when $0<\eta_H(p)<a\le1$.\\
$I_{\mathcal R}(p)$ & Minimum rate among the axiom's nonempty mechanisms.\\
$\mathcal D_{\mathcal R}(W,p)$ & Dominant mechanism family selected by \cref{def:dominant-mechanisms}.\\
$G_{\mathcal R,n}$, $g_{\mathcal R}(n)$ & Dominant rejection event and its probability.\\
$\sigma_{\mathcal R}\in\{0,1/2\}$ & Prefactor exponent: zero for dominant all-voter mechanisms, and $1/2$ otherwise.\\
\bottomrule
\end{tabular}
\end{table}

\section{Theoretical Setup}\label{sec:setup}

\subsection{Impartial-Culture Profiles and Uniform Committees}\label{sec:probabilistic-setup}
\begin{definition}[Homogeneous impartial culture]\label{def:ic}
Let $n,m\in\mathbb N_{\ge1}$ denote the numbers of voters and candidates, respectively, and let $p\in(0,1)$.
We denote by $\mathrm{IC}(n,m,p)$ the
\emph{homogeneous impartial culture} (IC) data distribution on
approval profile matrices $\ApprovalMatrix\in\{0,1\}^{n\times m}$, under which
all entries~$A_{ic}$ are independent Bernoulli$(p)$
random variables.
\end{definition}

\begin{setup}[IC profiles and uniform committees]\label{setup:ic}
Fix $m>k\ge2$ and $p\in(0,1)$.
For each $n\in\mathbb N_{\ge1}$, let $N=[n]$ and $C=[m]$.
Sample $\ApprovalMatrix$ under homogeneous IC with approval probability $p$,
and sample~$W$ independently and uniformly from all
size-$k$ subsets of $C$.
Denote their joint distribution by~$\mathcal D_{n,m,k,p}$.
Throughout our analysis, $(m,k,p)$ remain fixed
while $n\to\infty$.
\end{setup}

Since homogeneous IC is invariant under candidate permutations and all ten axioms are neutral, we may fix any size-$k$ committee $W$ when computing rejection probabilities and additional rejection ratios.

\begin{remark}\label{rmk:on-setup-IC}
    Here, we exclude two degenerate cases.
    When $k = 1$, all ten axioms coincide.
    When $m = k$, the only committee is $C$, which all ten axioms accept on every profile.
    After excluding those two cases, every axiom $\mathcal{R} \in \mathfrak R$ always has positive rejection probability under $\mathcal D_{n,m,k,p}$.
\end{remark}

\subsection{Logical Implications among the Axioms}\label{sec:logical-setup}
\begin{definition}[Logical implication]\label{def:logical-implication}
An axiom $\mathcal R_S$ \emph{implies} an axiom $\mathcal R_L$,
written $\mathcal R_S\Rightarrow\mathcal R_L$, if every
profile--committee pair $(\ApprovalMatrix,W)$ accepted by $\mathcal R_S$ is
also accepted by $\mathcal R_L$.
\end{definition}

It is easy to see that logical implication is \emph{transitive}: 
\begin{equation}\label{eq:implication-transitive}    
 \mathcal R_1\Rightarrow\mathcal R_2
 \text{ and }\mathcal R_2\Rightarrow\mathcal R_3
 \quad\Longrightarrow\quad
 \mathcal R_1\Rightarrow\mathcal R_3.
\end{equation}

\begin{proposition}[Implication hierarchy]\label{prop:hierarchy}
Every implication displayed in \cref{fig:hierarchy-axioms} holds.
\end{proposition}
\begin{proof}[Proof sketch]
All implications other than $\Cp\Rightarrow\Fp$ follow from
existing results
\citep{aziz2017jr,sanchezfernandez2017pjr,peters2021fjr,
brill2023robust,kalayci2025fpjr,teh2026fjrplus,becker2026core}.
We further prove $\Cp\Rightarrow\Fp$.
Suppose FJR+ rejects $W$ at level $\ell$, as in \cref{eq:main-fjrplus-requirements}.
Keep the candidate weights and assignments unchanged, and set $z'_i=\frac{\ell}{u_i(W)+1}z_i$ for $i \in N$.
For every voter,
$\sum_{c\in C}x_{ic}=\ell z_i=(u_i(W)+1)z'_i$,
which gives a violation of core+.
The full proof is in \cref{app:hierarchy-proof} for completeness.
\end{proof}

\subsection{Additional Rejection Ratio and Relative Rejection-Equivalence}
\label{sec:rejection-comparison}

\begin{definition}[Additional rejection ratio]\label{def:additional-rejection-share}
Given two axioms $\mathcal R_S$ and $\mathcal R_L$, let $(\ApprovalMatrix,W)\sim\mathcal D$ follow a joint
distribution of approval profile matrices and committees.
Write $F_S=F(\mathcal R_S)$ and $F_L=F(\mathcal R_L)$ (see \eqref{eq:rejection-set}).
Whenever $\Prb_{(\ApprovalMatrix,W)\sim\mathcal D}[(\ApprovalMatrix,W)\in F_S]>0$, we define the \emph{additional rejection ratio} of $\mathcal R_S$ over $\mathcal R_L$ under $\mathcal D$ as the proportion
of profile--committee pairs rejected by $\mathcal R_S$ that are accepted by $\mathcal R_L$:
\begin{equation}\label{eq:setup-additional-share}
 \Delta_{\mathcal R_S\mid\mathcal R_L}(\mathcal D)
 =
 \frac{
   \Prb_{(\ApprovalMatrix,W)\sim\mathcal D}
   \bigl[(\ApprovalMatrix,W)\in F_S\setminus F_L\bigr]
 }{
   \Prb_{(\ApprovalMatrix,W)\sim\mathcal D}
   \bigl[(\ApprovalMatrix,W)\in F_S\bigr]
 } \in [0,1].
\end{equation}
\end{definition}

\begin{remark}\label{rmk:on-additional-rejection-share}
    The concept of additional rejection ratios is most naturally interpreted when $\mathcal R_S \Rightarrow \mathcal R_L$.
    The definition applies to both logically comparable and incomparable axioms.
    If $\mathcal R_L$ implies $\mathcal R_S$,
    the ratio is zero whenever defined.
    For incomparable axioms, i.e., when
    neither implies the other, the two directional ratios may differ.
    Intuitively, when $\mathcal R_S$ implies $\mathcal R_L$, a near-zero value of $\Delta_{\mathcal R_S\mid\mathcal R_L}$ means that the stronger axiom $\mathcal R_S$ provides little additional rejection over the weaker axiom $\mathcal R_L$.
\end{remark}

In our main theoretical analysis, we consider
$\mathcal D=\mathcal D_{n,m,k,p}$ (see \cref{setup:ic}).
Write
\begin{equation}\label{eq:rejection-mass}
f_{\mathcal R}(n, m,k,p)
=
\Prb_{(\ApprovalMatrix,W)\sim\mathcal D_{n,m,k,p}}
\bigl[(\ApprovalMatrix,W)\in F(\mathcal R)\bigr]
\end{equation}
for the rejection probability of axiom $\mathcal R$
under this distribution.
When the parameters are clear from context, we abbreviate $f_{\mathcal R}(n,m,k,p)$ to $f_{\mathcal R}$.

\begin{definition}[Relative rejection-equivalence]\label{def:rre}
Under \cref{setup:ic}, two axioms $\mathcal R_S$ and $\mathcal R_L$ are \emph{relatively rejection-equivalent} (RRE), written $\mathcal R_S\simeq_{m,k,p}\mathcal R_L$, if their additional rejection ratios over one another vanish as $n \to \infty$:
\begin{equation}\label{eq:RRE-condition}
\lim_{n\to\infty}
\Delta_{\mathcal R_S\mid\mathcal R_L}(\mathcal D_{n,m,k,p})
=
\lim_{n\to\infty}
\Delta_{\mathcal R_L\mid\mathcal R_S}(\mathcal D_{n,m,k,p})
=0.
\end{equation}
We omit the parameter subscript when the context is clear.
\end{definition}

\begin{remark}\label{rmk:on-RRE}
    Under \cref{setup:ic}, each of the ten axioms in \cref{sec:representation-axioms} has positive rejection probability, as noted in \cref{rmk:on-setup-IC}.
    Thus, \cref{def:rre} is always well-defined.
    We require both directional ratios to vanish so that the definition cleanly applies to both comparable and incomparable axioms.
    When $\mathcal R_S\Rightarrow\mathcal R_L$,
    $\Delta_{\mathcal R_L\mid\mathcal R_S} = 0$ whenever defined, as noted in
    \cref{rmk:on-additional-rejection-share}.
    Thus, Equation~\eqref{eq:RRE-condition} reduces to the single direction
    $\lim_{n\to\infty}
    \Delta_{\mathcal R_S\mid\mathcal R_L}(\mathcal D_{n,m,k,p})
    =0$.    
\end{remark}

RRE is an equivalence relation and thus partitions the axioms into equivalence classes.
\begin{proposition}[RRE is an equivalence relation]\label{prop:rre-equivalence}
For every fixed $m>k\ge2$ and $p\in(0,1)$, the relation
$\simeq_{m,k,p}$ is an equivalence relation, i.e., it is reflexive, symmetric, and transitive.
\end{proposition}
\begin{proof}[Proof sketch]
Reflexivity and symmetry follow directly from \cref{def:rre}.
Transitivity is also straightforward as RRE makes rejection probabilities asymptotically equal. The full proof is in \cref{app:rre-equivalence-proof} for completeness.
\end{proof}

The following consequence lets us include every intermediate axiom
in an implication chain once its two endpoints are RRE.
\begin{corollary}[RRE along an implication chain]
\label{cor:rre-chain}
Under \cref{setup:ic}, given $\mathcal R_1,\mathcal R_2,\mathcal R_3$ such that $\mathcal R_1\Rightarrow\mathcal R_2\Rightarrow\mathcal R_3$.
If $\mathcal R_1\simeq_{m,k,p}\mathcal R_3$, then $\mathcal R_1\simeq_{m,k,p}\mathcal R_2$ and $\mathcal R_2\simeq_{m,k,p}\mathcal R_3$.
\end{corollary}
\begin{proof}
Write $F_j=F(\mathcal R_j)$ and
$f_j=\Prb_{(\ApprovalMatrix,W)\sim\mathcal D_{n,m,k,p}}[(\ApprovalMatrix,W)\in F_j]$.
Logical implication gives $F_3\subseteq F_2\subseteq F_1$.
Consequently,
$0\le\Delta_{\mathcal R_1\mid\mathcal R_2}
 =\frac{\Prb(F_1\setminus F_2)}{f_1}
 \le\frac{\Prb(F_1\setminus F_3)}{f_1}
 =\Delta_{\mathcal R_1\mid\mathcal R_3}\longrightarrow0.$
So $\mathcal R_1\simeq_{m,k,p}\mathcal R_2$.
Transitivity in \cref{prop:rre-equivalence} completes the proof.
\end{proof}

Our theoretical analysis shall address the following question.
\begin{question}[Pairwise RRE classification]\label{question:rre-classification}
Under \cref{setup:ic}, given two axioms $\mathcal R_S, \mathcal R_L \in \mathfrak R$ (see \cref{sec:representation-axioms}), can we always determine whether $\mathcal R_S\simeq_{m,k,p}\mathcal R_L$?
\end{question}

We give an affirmative answer to \cref{question:rre-classification}, providing a complete characterization of RRE for all $\binom{10}{2}=45$ axiom pairs, and for any given $(m, k, p)$.
Our analysis proceeds in three steps.
In \cref{sec:analytical-framework}, we develop the analytical
tools for comparing rejection behavior under IC.
In \cref{sec:pairwise-reduction}, we use the analytical
tools to reduce the classification to four representative comparisons.
Finally, in \cref{sec:density-transitions}, we characterize
when RRE holds for each representative pair.

\section{Analytical Rejection Comparison Framework}\label{sec:analytical-framework}

This section develops an analytical framework for comparing rejection behavior under IC.

\paragraph{High-level idea.}
For each axiom, we identify the dominant causes of rejection that account for almost all rejection probability mass as $n \to \infty$.
We use KL divergence to analyze their probabilities under IC, and the most likely causes dominate rejection.
For any two axioms, we then quantify how much their \emph{dominant rejection} mass overlaps and determine whether their additional rejection ratios vanish. Below, we provide the technical details.

\paragraph{Why rejection becomes unlikely under IC.}
Since core+ implies all nine other axioms (\cref{prop:hierarchy}),
it suffices to consider core+. For a fixed committee $W$ of size $k$,
the following proposition rests on two observations.

\smallskip
\noindent\textit{Rejection requires sufficiently large weighted support.}
Recall that a voter $i$ approving $u_i(W)$ winners needs at least
$u_i(W)+1$ approved candidates to improve their representation.
Thus, each approved candidate can contribute at most a
$1/(u_i(W)+1)$ fraction of this requirement.
This motivates defining the weighted support of candidate $c$ as
\[
 H_c=\sum_{i:c\in A_i}\frac{1}{u_i(W)+1}.
\]
A normalized fractional alternative distributes one unit of candidate
weight, so the total voter weight it can support is bounded by the
largest $H_c$. Since a successful challenge requires at least one
quota of voter weight (\cref{prop:normalized-fractional-criteria}),
\[
 \text{core+ rejects }W
 \quad\Longrightarrow\quad
 \max_c H_c\ge n/k.
\]

\smallskip
\noindent\textit{Such weighted support is exponentially unlikely.}
Fix an outsider $c\notin W$. Suppose each voter divides one unit of
support equally among the candidates they approve in $W\cup\{c\}$,
contributing nothing if they approve none.
The outsider receives precisely $H_c$, while each winner $w$
receives at least $H_w$.
By symmetry under homogeneous IC, each of the $k+1$ candidates
receives at most $n/(k+1)$ units of support in expectation.
Hence, for every candidate $c$,
\[
 \mathbb E[H_c]\le\frac{n}{k+1}<\frac nk.
\]
Since voter contributions are independent and bounded, the probability
that any of the $m$ candidates overcomes this linear gap is exponentially
small as $n\to\infty$ for fixed $m$ and $k$.

\begin{proposition}[High-probability acceptance under IC]\label{prop:all-committee-acceptance}
Under \cref{setup:ic}, for every fixed $m > k \ge 2$ and $p \in (0,1)$, there exist constants $C,c >0$, depending only on $(m,k,p)$, such that, for every axiom $\mathcal R \in \mathfrak R$ and for every $n \in \mathbb N_{\ge 1}$,
\[
 f_{\mathcal R}(n,m,k,p)\le Ce^{-cn}.
\]
In particular, $f_{\mathcal R}(n,m,k,p)\to0$ as $n\to\infty$.
\end{proposition}
\begin{proof}
We prove this for core+.
Since core+ implies every axiom in $\mathfrak R$ (see \cref{prop:hierarchy}), it applies to all ten axioms in $\mathfrak R$.
Fix a size-$k$ committee $W$ and let $H_c$ denote the weighted support
of candidate $c$ defined above.
By \cref{prop:normalized-fractional-criteria}, core+ rejects $W$
exactly when
\[
 \Gamma(N,(u_i(W)+1)_{i\in N};W)\ge n/k.
\]
For any feasible solution of this normalized program,
the assignment equalities, the bounds $x_{ic}\le y_c$,
and the normalization $\sum_c y_c=1$ give
\[
 \sum_i z_i
 ~=~\sum_i\sum_{c\in A_i}\frac{x_{ic}}{u_i(W)+1}
 ~\le~\sum_c y_c\sum_{i:c\in A_i}\frac1{u_i(W)+1}
 ~=~\sum_c y_cH_c
 ~\le~\max_c H_c.
\]
Taking the maximum over feasible solutions yields
\[
 \Gamma(N,(u_i(W)+1)_{i\in N};W)\le\max_c H_c.
\]
Consequently,
\begin{equation}\label{eq:core+-necessary-condition}   
 \text{core+ rejects }W
 \quad\Longrightarrow\quad
 \max_c H_c\ge n/k.
\end{equation}

Next, write
\[
 V_{ic}=\frac{\mathbf1_{\{c\in A_i\}}}{u_i(W)+1},
 \qquad H_c=\sum_i V_{ic}.
\]
For an outsider $c\notin W$, approval of $c$ is independent
of $u_i(W)\sim\operatorname{Bin}(k,p)$, so
\[
\mathbb E V_{ic} =p\,\mathbb E\frac1{1+\operatorname{Bin}(k,p)}=\frac{1-(1-p)^{k+1}}{k+1}
 =:\mu<\frac1k.
\]

For an elected candidate $c\in W$, conditional on approving
$c$, the voter approves
$B\sim\operatorname{Bin}(k-1,p)$ other winners.
Thus
\[
 \mathbb E V_{ic}=p\,\mathbb E\frac1{2+B}\le\mu.
\]

For each fixed candidate $c$, the variables $V_{ic}$ lie
in $[0,1]$ and are independent across voters.
Their means are at most $\mu$, so Hoeffding's inequality gives
\[
 \Prb(H_c\ge n/k)
 \le \exp\!\left[-2n(1/k-\mu)^2\right].
\]
By Implication~\eqref{eq:core+-necessary-condition} and the union bound, we get
\[
 \Prb(\text{core+ rejects }W) \le \Prb(\max_c H_c\ge n/k)
 \le m\exp\!\left[-2n(1/k-\mu)^2\right].
\]
This bound holds for every fixed committee, so averaging over the independently chosen committee preserves it, completing the proof.
\end{proof}

\subsection{Rejection Mechanisms}\label{sec:rejection-mechanisms}
We first describe how voters' approval patterns give rise to rejection.
For many axioms, rejection occurs when sufficiently many voters satisfy a specified approval condition.
Below, we develop a general framework for representing rejection mechanisms under \cref{setup:ic}.
Without loss of generality, candidate symmetry under IC allows us to fix a size-$k$ committee $W$, and only consider randomness in~$\ApprovalMatrix$.

\begin{definition}[Rejection mechanism]\label{def:rejection-mechanism}
Fix a candidate set $C=[m]$ and a committee
$W\subseteq C$ with $|W|=k$.
A \emph{rejection mechanism} is a pair $(H,a)$, where
$H\subseteq\{0,1\}^m$ is a set of \emph{approval patterns} $\ApprovalPattern=(x_c)_{c\in C}$
and $a\in(0,1]$ is the \emph{required voter fraction}.
For $n$ voters, its associated \emph{rejection event} is
\begin{equation}\label{eq:generic-mechanism-event}
E_{H,a,n}
=
\left\{
\ApprovalMatrix\in\{0,1\}^{n\times m}:
|\{i\in[n]:\ApprovalVector_i\in H\}|\ge\lceil na\rceil
\right\}.
\end{equation}
\end{definition}

Under IC, each voter has an approval pattern in $H$ with probability
\begin{equation}\label{eq:approval-pattern-prob}
\eta_H(p)
=
\Prb_{\ApprovalMatrix\sim\mathrm{IC}(n,m,p)}[\ApprovalVector_i\in H]
=
\sum_{\ApprovalPattern\in H}p^{|\ApprovalPattern|}(1-p)^{m-|\ApprovalPattern|},
\end{equation}
where $|\ApprovalPattern|=\sum_{c=1}^m x_c$.
By independence across voters, the probability of this event is
\begin{equation}\label{eq:mechanism-probability}
\Prb_{\ApprovalMatrix\sim\mathrm{IC}(n,m,p)}[\ApprovalMatrix\in E_{H,a,n}]
=
\Prb\!\left[
\operatorname{Bin}(n,\eta_H(p))\ge\lceil na\rceil
\right].
\end{equation}

For each axiom other than FJR+ and core+, its rejection set can be represented as a finite union of the events associated with these mechanisms.
\begin{proposition}[Rejection as a union of mechanism events]
\label{prop:rejection-as-mechanisms}
Fix a size-$k$ committee $W$.
For every axiom
$\mathcal R\in\mathfrak R\setminus\{\Fp,\Cp\}$,
there exists a finite family $\mathcal H_{\mathcal R}(W)$
of rejection mechanisms $(H,a)$, independent of $n$, such that
\begin{equation}\label{eq:rejection-as-mechanisms}
\{\ApprovalMatrix:(\ApprovalMatrix,W)\in F(\mathcal R)\}
=
\bigcup_{(H,a)\in\mathcal H_{\mathcal R}(W)}
E_{H,a,n}.
\end{equation}
\end{proposition}
\begin{proof}
We first specify the eight families $\mathcal H_{\mathcal R}(W)$ and then verify \eqref{eq:rejection-as-mechanisms}.

Below, $\ApprovalPattern \in \{0,1\}^m$ represents an approval pattern, and $\ApprovalPattern(T)=\sum_{c\in T}x_c$ for $T\subseteq C$.

\paragraph{Common-approval mechanisms: JR, PJR, EJR, PJR+, and EJR+.}
These mechanisms arise when sufficiently many voters share
approved candidates but lack the required representation.
JR, PJR, and EJR require common approval of a candidate set,
whereas PJR+ and EJR+ require only one commonly approved outsider.
\begin{align}
\mathcal H_{\JR}(W)
&=\left\{\left(\{\ApprovalPattern:x_c=1,\ \ApprovalPattern(W)=0\},\frac1k\right)
:c\in C\setminus W\right\},\label{eq:mechanism-family-jr}\\
\mathcal H_{\PJR}(W)
&=\left\{\left(\{\ApprovalPattern:\ApprovalPattern(T)=\ell,\ \ApprovalPattern(W\setminus B)=0\},\frac\ell k\right)
:\begin{array}{l}\ell\in[k],\ T\subseteq C,\ |T|=\ell,\\B\subseteq W,\ |B|=\ell-1\end{array}\right\},\label{eq:mechanism-family-pjr}\\
\mathcal H_{\Pp}(W)
&=\left\{\left(\{\ApprovalPattern:x_c=1,\ \ApprovalPattern(W\setminus B)=0\},\frac\ell k\right)
:\begin{array}{l}\ell\in[k],\ c\in C\setminus W,\\B\subseteq W,\ |B|=\ell-1\end{array}\right\},\label{eq:mechanism-family-pjrplus}\\
\mathcal H_{\EJR}(W)
&=\left\{\left(\{\ApprovalPattern:\ApprovalPattern(T)=\ell,\ \ApprovalPattern(W)<\ell\},\frac\ell k\right)
:\ell\in[k],\ T\subseteq C,\ |T|=\ell\right\},\label{eq:mechanism-family-ejr}\\
\mathcal H_{\Ep}(W)
&=\left\{\left(\{\ApprovalPattern:x_c=1,\ \ApprovalPattern(W)<\ell\},\frac\ell k\right)
:\ell\in[k],\ c\in C\setminus W\right\}.\label{eq:mechanism-family-ejrplus}
\end{align}

\paragraph{Alternative-set mechanisms: FJR and FPJR.}
These mechanisms arise when sufficiently many voters approve
enough candidates in an alternative set but lack the required
representation in the committee.
\begin{align}
\mathcal H_{\FJR}(W)
&=\left\{\left(\{\ApprovalPattern:\ApprovalPattern(T)\ge\beta,\ \ApprovalPattern(W)<\beta\},\frac{|T|}k\right)
:\begin{array}{l}T\subseteq C,\\1\le\beta\le|T|\le k\end{array}\right\},\label{eq:mechanism-family-fjr}\\
\mathcal H_{\FPJR}(W)
&=\left\{\left(\{\ApprovalPattern:\ApprovalPattern(T)\ge\beta,\ \ApprovalPattern(W\setminus B)=0\},\frac{|T|}k\right)
:\begin{array}{l}T\subseteq C,\ 1\le\beta\le|T|\le k,\\B\subseteq W,\ |B|=\beta-1\end{array}\right\}.\label{eq:mechanism-family-fpjr}
\end{align}

\paragraph{Strict-improvement mechanisms: core.}
These mechanisms arise when a sufficiently large group of
voters would all obtain higher approval utility from an
affordable alternative than from the committee.
\begin{equation}\label{eq:mechanism-family-core}
\mathcal H_{\Core}(W)
=\left\{\left(\{\ApprovalPattern:\ApprovalPattern(T)>\ApprovalPattern(W)\},\frac{|T|}k\right)
:T\subseteq C,\ 1\le|T|\le k\right\}.
\end{equation}

\paragraph{Verification.}
Suppose a group $S$ witnesses a violation.
For JR, choose a commonly approved candidate $c$. It must be an outsider
because no voter in $S$ approves a winner.
For PJR and EJR, choose any $\ell$ commonly approved candidates as $T$.
For PJR+ and EJR+, take the common outsider $c$ witnessing the violation.
For FJR and FPJR, retain the alternative $T$ and level $\beta$ from the violation.
Each voter in $S$ approves fewer than $\ell$ winners for EJR and EJR+,
or fewer than $\beta$ winners for FJR.
For core, every voter in $S$ strictly prefers the blocking alternative $T$ to $W$.

For PJR and PJR+ put $r=\ell$, and for FPJR put $r=\beta$. Then
\[
|U_S(W)|<r
\iff
\text{there exists } B\subseteq W,\quad |B|=r-1,\quad
A_i\cap(W\setminus B)=\varnothing\quad\text{for all }i\in S.
\]
Indeed, if $|U_S(W)|<r$, we can extend $U_S(W)$ to such a set $B$ since $r\le k$.
Conversely, the intersection condition gives $U_S(W)\subseteq B$.

With these choices, every voter in $S$ has a pattern in the displayed
set $H$ for the axiom. Since $q=n/k$, the group-size requirement is
$|S|\ge na$, equivalently $|S|\ge\lceil na\rceil$. Thus $\ApprovalMatrix\in E_{H,a,n}$.
Conversely, if a listed event occurs, take all voters with patterns in $H$
as $S$. They meet the size requirement and, with the same parameters,
violate the axiom by \cref{sec:representation-axioms} and the equivalence above.
Each family is finite and independent of $n$ because the choices range
over candidates, candidate subsets, and integer levels in $[k]$.
\end{proof}

\paragraph{Fractional rejection conditions: FJR+ and core+.}
For FJR+ and core+, rejection is determined by the existence of a fractional assignment (see \cref{sec:representation-axioms,sec:normalized-fractional-program}).
These conditions are not covered by the preceding voter-count representation of rejection mechanisms.
We shall analyze them separately through their fractional formulations.

\subsection{Dominant Mechanisms}\label{sec:dominant-rejections}
Having characterized the mechanisms causing rejection, we now analyze their probabilities under IC.
For each of the eight axioms represented above, we aim to identify its \emph{dominant mechanisms}, whose associated events account for asymptotically all of its rejection probability mass as $n \to \infty$.
To do so, we compare how quickly the probabilities of their associated events decay: mechanisms with faster decay contribute asymptotically negligible mass relative to those with slower decay.

\paragraph{Probability decay.}
Recall that a voter qualifies for a mechanism $(H,a)$
with probability $\eta_H(p)$ as in Equation~\eqref{eq:approval-pattern-prob}.
Its associated event $E_{H,a,n}$ occurs when at least a fraction $a$ of voters qualify as in Equation~\eqref{eq:generic-mechanism-event}.
The following corollary of \cref{prop:all-committee-acceptance}
shows that every nonempty mechanism in these families requires
a voter fraction strictly above its single-voter qualifying probability.

\begin{proposition}[Required voter fractions exceed their IC expectations]\label{prop:mechanism-rare-regime}
Under \cref{setup:ic}, fix a size-$k$ committee $W$ and
$\mathcal R\in\mathfrak R\setminus\{\Fp,\Cp\}$.
Every $(H,a)\in\mathcal H_{\mathcal R}(W)$ with
$H\ne\varnothing$ satisfies
\[
 0<\eta_H(p)<a\le1.
\]
\end{proposition}
\begin{proof}
Since $p\in(0,1)$, every approval pattern has positive
probability under IC. Thus $H\ne\varnothing$ implies
$\eta_H(p)>0$.
Since $E_{H,a,n}$ implies rejection by $\mathcal R$,
candidate symmetry and \cref{prop:all-committee-acceptance} give
\[
 \Prb_{\ApprovalMatrix\sim\mathrm{IC}(n,m,p)}[\ApprovalMatrix\in E_{H,a,n}]
 \le f_{\mathcal R}(n,m,k,p)\to 0.
\]
If $\eta_H(p)>a$, the law of large numbers instead makes
this probability tend to one.
If $\eta_H(p)=a<1$, the central limit theorem makes it tend
to $1/2$, since $\lceil na\rceil-na$ is bounded.
If $\eta_H(p)=a=1$, it equals one for every~$n$.
In each of these three cases, the probability of $E_{H,a,n}$ converges
to a strictly positive limit, contradicting the fact that it must
converge to zero. Therefore, $\eta_H(p)<a$.
\end{proof}

Thus each such mechanism requires more qualifying voters than
expected under IC. The next lemma quantifies how quickly the
probability of this event decreases with $n$.
To express the decay rate, define the binary
Kullback--Leibler (KL) divergence
\begin{equation}\label{eq:binary-kl}
D(a\|\eta)
=
a\log\frac a\eta
+
(1-a)\log\frac{1-a}{1-\eta},
\end{equation}
where logarithms are natural and $0\log0=0$.
The following lemma characterizes both the exponential
decay rate and the factor multiplying the exponential term.

\begin{lemma}[Probability decay of rejection mechanisms]
\label{lem:count-tail}
Fix a rejection mechanism $(H,a)$ with $0<\eta_H(p)<a\le1$.
If $a<1$, then
\begin{equation}\label{eq:count-tail-interior}
\Prb_{\ApprovalMatrix\sim\mathrm{IC}(n,m,p)}[\ApprovalMatrix\in E_{H,a,n}]
=
\Theta\!\left(
n^{-1/2}e^{-nD(a\|\eta_H(p))}
\right).
\end{equation}
If $a=1$, then
\begin{equation}\label{eq:count-tail-full-quota}
\Prb_{\ApprovalMatrix\sim\mathrm{IC}(n,m,p)}[\ApprovalMatrix\in E_{H,1,n}]
=
\eta_H(p)^n
=
e^{-nD(1\|\eta_H(p))}.
\end{equation}
\end{lemma}
\begin{proof}
Write $\eta=\eta_H(p)$ and let $X_n\sim\operatorname{Bin}(n,\eta)$.
By \cref{eq:mechanism-probability},
\[
\Prb_{\ApprovalMatrix\sim\mathrm{IC}(n,m,p)}[\ApprovalMatrix\in E_{H,a,n}]
=\Prb[X_n\ge\lceil na\rceil].
\]

If $a<1$, let $b_n=\lceil na\rceil$ be the required
number of qualifying voters, put $a_n=b_n/n$, and write
\[
p_{n,j}=\Prb[X_n=j]=\binom nj\eta^j(1-\eta)^{n-j}.
\]
For sufficiently large $n$, Stirling's formula yields
\[
p_{n,b_n}=\frac{1+O(n^{-1})}{\sqrt{2\pi n a_n(1-a_n)}}
e^{-nD(a_n\|\eta)}=\Theta\!\left(n^{-1/2}e^{-nD(a\|\eta)}\right).
\]
Observe that for $b_n\le j<n$, consecutive probabilities satisfy
\[
\frac{p_{n,j+1}}{p_{n,j}}
=\frac{n-j}{j+1}\frac{\eta}{1-\eta}
\le\frac{1-a}{a}\frac{\eta}{1-\eta}=:\rho<1.
\]
Thus,
\[
p_{n,b_n}\le\Prb[X_n\ge b_n]
\le p_{n,b_n}\sum_{r=0}^{\infty}\rho^r
=\frac{p_{n,b_n}}{1-\rho},
\]
where the upper and lower bounds of $\Prb[X_n\ge b_n]$ differ by a constant independent of $n$, which proves the claimed $\Theta$ bound.

If $a=1$, the event requires all $n$ voters to qualify, and we have $\Prb[X_n=n]=\eta^n=e^{-nD(1\|\eta)}$.
\end{proof}

In either case,
\[
 \lim_{n\to\infty}
 -\frac1n\log
 \Prb_{\ApprovalMatrix\sim\mathrm{IC}(n,m,p)}[\ApprovalMatrix\in E_{H,a,n}]
 =D(a\|\eta_H(p)).
\]
We call this limit the \emph{exponential decay rate} of the
rejection mechanism $(H,a)$ and write
\begin{equation}\label{eq:mechanism-cost}
 I_{H,a}(p)=D(a\|\eta_H(p)),
 \qquad 0<\eta_H(p)<a\le1.
\end{equation}
A larger rate means that the associated rejection probability decays faster on the exponential scale.

\paragraph{Dominant mechanisms.}
For an axiom $\mathcal{R}$ represented by a finite mechanism family $\mathcal H_{\mathcal R}(W)$, let
\begin{equation}\label{eq:minimum-mechanism-cost}
I_{\mathcal R}(p)
=
\min_{\substack{(H,a)\in\mathcal H_{\mathcal R}(W)\\H\ne\varnothing}}
I_{H,a}(p).
\end{equation}

\emph{Dominant mechanisms} are those whose associated rejection probabilities decay most slowly. We select the minimum-rate mechanisms, retaining only the mechanisms requiring all voters if any of them attain that rate.
The following definition formalizes this selection rule.

\begin{definition}[Dominant-mechanism selection rule]
\label{def:dominant-mechanisms}
Under \cref{setup:ic}, fix a size-$k$ committee $W$ and
$\mathcal R\in\mathfrak R\setminus\{\Fp,\Cp\}$.
Let the \emph{minimum-rate mechanism family} be
\begin{equation}\label{eq:minimum-rate-family}
\mathcal M_{\mathcal R}(W,p)
=\left\{(H,a)\in\mathcal H_{\mathcal R}(W):
H\ne\varnothing,\ I_{H,a}(p)=I_{\mathcal R}(p)\right\}.
\end{equation}
Write
$\mathcal M_{\mathcal R}^{\mathrm{full}}(W,p)
=\{(H,a)\in\mathcal M_{\mathcal R}(W,p):a=1\}$.
The \emph{dominant mechanism family} is
\begin{equation}\label{eq:dominant-mechanism-family}
\mathcal D_{\mathcal R}(W,p)
=\begin{cases}
\mathcal M_{\mathcal R}^{\mathrm{full}}(W,p),
&\mathcal M_{\mathcal R}^{\mathrm{full}}(W,p)\ne\varnothing,\\
\mathcal M_{\mathcal R}(W,p),&\text{otherwise}.
\end{cases}
\end{equation}
\end{definition}

The next proposition shows that their associated events
together capture all rejection probability mass asymptotically.

\begin{proposition}[Dominant mechanisms capture rejection mass]
\label{prop:dominant-mechanism-mass}
Under \cref{def:dominant-mechanisms},
\begin{equation}\label{eq:dominant-mechanism-mass}
\lim_{n\to\infty}
\frac{
\Prb_{\ApprovalMatrix\sim\mathrm{IC}(n,m,p)}
\left[\ApprovalMatrix\in\displaystyle\bigcup_{(H,a)\in\mathcal D_{\mathcal R}(W,p)}
E_{H,a,n}\right]
}{
\Prb_{\ApprovalMatrix\sim\mathrm{IC}(n,m,p)}[(\ApprovalMatrix,W)\in F(\mathcal R)]
}
=1.
\end{equation}
\end{proposition}
\begin{proof}
Write
$\mathcal H=\mathcal H_{\mathcal R}(W)$,
$\mathcal D=\mathcal D_{\mathcal R}(W,p)$, and
$I=I_{\mathcal R}(p)$.
Choose one mechanism $(H_*,a_*)\in\mathcal D$.
Set $s=0$ if $\mathcal D$ consists of mechanisms requiring all voters, and $s=1/2$ otherwise.
By \cref{prop:mechanism-rare-regime,lem:count-tail},
\[
\Prb[E_{H_*,a_*,n}]=\Theta(n^{-s}e^{-nI}).
\]
For every mechanism $(H,a)$ not in $\mathcal D$ with $H\ne\varnothing$, there are two possibilities.
If $I_{H,a}(p)>I$, its probability is
$O(e^{-nI_{H,a}(p)})$, and hence
\[
\frac{\Prb[E_{H,a,n}]}{\Prb[E_{H_*,a_*,n}]}
=O\!\left(n^s e^{-n(I_{H,a}(p)-I)}\right)\longrightarrow0.
\]
If $I_{H,a}(p)=I$, it has $a<1$.
In that case $s=0$ and
\[
 \frac{\Prb[E_{H,a,n}]}{\Prb[E_{H_*,a_*,n}]}
 =\Theta(n^{-1/2})\longrightarrow0.
\]
Empty $H$ contributes zero probability.
A union bound gives
\[
\Prb\!\left[\bigcup_{(H,a)\in\mathcal H\setminus\mathcal D}
E_{H,a,n}\right]
=o\!\left(\Prb[E_{H_*,a_*,n}]\right).
\]

Let $G_n=\bigcup_{(H,a)\in\mathcal D}E_{H,a,n}$ be the dominant rejection event and let
$F_n=\{\ApprovalMatrix:(\ApprovalMatrix,W)\in F(\mathcal R)\}$.
Since $\Prb[G_n]\ge\Prb[E_{H_*,a_*,n}]$,
\[
0\le\Prb[F_n]-\Prb[G_n]=o(\Prb[G_n]).
\]
Therefore $\Prb[G_n]/\Prb[F_n]\to1$.
\end{proof}

\subsection{Comparing Axioms through Dominant Rejections}
\label{sec:rejection-overlap}

We now use dominant rejection probabilities to compare
logically comparable axioms.
If $\mathcal R_S\Rightarrow\mathcal R_L$, then
$F(\mathcal R_L)\subseteq F(\mathcal R_S)$.
Consequently,
\begin{equation}\label{eq:comparable-rejection-share}
\Delta_{\mathcal R_S\mid\mathcal R_L}
(\mathcal D_{n,m,k,p})
=
1-\frac{f_{\mathcal R_L}(n,m,k,p)}
        {f_{\mathcal R_S}(n,m,k,p)}.
\end{equation}
The two axioms are RRE if and only if the ratio $\frac{f_{\mathcal R_L}(n,m,k,p)}{f_{\mathcal R_S}(n,m,k,p)}$ tends to one.
We analyze this ratio through the dominant mechanisms of the two axioms.

\begin{definition}[Dominant rejection event and probability]
\label{def:dominant-rejection-probability}
Under \cref{setup:ic}, fix a size-$k$ committee $W$ and
$\mathcal R\in\mathfrak R\setminus\{\Fp,\Cp\}$.
The \emph{dominant rejection event} is
\begin{equation}\label{eq:dominant-rejection-event}
G_{\mathcal R,n}(W,m,k,p)
=\bigcup_{(H,a)\in\mathcal D_{\mathcal R}(W,p)}E_{H,a,n},
\end{equation}
and its \emph{dominant rejection probability} is
\begin{equation}\label{eq:dominant-rejection-probability}
g_{\mathcal R}(n;W,m,k,p)
=\Prb_{\ApprovalMatrix\sim\mathrm{IC}(n,m,p)}[\ApprovalMatrix\in G_{\mathcal R,n}(W,m,k,p)].
\end{equation}
Define the \emph{prefactor exponent} by
\begin{equation}\label{eq:dominant-prefactor-exponent}
\sigma_{\mathcal R}(W,m,k,p)
=\begin{cases}
0,&\text{ there exists }\,(H,a)\in\mathcal D_{\mathcal R}(W,p)\text{ with }a=1,\\
\tfrac12,&\text{otherwise}.
\end{cases}
\end{equation}
When the parameters are clear from context, we write
$G_{\mathcal R,n}$, $g_{\mathcal R}(n)$, and
$\sigma_{\mathcal R}$ for brevity.
\end{definition}

\begin{proposition}[Comparing axioms through dominant rejections]
\label{prop:comparable-dominant-rejections}
Under \cref{setup:ic}, fix a size-$k$ committee $W$ and
$\mathcal R_S,\mathcal R_L\in\mathfrak R\setminus\{\Fp,\Cp\}$
with $\mathcal R_S\Rightarrow\mathcal R_L$.
As $n\to\infty$,
\begin{equation}\label{eq:dominant-share-comparison}
\Delta_{\mathcal R_S\mid\mathcal R_L}(\mathcal D_{n,m,k,p})
=1-\frac{g_{\mathcal R_L}(n)}{g_{\mathcal R_S}(n)}+o(1).
\end{equation}
In particular,
\begin{equation}\label{eq:dominant-ratio-rre}
\mathcal R_S\simeq_{m,k,p}\mathcal R_L
\quad\Longleftrightarrow\quad
\lim_{n\to\infty}\frac{g_{\mathcal R_L}(n)}{g_{\mathcal R_S}(n)}=1.
\end{equation}
\end{proposition}
\begin{proof}
Write $f_j=f_{\mathcal R_j}(n,m,k,p)$ and
$g_j=g_{\mathcal R_j}(n)$ for $j\in\{S,L\}$.
By \cref{prop:dominant-mechanism-mass}, $g_j/f_j\to1$.
Since $\mathcal R_S\Rightarrow\mathcal R_L$ gives
$F(\mathcal R_L)\subseteq F(\mathcal R_S)$, we have $f_L/f_S\le1$.
Consequently,
\[
 \frac{g_L}{g_S}
 =\frac{f_L}{f_S}\frac{g_L/f_L}{g_S/f_S}
 =\frac{f_L}{f_S}+o(1).
\]
Substituting into
$\Delta_{\mathcal R_S\mid\mathcal R_L}=1-f_L/f_S$
proves Equation~\eqref{eq:dominant-share-comparison}.
The reverse additional rejection ratio is zero by event inclusion.
Thus RRE holds exactly when $g_L/g_S\to1$.
\end{proof}

We next apply this comparison to three simple cases.
Between two logically comparable axioms, equal exponential decay rates and prefactor exponents are necessary, but not sufficient, for them to be RRE.
These cases are not exhaustive, and the general criterion remains
\cref{prop:comparable-dominant-rejections}.

\begin{corollary}[Comparing rejection probabilities: three cases]
\label{cor:dominant-rate-comparison}
Under the conditions of \cref{prop:comparable-dominant-rejections},
the following conclusions hold as $n\to\infty$.
\begin{enumerate}
\item If $I_{\mathcal R_L}(p)>I_{\mathcal R_S}(p)$, then
$\Delta_{\mathcal R_S\mid\mathcal R_L}(\mathcal D_{n,m,k,p})\to1$.
Consequently, $\mathcal R_S\not\simeq_{m,k,p}\mathcal R_L$.
\item If $I_{\mathcal R_L}(p)=I_{\mathcal R_S}(p)$ and
$\sigma_{\mathcal R_L}>\sigma_{\mathcal R_S}$, then $\Delta_{\mathcal R_S\mid\mathcal R_L}(\mathcal D_{n,m,k,p})\to1$.
Consequently, $\mathcal R_S\not\simeq_{m,k,p}\mathcal R_L$.
\item If $I_{\mathcal R_L}(p)=I_{\mathcal R_S}(p)$,
$\sigma_{\mathcal R_L}=\sigma_{\mathcal R_S}$, and there
exist constants $b_S,b_L>0$ such that
\[
g_{\mathcal R_j}(n)\sim
b_j n^{-\sigma_{\mathcal R_j}}e^{-nI_{\mathcal R_j}(p)},
\qquad j\in\{S,L\},
\]
then
\[
\lim_{n\to\infty}
\Delta_{\mathcal R_S\mid\mathcal R_L}(\mathcal D_{n,m,k,p})
=1-\frac{b_L}{b_S}.
\]
In this case, $\mathcal R_S\simeq_{m,k,p}\mathcal R_L$
if and only if $b_L=b_S$.
\end{enumerate}
\end{corollary}
\begin{proof}
Write $I_j=I_{\mathcal R_j}(p)$,
$\sigma_j=\sigma_{\mathcal R_j}$, and
$g_j=g_{\mathcal R_j}(n)$ for $j\in\{S,L\}$.
The dominant union has probability at least that of any one
of its events and at most the sum of their probabilities.
By finiteness and \cref{lem:count-tail}, therefore,
\[
 g_j=\Theta(n^{-\sigma_j}e^{-nI_j}).
\]
Hence
\[
 \frac{g_L}{g_S}
 =\Theta\!\left(n^{\sigma_S-\sigma_L}
 e^{-n(I_L-I_S)}\right).
\]
In case~1, the positive rate difference makes this ratio tend
to zero. In case~2, the exponential terms cancel and
$\sigma_S-\sigma_L<0$ again makes the ratio tend to zero.
In case~3, the assumed asymptotic equivalents give
$g_L/g_S\to b_L/b_S$.
Substituting these limits into
\[
 \Delta_{\mathcal R_S\mid\mathcal R_L}
 =1-\frac{g_L}{g_S}+o(1)
\]
from \cref{prop:comparable-dominant-rejections} proves all three
claims, including the stated RRE conclusions.
\end{proof}

\begin{remark}\label{rmk:on-comparing-incomparable-axioms}
    For incomparable axioms, RRE requires both directional
    additional rejection ratios to vanish.
    One approach is to use transitivity: if both axioms are RRE
    with a common axiom that is logically comparable to each,
    they are RRE with each other (see \cref{prop:rre-equivalence}).
    Alternatively, we compare the rejection events directly by identifying
    their shared dominant events and bounding each axiom's additional rejection mass.
\end{remark}

\section{Reduction of Pairwise Comparisons by Equivalence Classes}\label{sec:pairwise-reduction}

In this section, using the analytical framework developed in
\cref{sec:analytical-framework}, we prove the rejection equivalence among axioms. By doing so, we reduce the 45 axiom-pair comparisons to four representative comparisons.

\subsection{Reduction 1: Universal Equivalence Classes and Separation}\label{sec:universal-classes}

Since RRE is an equivalence relation
(\cref{prop:rre-equivalence}), we can group RRE axioms into
equivalence classes and compare these classes instead
of individual axioms.
In general, the classes depend on $(m,k,p)$.
Nevertheless, we identify two groups whose axioms are
\emph{universally} RRE: their internal equivalence holds
for every fixed $m>k\ge2$ and $p\in(0,1)$.
We also show that core+ is \emph{universally separated}
from every other axiom throughout this parameter range.
These results provide the first reduction of the pairwise
classification problem (\cref{question:rre-classification}).

\subsubsection{The Baseline Class}
The first universal equivalence class is the baseline class $\Bblock$, consisting of JR, PJR, PJR+, and FPJR.
\begin{theorem}[Universal RRE within the baseline class]
\label{thm:universal-baseline}
Under \cref{setup:ic}, the axioms in
\[
\Bblock=\{\JR,\PJR,\Pp,\FPJR\}
\]
are pairwise RRE for every fixed $m>k\ge2$ and $p\in(0,1)$.
\end{theorem}
\begin{proof}
By \cref{def:rre,prop:rre-equivalence,cor:rre-chain}, it suffices to prove
\[
 \Delta_{\mathcal R\mid\JR}(\mathcal D_{n,m,k,p})
 \longrightarrow0
 \qquad(\mathcal R\in\{\Pp,\FPJR\}).
\]
Fix a size-$k$ committee $W$, and by \cref{eq:mechanism-family-jr} write
\[
 \eta_{\JR}=p(1-p)^k,\qquad I_{\JR}=D(1/k\|\eta_{\JR})
\]
for the single-voter qualifying probability and exponential
decay rate of a JR mechanism.
Following \cref{cor:dominant-rate-comparison}, we shall show that each axiom's rejection event can be represented by the JR mechanisms and finitely many additional mechanisms whose rates strictly exceed $I_{\JR}$.

\emph{PJR+.}
By \cref{eq:mechanism-family-pjrplus}, a level-$\ell$ PJR+ mechanism specifies an outsider $c$
and a set $B\subseteq W$ of size $\ell-1$.
A voter qualifies by approving $c$ and no winner outside $B$.
Thus its qualifying probability and required voter fraction are
\[
 \eta_{\Pp}^{(\ell)}(p)=p(1-p)^{k-\ell+1},\qquad a_{\Pp}^{(\ell)}=\ell/k.
\]
Level one gives exactly the JR mechanisms.
We now prove that, for every $2\le\ell\le k$,
\begin{equation}\label{eq:universal-baseline:pjrplus-ratio-gap}
    D(a_{\Pp}^{(\ell)} \| \eta_{\Pp}^{(\ell)}) - I_{\JR} \ge \frac{2\log2}{k} > 0.
\end{equation}
Put $u=1-p$, $d=\ell-1$, $b=k-\ell$, and
\[
 P=1-u^d,\qquad Z=u^d(1-\eta_{\Pp}^{(\ell)}).
\]
Since $d\ge1$, we have $P\ge p$.
Also,
\[
 P+Z=1-\eta_{\JR},\qquad d+b=k-1.
\]
At $b=0$, use the conventions $0\log0=0$ and $0^0=1$.
Consequently,
\[
\begin{aligned}
 &k\bigl[D(a_{\Pp}^{(\ell)}\|\eta_{\Pp}^{(\ell)})-I_{\JR}\bigr]\\
 &\quad=\ell\log\ell+b\log b-(k-1)\log(k-1)
       +\log\frac{(P+Z)^{k-1}}{p^dZ^b}\\
 &\quad\ge\ell\log\ell+b\log b-(k-1)\log(k-1)
       +\log\frac{(P+Z)^{d+b}}{P^dZ^b}
 &&\text{($P\ge p$, $d+b=k-1$)}\\
 &\quad\ge\ell\log\ell+b\log b-(k-1)\log(k-1)
       +\log\frac{(d+b)^{d+b}}{d^db^b}
 &&\text{(weighted AM--GM)}\\
 &\quad=\ell\log\ell-(\ell-1)\log(\ell-1)
 &&\text{($d=\ell-1$, $d+b=k-1$)}\\
 &\quad\ge2\log2
 \qquad\text{($x\log x-(x-1)\log(x-1)$ increases for $x>1$).}
\end{aligned}
\]
At $b=0$, the weighted AM--GM step reduces to
$(P+Z)^d\ge P^d$.
This proves Inequality~\eqref{eq:universal-baseline:pjrplus-ratio-gap}.

\emph{FPJR.}
By \cref{eq:mechanism-family-fpjr}, consider an FPJR violation witnessed by $(S,T,\beta)$.
We first show that $\beta=1$ gives no rejection beyond JR.
Indeed, every voter in $S$ approves no winner and at least one candidate in $T$.
Hence
\[
 \sum_{c\in T}|\{i\in S:c\in A_i\}|
 \ge |S|\ge |T|n/k.
\]
Some candidate in $T$ therefore has at least $\lceil n/k\rceil$ supporters in $S$.
It must be an outsider, and those supporters also witness JR rejection.

Now suppose $\beta\ge2$.
Since the group collectively approves fewer than $\beta$ winners, choose $B\subseteq W$ of size $\beta-1$ containing all these approved winners.
Put $T'=T\setminus(W\setminus B)$ and $t=|T'|$.
Every voter in $S$ disapproves the removed candidates, so
\[
 |A_i\cap T'|=|A_i\cap T|\ge\beta,\qquad
 |S|\ge |T|n/k\ge tn/k.
\]
Thus $\beta\le t\le k$, and $(S,T',\beta)$ remains an FPJR violation.

For fixed $T'$ and $B$, a voter qualifies by approving
at least $\beta$ candidates in $T'$ and no winner outside $B$.
Because $T'$ and $W\setminus B$ are disjoint, its qualifying
probability and required voter fraction are
\[
 \eta_{\FPJR}^{(t,\beta)}(p)
 =(1-p)^{k-\beta+1}
   \Prb[\operatorname{Bin}(t,p)\ge\beta],
 \qquad
 a_{\FPJR}^{(t,\beta)}=t/k.
\]
For a fixed voter $i$, let $X=|A_i\cap T'|$ denote the number of
candidates in $T'$ approved by $i$. Under homogeneous IC,
$X\sim\operatorname{Bin}(t,p)$, so $\mathbb{E}[X]=tp$.
By Markov's inequality,
\[
 \Prb[X\ge\beta]\le\frac{\mathbb{E}[X]}{\beta}=\frac{tp}{\beta}.
\]
Substituting this bound gives
\[
 \begin{aligned}
 \eta_{\FPJR}^{(t,\beta)}
 &\le(1-p)^{k-\beta+1}\frac{tp}{\beta}
 &&\text{(Markov's inequality)}\\
 &=\frac t\beta\,\eta_{\Pp}^{(\beta)}
 &&\text{(definition of $\eta_{\Pp}^{(\beta)}$).}
 \end{aligned}
\]

We shall show 
\begin{equation}\label{eq:universal-baseline:fpjr-ratio-gap}
    D(a_{\FPJR}^{(t,\beta)}\|\eta_{\FPJR}^{(t,\beta)}) \ge D(a_{\Pp}^{(\beta)}\|\eta_{\Pp}^{(\beta)}) \ge I_{\JR}+\frac{2\log2}{k}.
\end{equation}
To compare the rates, put
$x=\beta/k$, $\eta=\eta_{\Pp}^{(\beta)}$, and $r=t/\beta$.
By \cref{prop:mechanism-rare-regime},
\[
 0<\eta<x,\qquad r\ge1,\qquad r\eta<rx=t/k\le1.
\]
We use that $D(rx\|r\eta)$ is nondecreasing in $r$ on
$1\le r\le1/x$.
Indeed, when $rx<1$,
\[
 \frac{d}{dr}D(rx\|r\eta)
 =x(\log z-1+1/z)>0,
 \qquad
 z=\frac{x(1-r\eta)}{\eta(1-rx)}>1.
\]
The function $\log z-1+1/z$ is zero at $z=1$ and has
positive derivative $(z-1)/z^2$ for $z>1$.

Consequently,
\[
 \begin{aligned}
 D(a_{\FPJR}^{(t,\beta)}\|\eta_{\FPJR}^{(t,\beta)})
 &\ge D(rx\|r\eta)
 &&\text{(KL decreases in its second argument below $rx$)}\\
 &\ge D(x\|\eta)
 &&\text{(the scaling comparison above)}\\
 &=D(a_{\Pp}^{(\beta)}\|\eta_{\Pp}^{(\beta)})
 &&\text{(definitions of $x$ and $\eta$)}\\
 &\ge I_{\JR}+\frac{2\log2}{k}
 &&\text{(by Inequality~\eqref{eq:universal-baseline:pjrplus-ratio-gap}),}
 \end{aligned}
\]
proving Inequalities~\eqref{eq:universal-baseline:fpjr-ratio-gap}, and thus completing the proof.
\end{proof}

\subsubsection{The Plus Class}
The second universal equivalence class is the plus class
$\Pblock$, consisting of EJR+ and FJR+.

\begin{theorem}[Universal RRE within the plus class]
\label{thm:universal-plus}
Under \cref{setup:ic}, the axioms in
\[
\Pblock=\{\Ep,\Fp\}
\]
are RRE for every fixed $m>k\ge2$ and $p\in(0,1)$.
\end{theorem}
\begin{proof}
Since $\Fp\Rightarrow\Ep$, it suffices to show
\begin{equation}\label{eq:universal-plus-share}
 \Delta_{\Fp\mid\Ep}(\mathcal D_{n,m,k,p})
 \longrightarrow0.
\end{equation}
We shall show that the additional FJR+ rejections are covered by finitely many events whose exponential decay rates strictly exceed the minimum EJR+ rejection rate.

Fix a size-$k$ committee $W$.
For each level $\ell\in[k]$ and candidate $c\in C$, define
\[
 N_\ell(c)=|\{i\in N:c\in A_i,\ u_i(W)<\ell\}|.
\]
Thus $N_\ell(c)$ counts voters who approve $c$ but fewer
than $\ell$ committee members.
Write
\[
 I_\ell=\{i:u_i(W)<\ell\},\qquad
 \Gamma_\ell=\Gamma(I_\ell,(\ell)_{i\in I_\ell};W).
\]
For every feasible solution of \eqref{eq:main-normalized-program} with $I = I_\ell$ and $h_i = \ell$ for each $i \in I_\ell$,
\[
 \begin{aligned}
 \ell\sum_{i\in I_\ell}z_i
 &=\sum_{i\in I_\ell}\sum_{c\in A_i}x_{ic}
 &&\text{(assignment equalities in \eqref{eq:main-normalized-program})}\\
 &\le\sum_{c\in C}y_cN_\ell(c)
 &&\text{($x_{ic}\le y_c$)}\\
 &\le\max_{c\in C}N_\ell(c)
 &&\text{($\sum_c y_c=1$).}
 \end{aligned}
\]
Taking the maximum over feasible solutions gives
\[
 \Gamma_\ell\le\frac1\ell\max_{c\in C}N_\ell(c).
\]
By \cref{prop:normalized-fractional-criteria}, FJR+ rejection
therefore requires some level $\ell$ and candidate $c$ with
\[
 N_\ell(c)\ge\lceil n\ell/k\rceil.
\]
If $c\notin W$, this event already implies EJR+ rejection.
Consequently, an FJR+ rejection not covered by EJR+ requires
\[
 N_\ell(w)\ge\lceil n\ell/k\rceil
 \quad\text{for some }w\in W,\ 2\le\ell\le k.
\]
Level one (i.e., $\ell = 1$) is excluded because $N_1(w)=0$ for every $w\in W$.

Under IC, the counts for an outsider and an elected candidate
have binomial distributions with respective parameters
\[
 \eta_{\Ep}^{(\ell)}
 =p\Prb[\operatorname{Bin}(k,p)\le\ell-1],
 \qquad
 \eta_{\mathrm{in}}^{(\ell)}
 =p\Prb[\operatorname{Bin}(k-1,p)\le\ell-2].
\]
For $2\le\ell\le k$, put $B\sim\operatorname{Bin}(k-1,p)$.
We have
\[
 \begin{aligned}
 \eta_{\Ep}^{(\ell)}-\eta_{\mathrm{in}}^{(\ell)}
 &=p\bigl[(1-p)\Prb(B\le\ell-1)
          +p\Prb(B\le\ell-2)-\Prb(B\le\ell-2)\bigr]\\
 &=p(1-p)\Prb(B=\ell-1)>0.
 \end{aligned}
\]
Moreover, \cref{prop:mechanism-rare-regime} applied to EJR+
gives
\[
 0<\eta_{\mathrm{in}}^{(\ell)}
 <\eta_{\Ep}^{(\ell)}<\ell/k.
\]

Define
\[
 I_{\Ep}
 =\min_{1\le\ell\le k}
 D(\ell/k\|\eta_{\Ep}^{(\ell)}),
 \qquad
 I_{\mathrm{in}}
 =\min_{2\le\ell\le k}
 D(\ell/k\|\eta_{\mathrm{in}}^{(\ell)}).
\]
Choose a level $\ell_*$ attaining the minimum in $I_{\mathrm{in}}$.
Then
\[
 \begin{aligned}
 I_{\mathrm{in}}
 &=D(\ell_*/k\|\eta_{\mathrm{in}}^{(\ell_*)})
 &&\text{(choice of $\ell_*$)}\\
 &>D(\ell_*/k\|\eta_{\Ep}^{(\ell_*)})
 &&\text{(monotonicity)}\\
 &\ge I_{\Ep}
 &&\text{(definition of $I_{\Ep}$).}
 \end{aligned}
\]

The additional FJR+ rejections are covered by the finitely
many elected-candidate events identified above.
By \cref{lem:count-tail} and a union bound,
\[
 \Prb[F(\Fp)\setminus F(\Ep)]
 =O(e^{-nI_{\mathrm{in}}}).
\]
Also by \cref{lem:count-tail},
\[
 f_{\Ep}(n,m,k,p)\ge c\,n^{-1/2}e^{-nI_{\Ep}}
\]
Finally,
\[
 \begin{aligned}
 0\le\Delta_{\Fp\mid\Ep}
 &=\frac{\Prb[F(\Fp)\setminus F(\Ep)]}{f_{\Fp}}\\
 &\le\frac{\Prb[F(\Fp)\setminus F(\Ep)]}{f_{\Ep}}\\
 &=O\!\left(\sqrt n\,
 e^{-n(I_{\mathrm{in}}-I_{\Ep})}\right)
 \longrightarrow0,
 \end{aligned}
\]
completing the proof.
\end{proof}

\subsubsection{The Universally Separate Axiom --- core+}
The axiom core+ is universally separated from each of the other nine axioms.

\begin{theorem}[Universal separation of core+]
\label{thm:universal-coreplus-separation}
Under \cref{setup:ic}, for every fixed $m>k\ge2$, $p\in(0,1)$,
and $\mathcal R\in\mathfrak R\setminus\{\Cp\}$,
\begin{equation}\label{eq:universal-coreplus-share}
\lim_{n\to\infty}
\Delta_{\Cp\mid\mathcal R}(\mathcal D_{n,m,k,p})=1.
\end{equation}
Consequently, $\Cp\not\simeq_{m,k,p}\mathcal R$.
\end{theorem}
\begin{proof}
Since core+ implies every other axiom, it suffices to show
\[
 \frac{f_{\mathcal R}(n,m,k,p)}
      {f_{\Cp}(n,m,k,p)}\longrightarrow0
 \qquad(\mathcal R\ne\Cp).
\]
We construct a sufficient condition for core+ rejection whose
exponential decay rate is strictly smaller than the minimum
rates of both EJR+ and core.
The implication hierarchy (\cref{prop:hierarchy}) and \cref{thm:universal-plus} then cover the remaining axioms.

Fix a size-$k$ committee $W$.
For an approval pattern $\ApprovalPattern \in \{0,1\}^m$, write
$\ApprovalPattern(W)=\sum_{w\in W}x_w$ for the number of approved committee members.
For an outsider $c \in C \setminus W$, define
\[
 X_c(\ApprovalPattern)=\frac{x_c}{1+\ApprovalPattern(W)},\qquad
 H_c=\sum_{i=1}^nX_c(\ApprovalVector_i).
\]
In the normalized core+ program in \eqref{eq:main-normalized-program}, 
take $I=N$ and
$h_i=u_i(W)+1$, and choose
\[
 y_c=1,\qquad
 x_{ic}=\mathbf1_{\{c\in A_i\}},\qquad
 z_i=\frac{\mathbf1_{\{c\in A_i\}}}{u_i(W)+1}
 \quad(i\in N).
\]
Set all other candidate weights and assignments to zero.
These variables are feasible and have objective value $H_c$.
Thus, by \cref{prop:normalized-fractional-criteria},
\[
 H_c\ge n/k\quad\Longrightarrow\quad\text{core+ rejects }W.
\]

Let $\pi:\{0,1\}^m\to[0,1]$ be the IC probability mass function,
\[
 \pi(\ApprovalPattern)=p^{\ApprovalPattern(C)}(1-p)^{m-\ApprovalPattern(C)}.
\]
Its mean score satisfies
\[
 \mathbb E_\pi X_c
 =\frac{1-(1-p)^{k+1}}{k+1}<\frac1k.
\]
Define the least distributional KL cost of reaching the
score threshold by
\[
 K=\min_{\nu:\,\mathbb E_\nu X_c\ge1/k}D(\nu\|\pi),
 \qquad
 D(\nu\|\pi)=\sum_{\ApprovalPattern}\nu(\ApprovalPattern)\log\frac{\nu(\ApprovalPattern)}{\pi(\ApprovalPattern)}.
\]
This value is the same for every outsider by candidate symmetry.
We shall show
\begin{equation}\label{eq:universal-coreplus-separation:coreplus-event-bound}
     \Prb(H_c\ge n/k)=e^{-nK+o(n)},
\end{equation}
which gives
\begin{equation}\label{eq:universal-coreplus-separation:coreplus-rate-bound}
 f_{\Cp}(n,m,k,p)
 \ge e^{-nK+o(n)}.
\end{equation}

Define
\[
 \Lambda(\lambda)=\log\mathbb E_\pi e^{\lambda X_c}.
\]
For each $\lambda\ge0$, the probabilities
\[
 \pi_\lambda(\ApprovalPattern)
 =\pi(\ApprovalPattern)e^{\lambda X_c(\ApprovalPattern)-\Lambda(\lambda)}
\]
sum to one.
Their mean score is $\Lambda'(\lambda)$, and
$\Lambda''(\lambda)$ is their score variance, which is positive
because $X_c$ is nonconstant.
Thus $\Lambda'(\lambda)$ increases continuously from
$\mathbb E_\pi X_c<1/k$ at $\lambda=0$ to the maximum score
$1$ as $\lambda\to\infty$.
There is therefore a unique finite $\lambda_*>0$ such that
\[
 \mathbb E_{\pi_{\lambda_*}}X_c
 =\Lambda'(\lambda_*)=1/k.
\]
For any distribution $\nu$ on approvals,
\[
 D(\nu\|\pi)
 =D(\nu\|\pi_{\lambda_*})
  +\lambda_*\mathbb E_\nu X_c-\Lambda(\lambda_*).
\]
Hence every $\nu$ with $\mathbb E_\nu X_c\ge1/k$ satisfies
\[
 D(\nu\|\pi)\ge\lambda_*/k-\Lambda(\lambda_*).
\]
Equality holds for $\nu=\pi_{\lambda_*}$, so
\[
 K=\lambda_*/k-\Lambda(\lambda_*)
  =D(\pi_{\lambda_*}\|\pi).
\]
Independence across voters and exponential Markov's inequality give
\begin{equation}\label{eq:universal-coreplus-separation:event_UB}
 \Prb(H_c\ge n/k)
 \le e^{-\lambda_*n/k}\mathbb E e^{\lambda_*H_c}
 =e^{-\lambda_*n/k}
   \bigl(\mathbb E_\pi e^{\lambda_*X_c}\bigr)^n
 =e^{-nK}.
\end{equation}

The score is zero when the voter disapproves $c$.
Otherwise, approving exactly $u$ committee members gives
score $1/(u+1)$, where $0\le u\le k$.
Thus the distinct possible scores are
\[
 0=v_0<v_1=\frac1{k+1}<v_2=\frac1k
 <\cdots<v_{k+1}=1.
\]
Every value has positive probability under IC.
Set $d=k+1$.
For $0 \le j \le d$,
let $\alpha_j=\Prb_\pi(X_c=v_j)>0$ and
\[
 \alpha_j^*
 =\alpha_j e^{\lambda_*v_j-\Lambda(\lambda_*)}.
\]
These are the score probabilities under $\pi_{\lambda_*}$, so
\[
 \sum_{j=0}^d\alpha_j^*=1,\qquad
 \sum_{j=0}^dv_j\alpha_j^*=1/k.
\]
Choose integer counts
\[
 N_j=\lceil n\alpha_j^*\rceil\quad(1\le j\le d),
 \qquad
 N_0=n-\sum_{j=1}^dN_j.
\]
Since $\alpha_0^*>0$, these counts are nonnegative for all
sufficiently large $n$.
Moreover,
\[
 \sum_{j=0}^dv_jN_j
 \ge n\sum_{j=0}^dv_j\alpha_j^*
 =n/k.
\]
Thus the event that exactly $N_j$ voters have score $v_j$
is contained in $\{H_c\ge n/k\}$.

Put $r_{n,j}=N_j/n$.
Then $r_{n,j}=\alpha_j^*+O(n^{-1})$ for every $j$.
All $\alpha_j^*$ are positive, so
\[
 \begin{aligned}
 D(r_n\|\alpha)
 &=D(\alpha^*\|\alpha)+O(n^{-1})\\
 &=\sum_j\alpha_j^*
   \bigl(\lambda_*v_j-\Lambda(\lambda_*)\bigr)
   +O(n^{-1})\\
 &=K+O(n^{-1}).
 \end{aligned}
\]
The probability of these counts is multinomial.
By Stirling's formula,
\[
 \log\left(
 \frac{n!}{\prod_{j=0}^dN_j!}
 \prod_{j=0}^d\alpha_j^{N_j}
 \right)
 ~=~ -nD(r_n\|\alpha)+O(\log n)
 ~=~ -nK+O(\log n).
\]
Consequently, for some constant $C>0$ and all sufficiently
large $n$,
\[
 e^{-nK-C\log n}
 \le\Prb(H_c\ge n/k)\le e^{-nK},
\]
proving \eqref{eq:universal-coreplus-separation:coreplus-event-bound} and thus \eqref{eq:universal-coreplus-separation:coreplus-rate-bound}.

Now, consider a mechanism $(H,a)$ with $\eta=\pi(H)<a$.
The distribution
\begin{equation}\label{eq:universal-coreplus-separation:count-law}
 \nu_{H,a}(\ApprovalPattern)=
 \begin{cases}
 a\,\pi(\ApprovalPattern)/\eta,&\ApprovalPattern\in H,\\
 (1-a)\pi(\ApprovalPattern)/(1-\eta),&\ApprovalPattern\notin H.
 \end{cases}
\end{equation}
has $\nu_{H,a}(H)=a$ and
$D(\nu_{H,a}\|\pi)=D(a\|\eta) > 0$.
Suppose some outsider $c$ satisfies $\mathbb E_{\nu_{H,a}}X_c>1/k$.
Since $\mathbb E_\pi X_c<1/k<\mathbb E_{\nu_{H,a}}X_c$, choose
\[
 t=\frac{1/k-\mathbb E_\pi X_c}
         {\mathbb E_{\nu_{H,a}}X_c-\mathbb E_\pi X_c}\in(0,1).
\]
Then the mixture $\nu=(1-t)\pi+t\nu_{H,a}$ satisfies
$\mathbb E_\nu X_c=1/k$.
Convexity of KL therefore gives
\[
 \begin{aligned}
 K
 &\le D(\nu\|\pi)
 &&\text{($\nu$ reaches the score threshold)}\\
 &\le tD(\nu_{H,a}\|\pi)
 &&\text{(convexity)}\\
 &<D(a\|\eta)
 &&\text{($t<1$ and $D(\nu_{H,a}\|\pi) = D(a\|\eta)>0$).}
 \end{aligned}
\]
It remains to show that, for every EJR+ or core mechanism
$(H,a)$ with $H\ne\varnothing$, 
there is an outsider
$c\in C\setminus W$ such that
\begin{equation}\label{eq:universal-coreplus-separation:strict-score}
 \mathbb E_{\nu_{H,a}}\!\left[\frac{x_c}{1+\ApprovalPattern(W)}\right]>\frac1k.
\end{equation}
The preceding argument then gives
$K<D(a\|\eta_H(p))$, and completes the proof.

\emph{EJR+.}
By \eqref{eq:mechanism-family-ejrplus}, a mechanism specifies
an outsider $c$ and a level $\ell$, with
\[
 H=\{\ApprovalPattern:x_c=1,\ \ApprovalPattern(W)<\ell\},\qquad a=\ell/k.
\]
For every $\ApprovalPattern\in H$, we have $x_c=1$ and
$\ApprovalPattern(W)\le\ell-1$. Therefore
\[
 X_c(\ApprovalPattern)=\frac1{1+\ApprovalPattern(W)}\ge\frac1\ell.
\]
Since $\nu_{H,a}(H)=a=\ell/k$ and scores are nonnegative,
\[
 \mathbb E_{\nu_{H,a}}X_c
 \ge\sum_{\ApprovalPattern\in H}\nu_{H,a}(\ApprovalPattern)X_c(\ApprovalPattern)
 \ge\frac{\nu_{H,a}(H)}{\ell}
 =\frac1k.
\]
We show that one of these inequalities is strict, so $\mathbb E_{\nu_{H,a}}X_c > \frac1k$.
If $\ell\ge2$, consider the pattern $\ApprovalPattern^*$ approving only $c$.
It belongs to $H$ and has score $X_c(\ApprovalPattern^*)=1>1/\ell$.
Moreover,
\[
 \nu_{H,a}(\ApprovalPattern^*)=\frac{a}{\eta_H(p)}\pi(\ApprovalPattern^*)>0.
\]
Thus
\[
 \sum_{\ApprovalPattern\in H}\nu_{H,a}(\ApprovalPattern)X_c(\ApprovalPattern)>
 \frac{\nu_{H,a}(H)}{\ell}=\frac1k.
\]
If $\ell=1$, every pattern in $H$ has score one, so
the contribution from $H$ is exactly $\nu_{H,a}(H)=1/k$.
Choose a committee member $w$ and consider the pattern $\ApprovalPattern^*$
approving exactly $c$ and $w$.
It lies outside $H$ and has score $X_c(\ApprovalPattern^*)=1/2$.
Since $a=1/k<1$,
\[
 \nu_{H,a}(\ApprovalPattern^*)=\frac{1-a}{1-\eta_H(p)}\pi(\ApprovalPattern^*)>0.
\]
It therefore contributes positively in addition to the
contribution from $H$, giving
\[
 \mathbb E_{\nu_{H,a}}X_c
 \ge\frac1k+\frac12\nu_{H,a}(\ApprovalPattern^*)>\frac1k.
\]
This proves
\eqref{eq:universal-coreplus-separation:strict-score}
for every EJR+ mechanism.

\emph{core.}
By \eqref{eq:mechanism-family-core}, a mechanism specifies
an alternative $T$ with $1\le t=|T|\le k$, and
\[
 H=\{\ApprovalPattern:\ApprovalPattern(T)>\ApprovalPattern(W)\},\qquad a=t/k.
\]
If $T\subseteq W$, then $H$ is empty, so there is nothing
to prove.
Otherwise, put
\[
 r=|T\setminus W|\ge1,\qquad j=|T\cap W|,\qquad t=r+j.
\]
For an approval pattern $\ApprovalPattern$, write
\[
 G=\ApprovalPattern(T\setminus W),\qquad
 L=\ApprovalPattern(W\setminus T),\qquad
 Z=\ApprovalPattern(T\cap W).
\]
Then $\ApprovalPattern(T)=G+Z$, $\ApprovalPattern(W)=L+Z$, and $H=\{G>L\}$.

For the following sum, also define the score of a winner by
\[
 X_w(\ApprovalPattern):=\frac{x_w}{1+\ApprovalPattern(W)}\qquad(w\in W).
\]
First consider the sum of the scores of all candidates in $T$:
\[
 Q_T(\ApprovalPattern):=\sum_{c\in T}X_c(\ApprovalPattern)
 =\frac{G+Z}{1+L+Z}.
\]
On $H$, the integer inequality $G>L$ gives $G\ge L+1$,
so $Q_T(\ApprovalPattern)\ge1$.
Consequently,
\[
 \mathbb E_{\nu_{H,a}}Q_T
 \ge\sum_{\ApprovalPattern\in H}\nu_{H,a}(\ApprovalPattern)Q_T(\ApprovalPattern)
 \ge\nu_{H,a}(H)=\frac tk.
\]
We shall turn this total-score bound into a strict bound
for an outsider.

The distributions $\pi$ and $\nu_{H,a}$ are unchanged by
permuting candidates within $T\setminus W$, so
\[
 h_o:=\mathbb E_{\nu_{H,a}}X_c
 =\sum_{\ApprovalPattern\in\{0,1\}^m}\nu_{H,a}(\ApprovalPattern)\frac{x_c}{1+\ApprovalPattern(W)}
 \qquad(c\in T\setminus W)
\]
has the same value for every $c$.
Likewise, if $j=|T\cap W|>0$, define
\[
 h_s:=\mathbb E_{\nu_{H,a}}X_w
 =\sum_{\ApprovalPattern\in\{0,1\}^m}\nu_{H,a}(\ApprovalPattern)\frac{x_w}{1+\ApprovalPattern(W)}
 \qquad(w\in T\cap W),
\]
which has the same value for every $w$.
We show that $h_o>h_s$.

Fix an outsider $c\in T\setminus W$ and a shared committee
member $w\in T\cap W$.
Hold all other approval indicators fixed, and compare the
two patterns
\[
 \ApprovalPattern^{10}:\ (x_c,x_w)=(1,0),\qquad
 \ApprovalPattern^{01}:\ (x_c,x_w)=(0,1).
\]
The two patterns have the same positive probability under IC.
Write
\[
 \rho:=\pi(\ApprovalPattern^{10})=\pi(\ApprovalPattern^{01})>0.
\]
Let $b$ be the number of approved candidates in
$W\setminus\{w\}$, which is the same in both patterns.
On $\ApprovalPattern^{10}$, the voter approves $c$ but not $w$, so
$\ApprovalPattern^{10}(W)=b$ and
\[
 X_c(\ApprovalPattern^{10})-X_w(\ApprovalPattern^{10})=\frac1{1+b}.
\]
On $\ApprovalPattern^{01}$, the voter approves $w$ but not $c$, so
$\ApprovalPattern^{01}(W)=b+1$ and
\[
 X_c(\ApprovalPattern^{01})-X_w(\ApprovalPattern^{01})=-\frac1{2+b}.
\]

Write $\eta=\pi(H)$.
The distribution $\nu_{H,a}$ multiplies each IC pattern probability by
\[
 \lambda(\ApprovalPattern):=\frac{\nu_{H,a}(\ApprovalPattern)}{\pi(\ApprovalPattern)}
 =
 \begin{cases}
 a/\eta,&\ApprovalPattern\in H,\\
 (1-a)/(1-\eta),&\ApprovalPattern\notin H.
 \end{cases}
\]
Switching from $\ApprovalPattern^{01}$ to $\ApprovalPattern^{10}$ increases $G$ by one
and leaves $L$ unchanged.
Because $H=\{G>L\}$, if $\ApprovalPattern^{01}$ belongs to $H$, then
$\ApprovalPattern^{10}$ also belongs to $H$.
Thus
\[
 \lambda(\ApprovalPattern^{10})\ge\lambda(\ApprovalPattern^{01})\ge0.
\]
Their combined contribution to $\mathbb E_{\nu_{H,a}}(X_c-X_w)$ is
therefore
\[
 \rho\left(
 \frac{\lambda(\ApprovalPattern^{10})}{b + 1}
 -\frac{\lambda(\ApprovalPattern^{01})}{b + 2}
 \right)
 \ge
 \rho\lambda(\ApprovalPattern^{01})
 \left(\frac{1}{b+1}-\frac1{b+2}\right)
 \ge0.
\]
Moreover, at least one such pair of approval patterns contributes
strictly positively: the pattern approving only $c$ and the pattern approving only $w$.
The first belongs to $H$, while the second does not,
so $\lambda(\ApprovalPattern^{10})>\lambda(\ApprovalPattern^{01})$ for this pair.
Summing over all choices of the other approval indicators yields
\[
 h_o-h_s=\mathbb E_{\nu_{H,a}}(X_c-X_w)>0.
\]

If $j>0$, we can now conclude:
\[
 \begin{aligned}
 t h_o
 &>rh_o+jh_s
 &&\text{($h_o>h_s$ and $j>0$)}\\
 &=\mathbb E_{\nu_{H,a}}Q_T
 &&\text{(sum of the candidate scores in $T$)}\\
 &\ge t/k.
 \end{aligned}
\]
Thus $h_o>1/k$, proving
\eqref{eq:universal-coreplus-separation:strict-score}.

It remains to consider $j=0$, so $T\cap W=\varnothing$.
All $t$ candidates in $T$ are outsiders and have the same
expected score $h_o$. Therefore
\[
 \mathbb E_{\nu_{H,a}}Q_T=t h_o.
\]
We show that this expectation strictly exceeds $t/k$.

If $t<k$, then $a=t/k<1$, so $\nu_{H,a}$ assigns positive
probability to every approval pattern.
Consider the pattern $\ApprovalPattern^*$ approving exactly one candidate
in $T$ and one committee member.
It gives equal utility to $T$ and $W$, so $\ApprovalPattern^*\notin H$,
but its total score is
\[
 Q_T(\ApprovalPattern^*)=\frac{\ApprovalPattern^*(T)}{1+\ApprovalPattern^*(W)}=\frac12.
\]
The patterns in $H$ already contribute at least
$\nu_{H,a}(H)=t/k$ to the expectation.
The additional positive contribution from $\ApprovalPattern^*$ gives
\[
 \mathbb E_{\nu_{H,a}}Q_T
 \ge\frac tk+\frac12\nu_{H,a}(\ApprovalPattern^*)>\frac tk.
\]

If $t=k$, then $T$ contains at least two candidates.
Consider the pattern $\ApprovalPattern^*$ approving exactly two candidates
in $T$ and no others.
It belongs to $H$ and has total score
\[
 Q_T(\ApprovalPattern^*)=\frac{2}{1+0}=2.
\]
Every pattern in $H$ has score at least one, and $\ApprovalPattern^*$ has
positive probability and score two. Hence
\[
 \mathbb E_{\nu_{H,a}}Q_T
 \ge\nu_{H,a}(H)+\nu_{H,a}(\ApprovalPattern^*)>1=\frac tk.
\]
This proves
\eqref{eq:universal-coreplus-separation:strict-score}, completing the proof.
\end{proof}

These results allow us to set core+ aside and group the
remaining nine axioms into five provisional RRE blocks:
$\Bblock$, $\Pblock$, $\Eblock=\{\EJR\}$,
$\Fblock=\{\FJR\}$, and $\Cblock=\{\Core\}$,
as shown in \cref{fig:hierarchy-blocks}.
Each block is internally RRE, while different blocks may
merge depending on $(m,k,p)$.
Thus, there are at most six RRE classes among all ten axioms,
and at most $\binom52=10$ block pairs remain to classify.

\renewcommand{\draftnote}[1]{\par\noindent\textit{Drafting note: #1}\par}
\subsection{Reduction 2: Equivalent Merger Conditions}\label{sec:merger-reduction}

\Cref{sec:universal-classes} reduces the remaining analysis
from nine individual axioms to five internally RRE blocks.
We now study when different blocks are RRE with each other.
When this happens, they belong to the same RRE equivalence class.
In such a case, we say that the blocks \emph{merge}.
Because each block is internally RRE, the choice of a
representative within a block does not affect this question.
We write $\mathcal X\simeq_{m,k,p}\mathcal Y$ for two blocks when
$\mathcal R\simeq_{m,k,p}\mathcal S$ for every
$\mathcal R\in\mathcal X$ and $\mathcal S\in\mathcal Y$.
We omit the parameter subscript when $(m,k,p)$ are clear
from context.

\paragraph{Mergers through the baseline.}
By transitivity, two blocks are RRE if both are RRE with $\Bblock$.
Our next result shows that, for several block pairs, the converse
also holds: they are RRE only if both are RRE with $\Bblock$.

\begin{theorem}[Equivalent merger conditions]
\label{thm:equivalent-merger-conditions}
Under \cref{setup:ic}, for every fixed $m>k\ge2$ and
$p\in(0,1)$,
\begin{align}
\Cblock\simeq\Eblock
&\quad\Longleftrightarrow\quad
\Cblock\simeq\Fblock
\quad\Longleftrightarrow\quad
\Cblock\simeq\Bblock,
\label{eq:core-merger-conditions}\\
\Pblock\simeq\Eblock
&\quad\Longleftrightarrow\quad
\Pblock\simeq\Fblock
\quad\Longleftrightarrow\quad
\Pblock\simeq\Bblock,
\label{eq:plus-merger-conditions}\\
\Pblock\simeq\Cblock
&\quad\Longleftrightarrow\quad
\bigl(\Pblock\simeq\Bblock
\ \text{and}\ \Cblock\simeq\Bblock\bigr).
\label{eq:core-plus-merger-conditions}
\end{align}
\end{theorem}
\begin{proof}
We prove the three equivalences separately,
in \cref{lem:core-merger-conditions,lem:plus-merger-conditions,lem:core-plus-merger-conditions},
respectively.
\end{proof}

We first establish a common criterion for proving all three
merger statements.

\begin{lemma}[Merger criterion when only JR mechanisms are shared]
\label{lem:shared-jr-merger}
Under \cref{setup:ic}, fix a size-$k$ committee $W$.
Let $\mathcal R_1,\mathcal R_2 \in\mathfrak R\setminus\{\Fp,\Cp\}$ be two axioms implying JR.
Each axiom has a finite family $\mathcal A_j$ of
rejection mechanisms $(H,a)$ as in \cref{def:rejection-mechanism}: for every $n$,
\[
 \{\ApprovalMatrix:(\ApprovalMatrix,W)\in F(\mathcal R_j)\}
 =\bigcup_{(H,a)\in\mathcal A_j}E_{H,a,n},
 \qquad j\in\{1,2\},
\]
Assume
\[
 \mathcal A_1\cap\mathcal A_2=\mathcal H_{\JR}(W),
\]
with $\mathcal H_{\JR}(W)$ defined in
\eqref{eq:mechanism-family-jr}.
Then
\[
 \mathcal R_1\simeq_{m,k,p}\mathcal R_2
 \quad\Longleftrightarrow\quad
 \bigl(\mathcal R_1\simeq_{m,k,p}\JR
 \ \text{and}\ \mathcal R_2\simeq_{m,k,p}\JR\bigr).
\]
\end{lemma}
\begin{proof}
By transitivity, $\mathcal R_1\simeq_{m,k,p}\mathcal R_2
 \Longleftarrow
 \bigl(\mathcal R_1\simeq_{m,k,p}\JR
 \ \text{and}\ \mathcal R_2\simeq_{m,k,p}\JR\bigr)$ is trivial.
It suffices to show $\mathcal R_1\simeq_{m,k,p}\mathcal R_2
 \Longrightarrow
 \bigl(\mathcal R_1\simeq_{m,k,p}\JR
 \ \text{and}\ \mathcal R_2\simeq_{m,k,p}\JR\bigr)$.

Fix a size-$k$ committee $W$.
Remove mechanisms with empty qualifying sets.
Every remaining mechanism satisfies $0<\eta_H(p)<a\le1$ by \cref{prop:mechanism-rare-regime}.

Let $\pi:\{0,1\}^m\to[0,1]$ be the IC probability mass function,
\[
 \pi(\ApprovalPattern)=p^{\ApprovalPattern(C)}(1-p)^{m-\ApprovalPattern(C)}.
\]
For a mechanism $(H,a)$, write
\[
 \eta=\pi(H):=\sum_{\ApprovalPattern\in H}\pi(\ApprovalPattern)=\eta_H(p)
\]
for its single-voter qualifying probability.
Consider the distribution $\nu_{H,a}$ introduced in the proof of
\cref{thm:universal-coreplus-separation}, defined in
\eqref{eq:universal-coreplus-separation:count-law}:
\[
 \nu_{H,a}(\ApprovalPattern)=
 \begin{cases}
 a\pi(\ApprovalPattern)/\eta,&\ApprovalPattern\in H,\\
 (1-a)\pi(\ApprovalPattern)/(1-\eta),&\ApprovalPattern\notin H,
 \end{cases}
 \qquad \eta=\pi(H).
\]
We show that this minimizing distribution uniquely determines the mechanism.
If $a<1$, then
\[
 H=\{\ApprovalPattern:\nu_{H,a}(\ApprovalPattern)/\pi(\ApprovalPattern)>1\},
 \qquad a=\nu_{H,a}(H).
\]
If $a=1$, then $H$ is the support of $\nu_{H,a}$.
In other words, one can recover both $H$ and $a$ from the minimizing distribution $\nu_{H,a}$.
Thus distinct pairs $(H,a)$ have distinct minimizing distributions $\nu_{H,a}$.

For an approval profile $\ApprovalMatrix$ with rows $\ApprovalVector_1,\ldots,\ApprovalVector_n$, write
\[
 P_n(\ApprovalMatrix)=\prod_{i=1}^n\pi(\ApprovalVector_i),\qquad
 Q_{H,a,n}(\ApprovalMatrix)=\prod_{i=1}^n\nu_{H,a}(\ApprovalVector_i).
\]
These are its probabilities under independent draws from
$\pi$ and $\nu_{H,a}$, respectively.
Let $N_H(\ApprovalMatrix)=|\{i:\ApprovalVector_i\in H\}|$.
If $a<1$, direct calculation gives
\[
 \begin{aligned}
 \log\frac{Q_{H,a,n}(\ApprovalMatrix)}{P_n(\ApprovalMatrix)}
 &=N_H(\ApprovalMatrix)\log\frac a\eta
   +(n-N_H(\ApprovalMatrix))\log\frac{1-a}{1-\eta}\\
 &=nD(a\|\eta)
   +(N_H(\ApprovalMatrix)-na)\log\frac{a(1-\eta)}{\eta(1-a)}.
 \end{aligned}
\]
On $E_{H,a,n}$, we have $N_H(\ApprovalMatrix)\ge\lceil na\rceil\ge na$.
Also, $\log\frac{a(1-\eta)}{\eta(1-a)} > 0$ because $\eta<a$.
Therefore
\begin{equation}\label{eq:shared-jr-merger:QP-bound}
 Q_{H,a,n}(\ApprovalMatrix)\ge e^{nI_{H,a}(p)}P_n(\ApprovalMatrix)
 \qquad(\ApprovalMatrix\in E_{H,a,n}).
\end{equation}
If $a=1$, every pattern in such a profile belongs to $H$,
so the same comparison holds with equality:
\[
 Q_{H,1,n}(\ApprovalMatrix)=\eta^{-n}P_n(\ApprovalMatrix)
 =e^{nI_{H,1}(p)}P_n(\ApprovalMatrix).
\]

Consider $(H,a)\ne(H',a')$ with
\[
 I_{H,a}(p)=I_{H',a'}(p)=I.
\]
Write
\[
 \nu_1=\nu_{H,a},\qquad \nu_2=\nu_{H',a'},
 \qquad Q_{j,n}(\ApprovalMatrix)=\prod_{i=1}^n\nu_j(\ApprovalVector_i).
\]
On the intersection of their rejection events, \cref{eq:shared-jr-merger:QP-bound} gives
\[
 P_n(\ApprovalMatrix)\le e^{-nI}\sqrt{Q_{1,n}(\ApprovalMatrix)Q_{2,n}(\ApprovalMatrix)}.
\]
Summing over profiles and using the product forms,
\[
 \begin{aligned}
 \Prb(E_{H,a,n}\cap E_{H',a',n})
 &\le e^{-nI}\sum_{\ApprovalMatrix}\sqrt{Q_{1,n}(\ApprovalMatrix)Q_{2,n}(\ApprovalMatrix)}\\
 &=e^{-nI}
   \left(\sum_{\ApprovalPattern\in\{0,1\}^m}
         \sqrt{\nu_1(\ApprovalPattern)\nu_2(\ApprovalPattern)}\right)^n.
 \end{aligned}
\]
By Cauchy--Schwarz,
\[
 \kappa:=\sum_{\ApprovalPattern}\sqrt{\nu_1(\ApprovalPattern)\nu_2(\ApprovalPattern)}
 \le\sqrt{\sum_{\ApprovalPattern}\nu_1(\ApprovalPattern)}\sqrt{\sum_{\ApprovalPattern}\nu_2(\ApprovalPattern)}=1.
\]
Equality (i.e., $\kappa = 1$) would force $\nu_1 = \nu_2$.
Since distinct mechanisms give distinct distributions, $\kappa<1$.
Hence
\[
 \Prb(E_{H,a,n}\cap E_{H',a',n})\le e^{-nI}\kappa^n.
\]
By \cref{lem:count-tail}, for some $c>0$ and all sufficiently
large $n$,
\[
 \min\{\Prb(E_{H,a,n}),\Prb(E_{H',a',n})\}
 \ge c\,n^{-1/2}e^{-nI}.
\]
Consequently, for either
$E_n\in\{E_{H,a,n},E_{H',a',n}\}$,
\begin{equation}\label{eq:shared-jr-merger:event-ratio}    
 \frac{\Prb(E_{H,a,n}\cap E_{H',a',n})}{\Prb(E_n)}
 \le
 \frac{e^{-nI}\kappa^n}{c\,n^{-1/2}e^{-nI}}
 =c^{-1}\sqrt n\,\kappa^n
 \longrightarrow0.
\end{equation}

Suppose $\mathcal R_1\simeq_{m,k,p}\mathcal R_2$.
Write $F_j$ for their rejection events and $f_j=\Prb(F_j)$.
By \cref{def:rre}, $f_1/f_2\to1$.
Let $G_{j,n}$, $I_j$, and $\sigma_j$ denote the dominant
rejection event, minimum rate, and prefactor exponent for
$\mathcal A_j$.
As in the proof of \cref{cor:dominant-rate-comparison},
\[
 \frac{f_1}{f_2}
 =\Theta\!\left(
 n^{\sigma_2-\sigma_1}e^{-n(I_1-I_2)}
 \right),
\]
and
\[
 I_1=I_2=:I,\qquad \sigma_1=\sigma_2=:\sigma.
\]
Putting $\omega_n=n^{-\sigma}e^{-nI}$, we obtain
$f_1,f_2=\Theta(\omega_n)$.

Write $F_{\JR}$ for JR rejection.
By assumption,
\[
 \mathcal A_1\cap\mathcal A_2=\mathcal H_{\JR}(W).
\]
Thus every mechanism belonging to both families is a JR mechanism.

Consider an approval profile
$\ApprovalMatrix\in(G_{1,n}\cap G_{2,n})\setminus F_{\JR}$.
Thus $\ApprovalMatrix$ satisfies a dominant rejection mechanism from
$\mathcal A_1$ and one from $\mathcal A_2$, but does not
cause JR rejection.
Both mechanisms must have rate $I$.
They must be distinct; otherwise it must be a JR mechanism by the assumption.
By \cref{eq:shared-jr-merger:event-ratio} and the fact that there are only finitely many such pairs
\[
 \Prb\bigl((G_{1,n}\cap G_{2,n})\setminus F_{\JR}\bigr)
 =o(f_1).
\]
By \cref{prop:dominant-mechanism-mass} and $f_2\sim f_1$,
\[
 \Prb(F_j\setminus G_{j,n})=o(f_1)
 \qquad(j=1,2).
\]
A profile in $(F_1\cap F_2)\setminus F_{\JR}$ either lies
outside one of the dominant unions or belongs to their
intersection outside $F_{\JR}$.
Each possibility has probability $o(f_1)$, so
\[
 \Prb\bigl((F_1\cap F_2)\setminus F_{\JR}\bigr)=o(f_1).
\]

Finally, since both axioms imply JR,
$F_{\JR}\subseteq F_1\cap F_2$.
We can thus partition the additional rejections over JR as
\[
 F_1\setminus F_{\JR}
 =(F_1\setminus F_2)
 \,\dot\cup\,
 \bigl((F_1\cap F_2)\setminus F_{\JR}\bigr).
\]
Therefore
\[
 \Delta_{\mathcal R_1\mid\JR}
 =\frac{\Prb(F_1\setminus F_{\JR})}{f_1}
 \longrightarrow0,
\]
proving $\mathcal R_1\simeq_{m,k,p}\JR$.
Interchanging the two axioms and using $f_2\sim f_1$ gives
$\mathcal R_2\simeq_{m,k,p}\JR$, completing the proof.
\end{proof}

For the next three lemmas, we use JR and EJR+ to represent
$\Bblock$ and $\Pblock$, respectively, by
\cref{thm:universal-baseline,thm:universal-plus}.
By \cref{lem:shared-jr-merger}, it suffices to construct exact
finite mechanism representations whose common mechanisms
are exactly $\mathcal H_{\JR}(W)$ for the pairs
\[
 (\Core,\EJR),\quad(\Core,\FJR),\quad
 (\Ep,\EJR),\quad(\Ep,\FJR),\quad(\Core,\Ep).
\]

\begin{lemma}[Core mergers]
\label{lem:core-merger-conditions}
Under \cref{setup:ic}, for every fixed $m>k\ge2$ and $p\in(0,1)$,
\[
 \Cblock\simeq\Eblock
 \quad\Longleftrightarrow\quad
 \Cblock\simeq\Fblock
 \quad\Longleftrightarrow\quad
 \Cblock\simeq\Bblock.
\]
\end{lemma}
\begin{proof}
We construct mechanism representations for core, EJR,
and FJR, so EJR and FJR's intersections with the core family
contain exactly the JR mechanisms, which completes the proof by \cref{lem:shared-jr-merger}.

Start from the families in
\cref{eq:mechanism-family-core,eq:mechanism-family-ejr,eq:mechanism-family-fjr}.
For $T\subseteq C$, define
\[
 C_T=\{\ApprovalPattern:\ApprovalPattern(T)>\ApprovalPattern(W)\},\qquad
 B_{T,\beta}=\{\ApprovalPattern:\ApprovalPattern(W)<\beta\le \ApprovalPattern(T)\}.
\]
Then it is easy to see that
\begin{align}
 \mathcal A_{\Core}
 &=\mathcal H_{\JR}(W)\cup
 \left\{\left(C_T,\frac{|T|}{k}\right):
 T\subseteq C,\ 1\le|T|\le k,\ C_T\ne\varnothing\right\},
 \label{eq:reduced-core-mechanisms}\\
 \mathcal A_{\EJR}
 &=\mathcal H_{\JR}(W)\cup
 \left\{\left(B_{T,|T|},\frac{|T|}{k}\right):
 T\subseteq C,\ 2\le|T|\le k,\ B_{T,|T|}\ne\varnothing\right\},
 \label{eq:reduced-ejr-mechanisms}\\
 \mathcal A_{\FJR}
 &=\mathcal H_{\JR}(W)\cup
 \left\{\left(B_{T,\beta},\frac{|T|}{k}\right):
 T\subseteq C,\ 2\le\beta\le|T|\le k,\ B_{T,\beta}\ne\varnothing\right\}.
 \label{eq:reduced-fjr-mechanisms} 
\end{align}

For every nonempty $C_T$, choose $c\in T\setminus W$
and let $\ApprovalPattern^c \in \{0,1\}^m$ approve only $c$, i.e.,
\begin{equation}\label{eq:core-merger-conditions:x_c}
 x^c_d=
 \begin{cases}
 1,&d=c,\\
 0,&d\ne c.
 \end{cases}
\end{equation}
Then
\[
 \ApprovalPattern^c\in C_T,\qquad \ApprovalPattern^c\notin B_{T',\beta}
 \quad\text{for every }T'\subseteq C,\ \beta\ge2.
\]
Hence
\[
 C_T\ne B_{T',\beta}
 \qquad
 (C_T\ne\varnothing,\ 2\le\beta\le|T'|\le k).
\]
Since all three families contain $\mathcal H_{\JR}(W)$,
\[
 \mathcal A_{\Core}\cap\mathcal A_{\EJR}
 =\mathcal A_{\Core}\cap\mathcal A_{\FJR}
 =\mathcal H_{\JR}(W).
\]

By \cref{lem:shared-jr-merger}, either a core/EJR or a
core/FJR merger forces core to be RRE with JR.
Conversely, if core is RRE with JR, the chain
\[
 \Core\Rightarrow\FJR\Rightarrow\EJR\Rightarrow\JR
\]
and \cref{cor:rre-chain} put EJR and FJR in the same RRE class.
Together with \cref{thm:universal-baseline}, this completes the proof.
\end{proof}

\begin{lemma}[Plus mergers]
\label{lem:plus-merger-conditions}
Under \cref{setup:ic}, for every fixed $m>k\ge2$ and $p\in(0,1)$,
\[
 \Pblock\simeq\Eblock
 \quad\Longleftrightarrow\quad
 \Pblock\simeq\Fblock
 \quad\Longleftrightarrow\quad
 \Pblock\simeq\Bblock.
\]
\end{lemma}
\begin{proof}
We construct EJR+ mechanism representation and compare it with
$\mathcal A_{\EJR}$ and $\mathcal A_{\FJR}$ in
\eqref{eq:reduced-ejr-mechanisms} and
\eqref{eq:reduced-fjr-mechanisms}.
For $c\in C\setminus W$ and $\ell\in[k]$, define
\[
 H^+_{c,\ell}=\{\ApprovalPattern:x_c=1,\ \ApprovalPattern(W)<\ell\}.
\]
By \eqref{eq:mechanism-family-ejrplus}, the exact family is
\begin{equation}\label{eq:reduced-ejrplus-mechanisms}
 \mathcal A_{\Ep}
 =\mathcal H_{\JR}(W)\cup
 \left\{\left(H^+_{c,\ell},\frac\ell k\right):
 c\in C\setminus W,\ 2\le\ell\le k\right\}.
\end{equation}

For every outsider $c \in C \setminus W$, let $\ApprovalPattern^c \in \{0,1\}^m$ as in \eqref{eq:core-merger-conditions:x_c}.
Then
\[
 \ApprovalPattern^c\in H^+_{c,\ell}\quad(1\le\ell\le k),
 \qquad
 \ApprovalPattern^c\notin B_{T,\beta}\quad(2\le\beta\le|T|\le k).
\]
Hence
\[
 H^+_{c,\ell}\ne B_{T,\beta}
 \qquad(c\in C\setminus W,\ 1\le\ell\le k,\ 2\le\beta\le|T|\le k).
\]
Since all three families include $\mathcal H_{\JR}(W)$,
\[
 \mathcal A_{\Ep}\cap\mathcal A_{\EJR}
 =\mathcal A_{\Ep}\cap\mathcal A_{\FJR}
 =\mathcal H_{\JR}(W).
\]
By \cref{lem:shared-jr-merger}, either an EJR+/EJR or an
EJR+/FJR merger forces EJR+ to be RRE with JR.

Conversely, suppose EJR+ is RRE with JR.
By \cref{thm:universal-plus,prop:rre-equivalence}, FJR+ is
RRE with JR as well.
Applying \cref{cor:rre-chain} to
\[
 \Ep\Rightarrow\EJR\Rightarrow\JR,
 \qquad
 \Fp\Rightarrow\FJR\Rightarrow\JR
\]
puts EJR and FJR in the same RRE class as EJR+ and JR.
Together with \cref{thm:universal-baseline,thm:universal-plus},
this completes the proof.
\end{proof}

\begin{lemma}[Core--plus merger]
\label{lem:core-plus-merger-conditions}
Under \cref{setup:ic}, for every fixed $m>k\ge2$ and $p\in(0,1)$,
\[
 \Pblock\simeq\Cblock
 \quad\Longleftrightarrow\quad
 (\Pblock\simeq\Bblock\ \text{and}\ \Cblock\simeq\Bblock).
\]
\end{lemma}
\begin{proof}
Use $\mathcal A_{\Core}$ and $\mathcal A_{\Ep}$ from
\eqref{eq:reduced-core-mechanisms} and
\eqref{eq:reduced-ejrplus-mechanisms}.
We show that their intersection is $\mathcal H_{\JR}(W)$.

Consider a mechanism belonging to both families.
It can be written as
\begin{equation}\label{eq:core-plus-merger-conditions:same-mechanism}
 \left(C_T,\frac{|T|}{k}\right)
 =\left(H^+_{c,\ell},\frac{\ell}{k}\right),   
\end{equation}
where $T\subseteq C$, $1\le|T|\le k$,
$c\in C\setminus W$, and $\ell\in[k]$.
Here
\[
 C_T=\{\ApprovalPattern:\ApprovalPattern(T)>\ApprovalPattern(W)\}\ne\varnothing,\qquad
 H^+_{c,\ell}=\{\ApprovalPattern:x_c=1,\ \ApprovalPattern(W)<\ell\}.
\]

For any $g\in T\setminus W$, define the pattern $\ApprovalPattern^g$ approving only $g$ as in \cref{eq:core-merger-conditions:x_c}.
Since $\ApprovalPattern^g(T)=1$ and $\ApprovalPattern^g(W)=0$, we have $\ApprovalPattern^g\in C_T$.
On the other hand,
\[
 \ApprovalPattern^g\in H^+_{c,\ell}
 \quad\Longleftrightarrow\quad g=c.
\]
Therefore, \eqref{eq:core-plus-merger-conditions:same-mechanism} gives $T\setminus W\subseteq\{c\}$.
Moreover, $T\setminus W$ is nonempty: otherwise $T\subseteq W$,
so $\ApprovalPattern(T)\le \ApprovalPattern(W)$ for every pattern, contradicting
$C_T\ne\varnothing$.
Thus
\[
 T\setminus W=\{c\}.
\]

Suppose $w\in T\cap W$.
Choose $U\subseteq W\setminus\{w\}$ with $|U|=\ell-1$,
and let $\ApprovalPattern,\mathbf{y}\in\{0,1\}^m$ approve exactly $U\cup\{c\}$
and $U\cup\{c,w\}$, respectively.
Then
\[
 \ApprovalPattern\in H^+_{c,\ell},\qquad \mathbf{y}\notin H^+_{c,\ell}.
\]
However, since $w\in T\cap W$,
\[
 \mathbf{y}(T)-\mathbf{y}(W)=\ApprovalPattern(T)-\ApprovalPattern(W),
\]
so $\ApprovalPattern\in C_T$ if and only if $\mathbf{y}\in C_T$.
This contradicts $C_T=H^+_{c,\ell}$.
Therefore $T\cap W=\varnothing$, and hence
\[
 T=\{c\},\qquad \ell=|T|=1.
\]
The common pair is exactly the JR mechanism at $c$.
Hence
\[
 \mathcal A_{\Core}\cap\mathcal A_{\Ep}
 =\mathcal H_{\JR}(W).
\]
By \cref{lem:shared-jr-merger}, core and EJR+ are RRE exactly
when both are RRE with JR.
The universal equivalences in
\cref{thm:universal-baseline,thm:universal-plus}
transfer this statement to the three blocks.
\end{proof}

\paragraph{FJR and the baseline.}
One further reduction follows directly from the logical
chain $\FJR\Rightarrow\EJR\Rightarrow\JR$.

\begin{proposition}[FJR joins the baseline through EJR]
\label{prop:fjr-baseline-merger}
Under \cref{setup:ic}, for every fixed $m>k\ge2$ and
$p\in(0,1)$,
\begin{equation}\label{eq:fjr-baseline-merger}
\Fblock\simeq\Bblock
\quad\Longleftrightarrow\quad
\bigl(\Fblock\simeq\Eblock
\ \text{and}\ \Eblock\simeq\Bblock\bigr).
\end{equation}
\end{proposition}
\begin{proof}
By \cref{thm:universal-baseline}, represent $\Bblock$ by JR.
If FJR is RRE with JR, then \cref{cor:rre-chain} applied to
\[
 \FJR\Rightarrow\EJR\Rightarrow\JR
\]
shows that all three axioms are pairwise RRE.
This proves the forward implication.
Conversely, if FJR is RRE with EJR and EJR is RRE with JR,
then FJR is RRE with JR by \cref{prop:rre-equivalence}.
\end{proof}

\paragraph{Four representative comparisons.}
Together, \cref{thm:equivalent-merger-conditions,prop:fjr-baseline-merger}
reduce the ten block comparisons to four:
\begin{equation}\label{eq:four-representative-comparisons}
\underbrace{\Pblock/\Bblock}_{(1)},\qquad
\underbrace{\Cblock/\Bblock}_{(2)},\qquad
\underbrace{\Eblock/\Bblock}_{(3)},\qquad
\underbrace{\Fblock/\Eblock}_{(4)}.
\end{equation}
As summarized in \cref{tab:pair-reduction}, every other
block pair is RRE exactly when RRE holds for either one
representative comparison or two specified comparisons
simultaneously.
Combined with the universal results in
\cref{sec:universal-classes}, these four comparisons
therefore determine RRE for all 45 axiom pairs.

\section{Complete Characterization of the Representative Comparisons}\label{sec:density-transitions}

\Cref{sec:pairwise-reduction} reduces the classification of
all 45 axiom pairs to four representative comparisons:
$\Pblock/\Bblock$, $\Cblock/\Bblock$, $\Eblock/\Bblock$,
and $\Fblock/\Eblock$.
In this section, we completely characterize when each
pair is RRE.
We write $M=m-k$ for the number of outsiders (see \cref{sec:prelim-voting}).

For each comparison, we first identify the combinations of $k$ and $M$ giving RRE at every approval density $p$, if any.
For the remaining combinations of $k$ and $M$, we characterize the exact range of densities $p$ when RRE holds.
Together with the reductions in \cref{sec:pairwise-reduction},
these results provide an affirmative answer to
\cref{question:rre-classification}: for every fixed
$m>k\ge2$, $p\in(0,1)$, and any two axioms
$\mathcal R_S,\mathcal R_L\in\mathfrak R$, we can determine
whether $\mathcal R_S\simeq_{m,k,p}\mathcal R_L$.

The following theorem summarizes the four characterizations
and the ordering of their transition thresholds.
\Cref{fig:density-mergers} provides a visual overview of how
the blocks separate and reunite as approval density $p$ increases.
The subsequent subsections give the threshold equations and proofs for each comparison.

\begin{theorem}[Complete characterization of the four representative comparisons]
\label{thm:representative-classification}
Under \cref{setup:ic}, fix $m>k\ge2$ and put $M=m-k$.
For every fixed $p\in(0,1)$, the following hold.
\begin{enumerate}
\item \textbf{Plus versus baseline.}
If $k=2$, then $\Pblock\simeq_{m,k,p}\Bblock$ at every density $p\in(0,1)$.
If $k\ge3$, there is a unique threshold
$p_*^{\Ep}(k)\in(0,1)$, independent of $M$, such that
\begin{equation}\label{eq:summary-pb}
\Pblock\simeq_{m,k,p}\Bblock
\quad\Longleftrightarrow\quad
0<p<p_*^{\Ep}(k).
\end{equation}

\item \textbf{Core versus baseline.}
If $k=2$ or $M=1$, then $\Cblock\simeq_{m,k,p}\Bblock$
at every density $p\in(0,1)$.
Otherwise, there is a unique threshold
$p_*^{\Core}(k,M)\in(0,1)$ such that
\begin{equation}\label{eq:summary-cb}
\Cblock\simeq_{m,k,p}\Bblock
\quad\Longleftrightarrow\quad
0<p<p_*^{\Core}(k,M).
\end{equation}

\item \textbf{EJR versus baseline.}
If $k=2$ or $M=1$, then $\Eblock\simeq_{m,k,p}\Bblock$
at every density $p\in(0,1)$.
Otherwise, there is a unique threshold
$p_*^{\EJR}(k,M)\in(0,1)$ such that
\begin{equation}\label{eq:summary-eb}
\Eblock\simeq_{m,k,p}\Bblock
\quad\Longleftrightarrow\quad
0<p<p_*^{\EJR}(k,M).
\end{equation}

\item \textbf{FJR versus EJR.}
Define $K(M)$ by
\[
\begin{array}{c|rrrrrrr}
M & 1,2 & 3 & 4 & 5 & 6 & 7 & \ge8\\\hline
K(M) & \infty & 80 & 20 & 13 & 11 & 9 & 8.
\end{array}
\]
If $k<K(M)$, then $\Fblock\simeq_{m,k,p}\Eblock$
at every density $p\in(0,1)$.
If $k\ge K(M)$, there are boundaries
$0<p_-^{\mathrm{FE}}(k,M)<p_+^{\mathrm{FE}}(k,M)<1$ such that
\begin{equation}\label{eq:summary-fe}
\Fblock\simeq_{m,k,p}\Eblock
\quad\Longleftrightarrow\quad
p<p_-^{\mathrm{FE}}(k,M)\ \text{or}\ p>p_+^{\mathrm{FE}}(k,M).
\end{equation}
\end{enumerate}
Moreover, whenever $k\ge3$ and $M\ge2$,
\begin{equation}\label{eq:summary-threshold-order}
p_*^{\Ep}(k)
<p_*^{\Core}(k,M)
<p_*^{\EJR}(k,M).
\end{equation}
In dimensions permitting FJR/EJR separation, i.e., when $k\ge K(M)$,
we have:
\begin{equation}\label{eq:summary-window-order}
p_*^{\Ep}(k)
<p_*^{\Core}(k,M)
<p_-^{\mathrm{FE}}(k,M)
<p_*^{\EJR}(k,M)
<p_+^{\mathrm{FE}}(k,M).
\end{equation}
\end{theorem}

\subsection{Plus versus Baseline: \texorpdfstring{$\Pblock/\Bblock$}{P/B}}\label{sec:plus-baseline}
Here we compare $\Pblock=\{\Ep,\Fp\}$ with
$\Bblock=\{\JR,\PJR,\Pp,\FPJR\}$.
By \cref{thm:universal-baseline,thm:universal-plus}, it
suffices to compare EJR+ with JR.

\paragraph{Roadmap.}
We first settle $k=2$, where the two blocks are RRE at every
density, in \cref{lem:plus-baseline-size-two}.
For every $m>k\ge3$, \cref{prop:plus-initial-agreement,lem:plus-separation-at-equality}
show that the first level-two/JR crossing $p_{2,-}^{\Ep}(k)$ is the
first departure density: RRE holds below it and fails at it.
We then combine the results in
\cref{lem:plus-level-two-crossing,lem:plus-intermediate-rate-cover,lem:plus-large-mean-rate-cover,lem:plus-high-density-rate-cover,lem:plus-small-intermediate-rate-cover}
to cover every density above this crossing for all $m>k\ge3$.
They prove that separation persists, as collected in
\cref{prop:plus-no-reunion}.
Finally, \cref{thm:plus-baseline-transition} summarizes the complete
behavior, and \cref{prop:plus-baseline-threshold-scale} gives the
threshold equation, bounds, and first-order scale.

\paragraph{Universal equivalence at size two.}
When $k=2$, EJR+ has only one additional level which requires all voters to qualify.
We show that its exponential decay rate strictly exceeds
the JR rate at every density $p\in(0,1)$.

\begin{lemma}[Universal plus/baseline RRE at size two]
\label{lem:plus-baseline-size-two}
Under \cref{setup:ic}, if $k=2$, then $\Pblock\simeq_{m,2,p}\Bblock$
for every $m>2$ and $p\in(0,1)$.
\end{lemma}
\begin{proof}
By \cref{eq:mechanism-family-ejrplus}, when $k=2$, EJR+
has only levels one and two.
Level one gives exactly the JR mechanisms in
\eqref{eq:mechanism-family-jr}.
For a fixed outsider, their qualifying probabilities and
required voter fractions are
\[
 \eta_{\JR}=p(1-p)^2,\qquad a_{\JR}=\frac12,
\]
and
\[
 \eta_{\Ep}^{(2)}
 =p\Prb[\operatorname{Bin}(2,p)<2]
 =p(1-p^2),\qquad a_{\Ep}^{(2)}=1.
\]
The required voter fractions are $1/2$ and $1$, respectively.
By \eqref{eq:mechanism-cost}, with $D(1\|\eta)=-\log\eta$,
\[
 I_{\JR}=D(1/2\|\eta_{\JR}),\qquad
 I_{\Ep}^{(2)}=-\log\eta_{\Ep}^{(2)}.
\]
This gives
\[
 \begin{aligned}
 2\bigl(I_{\Ep}^{(2)}-I_{\JR}\bigr)
 &=\log\frac{4\eta_{\JR}(1-\eta_{\JR})}
               {(\eta_{\Ep}^{(2)})^2}\\
 &=\log\frac{4(1-p(1-p)^2)}{p(1+p)^2},
 \end{aligned}
\]
which is positive because 
\[
 4(1-p(1-p)^2)-p(1+p)^2
 =(1-p)(4-p+5p^2)>0
 \qquad(0<p<1).
\]
Therefore $I_{\Ep}^{(2)}>I_{\JR}$.
Hence the dominant EJR+ rejection event is exactly JR rejection.
By \cref{prop:dominant-mechanism-mass,thm:universal-baseline,thm:universal-plus}, this completes the proof.
\end{proof}

\paragraph{Level two is the first competitor to JR.}
We can now assume $k \ge 3$.
By \cref{eq:mechanism-family-ejrplus,eq:mechanism-cost},
the level-$\ell$ qualifying probability and exponential decay
rate are
\[
 \eta_{\Ep}^{(\ell)}(p)
 =p\Prb[\operatorname{Bin}(k,p)<\ell],
 \qquad
 I_\ell(p)=D\!\left(\frac{\ell}{k}\middle\|
                         \eta_{\Ep}^{(\ell)}(p)\right).
\]
In particular, $I_1=I_{\JR}$.
We aim to show that level two is the first higher level
whose rate reaches the JR rate.

\begin{lemma}[Low-density ordering of the level rates]
\label{lem:plus-low-density-ordering}
Fix an integer $k\ge6$.
For every density satisfying
\[
 0<p\le\frac{7}{3(k+1)},
\]
we have
\[
 I_2(p)\ge I_{\JR}(p)
 \quad\Longrightarrow\quad
 I_\ell(p)>I_{\JR}(p)
 \qquad(3\le\ell\le k).
\]
\end{lemma}
\begin{proof}
Write
\[
 h=(k+1)p,\qquad b_\ell=k\eta_{\Ep}^{(\ell)}(p).
\]
By \cref{prop:mechanism-rare-regime}, $0<b_\ell<\ell$.
We shall prove that the level rates are strictly convex:
\begin{equation}\label{eq:plus-level-rate-convexity}
 I_{j+1}-2I_j+I_{j-1}>0
 \qquad(2\le j\le k-1).
\end{equation}
Consequently, for every $3\le\ell\le k$,
\begin{equation}\label{eq:plus-higher-level-comparison}
 I_\ell(p)-I_1(p)
 >(\ell-1)\bigl(I_2(p)-I_1(p)\bigr),
\end{equation}
which implies the stated conclusion.

Define the scaled divergence
\[
 F(u,b)=kD(u/k\|b/k)
 =u\log\frac ub+(k-u)\log\frac{k-u}{k-b}.
\]
Thus $F(\ell,b_\ell)=kI_\ell$.
For $0<b<u<k$, this function decreases in $b$ and is
jointly strictly convex.
Indeed,
\[
 F_b=\frac{k(b-u)}{b(k-b)}<0,\qquad
 F_{uu}=\frac{k}{u(k-u)}>0,
\]
and
\[
 \det\nabla^2F
 =\frac{k^2(u-b)^2}
 {u(k-u)b^2(k-b)^2}>0.
\]

Let $U\sim\operatorname{Bin}(k,p)$.
Since
$b_\ell=kp\,\Prb(U<\ell)$,
\[
 b_{j+1}-2b_j+b_{j-1}
 =kp\{\Prb(U=j)-\Prb(U=j-1)\}.
\]
The adjacent-mass ratio
\[
 \frac{\Prb(U=j)}{\Prb(U=j-1)}
 =\frac{(k-j+1)p}{j(1-p)}
\]
is at most one exactly when $h\le j$.
Hence, whenever $h\le j$,
\[
 b_j\ge\bar b_j:=\frac{b_{j-1}+b_{j+1}}2.
\]
Monotonicity and strict convexity of $F$ give
\[
 \begin{aligned}
 kI_j
 &=F(j,b_j)\\
 &\le F(j,\bar b_j)\\
 &<\frac{F(j-1,b_{j-1})+F(j+1,b_{j+1})}{2}\\
 &=\frac{kI_{j-1}+kI_{j+1}}2.
 \end{aligned}
\]
For $j=k-1$, the same strict inequality holds by continuity at
$u=k$ and strict convexity along the open segment joining the
two endpoints.
Since $h\le7/3$, this proves \eqref{eq:plus-level-rate-convexity}
for every $j\ge3$, and also for $j=2$ when $h\le2$.
For the remaining case, $j=2$ with $2<h\le7/3$, a direct
calculus estimate gives $I_3-2I_2+I_1>0$, as detailed in
\cref{lem:plus-exceptional-second-difference}.
This completes the proof.
\end{proof}
For $k=3,4,5$, we will prove the needed comparison directly:
every higher-level rate $I_\ell$, $3\le\ell\le k$, remains
strictly above $I_1$ before and at the first density where
$I_2=I_1$.

\paragraph{The level-two crossing.}
We now determine when level two reaches the JR rate, i.e., we study the equation $I_2(p)=I_1(p)$, where
\[
 \begin{aligned}
 I_1(p)=I_{\JR}(p)
 &=D\!\left(\frac1k\middle\|p(1-p)^k\right),\\
 I_2(p)
 &=D\!\left(\frac2k\middle\|
 p\bigl[(1-p)^k+kp(1-p)^{k-1}\bigr]\right).
 \end{aligned}
\]
We will show that it has exactly two solutions in $(0,1)$
and identify the smaller one $p_*^{\Ep}$ as the first equality between
the level-two and JR rates.
We then verify that every higher-level rate remains strictly
above them up to $p_*^{\Ep}$.

\begin{lemma}[The two level-two crossings]
\label{lem:plus-level-two-crossing}
For every integer $k\ge3$, the equation
$I_2(p)=I_1(p)$ has exactly two solutions
$p_{2,-}^{\Ep}(k)<p_{2,+}^{\Ep}(k)$ in $(0,1)$,
and
\[
 I_2(p)-I_1(p)
 \begin{cases}
 >0,&0<p<p_{2,-}^{\Ep}\ \text{or}\ p_{2,+}^{\Ep}<p<1,\\
 <0,&p_{2,-}^{\Ep}<p<p_{2,+}^{\Ep}.
 \end{cases}
\]
Moreover,
\[
 p_{2,-}^{\Ep}<\frac3{k+1}<p_{2,+}^{\Ep},
\]
and, for $k\ge6$,
\[
 p_{2,-}^{\Ep}<\frac7{3(k+1)}.
\]
\end{lemma}
\begin{proof}
A direct calculus argument shows that $I_2(p)-I_1(p)$ strictly
decreases to a unique minimum and then strictly increases on $(0,1)$,
with nonzero derivative away from the minimum, as detailed in \cref{lem:plus-level-two-single-minimum}.
At the endpoints,
\[
 I_2(p)-I_1(p)\longrightarrow+\infty
 \qquad(p\downarrow0\text{ or }p\uparrow1).
\]
Indeed, as $p\downarrow0$ the difference is
$k^{-1}\log(1/p)+O(1)$, while as $p\uparrow1$ it is
$(k-2)k^{-1}\log(1/(1-p))+O(1)$.
By direct calculation detailed in \cref{lem:plus-level-two-negative-point},
\[
 I_2\!\left(\frac3{k+1}\right)
 <I_1\!\left(\frac3{k+1}\right).
\]
Continuity and the single-minimum shape therefore give exactly
two zeros, one on each side of $3/(k+1)$.

For $k\ge6$, direct calculation detailed in \cref{lem:plus-level-two-convexity-point} gives
\[
 I_2\!\left(\frac7{3(k+1)}\right)
 <I_1\!\left(\frac7{3(k+1)}\right),
\]
proving $p_{2,-}^{\Ep}<7/[3(k+1)]$.
\end{proof}

For $k\ge6$, combining \cref{lem:plus-level-two-crossing,lem:plus-low-density-ordering} gives
\[
 \begin{aligned}
 I_\ell(p)&>I_1(p)
 &&(2\le\ell\le k,\ 0<p<p_{2,-}^{\Ep}),\\
 I_\ell(p_{2,-}^{\Ep})&>I_1(p_{2,-}^{\Ep})=I_2(p_{2,-}^{\Ep})
 &&(3\le\ell\le k).
 \end{aligned}
\]
Thus JR alone supplies the dominant EJR+ rejection events
below $p_{2,-}^{\Ep}$, proving RRE there by
\cref{prop:dominant-mechanism-mass}.
At $p_{2,-}^{\Ep}$, exactly levels one and two attain the minimum rate.

\paragraph{Direct rate comparisons for sizes three to five.}
We next establish the same rate comparisons for $k=3,4,5$.
We show that every higher-level rate remains strictly above JR before and at the first level-two equality at $p_{2,-}^{\Ep}$.

\begin{lemma}[Higher levels remain above JR in the three small sizes]
\label{lem:plus-small-size-ordering}
For every $k\in\{3,4,5\}$, the smaller root $p_{2,-}^{\Ep}$ from
\cref{lem:plus-level-two-crossing} satisfies $p_{2,-}^{\Ep}<2/k$.
Moreover,
\[
 I_\ell(p)>I_1(p)
 \qquad(3\le\ell\le k,\ 0<p\le2/k).
\]
Consequently,
\[
 \begin{aligned}
 I_\ell(p)&>I_1(p)
 &&(2\le\ell\le k,\ 0<p<p_{2,-}^{\Ep}),\\
 I_\ell(p_{2,-}^{\Ep})&>I_1(p_{2,-}^{\Ep})=I_2(p_{2,-}^{\Ep})
 &&(3\le\ell\le k).
 \end{aligned}
\]
\end{lemma}
\begin{proof}
By \cref{lem:plus-small-size-monotonicity}, each higher-level gap
$I_\ell-I_1$ strictly decreases on $(0,2/k]$.
The exact endpoint comparisons in
\cref{lem:plus-small-size-endpoint-signs} give
\[
 I_2(2/k)<I_1(2/k)<I_\ell(2/k)
 \qquad(3\le\ell\le k).
\]
Together with \cref{lem:plus-level-two-crossing}, this completes the proof.
\end{proof}

\paragraph{Agreement below the first crossing.}
We now collect the low-density comparisons for all committee sizes.

\begin{proposition}[Agreement below the first crossing]
\label{prop:plus-initial-agreement}
For every integer $k\ge3$,
\[
 I_\ell(p)>I_1(p)
 \qquad(2\le\ell\le k,\ 0<p<p_{2,-}^{\Ep}(k)).
\]
Consequently, for every fixed $m>k$ and such a density $p$,
EJR+ and JR are RRE.
At the first crossing, exactly levels one and two attain the
minimum rate:
\[
 I_1(p_{2,-}^{\Ep})=I_2(p_{2,-}^{\Ep})<I_\ell(p_{2,-}^{\Ep})
 \qquad(3\le\ell\le k).
\]
\end{proposition}
\begin{proof}
\Cref{lem:plus-low-density-ordering,lem:plus-level-two-crossing}
give the stated rate comparisons for $k\ge6$, and
\cref{lem:plus-small-size-ordering} supplies $k=3,4,5$.
Below $p_{2,-}^{\Ep}$, only JR mechanisms attain the minimum rate,
so \cref{prop:dominant-mechanism-mass} gives RRE.
\end{proof}

\paragraph{Rejection probabilities at the first rate equality.}
At $p=p_{2,-}^{\Ep}$, the JR and level-two mechanisms have the same
exponential decay rate.
We now show that level two contributes a positive proportion
of EJR+ rejections beyond JR.
Consequently, EJR+ and JR are not RRE at this density.

\begin{lemma}[Separation at the first rate equality]
\label{lem:plus-separation-at-equality}
Under \cref{setup:ic}, fix $m>k\ge3$ and
$p=p_{2,-}^{\Ep}(k)$ from \cref{lem:plus-level-two-crossing}.
Then
\[
 0<\liminf_{n\to\infty}
 \Delta_{\Ep\mid\JR}(\mathcal D_{n,m,k,p})
 \le\limsup_{n\to\infty}
 \Delta_{\Ep\mid\JR}(\mathcal D_{n,m,k,p})<1.
\]
In particular, EJR+ and JR are not RRE at $p_{2,-}^{\Ep}$.
\end{lemma}
\begin{proof}
Fix a size-$k$ committee $W$, and put
$I=I_1(p)=I_2(p)$ and $M=m-k$.
For an outsider $c\in C\setminus W$ and $\ell\in\{1,2\}$,
the qualifying set and required voter fraction are
\[
 H_{c,\ell}=\{\ApprovalPattern\in\{0,1\}^m:x_c=1,\ \ApprovalPattern(W)<\ell\},
 \qquad \ell/k.
\]
The resulting mechanism event has probability
\[
 \mathsf P_{\ell,n}
 =\Prb\!\left[
 \operatorname{Bin}(n,\eta_{\Ep}^{(\ell)}(p))
 \ge\left\lceil\frac{n\ell}{k}\right\rceil\right].
\]
Both required voter fractions are below one, so
\cref{lem:count-tail} gives
$\mathsf P_{1,n},\mathsf P_{2,n}
=\Theta(n^{-1/2}e^{-nI})$.

For each outsider $c\in C\setminus W$, the two mechanisms are
\[
 \left(H_{c,1},\frac1k\right),
 \qquad
 \left(H_{c,2},\frac2k\right),
\]
where
\[
 \begin{aligned}
 H_{c,1}&=\{\ApprovalPattern\in\{0,1\}^m:x_c=1,\ \ApprovalPattern(W)=0\},\\
 H_{c,2}&=\{\ApprovalPattern\in\{0,1\}^m:x_c=1,\ \ApprovalPattern(W)\le1\}.
 \end{aligned}
\]
It is easy to see that these give $2M$ distinct mechanisms.

Let $E_1,\ldots,E_{2M}$ denote their rejection events, and put
$\omega_n=n^{-1/2}e^{-nI}$.
Each event has probability $\Theta(\omega_n)$.
Because the mechanisms are distinct and have the same rate $I$,
the intersection bound \eqref{eq:shared-jr-merger:event-ratio},
proved in the proof of \cref{lem:shared-jr-merger}, gives
\[
 \Prb(E_r\cap E_s)=o(\omega_n)\qquad(r\ne s).
\]
Thus overlaps contribute negligibly when we add the individual
event probabilities.
Indeed, the union bound and the first Bonferroni inequality give
\[
 \sum_r\Prb(E_r)-\sum_{r<s}\Prb(E_r\cap E_s)
 \le\Prb\!\left(\bigcup_rE_r\right)
 \le\sum_r\Prb(E_r).
\]
Since $M$ is fixed, the total intersection correction is
$o(\omega_n)$, whereas the sum of individual probabilities is
$\Theta(\omega_n)$.
Consequently,
\begin{equation}\label{eq:plus-separation-at-equality:union-sim-sum}
 \Prb\!\left(\bigcup_rE_r\right)
 \sim\sum_r\Prb(E_r).
\end{equation}
The same argument applies to any nonempty subfamily of these events.

Apply it first to the $M$ level-one events.
Their union is exactly JR rejection, and each has probability
$\mathsf P_{1,n}$, so
\[
 \Prb(F_{\JR}\mid W)\sim M\mathsf P_{1,n}.
\]
Next apply it to all $2M$ level-one and level-two events.
There are $M$ events of probability $\mathsf P_{1,n}$ and
$M$ of probability $\mathsf P_{2,n}$, so their union has probability
asymptotic to $M(\mathsf P_{1,n}+\mathsf P_{2,n})$.
Every level $\ell\ge3$ has rate strictly larger than $I$ by
\cref{lem:plus-low-density-ordering,lem:plus-level-two-crossing,lem:plus-small-size-ordering}.
By \cref{prop:dominant-mechanism-mass}, adding those events
does not change this asymptotic equivalent.
Thus it also gives the EJR+ rejection probability.

Then we have
\begin{equation}\label{eq:plus-first-equality-masses}
 f_{\JR}\sim M\mathsf P_{1,n},\qquad
 f_{\Ep}\sim M(\mathsf P_{1,n}+\mathsf P_{2,n}).
\end{equation}
Since EJR+ implies JR,
\[
 \Delta_{\Ep\mid\JR}
 =1-\frac{f_{\JR}}{f_{\Ep}}
 =\frac{\mathsf P_{2,n}}
 {\mathsf P_{1,n}+\mathsf P_{2,n}}+o(1).
\]
Both tail probabilities are $\Theta(n^{-1/2}e^{-nI})$.
Thus there are constants $L_1,L_2,U_1,U_2>0$ such that,
for all sufficiently large $n$,
\[
 L_\ell n^{-1/2}e^{-nI}
 \le\mathsf P_{\ell,n}
 \le U_\ell n^{-1/2}e^{-nI}
 \qquad(\ell=1,2).
\]
Dividing these bounds gives
\[
 0<\frac{L_2}{U_1}
 \le\frac{\mathsf P_{2,n}}{\mathsf P_{1,n}}
 \le\frac{U_2}{L_1}<\infty.
\]
This proves that $\Delta_{\Ep\mid\JR}$ stays bounded away from both zero and one.
\end{proof}

\begin{remark}[The transition boundary]
\label{rmk:plus-baseline-boundary}
At this first equality, the additional rejection ratio does not
converge: it has different limits along different residue classes
of $n$ modulo $k$, as detailed in \cref{prop:plus-first-equality-boundary-law}.
\end{remark}

We have proved RRE below $p_{2,-}^{\Ep}$ and its failure at
$p_{2,-}^{\Ep}$.
We shall show that RRE never returns at a higher density.
For this, we will prove
\[
 \min_{2\le\ell\le k}I_\ell(p)<I_1(p)
 \qquad(p_{2,-}^{\Ep}<p<1).
\]

\paragraph{Fixed levels cover the intermediate densities.}
By \cref{lem:plus-level-two-crossing}, for every $k \ge 3$, level two already gives
\[
 I_2(p)<I_1(p)
 \qquad\left(p_{2,-}^{\Ep}<p\le\frac3{k+1}\right).
\]
The following results extend this coverage for $k \ge 10$.

\begin{lemma}[A sequence of intermediate rate comparisons]
\label{lem:plus-intermediate-rate-cover}
For each row below, every committee size $k$ in the indicated range
satisfies $I_\ell(p)<I_1(p)$ throughout the displayed interval
of $\mu=kp$.
\[
 \begin{array}{c|c|c}
 \text{Scaled density }\mu&\text{Level }\ell&\text{Committee sizes }k\\\hline
 {[27/10,3]}&3&k\ge10\\
 {[3,7/2]}&4&k\ge10\\
 {[7/2,9/2]}&5&k\ge10\\
 {[9/2,6]}&7&k\ge10\\
 {[6,9]}&10&k\ge11
 \end{array}
\]
For example, the first row states that, for every fixed $k\ge10$,
\[
 I_3(p)<I_1(p)
 \qquad\left(\frac{27}{10k}\le p\le\frac3k\right).
\]
\end{lemma}
\begin{proof}
The comparisons follow from binomial probability bounds and direct calculus estimates.
\Cref{lem:plus-level-three-bridge} proves the first row, and \cref{lem:plus-four-intermediate-intervals} proves the remaining four.
\end{proof}

\paragraph{Continuing beyond nine expected approved winners.}
The results above reach up to $\mu=kp=9$ (i.e., nine expected approvals among the winners).
Below we continue for $\mu\ge9$.

\begin{lemma}[Continuing beyond nine expected approved winners]
\label{lem:plus-large-mean-rate-cover}
For every $k\ge3$ and $0<p<3/5$ with $\mu=kp\ge9$,
the level
\[
 \ell=\left\lceil\mu+\sqrt\mu\right\rceil
\]
satisfies $2\le\ell<k$ and $I_\ell(p)<I_1(p)$.
\end{lemma}
\begin{proof}
For one voter, let $X_W\sim\operatorname{Bin}(k,p)$ count
approved winners. Its mean is $\mu$ and its variance is
$\mu(1-p)$. Choose $\ell=\lceil\mu+\sqrt\mu\rceil$ so that
the level lies above the mean by at least $\sqrt\mu$.
Since $\mu\ge9$,
\[
 2\le\ell\le\mu+\sqrt\mu+1\le\frac{13}{9}\mu,
 \qquad \frac\ell k\le\frac{13}{9}p<\frac{13}{15}<1.
\]
Thus $\ell$ is an admissible level below $k$, i.e., $2 \le \ell < k$.
Cantelli's inequality gives
\[
 \Prb[X_W\ge\ell]
 \le\frac{\mu(1-p)}{\mu(1-p)+(\ell-\mu)^2}
 \le\frac12.
\]
Consequently, its qualifying probability satisfies
$\eta_\ell=p\Prb[X_W<\ell]\ge p/2$.
By \cref{prop:mechanism-rare-regime} and the monotonicity of
binary KL divergence,
\[
 I_\ell(p)=D(\ell/k\|\eta_\ell)
 \le D(\ell/k\|p/2)
 \le D(13p/9\|p/2).
\]
On the other hand, \cref{lem:plus-jr-elementary-lower-bound} gives
\[
 I_1(p)>-\log(1-p)-\frac{\log(kp)+1}{k}.
\]
Since $\mu=kp\ge9$ and $(\log\mu+1)/\mu$ decreases with $\mu$,
\[
 \frac{\log(kp)+1}{k}
 =p\,\frac{\log\mu+1}{\mu}
 \le p\,\frac{\log9+1}{9}.
\]
Hence
\[
 I_1(p)>-\log(1-p)-\frac{\log9+1}{9}p.
\]
The scalar calculus estimate in
\cref{lem:plus-concentration-rate-comparison} shows that
\[
 D(13p/9\|p/2)
 <-\log(1-p)-\frac{\log9+1}{9}p
 \qquad(0<p\le3/5).
\]
Combining these bounds proves $I_\ell(p)<I_1(p)$.
\end{proof}

\paragraph{The all-voter level covers higher approval densities.}
At higher densities, the all-voter level $\ell=k$ supplies the
remaining comparison. The starting density depends on $k$ only
for the four smallest committee sizes.

\begin{lemma}[The all-voter level covers higher approval densities]
\label{lem:plus-high-density-rate-cover}
For each row below, $I_k(p)<I_1(p)$ throughout the displayed range.
\[
 \begin{array}{c|c}
 \text{Committee size }k&\text{Density range }p\\\hline
 3&[3/4,1)\\
 4&[7/10,1)\\
 5,6&[2/3,1)\\
 \ge7&[3/5,1)
 \end{array}
\]
\end{lemma}
\begin{proof}
By \cref{lem:plus-all-voter-crossing}, the gap $I_k-I_1$
has exactly one zero, is positive before it, and is negative
afterwards.
\Cref{lem:plus-all-voter-dense-comparison} verifies $I_k - I_1 < 0$
at each starting density in the table.
Combining both completes the proof.
\end{proof}

\paragraph{The remaining small committee sizes.}
For $4\le k\le9$, the following intermediate levels cover the
remaining intervals.

\begin{lemma}[Intermediate rate comparisons for small committees]
\label{lem:plus-small-intermediate-rate-cover}
For each row below, the indicated level satisfies $I_\ell(p)<I_1(p)$
throughout the displayed density interval.
\[
 \begin{array}{c|c|c}
 k&\text{Level }\ell&\text{Density range }p\\\hline
 4&3&[3/5,7/10]\\
 5&4&[1/2,2/3]\\
 6&4&[3/7,2/3]\\
 7&4&[3/8,3/5]\\
 8&4&[1/3,3/5]\\
 9&4&[3/10,3/5]
 \end{array}
\]
For example, when $k=4$, $I_\ell(p) < I_1(p)$
for every $3/5\le p\le7/10$.
\end{lemma}
\begin{proof}
By \cref{lem:plus-small-later-rate-shapes}, each listed gap $I_\ell-I_1$ strictly decreases to one minimum and then
strictly increases.
Its maximum on the displayed interval is therefore attained at an endpoint.
The exact comparisons in \cref{lem:plus-small-later-endpoints}
show that the gap is negative at both endpoints, so it is
negative throughout the interval.
\end{proof}

\paragraph{Separation persists above the first crossing.}
We now combine the preceding rate comparisons to cover every
committee size $k\ge3$ and every density above $p_{2,-}^{\Ep}(k)$.

\begin{proposition}[No reunion above the first crossing]
\label{prop:plus-no-reunion}
For every integer $k\ge3$ and every $p_{2,-}^{\Ep}(k)<p<1$,
\[
 \min_{2\le\ell\le k}I_\ell(p)<I_1(p).
\]
Consequently, for every fixed $m>k$ and such a density $p$,
\[
 \frac{f_{\JR}(n,m,k,p)}{f_{\Ep}(n,m,k,p)}\longrightarrow0,
 \qquad
 \Delta_{\Ep\mid\JR}(\mathcal D_{n,m,k,p})\longrightarrow1.
\]
\end{proposition}
\begin{proof}
Together, \cref{lem:plus-level-two-crossing,lem:plus-intermediate-rate-cover,lem:plus-large-mean-rate-cover,lem:plus-high-density-rate-cover,lem:plus-small-intermediate-rate-cover}
cover every $k\ge3$ and every $p_{2,-}^{\Ep}(k)<p<1$.
At each such density, at least one level
$2\le\ell\le k$ has $I_\ell(p)<I_1(p)$.
Thus EJR+ has a strictly smaller minimum decay rate than JR.
\Cref{cor:dominant-rate-comparison} gives
$\Delta_{\Ep\mid\JR}\to1$, and
\cref{eq:comparable-rejection-share} gives the asserted
rejection probability ratio.
\end{proof}

\paragraph{A unique density transition.}
We can now collect the complete comparison.

\begin{theorem}[Complete characterization of plus/baseline RRE]
\label{thm:plus-baseline-transition}
Under \cref{setup:ic}, the following hold for every fixed
$m>k\ge2$.
\begin{enumerate}
\item If $k=2$, then $\Pblock\simeq_{m,k,p}\Bblock$
for every $p\in(0,1)$.
\item If $k\ge3$, there is a unique threshold
$p_*^{\Ep}(k)\in(0,1)$, independent of $M$,
such that
\begin{equation}\label{eq:plus-baseline-transition}
\Pblock\simeq_{m,k,p}\Bblock
\quad\Longleftrightarrow\quad
0<p<p_*^{\Ep}(k).
\end{equation}
\end{enumerate}
\end{theorem}
\begin{proof}
\Cref{lem:plus-baseline-size-two} settles $k=2$.
For $k\ge3$, set $p_*^{\Ep}(k)=p_{2,-}^{\Ep}(k)$.
\Cref{prop:plus-initial-agreement} gives RRE below this density.
\Cref{lem:plus-separation-at-equality} gives non-RRE at the
threshold, and \cref{prop:plus-no-reunion} gives additional
rejection share tending to one above it.
The universal equivalences in
\cref{thm:universal-baseline,thm:universal-plus} and transitivity
in \cref{prop:rre-equivalence} transfer the RRE and non-RRE
conclusions to all block members.
For the additional rejection share above the threshold, put
$F_S=F(\mathcal R_S)$ and $F_L=F(\mathcal R_L)$.
Then
\[
 0\le1-\Delta_{\mathcal R_S\mid\mathcal R_L}
 =\frac{\Prb(F_S\cap F_L)}{f_{\mathcal R_S}}
 \le\frac{f_{\mathcal R_L}}{f_{\mathcal R_S}}
 \sim\frac{f_{\JR}}{f_{\Ep}}\longrightarrow0
\]
by \cref{thm:universal-baseline,thm:universal-plus,prop:plus-no-reunion}.
The threshold depends only on $k$ by
\cref{lem:plus-level-two-crossing}.
\end{proof}

\paragraph{The threshold equation and its scale.}
As proven above, only levels
one and two determine the first transition.
Their qualifying-voter probabilities are
\begin{equation}\label{eq:plus-baseline-first-two-probabilities}
\eta_1(p)=p(1-p)^k,\qquad
\eta_2(p)=p(1-p)^{k-1}\bigl(1+(k-1)p\bigr).
\end{equation}
This yields a scalar equation for the threshold and a simple description of its scale.

\begin{proposition}[Threshold equation and scale]
\label{prop:plus-baseline-threshold-scale}
For every $k\ge3$, $p_*^{\Ep}(k)$ in \cref{thm:plus-baseline-transition} is the
smaller of exactly two solutions $p\in(0,1)$ of
\begin{equation}\label{eq:plus-baseline-threshold-equation}
D\!\left(\frac2k\,\middle\|\,\eta_2(p)\right)
=D\!\left(\frac1k\,\middle\|\,\eta_1(p)\right).
\end{equation}
Moreover,
\begin{equation}\label{eq:plus-baseline-threshold-bounds}
\frac{9}{4(k+1)}
<p_*^{\Ep}(k)
<\frac{2.27}{k},
\end{equation}
and, as $k\to\infty$,
\begin{equation}\label{eq:plus-baseline-threshold-scale}
p_*^{\Ep}(k)
=\frac{\lambda}{k}+O(k^{-2}),
\qquad \lambda\approx2.2638969446.
\end{equation}
The constant $\lambda$ is the unique solution $\mu\in(9/4,227/100)$ of
\begin{equation}\label{eq:plus-baseline-lambda}
\mu-1+\log\frac{4}{\mu(1+\mu)^2}+\mu^2e^{-\mu}=0.
\end{equation}
\end{proposition}
\begin{proof}
\Cref{thm:plus-baseline-transition,lem:plus-level-two-crossing}
identify the threshold as the smaller solution of $I_2=I_1$, which is exactly \eqref{eq:plus-baseline-threshold-equation}.
The direct calculus estimates in
\cref{lem:plus-threshold-lower-bound,lem:plus-threshold-upper-bound}, together with the earlier bounds for smaller committee sizes, give the finite-$k$ bounds in \eqref{eq:plus-baseline-threshold-bounds}.
It remains to prove the first-order formula in \eqref{eq:plus-baseline-threshold-scale}.
Fix a closed interval of positive values of $\mu$.
With $p=\mu/k$, the exact probability formulas give
\[
 k\eta_1(\mu/k)=\mu(1-\mu/k)^k,\qquad
 k\eta_2(\mu/k)
 =k\eta_1(\mu/k)\left(1+\frac{\mu}{1-\mu/k}\right).
\]
Taylor expansion gives
\[
 \begin{aligned}
 k\eta_1(\mu/k)&=\mu e^{-\mu}+O(k^{-1}),\\
 k\eta_2(\mu/k)&=\mu(1+\mu)e^{-\mu}+O(k^{-1}).
 \end{aligned}
\]
The error bounds hold with one constant for every $\mu$ in
the chosen interval.
Expanding the binary divergence at levels $\ell=1,2$ gives
\[
 kI_\ell(\mu/k)
 =\ell\log\frac{\ell}{k\eta_\ell(\mu/k)}
  -\ell+k\eta_\ell(\mu/k)+O(k^{-1}).
\]
Substitute the probability expansions above and subtract the
level-one expression from the level-two expression. This yields
\begin{equation}\label{msketch:eq:plus-scaled-gap}
 k[I_2(\mu/k)-I_1(\mu/k)]=g(\mu)+O(k^{-1}),
\end{equation}
where
\begin{equation}\label{eq:plus-baseline-limiting-gap}
 \begin{aligned}
 g(\mu)
 &=2\log\frac{2}{\mu(1+\mu)e^{-\mu}}
   -\log\frac1{\mu e^{-\mu}}-1+\mu^2e^{-\mu}\\
 &=\mu-1+\log\frac4{\mu(1+\mu)^2}+\mu^2e^{-\mu}.
 \end{aligned}
\end{equation}
Again, the error bound remains uniform over the chosen interval of $\mu$.

We next locate the zero of this limiting gap.
Direct evaluation gives
\[
 g(9/4)>0,\qquad g(227/100)<0,
\]
so continuity gives a zero between these points.
Moreover,
\begin{equation}\label{eq:plus-baseline-lambda-define}
 g'(\mu)=\frac{\mu^2-2\mu-1}{\mu(1+\mu)}
           +\mu(2-\mu)e^{-\mu} < 0
\end{equation}
on $[9/4,227/100]$.
Thus $g$ strictly decreases on $[9/4,227/100]$ and has
exactly one zero there, denoted by $\lambda$.

Finally, write $\mu_k=kp_*^{\Ep}(k)$ for the scaled threshold.
The finite-$k$ bounds give
\[
 \frac{9k}{4(k+1)}<\mu_k<\frac{227}{100}.
\]
Hence, for all sufficiently large $k$, both $\mu_k$ and
$\lambda$ lie in the fixed interval $J=[11/5,227/100]$.
Since $g'$ is continuous and strictly negative on $J$,
its absolute value is bounded below by a positive constant.

At the threshold, $I_2(p_*^{\Ep}(k))=I_1(p_*^{\Ep}(k))$.
Equation~\eqref{msketch:eq:plus-scaled-gap} therefore gives
$g(\mu_k)=O(k^{-1})$.
Together with $g(\lambda)=0$, the mean value theorem now yields
\[
 \mu_k-\lambda=O(k^{-1}).
\]
Dividing by $k$ proves
$p_*^{\Ep}(k)=\lambda/k+O(k^{-2})$.
\end{proof}

\subsection{Core versus Baseline: \texorpdfstring{$\Cblock/\Bblock$}{C/B}}\label{sec:core-baseline}
Here we compare $\Cblock=\{\Core\}$ with
$\Bblock=\{\JR,\PJR,\Pp,\FPJR\}$.
By \cref{thm:universal-baseline}, it suffices to compare core with JR.

\paragraph{Roadmap.}
We first settle $k=2$ or $M=1$, where the two blocks are
RRE at every density, in \cref{lem:core-baseline-small-cases}.
For $k\ge3$ and $M\ge2$, we reduce the comparison to one
core rate for each alternative size by \cref{lem:cb-size-reduction}.
\Cref{lem:cb-full-crossing,lem:cb-penultimate-prefix,lem:cb-smaller-size-exclusion}
then show that only size $k-1$ or $k$ can first reach the JR rate.
The earlier of these two equalities defines $p_{\min}^{\Core}(k,M)$.
\Cref{prop:cb-first-rate-equality,lem:cb-separation-at-equality}
prove RRE below $p_{\min}^{\Core}$ and its failure at equality.
\Cref{prop:cb-separation-above-equality} shows that separation
persists at every higher density.
Finally, \cref{thm:core-baseline-transition} collects the complete
classification, and
\cref{prop:cb-outsider-dependence,prop:core-baseline-threshold-scale}
describe the threshold's dependence on the outsider count
and its large-committee scale.

\paragraph{Universal equivalence at size two or with one outsider.}
We first settle the dimensions in which these axioms
are RRE at every density.

\begin{lemma}[Universal agreement at size two or with one outsider]
\label{lem:core-baseline-small-cases}
Under \cref{setup:ic}, put $M=m-k$. If $k=2$ or $M=1$, then
$\Cblock\simeq_{m,k,p}\Bblock$ for every $p \in (0,1)$.
\end{lemma}
\begin{proof}
Fix a size-$k$ committee $W$.
\emph{Alternatives with one outsider.}
Suppose $T$ has size $t$ and contains exactly one outsider $c$.
Put $B=T\cap W$, so $|B|=t-1$.
For an approval pattern $\ApprovalPattern$,
\[
 \ApprovalPattern(T)>\ApprovalPattern(W)
 \quad\Longleftrightarrow\quad
 x_c=1,\qquad \ApprovalPattern(W\setminus B)=0.
\]
Thus a voter qualifies precisely when they approve $c$ and
no winner outside $B$.
Together with the required voter fraction $t/k$, this is
a level-$t$ PJR+ mechanism in
\eqref{eq:mechanism-family-pjrplus}.

If $M=1$, every nonempty core mechanism has this form.
Consequently,
\[
 F(\JR)\subseteq F(\Core)\subseteq F(\Pp).
\]
Since PJR+ and JR are RRE by \cref{thm:universal-baseline},
\cref{cor:rre-chain} gives core/JR RRE at every density.

\emph{Two-member committees.}
Now let $k=2$.
Size-one alternatives give JR mechanisms, and alternatives
with one outsider are covered by the above case.
The only remaining alternatives contain two outsiders and
no winner. 
Their single-voter qualifying probability is
\[
 Q(p)
 =\Prb[\operatorname{Bin}(2,p)>\operatorname{Bin}(2,p)]
 =2p(1-p)-3p^2(1-p)^2,
\]
where the binomials are independent.
These mechanisms require all voters, so their rate is
$-\log Q(p)$.
Write $\eta_{\JR}=p(1-p)^2$ and
$I_{\JR}=D(1/2\|\eta_{\JR})$.
Then
\[
 2[-\log Q(p)-I_{\JR}]
 =\log\frac{4\eta_{\JR}(1-\eta_{\JR})}{Q(p)^2} > 0,
\]
because 
\[
 \begin{aligned}
 4\eta_{\JR}(1-\eta_{\JR})-Q(p)^2
 &=p(1-p)^3
   (9p^4-9p^3+16p^2-4p+4)>0.
 \end{aligned}
\]
Hence every remaining mechanism has rate strictly above JR.
There are finitely many such mechanisms, so \cref{lem:count-tail} makes their total probability negligible
relative to JR rejection.
The one-outsider mechanisms contribute no substantial additional
mass either, since they are covered by PJR+.
Thus core and JR are RRE when $k=2$.

Finally, \cref{thm:universal-baseline,prop:rre-equivalence}
transfer both conclusions from JR to $\Bblock$.
\end{proof}

\paragraph{One core rate for each alternative size.}
We can now assume $k\ge3$ and $M\ge2$.
We group core mechanisms by the alternative size $t$.
For each fixed $t$, we show that the qualifying probability
is largest when the alternative contains as many outsiders
as possible, namely $\min(t,M)$.
This reduces the comparison with JR to one rate for each
size $2\le t\le k$.

\begin{lemma}[One core rate for each alternative size]
\label{lem:cb-size-reduction}
Under \cref{setup:ic}, fix a size-$k$ committee $W$ and an
alternative size $2\le t\le k$.
A size-$t$ alternative containing $s$ outsiders has qualifying
probability
\begin{equation}\label{eq:cb-size-reduction:qualifying}
 \Prb[\operatorname{Bin}(s,p)>
              \operatorname{Bin}(s+k-t,p)],
\end{equation}
where the binomials are independent.
Its required voter fraction is $t/k$, as specified by the
core mechanisms in \eqref{eq:mechanism-family-core}.
This probability is largest when $s=r_t:=\min(t,M)$.
Define
\begin{equation}\label{eq:core-sketch-voter-probability}
 \begin{aligned}
 \eta_{\Core}^{(t)}(p)
 &:=\Prb[\operatorname{Bin}(r_t,p)>
                \operatorname{Bin}(r_t+k-t,p)],\\
 I_{\Core}^{(t)}(p)
 &:=D(t/k\|\eta_{\Core}^{(t)}(p)).
 \end{aligned}
\end{equation}
Then $I_{\Core}^{(t)}(p)$ is the minimum exponential decay rate
among the nonempty size-$t$ core mechanisms.
\end{lemma}
\begin{proof}
\emph{Cancel the shared approvals.}
Let $T$ have size $t$ and contain $s$ outsiders.
It shares $t-s$ candidates with $W$, so
\[
 |T\setminus W|=s,\qquad |W\setminus T|=s+k-t.
\]
A voter strictly prefers $T$ precisely when
\[
 \ApprovalPattern(T\setminus W)>\ApprovalPattern(W\setminus T).
\]
The shared approvals cancel, and the remaining counts are
independent binomials.
This gives the stated qualifying probability in \eqref{eq:cb-size-reduction:qualifying}.
The required voter fraction is $t/k$ by \cref{eq:mechanism-family-core}.

\emph{Increase the outsider count.}
Put $d=k-t$.
Let $X_s,Y_s\sim\operatorname{Bin}(s,p)$ be independent, and define
\[
 D_s:=X_s-Y_s.
\]
Let $Z_d\sim\operatorname{Bin}(d,p)$ be independent of $X_s$ and $Y_s$.
Then
\[
 \eta_{s,d}(p)=\Prb[D_s>Z_d].
\]
Write $f_s(j)=\Prb[D_s=j]$ and $\zeta = p (1-p)$, we have
\begin{equation}\label{eq:cb-size-reduction:increment}
 \eta_{s+1,d}(p)-\eta_{s,d}(p)
 =\zeta\sum_{j=0}^{d}\Prb[Z_d=j]
             \bigl[f_s(j)-f_s(j+1)\bigr].
\end{equation}
It is easy to see that $f_s(j)\ge f_s(j+1)$ for every $j\ge0$, with strict inequality at $j=0$, which implies $\eta_{s+1,d}(p) > \eta_{s,d}(p)$.

The largest feasible outsider count is $r_t=\min(t,M)$.
By \cref{prop:mechanism-rare-regime}, every nonempty mechanism
has qualifying probability strictly below $t/k$.
On this range, $D(t/k\|\eta)$ strictly decreases with $\eta$.
Thus the largest outsider count gives the smallest size-$t$
rate, proving the claimed reduction.
\end{proof}

\paragraph{Only the two largest alternative sizes can cross JR first.}
The lemma above reduces the comparison to one rate for each alternative size $2\le t\le k$:
\[
\begin{aligned}
\eta_{\Core}^{(t)}(p)
&:=\Prb[\operatorname{Bin}(r_t,p)>
            \operatorname{Bin}(r_t+k-t,p)],\\
I_{\Core}^{(t)}(p)
&:=D(t/k\|\eta_{\Core}^{(t)}(p)).
\end{aligned}
\]
We now show that the first additional core rate to reach the JR rate comes from 
size $t=k$ (full size) or size $t=k-1$ (penultimate size).

First, we study the full-size and penultimate-size rate equations:
\[
 \begin{aligned}
 I_{\Core}^{(k)}(p)
 &=-\log\eta_{\Core}^{(k)}(p)=I_{\JR}(p),\\
 I_{\Core}^{(k-1)}(p)
 &=D\!\left(\frac{k-1}{k}\middle\|
                 \eta_{\Core}^{(k-1)}(p)\right)=I_{\JR}(p).
 \end{aligned}
\]
Write $p_{\mathrm{full}}^{\Core}(k,M)$ for the first full-size solution and $p_{\mathrm{pen}}^{\Core}(k,M)$ for the first
penultimate-size solution in $(0,1)$, setting $p_{\mathrm{pen}}^{\Core}(k,M)=\infty$ if the
penultimate equation has no solution.

We proceed in three steps.
\Cref{lem:cb-full-crossing} proves that the full-size equation
has exactly one solution and determines the gap's sign on
either side.
\Cref{lem:cb-penultimate-prefix} controls the penultimate-size
gap through that full-size crossing.
Finally, \cref{lem:cb-smaller-size-exclusion} puts every
smaller-size rate strictly above JR through the earlier of
the two candidate equalities.
Together, these results show that only full or penultimate
size can reach the JR rate first.

The next lemma shows that the full-size equation $I_{\Core}^{(k)}(p) = I_{\JR}(p)$ always has
exactly one solution, with $p_{\mathrm{full}}^{\Core}(k,M)>1/2$.
\begin{lemma}[A unique full-size crossing]
\label{lem:cb-full-crossing}
For every $k\ge3$ and $M\ge2$, the equation
$I_{\Core}^{(k)}(p)=I_{\JR}(p)$ has exactly one solution
$p_{\mathrm{full}}^{\Core}(k,M)\in(1/2,1)$.
Writing the gap as
\[
 g_{\Core}^{(k)}(p):=I_{\Core}^{(k)}(p)-I_{\JR}(p),
\]
we have
\begin{equation}\label{eq:cb-full-crossing:gap-cases}
 g_{\Core}^{(k)}(p)
 \begin{cases}
 >0,&0<p<p_{\mathrm{full}}^{\Core}(k,M),\\
 =0,&p=p_{\mathrm{full}}^{\Core}(k,M),\\
 <0,&p_{\mathrm{full}}^{\Core}(k,M)<p<1.
 \end{cases}
\end{equation}
Moreover, for every $p>1/2$,
\begin{equation}\label{eq:cb-full-crossing:derivative-bound}
 -\frac{d}{dp}g_{\Core}^{(k)}(p)
 \ge\frac{(k-1)^2}{k(k+1)}>0.
\end{equation}
\end{lemma}
\begin{proof}
Put $r=\min(k,M)\ge2$ and
\[
 Q_r(p):=\eta_{\Core}^{(k)}(p)
 =\Prb[X>Y],
 \qquad X,Y\sim\operatorname{Bin}(r,p),
\]
where $X$ and $Y$ are independent.
We have $I_{\Core}^{(k)}=-\log Q_r$.

\emph{The gap is positive up to density one-half.}
By direct calculation and estimation, \cref{lem:cb-low-density-comparison} gives
$g_{\Core}^{(k)}>0$ for $p\le1/(k+1)$.
For $k \ge 4$ and $\frac1{k+1}\le p\le\frac12$, we have 
\[
 I_{\JR}(p)=D(1/k\|\eta_{\JR})=-\log(1-p)
   +\frac1k\log\frac{(1-1/k)^{k-1}}
                        {kp(1-\eta_{\JR})^{k-1}}<-\log(1-p)\le\log2.
\]
For $k = 3$, $I_{\JR}$ increases on $[1/4,1/2]$, and
$I_{\JR}(1/2) < \log 2$.
Since $X$ and $Y$ are identically distributed,
\[
 Q_r(p)=\frac{1-\Prb[X=Y]}2<\frac12.
\]
Thus $I_{\JR}<\log2<-\log Q_r$ and $g_{\Core}^{(k)} = -\log Q_r- I_{\JR} > 0$.

\emph{The gap strictly decreases above density one-half.}
Write $\zeta=p(1-p)$.
The characteristic function of $X-Y$ gives
\[
 Q_r(\zeta)
 =\frac12\left[
 1-\frac1{2\pi}\int_{-\pi}^{\pi}
       \bigl(1-4\zeta\sin^2(v/2)\bigr)^r\,dv
 \right].
\]
For $0\le\zeta\le1/4$, differentiation shows that this
function is increasing and concave, with $Q_r(0)=0$.
Concavity therefore implies
\[
 \frac{dQ_r/d\zeta}{Q_r}\le\frac1\zeta.
\]
Since $d\zeta/dp=1-2p<0$ for $p>1/2$, we obtain
\[
 \begin{aligned}
 -\frac{d}{dp}g_{\Core}^{(k)}(p)
 &\ge I_{\JR}'(p)-\frac{2p-1}{p(1-p)}
 &&\text{(concavity of $Q_r$)}\\
 &=\frac{k-1}{k}
   \frac{1-kp^2(1-p)^{k-1}}{p(1-\eta_{\JR})}
 &&\text{(differentiate the JR rate)}\\
 &\ge\frac{(k-1)^2}{k(k+1)p(1-\eta_{\JR})}
 &&\text{(binomial probability bound)}\\
 &>\frac{(k-1)^2}{k(k+1)}>0
 &&\text{($0<p(1-\eta_{\JR})<1$).}
 \end{aligned}
\]
Specifically, the third line uses the binomial probability bound
\[
 \binom{k+1}{2}p^2(1-p)^{k-1}\le1,
\]
which implies
\[
 1-kp^2(1-p)^{k-1}\ge\frac{k-1}{k+1}.
\]

\emph{The gap becomes negative near density one.}
As $p\uparrow1$, the binomial formulas and the JR rate give
\[
 Q_r(p)\sim r(1-p),\qquad
 I_{\JR}(p)=-\log(1-p)-h(1/k)+o(1),
\]
where $h(x)=-x\log x-(1-x)\log(1-x)$.
With $k\ge3$ and $r\ge2$, we have $h(1/k)<\log2\le\log r$.
Consequently,
\[
 g_{\Core}^{(k)}(p)\longrightarrow h(1/k)-\log r<0.
\]

The gap is therefore positive at $1/2$, strictly decreasing
on $(1/2,1)$, and negative near one.
Continuity gives exactly one zero $p_{\mathrm{full}}^{\Core}\in(1/2,1)$,
with the asserted signs.
\end{proof}

Next, we characterize the penultimate-size ($t = k-1$) gap up to the full-size crossing $p_{\mathrm{full}}^{\Core}$.
Define the penultimate-size gap
\begin{equation}\label{eq:cb-penultimate-gap}
g_{\Core}^{(k-1)}(p):=I_{\Core}^{(k-1)}(p)-I_{\JR}(p).
\end{equation}
Let $p_{\mathrm{pen}}^{\Core}(k,M)$ be the first solution $p\in(0,1)$ of
\[
 g_{\Core}^{(k-1)}(p) = 0.
\]
If this equation has no solution, set $p_{\mathrm{pen}}^{\Core}(k,M)=\infty$.

\begin{lemma}[The penultimate-size gap before the full-size crossing]
\label{lem:cb-penultimate-prefix}
Fix $k\ge3$ and $M\ge2$.
Exactly one of the following holds:
\begin{enumerate}
 \item The penultimate-size gap $g_{\Core}^{(k-1)}(p)> 0$ throughout
       $(0,p_{\mathrm{full}}^{\Core}(k,M)]$. In this case, $p_{\mathrm{full}}^{\Core}(k,M) < p_{\mathrm{pen}}^{\Core}(k,M)$.
 \item There is a unique penultimate-size equality
       $p_{\mathrm{pen}}^{\Core}(k,M)\in(1/2,p_{\mathrm{full}}^{\Core}(k,M))$ on $(0,p_{\mathrm{full}}^{\Core}(k,M)]$.
       Its derivative satisfies
       \[
        \bigl(g_{\Core}^{(k-1)}\bigr)'(p_{\mathrm{pen}}^{\Core}(k,M))<0.
       \]
       Moreover,
       \[
        g_{\Core}^{(k-1)}(p)
        \begin{cases}
         >0,&0<p<p_{\mathrm{pen}}^{\Core}(k,M),\\
         <0,&p_{\mathrm{pen}}^{\Core}(k,M)<p\le p_{\mathrm{full}}^{\Core}(k,M).
        \end{cases}
       \]
\end{enumerate}
Specifically, for $k\ge48$, only the first case occurs.
\end{lemma}
\begin{proof}
For $M=2$ and all $k \ge 3$, \cref{lem:cb-two-outsider-partial-gaps} shows that $g_{\Core}^{(k-1)}(p)> 0$ for all $p \in (0,1)$ and thus $p_{\mathrm{pen}}^{\Core}(k,2) = \infty$.
For $k \ge 256$ and all $M \ge 2$, \cref{lem:cb-large-penultimate-gap} 
shows that $g_{\Core}^{(k-1)}(p)> 0$ for all $p \in (0,p_{\mathrm{full}}^{\Core}(k,M)]$.
Both satisfy the first case.

The remaining cases are established by certificates (computer-assisted proofs):
we divide the parameter ranges into finitely many regions and
verify the required inequalities throughout each region using
exact arithmetic.
For $48\le k\le255$, \cref{lem:cb-finite-large-prefix} proves the first case is satisfied.
For $3\le k\le47$, \cref{lem:cb-finite-small-prefix} proves that either the first case or the second case holds.
Together the ranges cover every $k\ge3$ and every $M\ge2$.
\end{proof}

The preceding lemmas describe the full-size and penultimate-size gaps.
We now exclude every smaller alternative size $t \le k-2$ up to the earlier of these two crossings.

\begin{lemma}[Smaller alternatives cannot cause the first rate equality]
\label{lem:cb-smaller-size-exclusion}
Fix $k\ge3$ and $M\ge2$, and put
\[
 p_{\min}^{\Core}(k,M):=\min\{p_{\mathrm{full}}^{\Core}(k,M),
              p_{\mathrm{pen}}^{\Core}(k,M)\}.
\]
Then
\[
 I_{\Core}^{(t)}(p)>I_{\JR}(p)
 \qquad(2\le t\le k-2,\quad 0<p\le p_{\min}^{\Core}(k,M)).
\]
\end{lemma}
\begin{proof}
\Cref{lem:cb-two-outsider-partial-gaps} covers the cases with $t=2$ or $M=2$.
\Cref{lem:cb-large-partial-prefix} covers $k \ge 256$.
\Cref{lem:cb-finite-large-prefix} covers $48 \le k \le 255$.
\Cref{lem:cb-finite-small-prefix} covers $3 \le k \le 47$.
These cases cover all required ranges.
\end{proof}

\paragraph{The first rate equality.}
The results above identify the first density at which
an additional core mechanism reaches the JR rate.

\begin{proposition}[The first core/JR rate equality]
\label{prop:cb-first-rate-equality}
Fix $k\ge3$ and $M\ge2$.
For every $0<p<p_{\min}^{\Core}(k,M)$,
\[
 I_{\Core}^{(t)}(p)>I_{\JR}(p)
 \qquad(2\le t\le k).
\]
At $p=p_{\min}^{\Core}(k,M)$,
\[
 \min_{2\le t\le k}I_{\Core}^{(t)}(p)=I_{\JR}(p),
\]
and only size $k-1$ or $k$ can attain this minimum.
Consequently, core and JR are RRE at every fixed density
$0<p<p_{\min}^{\Core}(k,M)$.
\end{proposition}
\begin{proof}
\Cref{lem:cb-full-crossing,lem:cb-penultimate-prefix}
show that both the full-size and penultimate-size rates
strictly exceed JR below $p_{\min}^{\Core}$, and that exactly one
equals JR at $p_{\min}^{\Core}$.
\Cref{lem:cb-smaller-size-exclusion} puts every smaller-size
rate strictly above JR through $p_{\min}^{\Core}$.
This proves the asserted rate comparisons.
Below $p_{\min}^{\Core}$, only JR mechanisms attain the minimum
core rejection rate.
\Cref{prop:dominant-mechanism-mass} therefore gives
core/JR RRE.
\end{proof}

\paragraph{Separation at the first rate equality.}
At $p=p_{\min}^{\Core}$, a core mechanism has the same
exponential decay rate as JR. We now compare their rejection
probabilities to show that RRE already fails at this density.

\begin{lemma}[Separation at the first core/JR rate equality]
\label{lem:cb-separation-at-equality}
Fix $k\ge3$, $M\ge2$, and $p=p_{\min}^{\Core}(k,M)$.
If $p_{\min}^{\Core}=p_{\mathrm{full}}^{\Core}$, then
\[
 \Delta_{\Core\mid\JR}(\mathcal D_{n,m,k,p})\longrightarrow1.
\]
If $p_{\min}^{\Core}=p_{\mathrm{pen}}^{\Core}$, then
\[
 0<\liminf_{n\to\infty}
       \Delta_{\Core\mid\JR}(\mathcal D_{n,m,k,p})
 \le\limsup_{n\to\infty}
       \Delta_{\Core\mid\JR}(\mathcal D_{n,m,k,p})<1.
\]
In either case, core and JR are not RRE at $p_{\min}^{\Core}$.
\end{lemma}
\begin{proof}
Fix a size-$k$ committee $W$, put $I=I_{\JR}(p)$, and write
$f_{\Core}$ and $f_{\JR}$ for the rejection probabilities.
By \cref{prop:cb-first-rate-equality}, exactly one additional
size $t_*\in\{k-1,k\}$ attains rate $I$, while every other
additional size has strictly larger rate.
The finitely many JR mechanisms and \cref{lem:count-tail} give
\[
 f_{\JR}=\Theta(n^{-1/2}e^{-nI}).
\]

If $t_*=k$, choose an alternative attaining the minimum
full-size rate. Its rejection event requires every voter
to qualify and has probability exactly $e^{-nI}$.
Since JR rejection implies core rejection,
\[
 0\le1-\Delta_{\Core\mid\JR}
 =\frac{f_{\JR}}{f_{\Core}}
 \le\frac{f_{\JR}}{e^{-nI}}
 =O(n^{-1/2})\longrightarrow0.
\]

If $t_*=k-1$, put $\omega_n=n^{-1/2}e^{-nI}$.
All mechanisms of minimum rate now require fewer than all
voters, so \cref{lem:count-tail,prop:dominant-mechanism-mass} give
\[
 f_{\JR}=\Theta(\omega_n),\qquad
 f_{\Core}=\Theta(\omega_n).
\]
Choose one minimum-rate penultimate mechanism and denote
its event by $E_n$. Then $\Prb(E_n)=\Theta(\omega_n)$.
Its required voter fraction $(k-1)/k$ differs from JR's
fraction $1/k$, so it is distinct from every JR mechanism.
The equal-rate intersection bound
\eqref{eq:shared-jr-merger:event-ratio}, proved in
\cref{lem:shared-jr-merger}, and a finite union bound give
\[
 \Prb(E_n\cap F_{\JR})=o(\omega_n).
\]
Since $E_n\subseteq F_{\Core}$, it follows that
\[
 \Delta_{\Core\mid\JR}
 \ge\frac{\Prb(E_n)-\Prb(E_n\cap F_{\JR})}{f_{\Core}},
 \qquad
 1-\Delta_{\Core\mid\JR}=\frac{f_{\JR}}{f_{\Core}}.
\]
As in the proof of \cref{lem:plus-separation-at-equality},
the numerator and denominator of each ratio have order
$\Theta(\omega_n)$.
Both ratios are therefore bounded below by positive constants
for all sufficiently large $n$, proving the asserted bounds.
\end{proof}

\begin{remark}[Precise limits at a penultimate-size equality]
In the penultimate case, the additional rejection ratio has
limits strictly between zero and one along each residue class
of $n$ modulo $k$, but these limits are not all equal.
\Cref{prop:cb-first-equality-boundary-law} gives the precise
formulas, including their dependence on the actual outsider
count $M$.
\end{remark}

\paragraph{Separation persists above the first equality.}
Our results above also show that there must be no later return to RRE after $p_{\min}^{\Core}$.

\begin{proposition}[Separation above the first core/JR equality]
\label{prop:cb-separation-above-equality}
Fix $k\ge3$ and $M\ge2$.
For every $p_{\min}^{\Core}(k,M)<p<1$,
\[
 \min\{I_{\Core}^{(k-1)}(p),I_{\Core}^{(k)}(p)\}
 <I_{\JR}(p).
\]
Consequently,
\[
 \Delta_{\Core\mid\JR}(\mathcal D_{n,m,k,p})
 \longrightarrow1.
\]
\end{proposition}
\begin{proof}
For $p>p_{\mathrm{full}}^{\Core}$,
\cref{lem:cb-full-crossing} gives
$I_{\Core}^{(k)}(p)<I_{\JR}(p)$.
If $p_{\min}^{\Core}<p_{\mathrm{full}}^{\Core}$, then
$p_{\min}^{\Core}=p_{\mathrm{pen}}^{\Core}$, and
\cref{lem:cb-penultimate-prefix} gives
\[
 I_{\Core}^{(k-1)}(p)<I_{\JR}(p)
 \qquad(p_{\min}^{\Core}<p\le p_{\mathrm{full}}^{\Core}).
\]
These intervals cover every $p>p_{\min}^{\Core}$.
Thus the minimum core rejection rate is strictly below
the JR rate, and \cref{cor:dominant-rate-comparison}
completes the proof.
\end{proof}

\paragraph{A unique density transition.}
The preceding results give the complete C/B classification.
Outside the universal-agreement cases, the first rate equality
is also the unique boundary between RRE and non-RRE.

\begin{theorem}[Complete characterization of core/baseline RRE]
\label{thm:core-baseline-transition}
Under \cref{setup:ic}, fix $m>k\ge2$ and put $M=m-k$.
\begin{enumerate}
 \item If $k=2$ or $M=1$, then
 \[
  \Cblock\simeq_{m,k,p}\Bblock
  \qquad(0<p<1).
 \]

 \item If $k\ge3$ and $M\ge2$, the unique transition density is
 \[
  p_*^{\Core}(k,M)
  =p_{\min}^{\Core}(k,M)
  =\min\{p_{\mathrm{full}}^{\Core}(k,M),
         p_{\mathrm{pen}}^{\Core}(k,M)\}>\frac12.
 \]
 In particular,
 \[
  \Cblock\simeq_{m,k,p}\Bblock
  \quad\Longleftrightarrow\quad
  0<p<p_{\min}^{\Core}(k,M).
 \]
\end{enumerate}
\end{theorem}
\begin{proof}
\Cref{lem:core-baseline-small-cases} gives universal agreement
when $k=2$ or $M=1$.
For the remaining dimensions,
\cref{prop:cb-first-rate-equality,lem:cb-separation-at-equality,prop:cb-separation-above-equality}
give agreement below $p_{\min}^{\Core}$, separation at $p_{\min}^{\Core}$,
and the stated limit above it.
\Cref{lem:cb-full-crossing,lem:cb-penultimate-prefix}
give $p_{\min}^{\Core}>1/2$.
Finally, \cref{thm:universal-baseline} transfers the
core/JR classification to the baseline class.
\end{proof}

\paragraph{Dependence on the outsider count.}
For a fixed committee size $k$, more outsiders (i.e., larger $M$) can only make the first rate equality occur earlier.
Once $M\ge k$, every alternative size already permits the
maximum number of outsiders, so the threshold stops changing.

\begin{proposition}[Outsider monotonicity and saturation]
\label{prop:cb-outsider-dependence}
For every fixed $k\ge3$ and every integer $M\ge2$,
\[
 p_*^{\Core}(k,M+1)
 \le p_*^{\Core}(k,M).
\]
Moreover,
\begin{equation}\label{eq:core-baseline-threshold-saturation}
 p_*^{\Core}(k,M)
 =p_*^{\Core}(k,k)
 \qquad(M\ge k).
\end{equation}
\end{proposition}
\begin{proof}
By \cref{lem:cb-size-reduction}, increasing $M$ cannot decrease
$r_t=\min(t,M)$ or the qualifying probability. Thus
\[
 \eta_{\Core}^{(t)}(p;M+1)\ge\eta_{\Core}^{(t)}(p;M),
 \qquad
 I_{\Core}^{(t)}(p;M+1)\le I_{\Core}^{(t)}(p;M).
\]
The rate inequality uses the monotonicity of binary KL
in its second argument below the required voter fraction,
as ensured by \cref{prop:mechanism-rare-regime}.
At $p=p_*^{\Core}(k,M)$, some additional size has rate equal
to JR. Its rate with $M+1$ outsiders is therefore at most JR.
By \cref{prop:cb-first-rate-equality,thm:core-baseline-transition},
$p_*^{\Core}(k,M+1)\le p_*^{\Core}(k,M)$.

When $M\ge k$, we have $r_t=t$ for every $t\le k$.
All reduced probabilities and rates are therefore independent
of $M$, as is their first equality with JR.
\end{proof}

\paragraph{The threshold for large committees.}
In the regime $M\ge k$, saturation reduces the threshold to a
function of $k$ alone. Its leading correction above density
one-half is of order $k^{-1/2}$.

\begin{proposition}[The scale of the saturated core threshold]
\label{prop:core-baseline-threshold-scale}
For $M\ge k$, as $k\to\infty$,
\begin{equation}\label{eq:core-baseline-threshold-scale}
 p_*^{\Core}(k,M) = p_*^{\Core}(k,k)
 =\frac12+\frac{1}{2\sqrt{\pi k}}
  +O\!\left(\frac{\log k}{k}\right).
\end{equation}
\end{proposition}
\begin{proof}
By \cref{prop:cb-outsider-dependence}, it suffices to take $M=k$.
For $k\ge48$, \cref{lem:cb-penultimate-prefix,thm:core-baseline-transition}
identify the threshold as $p_{\mathrm{full}}^{\Core}(k,k)$.
Put
\[
 \alpha_k=\frac1{\sqrt{\pi k}},\qquad
 p_0^{\Core}=\frac{1+\alpha_k}{2}.
\]
For independent $X,Y\sim\operatorname{Bin}(k,p_0^{\Core})$,
\cref{lem:cb-tie-near-half} gives
$\Prb[X=Y]=\alpha_k+O(k^{-1})$.
By symmetry, $\Prb[X>Y]=(1-\Prb[X=Y])/2$.
Consequently,
\[
 \begin{aligned}
 I_{\Core}^{(k)}(p_0^{\Core})
 &=\log2-\log(1-\alpha_k)+O(k^{-1}),\\
 I_{\JR}(p_0^{\Core})
 &=\log2-\log(1-\alpha_k)
   +O(\log k/k).
 \end{aligned}
\]
Thus $g_{\Core}^{(k)}(p_0^{\Core})=O(\log k/k)$.
The slope bound \eqref{eq:cb-full-crossing:derivative-bound}
and the mean value theorem give
\[
 \left|p_{\mathrm{full}}^{\Core}(k,k)-p_0^{\Core}\right|
 \le\frac{k(k+1)}{(k-1)^2}
       \left|g_{\Core}^{(k)}(p_0^{\Core})\right|
 =O(\log k/k).
\]
Substituting the value of $p_0^{\Core}$ proves the expansion.
\end{proof}

\subsection{EJR versus Baseline: \texorpdfstring{$\Eblock/\Bblock$}{E/B}}
\label{sec:ejr-baseline}
Here, we compare $\Eblock=\{\EJR\}$ with
$\Bblock=\{\JR,\PJR,\Pp,\FPJR\}$.
By \cref{thm:universal-baseline}, it suffices to compare EJR
with JR. We follow the same high-level approach as for
$\Cblock/\Bblock$.

\paragraph{Roadmap.}
We first settle $k=2$ or $M=1$, where the two blocks are
RRE at every density, in \cref{lem:eb-small-cases}.
For $k\ge3$ and $M\ge2$, \cref{lem:eb-size-reduction}
reduces the comparison to one EJR rate for each alternative size.
\Cref{lem:eb-full-crossing,lem:eb-penultimate-prefix,lem:eb-smaller-size-exclusion}
show that only size $k-1$ or $k$ can first reach the JR rate.
The earlier equality defines $p_{\min}^{\EJR}(k,M)$.
\Cref{prop:eb-first-rate-equality,lem:eb-separation-at-equality}
prove RRE below $p_{\min}^{\EJR}$ and its failure at equality.
\Cref{prop:eb-separation-above-equality} proves separation
at every higher density.
Finally, \cref{thm:ejr-baseline-transition} collects the complete
classification, and
\cref{prop:eb-outsider-dependence,prop:ejr-baseline-threshold-scale}
describe the threshold's dependence on the outsider count
and its large-committee scale.

\paragraph{Universal equivalence at size two or with one outsider.}

\begin{lemma}[Universal agreement at size two or with one outsider]
\label{lem:eb-small-cases}
Under \cref{setup:ic}, if $k=2$ or $M=m-k=1$, then
$\Eblock\simeq_{m,k,p}\Bblock$ for every $0<p<1$.
\end{lemma}
\begin{proof}
By \cref{lem:core-baseline-small-cases}, core and JR are RRE
in these dimensions. Apply \cref{cor:rre-chain} to
$\Core\Rightarrow\EJR\Rightarrow\JR$, and then \cref{thm:universal-baseline} completes the proof.
\end{proof}

\paragraph{One EJR rate for each alternative size.}
We can now assume $k\ge3$ and $M\ge2$.
By \cref{eq:mechanism-family-ejr}, a size-$t$ EJR mechanism
requires a fraction $t/k$ of voters to approve every candidate
in the alternative but fewer than $t$ winners. As in core, the most likely mechanisms use as many outsiders as possible.

\begin{lemma}[One EJR rate for each alternative size]
\label{lem:eb-size-reduction}
Under \cref{setup:ic}, fix a size-$k$ committee $W$ and
$2\le t\le k$.
Put $r_t=\min(t,M)$. The largest qualifying probability and
smallest decay rate among nonempty size-$t$ EJR mechanisms are
\begin{equation}\label{eq:ejr-reduced-voter-probability}
 \begin{aligned}
 \eta_{\EJR}^{(t)}(p)
 &=p^t\Prb[\operatorname{Bin}(k-t+r_t,p)<r_t],\\
 I_{\EJR}^{(t)}(p)&=D(t/k\|\eta_{\EJR}^{(t)}(p)).
 \end{aligned}
\end{equation}
They are attained exactly by alternatives containing $r_t$
outsiders. Moreover,
\begin{equation}\label{eq:eb-core-rate-comparison}
 I_{\EJR}^{(t)}(p)>I_{\Core}^{(t)}(p).
\end{equation}
\end{lemma}
\begin{proof}
Fix a size-$t$ alternative $T$ with $s=|T\setminus W|$
outsiders. Its EJR qualifying set is
\[
 B_{T,t}=\{\ApprovalPattern:\ApprovalPattern(T)=t,\ \ApprovalPattern(W)<t\}.
\]
On this set, all $t-s$ shared winners are approved, so
\[
 \begin{aligned}
 \eta(t,s;p)
 &=\Prb[\ApprovalPattern(T)=t,\ \ApprovalPattern(W\setminus T)<s]\\
 &=p^t\Prb[\operatorname{Bin}(k-t+s,p)<s],
 \end{aligned}
\]

To compare consecutive outsider counts, let
$V\sim\operatorname{Bin}(k-t+s,p)$ and
$U\sim\operatorname{Bernoulli}(p)$ be independent. Then
\[
 \begin{aligned}
 \eta(t,s+1;p)-\eta(t,s;p)
 &=p^t\bigl(\Prb[V+U\le s]-\Prb[V<s]\bigr)\\
 &=p^t(1-p)\Prb[V=s]>0.
 \end{aligned}
\]
Thus the largest feasible outsider count $r_t=\min(t,M)$
maximizes qualification. Since
$0<\eta(t,r_t;p)<t/k$ by
\cref{prop:mechanism-rare-regime}, and
\[
 \frac{\partial}{\partial\eta}D(t/k\|\eta)
 =\frac{\eta-t/k}{\eta(1-\eta)}<0
 \qquad(0<\eta<t/k),
\]
it also minimizes the decay rate.

For the core comparison, choose $T$ with $r_t$ outsiders and put
\[
 C_T=\{\ApprovalPattern:\ApprovalPattern(T)>\ApprovalPattern(W)\}.
\]
We have $B_{T,t}\subseteq C_T$.
For any $c\in T\setminus W$, the pattern $\ApprovalPattern^c$ approving
only $c$ satisfies
\[
 \ApprovalPattern^c(T)=1,\qquad \ApprovalPattern^c(W)=0,\qquad
 \ApprovalPattern^c\in C_T\setminus B_{T,t},
\]
because $t\ge2$. Since $\pi(\ApprovalPattern^c)=p(1-p)^{m-1}>0$,
\[
 \eta_{\EJR}^{(t)}
 =\pi(B_{T,t})
 <\pi(C_T)
 =\eta_{\Core}^{(t)}
 <t/k.
\]
The same KL monotonicity therefore gives
\[
 I_{\EJR}^{(t)}
 =D(t/k\|\eta_{\EJR}^{(t)})
 >D(t/k\|\eta_{\Core}^{(t)})
 =I_{\Core}^{(t)},
\]
proving \eqref{eq:eb-core-rate-comparison}.
\end{proof}

\paragraph{Only the two largest alternative sizes can cross JR first.}
The preceding lemma reduces the comparison to one rate for each
alternative size $2\le t\le k$.
As in $\Cblock/\Bblock$, we show that the first additional EJR rate to reach
the JR rate comes from size $t=k$ (full size) or size $t=k-1$
(penultimate size).
Write
\[
 g_{\EJR}^{(t)}(p):=I_{\EJR}^{(t)}(p)-I_{\JR}(p),
 \qquad r=\min(k,M),\quad u=\min(k-1,M).
\]
The full-size and penultimate-size probabilities are
\begin{equation}\label{eq:eb-candidate-probabilities}
 \begin{aligned}
 \eta_{\EJR}^{(k)}(p)&=p^k(1-p^r),\\
 \eta_{\EJR}^{(k-1)}(p)&=p^{k-1}[1-p^u(u+1-up)].
 \end{aligned}
\end{equation}
First, we study their rate equations:
\begin{equation}\label{eq:ejr-baseline-full-root}
 I_{\EJR}^{(k)}(p)
 =-\log[p^k(1-p^r)]=I_{\JR}(p),
\end{equation}
\begin{equation}\label{eq:ejr-baseline-penultimate-root}
 I_{\EJR}^{(k-1)}(p)
 =D\!\left(\frac{k-1}{k}\middle\|
     p^{k-1}[1-p^u(u+1-up)]\right)=I_{\JR}(p).
\end{equation}
Write $p_{\mathrm{full}}^{\EJR}(k,M)$ for the first full-size
solution and $p_{\mathrm{pen}}^{\EJR}(k,M)$ for the first
penultimate-size solution in $(0,1)$, setting
$p_{\mathrm{pen}}^{\EJR}(k,M)=\infty$ if the penultimate
equation has no solution.

We proceed in three steps as we have done for $\Cblock$/$\Bblock$.
\Cref{lem:eb-full-crossing} proves that the full-size equation
has exactly one solution and determines the gap's sign on
either side.
\Cref{lem:eb-penultimate-prefix} controls the penultimate-size
gap through that full-size crossing.
Finally, \cref{lem:eb-smaller-size-exclusion} puts every
smaller-size rate strictly above JR through the full-size root,
and hence through the earlier of the two candidate equalities.
Together, these results show that only full or penultimate
size can reach the JR rate first.

The next lemma shows that the full-size equation
$I_{\EJR}^{(k)}(p)=I_{\JR}(p)$ has exactly one solution,
with $p_{\mathrm{full}}^{\EJR}(k,M)>1/2$.

\begin{lemma}[A unique full-size crossing]
\label{lem:eb-full-crossing}
For every $k\ge3$ and $M\ge2$, the equation
$I_{\EJR}^{(k)}(p)=I_{\JR}(p)$ has exactly one solution
$p_{\mathrm{full}}^{\EJR}(k,M)\in(1/2,1)$.
The full-size gap $g_{\EJR}^{(k)}$ strictly decreases on $(0,1)$,
and
\begin{equation}\label{eq:eb-full-crossing:gap-cases}
 g_{\EJR}^{(k)}(p)
 \begin{cases}
 >0,&0<p<p_{\mathrm{full}}^{\EJR}(k,M),\\
 =0,&p=p_{\mathrm{full}}^{\EJR}(k,M),\\
 <0,&p_{\mathrm{full}}^{\EJR}(k,M)<p<1.
 \end{cases}
\end{equation}
For fixed $k$, increasing $r=\min(k,M)$ strictly lowers the root.
Moreover, in the coordinate $v=-k\log p$,
\begin{equation}\label{eq:eb-full-dense-slope}
 \frac{d}{dv}g_{\EJR}^{(k)}(e^{-v/k})>1-\frac1k
 \qquad(v>0).
\end{equation}
\end{lemma}
\begin{proof}
Put $S_r(p)=1+p+\cdots+p^{r-1}$.
Expanding the two rates gives
\begin{equation}\label{eq:eb-full-gap}
 g_{\EJR}^{(k)}
 =h(1/k)-(k-1/k)\log p-\log S_r(p)
       +\frac{k-1}{k}\log(1-\eta_{\JR}).
\end{equation}
Differentiation yields
\[
 \bigl(g_{\EJR}^{(k)}\bigr)'(p)
 =-\frac{k-1}{k}
   \frac{(k+1)-kp(1-p)^{k-1}}{p(1-\eta_{\JR})}
  -\frac{S_r'(p)}{S_r(p)}<0.
\]
The sign follows from $kp(1-p)^{k-1}<1$ and $S_r'(p)>0$.
Also,
\[
 \lim_{p\downarrow0}g_{\EJR}^{(k)}(p)=+\infty,
 \qquad
 \lim_{p\uparrow1}g_{\EJR}^{(k)}(p)=h(1/k)-\log r<0.
\]
Continuity and strict decrease therefore give exactly one zero,
with the asserted signs.
By \eqref{eq:eb-core-rate-comparison} and
\cref{lem:cb-full-crossing}, the gap is positive for
$p\le1/2$, placing the zero above $1/2$.

For fixed $k$, increasing $r$ strictly increases $S_r$ and
lowers the gap, so its zero moves to a smaller density.
Finally, multiplying the derivative by $dp/dv=-p/k$ and using
$(k+1)-kp(1-p)^{k-1}>k$ gives
\[
 \frac{d}{dv}g_{\EJR}^{(k)}(e^{-v/k})
 >\frac{k-1}{k(1-\eta_{\JR})}>1-\frac1k,
\]
proving \eqref{eq:eb-full-dense-slope}.
\end{proof}

Next, we characterize the penultimate-size gap
$g_{\EJR}^{(k-1)}=I_{\EJR}^{(k-1)}-I_{\JR}$ through the
full-size crossing $p_{\mathrm{full}}^{\EJR}$.

\begin{lemma}[The penultimate-size gap before the full-size crossing]
\label{lem:eb-penultimate-prefix}
Fix $k\ge3$ and $M\ge2$.
Exactly one of the following holds:
\begin{enumerate}
 \item The penultimate-size gap $g_{\EJR}^{(k-1)}(p)$ is strictly
       positive throughout $(0,p_{\mathrm{full}}^{\EJR}(k,M)]$.
       In this case,
       $p_{\mathrm{full}}^{\EJR}(k,M)<p_{\mathrm{pen}}^{\EJR}(k,M)$.
 \item There is a unique penultimate-size equality
       $p_{\mathrm{pen}}^{\EJR}(k,M)\in
       (1/2,p_{\mathrm{full}}^{\EJR}(k,M)]$
       on $(0,p_{\mathrm{full}}^{\EJR}(k,M)]$.
       Its derivative satisfies
       \[
        \bigl(g_{\EJR}^{(k-1)}\bigr)'
        (p_{\mathrm{pen}}^{\EJR}(k,M))<0.
       \]
       Moreover,
       \[
        g_{\EJR}^{(k-1)}(p)
        \begin{cases}
         >0,&0<p<p_{\mathrm{pen}}^{\EJR}(k,M),\\
         <0,&p_{\mathrm{pen}}^{\EJR}(k,M)<p
               \le p_{\mathrm{full}}^{\EJR}(k,M).
        \end{cases}
       \]
\end{enumerate}
Specifically, for $k\ge56$, only the first case occurs.
\end{lemma}
\begin{proof}
By \eqref{eq:eb-core-rate-comparison} and
\cref{prop:cb-first-rate-equality,thm:core-baseline-transition},
\[
 g_{\EJR}^{(k-1)}(p)>g_{\Core}^{(k-1)}(p)>0
 \qquad(0<p\le1/2),
\]
since $p_*^{\Core}>1/2$.

By \cref{ebnew:thm:attachment},
\[
 \left|\left\{
 p\in(1/2,p_{\mathrm{full}}^{\EJR}]:
 g_{\EJR}^{(k-1)}(p)=0
 \right\}\right|\le1.
\]
If this set is empty, continuity gives
\[
 g_{\EJR}^{(k-1)}(p)>0
 \qquad(0<p\le p_{\mathrm{full}}^{\EJR}),
\]
which is the first case.

Otherwise, its unique member is $p_{\mathrm{pen}}^{\EJR}$,
\cref{ebnew:thm:attachment} also gives
\[
 \bigl(g_{\EJR}^{(k-1)}\bigr)'
 (p_{\mathrm{pen}}^{\EJR})<0,
 \qquad
 g_{\EJR}^{(k-1)}(p)<0
 \quad
 (p_{\mathrm{pen}}^{\EJR}<p\le p_{\mathrm{full}}^{\EJR}).
\]
Continuity and the absence of any earlier zero also give
\[
 g_{\EJR}^{(k-1)}(p)>0
 \qquad(0<p<p_{\mathrm{pen}}^{\EJR}),
\]
which is the second case.

For $k\ge56$, \cref{lem:eb-eventual-positive-root-gap} gives
\[
 g_{\EJR}^{(k-1)}
 \bigl(p_{\mathrm{full}}^{\EJR}(k,M)\bigr)>0,
\]
which rules the second case out.
\end{proof}

The preceding lemmas describe the full-size and penultimate-size gaps.
We now exclude every smaller alternative size $t\le k-2$
through the full-size root. This reaches at least as far as
the earlier of the two candidate equalities.

\begin{lemma}[Smaller alternatives cannot cause the first rate equality]
\label{lem:eb-smaller-size-exclusion}
Fix $k\ge3$ and $M\ge2$.
Then
\[
 I_{\EJR}^{(t)}(p)>I_{\JR}(p)
 \qquad(2\le t\le k-2,\quad
        0<p\le p_{\mathrm{full}}^{\EJR}(k,M)).
\]
\end{lemma}
\begin{proof}
\Cref{ebhybrid:lem:finite}(1) covers $3\le k\le255$.
\Cref{ebhybrid:thm:tail} covers all $k\ge256$.
\end{proof}

\paragraph{The first rate equality.}
The results above identify the first density at which
an additional EJR mechanism reaches the JR rate.

\begin{proposition}[The first EJR/JR rate equality]
\label{prop:ejr-baseline-threshold-equation}
\label{prop:eb-first-rate-equality}
Fix $k\ge3$ and $M\ge2$, and put
\[
 p_{\min}^{\EJR}(k,M)
 :=\min\{p_{\mathrm{full}}^{\EJR}(k,M),
         p_{\mathrm{pen}}^{\EJR}(k,M)\}>\frac12.
\]
For every $0<p<p_{\min}^{\EJR}(k,M)$,
\[
 I_{\EJR}^{(t)}(p)>I_{\JR}(p)
 \qquad(2\le t\le k).
\]
At $p=p_{\min}^{\EJR}(k,M)$,
\[
 \min_{2\le t\le k}I_{\EJR}^{(t)}(p)=I_{\JR}(p),
\]
and only size $k-1$ or $k$ can attain this minimum.
Consequently, EJR and JR are RRE at every fixed density
$0<p<p_{\min}^{\EJR}(k,M)$.
\end{proposition}
\begin{proof}
\Cref{lem:eb-full-crossing,lem:eb-penultimate-prefix}
show that both the full-size and penultimate-size rates
strictly exceed JR below $p_{\min}^{\EJR}$, and that at least
one equals JR at $p_{\min}^{\EJR}$.
\Cref{lem:eb-smaller-size-exclusion} puts every smaller-size
rate strictly above JR through $p_{\min}^{\EJR}$.
This proves the asserted rate comparisons.
Below $p_{\min}^{\EJR}$, only JR mechanisms attain the
minimum EJR rejection rate.
\Cref{prop:dominant-mechanism-mass} therefore gives EJR/JR RRE.
\end{proof}

\paragraph{Separation at the first rate equality.}
At $p=p_{\min}^{\EJR}$, an EJR mechanism has the same
exponential decay rate as JR. We now compare their rejection
probabilities to show that RRE already fails at this density.

\begin{lemma}[Separation at the first EJR/JR rate equality]
\label{lem:eb-separation-at-equality}
Fix $k\ge3$, $M\ge2$, and $p=p_{\min}^{\EJR}(k,M)$.
If $p_{\min}^{\EJR}=p_{\mathrm{full}}^{\EJR}$, then
\[
 \Delta_{\EJR\mid\JR}(\mathcal D_{n,m,k,p})\longrightarrow1.
\]
If $p_{\min}^{\EJR}=p_{\mathrm{pen}}^{\EJR}
   <p_{\mathrm{full}}^{\EJR}$, then
\[
 0<\liminf_{n\to\infty}
       \Delta_{\EJR\mid\JR}(\mathcal D_{n,m,k,p})
 \le\limsup_{n\to\infty}
       \Delta_{\EJR\mid\JR}(\mathcal D_{n,m,k,p})<1.
\]
In either case, EJR and JR are not RRE at $p_{\min}^{\EJR}$.
\end{lemma}
\begin{proof}
Fix a size-$k$ committee $W$, put $I=I_{\JR}(p)$, and write
$f_{\EJR}$ and $f_{\JR}$ for the rejection probabilities.
By \cref{prop:eb-first-rate-equality}, only size $k-1$ or $k$
can have additional rate equal to $I$.
The finitely many JR mechanisms and \cref{lem:count-tail} give
\[
 f_{\JR}=\Theta(n^{-1/2}e^{-nI}).
\]

If $p_{\min}^{\EJR}=p_{\mathrm{full}}^{\EJR}$, choose an
alternative attaining the minimum full-size rate.
Its rejection event requires every voter to qualify and has
probability exactly $e^{-nI}$.
Since JR rejection implies EJR rejection,
\[
 0\le1-\Delta_{\EJR\mid\JR}
 =\frac{f_{\JR}}{f_{\EJR}}
 \le\frac{f_{\JR}}{e^{-nI}}
 =O(n^{-1/2})\longrightarrow0.
\]

Otherwise, $p_{\min}^{\EJR}=p_{\mathrm{pen}}^{\EJR}
<p_{\mathrm{full}}^{\EJR}$.
Put $\omega_n=n^{-1/2}e^{-nI}$.
All mechanisms of minimum rate now require fewer than all
voters, so \cref{lem:count-tail,prop:dominant-mechanism-mass} give
\[
 f_{\JR}=\Theta(\omega_n),\qquad
 f_{\EJR}=\Theta(\omega_n).
\]
Choose one minimum-rate penultimate mechanism and denote its
event by $E_n$. Then $\Prb(E_n)=\Theta(\omega_n)$.
Its required voter fraction $(k-1)/k$ differs from JR's
fraction $1/k$, so it is distinct from every JR mechanism.
The equal-rate intersection bound
\eqref{eq:shared-jr-merger:event-ratio} and a finite union bound give
\[
 \Prb(E_n\cap F_{\JR})=o(\omega_n).
\]
Since $E_n\subseteq F_{\EJR}$, it follows that
\[
 \Delta_{\EJR\mid\JR}
 \ge\frac{\Prb(E_n)-\Prb(E_n\cap F_{\JR})}{f_{\EJR}},
 \qquad
 1-\Delta_{\EJR\mid\JR}=\frac{f_{\JR}}{f_{\EJR}}.
\]
As in the proof of \cref{lem:cb-separation-at-equality},
the numerator and denominator of each ratio have order
$\Theta(\omega_n)$.
Both ratios are therefore bounded below by positive constants
for all sufficiently large $n$, proving the asserted bounds.
\end{proof}

\begin{remark}[Precise limits at a penultimate-size equality]
\label{rmk:ejr-baseline-boundary}
In the penultimate-first case, the additional rejection ratio
has limits strictly between zero and one along each residue
class of $n$ modulo $k$, but these limits are not all equal.
\Cref{prop:eb-first-equality-boundary-law} gives the precise
formulas.
\end{remark}

\paragraph{Separation persists above the first equality.}
The preceding rate comparisons also exclude a later return
to RRE after $p_{\min}^{\EJR}$.

\begin{proposition}[Separation above the first EJR/JR equality]
\label{prop:eb-separation-above-equality}
Fix $k\ge3$ and $M\ge2$.
For every $p_{\min}^{\EJR}(k,M)<p<1$,
\[
 \min\{I_{\EJR}^{(k-1)}(p),I_{\EJR}^{(k)}(p)\}<I_{\JR}(p).
\]
Consequently,
\[
 \Delta_{\EJR\mid\JR}(\mathcal D_{n,m,k,p})\longrightarrow1.
\]
\end{proposition}
\begin{proof}
For $p>p_{\mathrm{full}}^{\EJR}$,
\cref{lem:eb-full-crossing} gives
$I_{\EJR}^{(k)}(p)<I_{\JR}(p)$.
If $p_{\min}^{\EJR}<p_{\mathrm{full}}^{\EJR}$, then
$p_{\min}^{\EJR}=p_{\mathrm{pen}}^{\EJR}$, and
\cref{lem:eb-penultimate-prefix} gives
\[
 I_{\EJR}^{(k-1)}(p)<I_{\JR}(p)
 \qquad(p_{\min}^{\EJR}<p\le p_{\mathrm{full}}^{\EJR}).
\]
These intervals cover every $p>p_{\min}^{\EJR}$.
Thus the minimum EJR rejection rate is strictly below
the JR rate, and \cref{cor:dominant-rate-comparison}
completes the proof.
\end{proof}

\paragraph{A unique density transition.}
The preceding results give the complete E/B classification.
Outside the universal-agreement cases, the first rate equality
is also the unique boundary between RRE and non-RRE.

\begin{theorem}[Complete characterization of EJR/baseline RRE]
\label{thm:ejr-baseline-transition}
Under \cref{setup:ic}, fix $m>k\ge2$ and put $M=m-k$.
\begin{enumerate}
 \item If $k=2$ or $M=1$, then
 \[
  \Eblock\simeq_{m,k,p}\Bblock
  \qquad(0<p<1).
 \]
 \item If $k\ge3$ and $M\ge2$, the unique transition density is
 \begin{equation}\label{eq:ejr-baseline-two-root-threshold}
  p_*^{\EJR}(k,M)
  =p_{\min}^{\EJR}(k,M)
  =\min\{p_{\mathrm{full}}^{\EJR}(k,M),
         p_{\mathrm{pen}}^{\EJR}(k,M)\}>\frac12.
 \end{equation}
 In particular,
 \begin{equation}\label{eq:ejr-baseline-transition}
  \Eblock\simeq_{m,k,p}\Bblock
  \quad\Longleftrightarrow\quad
  0<p<p_{\min}^{\EJR}(k,M).
 \end{equation}
\end{enumerate}
\end{theorem}
\begin{proof}
\Cref{lem:eb-small-cases} gives universal agreement when
$k=2$ or $M=1$.
For the remaining dimensions,
\cref{prop:eb-first-rate-equality,lem:eb-separation-at-equality,prop:eb-separation-above-equality}
give agreement below $p_{\min}^{\EJR}$, separation at
$p_{\min}^{\EJR}$, and the limit above it.
\Cref{lem:eb-full-crossing,lem:eb-penultimate-prefix}
give $p_{\min}^{\EJR}>1/2$, and
\cref{lem:eb-penultimate-prefix} gives the simplification for $k\ge56$.
\Cref{thm:universal-baseline} transfers the EJR/JR
classification to the baseline class.
\end{proof}

\paragraph{Dependence on the outsider count.}
For a fixed committee size $k$, increasing the outsider count
$M$ can only make the first rate equality occur earlier.
Once $M\ge k$, every alternative size already permits the
maximum number of outsiders, so the threshold stops changing.

\begin{proposition}[Outsider monotonicity and saturation]
\label{prop:eb-outsider-dependence}
For every fixed $k\ge3$ and every integer $M\ge2$,
\[
 p_*^{\EJR}(k,M+1)
 \le p_*^{\EJR}(k,M).
\]
Moreover,
\begin{equation}\label{eq:ejr-baseline-threshold-saturation}
 p_*^{\EJR}(k,M)
 =p_*^{\EJR}(k,k)
 \qquad(M\ge k).
\end{equation}
\end{proposition}
\begin{proof}
By \cref{lem:eb-size-reduction}, increasing $M$ cannot decrease
$r_t=\min(t,M)$ or the qualifying probability. Thus
\[
 \eta_{\EJR}^{(t)}(p;M+1)\ge\eta_{\EJR}^{(t)}(p;M),
 \qquad
 I_{\EJR}^{(t)}(p;M+1)\le I_{\EJR}^{(t)}(p;M).
\]
The rate inequality uses the monotonicity of binary KL
in its second argument below the required voter fraction,
as ensured by \cref{prop:mechanism-rare-regime}.
At $p=p_*^{\EJR}(k,M)$, some additional size has rate equal
to JR. Its rate with $M+1$ outsiders is therefore at most JR.
By \cref{prop:eb-first-rate-equality,thm:ejr-baseline-transition},
$p_*^{\EJR}(k,M+1)\le p_*^{\EJR}(k,M)$.

When $M\ge k$, we have $r_t=t$ for every $t\le k$.
All reduced probabilities and rates are therefore independent
of $M$, as is their first equality with JR.
\end{proof}

\paragraph{The threshold for large committees.}

\begin{proposition}[The scale of the EJR threshold]
\label{prop:ejr-baseline-threshold-scale}
For every fixed $M\ge2$, as $k\to\infty$,
\begin{equation}\label{eq:ejr-baseline-fixed-pool-scale}
 p_*^{\EJR}(k,M) 
 =1-\frac{\log M}{k}+O_M\!\left(\frac{\log k}{k^2}\right).
\end{equation}
For $M\ge k$, as $k\to\infty$,
\begin{equation}\label{eq:ejr-baseline-saturated-scale}
 p_*^{\EJR}(k,M) = p_*^{\EJR}(k,k)
 =1-\frac{w_k}{k}+O\!\left(\frac{(\log k)^2}{k^2}\right),
 \qquad w_ke^{w_k}=k,\quad w_k>0.
\end{equation}
\end{proposition}
\begin{proof}
For sufficiently large $k$, \cref{lem:eb-penultimate-prefix}
shows that the threshold is the full-size root $p_{\mathrm{full}}^{\EJR}$.
Put
\[
 v=-k\log p,\qquad
 V_k(v):=g_{\EJR}^{(k)}(e^{-v/k}),\qquad
 v_*:=-k\log p_*^{\EJR}(k,M).
\]
Thus $V_k(v_*)=0$.
By \eqref{eq:eb-full-dense-slope},
$V_k'(v)>1-\frac1k$ on the dense interval containing the root.
Consequently, for any comparison point $v_0$ in this interval,
the mean value theorem gives
\begin{equation}\label{eq:eb-scale-root-error}
 |v_*-v_0|
 \le\frac{|V_k(v_0)|}{1-1/k}.
\end{equation}
It therefore suffices to find a point where the gap is small.
Write $r=\min(k,M)$ and
\[
 S_r(p)=\frac{1-p^r}{1-p}
       =\sum_{j=0}^{r-1}p^j.
\]
For $v=O(\log k)$, the exact gap formula
\eqref{eq:eb-full-gap} gives
\begin{equation}\label{eq:eb-scale-rescaled-gap}
 V_k(v)
 =v-\log S_r(e^{-v/k})
  +O\!\left(\frac{\log k}{k}\right).
\end{equation}

Fix $M\ge2$.
For large $k$, we have $r=M$.
Choose $v_0=\log M$.
Since $M$ is fixed,
\[
 S_M(e^{-v_0/k})
 =\sum_{j=0}^{M-1}e^{-jv_0/k}
 =M+O_M(k^{-1}).
\]
Substituting into \eqref{eq:eb-scale-rescaled-gap} gives
$V_k(\log M)
 =O_M\!\left(\frac{\log k}{k}\right)$.
The root estimate \eqref{eq:eb-scale-root-error} therefore yields
$ v_*=\log M+O_M\!\left(\frac{\log k}{k}\right)$.
Finally,
\[
 p_*^{\EJR}=e^{-v_*/k}
 =1-\frac{v_*}{k}+O_M(k^{-2})
 =1-\frac{\log M}{k}
  +O_M\!\left(\frac{\log k}{k^2}\right),
\]
proving \eqref{eq:ejr-baseline-fixed-pool-scale}.

For $M\ge k$, saturation gives
$p_*^{\EJR}(k,M)=p_*^{\EJR}(k,k)$ and $r=k$.
Choose $v_0=w_k$, where $w_ke^{w_k}=k$.
Then
\[
 e^{-w_k}=\frac{w_k}{k},\qquad w_k=O(\log k),
\]
and hence
\[
 \begin{aligned}
 S_k(e^{-w_k/k})
 &=\frac{1-e^{-w_k}}{1-e^{-w_k/k}}\\
 &=\frac{1-w_k/k}{(w_k/k)[1+O(w_k/k)]}\\
 &=\frac{k}{w_k}[1+O(w_k/k)].
 \end{aligned}
\]
Since $\log(k/w_k)=w_k$, we obtain
\[
 \log S_k(e^{-w_k/k})
 =w_k+O(w_k/k).
\]
Thus \cref{eq:eb-scale-rescaled-gap,eq:eb-scale-root-error} give
\[
 V_k(w_k)=O\!\left(\frac{\log k}{k}\right),
 \qquad
 v_*=w_k+O\!\left(\frac{\log k}{k}\right).
\]
Expanding back to density,
\[
 \begin{aligned}
 p_*^{\EJR}
 &=e^{-v_*/k}\\
 &=1-\frac{v_*}{k}
   +O\!\left(\frac{v_*^2}{k^2}\right)\\
 &=1-\frac{w_k}{k}
   +O\!\left(\frac{(\log k)^2}{k^2}\right),
 \end{aligned}
\]
which proves \eqref{eq:ejr-baseline-saturated-scale}.
\end{proof}

\subsection{FJR versus EJR: \texorpdfstring{$\Fblock/\Eblock$}{F/E}}
\label{sec:fjr-ejr}

Here, we compare $\Fblock=\{\FJR\}$ with $\Eblock=\{\EJR\}$.
We first recall their rejection mechanisms from
\cref{eq:mechanism-family-ejr,eq:mechanism-family-fjr}.

Fix a size-$k$ committee $W$.
An FJR mechanism specifies an alternative $T\subseteq C$ of
size $t\le k$ and a level $1\le\beta\le t$.
A voter qualifies when they approve at least $\beta$
candidates in $T$ but fewer than $\beta$ winners.
Writing $\ApprovalPattern(S)=\sum_{c\in S}x_c$ for an approval pattern
$\ApprovalPattern\in\{0,1\}^m$, its qualifying set is
\[
 H_{T,\beta}
 :=\{\ApprovalPattern:\ApprovalPattern(W)<\beta\le \ApprovalPattern(T)\}.
\]
The mechanism rejects when at least $\lceil nt/k\rceil$
voters qualify.
Its single-voter qualifying probability and exponential decay
rate are therefore
\[
 \eta_{\FJR}^{(T,\beta)}(p)
 :=\Prb_{\ApprovalPattern\sim\mathrm{IC}(m,p)}[\ApprovalPattern\in H_{T,\beta}],
 \qquad
 I_{\FJR}^{(T,\beta)}(p)
 :=D\!\left(\frac tk\middle\|
             \eta_{\FJR}^{(T,\beta)}(p)\right).
\]

For $r_t:=\min(t,M)$ and an alternative $T$ with
$|T|=t$ and $|T\setminus W|=r_t$, we write
\[
 \eta_{\FJR}^{(t,\beta)}(p):=\eta_{\FJR}^{(T,\beta)}(p),\qquad
 I_{\FJR}^{(t,\beta)}(p):=I_{\FJR}^{(T,\beta)}(p).
\]
This notation will be justified in \cref{lem:fe-mechanism-reduction}.

\paragraph{Roadmap.}
We first settle the elementary cases with all-density RRE in \cref{lem:fe-small-cases},
and identify the most likely FJR mechanisms for each alternative
size and level in \cref{lem:fe-mechanism-reduction}.
We then compare the additional FJR levels with EJR to find
a density $p_+^{\mathrm{FE}}$ above which RRE always holds
(\cref{lem:fe-terminal-comparison}).

Next, we identify the exact dimension domain
$\mathcal S_{\mathrm{FE}}$ where separation occurs.
On this domain, alternatives smaller than the committee cannot determine the transition (\cref{prop:fe-partial-bridge}).
Outside this domain, FJR and EJR are RRE at every density (\cref{prop:fe-complement}).

It remains to compare full-size FJR with JR.
Their rates cross exactly once, at a density
$p_-^{\mathrm{FE}}<p_+^{\mathrm{FE}}$ (\cref{lem:fe-full-crossing}).
This gives agreement below $p_-^{\mathrm{FE}}$, separation
between the two boundaries, and reunion above $p_+^{\mathrm{FE}}$ (\cref{prop:fe-window-cover}).
We further show the separation on both boundaries (\cref{prop:fe-boundary-laws}).
Finally, \cref{thm:fjr-ejr-transition} collects the classification.
We then derive the boundary scales for large committees in
\cref{prop:fjr-ejr-threshold-scale}.
Finally, we order all the transition thresholds in
\cref{prop:departure-threshold-order}.

\paragraph{Universal equivalence at size two or with at most two outsiders.}
We first settle the trivial cases in which the axioms agree at every density.

\begin{lemma}[Universal agreement at size two or with at most two outsiders]
\label{lem:fe-small-cases}
Under \cref{setup:ic}, if $k=2$ or $M=m-k\le2$, then
$\Fblock\simeq_{m,k,p}\Eblock$ for every $p\in(0,1)$.
\end{lemma}
\begin{proof}
A genuine extra level requires $2\le\beta<t\le k$, so none
exists when $k=2$.
For $M\le2$, \cref{fer:thm:M2main} gives
\[
 I_{\FJR}^{(t,\beta)}(p)>I_{\JR}(p)\ge I_{\EJR}(p)
 \qquad(2\le\beta<t\le k).
\]
Since there are finitely many additional mechanisms,
$I_{\mathrm{extra}}(p)>I_{\EJR}(p)$.
By \cref{lem:count-tail,prop:dominant-mechanism-mass}, FJR and EJR are RRE.
\end{proof}

\paragraph{One FJR rate for each alternative size and level.}
\begin{lemma}[Reduction of FJR mechanisms]
\label{lem:fe-mechanism-reduction}
Under \cref{setup:ic}, fix a size-$k$ committee $W$.
For every $1\le\beta\le t\le k$, put $r_t=\min(t,M)$.
Then
\[
 \eta_{\FJR}^{(t,\beta)}(p)
 :=\max_{\substack{T\subseteq C\\|T|=t}}
   \eta_{\FJR}^{(T,\beta)}(p)
\]
has the maximum attained when an alternative $T$ satisfies $|T\setminus W|=r_t$.

Consequently,
\[
 I_{\FJR}^{(t,\beta)}(p)
 =\min_{\substack{T\subseteq C,\;|T|=t\\
                  H_{T,\beta}\ne\varnothing}}
   I_{\FJR}^{(T,\beta)}(p)
 =D\!\left(\frac tk\middle\|
              \eta_{\FJR}^{(t,\beta)}(p)\right).
\]

At level $\beta=t$,
\[
 \eta_{\FJR}^{(t,t)}=\eta_{\EJR}^{(t)},\qquad
 I_{\FJR}^{(t,t)}=I_{\EJR}^{(t)}
 \qquad(2\le t\le k).
\]
Every level-one rejection implies JR rejection.
Thus only $2\le\beta<t\le k$ can add rejection beyond EJR,
and the two minimum rates are
\begin{equation}\label{eq:fe-shared-and-extra-rates}
 \begin{aligned}
 I_{\EJR}(p)
 &=\min\left\{I_{\JR}(p),
              \min_{2\le t\le k}I_{\EJR}^{(t)}(p)\right\},\\
 I_{\mathrm{extra}}(p)
 &=\min_{2\le\beta<t\le k}I_{\FJR}^{(t,\beta)}(p),
 \end{aligned}
\end{equation}
with an empty minimum equal to infinity.
Specifically,
\begin{equation}\label{eq:fe-rate-comparison}
 \begin{aligned}
 I_{\mathrm{extra}}(p)>I_{\EJR}(p)
 &\ \Longrightarrow\
 \Fblock\simeq_{m,k,p}\Eblock,\\
 I_{\mathrm{extra}}(p)<I_{\EJR}(p)
 &\ \Longrightarrow\
 \frac{f_{\EJR}(n,m,k,p)}{f_{\FJR}(n,m,k,p)}
 \longrightarrow0.
 \end{aligned}
\end{equation}
\end{lemma}
\begin{proof}
The reduced probability formula are proved in
\cref{lem:fe-mechanism-reduction-support}.
\Cref{lem:count-tail,prop:dominant-mechanism-mass}
then give the stated comparisons between the rates in \eqref{eq:fe-rate-comparison}.
\end{proof}

\paragraph{The full-size level comparison and eventual reunion.}
For a full-size alternative ($t=k$), put $r=\min(k,M)$.
Let $X,Y\sim\operatorname{Bin}(r,p)$ and
$Z\sim\operatorname{Bin}(k-r,p)$ be independent.
These count approvals among the outsiders, omitted winners,
and shared winners, respectively. Thus
\begin{equation}\label{eq:fjr-full-voter-probability}
 \begin{aligned}
 \eta_{\FJR}^{(k,\beta)}(p)
 &=\Prb[Y+Z<\beta\le X+Z],\\
 Q_*(p)&=\max_{2\le\beta\le k}\eta_{\FJR}^{(k,\beta)}(p).
 \end{aligned}
\end{equation}
In particular,
\[
 \eta_{\FJR}^{(k,k)}(p)
 =\eta_{\EJR}^{(k)}(p)=p^k(1-p^r).
\]
The maximum $Q_*$ includes this shared EJR level.
Since full-size mechanisms require every voter to qualify,
their minimum exponential decay rate is
\begin{equation}\label{eq:fe-full-minimum-rate}
     I_*(p):=\min_{2\le\beta\le k}I_{\FJR}^{(k,\beta)}(p)
     =-\log Q_*(p).
\end{equation}

\begin{lemma}[The full-size level comparison and dense reunion]
\label{lem:fe-terminal-comparison}
For $k\ge3$ and $M\ge2$, put $r=\min(k,M)$.
Define $p_+^{\mathrm{FE}}(k,M)$ as the unique solution in $(0,1)$ of
\begin{equation}\label{eq:fjr-ejr-upper-root}
 p^{r-1}\{r^2+(k-r^2+r)p\}=k.
\end{equation}
The following rate comparisons hold:
\begin{enumerate}
 \item Below the comparison density, full-size FJR at level
 $k-1$ has a smaller rate than full-size EJR:
 \begin{equation}\label{eq:fe-before-upper}
  I_{\FJR}^{(k,k-1)}(p)<I_{\EJR}^{(k)}(p)
  \qquad(0<p<p_+^{\mathrm{FE}}(k,M)).
 \end{equation} 

 \item At $p=p_+^{\mathrm{FE}}(k,M)$, exactly the full-size
 levels $k$ and $k-1$ attain the minimum full-size rate:
 \begin{equation}\label{eq:fe-upper-full-tie}
  \begin{aligned}
   I_{\FJR}^{(k,k-1)}(p)&=I_{\EJR}^{(k)}(p)=I_*(p),\\
   I_{\FJR}^{(k,\beta)}(p)&>I_*(p)
   \qquad(2\le\beta\le k-2).
  \end{aligned}
 \end{equation}

 \item At the same density, every partial-size extra mechanism
 has a larger rate than EJR of its own size:
 \begin{equation}\label{eq:fe-upper-partial-gap}
  I_{\FJR}^{(t,\beta)}(p)>I_{\EJR}^{(t)}(p)\ge I_{\EJR}(p)
  \qquad(2\le\beta<t<k).
 \end{equation}

 \item Above the comparison density, this strict comparison
 holds for every extra mechanism:
 \begin{equation}\label{eq:fe-above-upper-gap}
  I_{\FJR}^{(t,\beta)}(p)>I_{\EJR}^{(t)}(p)\ge I_{\EJR}(p)
  \qquad
  \bigl(p_+^{\mathrm{FE}}(k,M)<p<1,\ 
        2\le\beta<t\le k\bigr).
 \end{equation}
 Consequently, FJR and EJR are RRE at every fixed
 $p>p_+^{\mathrm{FE}}(k,M)$.
\end{enumerate}
Moreover,
\begin{equation}\label{eq:fe-plus-bounds}
 \begin{aligned}
  p_+^{\mathrm{FE}}(k,M)&<1-\frac1k &&(k\ge3),\\
  p_+^{\mathrm{FE}}(k,M)&>\frac{3k}{3k+4}>\frac34 &&(k\ge8).
 \end{aligned}
\end{equation}
\end{lemma}
\begin{proof}
For each alternative size $2\le t\le k$, define the ratio
\[
 R_t(p):=\frac{\eta_{\FJR}^{(t,t-1)}(p)}
                  {\eta_{\EJR}^{(t)}(p)}.
\]

\emph{Step 1: locate the comparison density and prove
\eqref{eq:fe-before-upper}.}
Direct calculation gives
\[
 R_k(p)-1
 =\frac{(1-p)p^{r-1}}{1-p^r}
 \left[
 -r+r(k-r)\frac{1-p}{p}
 +k\sum_{v=2}^r\binom rv
       \left(\frac{1-p}{p}\right)^v
 \right].
\]
Since $(1-p)/p$ strictly decreases with $p$, the expression
in brackets (i.e., $-r+r(k-r)\frac{1-p}{p}
 +k\sum_{v=2}^r\binom rv
       \left(\frac{1-p}{p}\right)^v$) strictly decreases from infinity to $-r$ as
$p$ increases from zero to one.
It therefore has exactly one zero.
Rearranging its zero equation gives
\eqref{eq:fjr-ejr-upper-root}, so
\[
 R_k(p)
 \begin{cases}
 >1,&p<p_+^{\mathrm{FE}}(k,M),\\
 =1,&p=p_+^{\mathrm{FE}}(k,M),\\
 <1,&p>p_+^{\mathrm{FE}}(k,M).
 \end{cases}
\]
Below the root, therefore,
$\eta_{\FJR}^{(k,k-1)}(p)>\eta_{\EJR}^{(k)}(p)$.
Since full-size rates are negative logarithms of the
qualifying probabilities,
\[
 I_{\FJR}^{(k,k-1)}(p)
 =-\log\eta_{\FJR}^{(k,k-1)}(p)
 <-\log\eta_{\EJR}^{(k)}(p)
 =I_{\EJR}^{(k)}(p),
\]
proving \eqref{eq:fe-before-upper}.

\emph{Step 2: prove the full-size tie
\eqref{eq:fe-upper-full-tie}.}
At the root, $R_k=1$, so levels $k$ and $k-1$
have the same qualifying probability.
For $k\ge3$ and $r\ge2$, \cref{fer:lem:LC} gives
\[
 \bigl(\eta_{\FJR}^{(k,k-1)}(p)\bigr)^2
 >\eta_{\EJR}^{(k)}(p)\eta_{\FJR}^{(k,k-2)}(p).
\]
Substituting the equality above shows that
$\eta_{\FJR}^{(k,k-2)}(p)<\eta_{\FJR}^{(k,k-1)}(p)$.
\Cref{fer:lem:LC} also gives 
\[
 \frac{\eta_{\FJR}^{(k,\beta)}(p)}
      {\eta_{\FJR}^{(k,\beta+1)}(p)}
 \le
 \frac{\eta_{\FJR}^{(k,k-2)}(p)}
      {\eta_{\FJR}^{(k,k-1)}(p)}
 <1
 \qquad(2\le\beta\le k-2).
\]
Hence, 
\[
 Q_*(p)=\eta_{\EJR}^{(k)}(p)
 =\eta_{\FJR}^{(k,k-1)}(p)
 >\eta_{\FJR}^{(k,\beta)}(p)
 \qquad(2\le\beta\le k-2).
\]
Again, full-size rates are negative logarithms of the
qualifying probabilities, proving \eqref{eq:fe-upper-full-tie}.

\emph{Step 3: prove the partial-size comparison
\eqref{eq:fe-upper-partial-gap}.}
At the root, \cref{fer:lem:Rmonotone} gives
$R_t<R_k=1$ for every $2\le t<k$.
The decreasing-ratio bound \eqref{fer:eq:geometric} in
\cref{fer:lem:LC} therefore gives
\[
 \frac{\eta_{\FJR}^{(t,\beta)}}
      {\eta_{\EJR}^{(t)}}
 \le R_t^{\,t-\beta}<1
 \qquad(2\le\beta<t<k).
\]
Both mechanisms require the same voter fraction $t/k$,
and their qualifying probabilities lie below it by
\cref{prop:mechanism-rare-regime}.
Since $D(t/k\|\eta)$ strictly decreases with $\eta<t/k$,
this proves \eqref{eq:fe-upper-partial-gap}.

\emph{Step 4: prove the comparison above the root
\eqref{eq:fe-above-upper-gap}.}
For $p>p_+^{\mathrm{FE}}(k,M)$, we have $R_k<1$.
By \cref{fer:lem:Rmonotone}, $R_t<R_k<1$ for every $2\le t<k$.
Thus \eqref{fer:eq:geometric} in
\cref{fer:lem:LC} and the same KL monotonicity
apply at every size, giving
\[
 I_{\FJR}^{(t,\beta)}(p)>I_{\EJR}^{(t)}(p)
 \ge I_{\EJR}(p)
 \qquad(2\le\beta<t\le k).
\]
The displayed comparison uses alternatives with $\min(t,M)$
outsiders. By \cref{lem:fe-mechanism-reduction}, alternatives
of the same size and level with fewer outsiders have smaller
qualifying probabilities and hence larger rates.
Thus the comparison holds for every extra FJR mechanism.

Finally, \cref{fer:lem:rootbounds} gives the two odds bounds
with their respective committee-size ranges:
\[
 \begin{aligned}
  \frac{1-p_+^{\mathrm{FE}}(k,M)}{p_+^{\mathrm{FE}}(k,M)}
  &>\frac1{k-1} &&(k\ge3),\\
  \frac{1-p_+^{\mathrm{FE}}(k,M)}{p_+^{\mathrm{FE}}(k,M)}
  &<\frac4{3k} &&(k\ge8).
 \end{aligned}
\]
Rearranging the first gives $p_+^{\mathrm{FE}}(k,M)<1-1/k$.
Rearranging the second gives $p_+^{\mathrm{FE}}(k,M)>3k/(3k+4)$,
which is greater than $3/4$ for $k\ge8$.
This proves \eqref{eq:fe-plus-bounds}.
\end{proof}

\paragraph{Partial sizes cannot determine separation.}
We can now assume $k\ge3$ and $M\ge3$, and put $r=\min(k,M)$.
Define the following domain:
\begin{equation}\label{eq:fe-candidate-domain}
\begin{split}
 \mathcal S_{\mathrm{FE}}={}&\{(k,3):k\ge80\}\cup\{(k,4):k\ge20\}
 \cup\{(k,5):k\ge13\}\cup\{(k,6):k\ge11\}\\
 &\cup\{(k,7):k\ge9\}\cup\{(k,r):k\ge r\ge8\}.
\end{split}
\end{equation}
We shall show that FJR and EJR admit a separating density
exactly when $(k,r)\in\mathcal S_{\mathrm{FE}}$.
Before proving this classification, we compare partial-size rates with JR and the best full-size rate on this domain.

\begin{proposition}[Partial size cannot determine separation]
\label{prop:fe-partial-bridge}
Fix $k,M$ with $(k,r)\in\mathcal S_{\mathrm{FE}}$, where
$r=\min(k,M)$.
For every $0<p\le p_+^{\mathrm{FE}}(k,M)$,
\begin{equation}\label{eq:fe-partial-bridge}
 I_{\FJR}^{(t,\beta)}(p)>\min\{I_{\JR}(p),I_*(p)\}
 \qquad(2\le\beta\le t<k),
\end{equation}
where $I_*(p)$ is the minimum full-size rate defined in
\eqref{eq:fe-full-minimum-rate}.
\end{proposition}
\begin{proof}
\Cref{few:thm:absolute} covers $k\ge256$.
\Cref{few:cert:finite} covers the remaining $(k,r)$ pairs in $\mathcal S_{\mathrm{FE}}$.
\end{proof}

\paragraph{The separable domain.}
We now prove that $\mathcal S_{\mathrm{FE}}$ contains exactly
the dimension pairs for which FJR and EJR separate at some density.

\begin{lemma}[The separable domain]
\label{prop:fe-complement}
Fix $k\ge3$ and $M\ge3$, and put $r=\min(k,M)$.
FJR and EJR are RRE at every fixed density $p\in(0,1)$
if and only if $(k,r)\notin\mathcal S_{\mathrm{FE}}$.
Equivalently, some density separates them if and only if
$(k,r)\in\mathcal S_{\mathrm{FE}}$.
\end{lemma}
\begin{proof}
\emph{Separation inside $\mathcal S_{\mathrm{FE}}$.}
By \cref{lem:fe-separation-on-domain}, every pair in this domain
admits a nonempty interval immediately below
$p_+^{\mathrm{FE}}(k,M)$ on which
$I_{\FJR}^{(k,k-1)}(p)<I_{\EJR}(p)$.
Thus FJR and EJR are not RRE at these densities.

\emph{All-density agreement outside $\mathcal S_{\mathrm{FE}}$.}
For $k=3$, \cref{an128:prop:k3} shows that the only reduced
extra level, $(t,\beta)=(3,2)$, has rate strictly above
$I_{\JR}\ge I_{\EJR}$ at every density. Hence FJR and EJR are RRE for $k = 3$.

For $k\ge4$, the pairs outside $\mathcal S_{\mathrm{FE}}$ are exactly
\[
 \begin{array}{c|ccccc}
 r&3&4&5&6&7\\\hline
 k&4\le k \le 79&4 \le k \le 19&5\le k \le12&6\le k \le10&7 \le k \le 8.
 \end{array}
\]
There are 107 such pairs. 
Fix one of these pairs $(k,r)$ and a reduced extra FJR mechanism
of size $t$ and level $\beta$, with $2\le\beta<t\le k$.
We compare its rate $I_{\FJR}^{(t,\beta)}(p)$ with the
minimum EJR rate $I_{\EJR}(p)$ in three density ranges:
\begin{itemize}
 \item For $0<p\le1/(k+1)$, \cref{few:lem:JR} gives
 \[
  I_{\FJR}^{(t,\beta)}(p)>I_{\JR}(p)\ge I_{\EJR}(p).
 \]
 \item For $1/(k+1)\le p\le1-1/k$,
 \cref{fewnew:cert:nonsep} gives
 \[
  I_{\FJR}^{(t,\beta)}(p)
  >\min\{I_{\JR}(p),I_{\EJR}^{(k)}(p)\}
  \ge I_{\EJR}(p).
 \]
 \item For $1-1/k\le p<1$, \cref{lem:fe-terminal-comparison} gives
 \[
  I_{\FJR}^{(t,\beta)}(p)>I_{\EJR}^{(t)}(p)\ge I_{\EJR}(p),
 \]
 since $p_+^{\mathrm{FE}}(k,M)<1-1/k$.
\end{itemize}
Thus every reduced extra rate strictly exceeds $I_{\EJR}$.
By \cref{lem:fe-mechanism-reduction}, the same holds for alternatives with fewer outsiders. 
Hence, $I_{\mathrm{extra}}>I_{\EJR}$ and FJR and EJR are RRE for all these $(k,r)$ pairs.

Finally, $\min(t,M)=\min(t,r)$ for every $t\le k$.
The reduced rate comparisons therefore cover every actual $M$ with $\min(k,M)=r$.
\end{proof}

\paragraph{A unique full-size/JR crossing.}
We now fix $(k,r)\in\mathcal S_{\mathrm{FE}}$, where $r=\min(k,M)$.
For $0<p\le p_+^{\mathrm{FE}}(k,M)$, 
\cref{prop:fe-partial-bridge} leaves only JR and the full-size FJR levels as possible minimum-rate mechanisms.
Define their rate gap by
\begin{equation}\label{eq:fe-full-rate-gap}
 g_{\mathrm{full}}^{\mathrm{FE}}(p)
 :=I_*(p)-I_{\JR}(p)=-\log Q_*(p)-I_{\JR}(p),
\end{equation}
with $I_*$ defined in \eqref{eq:fe-full-minimum-rate}.
We first locate its unique zero $p_-^{\mathrm{FE}}(k,M)$, then show that $p_-^{\mathrm{FE}}(k,M)< p_+^{\mathrm{FE}}(k,M)$.

\begin{lemma}[A unique full-size/JR rate equality\ \certificatebadge]
\label{lem:fe-full-crossing}
\label{lem:fe-terminal-jr}
\label{prop:fjr-ejr-threshold-equations}
Fix $k,M$ with $(k,\min(k,M))\in\mathcal S_{\mathrm{FE}}$.
The rate gap $g_{\mathrm{full}}^{\mathrm{FE}}$ 
is strictly positive on $(0,3/4]$ and strictly decreasing on $[3/4,1)$.
It has a unique zero $p_-^{\mathrm{FE}}(k,M)\in(3/4,1)$, given by
\begin{equation}\label{eq:fjr-ejr-lower-root}
 I_*(p)=-\log Q_*(p)=D\!\left(1/k\middle\|p(1-p)^k\right).
\end{equation}
In particular,
\[
 g_{\mathrm{full}}^{\mathrm{FE}}(p)
 \begin{cases}
 >0,&0<p<p_-^{\mathrm{FE}}(k,M),\\
 =0,&p=p_-^{\mathrm{FE}}(k,M),\\
 <0,&p_-^{\mathrm{FE}}(k,M)<p<1.
 \end{cases}
\]
Moreover,
\begin{equation}\label{eq:fe-pminus-plus-order}
    \frac34<p_-^{\mathrm{FE}}(k,M)<p_+^{\mathrm{FE}}(k,M)<1.
\end{equation}
\end{lemma}
\begin{proof}
\Cref{fewstage:lem:endpoint-signs} gives strict positivity on
$(0,3/4]$ and a negative limit as $p\uparrow1$.
The gap is continuous, since it is the minimum of finitely many continuous level rates minus $I_{\JR}$.
The intermediate value theorem therefore gives a zero in $(3/4,1)$.
By \cref{feedit:prop:strong-monotonicity}, the gap strictly
decreases on $[3/4,1)$, so this zero is unique and the asserted signs hold on either side.
Using \eqref{eq:fe-full-minimum-rate} and the definition of
$I_{\JR}$ yields \eqref{eq:fjr-ejr-lower-root}.

At $p=p_+^{\mathrm{FE}}(k,M)$,
\eqref{eq:fe-upper-full-tie} in
\cref{lem:fe-terminal-comparison} gives
$I_*(p)=I_{\EJR}^{(k)}(p)$, while
\cref{fewnew:lem:terminal-JR} gives
$I_{\EJR}^{(k)}(p)<I_{\JR}(p)$.
Therefore, $g_{\mathrm{full}}^{\mathrm{FE}}(p_+^{\mathrm{FE}}(k,M)) < 0$,
and thus $p_+^{\mathrm{FE}} > p_-^{\mathrm{FE}}$.
Together with $3/4 < p_-^{\mathrm{FE}} < 1$, this proves
\eqref{eq:fe-pminus-plus-order}.
\end{proof}

\paragraph{Agreement, separation, and reunion.}
We can now describe what happens as density increases:
FJR and EJR agree below $p_-^{\mathrm{FE}}$, separate between
the two crossings, and agree again above $p_+^{\mathrm{FE}}$.

\begin{proposition}[Agreement, separation, and reunion]
\label{prop:fe-window-cover}
Fix $k,M$ with $(k,\min(k,M))\in\mathcal S_{\mathrm{FE}}$. We have
\[
 \begin{array}{c|c|c}
 \text{Density}&\text{Rate comparison}&
 \displaystyle\lim_{n\to\infty}f_{\EJR}/f_{\FJR}\\\hline
 0<p<p_-^{\mathrm{FE}}&I_{\EJR}=I_{\JR}<I_{\mathrm{extra}}&1\\
 p_-^{\mathrm{FE}}<p<p_+^{\mathrm{FE}}&I_{\mathrm{extra}}=I_*<I_{\EJR}&0\\
 p_+^{\mathrm{FE}}<p<1&I_{\EJR}<I_{\mathrm{extra}}&1.
 \end{array}
\]
At $p=p_-^{\mathrm{FE}}$, we have
\[
 I_{\EJR}(p)=I_{\JR}(p)=I_*(p)
 =\min_{2\le\beta<k}I_{\FJR}^{(k,\beta)}(p),
 \qquad
 I_{\EJR}^{(t)}(p)>I_{\JR}(p)
 \quad(2\le t\le k).
\]
At $p=p_+^{\mathrm{FE}}$, we have
\[
 \begin{aligned}
 I_{\EJR}(p)=I_*(p)
 &=I_{\FJR}^{(k,k)}(p)=I_{\FJR}^{(k,k-1)}(p),\\
 I_{\JR}(p)&>I_*(p),\\
 I_{\FJR}^{(t,\beta)}(p)&>I_*(p)
 &&(2\le\beta\le t<k),\\
 I_{\FJR}^{(k,\beta)}(p)&>I_*(p)
 &&(2\le\beta\le k-2).
 \end{aligned}
\]
\end{proposition}
\begin{proof}
Combining \cref{prop:fe-partial-bridge,lem:fe-full-crossing,lem:fe-mechanism-reduction,lem:fe-terminal-comparison} establishes the results.

\end{proof}

\paragraph{Separation at the two rate equalities.}
We now look at the two rate equalities $p_-^{\mathrm{FE}}(k,M)$ and $p_+^{\mathrm{FE}}(k,M)$.

\begin{proposition}[Rejection probabilities at the two boundaries]
\label{prop:fe-boundary-laws}
Fix $k,M$ with $(k,\min(k,M))\in\mathcal S_{\mathrm{FE}}$.
Then
\[
 \frac{f_{\EJR}(n,m,k,p)}{f_{\FJR}(n,m,k,p)}
 \longrightarrow
 \begin{cases}
 0,&p=p_-^{\mathrm{FE}}(k,M),\\
 1/2,&p=p_+^{\mathrm{FE}}(k,M).
 \end{cases}
\]
\end{proposition}
\begin{proof}
Fix a size-$k$ committee $W$, and put $r=\min(k,M)$.

\emph{The lower boundary.}
By \cref{prop:fe-window-cover}, only JR mechanisms attain the
minimum EJR rate. Writing $I=I_{\JR}(p_-^{\mathrm{FE}})$,
\cref{lem:count-tail,prop:dominant-mechanism-mass} give
\[
 f_{\EJR}=\Theta(n^{-1/2}e^{-nI}).
\]
An extra full-size FJR mechanism also has rate $I$, but requires
every voter to qualify. Its event has probability exactly $e^{-nI}$.
Consequently,
\[
 0\le\frac{f_{\EJR}}{f_{\FJR}}
 \le\frac{f_{\EJR}}{e^{-nI}}
 =O(n^{-1/2})\longrightarrow0.
\]

\emph{The upper boundary.}
Put $p=p_+^{\mathrm{FE}}(k,M)$ and
$Q=\eta_{\EJR}^{(k)}(p)=\eta_{\FJR}^{(k,k-1)}(p)$.
By \cref{prop:fe-window-cover}, only these two reduced
full-size levels attain the minimum FJR rate.
At each level there are exactly
\begin{equation}\label{fer:eq:multiplicity}
 \mathsf m=\binom{k}{r}\binom{M}{r}
\end{equation}
mechanisms: choose the $r$ omitted winners and the $r$ inserted
outsiders. Each associated event has probability $Q^n$.

We check that all $2\mathsf m$ qualifying sets are distinct.
For a full-size alternative $T$ at level $\beta\in\{k-1,k\}$,
the qualifying approval patterns of minimum cardinality are
precisely the $\beta$-subsets of $T$ containing an outsider.
Their cardinality recovers $\beta$, and their union recovers $T$.
Indeed, every candidate of $T$ can be included in such a subset,
since $T$ contains outsiders and $\beta\ge2$.
Thus different levels or alternatives give different qualifying sets.

Under IC, every approval pattern has positive probability.
Thus two distinct qualifying sets $H,H'$ of probability $Q$
satisfy $\Prb(H\cap H')<Q$.
Since both mechanisms require every voter to qualify,
independence across voters gives
\[
 \Prb(E_{H,1,n}\cap E_{H',1,n})
 =\Prb(H\cap H')^n=o(Q^n).
\]
There are only finitely many such pairs, so the union bound
and the first Bonferroni inequality show that each leading
union has probability asymptotic to the sum of its event
probabilities.
EJR has $\mathsf m$ leading events, and FJR has $2\mathsf m$, where each has probability $Q^n$.
The remaining mechanisms contribute negligible probability by
\cref{prop:dominant-mechanism-mass}. Hence
\begin{equation}\label{fer:eq:half}
 f_{\EJR}\sim\mathsf m Q^n,\qquad
 f_{\FJR}\sim2\mathsf m Q^n.
\end{equation}
Their ratio therefore tends to $1/2$.
\end{proof}

\paragraph{The complete characterization.}
We are now ready to give the complete characterization on when FJR and EJR are RRE.

\begin{theorem}[Complete characterization of FJR/EJR RRE]
\label{thm:fjr-ejr-transition}
Under \cref{setup:ic}, define
\begin{equation}\label{eq:fjr-ejr-separating-dimensions}
 K(M)=\begin{cases}
 \infty,&M\le2,\\80,&M=3,\\20,&M=4,\\13,&M=5,\\
 11,&M=6,\\9,&M=7,\\8,&M\ge8.
 \end{cases}
\end{equation}
For fixed $m>k\ge2$, if $k<K(M)$, FJR and EJR are RRE at every density.
If $k\ge K(M)$, there are unique $3/4<p_-^{\mathrm{FE}}(k,M)<p_+^{\mathrm{FE}}(k,M)<1$ with
\begin{equation}\label{eq:fjr-ejr-transition}
 \Fblock\simeq_{m,k,p}\Eblock
 \quad\Longleftrightarrow\quad
 0<p<p_-^{\mathrm{FE}}(k,M)\ \text{or}\ p_+^{\mathrm{FE}}(k,M)<p<1.
\end{equation}
\end{theorem}
\begin{proof}
The condition $k\ge K(M)$ is equivalent to
$(k,\min(k,M))\in\mathcal S_{\mathrm{FE}}$.
Outside this domain, \cref{lem:fe-small-cases,prop:fe-complement}
give RRE at every density.
Inside it, \cref{prop:fe-window-cover} gives agreement outside
the two boundaries and separation strictly between them.
\Cref{prop:fe-boundary-laws} gives separation at both boundaries.
These comparisons determine the two boundaries uniquely.
\end{proof}

\paragraph{The boundary scales for a fixed outsider count.}
For a fixed outsider count $M$, both boundaries approach one at distance of order $1/k$, with different leading constants.

\begin{proposition}[Scales of the FJR/EJR boundaries]
\label{prop:fjr-ejr-threshold-scale}
Fix $M\ge3$.
There is a unique $\lambda_M>\log M$ satisfying
\begin{equation}\label{eq:fjr-ejr-poisson-constant}
 M\max_{j\ge1}e^{-\lambda_M}\frac{\lambda_M^j}{j!}=1.
\end{equation}
As $k\to\infty$,
\begin{align}
 p_-^{\mathrm{FE}}(k,M)
 &=1-\frac{\lambda_M}{k}
   +O_M\!\left(\frac{\log k}{k^2}\right),
 \label{eq:fjr-ejr-lower-scale}\\
 p_+^{\mathrm{FE}}(k,M)
 &=1-\frac1k+O_M(k^{-2}).
 \label{eq:fjr-ejr-upper-scale}
\end{align}
The constants in the error bounds may depend on $M$.
\end{proposition}
\begin{proof}
For all sufficiently large $k$, the reduced outsider count
is $r=M$ and the dimension is separating (i.e., $(k,r) \in \mathcal S_{\mathrm{FE}}$).

\emph{The lower boundary.}
\Cref{fewnew:lem:poisson-constant} gives the unique constant
$\lambda_M>\log M$.
The direct maximum approximation in \cref{lem:fe-lower-first-order}
retains the signed JR correction:
\[
 g_{\mathrm{full}}^{\mathrm{FE}}(1-\lambda/k)
 =-\log\!\left(M\max_{j\ge1}e^{-\lambda}\frac{\lambda^j}{j!}\right)
  +\frac{\log k+1}{k}+O_M(k^{-1})
\]
uniformly near $\lambda_M$.
Thus the unique finite crossing lies to the left of $\lambda_M$
in the rescaled variable $k(1-p)$.
The one-sided linear bound in \eqref{fedef:eq:poisson-left-stability},
which remains valid even at a tied Poisson maximum, then gives
\[
 k(1-p_-^{\mathrm{FE}})=\lambda_M+O_M(\log k/k).
\]
This proves \eqref{eq:fjr-ejr-lower-scale} without selecting the
maximizing full-size level or excluding an integer Poisson crossing.

\emph{The upper boundary.}
\Cref{lem:fe-upper-first-order} proves
\[
 k\bigl(1-p_+^{\mathrm{FE}}(k,M)\bigr)
 =1+O_M(k^{-1}).
\]
Dividing by $k$ gives
\[
 p_+^{\mathrm{FE}}(k,M)=1-\frac1k+O_M(k^{-2}),
\]
which is \eqref{eq:fjr-ejr-upper-scale}.
\end{proof}

\paragraph{Ordering the thresholds.}
We finish by placing the thresholds in one ordering.

\begin{proposition}[Ordering the transition thresholds]
\label{prop:departure-threshold-order}
Fix $k\ge3$ and $M\ge2$.
\begin{enumerate}
 \item If $k<K(M)$, FJR and EJR are RRE at every density,
 and the three departure thresholds satisfy
 \begin{equation}\label{eq:departure-threshold-order-no-fe}
  p_*^{\Ep}(k)<p_*^{\Core}(k,M)<p_*^{\EJR}(k,M).
 \end{equation}

 \item If $k\ge K(M)$, the five boundaries satisfy
 \begin{equation}\label{eq:fjr-ejr-threshold-order}
  p_*^{\Ep}(k)<p_*^{\Core}(k,M)<p_-^{\mathrm{FE}}(k,M)
  <p_*^{\EJR}(k,M)<p_+^{\mathrm{FE}}(k,M).
 \end{equation}
\end{enumerate}
Here $K(M)$ is defined in \eqref{eq:fjr-ejr-separating-dimensions}.
\end{proposition}
\begin{proof}
\emph{The plus threshold precedes the core threshold.}
For $k\ge5$, \cref{prop:plus-baseline-threshold-scale,thm:core-baseline-transition}
give
$p_*^{\Ep}<\frac{227}{100k}<\frac12<p_*^{\Core}$.
For $k=4$, \cref{lem:plus-small-size-ordering} gives
$p_*^{\Ep}<2/k=1/2<p_*^{\Core}$.
For $k=3$, the same lemma gives $p_*^{\Ep}<2/3$.
By \cref{lem:cb-size-reduction}, each size-specific core rate is minimized when $M\ge k=3$.
In this saturated case, direct calculation shows that 
$I_{\Core}^{(2)}>I_{\JR}$
and 
$I_{\Core}^{(3)}>I_{\JR}$.
Thus every non-JR core rate exceeds JR at this density,
for every $M\ge2$.
Core and JR are therefore RRE at $p=2/3$, and \cref{thm:core-baseline-transition} gives
$2/3<p_*^{\Core}$.

\emph{The core threshold precedes the EJR threshold.}
At $p=p_*^{\Core}$, \cref{prop:cb-first-rate-equality}
gives $I_{\Core}^{(t)}\ge I_{\JR}$ for every $2\le t\le k$.
The strict same-size comparison \eqref{eq:eb-core-rate-comparison}
therefore gives
$I_{\EJR}^{(t)}>I_{\Core}^{(t)}\ge I_{\JR}$ for $2\le t\le k$.
These finitely many strict inequalities persist in a common
neighborhood of $p_*^{\Core}$ by continuity.
Hence EJR remains RRE with JR at a nearby larger density, and
\cref{thm:ejr-baseline-transition} gives
$p_*^{\Core}<p_*^{\EJR}$.
Together with \cref{thm:fjr-ejr-transition}, this proves \eqref{eq:departure-threshold-order-no-fe}.

Now suppose $k\ge K(M)$.
\emph{The E/B threshold lies between the F/E boundaries.}
At $p_-^{\mathrm{FE}}$, \cref{prop:fe-window-cover} puts every
non-JR EJR rate strictly above $I_{\JR}$.
Continuity preserves these finitely many strict inequalities
at a nearby larger density, so
\cref{thm:ejr-baseline-transition} gives
$p_-^{\mathrm{FE}}<p_*^{\EJR}$.
At $p_+^{\mathrm{FE}}$, \cref{fewnew:lem:terminal-JR} gives
$I_{\EJR}^{(k)}<I_{\JR}$.
This strict rate advantage persists at a nearby smaller density,
where EJR and JR separate. Thus
$p_*^{\EJR}<p_+^{\mathrm{FE}}$.

\emph{The C/B threshold lies below the lower F/E boundary.}
By \cref{prop:fe-window-cover}, choose a full-size FJR mechanism
attaining $I_*(p_-^{\mathrm{FE}})=I_{\JR}(p_-^{\mathrm{FE}})$,
with alternative $T$ and level $2\le\beta<k$.
Its qualifying set satisfies
$\{\ApprovalPattern:\ApprovalPattern(W)<\beta\le \ApprovalPattern(T)\}
 \subsetneq\{\ApprovalPattern:\ApprovalPattern(T)>\ApprovalPattern(W)\}$.
The inclusion is strict because a pattern approving only one
outsider of $T$ qualifies for core but fails the FJR condition.
Every approval pattern has positive IC probability, so at
$p=p_-^{\mathrm{FE}}$,
we have
$-\log\Prb[\ApprovalPattern(T)>\ApprovalPattern(W)]
<-\log Q_*(p)=I_{\JR}(p)$.
This strict core rate advantage persists at a nearby smaller
density. By \cref{thm:core-baseline-transition},
$p_*^{\Core}<p_-^{\mathrm{FE}}$.
Combining these inequalities proves \eqref{eq:fjr-ejr-threshold-order}.
\end{proof}

\section{Real-Election Evidence}\label{sec:empirical-results}
Our theoretical results provide a complete characterization
under homogeneous IC as the number of voters tends to infinity.
Real approval profiles have finitely many voters and need not satisfy the IC assumptions.
In this section, we show the practical relevance of our theory by showing that several of its qualitative predictions persist in real elections: which axioms make similar rejection decisions, and which pairs separate more readily.

\subsection{Experimental Settings}\label{sec:empirical-design}

\paragraph{Data source and committee evaluation.}
We use approval profiles from PrefLib~\citep{mattei2013preflib}
and Pabulib~\citep{stolicki2020pabulib}.
From both sources, we select profiles with at least 200 voters and 12 candidates, obtaining 523 eligible profiles: 32 from PrefLib and 491 from Pabulib.
From each full profile, we independently sample 200 voters and 12 candidates uniformly without replacement, three times, and retain their induced approval profiles.
This gives 1,569 subelections with $n=200$ and $m=12$.
Holding $n$ and $m$ fixed prevents differences in these dimensions, which can also affect rejection behavior.
For each subelection, we evaluate all ten axioms on all size-$k$ committees for $k\in\{2,5,8,10\}$.
Exhaustive enumeration gives 2,226,411 profile--committee evaluations and 22,264,110 axiom outcomes.
See \cref{app:empirical-protocol} for more details, e.g., data sources, sampling details, and empirical density statistics.

\paragraph{Empirical density and rejection comparisons.}
For each induced profile $\ApprovalMatrix$, its empirical approval density is
\begin{equation}\label{eq:empirical-density}
\widehat p(\ApprovalMatrix)=\frac{1}{nm}\sum_{i=1}^{n}\sum_{c=1}^{m}A_{ic}.
\end{equation}
For a fixed committee size $k$, let $W$ be uniform over all
size-$k$ subsets of $C$.
We write the additional rejection ratio on this profile as
\begin{equation}\label{eq:empirical-additional-share}
\Delta_{\mathcal R_S\mid\mathcal R_L}(\ApprovalMatrix)
=
\frac{\Prb_W[(\ApprovalMatrix,W)\in F(\mathcal R_S)\setminus F(\mathcal R_L)]}
{\Prb_W[(\ApprovalMatrix,W)\in F(\mathcal R_S)]}.
\end{equation}
The committee size is omitted from this notation when clear
from context.
Complete enumeration computes this ratio as the number of committees rejected by $\mathcal R_S$ and accepted by $\mathcal R_L$, divided by the number rejected by $\mathcal R_S$.
A profile is \emph{informative} when this denominator is positive.

\subsection{Agreement within the Relative Rejection-Equivalent Blocks}\label{sec:empirical-agreement}

Our theory establishes universal RRE within the baseline and
plus blocks (\cref{sec:universal-classes}).
EJR and FJR are also RRE at every fixed $p\in(0,1)$
for the tested combinations (see \cref{thm:fjr-ejr-transition}).
Together, these results motivate the following empirical prediction.

\begin{prediction}[Within-block agreement]\label{pred:within-block-agreement}
For axioms in the same universal RRE block, and for EJR/FJR
in the tested dimensions, the additional rejection ratio on
real profiles is typically small whenever it is defined.
Specifically, we expect small values of
\[
\begin{gathered}
\Delta_{\mathcal R\mid\JR}(\ApprovalMatrix)
\quad\text{for }\mathcal R\in\{\PJR,\Pp,\FPJR\},\\
\Delta_{\Fp\mid\Ep}(\ApprovalMatrix)
\quad\text{and}\quad
\Delta_{\FJR\mid\EJR}(\ApprovalMatrix)
\end{gathered}
\]
across informative profiles.
\end{prediction}

\begin{table}[t!]
\centering
\color{black}
\small
\setlength{\tabcolsep}{4pt}
\begin{tabular}{@{}lrrrrrr@{}}
\toprule
Comparison & $k$ & $N$ & Mean $\pm$ SD & $\Delta\le1\%$ & $\Delta\le5\%$ & $\Delta\le10\%$\\
\midrule
$\PJR/\JR$ & 2 & 159 & $0.000\pm0.000$ & 100.0 & 100.0 & 100.0 \\
$\PJR/\JR$ & 5 & 1,087 & $0.512\pm5.067$ & 98.3 & 98.5 & 98.8 \\
$\PJR/\JR$ & 8 & 1,071 & $2.186\pm12.292$ & 95.8 & 95.9 & 96.5 \\
$\PJR/\JR$ & 10 & 821 & $3.029\pm16.009$ & 96.2 & 96.2 & 96.3 \\
\addlinespace
$\Pp/\JR$ & 2 & 159 & $0.000\pm0.000$ & 100.0 & 100.0 & 100.0 \\
$\Pp/\JR$ & 5 & 1,087 & $1.882\pm8.761$ & 91.4 & 93.5 & 95.1 \\
$\Pp/\JR$ & 8 & 1,071 & $4.817\pm16.980$ & 88.0 & 89.8 & 90.6 \\
$\Pp/\JR$ & 10 & 827 & $6.861\pm22.417$ & 90.1 & 90.1 & 90.2 \\
\addlinespace
$\FPJR/\JR$ & 2 & 159 & $0.000\pm0.000$ & 100.0 & 100.0 & 100.0 \\
$\FPJR/\JR$ & 5 & 1,087 & $0.512\pm5.067$ & 98.3 & 98.5 & 98.8 \\
$\FPJR/\JR$ & 8 & 1,071 & $2.186\pm12.292$ & 95.8 & 95.9 & 96.5 \\
$\FPJR/\JR$ & 10 & 821 & $3.029\pm16.009$ & 96.2 & 96.2 & 96.3 \\
\addlinespace
$\Fp/\Ep$ & 2 & 159 & $0.000\pm0.000$ & 100.0 & 100.0 & 100.0 \\
$\Fp/\Ep$ & 5 & 1,103 & $0.000\pm0.000$ & 100.0 & 100.0 & 100.0 \\
$\Fp/\Ep$ & 8 & 1,202 & $0.003\pm0.059$ & 99.9 & 100.0 & 100.0 \\
$\Fp/\Ep$ & 10 & 1,094 & $0.000\pm0.000$ & 100.0 & 100.0 & 100.0 \\
\addlinespace
$\FJR/\EJR$ & 2 & 159 & $0.000\pm0.000$ & 100.0 & 100.0 & 100.0 \\
$\FJR/\EJR$ & 5 & 1,090 & $0.002\pm0.040$ & 99.9 & 100.0 & 100.0 \\
$\FJR/\EJR$ & 8 & 1,080 & $0.537\pm7.158$ & 99.4 & 99.4 & 99.4 \\
$\FJR/\EJR$ & 10 & 834 & $0.000\pm0.000$ & 100.0 & 100.0 & 100.0 \\
\addlinespace
\bottomrule
\end{tabular}
\caption{\textbf{Additional rejection ratios on informative real profiles: our theoretical results well predict empirical agreement between axioms.}
Means and standard deviations (SD) are reported in percent. $N$ is the number of informative profiles.
The final three columns give the percentage of these profiles with ratio at most 1\%, 5\%, and 10\%, respectively. Lower ratios indicate greater rejection overlap.}
\label{tab:real-agreement}
\end{table}

\Cref{tab:real-agreement} supports this prediction on the
real profiles, reporting both average additional rejection ratios and the frequencies of profiles with additional rejection ratios at most 1\%, 5\%, and 10\%.

\paragraph{Baseline block.}
For $k=5,8,10$, JR covers, on average across informative
profiles, 97.0--99.5\% of PJR and FPJR rejections and
93.1--98.1\% of PJR+ rejections.
Profile-wise, JR covers at least 95\% of PJR and FPJR
rejections in 95.9--98.5\% of informative profiles, while the corresponding frequencies for PJR+ are 89.8--93.5\%.
At $k=2$, JR covers all rejections of these three axioms
on every informative profile.

\paragraph{Plus block.}
Across the tested committee sizes, EJR+ covers, on average
across informative profiles, at least 99.99\% of FJR+ rejections.
Profile-wise, EJR+ covers at least 95\% of FJR+ rejections
in every informative profile.
Only seven profile--committee pairs fail FJR+ while satisfying EJR+, all at $k=8$.

\paragraph{EJR and FJR.}
Across the tested committee sizes, EJR covers, on average
across informative profiles, at least 99.46\% of FJR rejections.
Profile-wise, EJR covers at least 95\% of FJR rejections
in 99.4--100\% of informative profiles.
Only seven profiles fall below this coverage level, all at $k=8$.

See \cref{app:empirical-agreement} for more details, where we extend the comparison to all baseline-block pairs and plot the cumulative distributions of additional rejection ratios.

\subsection{Readiness to Separate from JR}\label{sec:empirical-layers}
Our theory identifies core+ as universally separated from JR
(\cref{thm:universal-coreplus-separation}).
For $k\ge3$ and $M\ge2$, FJR+ separates from JR at the
plus/baseline threshold, before core does:
$p_*^{\Ep}(k)<p_*^{\Core}(k,M)$
(\cref{thm:representative-classification}).
These results motivate the following empirical prediction.

\begin{prediction}[Readiness to separate from JR]
\label{pred:separation-readiness}
Across real profiles, separation from JR is most prominent
for core+, followed by FJR+, and then core.
Specifically, we expect
\[
\overline{\Delta}_{\Cp\mid\JR} >
\overline{\Delta}_{\Fp\mid\JR} >
\overline{\Delta}_{\Core\mid\JR},
\]
where each $\overline{\Delta}$ is the mean additional rejection ratio across the informative profiles.
\end{prediction}

\begin{figure}[t!]
\centering
\includegraphics[width=\linewidth]{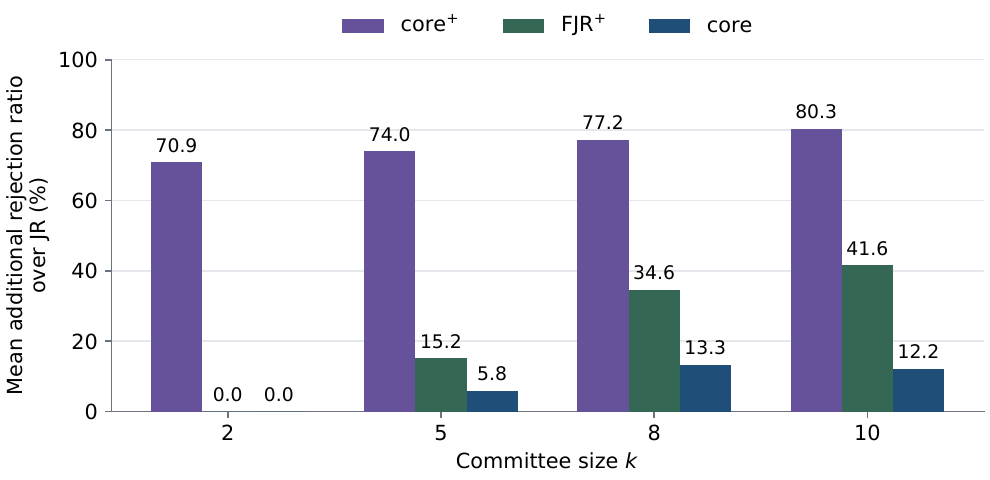}
\caption{\textbf{Mean additional rejection ratios over JR: our theoretical results support empirical prominence of separations across axiom pairs.}
Each bar reports $\overline{\Delta}_{\mathcal R\mid\JR}$ for
$\mathcal R\in\{\Cp,\Fp,\Core\}$ at a fixed committee size $k$, averaged across informative profiles.
Values are percentages.}
\label{fig:real-additional-share}
\end{figure}

\Cref{fig:real-additional-share} shows that the mean additional rejection ratios follow the predicted ordering.
At $k=5,8,10$, JR misses, on average across informative
profiles, 74.0--80.3\% of core+ rejections,
15.2--41.6\% of FJR+ rejections, and 5.8--13.3\% of core
rejections.
Thus, core+ adds the most rejection beyond JR, followed by
FJR+ and then core, as predicted.
At $k=2$, only core+ adds rejection beyond JR on the
evaluated profiles.
See \cref{app:empirical-layers} for more details, e.g., detailed ratio statistics and statistical tests.

\subsection{Density and Separation}\label{sec:empirical-density}
Our theory shows that increasing approval density usually makes axioms more likely to separate (\cref{thm:representative-classification}).
We focus on the three pairs that exhibit empirical separation in \cref{sec:empirical-layers}: core+/JR, FJR+/JR, and core/JR.
This motivates the following empirical prediction.

\begin{prediction}[Density and separation]\label{pred:density-separation}
For core+, FJR+, and core relative to JR, higher empirical approval
density is generally associated with larger additional rejection
ratios and more frequent separation.
In particular, we expect positive associations between
$\widehat p(\ApprovalMatrix)$ and $\Delta_{\mathcal R\mid\JR}(\ApprovalMatrix)$ for
$\mathcal R\in\{\Cp,\Fp,\Core\}$ across informative profiles.
\end{prediction}

\begin{table}[t!]
\centering
\color{black}
\small
\setlength{\tabcolsep}{5pt}
\begin{tabular}{@{}lrrrrrr@{}}
\toprule
Comparison & $k$ & Spearman $\rho$ & AUROC & Low & Middle & High\\
\midrule
$\Cp/\JR$ & 5 & 0.44 & 0.74 & 59.1 & 73.5 & 89.5 \\
$\Cp/\JR$ & 8 & 0.46 & 0.75 & 63.0 & 79.0 & 89.7 \\
$\Cp/\JR$ & 10 & 0.41 & 0.77 & 67.8 & 82.3 & 91.1 \\
\addlinespace
$\Fp/\JR$ & 5 & 0.54 & 0.81 & 1.2 & 7.6 & 36.7 \\
$\Fp/\JR$ & 8 & 0.49 & 0.72 & 9.5 & 37.2 & 57.2 \\
$\Fp/\JR$ & 10 & 0.42 & 0.69 & 18.2 & 46.6 & 59.9 \\
\addlinespace
$\Core/\JR$ & 5 & 0.40 & 0.82 & 0.8 & 1.7 & 15.0 \\
$\Core/\JR$ & 8 & 0.39 & 0.75 & 2.0 & 9.2 & 28.8 \\
$\Core/\JR$ & 10 & 0.26 & 0.70 & 1.7 & 13.2 & 21.8 \\
\bottomrule
\end{tabular}
\caption{\textbf{Density and additional rejection ratios over JR: our theoretical results support empirical correlation between density and additional rejection ratios.}
Spearman correlation measures the association between approval density and additional rejection ratio.
AUROC evaluates density as a score for identifying profiles with additional rejection ratio above 5\%.
The last three columns report mean additional rejection ratios (\%) in low-, middle-, and high-density groups, formed separately for each comparison and committee size by dividing
informative profiles into approximately equal groups, keeping density ties together.
See \cref{app:empirical-density} for details.}
\label{tab:real-density-trends}
\end{table}

\paragraph{Overall density trends.}
\Cref{tab:real-density-trends} supports this prediction.
Spearman rank correlations between density and additional
rejection ratio are 0.42--0.54 for FJR+ and 0.26--0.40 for core.
Core+ also exhibits positive correlations of 0.41--0.46.
Using density alone as a score for identifying profiles with
additional rejection ratio above 5\% gives AUROC values of
0.69--0.82.

The same trend appears when, separately for each comparison and
committee size, we divide informative profiles into approximately
equal low-, middle-, and high-density groups, keeping density ties together.
Mean additional rejection ratios increase from low to middle
to high in all nine axiom--$k$ settings.
For example, at $k=5$, the mean FJR+ ratio rises from
1.2\% to 7.6\% to 36.7\%, while the mean core ratio rises
from 0.8\% to 1.7\% to 15.0\%.
See \cref{app:empirical-density} for more details, e.g., how we measure these relationships and divide profiles into density groups.

\paragraph{Transition thresholds.}
These aggregate trends support the qualitative density prediction.
However, the analytical thresholds in \cref{sec:density-transitions} do not accurately predict the cutoffs for finite real profiles.
For example, using the EJR+/JR threshold to predict whether the
additional rejection ratio is at most 5\% gives discrepancies in 30.9--42.3\% of informative
profiles at $k=5,8,10$.
Density therefore provides a useful ordering signal, while
calibrating precise transition densities for finite and heterogeneous
approval profiles offers a promising direction for further work.
See \cref{app:empirical-density} for the detailed comparison
between theoretical thresholds and observed agreement.

\section{Discussion and Conclusion}\label{sec:discussion}
Logically stronger representation axioms may not add substantial rejection in practice.
We give a complete characterization of relative rejection-equivalence (\cref{def:rre}) among ten representation axioms (\cref{sec:representation-axioms}) under homogeneous IC as the number of voters tends to infinity.
For any fixed $m$ (number of candidates), $k$ (size of committee), $p$ (approval density), and any pair of the ten axioms (45 pairs in total), our results determine whether they are RRE (\cref{thm:representative-classification}).
Real-election evidence (\cref{sec:empirical-results}) supports several qualitative predictions:
strong agreement within the identified RRE blocks,
an ordering in how readily axioms separate from JR,
and greater separation at higher approval densities.

On the other hand, the asymptotic IC thresholds do not precisely predict practical agreement cutoffs on real approval profiles (\cref{sec:empirical-density}), which have finitely many voters and potentially heterogeneous and dependent approvals.
Therefore, a promising next step is to develop distributional theory for heterogeneous and dependent approvals, including models that capture variation in voters' approval-set sizes and candidates' support levels.
Finite-voter refinements could further help calibrate additional rejection ratios and transition locations for practical elections.

\paragraph{Generative AI usage.}
We used generative AI tools (Codex and ChatGPT) to assist with mathematical exploration, code development, and manuscript preparation.
The authors reviewed and verified the resulting arguments, code, and text, and take full responsibility for the paper's content.

\paragraph{Research process and interaction with AI.}
The project began with the empirical observation that EJR+ and FJR+
behave similarly. We then proved their relative rejection-equivalence
under IC as $n\to\infty$, establishing the plus block.
This prompted us to ask whether other axioms exhibit similar equivalences. Simulations under IC suggested further groupings, which led to proofs of universal RRE within the baseline block and universal separation of core+ from the other axioms.

With assistance from generative AI tools, we subsequently completed the characterization of the four remaining pairwise comparisons.
AI was particularly useful for developing and checking calculus estimates and probability bounds, reducing the amount of tedious casework.
The authors' initial analytical arguments often applied only above very large cutoffs or for sufficiently large parameter values.
Iterative conversations with AI helped sharpen these bounds and reduce the cutoffs to manageable values, such as the $256$ cutoff in \cref{lem:cb-large-partial-prefix,few:thm:absolute}, making the remaining finite ranges feasible to verify exhaustively using computer-assisted proof with exact-arithmetic certificates.

\bibliographystyle{plainnat}
\bibliography{\manuscriptroot references}
\clearpage
\appendix
\startcontents[appendices]
\section*{Appendix Contents}
\printcontents[appendices]{}{1}{\setcounter{tocdepth}{2}}
\clearpage
\crefalias{section}{appendix}
\crefalias{subsection}{appendix}
\crefalias{subsubsection}{appendix}
\section{Complete Proofs}\label{app:proofs}

\subsection[Proof of the Normalized Acceptance Criteria of FJR+ and core+]{Proof of the Normalized Acceptance Criteria of FJR+ and core+\\
(\cref{prop:normalized-fractional-criteria})}
\label{app:normalized-fractional-proof}
\begingroup
\noindent\textbf{\Cref{prop:normalized-fractional-criteria} (full statement).}
\itshape
Let $\Gamma$ be the optimum in
\eqref{eq:main-normalized-program}, and put
$I_\ell=\{i\in N:u_i(W)<\ell\}$.
Then
\[
\begin{aligned}
 \text{FJR+ accepts }W
 &\iff
 \Gamma(I_\ell,(\ell)_{i\in I_\ell};W)<q
 \quad\text{for every }\ell\in[k],\\
 \text{core+ accepts }W
 &\iff
 \Gamma(N,(u_i(W)+1)_{i\in N};W)<q.
\end{aligned}
\]
\par
\endgroup
\medskip
\begin{proof}
\emph{FJR+: from acceptance to the LP inequalities.}\enspace
Suppose FJR+ accepts $W$.
Fix any $\ell\in[k]$ and consider the program with
$I=I_\ell$ and $h_i=\ell$.
Suppose its optimum were at least $q$, i.e., an optimal solution satisfies
$\sum_{i\in I_\ell}z_i\ge q$ and $\sum_c y_c=1$.
Extend that solution to all voters by setting $z_i=0$ and
$x_{ic}=0$ for $i\notin I_\ell$, and set $x_{ic}=0$ whenever
$c\notin A_i$.
The LP constraints then give all the assignment requirements in
\eqref{eq:main-fractional-conditions} and
\eqref{eq:main-fjrplus-requirements}.
Moreover,
\[
 \sum_{i\in N}z_i\ge q=q\sum_{c\in C}y_c>0.
\]
They would therefore constitute a violation of FJR+ at level $\ell$, contradicting acceptance.
Hence the optimum is less than $q$ for every $\ell\in[k]$.

\par\smallskip\noindent\emph{FJR+: from the LP inequalities to acceptance.}\enspace
Suppose the optimum is less than $q$ at every level.
If FJR+ rejected $W$, there would be a level $\ell$ and weights
$(\{x_{ic}\}, \{y_c\}, \{z_i\})$ satisfying \eqref{eq:main-fractional-conditions} and
\eqref{eq:main-fjrplus-requirements}.
Put $Y=\sum_c y_c$.
We have $Y>0$: otherwise $x_{ic}\le y_c$ would force every
assignment to be zero, and $\sum_c x_{ic}=\ell z_i$ would
force every voter weight to be zero as well.
This would contradict $\sum_i z_i>0$.

Divide all weights and assignments by $Y$.
The total candidate weight becomes one, and all assignment
constraints are preserved.
Voters outside $I_\ell$ have zero weight and zero assignments,
so restricting to $I_\ell$ gives a feasible normalized solution.
Its objective satisfies
\[
 \sum_{i\in I_\ell}\frac{z_i}{Y}
 =\frac{\sum_{i\in N}z_i}{Y}\ge q.
\]
This contradicts the assumed optimum below $q$ at level $\ell$.
Thus FJR+ accepts $W$.

\par\smallskip\noindent\emph{Core+: from acceptance to the LP inequality.}\enspace
Suppose core+ accepts $W$.
Suppose its optimum were at least $q$, i.e., an optimal solution satisfies
$\sum_{i\in N}z_i \ge q$ and $\sum_c y_c=1$.
Together with the remaining LP constraints, these are exactly a violation of core+, contradicting acceptance.
Therefore, the optimum is less than $q$.

\par\smallskip\noindent\emph{Core+: from the LP inequality to acceptance.}\enspace
Suppose $\Gamma(N,(u_i(W)+1)_{i\in N};W)<q$.
If core+ rejected $W$, there would be weights and assignments
$(\{x_{ic}\},\{y_c\},\{z_i\})$ satisfying
\eqref{eq:main-fractional-conditions} and
\[
 \sum_{c\in C}x_{ic}=(u_i(W)+1)z_i\qquad(i\in N).
\]
Put $Y=\sum_c y_c$. We have $Y>0$: if $Y=0$, then
$x_{ic}\le y_c$ forces every assignment to be zero, and the
row equalities, with $u_i(W)+1>0$, force every $z_i$ to be zero.
This contradicts $\sum_i z_i>0$.
Dividing every variable by $Y$ preserves the assignment caps
and row equalities and gives a feasible normalized solution with
\[
 \sum_{i\in N}\frac{z_i}{Y}\ge q.
\]
This contradicts the assumed optimum below $q$.
Thus core+ accepts $W$, completing the proof.
\end{proof}

\subsection[Proof of the Implication Hierarchy]{Proof of the Implication Hierarchy\\
(\cref{prop:hierarchy})}\label{app:hierarchy-proof}
\begingroup
\noindent\textbf{\Cref{prop:hierarchy} (full statement).}
\itshape
Every implication displayed in
\cref{fig:hierarchy-axioms} holds. Specifically,
\[
 \Core\Rightarrow\FJR\Rightarrow\EJR\Rightarrow\PJR\Rightarrow\JR,
 \qquad \FJR\Rightarrow\FPJR\Rightarrow\PJR,
\]
\[
 \Cp\Rightarrow\Fp\Rightarrow\Ep\Rightarrow\Pp,
\]
and
\[
 \Cp\Rightarrow\Core,\qquad
 \Fp\Rightarrow\FJR,\qquad
 \Ep\Rightarrow\EJR,\qquad
 \Pp\Rightarrow\PJR.
\]
\par
\endgroup
\medskip

\begin{proof}
We prove each implication by showing that a rejection by the
weaker axiom entails a rejection by the stronger axiom.
We first prove $\Cp\Rightarrow\Fp$ by converting a fractional
assignment witnessing FJR+ rejection into one witnessing core+
rejection, increasing the voter weights while retaining the
assignments. We then give self-contained proofs of the remaining
implications, with citations to the corresponding existing results.
In the fractional constructions below, write $Z=\sum_i z_i$
and $Y=\sum_c y_c$ for the total voter and candidate weights.

\paragraph{\texorpdfstring{$\Cp\Rightarrow\Fp$.}{Core+ implies FJR+.}}
Suppose $W$ fails FJR+ at level $\ell$, with weights
$(\{x_{ic}\}, \{y_c\}, \{z_i\})$ satisfying the constraints in
\cref{eq:main-fractional-conditions,eq:main-fjrplus-requirements}.
In FJR+, voter $i$ receives total assigned weight $\ell z_i$.
Core+ instead requires $(u_i(W)+1)z'_i$. We choose the new voter
weight $z'_i$ so that these totals agree, keeping the assignments
and candidate weights unchanged.
Let $I_\ell=\{i:u_i(W)<\ell\}$ and set
\[
 z'_i=
 \begin{cases}
 \displaystyle\frac{\ell}{u_i(W)+1}z_i,&i\in I_\ell,\\
 0,&i\notin I_\ell.
 \end{cases}
\]
Retain the assignments $x_{ic}$ and candidate weights $y_c$.
For eligible voters with $z_i > 0$, $u_i(W)+1\le\ell$, so $z'_i\ge z_i$ and
\[
 \sum_{c\in C}x_{ic}=\ell z_i=(u_i(W)+1)z'_i.
\]
For ineligible voters with $z_i = 0$, both the voter weights and their assignments are zero. 
Candidate assignment bounds are unchanged, while
$x_{iw}\le z_i\le z'_i$ for elected candidates.
Finally, total voter weight cannot decrease:
\[
 \sum_i z'_i\ge\sum_i z_i>0,
 \qquad \sum_i z'_i\ge q\sum_c y_c.
\]
Thus this is a core+ objection, so failure of FJR+ implies
failure of core+.

\paragraph{\texorpdfstring{$\Core\Rightarrow\FJR$.}{Core implies FJR.}}
This relationship is noted in Section~4.1 of
\citet{peters2021fjr}, following Definition~10.
Suppose $(S,T,\beta)$ witnesses an FJR violation. Then
$|S|\ge q|T|$ and, for every $i\in S$,
\[
 u_i(T)\ge\beta>u_i(W).
\]
Consequently, the same $S$ and $T$ block $W$ in the ordinary core.

\paragraph{\texorpdfstring{$\FJR\Rightarrow\EJR$.}{FJR implies EJR.}}
This is by Proposition~2
of \citet{peters2021fjr}.
Suppose an $\ell$-cohesive group $S$ violates EJR.
Choose any $\ell$ candidates
$T\subseteq\bigcap_{i\in S}A_i$ and put $\beta=\ell$.
Then $|S|\ge\ell q=q|T|$, every member approves all $\ell$
candidates in $T$, and every member has utility below $\ell$ in $W$.
Thus $(S,T,\ell)$ witnesses an FJR violation.

\paragraph{\texorpdfstring{$\EJR\Rightarrow\PJR\Rightarrow\JR$.}{EJR implies PJR implies JR.}}
These are the implications in Proposition~1 of
\citet{sanchezfernandez2017pjr}.
For every nonempty $S$,
\[
 \max_{i\in S}u_i(W)\le |U_S(W)|.
\]
Hence a PJR violation by an $\ell$-cohesive group, with
$|U_S(W)|<\ell$, is also an EJR violation.
At $\ell=1$, the condition $|U_S(W)|=0$ is equivalent to
$u_i(W)=0$ for every $i\in S$.
Thus a JR violation is precisely a level-one PJR violation.

\paragraph{\texorpdfstring{$\FJR\Rightarrow\FPJR\Rightarrow\PJR$.}{FJR implies FPJR implies PJR.}}
The two implications follow from Section~2, Definition~3.1, and Corollary~3.5 of
\citet{kalayci2025fpjr}.
An FPJR violation consists of $(S,T,\beta)$ satisfying the FJR conditions but with $|U_S(W)|<\beta$.
This gives $u_i(W)<\beta$ for every $i\in S$, so this is an FJR violation.
Conversely, any PJR violation at level $\ell$ yields an FPJR violation by choosing an $\ell$-element subset of the group's common approvals as $T$ and putting $\beta=\ell$.

\paragraph{\texorpdfstring{$\Ep\Rightarrow\Pp$.}{EJR+ implies PJR+.}}
This implication is part of Proposition~4 of
\citet{brill2023robust}.
If $(S,c,\ell)$ violates PJR+, then $c\notin W$ is approved
by every voter in $S$, $|S|\ge\ell q$, and $|U_S(W)|<\ell$.
Since $u_i(W)\le |U_S(W)|$ for every $i\in S$, the same
$(S,c,\ell)$ violates EJR+.

\paragraph{\texorpdfstring{$\Ep\Rightarrow\EJR$ and $\Pp\Rightarrow\PJR$.}{EJR+ implies EJR and PJR+ implies PJR.}}
These implications can be found in Proposition~4 and Section~3.1 of \citet{brill2023robust}.
For an EJR violation by an $\ell$-cohesive group $S$, at least one
candidate in $\bigcap_{i\in S}A_i$ lies outside $W$:
otherwise all members would approve at least $\ell$ winners.
Choosing such a candidate $c$ gives an EJR+ violation with
unchanged $S$ and $\ell$.
For a PJR violation, the same conclusion follows because
$|U_S(W)|<\ell$ while the intersection of approvals contains
at least $\ell$ candidates. Such a $c$ gives a PJR+ violation.

\paragraph{\texorpdfstring{$\Fp\Rightarrow\FJR$.}{FJR+ implies FJR.}}
This is the forward implication of Theorem~3.3(i) of
\citet{teh2026fjrplus}, proved in that paper's Appendix~B.1.
Given an FJR violation $(S,T,\beta)$, use level $\ell=\beta$, put $z_i=1$ for $i\in S$ and $y_c=1$ for $c\in T$, and set these weights to zero elsewhere.
For each $i\in S$, choose exactly $\beta$ candidates from
$A_i\cap T$, and set $x_{ic}=1$ for those candidates.
Set all other assignments to zero.
Each voter with $z_i > 0$ has $u_i(W) < \beta$,
its total assigned weight is $\beta z_i$, and every assignment obeys both the candidate cap and, for winners, the voter cap.
Finally $Z=|S|>0$ and $Z\ge q|T|=qY$.
These variables constitute an FJR+ violation.

\paragraph{\texorpdfstring{$\Fp\Rightarrow\Ep$.}{FJR+ implies EJR+.}}
This is the forward implication of Theorem~3.3(ii) of
\citet{teh2026fjrplus}, with the full construction in
that paper's Appendix~B.1.
Given an EJR+ violation $(S,c,\ell)$, put $z_i=1$ for $i\in S$, $y_c=\ell$, and $x_{ic}=\ell$ for $i\in S$; all other variables are zero.
The only positive candidate weight is on the outsider $c$, so the winner-only assignment caps hold.
Each voter with $z_i > 0$ has utility below $\ell$ and receives $\ell z_i$ approved weight. Moreover,
$Z=|S|\ge\ell q=qY$ and $Z>0$, giving an FJR+ violation.

\paragraph{\texorpdfstring{$\Cp\Rightarrow\Core$.}{Core+ implies core.}}
This follows from the binary-to-fractional relaxation in
Section~3, equations~(1)--(3), of \citet{becker2026core}.
Given a core objection $(S,T)$, put $z_i=1$ for $i\in S$ and $y_c=1$ for $c\in T$, with zero weights elsewhere.
For each $i\in S$, integrality of approval utility gives
$u_i(T)\ge u_i(W)+1$; choose exactly $u_i(W)+1$ approved
candidates from $T$ and set their assignments to one.
All other assignments are zero.
The required total assignment for each voter and both assignment caps hold, and $Z=|S|\ge q|T|=qY$, with $Z>0$.
This is a core+ objection.
\end{proof}

\subsection[Proof that RRE Is an Equivalence Relation]{Proof that RRE Is an Equivalence Relation\\
(\cref{prop:rre-equivalence})}\label{app:rre-equivalence-proof}
\begingroup
\noindent\textbf{\Cref{prop:rre-equivalence} (full statement).}
\itshape
For every fixed $m>k\ge2$ and $p\in(0,1)$,
$\simeq_{m,k,p}$ is an equivalence relation on axioms whose
rejection probabilities under $\mathcal D_{n,m,k,p}$ are positive
for all sufficiently large $n$.
\par
\endgroup
\medskip
\begin{proof}
Reflexivity follows because an axiom has no additional rejections over itself, and symmetry is explicit in \cref{def:rre}.
For transitivity, suppose
$\mathcal R_1\simeq_{m,k,p}\mathcal R_2$ and
$\mathcal R_2\simeq_{m,k,p}\mathcal R_3$.
Write $F_j=F(\mathcal R_j)$, $f_j=f_{\mathcal R_j}(n,m,k,p)$,
and $\Prb_n$ for probability under $\mathcal D_{n,m,k,p}$.

Fix any $\varepsilon>0$ and set
\[
 \delta=\min\{1/2,\varepsilon/4\}.
\]
By the two assumed RRE relations, there is an integer $n_0$
such that, for every $n\ge n_0$,
\[
 \begin{aligned}
 \Prb_n(F_1\setminus F_2)&<\delta f_1,
 &\Prb_n(F_2\setminus F_1)&<\delta f_2,\\
 \Prb_n(F_2\setminus F_3)&<\delta f_2,
 &\Prb_n(F_3\setminus F_2)&<\delta f_3.
 \end{aligned}
\]

Since $F_2\subseteq F_1\cup(F_2\setminus F_1)$,
\[
 f_2\le f_1+\Prb_n(F_2\setminus F_1)
 <f_1+\delta f_2,
\]
so
\[
 f_2<\frac{f_1}{1-\delta}\le2f_1.
\]
Similarly, using
$F_2\subseteq F_3\cup(F_2\setminus F_3)$ gives $f_2<2f_3$.

Now,
\[
 F_1\setminus F_3
 \subseteq(F_1\setminus F_2)\cup(F_2\setminus F_3),
\]
and consequently
\[
 \frac{\Prb_n(F_1\setminus F_3)}{f_1}
 <\delta+\delta\frac{f_2}{f_1}
 <3\delta<\varepsilon.
\]
In the reverse direction,
\[
 F_3\setminus F_1
 \subseteq(F_3\setminus F_2)\cup(F_2\setminus F_1),
\]
so
\[
 \frac{\Prb_n(F_3\setminus F_1)}{f_3}
 <\delta+\delta\frac{f_2}{f_3}
 <3\delta<\varepsilon.
\]
Both inequalities hold for every $n\ge n_0$.
Since $\varepsilon>0$ was arbitrary, both directional additional
rejection ratios tend to zero.
Hence $\mathcal R_1\simeq_{m,k,p}\mathcal R_3$, proving transitivity.
\end{proof}

\section{Proof of the Plus/Baseline Results}
\label{app:plus-baseline-transition}

\subsection{Low-density ordering of the level rates}
\label{app:plus-low-density-ordering}
This subsection supplements the proof of
\cref{lem:plus-low-density-ordering} in the main text.
The following lemma treats the remaining second difference,
corresponding to $j=2$ and $2<(k+1)p\le7/3$.

\begin{lemma}[The remaining second difference]
\label{lem:plus-exceptional-second-difference}
For every integer $k\ge6$ and density $p$ satisfying
$2<(k+1)p\le7/3$, we have
\[
 I_3(p)-2I_2(p)+I_1(p)>0,
\]
where
\[
 I_\ell(p)=D\!\left(\frac\ell k\middle\|
 p\Prb[\operatorname{Bin}(k,p)<\ell]\right).
\]
\end{lemma}
\begin{proof}
Write
\[
 h=(k+1)p,\qquad
 b_\ell=kp\Prb[\operatorname{Bin}(k,p)<\ell]
 \quad(\ell=1,2,3).
\]
By \cref{prop:mechanism-rare-regime}, $0<b_\ell<\ell$.
Define the scaled divergence
\[
 F(u,b)=kD(u/k\|b/k)
 =u\log\frac ub+(k-u)\log\frac{k-u}{k-b},
\]
so that $F(\ell,b_\ell)=kI_\ell$.
Put
\[
 \tau=\frac1k,\qquad \mu=kp=\frac{h}{1+\tau},
 \qquad
 v=\frac{kp}{1-p}=\frac{h}{1-(h-1)\tau}.
\]
Here $0<\tau\le1/6$ and $2\le v\le3$.
The first three qualifying probabilities satisfy
\[
 b_2=b_1(1+v),\qquad
 b_3=b_1S,\qquad
 S=1+v+\frac{1-\tau}{2}v^2.
\]
Decompose
\[
 F(u,b)=u\log(u/b)+G(u,b),\qquad
 G(u,b)=(k-u)\log\frac{k-u}{k-b}.
\]
The second difference of the first term is
\[
 3\log\frac3{b_3}-4\log\frac2{b_2}+\log\frac1{b_1}
 =L:=\log\frac{27(1+v)^4}{16S^3}.
\]

The function $G$ is jointly convex: in the variables
$s=k-u>0$ and $q=k-b>0$, it equals $s\log(s/q)$,
whose Hessian
\[
 \begin{pmatrix}1/s&-1/q\\-1/q&s/q^2\end{pmatrix}
\]
is positive semidefinite.
Its supporting tangent at $(2,b_2)$ therefore gives
\[
 G(3,b_3)-2G(2,b_2)+G(1,b_1)
 \ge G_b(2,b_2)(b_3-2b_2+b_1).
\]
Direct calculation yields
\[
 G_b(2,b_2)=\frac{1-2\tau}{1-\tau b_2},
 \qquad
 b_3-2b_2+b_1
 =\frac{h-2}{2}\mu^2(1-\mu\tau)^{1/\tau-2}.
\]
Consequently,
\begin{equation}\label{eq:plus-second-difference-lower-bound}
 k(I_3-2I_2+I_1)
 \ge L+(h-2)\mathcal R(\mu,\tau),
\end{equation}
where
\[
 \mathcal R(\mu,\tau)
 =\frac{1-2\tau}{2}\mu^2
   (1-\mu\tau)^{1/\tau-2}.
\]
We used $1-\tau b_2<1$ and $h-2\ge0$.

Extend $\mathcal R$ continuously to $\tau=0$ by
$\mathcal R(\mu,0)=\mu^2e^{-\mu}/2$.
We show that it decreases with $\tau$.
Expanding the derivative gives
\[
 -\partial_\tau\log\mathcal R(\mu,\tau)
 =\sum_{j\ge0}q_j(\mu)\tau^j,
\]
where
\[
 q_j(\mu)
 =\frac{j+1}{j+2}\mu^{j+2}
  -2\mu^{j+1}+2^{j+1}.
\]
The series converges because $\mu\tau<1$ and $2\tau<1$.
Each coefficient is nonnegative: its derivative is
\[
 q_j'(\mu)=(j+1)\mu^j(\mu-2),
\]
so its minimum over $\mu>0$ occurs at $\mu=2$, where
\[
 q_j(2)=\frac{2^{j+1}j}{j+2}\ge0.
\]

Also,
\[
 \partial_\mu\log\mathcal R(\mu,\tau)
 =\frac{2-\mu}{\mu(1-\mu\tau)}.
\]
Thus $\mathcal R$ increases up to $\mu=2$ and decreases
afterward.
Since
\[
 \frac{12}{7}\le\mu\le\frac73,\qquad 0\le\tau\le\frac16,
\]
we obtain
\[
 \begin{aligned}
 \mathcal R(\mu,\tau)
 &\ge\min\left\{
 \mathcal R(12/7,1/6),\mathcal R(7/3,1/6)
 \right\}\\
 &=\min\left\{
 \frac{30000}{117649},
 \frac{717409}{2834352}
 \right\}
 >\frac14.
 \end{aligned}
\]
Using $\log(1+x)\le x$ in
\eqref{eq:plus-second-difference-lower-bound}, we conclude
\[
 k(I_3-2I_2+I_1)
 \ge L+\frac{h-2}{4}
 \ge L+\log\frac{h+2}{4}.
\]

Define
\[
 \mathcal F(h,\tau)
 =\log\frac{27(1+v)^4}{16S^3}
  +\log\frac{h+2}{4},
 \qquad
 v=\frac{h}{1-(h-1)\tau}.
\]
We show that its minimum on
$2\le h\le7/3$, $0\le\tau\le1/6$
occurs at $(7/3,1/6)$.

First hold $\tau$ fixed and regard $L$ as a function of $v$.
Then
\[
 -L_v
 =\frac{(1-\tau)v^2+(2-3\tau)v-1}{(1+v)S}
 \ge
 \frac{(5/6)v^2+(3/2)v-1}
 {(1+v)(1+v+v^2/2)}
 >\frac14.
\]
Moreover,
\[
 v_h=\frac{1+\tau}{[1-(h-1)\tau]^2}\ge1.
\]
Therefore
\[
 \partial_h\mathcal F
 =L_vv_h+\frac1{h+2}
 <-\frac14+\frac1{h+2}\le0,
\]
and hence
$\mathcal F(h,\tau)\ge\mathcal F(7/3,\tau)$.

At $h=7/3$, direct differentiation gives
\[
 \partial_\tau\mathcal F(7/3,\tau)
 =-\frac{v^2(2v^2-9v+13)}{14(1+v)S}<0.
\]
Thus
\[
 \mathcal F(h,\tau)\ge\mathcal F(7/3,1/6).
\]
At this endpoint, $v=3$ and $S=31/4$, giving
\[
 \exp\{\mathcal F(7/3,1/6)\}
 =\frac{29952}{29791}>1.
\]
Therefore $\mathcal F(h,\tau)>0$,
proving $I_3-2I_2+I_1>0$.
\end{proof}

\subsection{The level-two crossing}
\label{app:plus-level-two-crossing}
This subsection supplements the proof of
\cref{lem:plus-level-two-crossing} in the main text.
\[
 I_\ell(p)=D\!\left(\frac\ell k\middle\|
 p\Prb[\operatorname{Bin}(k,p)<\ell]\right)
 \qquad(\ell=1,2).
\]

\begin{lemma}[The level-two rate difference has one minimum]
\label{lem:plus-level-two-single-minimum}
For every integer $k\ge3$, there is a density $p_{\mathrm{turn}}^{\Ep}\in(0,1)$
such that
\[
 (I_2-I_1)'(p)<0\quad(0<p<p_{\mathrm{turn}}^{\Ep}),\qquad
 (I_2-I_1)'(p)>0\quad(p_{\mathrm{turn}}^{\Ep}<p<1).
\]
\end{lemma}
\begin{proof}
Put
\[
 \tau=\frac1k,\qquad \mu=kp,\qquad z=1-\mu\tau=1-p,
\]
and write
\[
 {\xi_1}=k\eta_{\Ep}^{(1)}=\mu z^k,\qquad
 {\xi_2}=k\eta_{\Ep}^{(2)}
       ={\xi_1}\left(1+\frac{\mu}{z}\right).
\]
All derivatives below are with respect to $\mu$, keeping $k$
fixed.

We first establish
\begin{equation}\label{eq:plus-first-two-probability-bound}
 {\xi_2}+\tau{\xi_1} =(1-p)^{k+1}
 \left[(k+1)\frac{p}{1-p}
       +k^2\left(\frac{p}{1-p}\right)^2\right] <1.
\end{equation}
Indeed, for $k\ge3$, a direct binomial expansion gives
\[
 \begin{aligned}
 &(1-p)^{-(k+1)}
 -(k+1)\frac{p}{1-p}
 -k^2\left(\frac{p}{1-p}\right)^2\\
 &\quad\ge
 1-\frac{k(k-1)}2\left(\frac{p}{1-p}\right)^2
 +\frac{k(k-1)(k+1)}6\left(\frac{p}{1-p}\right)^3\\
 &\quad\ge
 1-\frac{2k(k-1)}{3(k+1)^2}>\frac13.
 \end{aligned}
\]
The last inequality follows by minimizing the cubic over nonnegative
values of $p/(1-p)$.

Define
\[
 \Phi(\mu)
 =k\bigl(I_2(\mu/k)-I_1(\mu/k)\bigr)
 =k\bigl(I_2(p)-I_1(p)\bigr).
\]
We shall show that $\Phi'$ changes sign exactly once on $(0,k)$,
from negative to positive. Thus $I_2-I_1$ strictly decreases
to a unique minimum and then strictly increases.
Direct differentiation gives
\[
 \Phi'(\mu)
 =\frac{\mathcal D(\mu)}
 {(1-\tau{\xi_1})(1-\tau{\xi_2})\mu z(z+\mu)},
\]
where
\[
 \begin{aligned}
 \mathcal D
 &=(1-\tau{\xi_1})D_0-{\xi_2}\mu K_0,\\
 D_0&=\mu^2-2\mu-z^2,\qquad
 K_0=\mu-2+\tau(z+{\xi_1}).
 \end{aligned}
\]
The denominator is positive, so we need only determine
the sign of $\mathcal D$.

For $0<\mu\le2$, rearranging gives
\[
 \mathcal D
 =-(1-\tau{\xi_1})z^2
  -\mu(2-\mu)(1-\tau{\xi_1}-{\xi_2})
  -{\xi_2}\mu\tau(z+{\xi_1})<0
\]
by \eqref{eq:plus-first-two-probability-bound}.
For $\mu>2$, we have
\[
 D_0'=2\mu-2+2\tau z>0.
\]
Since $D_0(2)<0$ and $D_0(k)=k(k-2)>0$,
$D_0$ has exactly one zero $\gamma\in(2,k)$.
Also $K_0>0$ for $\mu\ge2$, so
$\mathcal D<0$ throughout $[2,\gamma]$.

For $\gamma<\mu<k$, define
\[
 R(\mu)=\frac{{\xi_2}\mu K_0}{(1-\tau{\xi_1})D_0}.
\]
We show that $R$ strictly decreases.
On this interval,
\[
 \frac{{\xi_1}'}{{\xi_1}}=\frac1\mu-\frac1z<0,
 \qquad
 \frac{{\xi_2}'}{{\xi_2}}
 =\frac1\mu-\frac1z+\frac1{z(z+\mu)}<0.
\]
For the second sign, multiplying by the positive denominator
$\mu z(z+\mu)$ gives $z^2-\mu(\mu-1)<0$.

Furthermore,
\[
 \frac{K_0'}{K_0}<\frac1{\mu-2},
 \qquad
 \frac{D_0'}{D_0}>
 \frac1\mu+\frac1{\mu-2}.
\]
Indeed, $K_0>\mu-2$ and
$K_0'=1-\tau^2+\tau{\xi_1}'<1$.
Consequently,
\[
 \begin{aligned}
 \frac{d}{d\mu}\log R
 &=\frac{{\xi_2}'}{{\xi_2}}+\frac1\mu+\frac{K_0'}{K_0}
   +\frac{\tau{\xi_1}'}{1-\tau{\xi_1}}
   -\frac{D_0'}{D_0}\\
 &<0.
 \end{aligned}
\]
Moreover, $R(\mu)\to\infty$ as $\mu\downarrow\gamma$,
whereas $R(\mu)\to0$ as $\mu\uparrow k$.
Thus $R=1$ exactly once.
Since
\[
 \mathcal D=(1-\tau{\xi_1})D_0(1-R),
\]
the derivative $\Phi'$ changes sign exactly once,
from negative to positive.

\end{proof}

For the next two estimates, it is useful to allow the reciprocal
committee size to vary continuously. For $0<\tau\le1/3$ and
$0<\mu<1/\tau$, define
\[
 {\xi_1}(\mu,\tau)=\mu(1-\mu \tau)^{1/\tau},\qquad
 {\xi_2}(\mu,\tau)={\xi_1}(\mu,\tau)\left(1+\frac\mu{1-\mu \tau}\right),
\]
and
\begin{equation}\label{eq:plus-level-two-scaled-gap}
 \begin{aligned}
 \Psi(\mu,\tau)
 ={}&2\log\frac2{\xi_2}-\log\frac1{\xi_1}\\
 &+(1/\tau-2)\log\frac{1-2\tau}{1-{\xi_2}\tau}
 -(1/\tau-1)\log\frac{1-\tau}{1-{\xi_1}\tau}.
 \end{aligned}
\end{equation}
Here ${\xi_1}={\xi_1}(\mu,\tau)$ and ${\xi_2}={\xi_2}(\mu,\tau)$.
At $\tau=1/k$ and $\mu=kp$, these are $k\eta_{\Ep}^{(1)}$,
$k\eta_{\Ep}^{(2)}$, and $k(I_2-I_1)$, respectively.
At $\tau=0$, use the continuous limits
\[
 {\xi_1}=\mu e^{-\mu},\qquad {\xi_2}=\mu(1+\mu)e^{-\mu},\qquad
 \Psi(\mu,0)=\log\frac{4{\xi_1}}{{\xi_2}^2}-1+{\xi_2}-{\xi_1}.
\]
We write $\Psi=\mathcal Q+\mathcal C_0$, where
\[
 \begin{aligned}
 \mathcal Q&=\log\frac{4{\xi_1}}{{\xi_2}^2}
 +(1/\tau-2)\log(1-2\tau)-(1/\tau-1)\log(1-\tau),\\
 \mathcal C_0&=(1/\tau-1)\log(1-{\xi_1}\tau)-(1/\tau-2)\log(1-{\xi_2}\tau),
 \end{aligned}
\]
again interpreting $\tau=0$ by continuity.

\begin{lemma}[A negative level-two rate difference in every dimension]
\label{lem:plus-level-two-negative-point}
For $0\le \tau\le1/3$,
\[
 \Psi\!\left(\frac3{1+\tau},\tau\right)<-\frac1{75}.
\]
In particular, for every integer $k\ge3$,
\[
 I_2\!\left(\frac3{k+1}\right)
 <I_1\!\left(\frac3{k+1}\right).
\]
\end{lemma}
\begin{proof}

On the curve $\mu=3/(1+\tau)$, the probabilities are
\[
 {\xi_1}=\frac3{1+\tau}\left(\frac{1-2\tau}{1+\tau}\right)^{1/\tau},
 \qquad {\xi_2}={\xi_1}\frac{2(2-\tau)}{1-2\tau}.
\]
It is easy to see that
\[
 {\xi_1}\le3\mathrm e^{-3}(1-2\tau)^{5/4}
 <{\overline{\xi}_1}(\tau):=\frac3{20}(1-2\tau)(1-\tau/2-3\tau^2/8),\qquad {\xi_2}<3/5.
\]

Write $\Psi=\mathcal Q+\mathcal C_0$, where cancellation gives
\[
 \mathcal Q=\frac{(1+\tau)\log(1+\tau)-(1-\tau)\log(1-\tau)}\tau-\log3-2\log(2-\tau),
\]
\[
 \mathcal C_0=(1/\tau-1)\log(1-{\xi_1}\tau)-(1/\tau-2)\log(1-{\xi_2}\tau).
\]
Using
$\log(1-{\xi_1}\tau)-\log(1-{\xi_2}\tau)=\int_{{\xi_1}\tau}^{{\xi_2}\tau}(1-u)^{-1}\,du$
and $\log(1-{\xi_1}\tau)\le-{\xi_1}\tau$ gives
\[
 \mathcal C_0\le(1-2\tau)\frac{{\xi_2}-{\xi_1}}{1-{\xi_2}\tau}-{\xi_1}\tau
 < {\overline{\xi}_1}(\tau)\left(\frac3{1-3\tau/5}-\tau\right).
\]
It is easy to see that $\mathcal C_0+\tau<47/100$.
Finally observe that
\[
 \mathcal Q\le2-\log12+\tau-\tau^2/30.
\]
Hence $\Psi<247/100-\log12<-1/75$.

Taking $\tau=1/k$ proves the stated rate comparison.
\end{proof}

\begin{lemma}[A negative point within the convexity range]
\label{lem:plus-level-two-convexity-point}
For $0\le \tau\le1/6$,
\[
 \Psi\!\left(\frac7{3(1+\tau)},\tau\right)<0.
\]
In particular, for every integer $k\ge6$,
\[
 I_2\!\left(\frac7{3(k+1)}\right)
 <I_1\!\left(\frac7{3(k+1)}\right).
\]
\end{lemma}
\begin{proof}

Along $\mu=h/(1+\tau)$, put $h=7/3$, $d=4/3$,
$\upsilon=1+h/(1-d\tau)$, and write ${\xi_2}={\xi_1}\upsilon$. For $d=h-1$, the logarithmic expansion below holds whenever
$|d\tau|<1$ and $|\tau|<1$ (with the continuous value at $\tau=0$):
\begin{equation}\label{eq:plus-level-two-curvealpha}
 -\log {\xi_1}=h-\log h+\sum_{j\ge1}\alpha_j\tau^j,
 \qquad \alpha_j=\frac{j d^{j+1}-(-1)^j}{j(j+1)}
\end{equation}
has positive coefficients. Since $\alpha_1=25/18$ and $\alpha_2=101/162$,
$\mathrm e^{-\Omega}\le1-\Omega+\Omega^2/2$ with $\Omega=\alpha_1\tau+\alpha_2\tau^2$ gives
\[
 {\xi_1}<{\overline{\xi}_1}(\tau):=\frac{2263}{10000}(1-25\tau/18+\tau^2/2).
\]

Separate $\Psi=\mathcal Q+\mathcal C_0$ as in \cref{lem:plus-level-two-negative-point}. Its first part has expansion
\[
 \mathcal Q=h-1-\log\frac{h(1+h)^2}{4}+\sum_{j\ge1}q_j\tau^j,
\]
\[
 q_j=\alpha_j+\frac{2^{j+1}-1}{j(j+1)}
       -\frac{2d^j}{j}\{1-(1+h)^{-j}\}.
\]
Here $q_1=46/45$, $q_2=349/2025$, $q_3=5932/10125$. The terms from $j=4$ onward are bounded above by $(33487/9450)\tau^4$.
Thus
\begin{equation}\label{eq:plus-level-two-convexity-point:Q-bound} 
 \mathcal Q<\mathcal Q^+(\tau):=\frac43-\frac{186894}{100000}
 +\frac{46}{45}\tau+\frac{349}{2025}\tau^2+\frac{5932}{10125}\tau^3
 +\frac{33487}{9450}\tau^4.
\end{equation}

We next bound the complementary term $\mathcal C_0$ from above.
Its exact expansion is
\[
\mathcal C_0={\xi_2}-{\xi_1}+\sum_{j\ge1}\tau^j
\left\{
\frac{{\xi_1}^j-2{\xi_2}^j}{j}
+\frac{{\xi_2}^{j+1}-{\xi_1}^{j+1}}{j+1}
\right\}.
\]
Each bracketed term is negative when $0<{\xi_1}<{\xi_2}<1$.
Dropping the terms with $j\ge3$ therefore gives an
upper bound. Using ${\xi_2}={\xi_1}\upsilon$, define this bound explicitly:
\[
\begin{aligned}
\mathcal C^+({\xi_1},\tau):={}&{\xi_1}(\upsilon-1)\\
&+\tau\left\{{\xi_1}(1-2\upsilon)+\frac{{\xi_1}^2(\upsilon^2-1)}2\right\}\\
&+\tau^2\left\{\frac{{\xi_1}^2(1-2\upsilon^2)}2
             +\frac{{\xi_1}^3(\upsilon^3-1)}3\right\}.
\end{aligned}
\]
Thus $\mathcal C_0\le \mathcal C^+({\xi_1},\tau)$.

We already know ${\xi_1}<{\overline{\xi}_1}(\tau)$. To substitute this upper
bound for ${\xi_1}$, we must show that $\mathcal C^+({\xi_1},\tau)$ increases
with ${\xi_1}$.
Here $\tau$ and $\upsilon=\upsilon(\tau)$ are held fixed.
Differentiating and discarding nonnegative terms gives
\[
\partial_{\xi_1} \mathcal C^+({\xi_1},\tau)
\ge(\upsilon-1)-\tau(2\upsilon-1)-\tau^2{\xi_1}(2\upsilon^2-1).
\]
Since $0\le \tau\le1/6$, $10/3\le \upsilon\le4$, and
$0\le {\xi_1}\le {\overline{\xi}_1}(\tau)<227/1000$,
\[
\partial_{\xi_1} \mathcal C^+({\xi_1},\tau)
\ge\frac73-\frac76
-\frac{31}{36}\frac{227}{1000}>0.
\]
Consequently,
\[
\mathcal C_0\le \mathcal C^+({\xi_1},\tau)<\mathcal C^+({\overline{\xi}_1}(\tau),\tau).
\]
Combining this with the preceding bound $\mathcal Q<\mathcal Q^+(\tau)$ in \eqref{eq:plus-level-two-convexity-point:Q-bound} yields an upper bound depending only on $\tau$:
\[
\Psi=\mathcal Q+\mathcal C_0
<\mathcal Q^+(\tau)+\mathcal C^+({\overline{\xi}_1}(\tau),\tau).
\]
We now show that this upper bound is negative.
Substituting the explicit formulas for $\mathcal Q^+(\tau)$,
${\overline{\xi}_1}(\tau)$, and $\upsilon(\tau)$ and simplifying gives
\[
\mathcal Q^+(\tau)+\mathcal C^+({\overline{\xi}_1}(\tau),\tau)
=
\frac{N_{7/3}(\tau)}
{122472000000000000(4\tau-3)^3}.
\]
Substituting the explicit formulas and collecting powers of $\tau$
gives
\begin{equation}\label{eq:plus-level-two-onset-polynomial}
\begin{aligned}
N_{7/3}(\tau)={}&25043074560000000
             +934989826680000\tau\\
&-859244909717583144\tau^2
 +89752329117867276\tau^3\\
&-2949879501768094074\tau^4
 +29823919881352661689\tau^5\\
&-52220064654604758945\tau^6
 +26964837826784563107\tau^7\\
&-432032253377849649\tau^8
 +179995787539951572\tau^9\\
&-19870944373069776\tau^{10}.
\end{aligned}
\end{equation}

To show that the upper bound is negative, we prove
$N_{7/3}(\tau)>0$ throughout $0\le \tau\le1/6$.
Let $n_0=25043074560000000$.
Bounding the polynomial coefficients from below gives
\[
\frac{N_{7/3}(\tau)}{n_0}\ge
1-35\tau^2-118\tau^4+1190\tau^5-2086\tau^6
+1076\tau^7-18\tau^8-\tau^{10}.
\]
Observe that
\[
\frac{N_{7/3}(\tau)}{n_0}
\ge \mathcal P_*(\tau):=
1-35\tau^2-118\tau^4+\frac{2527}{3}\tau^5.
\]

It remains to show that $\mathcal P_*$ is positive.
For $0<\tau\le1/6$,
\[
\begin{aligned}
\mathcal P_*'(\tau)
&=\tau\left(-70-472\tau^2+\frac{12635}{3}\tau^3\right)\\
&\le \tau\left(-70+\frac{4139}{18}\tau^2\right)\\
&\le \tau\left(-70+\frac{4139}{648}\right)<0.
\end{aligned}
\]
Thus $\mathcal P_*$ is decreasing, and its minimum on
$[0,1/6]$ is
\[
\mathcal P_*(1/6)=\frac{1051}{23328}>0.
\]
Hence $N_{7/3}(\tau)>0$ on the entire interval.

Since $(4\tau-3)^3<0$ for $0\le \tau\le1/6$, the
previously derived upper bound now gives
\begin{equation}\label{eq:plus-level-two-samplepoly}
\Psi\left(\frac7{3(1+\tau)},\tau\right)
<
\mathcal Q^+(\tau)+\mathcal C^+({\overline{\xi}_1}(\tau),\tau)
=
\frac{N_{7/3}(\tau)}
{122472000000000000(4\tau-3)^3}
<0.
\end{equation}
Taking $\tau=1/k$ proves the stated rate comparison.
\end{proof}

\subsection{Direct rate comparisons for sizes three to five}
\label{app:plus-small-size-ordering}
This subsection supplements the proof of
\cref{lem:plus-small-size-ordering} in the main text.
We prove that each higher-level gap decreases up to $p=2/k$,
then evaluate the level rates at that endpoint.
Throughout, write
\[
 \eta_\ell(p)=p\Prb[\operatorname{Bin}(k,p)<\ell],\qquad
 I_\ell(p)=D\!\left(\frac\ell k\middle\|\eta_\ell(p)\right).
\]
In particular, $I_1=I_{\JR}$.

\begin{lemma}[The small-size higher-level gaps decrease]
\label{lem:plus-small-size-monotonicity}
For every $k\in\{3,4,5\}$ and $3\le\ell\le k$,
\[
 \frac{d}{dp}\bigl(I_\ell(p)-I_1(p)\bigr)<0
 \qquad(0<p\le2/k).
\]
\end{lemma}
\begin{proof}
Use the approval odds $\omega=p/(1-p)>0$ and define
\[
 \mathcal U(\omega)=(1+\omega)^{k+1},\qquad
 \mathcal V(\omega)=\sum_{j=0}^{\ell-1}\binom{k}{j}\omega^j.
\]
Then
\[
 \eta_1=\frac\omega{\mathcal U},\qquad
 \eta_\ell=\frac{\omega\mathcal V}{\mathcal U}.
\]
For brevity, suppress the argument $\omega$ in these polynomials.
Differentiation gives
\begin{equation}\label{eq:plus-small-size-derivative}
 \frac{d}{d\omega}\{k(I_\ell-I_1)\}
 =\frac{\mathcal N_{k,\ell}(\omega)}
 {\omega\mathcal V(\mathcal U-\omega)
                  (\mathcal U-\omega\mathcal V)},
\end{equation}
where
\begin{equation}\label{eq:plus-small-size-derivative-numerator}
\begin{aligned}
 \mathcal N_{k,\ell}(\omega)
 ={}&(1-k\omega)\mathcal V(1+\omega)^k
 \bigl[-(\ell-1)\mathcal U+(\ell-k)\omega
              +(k-1)\omega\mathcal V\bigr]\\
 &-\omega\mathcal V'(\ell\mathcal U-k\omega\mathcal V)
                         (\mathcal U-\omega).
\end{aligned}
\end{equation}

The following table records the coefficient signs obtained by
expanding \eqref{eq:plus-small-size-derivative-numerator}.
The index $j$ denotes the power $\omega^j$; every coefficient
in each listed range is strictly negative or strictly positive,
respectively. These ranges cover all coefficients.
The final column evaluates the numerator at
\[
 \omega_k=\frac{2}{k-2},
\]
which corresponds to $p=2/k$.
\begin{center}
\begin{tabular}{cc|c|c|c|c}
\toprule
$k$&$\ell$&$\deg\mathcal N_{k,\ell}$
&\shortstack{Negative coefficients\\indices $j$}
&\shortstack{Positive coefficients\\indices $j$}
&$\mathcal N_{k,\ell}(\omega_k)$\\
\midrule
$3$&$3$&$9$&$0,\ldots,9$&$\text{none}$&$-85140$\\
$4$&$3$&$12$&$0,\ldots,9$&$10,\ldots,12$&$-8896$\\
$4$&$4$&$12$&$0,\ldots,12$&$\text{none}$&$-22304$\\
$5$&$3$&$14$&$0,\ldots,9$&$10,\ldots,14$&$- \frac{16344914300}{4782969}$\\
$5$&$4$&$15$&$0,\ldots,12$&$13,\ldots,15$&$- \frac{13665131525}{1594323}$\\
$5$&$5$&$15$&$0,\ldots,15$&$\text{none}$&$- \frac{199629658550}{14348907}$\\
\bottomrule
\end{tabular}
\end{center}

For $\ell=k$, all coefficients are negative, so
$\mathcal N_{k,k}(\omega)<0$ for every $\omega>0$.
For each of the other three pairs, the coefficients change sign
exactly once, from negative to positive.
Descartes' rule of signs gives at most one positive zero.
There is at least one, because the constant coefficient is negative
and the leading coefficient is positive.
Thus the numerator has a unique positive zero, with negative sign
before it and positive sign after it.
Its negative value at $\omega_k$ places that zero strictly above
$\omega_k$. Hence in all six cases,
\[
 \mathcal N_{k,\ell}(\omega)<0
 \qquad(0<\omega\le\omega_k).
\]
By \eqref{eq:plus-small-size-derivative}, the gap decreases in
$\omega$ throughout this interval. Since
$d\omega/dp=(1-p)^{-2}>0$, it also decreases in $p$,
as asserted.
\end{proof}

\begin{lemma}[Endpoint signs in the three small sizes]
\label{lem:plus-small-size-endpoint-signs}
For every $k\in\{3,4,5\}$,
\[
 I_2(2/k)<I_1(2/k)<I_\ell(2/k)
 \qquad(3\le\ell\le k).
\]
\end{lemma}
\begin{proof}
Exponentiating the difference of the two binary divergences gives
\begin{equation}\label{eq:plus-small-size-exact-rate-ratio}
 \exp\{k(I_\ell-I_1)\}
 =\frac{\ell^\ell(k-\ell)^{k-\ell}
              \eta_1(1-\eta_1)^{k-1}}
 {(k-1)^{k-1}\eta_\ell^\ell(1-\eta_\ell)^{k-\ell}},
 \qquad 0^0=1.
\end{equation}
At $p=2/k$, all qualifying probabilities are rational:
\[
 \eta_\ell(2/k)
 =\frac{2}{k^{k+1}}
   \sum_{j=0}^{\ell-1}\binom{k}{j}2^j(k-2)^{k-j}.
\]
Substituting these values into
\eqref{eq:plus-small-size-exact-rate-ratio} gives the following
exact comparisons.
\begin{center}
\begin{tabular}{ccc|c}
\toprule
$k$&$\ell$&$p$&$\exp\{k(I_\ell-I_1)\}$\\
\midrule
$3$&$2$&$\frac{2}{3}$&$\frac{6241}{6566} <1$\\[4pt]
$3$&$3$&$\frac{2}{3}$&$\frac{168507}{109744} >1$\\[4pt]
$4$&$2$&$\frac{1}{2}$&$\frac{476656}{492075} <1$\\[4pt]
$4$&$3$&$\frac{1}{2}$&$\frac{29791}{27951} >1$\\[4pt]
$4$&$4$&$\frac{1}{2}$&$\frac{7626496}{1366875} >1$\\[4pt]
$5$&$2$&$\frac{2}{5}$&$\frac{52527744860441041}{53447867043029888} <1$\\[4pt]
$5$&$3$&$\frac{2}{5}$&$\frac{52527744860441041}{48856538404883712} >1$\\[4pt]
$5$&$4$&$\frac{2}{5}$&$\frac{52527744860441041}{21635089208898984} >1$\\[4pt]
$5$&$5$&$\frac{2}{5}$&$\frac{164149202688878253125}{4771481830335082496} >1$\\[4pt]
\bottomrule
\end{tabular}
\end{center}
The exponential is strictly increasing, so values below one
prove $I_2<I_1$, and values above one prove $I_\ell>I_1$.
This establishes all the stated endpoint signs.
\end{proof}

\subsection{Rejection probabilities at the first rate equality}
\label{app:plus-first-rate-equality}
This subsection supplements the proof of
\cref{lem:plus-separation-at-equality} in the main text.
The main-text proof already gives the leading rejection probabilities.
Here we determine their precise ratios, including the effect of
rounding the required voter counts.

We first prepare the binomial-tail coefficients used in the boundary law
below. When the required voter fraction is $\ell/k$, rounding the required
count changes the leading coefficient according to the remainder of
$n$ modulo $k$.

\begin{lemma}[Binomial-tail coefficients with rounded voter counts]
\label{lem:residue-tail}
Fix integers $k\ge2$ and $1\le\ell<k$, and suppose
$0<\eta<\ell/k$.
For each remainder $s\in\{0,\ldots,k-1\}$, define
\[
 \delta_{\ell,s}
 =\left\lceil\frac{s\ell}{k}\right\rceil-\frac{s\ell}{k},
 \qquad
 \theta_{\ell,\eta}
 =\log\frac{(\ell/k)(1-\eta)}{(1-\ell/k)\eta}>0.
\]
Then, as $n\to\infty$ through integers satisfying
$n\equiv s\pmod k$,
\begin{equation}\label{msketch:eq:residue-tail}
\begin{aligned}
 \Prb[\operatorname{Bin}(n,\eta)\ge\lceil n\ell/k\rceil]
 &\sim b_{\ell,\eta}(s)n^{-1/2}e^{-nD(\ell/k\|\eta)},\\
 b_{\ell,\eta}(s)
 &=\frac{e^{-\theta_{\ell,\eta}\delta_{\ell,s}}}
 {(1-e^{-\theta_{\ell,\eta}})\sqrt{2\pi(\ell/k)(1-\ell/k)}}.
\end{aligned}
\end{equation}
In particular, every coefficient $b_{\ell,\eta}(s)$ is positive.
\end{lemma}

\begin{proof}
Let $N_n\sim\operatorname{Bin}(n,\eta)$ be the number of
qualifying voters, and let $j_n=\lceil n\ell/k\rceil$ be
the required voter count.
For $n\equiv s\pmod k$,
\[
 j_n=\ell\left\lfloor\frac nk\right\rfloor
       +\left\lceil\frac{s\ell}{k}\right\rceil
     =\frac{n\ell}{k}+\delta_{\ell,s}.
\]
Thus the rounding difference is constant along this sequence
of voter counts.

\emph{First estimate the probability at the required count.}
Put $\xi_n=j_n/n=\ell/k+\delta_{\ell,s}/n$.
Stirling's formula gives
\[
 \Prb[N_n=j_n]
 \sim\frac{e^{-nD(\xi_n\|\eta)}}
 {\sqrt{2\pi n(\ell/k)(1-\ell/k)}}.
\]
Since
\[
 \left.\frac{\partial}{\partial\xi}D(\xi\|\eta)
 \right|_{\xi=\ell/k}=\theta_{\ell,\eta},
\]
Taylor expansion yields
\[
 nD(\xi_n\|\eta)
 =nD(\ell/k\|\eta)
  +\theta_{\ell,\eta}\delta_{\ell,s}+O(n^{-1}).
\]
Consequently,
\begin{equation}\label{eq:rounded-tail-required-count}
 \Prb[N_n=j_n]
 \sim
 \frac{e^{-\theta_{\ell,\eta}\delta_{\ell,s}}}
 {\sqrt{2\pi(\ell/k)(1-\ell/k)}}
 n^{-1/2}e^{-nD(\ell/k\|\eta)}.
\end{equation}

\emph{Next include all counts above the required count.}
Write $\mathsf p_{n,j}=\Prb[N_n=j]$ and put
\[
 \varrho=\frac{(1-\ell/k)\eta}{(\ell/k)(1-\eta)}
        =e^{-\theta_{\ell,\eta}}<1.
\]
For $j_n\le j<n$,
\[
 \frac{\mathsf p_{n,j+1}}{\mathsf p_{n,j}}
 =\frac{n-j}{j+1}\frac{\eta}{1-\eta}\le\varrho.
\]
For every fixed integer $j\ge0$, the successive ratios also give
\[
 \frac{\mathsf p_{n,j_n+j}}{\mathsf p_{n,j_n}}
 \longrightarrow\varrho^j,
 \qquad
 0\le\frac{\mathsf p_{n,j_n+j}}{\mathsf p_{n,j_n}}
 \le\varrho^j,
\]
where masses beyond $n$ are taken to be zero.
Therefore
\[
 \frac{\Prb[N_n\ge j_n]}{\Prb[N_n=j_n]}
 =\sum_{j\ge0}\frac{\mathsf p_{n,j_n+j}}{\mathsf p_{n,j_n}}
 \longrightarrow\sum_{j\ge0}\varrho^j
 =\frac1{1-\varrho}.
\]
Indeed, any fixed finite sum converges term by term, while
the remaining terms are bounded by the corresponding geometric
tail, uniformly in $n$.
Multiplying this tail multiplier by the estimate for exactly the
required voter count in \eqref{eq:rounded-tail-required-count}
proves \eqref{msketch:eq:residue-tail}.
\end{proof}

\begin{proposition}[The boundary law along residue classes]
\label{prop:plus-first-equality-boundary-law}
Under \cref{setup:ic}, fix $m>k\ge3$, put $M=m-k$,
and set $p=p_{2,-}^{\Ep}(k)$.
For $\ell\in\{1,2\}$ and $s\in\{0,\ldots,k-1\}$, set
\[
 \begin{aligned}
 \theta_\ell
 &=\log\frac{(\ell/k)(1-\eta_{\Ep}^{(\ell)}(p))}
 {(1-\ell/k)\eta_{\Ep}^{(\ell)}(p)}>0,\\
 \delta_{\ell,s}
 &=\left\lceil\frac{s\ell}{k}\right\rceil-\frac{s\ell}{k}.
 \end{aligned}
\]
Using the coefficients from \cref{lem:residue-tail}, define
\begin{equation}\label{eq:plus-first-equality-capture-coefficient}
 \begin{aligned}
 \rho_s(k)&:=
 \frac{b_{1,\eta_{\Ep}^{(1)}(p)}(s)}
 {b_{1,\eta_{\Ep}^{(1)}(p)}(s)+b_{2,\eta_{\Ep}^{(2)}(p)}(s)},\\
 b_{\ell,\eta_{\Ep}^{(\ell)}(p)}(s)
 &=\frac{e^{-\theta_\ell\delta_{\ell,s}}}
 {(1-e^{-\theta_\ell})\sqrt{2\pi(\ell/k)(1-\ell/k)}}.
 \end{aligned}
\end{equation}
Then, along $n\equiv s\pmod k$,
\begin{equation}\label{eq:plus-baseline-boundary-share}
 \frac{f_{\JR}(n,m,k,p)}{f_{\Ep}(n,m,k,p)}\longrightarrow\rho_s(k),
 \qquad
 \Delta_{\Ep\mid\JR}(\mathcal D_{n,m,k,p})
 \longrightarrow1-\rho_s(k)\in(0,1).
\end{equation}
The same additional rejection limits hold for every
$\mathcal R_S\in\Pblock$ and $\mathcal R_L\in\Bblock$.
They are independent of $M$, and at least two remainders give
different limits. Thus the unrestricted additional rejection
sequence does not converge.
\end{proposition}
\begin{proof}
Put $I=I_1(p)=I_2(p)$ and $M=m-k$.
Applying \cref{lem:residue-tail} to the individual binomial tails
in \eqref{eq:plus-first-equality-masses}, along $n\equiv s\pmod k$,
gives
\[
 \begin{aligned}
 f_{\JR}&\sim M b_{1,\eta_{\Ep}^{(1)}(p)}(s)n^{-1/2}e^{-nI},\\
 f_{\Ep}&\sim M\bigl[b_{1,\eta_{\Ep}^{(1)}(p)}(s)
 +b_{2,\eta_{\Ep}^{(2)}(p)}(s)\bigr]n^{-1/2}e^{-nI}.
 \end{aligned}
\]
Taking their ratio gives the two asserted limits.
The factor $M$ cancels, and both coefficients are positive,
so $0<\rho_s(k)<1$.

We next show that these limits are not all equal.
For brevity within this calculation, put
\[
 \chi_s=
 \frac{b_{2,\eta_{\Ep}^{(2)}(p)}(s)}
 {b_{1,\eta_{\Ep}^{(1)}(p)}(s)},
 \qquad \rho_s(k)=\frac1{1+\chi_s}.
\]
At $s=0$, both rounding offsets are zero.
At $s=k-1$, they are $1/k$ and $2/k$ for levels one and two;
at $s=1$, they are $(k-1)/k$ and $(k-2)/k$.
Consequently,
\[
 \frac{\chi_{k-1}}{\chi_0}=e^{(\theta_1-2\theta_2)/k},
 \qquad
 \frac{\chi_1}{\chi_0}
 =e^{((k-1)\theta_1-(k-2)\theta_2)/k}.
\]
If all $\rho_s(k)$ were equal, all $\chi_s$ would be equal, forcing
\[
 \theta_1=2\theta_2,\qquad
 (k-1)\theta_1=(k-2)\theta_2.
\]
Together these imply $k\theta_2=0$, contradicting $\theta_2>0$.
Hence at least two residue-class limits differ.

Finally, fix $\mathcal R_S\in\Pblock$ and
$\mathcal R_L\in\Bblock$, and write
$F_S=F(\mathcal R_S)$, $F_L=F(\mathcal R_L)$, and
$F_0=F(\JR)$, with probabilities $f_S,f_L,f_0$.
Every one of these axioms implies JR, so
\[
 F_0\subseteq F_S\cap F_L\subseteq F_L.
\]
By \cref{thm:universal-baseline,thm:universal-plus},
$f_L\sim f_0$ and $f_S\sim f_{\Ep}$. Hence
\[
 \Prb(F_S\cap F_L)=f_0+o(f_0).
\]
Since $f_0\le f_S$ and $f_0\le f_{\Ep}$, we obtain
\[
 \Delta_{\mathcal R_S\mid\mathcal R_L}
 =1-\frac{\Prb(F_S\cap F_L)}{f_S}
 =1-\frac{f_{\JR}}{f_{\Ep}}+o(1).
\]
Thus the same residue-class additional rejection limits hold
for all block members, including incomparable pairs.
Their rejection probability ratios have the same limits because
$f_L\sim f_{\JR}$ and $f_S\sim f_{\Ep}$.
The reverse additional rejection share satisfies
\[
 0\le\Delta_{\mathcal R_L\mid\mathcal R_S}
 \le\frac{f_L-f_0}{f_L}\longrightarrow0.
\]
\end{proof}

\subsection{A sequence of intermediate rate comparisons}
\label{app:plus-intermediate-rate-cover}
This subsection supplies the proof of
\cref{lem:plus-intermediate-rate-cover} in the main text.
We first establish the probability and rate bounds used throughout.
We then prove the level-three comparison and the four subsequent
interval comparisons separately.

\paragraph{Scaled probabilities and rates.}
Keep the committee size $k$ fixed, and write
\[
 \tau=1/k,\qquad \mu=kp,\qquad z=1-\mu\tau.
\]
For each level $1\le\ell<k$, define
\begin{equation}\label{eq:plus-interval-scaled-probability}
 \xi_\ell(\mu,\tau)
 =\mu\Prb[\operatorname{Bin}(k,\mu/k)<\ell]
 =k\eta_{\Ep}^{(\ell)}(\mu/k).
\end{equation}
In particular, $\xi_1=\mu z^k$.
The rare-regime comparison in \cref{prop:mechanism-rare-regime}
gives $0<\xi_\ell<\ell$.
For a possible scaled probability $0<\xi<\ell$, put
\begin{equation}\label{eq:plus-interval-scaled-divergence}
 \begin{aligned}
 H_\ell(\xi,\tau)
 &=\ell\log\frac\ell\xi+
 (1/\tau-\ell)\log\frac{1-\ell\tau}{1-\xi\tau}
 &&(0<\tau<1/\ell),\\
 H_\ell(\xi,0)&=\ell\log\frac\ell\xi-\ell+\xi.
 \end{aligned}
\end{equation}
Thus $H_\ell(\xi_\ell,1/k)=kI_\ell(\mu/k)$.
Extend $H_\ell$ to real $\tau$ and to $\tau=0$.
Differentiation and integration give
\begin{equation}\label{eq:plus-interval-rate-calculus}
 \frac{\partial H_\ell}{\partial\xi}
 =\frac{\xi-\ell}{\xi(1-\xi\tau)}<0,
 \qquad
 H_\ell(\xi,\tau)-H_\ell(\xi,0)
 =\int_\xi^\ell\frac{\tau(\ell-u)}{1-\tau u}\,du.
\end{equation}
For fixed $\xi$, the integral also shows that $H_\ell$ is
convex in $\tau$, because
\[
\partial_{\tau\tau}[\tau/(1-\tau u)]
=2u/(1-\tau u)^3\ge0.
\]

\begin{lemma}[Probability comparisons for the intermediate intervals]
\label{lem:plus-interval-probability-tools}
For a fixed mean $\mu>0$ and an integer threshold $j\ge0$, write
\[
 \mathcal T_{K,j}(\mu)
 =\Prb[\operatorname{Bin}(K,\mu/K)\le j]
 \qquad(K>\mu,\ K\ge j+1).
\]
The following comparisons hold.
\begin{enumerate}
 \item If $j\ge\mu$, then $\mathcal T_{K,j}(\mu)$ strictly
 decreases with the integer trial count $K$, and
 \[
  \mathcal T_{K,j}(\mu)>e^{-\mu}\sum_{v=0}^j\frac{\mu^v}{v!}.
 \]
 \item If $j<\mu$ and $K\ge j/(\mu-j)$, then
 $\mathcal T_{K,j}(\mu)$ strictly increases with $K$.
 \item For fixed $k$ and $1\le\ell<k$,
 $\mu\mapsto\xi_\ell(\mu,1/k)$ first increases and then
 decreases on $(0,k)$. Its minimum on a closed interval
 is therefore attained at an endpoint.
\end{enumerate}
\end{lemma}
\begin{proof}
For the first two claims, compare $K$ and $K+1$ trials.
Set
\[
 \vartheta_+=\frac{\mu}{K},\qquad
 \vartheta_-=\frac{\mu}{K+1},
 \qquad
 \mathcal U_K(\vartheta)
 =\Prb[\operatorname{Bin}(K,\vartheta)\ge j+1].
\]
The corresponding lower tails satisfy
\[
 \mathcal T_{K,j}(\mu)=1-\mathcal U_K(\vartheta_+),
 \qquad
 \mathcal T_{K+1,j}(\mu)=1-\mathcal U_{K+1}(\vartheta_-).
\]
Thus an increase in the upper tail means a decrease in the
lower tail, and conversely.

Integration by parts in the binomial-tail integral gives
\[
 \frac{\mathcal U_{K+1}(\vartheta_-)
       -\mathcal U_K(\vartheta_+)}{\binom Kj}
 =\vartheta_+^{j+1}(1-\vartheta_+)^{K-j}
 -(K+1)\int_{\vartheta_-}^{\vartheta_+}
       \vartheta^j(1-\vartheta)^{K-j}\,d\vartheta.
\]
Write $f(\vartheta)=\vartheta^j(1-\vartheta)^{K-j}$.
Since $(K+1)(\vartheta_+-\vartheta_-)=\vartheta_+$,
the right-hand side equals
\[
 (K+1)\left[
 (\vartheta_+-\vartheta_-)f(\vartheta_+)
 -\int_{\vartheta_-}^{\vartheta_+}f(\vartheta)\,d\vartheta
 \right].
\]
We therefore compare the integral with the rectangle whose
height is its integrand's value at the right endpoint.
The function $f$ increases up to $\vartheta=j/K$ and
decreases afterwards.

\emph{First claim: $j\ge\mu$.}
Here $j/K\ge\vartheta_+$, so $f$ increases throughout
$[\vartheta_-,\vartheta_+]$. Hence
\[
 \int_{\vartheta_-}^{\vartheta_+}f(\vartheta)\,d\vartheta
 <(\vartheta_+-\vartheta_-)f(\vartheta_+).
\]
The upper-tail difference is therefore positive.
Taking complements gives
\[
 \mathcal T_{K+1,j}(\mu)<\mathcal T_{K,j}(\mu).
\]
Moreover, taking the limit term by term in the finite sum gives
\[
 \begin{aligned}
 \mathcal T_{K,j}(\mu)
 &=\sum_{v=0}^j
   \binom Kv\left(\frac{\mu}{K}\right)^v
   \left(1-\frac{\mu}{K}\right)^{K-v}\\
 &\longrightarrow e^{-\mu}\sum_{v=0}^j\frac{\mu^v}{v!}.
 \end{aligned}
\]
Since the sequence strictly decreases, every finite-$K$
value is strictly larger than this Poisson limit.

\emph{Second claim: $j<\mu$ and $K\ge j/(\mu-j)$.}
The condition on $K$ is equivalent to
\[
 \frac jK\le\frac{\mu}{K+1}=\vartheta_-.
\]
Thus $f$ decreases throughout $[\vartheta_-,\vartheta_+]$, giving
\[
 \int_{\vartheta_-}^{\vartheta_+}f(\vartheta)\,d\vartheta
 >(\vartheta_+-\vartheta_-)f(\vartheta_+).
\]
The upper-tail difference is now negative.
Taking complements gives
\[
 \mathcal T_{K+1,j}(\mu)>\mathcal T_{K,j}(\mu),
\]
as required.
Both integral comparisons are strict because the integration
interval has positive length and $f$ is strictly monotone
in its interior.

\emph{Third claim.}
For the third claim, put $j=\ell-1$ and write
\[
 F_j(\mu)=\Prb[\operatorname{Bin}(k,\mu/k)\le j],
 \qquad
 f_j(\mu)=\Prb[\operatorname{Bin}(k,\mu/k)=j].
\]
Since $\xi_\ell(\mu,1/k)=\mu F_j(\mu)$, differentiation gives
\[
 \frac{\partial\xi_\ell}{\partial\mu}
 =f_j(\mu)\left[
 \frac{F_j(\mu)}{f_j(\mu)}
 -\frac{\mu(1-j/k)}{1-\mu/k}
 \right].
\]
Here $f_j(\mu)>0$ for $0<\mu<k$, so the bracket determines
the derivative's sign.

Expanding the lower tail relative to its last term gives
\[
 \frac{F_j(\mu)}{f_j(\mu)}
 =\sum_{v=0}^j
 \frac{\binom kv}{\binom kj}
 \left(\frac{\mu}{k-\mu}\right)^{v-j}.
\]
The quantity $\mu/(k-\mu)$ increases with $\mu$, and every
exponent $v-j$ is nonpositive.
Thus this ratio is nonincreasing.
In contrast,
\[
 \frac{\mu(1-j/k)}{1-\mu/k}
 =\frac{(k-j)\mu}{k-\mu}
\]
strictly increases from zero to infinity.
Their difference is therefore continuous and strictly decreasing.

Near $\mu=0$, the difference is positive: the ratio is at least
one, while the subtracted term tends to zero.
As $\mu\uparrow k$, the ratio tends to one, while the
subtracted term tends to infinity.
Hence the bracket vanishes exactly once, changing from positive
to negative.
Thus $\xi_\ell$ first increases and then decreases, proving
the third claim.

\end{proof}

\begin{lemma}[A lower bound on the scaled JR rate]
\label{lem:plus-interval-jr-bound}
Define
\[
 \xi_\infty(\mu)=\mu e^{-\mu},\qquad
 \mathcal J(\mu)=\mu-\log\mu-1+\xi_\infty(\mu),
 \qquad
 \mathcal K(\mu)
 =\frac{(1-\xi_\infty(\mu))\mu^2
       +(1-\xi_\infty(\mu))^2}{2}.
\]
For $\tau=1/k$ and $0<\mu<k$,
\begin{equation}\label{eq:plus-interval-jr-lower-bound}
 kI_1(\mu/k)\ge\mathcal J(\mu)+\mathcal K(\mu)\tau.
\end{equation}
For fixed $k$, this scaled JR rate strictly increases when
$\mu>1/(1+\tau)$.
\end{lemma}
\begin{proof}
Write $\xi_1=\xi_\infty e^{-\varepsilon}$, where
\[
 \varepsilon=-\frac{\log(1-\mu\tau)}\tau-\mu
 \ge\frac{\mu^2\tau}{2}.
\]
At $\tau=0$, the difference between the two probability arguments is
\[
 H_1(\xi_1,0)-H_1(\xi_\infty,0)
 =\varepsilon+\xi_\infty(e^{-\varepsilon}-1)
 \ge(1-\xi_\infty)\varepsilon.
\]
The integral in \eqref{eq:plus-interval-rate-calculus} is at least
$\tau(1-\xi_1)^2/2\ge\tau(1-\xi_\infty)^2/2$.
Since $H_1(\xi_\infty,0)=\mathcal J(\mu)$, adding these bounds
proves \eqref{eq:plus-interval-jr-lower-bound}.
Finally,
$\partial_\mu\log\xi_1=1/\mu-1/(1-\mu\tau)<0$
when $\mu>1/(1+\tau)$.
The negative derivative of $H_1$ with respect to its probability
argument then gives the asserted increase of the rate.
\end{proof}

\begin{lemma}[The level-three bridge]
\label{lem:plus-level-three-bridge}
For every $k\ge10$ and $27/10\le\mu=kp\le3$,
$I_3(p)<I_1(p)$.
\end{lemma}
\begin{proof}
Fix $k\ge10$ and put $\tau=1/k\le1/10$.
We compare the rates at $\mu_0=27/10$, and then show that
$k(I_3-I_1)$ decreases on the interval.

\emph{Step 1: compare the rates at the left endpoint.}
By the second part of \cref{lem:plus-interval-probability-tools},
with threshold two and reference trial count ten,
\[
 \xi_3(\mu_0,\tau)
 \ge\frac{27}{10}\sum_{j=0}^2\binom{10}{j}
       \left(\frac{27}{100}\right)^j
       \left(\frac{73}{100}\right)^{10-j}
 =\frac{314879923499768244207}{250000000000000000000}
 >\frac54.
\]
Using \eqref{eq:plus-interval-rate-calculus} with probability
argument $5/4$ gives
\[
 \begin{aligned}
 kI_3(\mu_0/k)
 &<H_3(5/4,\tau),\\
 H_3(5/4,\tau)-H_3(5/4,0)
 &\le\frac{\tau(3-5/4)^2}{2(1-3\tau)}
 \le\frac{35}{16}\tau.
 \end{aligned}
\]
Also $H_3(5/4,0)=3\log(12/5)-7/4<439/500$.
For JR, the explicit expressions in
\cref{lem:plus-interval-jr-bound} satisfy
\[
 \mathcal J(27/10)>22/25,\qquad
 \mathcal K(27/10)>35/16.
\]
Consequently,
\[
 kI_3(\mu_0/k)
 <\frac{439}{500}+\frac{35}{16}\tau
 <\frac{22}{25}+\frac{35}{16}\tau
 <kI_1(\mu_0/k).
\]

\emph{Step 2: show that the gap decreases.}
We prove this on the larger interval $5/2\le\mu\le3$.
Write
\[
 \upsilon=\mu/z,\qquad
 S=1+\upsilon+(1-\tau)\upsilon^2/2,
 \qquad \xi_3=\xi_1S.
\]
For $j\in\{1,3\}$, define the positive factors
\[
 \mathcal W_j=\frac{j-\xi_j}{1-\tau\xi_j},
 \qquad \mathcal D_j=-\partial_\mu\log\xi_j.
\]
Then $\partial_\mu(kI_j)=\mathcal W_j\mathcal D_j$, and
\[
 \mathcal D_1=\frac1z-\frac1\mu>0,\qquad
 \mathcal D_3
 =\frac{(1-2\tau)(1-\tau)\mu^2}{2z^3S}-\frac1\mu.
\]
We will show $\mathcal W_3<3\mathcal W_1$ and
$\mathcal D_3<\mathcal D_1/3$.
For the first inequality,
\[
 S\ge1+\frac52+\frac9{10}\frac{(5/2)^2}{2}>\frac{30}{7},
 \qquad
 \frac{3(1-\tau)}{1-3\tau+2\tau\xi_1}
 \le\frac{3(1-\tau)}{1-3\tau}\le\frac{27}{7}.
\]
Thus $S>3(1-\tau)/(1-3\tau+2\tau\xi_1)$.
Clearing positive denominators gives precisely
$\mathcal W_3<3\mathcal W_1$.

For the second inequality, clearing positive denominators reduces
$\mathcal D_3<\mathcal D_1/3$ to
\[
 P(\mu,\tau):=-(1-\tau)(1-3\tau)\mu^3
 +(2-\tau)\mu^2z+3\mu z^2+2z^3>0.
\]
Put $u=3-\mu\in[0,1/2]$. Its expansion is
\[
 P(3-u,\tau)=P(3,\tau)
   +p_1(\tau)u+p_2(\tau)u^2+p_3(\tau)u^3,
\]
where
\[
 \begin{aligned}
 P(3,\tau)&=(1-3\tau)(2-21\tau+18\tau^2)>0,\\
 p_1(\tau)&=12-6\tau-63\tau^2+54\tau^3>10,\\
 p_2(\tau)&=-7+11\tau+15\tau^2-18\tau^3\ge-7,\\
 p_3(\tau)&=(1-2\tau)(1-\tau^2)>0.
 \end{aligned}
\]
These bounds hold for $0\le\tau\le1/10$ and imply
$P(\mu,\tau)\ge P(3,\tau)+u(10-7u)>0$.

If $\mathcal D_3\le0$, then
$\partial_\mu[k(I_3-I_1)]
=\mathcal W_3\mathcal D_3-\mathcal W_1\mathcal D_1<0$.
If $\mathcal D_3>0$, the two bounds give
$\mathcal W_3\mathcal D_3
 <3\mathcal W_1(\mathcal D_1/3)=\mathcal W_1\mathcal D_1$,
so the same conclusion holds.
The gap is therefore decreasing and stays negative from
$\mu=27/10$ through $\mu=3$.
\end{proof}

\begin{lemma}[The four subsequent interval comparisons]
\label{lem:plus-four-intermediate-intervals}
For each row below, throughout the displayed interval and for every
indicated committee size, we have
$\xi_\ell(\mu,1/k)>\underline\xi$ and $I_\ell(p)<I_1(p)$.
\[
 \begin{array}{c|c|c|c}
 \mu\text{ interval}&\ell&\underline\xi&k\\\hline
 {[3,7/2]}&4&16/9&k\ge10\\
 {[7/2,9/2]}&5&9/4&k\ge10\\
 {[9/2,6]}&7&18/5&k\ge10\\
 {[6,9]}&10&21/4&k\ge11
 \end{array}
\]
\end{lemma}
\begin{proof}
Fix a row, write $\mu_0$ for its left endpoint, and put $\tau=1/k$.
We first obtain its probability lower bound, then compare the rates.

\emph{Step 1: bound the scaled qualifying probability.}
By the third part of \cref{lem:plus-interval-probability-tools},
it suffices to check the two endpoints.
At an endpoint, put $j=\ell-1$.
When $j\ge\mu$, the first part of that lemma gives
\[
 \xi_\ell(\mu,1/k)
 >\mu e^{-\mu}\sum_{v=0}^j\frac{\mu^v}{v!}.
\]
For $(\mu,j)=(7/2,3)$ and $(9/2,4)$, its second part instead gives
\[
 \xi_\ell(\mu,1/k)
 \ge\mu\Prb[\operatorname{Bin}(10,\mu/10)\le j],
\]
since $10\ge j/(\mu-j)$ in both cases.
To obtain rational lower bounds in the Poisson cases $j\ge\mu$,
choose a rational upper bound $U_\mu>e^\mu$ and set
\[
 L=\frac{\mu}{U_\mu}\sum_{v=0}^j\frac{\mu^v}{v!}.
\]
We use the elementary bounds
\[
 \begin{array}{c|ccccc}
 \mu&3&7/2&9/2&6&9\\\hline
 U_\mu&201/10&100/3&91&405&8121
 \end{array}
 \qquad(e^\mu<U_\mu).
\]
For example, at $\mu=3$ and $j=3$,
\[
 \mu\sum_{v=0}^j\frac{\mu^v}{v!}
 =3\left(1+3+\frac92+\frac{27}{6}\right)=39,
 \qquad
 L=\frac{39}{201/10}=\frac{130}{67}.
\]
For the two finite-binomial cases
$(\mu,j)=(7/2,3)$ and $(9/2,4)$, we instead evaluate
\[
 L=\mu\sum_{v=0}^j\binom{10}{v}
       \left(\frac{\mu}{10}\right)^v
       \left(1-\frac{\mu}{10}\right)^{10-v}
\]
exactly as a rational number.

Evaluating these explicit bounds gives the following 
lower bounds $L$, where the final column verifies $L>\underline\xi$.
\begin{center}
\small
\begin{tabular}{@{}ccll@{}}
\toprule
$\mu$&$j$&Lower bound $L$&$L-\underline\xi$\\\midrule
$3$&3&$130/67$&$98/603$\\
$7/2$&3&$9207780133097/5120000000000$
 &$950021197873/46080000000000$\\
$7/2$&4&$2583/1024$&$279/1024$\\
$9/2$&4&$23242963583367/10240000000000$
 &$202963583367/10240000000000$\\
$9/2$&6&$3447189/931840$&$18513/186368$\\
$6$&6&$2446/675$&$16/675$\\
$6$&9&$5174/945$&$851/3780$\\
$9$&9&$31985979/6063680$&$151659/6063680$\\\bottomrule
\end{tabular}
\end{center}

\emph{Step 2: reduce the rate comparison to two endpoint checks.}
The decrease of $H_\ell$ in its probability argument and
\cref{lem:plus-interval-jr-bound} give
\[
 \begin{aligned}
 k(I_\ell-I_1)
 &<H_\ell(\underline\xi,\tau)
   -\mathcal J(\mu_0)-\mathcal K(\mu_0)\tau
 =:V(\tau).
 \end{aligned}
\]
Here we also used the increase of the JR rate with $\mu$ to
replace $\mu$ by $\mu_0$ in its lower bound.
For fixed $\underline\xi$, $H_\ell(\underline\xi,\tau)$ is convex
in $\tau$ by \eqref{eq:plus-interval-rate-calculus}.
Thus $V$ is convex on $[0,\tau_{\max}]$, where
$\tau_{\max}=1/10$ for the first three rows and $1/11$ for the last.
It suffices to prove $V(0)<0$ and $V(\tau_{\max})<0$.

The explicit expressions above satisfy the following strict bounds:
\[
 \begin{array}{c|c|c|c|c|c}
 \ell&\tau_{\max}&H_\ell(\underline\xi,0)<
 &H_\ell(\underline\xi,\tau_{\max})<
 &\mathcal J(\mu_0)>&\mathcal K(\mu_0)>\\\hline
 4&1/10&103/100&7/5&26/25&4\\
 5&1/10&5/4&11/6&4/3&5\\
 7&1/10&19/15&5/2&19/10&6\\
 10&1/11&7/4&24/5&16/5&18
 \end{array}
\]
In every row the zero-endpoint upper bound is below the lower
bound on $\mathcal J(\mu_0)$.
At $\tau=\tau_{\max}$, the upper bound on $H_\ell$ is no greater
than the sum of the listed lower bounds on
$\mathcal J(\mu_0)$ and $\mathcal K(\mu_0)\tau_{\max}$.
For $\ell=5,7$ these rational bounds meet, but their strictness
still gives $V(\tau_{\max})<0$.
Convexity now yields
\[
 V(\tau)\le
 \left(1-\frac{\tau}{\tau_{\max}}\right)V(0)
 +\frac{\tau}{\tau_{\max}}V(\tau_{\max})<0.
\]
Hence $I_\ell<I_1$ throughout each of the four intervals.
\end{proof}

\subsection{Continuing beyond nine expected approved winners}
\label{app:plus-large-mean-rate-cover}
This subsection proves \cref{lem:plus-large-mean-rate-cover} in
the main text. 
Write
\[
 \eta_\ell(p)=\eta_{\Ep}^{(\ell)}(p)
 =p\Prb[\operatorname{Bin}(k,p)<\ell],
 \qquad I_\ell(p)=D(\ell/k\|\eta_\ell(p)).
\]
In particular, $\eta_1=p(1-p)^k$ and
$I_k=-\log[p(1-p^k)]$.

\begin{lemma}[An elementary lower bound on the JR rate]
\label{lem:plus-jr-elementary-lower-bound}
For every integer $k\ge2$ and density $0<p<1$, the JR rate
$I_1(p)=D(1/k\|p(1-p)^k)$ satisfies
\begin{equation}\label{eq:plus-jr-elementary-lower-bound}
 I_1(p)>-\log(1-p)-\frac{\log(kp)+1}{k}.
\end{equation}
\end{lemma}
\begin{proof}
Expanding the binary divergence gives
\[
 \begin{aligned}
 kI_1={}&-\log(kp)-k\log(1-p)
 +(k-1)\log(1-1/k)\\
 &-(k-1)\log(1-\eta_1),
 \qquad \eta_1=p(1-p)^k.
 \end{aligned}
\]
To obtain a lower bound, first discard the positive term
$-(k-1)\log(1-\eta_1)$.
For the remaining correction, apply
$\log(1-x)>-x/(1-x)$ at $x=1/k$:
\[
 (k-1)\log(1-1/k)
 >-(k-1)\frac{1/k}{1-1/k}=-1.
\]
Consequently,
\[
 kI_1>-\log(kp)-k\log(1-p)-1.
\]
Dividing by $k$ gives
\eqref{eq:plus-jr-elementary-lower-bound}.
\end{proof}

\begin{lemma}[Continuing beyond nine expected approved winners]
\label{lem:plus-concentration-rate-comparison}
For every integer $k\ge3$ and $0<p<3/5$ with $\mu=kp\ge9$,
the level $\ell=\lceil\mu+\sqrt\mu\rceil$ satisfies
$2\le\ell<k$ and $I_\ell(p)<I_1(p)$.
\end{lemma}
\begin{proof}
\emph{Step 1: choose the level and bound its qualifying probability.}
With $\mu\ge9$, we have
\[
 2\le\ell\le\mu+\sqrt\mu+1\le\frac{13}{9}\mu,
 \qquad \frac\ell k\le\frac{13}{9}p<\frac{13}{15}<1.
\]
The level is therefore valid, i.e., $2 \le \ell < k$.
For one voter, let $X_W\sim\operatorname{Bin}(k,p)$ denote
the number of committee members they approve.
It has mean $\mu$ and variance $\mu(1-p)$.
Cantelli's inequality and $\ell-\mu\ge\sqrt\mu$ give
\[
 \Prb[X_W\ge\ell]
 \le\frac{\mu(1-p)}{\mu(1-p)+(\ell-\mu)^2}\le\frac12.
\]
Independence of outsider and winner approvals now gives
$\eta_\ell=p\Prb[X_W<\ell]\ge p/2$.

\emph{Step 2: bound the level rate above and JR's rate below.}
Put $\kappa_{\mathrm{conc}}=13/9$.
By \cref{prop:mechanism-rare-regime},
$p/2\le\eta_\ell<\ell/k\le\kappa_{\mathrm{conc}} p<1$.
The monotonicity of binary divergence in its two arguments therefore
implies
\[
 I_\ell=D(\ell/k\|\eta_\ell)
 \le D(\ell/k\|p/2)\le D(\kappa_{\mathrm{conc}} p\|p/2).
\]
The bound \eqref{eq:plus-jr-elementary-lower-bound} from
\cref{lem:plus-jr-elementary-lower-bound}, together with the decrease
of $(\log\mu+1)/\mu$ for $\mu\ge9$, yields
\[
 I_1> -\log(1-p)-\frac{\log9+1}{9}p.
\]
It remains to prove positivity of the scalar difference
\[
 g_{\mathrm{conc}}(p):=-\log(1-p)-\frac{\log9+1}{9}p
                -D(\kappa_{\mathrm{conc}} p\|p/2)
 \qquad(0<p\le3/5).
\]

\emph{Step 3: prove positivity by concavity.}
We show that $g_{\mathrm{conc}}(p)/p$ is concave on $[0,3/5]$,
using its continuous value at zero.
The coefficient of $p^j$, $j\ge2$, in
$[D(\kappa_{\mathrm{conc}} p\|p/2)+\log(1-p)]/p$ is
\[
 \gamma_j=
 \frac{\kappa_{\mathrm{conc}}^{j+1}-2^{-j-1}}{j(j+1)}
 -\frac{\kappa_{\mathrm{conc}}-1/2}{j2^j}-\frac1{j+1}.
\]
Set
\[
 \Gamma_j=j(j+1)\gamma_j
 =\kappa_{\mathrm{conc}}^{j+1}-j-\bigl[(j+1)\kappa_{\mathrm{conc}}-j/2\bigr]2^{-j}.
\]
Then $\Gamma_2=263/1458>0$ and
\[
 \Gamma_{j+1}-\kappa_{\mathrm{conc}}\Gamma_j
 =j(\kappa_{\mathrm{conc}}-1)-1+(j+1)(\kappa_{\mathrm{conc}}-1/2)^2\,2^{-j}>0.
\]
It is easy to see that it is positive for all $j \ge 2$.
Thus every $\gamma_j$ is positive, so the coefficient of $p^j$
in $g_{\mathrm{conc}}(p)/p$ is $-\gamma_j<0$ for every $j\ge2$.

To justify differentiating this series, recall that the expansions
use $-\log(1-x)=\sum_{j\ge1}x^j/j$, with arguments
$p$, $p/2$, and $\kappa_{\mathrm{conc}}p$.
They are valid for $|p|<1/\kappa_{\mathrm{conc}}=9/13$.
Since $[0,3/5]$ lies strictly inside this range, the resulting
power series and its first two derivatives converge uniformly
there; at zero, we use the continuous extension of
$g_{\mathrm{conc}}(p)/p$.

We may therefore differentiate term by term:
\[
 \frac{d^2}{dp^2}\left(\frac{g_{\mathrm{conc}}(p)}p\right)
 =-\sum_{j\ge2}j(j-1)\gamma_jp^{j-2}<0.
\]
The constant and linear terms disappear, and every remaining
term is nonpositive, with the $j=2$ term strictly negative.
This proves concavity on $[0,3/5]$.

The endpoint values satisfy
\[
 \begin{aligned}
 9\lim_{p\downarrow0}\frac{g_{\mathrm{conc}}(p)}p
 &=\frac{35}{2}-13\log(26/9)-\log9-1 > \frac{39}{80},\\
 9\frac{g_{\mathrm{conc}}(3/5)}{3/5}
 &=15\log(5/2)-13\log(26/9)
   +2\log(21/4)-\log9-1 > \frac{11}{400}.
 \end{aligned}
\]
Concavity places $g_{\mathrm{conc}}(p)/p$ above the line joining its
positive endpoint values. Hence $g_{\mathrm{conc}}(p)>0$, and the
rate bounds in Step~2 give $I_\ell<I_1$.
\end{proof}

\subsection{The all-voter level at high approval densities}
\label{app:plus-high-density-rate-cover}
This subsection proves \cref{lem:plus-high-density-rate-cover} in
the main text.

\begin{lemma}[The all-voter rate has one crossing with JR]
\label{lem:plus-all-voter-crossing}
For every integer $k\ge3$, the gap $I_k(p)-I_1(p)$ has exactly
one zero in $(0,1)$, is positive before that zero, and is negative
after it.
\end{lemma}
\begin{proof}
Put
\[
 \mathcal S_k(p)=1+p+\cdots+p^{k-1},\qquad
 \mathcal L_k(p)
 =\frac{p\mathcal S_k(p)^{k/(k-1)}}{1-\eta_1(p)}.
\]
Expanding the two rates and using
$1-p^k=(1-p)\mathcal S_k(p)$ gives
\[
 k(I_k-I_1)
 =(k-1)\log\frac{k^{k/(k-1)}}{(k-1)\mathcal L_k(p)}.
\]
We show that $\mathcal L_k$ strictly increases.
Its logarithmic derivative is
\[
 \frac{\mathcal L_k'}{\mathcal L_k}
 =\frac1p+\frac{\eta_1'}{1-\eta_1}
  +\frac{k}{k-1}\frac{\mathcal S_k'}{\mathcal S_k}.
\]
The last term $\frac{k}{k-1}\frac{\mathcal S_k'}{\mathcal S_k}$ is positive, and the first two terms satisfy
\[
 \frac1p+\frac{\eta_1'}{1-\eta_1}
 =\frac{1-kp^2(1-p)^{k-1}}{p(1-\eta_1)}>0.
\]
We have
\[
 \mathcal L_k'(p)>0,\qquad
 \lim_{p\downarrow0}\mathcal L_k(p)=0,\qquad
 \lim_{p\uparrow1}\mathcal L_k(p)=k^{k/(k-1)}.
\]
For $k\ge3$,
\[
 0<\frac{k^{k/(k-1)}}{k-1}<k^{k/(k-1)}.
\]
Continuity and strict monotonicity therefore give a unique
$p_k^{\Ep}\in(0,1)$ satisfying
\[
 \mathcal L_k(p_k^{\Ep})=\frac{k^{k/(k-1)}}{k-1},
\]
competing the proof.
\end{proof}

\begin{lemma}[The all-voter level beats JR at higher densities]
\label{lem:plus-all-voter-dense-comparison}
The inequality $I_k(p)<I_1(p)$ holds in each of the following ranges:
\[
 \begin{array}{c|c}
 k&p\\\hline
 3&[3/4,1)\\
 4&[7/10,1)\\
 5,6&[2/3,1)\\
 k\ge7&[3/5,1).
 \end{array}
\]
\end{lemma}
\begin{proof}
We first check the starting density in each row.
For the small sizes, use
$\eta_1=p(1-p)^k$ and $\eta_k=p(1-p^k)$.
Since $I_1=D(1/k\|\eta_1)$ and $I_k=-\log\eta_k$,
expanding the divergence gives
\begin{equation}\label{eq:plus-all-voter-endpoint-ratio}
 \exp\{k(I_k-I_1)\}
 =\frac{k^k\eta_1(1-\eta_1)^{k-1}}
 {(k-1)^{k-1}\eta_k^k}.
\end{equation}
For each case, we verify that $\exp\{k(I_k-I_1)\} < 1$:
\[
 \begin{array}{c|c|c}
 k&p&\exp\{k(I_k-I_1)\}\\\hline
 3&3/4&192027/202612\\
 4&7/10&51225337612544/77598241440237\\
 5&2/3&872946574503125/1713058619600896\\
 6&2/3&9384188094/34927046875
 \end{array}
\]
Thus $I_k<I_1$ at these four starting densities.

For $k\ge7$, apply \eqref{eq:plus-jr-elementary-lower-bound} from
\cref{lem:plus-jr-elementary-lower-bound} at $p=3/5$ to obtain
\[
 I_1(3/5)>\log(5/2)-\frac{\log(3k/5)+1}{k}.
\]
The function $(\log(3k/5)+1)/k$ decreases with $k\ge7$.
Hence
\[
 I_1(3/5)>
 \log(5/2)-\frac{\log(21/5)+1}{7}
 >\frac{11}{20}.
\]
On the other hand, for every $k\ge7$,
\[
 I_k(3/5)
 =-\log\left[\frac35\left(1-\left(\frac35\right)^k\right)\right]
 <\frac{11}{20}.
\]
Thus $I_k<I_1$ also at $3/5$ for all $k\ge7$.
Finally, \cref{lem:plus-all-voter-crossing} shows that each strict
starting comparison persists at every larger density below one.
\end{proof}

\subsection{Intermediate rate comparisons for small committees}
\label{app:plus-small-intermediate-rate-cover}
This subsection proves \cref{lem:plus-small-intermediate-rate-cover}
in the main text.

\begin{lemma}[The required small-size gaps have one minimum]
\label{lem:plus-small-later-rate-shapes}
For each pair
\[
 (k,\ell)\in\{(4,3),(5,4),(6,4),(7,4),(8,4),(9,4)\},
\]
the gap $I_\ell(p)-I_1(p)$ strictly decreases to one minimum and
then strictly increases. In particular, if it is negative at
two densities, it is negative throughout the interval between them.
\end{lemma}
\begin{proof}
We determine the sign of the derivative, then use it to
establish the shape of the rate gap.

\emph{Step 1: reduce the derivative sign to a polynomial sign.}
Put $\omega=p/(1-p)$.
By \eqref{eq:plus-small-size-derivative}, the derivative of
$k(I_\ell-I_1)$ with respect to $\omega$ has the same sign as
the polynomial $\mathcal N_{k,\ell}(\omega)$ defined in
\eqref{eq:plus-small-size-derivative-numerator}, because the
denominator in that derivative formula is positive.

For each listed pair $(k,\ell)$, substitute its values into the numerator formula, multiply out the products, and collect
equal powers of $\omega$.
The following table records the resulting signs.
An index $j$ refers to the coefficient of $\omega^j$;
the two index ranges cover every coefficient.
\begin{center}
\small
\begin{tabular}{cc|c|c|c|c}
\toprule
$k$&$\ell$&Degree
&\shortstack{Negative coefficients\\indices $j$}
&\shortstack{Positive coefficients\\indices $j$}
&Leading coefficient\\\midrule
4&3&12&$0,\ldots,9$&$10,\ldots,12$&12\\
5&4&15&$0,\ldots,12$&$13,\ldots,15$&30\\
6&4&17&$0,\ldots,12$&$13,\ldots,17$&120\\
7&4&19&$0,\ldots,12$&$13,\ldots,19$&315\\
8&4&21&$0,\ldots,12$&$13,\ldots,21$&672\\
9&4&23&$0,\ldots,12$&$13,\ldots,23$&1260\\\bottomrule
\end{tabular}
\end{center}
For example, the first row says that
$\mathcal N_{4,3}$ has negative coefficients in degrees
zero through nine, followed by positive coefficients
in degrees ten through twelve.
Its coefficient of $\omega^{12}$ is $12$.

\emph{Step 2: show that the polynomial changes sign exactly once.}
In every row, the coefficients have exactly one sign change,
from negative to positive.
Descartes' rule of signs therefore gives at most one positive root.
Moreover,
\[
 \mathcal N_{k,\ell}(0)<0,\qquad
 \lim_{\omega\to\infty}\mathcal N_{k,\ell}(\omega)=+\infty,
\]
because the constant coefficient is negative and the leading
coefficient is positive.
Continuity gives at least one positive root, so there is
exactly one; denote it by $\omega_{\min}$.
There are no other positive roots, and hence
\[
 \mathcal N_{k,\ell}(\omega)
 \begin{cases}
 <0,&0<\omega<\omega_{\min},\\
 >0,&\omega>\omega_{\min}.
 \end{cases}
\]

\emph{Step 3: translate this sign change into the rate-gap shape.}
Since
\[
 \frac{d\omega}{dp}=\frac1{(1-p)^2}>0,
\]
the derivative of $I_\ell-I_1$ with respect to $p$
has the same signs.
Thus the gap strictly decreases until
\[
 p_{\mathrm{turn}}^{\Ep}=\frac{\omega_{\min}}{1+\omega_{\min}},
\]
and strictly increases afterwards.

Finally, a function with this shape attains its maximum
on any closed interval at an endpoint.
Therefore, if $p_L^{\Ep}<p_U^{\Ep}$ and the gap is negative at both endpoints,
then for every $p\in[p_L^{\Ep},p_U^{\Ep}]$,
\[
 I_\ell(p)-I_1(p)
 \le\max\{I_\ell(p_L^{\Ep})-I_1(p_L^{\Ep}),\,
          I_\ell(p_U^{\Ep})-I_1(p_U^{\Ep})\}<0.
\]
This proves the final assertion.
\end{proof}

\begin{lemma}[Endpoint comparisons for the intermediate small-size levels]
\label{lem:plus-small-later-endpoints}
In every row below, the indicated intermediate level satisfies
$I_\ell(p_L^{\Ep})<I_1(p_L^{\Ep})$ and $I_\ell(p_U^{\Ep})<I_1(p_U^{\Ep})$.
\[
 \begin{array}{c|c|c|c}
 \text{Committee size } k&\text{Level }\ell&p_L^{\Ep}&p_U^{\Ep}\\\hline
 4&3&3/5&7/10\\
 5&4&1/2&2/3\\
 6&4&3/7&2/3\\
 7&4&3/8&3/5\\
 8&4&1/3&3/5\\
 9&4&3/10&3/5
 \end{array}
\]
\end{lemma}
\begin{proof}
All the required comparisons can be checked by exact rational
arithmetic using \eqref{eq:plus-small-size-exact-rate-ratio}.
Explicitly, for a rational density $p=u/v$ with positive integers
$u<v$, define the common denominator and probability numerators by
\[
 \mathrm{den}=v^{k+1},\qquad
 \mathrm{num}_1=u(v-u)^k,\qquad
 \mathrm{num}_\ell=u\sum_{j=0}^{\ell-1}\binom{k}{j}u^j(v-u)^{k-j}.
\]
Then $\eta_1=\mathrm{num}_1/\mathrm{den}$, $\eta_\ell=\mathrm{num}_\ell/\mathrm{den}$, and
\begin{equation}\label{eq:plus-small-later-exact-ratio}
 \exp\{k(I_\ell-I_1)\}
 =\frac{\ell^\ell(k-\ell)^{k-\ell}\mathrm{num}_1(\mathrm{den}-\mathrm{num}_1)^{k-1}}
 {(k-1)^{k-1}\mathrm{num}_\ell^\ell(\mathrm{den}-\mathrm{num}_\ell)^{k-\ell}},
 \qquad0^0=1.
\end{equation}
Substitution in \eqref{eq:plus-small-later-exact-ratio} gives the following exact endpoint ratios, where $\exp\{k(I_\ell-I_1)\} < 1$ always holds on both endpoints: 
\begingroup
\footnotesize
\[
 \begin{array}{cc|cc|c|c}
 k&\ell&p_L^{\Ep}&p_U^{\Ep}&\exp\{k[I_\ell(p_L^{\Ep})-I_1(p_L^{\Ep})]\}&\exp\{k[I_\ell(p_U^{\Ep})-I_1(p_U^{\Ep})]\}\\\hline
 4&3&3/5&7/10&\dfrac{29132817533}{42497239968}&\dfrac{983086264415737}{1932868971671337}\\[14pt]
 5&4&1/2&2/3&\dfrac{15752961}{17365088}&\dfrac{279342903841}{1100251704856}\\[14pt]
 6&4&3/7&2/3&\dfrac{162251^{5}}{2^{14}\cdot 3^{3}\cdot 37^{2}\cdot 179^{4}\cdot 14827^{2}}\approx 0.823&\dfrac{2039938875642496}{8729420713214161}\\[14pt]
 7&4&3/8&3/5&\dfrac{7^{9}\cdot 337609^{6}}{2^{12}\cdot 3^{6}\cdot 5^{13}\cdot 17^{3}\cdot 43^{3}\cdot 127^{4}\cdot 587^{3}}\approx 0.798&\dfrac{19^{12}\cdot 23^{6}\cdot 47^{6}}{2^{7}\cdot 3^{6}\cdot 5^{7}\cdot 233^{3}\cdot 277^{3}\cdot 283^{4}}\approx 0.281\\[14pt]
 8&4&1/3&3/5&\dfrac{19427^{7}}{2^{8}\cdot 7^{11}\cdot 19^{4}\cdot 29^{4}\cdot 73^{4}}\approx 0.788&\dfrac{11^{3}\cdot 177487^{7}}{2^{8}\cdot 3^{3}\cdot 5^{8}\cdot 7^{7}\cdot 13^{4}\cdot 53^{4}\cdot 2447^{4}}\approx 0.411\\[14pt]
 9&4&3/10&3/5&\dfrac{5^{5}\cdot 101^{8}\cdot 97811279^{8}}{2^{25}\cdot 3^{3}\cdot 7^{19}\cdot 443^{4}\cdot 48733^{5}\cdot 80141^{5}}\approx 0.784&\dfrac{5^{5}\cdot 9764089^{8}}{2^{43}\cdot 3^{3}\cdot 379^{4}\cdot 9183481^{5}}\approx 0.807\\[14pt]
 \end{array}
\]
\endgroup
\end{proof}

\subsection{Bounds for the Plus/Baseline threshold}
\label{app:plus-threshold-bounds}
This subsection supplements the uniform bounds in
\cref{prop:plus-baseline-threshold-scale} in the main text.
Recall $p_*^{\Ep}(k)=p_{2,-}^{\Ep}(k)$.
We prove the lower and upper bounds separately, using only the
calculus estimates needed for these two signs.

\paragraph{Scaled probabilities and rate derivatives.}
Recall the continuous interpolation used in
\cref{lem:plus-level-two-negative-point,lem:plus-level-two-convexity-point}:
\begin{equation}\label{eq:plus-threshold-scaled-quantities}
 \xi_1(\mu,\tau)=\mu(1-\mu\tau)^{1/\tau},\qquad
 \xi_2(\mu,\tau)=\xi_1(\mu,\tau)
       \left(1+\frac\mu{1-\mu\tau}\right).
\end{equation}
At $\tau=0$, the continuous values are $\xi_1=\mu e^{-\mu}$
and $\xi_2=\mu(1+\mu)e^{-\mu}$.
For $\ell=1,2$ and $0<\xi<\ell$, define
\[
 \mathcal V_\ell(\xi,\tau)
 =\ell\log\frac\ell\xi+
 (1/\tau-\ell)\log\frac{1-\ell\tau}{1-\xi\tau},
 \qquad
 \mathcal V_\ell(\xi,0)=\ell\log(\ell/\xi)-\ell+\xi.
\]
Thus $\Psi=\mathcal V_2(\xi_2,\tau)-\mathcal V_1(\xi_1,\tau)$,
and at $\tau=1/k$, $\mu=kp$, we have $\Psi=k(I_2-I_1)$.
Its value at $\tau=0$ is the function $g$ in
\eqref{eq:plus-baseline-limiting-gap}.

For any positive twice differentiable path $\xi_\ell=\xi_\ell(\tau)$,
put
\begin{equation}\label{eq:plus-threshold-path-factors}
 L_\ell=-\frac{\xi_\ell'}{\xi_\ell},\qquad
 B_\ell=\frac{\ell-\xi_\ell}{1-\tau\xi_\ell},\qquad
 J_\ell=\int_{\xi_\ell}^{\ell}
             \frac{\ell-v}{(1-\tau v)^2}\,dv.
\end{equation}
The identity
\[
 \mathcal V_\ell(\xi,\tau)-\mathcal V_\ell(\xi,0)
 =\int_\xi^\ell\frac{\tau(\ell-v)}{1-\tau v}\,dv
\]
and differentiation give
\begin{align}
 \frac{d}{d\tau}\mathcal V_\ell(\xi_\ell,\tau)
 &=B_\ell L_\ell+J_\ell,
 \label{eq:plus-threshold-path-first}\\
 \frac{d^2}{d\tau^2}\mathcal V_\ell(\xi_\ell,\tau)
 &=\frac{\xi_\ell\{(1-\ell\tau)L_\ell^2
                   +2(\ell-\xi_\ell)L_\ell\}}
         {(1-\tau\xi_\ell)^2}+B_\ell L_\ell'
   +2\int_{\xi_\ell}^{\ell}
          \frac{v(\ell-v)}{(1-\tau v)^3}\,dv.
 \label{eq:plus-threshold-path-second}
\end{align}
These formulas apply on the paths below, where
$\ell\tau<1$ and $0<\xi_\ell<\ell$.

\begin{lemma}[A uniform lower bound for the threshold]
\label{lem:plus-threshold-lower-bound}
For every integer $k\ge3$,
\[
 p_*^{\Ep}(k)>\frac9{4(k+1)}.
\]
\end{lemma}
\begin{proof}
Recall the scaled rate gap from \eqref{eq:plus-level-two-scaled-gap}:
\[
 \begin{aligned}
 \Psi(\mu,\tau)
 ={}&2\log\frac2{\xi_2}-\log\frac1{\xi_1}\\
 &+(1/\tau-2)\log\frac{1-2\tau}{1-\xi_2\tau}
 -(1/\tau-1)\log\frac{1-\tau}{1-\xi_1\tau},
 \end{aligned}
\]
where $\xi_1=\xi_1(\mu,\tau)$ and $\xi_2=\xi_2(\mu,\tau)$
are given in \eqref{eq:plus-threshold-scaled-quantities}.
At $\tau=1/k$ and $\mu=kp$, this is $k[I_2(p)-I_1(p)]$;
at $\tau=0$, use its continuous value $g(\mu)$.
We evaluate this gap along $\mu=9/[4(1+\tau)]$, writing
\[
 \Upsilon(\tau)=\Psi\!\left(\frac9{4(1+\tau)},\tau\right).
\]
We prove the stronger estimate
\begin{equation}\label{eq:plus-threshold-lower-margin}
 \Upsilon(\tau)>\frac1{2500}\qquad(0\le\tau\le1/3).
\end{equation}
Along this curve, abbreviate the probabilities in
\eqref{eq:plus-threshold-scaled-quantities} by $\xi_1,\xi_2$.
Set $h=9/4$, $\chi=5/4$, $\Delta=1-\chi\tau$ and $\upsilon=1+h/\Delta$, so $\xi_2=\xi_1\upsilon$.
Along this curve, the logarithmic expansion in
\eqref{eq:plus-level-two-curvealpha} reads
\[
 -\log\xi_1=h-\log h+\sum_{j\ge1}\alpha_j\tau^j,
 \qquad \alpha_j=\frac{j\chi^{j+1}-(-1)^j}{j(j+1)}.
\]
In particular,
\[
 \alpha_1=41/32,\quad\alpha_2=31/64,\quad\alpha_3=2131/3072.
\]
First we establish a useful linear upper bound valid on the whole interval:
\begin{equation}\label{eq:plus-threshold-linear-probability-bound}
 \xi_1\le \xi_{1,0}(1-6\tau/5)<\overline\xi_1(\tau):=\frac{19}{80}(1-6\tau/5),
 \qquad \xi_{1,0}=h\mathrm e^{-h}<19/80.
\end{equation}
For $j\ge3$, $\alpha_j\ge(6/5)^j/j$. For $j=3$ this is direct. For $j\ge4$, use $j\chi\ge j+1$ and
\[
 (j+1)\{\chi^j-(6/5)^j\}\ge5\{(5/4)^4-(6/5)^4\}>1
\]
in the coefficient formula. The difference of the two logarithmic series is therefore at least
\[
 (13/160)\tau-(377/1600)\tau^2\ge13\tau/4800>0
\]
for $0<\tau\le1/3$, proving \eqref{eq:plus-threshold-linear-probability-bound}. It also gives
\begin{equation}\label{eq:plus-threshold-second-probability-bound}
 \xi_2\le\overline\xi_1 \upsilon<31/40,
 \qquad \frac{31}{40}-\overline\xi_1 \upsilon
 =\frac{570\tau^2-407\tau-5}{400(5\tau-4)}>0.
\end{equation}

\emph{The interval $0\le \tau\le1/50$.}
Let $L_1=-\xi_1'/\xi_1$, $L_2=-\xi_2'/\xi_2$. Then
\[
 L_2=L_1-V,\qquad V=\frac{h\chi}{\Delta(\Delta+h)}.
\]
Recall that
\[
 -\log\xi_1=h-\log h+\sum_{j\ge1}\alpha_j\tau^j,
 \qquad L_1=-\frac{\xi_1'}{\xi_1}.
\]
Differentiating twice gives
\[
 L_1'
 =2\alpha_2+\sum_{j\ge3}j(j-1)\alpha_j\tau^{j-2}
 \ge2\alpha_2=\frac{31}{32},
\]
since $\alpha_2=31/64$ and every remaining term is nonnegative
for $\tau\ge0$.
For its upper bound, the terms from $j=3$ onward are at most
\[
 \chi^4\tau\frac{2-\chi\tau}{(1-\chi\tau)^2}+\frac{\tau}{1-\tau};
\]
at $\tau\le1/50$ their sum plus $31/32$ is less than $9/8$.
Hence $L_1<41/32+(9/8)/50<4/3$.
Also $\xi_1> (9/38)(1-4\tau/3)>23/100$.
Thus $\xi_2> (23/100)(13/4)>37/50$, whereas \eqref{eq:plus-threshold-second-probability-bound} gives $\xi_2<4/5$.
The derivative
\[
 V'=\frac{h\chi^2(2\Delta+h)}{\Delta^2(\Delta+h)^2}<8/5
\]
follows by using $\Delta\ge39/40$ in the denominator and $\Delta\le1$ in the numerator. Consequently
\begin{equation}\label{eq:plus-threshold-path-bounds}
 L_2'>-101/160,
 \qquad B_2=\frac{2-\xi_2}{1-\tau\xi_2}<13/10.
\end{equation}
Moreover $L_2>0$: $L_1\ge41/32$ and
$V\le h\chi/[(39/40)(129/40)]<1$.
Equation~\eqref{eq:plus-threshold-path-second} therefore gives
\[
 (\mathcal V_2(\xi_2,\tau))''>-1313/1600.
\]
For level one, the same equation gives
\[
 (\mathcal V_1(\xi_1,\tau))''<
 \frac{10/9}{(199/200)^2}+\frac{200}{199}\frac98
 +\frac1{3(49/50)^3}<3.
\]
It follows that $\Upsilon''>-4$ on this interval.

For the limiting gap $g$ in \eqref{eq:plus-baseline-limiting-gap},
we have $\Upsilon(0)=g(h)>7/5000$. Direct evaluation of
\eqref{eq:plus-threshold-path-first}, writing $v=h\mathrm e^{-h}$, gives
\[
 \Upsilon'(0)=\frac{7956v^2-9269v+1748}{1664}>-1/100.
\]
The polynomial decreases for $9/38<v<19/80$, and at $v=19/80$ its value plus $1/100$ is $19233/2662400>0$.
Taylor's integral remainder now gives
\[
 \Upsilon(\tau)>7/5000-\tau/100-2\tau^2\ge1/2500
 \quad(0\le \tau\le1/50).
\]

\emph{The remaining interval $1/50\le \tau\le1/3$.}
We prove $\Upsilon'(\tau)>0$. From the positive series,
\[
 L_1\ge L(\tau):=41/32+(31/32)\tau+(2131/1024)\tau^2<2.
\]
Furthermore $L-V>0$: after multiplication by the positive denominator
$1024(5\tau-13)(5\tau-4)$, its numerator is
\[
 53275\tau^4-156335\tau^3+59292\tau^2-59936\tau+22144>0.
\]
Indeed the middle pair is at least $(21541/3)\tau^2$, and
$22144-59936/3>0$.

Using the path factors $B_\ell,L_\ell,J_\ell$ in
\eqref{eq:plus-threshold-path-factors}, with derivatives along the present curve,
\[
 \Upsilon'=(B_2-B_1)L_1-B_2V+J_2-J_1.
\]
Here $B_2-B_1>0$, since its numerator over the positive common denominator is
$1-(1-\tau)\xi_2+(1-2\tau)\xi_1>1-\xi_2>0$. The exact power series for $J_2-J_1$ has coefficients
\[
 C_j=\frac{2^{j+2}-1}{j+2}-2\xi_2^{j+1}+\xi_1^{j+1}
       +\frac{j+1}{j+2}(\xi_2^{j+2}-\xi_1^{j+2}).
\]
All $C_j$ with $j\ge1$ are positive: their first term is at least $7/3$, their negative term is greater than $-2$, and the remaining $\xi_1$ contribution is positive. For $j=1,2,3$, lower bounds follow by discarding the positive $\xi_1$ part and replacing $\xi_2$ by $31/40$;
the derivative of $-2\xi_2^{j+1}+(j+1)\xi_2^{j+2}/(j+2)$ is
$(j+1)\xi_2^j(\xi_2-2)<0$. They are
\[
 \zeta_1=\frac{46157}{32000},\quad
 \zeta_2=\frac{31637443}{10240000},\quad
 \zeta_3=\frac{729877051}{128000000}.
\]
Keep $C_0=3/2-2\xi_2+\xi_1+(\xi_2^2-\xi_1^2)/2$ exactly. We obtain
\begin{equation}\label{eq:plus-threshold-curve-derivative}
 \Upsilon'\ge(B_2-B_1)L-B_2V+C_0+\zeta_1\tau+\zeta_2\tau^2+\zeta_3\tau^3=:\mathcal F(\tau,\xi_1).
\end{equation}
This function decreases in $\xi_1$ for $0\le \xi_1\le\overline\xi_1(\tau)$.
Thus $\Upsilon'\ge\mathcal F(\tau,\overline\xi_1(\tau))$. Its exact expression is
\begin{equation}\label{eq:plus-threshold-curve-rational-bound}
 \frac{\mathcal P(\tau)}{256000000(5\tau-13)(5\tau-4)^2
 (114\tau^2-95\tau+400)(570\tau^3-1957\tau^2+3235\tau-1600)}.
\end{equation}
The denominator is positive for $0\le \tau\le1/3$.
Substitution of $\overline\xi_1(\tau)$ in $\mathcal F$ and collection of powers
give the following numerator polynomial:
\begin{equation}\label{eq:plus-threshold-curve-polynomial}
\begin{aligned}
\mathcal P(\tau)={}&-94604800000000+5958003560000000\tau\\
&+7283116400500000\tau^{2}-56914841104560000\tau^{3}\\
&-241426683297806000\tau^{4}+1115447995809769400\tau^{5}\\
&-1700508296349190005\tau^{6}+1467181918417140068\tau^{7}\\
&-882876813013280405\tau^{8}+361102114782357650\tau^{9}\\
&-93963641202403500\tau^{10}+11856852693495000\tau^{11}.
\end{aligned}
\end{equation}
With $\mathfrak n=94604800000000$, those coefficients give
\begin{align*}
 \mathcal P/\mathfrak n\ge{}&-1+62\tau+76\tau^2-602\tau^3-2552\tau^4+11790\tau^5-17975\tau^6\\
 &+15508\tau^7-9333\tau^8+3816\tau^9-994\tau^{10}\\
 \ge{}&-1+62\tau+76\tau^2-602\tau^3-2552\tau^4+(17395/3)\tau^5+12397\tau^7
 =:\mathcal P_0(\tau).
\end{align*}
For $1/50\le \tau\le1/10$, this is at least
$-1+62\tau-10\tau^2>0$, by concavity and its positive endpoint values.
For $1/10\le \tau\le1/3$, $\mathcal P_0(\tau)\ge\tau\mathcal R(\tau)$, where
\[
 \mathcal R(\tau)=52+76\tau-602\tau^2-2552\tau^3+(17395/3)\tau^4+12397\tau^6.
\]
Now
\[
 \mathcal R''(\tau)=2(185955\tau^4+34790\tau^2-7656\tau-602)
\]
has exactly one positive zero by Descartes' rule. Thus $\mathcal R'$ first decreases and then increases, and its maximum on this interval is at an endpoint. Both endpoint values are negative:
\[
 \mathcal R'(1/10)=-14553427/150000,
 \qquad \mathcal R'(1/3)=-98/9.
\]
So $\mathcal R$ decreases, and $\mathcal R(\tau)\ge \mathcal R(1/3)=3292/729>0$.
This proves $\Upsilon'>0$ on $[1/50,1/3]$ and establishes \eqref{eq:plus-threshold-lower-margin}.
At $\tau=1/k$, this gives $I_2>I_1$ at $p=9/[4(k+1)]$.
By \cref{lem:plus-level-two-negative-point}, the gap is negative
at the larger density $3/(k+1)$.
The single-minimum shape in \cref{lem:plus-level-two-crossing}
therefore places $9/[4(k+1)]$ strictly before the smaller root,
which is $p_*^{\Ep}(k)$ by \cref{thm:plus-baseline-transition}.
\end{proof}

\begin{lemma}[A uniform upper bound for the threshold]
\label{lem:plus-threshold-upper-bound}
For every integer $k\ge3$,
\[
 p_*^{\Ep}(k)<\frac{227}{100k}.
\]
\end{lemma}
\begin{proof}
For $k=3,4,5$, \cref{lem:plus-small-size-ordering} gives
$p_*^{\Ep}(k)<2/k<227/(100k)$.
For $6\le k\le35$, \cref{lem:plus-level-two-crossing} gives
\[
 p_*^{\Ep}(k)<\frac7{3(k+1)}<\frac{227}{100k};
\]
the last inequality follows from $7k/[3(k+1)]\le245/108<227/100$.
It remains to treat $k\ge36$.
Put $\mu_0=227/100$.
Recall from \eqref{eq:plus-level-two-scaled-gap} that
$\Psi$ is the scaled level-two/JR rate gap:
\[
 \Psi(\mu,1/k)
 =k\bigl[I_2(\mu/k)-I_1(\mu/k)\bigr].
\]
We show that
\[
 \Psi(\mu_0,\tau)<0\qquad(0\le\tau\le1/36).
\]
All derivatives below hold $\mu=\mu_0$ fixed. Abbreviate the
probabilities in \eqref{eq:plus-threshold-scaled-quantities}
by $\xi_1,\xi_2$, and put $z=1-\mu_0\tau$.
Use the path factors in \eqref{eq:plus-threshold-path-factors} for these paths. Let
\[
 L_1=-\partial_\tau\log \xi_1=\mu^2\sum_{j\ge0}\frac{j+1}{j+2}(\mu\tau)^j,
 \qquad V=\frac{\mu^2}{z(z+\mu)},\qquad L_2=L_1-V.
\]
For $\tau\le1/36$, $\mu\tau<8/125$ and $z>117/125$. The positive series imply
\[
 5/2<L_1<3,\qquad 77/10<L_1'<10,
 \qquad 3/2<V<2,\qquad V'>4.
\]
For the upper series bounds one may use
\[
 L_1\le \mu^2\{(1-\mu\tau)^{-1}-1/2\},\quad
 L_1'\le \mu^3\{(1-\mu\tau)^{-2}-1/3\};
\]
for the last bound use
$V'=\mu^3(2z+\mu)/[z^2(z+\mu)^2]$ with $117/125<z\le1$.
All the displayed constant comparisons are strict rational inequalities after setting $\mu=227/100$.

It is easy to check
\[
 21/100<\xi_1<6/25,\qquad18/25<\xi_2<39/50.
\]
Apply \eqref{eq:plus-threshold-path-second}.
For level two, $0<L_2<3/2$, $L_2'<6$ and $B_2<4/3$. 
This gives $(\mathcal V_2(\xi_2,\tau))''<33/2$, and
$(\mathcal V_1(\xi_1,\tau))''>8$.
Consequently $\partial_{\tau\tau}\Psi<17/2$.

At $\tau=0$, $\Psi(\mu,0)=g(\mu)$. If $v=\mu\mathrm e^{-\mu}$, direct differentiation gives
\begin{equation}\label{eq:plus-threshold-fixed-density-derivative}
 \mathcal B(\mu):=\partial_\tau\Psi(\mu,0)
 =\frac{\mu^3-3\mu^2+3\mu+3}{2(\mu+1)}
  -\frac{\mu^3-2\mu^2+4\mu+2}{2}v+\frac{\mu(\mu+2)}2v^2.
\end{equation}
To bound $\mathcal B(\mu_0)$, regard its displayed expression
as a polynomial in $v$:
\[
 \mathcal B_0(v)
 =\frac{\mu_0^3-3\mu_0^2+3\mu_0+3}{2(\mu_0+1)}
 -\frac{\mu_0^3-2\mu_0^2+4\mu_0+2}{2}v
 +\frac{\mu_0(\mu_0+2)}2v^2.
\]
Thus $\mathcal B(\mu_0)=\mathcal B_0(\mu_0e^{-\mu_0})$.
For $0\le v\le1/4$,
\[
 \mathcal B_0'(v)
 \le-\frac{\mu_0^3-2\mu_0^2+4\mu_0+2}{2}
     +\frac{\mu_0(\mu_0+2)}4<0.
\]

The exponential bounds above give
\[
 \frac{117}{500}
 <\mu_0\frac{98}{949}
 <v=\mu_0e^{-\mu_0}
 <\mu_0\frac{100}{967}<\frac14.
\]
Since $\mathcal B_0$ decreases on this interval, substituting
the lower bound for $v$ gives an upper bound:
\[
 \mathcal B(\mu_0)
 <\mathcal B_0(117/500)<-\frac14.
\]

We now combine the value and derivative bounds at $\tau=0$
with the second-derivative bound on $[0,1/36]$.
Taylor's formula with integral remainder gives
\[
 \begin{aligned}
 \Psi(\mu_0,\tau)
 &=g(\mu_0)+\tau\mathcal B(\mu_0)
   +\int_0^\tau(\tau-s)\,
        \partial_{\tau\tau}\Psi(\mu_0,s)\,ds\\
 &\le g(\mu_0)-\frac{\tau}{4}+\frac{17}{4}\tau^2\\
 &=g(\mu_0)-\frac{\tau}{4}(1-17\tau)
 <0.
 \end{aligned}
\]

For every $k\ge36$, take $\tau=1/k$.
Then
\[
 k\bigl[I_2(\mu_0/k)-I_1(\mu_0/k)\bigr]
 =\Psi(\mu_0,1/k)<0.
\]
By the strict signs in \cref{lem:plus-level-two-crossing},
$\mu_0/k$ lies between the two level-two roots.
It is therefore strictly above the smaller root
$p_*^{\Ep}(k)$, proving $p_*^{\Ep}(k)<227/(100k)$.
\end{proof}

\section{Proof of the Core/Baseline Results}
\label{app:core-baseline-transition}

\subsection{The full-size core/JR crossing}
\label{app:cb-full-crossing}
This subsection supplements the proof of
\cref{lem:cb-full-crossing} in the main text.

\begin{lemma}[All additional core rates exceed JR at low density]
\label{lem:cb-low-density-comparison}
Under \cref{setup:ic}, fix $k\ge3$ and $M\ge2$.
For every $0<p\le1/(k+1)$ and every $2\le t\le k$,
\[
 I_{\Core}^{(t)}(p)>I_{\JR}(p).
\]
Here $I_{\Core}^{(t)}$ is the minimum size-$t$ core rate from
\cref{lem:cb-size-reduction}.
\end{lemma}
\begin{proof}
\emph{Bound the qualifying probability.}
The outsider-count comparison in \cref{lem:cb-size-reduction}
allows us to increase the outsider count from $r_t=\min(t,M)$
to the auxiliary count $t$. Thus
\[
 \eta_{\Core}^{(t)}(p)
 \le\Prb[\operatorname{Bin}(t,p)>\operatorname{Bin}(k,p)],
\]
with two Binomial distributions independent.

Let $Y\sim\operatorname{Bin}(k,p)$, and let
$U_j\sim\operatorname{Bin}(j,p)$ be independent of $Y$,
we have
\[
 \Prb[U_{j+1}>Y]-\Prb[U_j>Y]=p\Prb[U_j=Y].
\]
Since $U_0=0$ and $Y\ge0$, summing these differences yields
\begin{equation}\label{eq:cb-low-density-probability-sum}
 \Prb[\operatorname{Bin}(t,p)>Y]
 =p\sum_{j=0}^{t-1}\Prb[U_j=Y].
\end{equation}
For $0\le v<k$, the consecutive probabilities of $Y$ satisfy
\[
 \frac{\Prb[Y=v+1]}{\Prb[Y=v]}
 =\frac{k-v}{v+1}\frac{p}{1-p}
 \le\frac{kp}{1-p}\le1.
\]
Hence zero is a mode of $Y$, and independence gives
\[
 \Prb[U_j=Y]
 =\sum_{v\ge0}\Prb[U_j=v]\Prb[Y=v]
 \le\Prb[Y=0]=(1-p)^k.
\]
Substituting in \eqref{eq:cb-low-density-probability-sum} gives
\begin{equation}\label{eq:cb-low-density-probability-bound}
 \eta_{\Core}^{(t)}(p)\le tp(1-p)^k=t\eta_{\JR}(p).
\end{equation}

\emph{Compare the decay rates.}
We use the same divergence-scaling argument as in the proof of
\cref{thm:universal-baseline}.
Put $\eta=\eta_{\JR}(p)$.
By \cref{prop:mechanism-rare-regime}, $0<\eta<1/k$.
For $1\le\sigma<k$,
\[
 \frac{d}{d\sigma}D(\sigma 1/k\|\sigma\eta)
 =1/k\left(\log z-1+\frac1z\right)>0,
 \qquad z=\frac{1/k(1-\sigma\eta)}{\eta(1-\sigma 1/k)}>1.
\]
Continuity includes the endpoint $\sigma=k$.
Therefore, for every integer $2\le t\le k$,
\[
 D(t/k\|t\eta_{\JR})>D(1/k\|\eta_{\JR})=I_{\JR}.
\]
Finally, \eqref{eq:cb-low-density-probability-bound} and
$t\eta_{\JR}<t/k$ allow us to use the decrease of binary
divergence in its second argument below the first:
\[
 I_{\Core}^{(t)}
 =D(t/k\|\eta_{\Core}^{(t)})
 \ge D(t/k\|t\eta_{\JR})>I_{\JR}.
\]
This proves the comparison at every required size and density.
\end{proof}

\begin{lemma}[An upper bound on the JR rate]
\label{lem:cb-jr-upper-bound}
For $k\ge4$ and $p\ge1/(k+1)$,
\[
 I_{\JR}(p)<-\log(1-p).
\]
For every $k\ge3$, $I_{\JR}$ strictly increases on $[1/2,1)$.
\end{lemma}
\begin{proof}
Put $L=-\log(1-p)$ and $\eta=\eta_{\JR}=p(1-p)^k$.
Expanding the divergence gives
\[
 k(I_{\JR}-L)
 =-\log(kp)+(k-1)\log(1-1/k)-(k-1)\log(1-\eta).
\]
The maximum of $\eta$ is $k^k/(k+1)^{k+1}<1/(2k)$.
For example, $(1+1/k)^k>2$ by the binomial expansion.
Using $kp\ge k/(k+1)$, $\log(1+1/k)<1/k$,
$\log(1-1/k)<-1/k$, and
$-\log(1-\eta)\le\eta/(1-\eta)$, we obtain
\[
 k(I_{\JR}-L)
 <-1+\frac2k+\frac{k-1}{2k-1}<0\qquad(k\ge4).
\]
For the second assertion, $\eta<1/k$ and
$\eta'=(1-p)^{k-1}[1-(k+1)p]<0$ when $p\ge1/2$.
Since $D(1/k\|\eta)$ decreases in $\eta<1/k$, its derivative
with respect to $p$ is strictly positive.
\end{proof}

\begin{lemma}[The full-size crossing is below four-fifths]
\label{lem:cb-full-root-upper-bound}
For every $k\ge20$ and $M\ge2$, $p_{\mathrm{full}}^{\Core}(k,M)<4/5$.
\end{lemma}
\begin{proof}
Put $r=\min(k,M)\ge2$ and $Q_r=\eta_{\Core}^{(k)}$.
The outsider-count comparison gives
$Q_r(4/5)\ge Q_2(4/5)=152/625$.
By \cref{lem:plus-jr-elementary-lower-bound},
\[
 I_{\JR}(4/5)>
 \log5-\frac{\log(4k/5)+1}{k}.
\]
This lower bound increases with $k\ge20$.
At $k=20$ it exceeds $-\log(152/625)$, since
\[
 \log(152/125)>39/200>(\log16+1)/20.
\]
Thus $g_{\Core}^{(k)}(4/5)<0$, and
\cref{lem:cb-full-crossing} gives $p_{\mathrm{full}}^{\Core}(k,M)<4/5$.
\end{proof}

\subsection{The penultimate-size gap before the full-size crossing}
\label{app:cb-penultimate-prefix} 

This subsection supplements \cref{lem:cb-penultimate-prefix}
in the main text.

For the supporting probability calculations, write
\begin{equation}\label{eq:cb-support-probabilities}
 \vartheta_{s,d}(p)
 :=\Prb[\operatorname{Bin}(s,p)>\operatorname{Bin}(s+d,p)],
 \qquad Q_s(p):=\vartheta_{s,0}(p),
\end{equation}
with independent binomials. Here $s$ counts gained outsiders and
$d$ is the alternative's size deficit. In particular,
$\eta_{\Core}^{(t)}=\vartheta_{r_t,k-t}$, where
$r_t=\min(t,M)$. Put $g_{\Core}^{(t)}=I_{\Core}^{(t)}-I_{\JR}$.

\begin{lemma}[Partial-size core rates exceed JR with two outsiders]
\label{lem:cb-two-outsider-partial-gaps}
For $M=2$ and $k\ge3$,
\[
 g_{\Core}^{(t)}(p)>0\qquad(2\le t<k,\ 0<p<1).
\]
For $M \ge 2$ and $k \ge 3$, 
\[
 g_{\Core}^{(2)}(p)>0\qquad(0<p<1).
\]
\end{lemma}
\begin{proof}
\emph{Two bounds for the qualifying probability.}
For an alternative of size $t$, write $d=k-t$ for its
\emph{size deficit}. Thus $d\ge1$ for every partial-size
alternative.
For a deficit $d\ge1$, define
\[
 B_d=2-3p+(d+3)p^2,\qquad w_d=p(1-p)^d,
 \qquad m_d=\frac{d^d}{(d+1)^{d+1}}.
\]
Direct summation gives
$\vartheta_{2,d}=p(1-p)^{d+1}B_d$.
We first prove the two uniform product bounds
\begin{equation}\label{eq:cb-two-outsider-products}
 w_dB_d^2<4m_d,\qquad (d+1)w_dB_d<1.
\end{equation}
The quadratic $B_d$ is positive, since its discriminant is
$9-8(d+3)<0$. Also, $w_d\le m_d$, with equality only at
$p=1/(d+1)$. Put $p_0^{\Core}=3/(d+3)$.
For $0<p\le p_0^{\Core}$, we have $B_d\le2$, so
$w_dB_d^2\le4m_d$. Equality is impossible, since
$B_d<2$ at the unique maximizer of $w_d$.

For $d\ge2$ and $p\ge p_0^{\Core}$, the derivative of $w_dB_d^2$
has the same sign as
\[
 H_d(p)=(1-(d+1)p)B_d(p)+2p(1-p)B_d'(p).
\]
Writing $p=p_0^{\Core}+z$, direct expansion gives
\[
 \begin{aligned}
 H_d(p_0^{\Core}+z)={}&-(d+3)(d+5)z^3-(d+21)z^2\\
 &-\frac{2(d^2-2d+12)}{d+3}z
 -\frac{2d(2d-3)}{(d+3)^2}<0
 \qquad(z\ge0).
 \end{aligned}
\]
Thus $w_dB_d^2$ decreases beyond $p_0^{\Core}$, proving the first
bound for $d\ge2$.

For $d=1$, put $B=2-3p+4p^2$. Then
\[
 \frac{d}{dp}\bigl[(1-p)B^2\bigr]
 =B(-8+25p-20p^2)<0,
\]
because $20p^2-25p+8$ has negative discriminant.
At $p=3/4$, $(1-p)B^2=1$. Hence, for $3/4\le p<1$,
$w_1B^2\le p<1=4m_1$. Together with the earlier range,
this proves the first bound for $d=1$.

Finally, the first bound and $w_d\le m_d$ give
\[
 \bigl[(d+1)w_dB_d\bigr]^2
 <4(d+1)^2m_d^2
 =4\left(\frac d{d+1}\right)^{2d}\le1,
\]
where the last inequality follows from $(1+1/d)^d\ge2$.
Taking square roots proves the second bound.

\emph{The size-two comparison.}
For integers $t\ge2$, $k=t+d$, $\eta_d=\vartheta_{2,d}$, and
\[
 C_{t,d}=\frac{t^t d^d}{(t+d-1)^{t+d-1}},\qquad
 R_{t,d}=\frac{w_d^{t-1}B_d^t}{C_{t,d}},\qquad
 v_t=p(1-p)^{t+d}.
\]
Exact expansion of the two rates gives
\begin{equation}\label{eq:cb-two-outsider-rate-identity}
 e^{-k[D(t/k\|\eta_d)-I_{\JR}]}
 =R_{t,d}\frac{(1-\eta_d)^d}{(1-v_t)^{t+d-1}}.
\end{equation}
At $t=2$, \eqref{eq:cb-two-outsider-products} gives $R_{2,d}<1$.
If $p\le1/(d+3)$, apply \cref{lem:cb-low-density-comparison}.
Otherwise $B_d\ge2(1-p)$, so $\eta_d\ge2v_2$ and
\[
 (1-v_2)^{(d+1)/d}
 \ge1-\frac{d+1}{d}v_2\ge1-\eta_d.
\]
Hence, 
\[
\frac{(1-\eta_d)^d}{(1-v_t)^{t+d-1}} \le 1,
\]
which gives
$e^{-k[D(t/k\|\eta_d)-I_{\JR}]} \le R_{t,d} < 1$,
proving the strict size-two gap.

\emph{Increase the size while fixing the deficit.}
Fix $d,p$ and write 
\[
F_t=(t+d)[D(t/(t+d)\|\eta_d)-I_{\JR}],
\]
where the JR rate uses committee size $t+d$.
Exact subtraction gives, with $k=t+d$,
\[
 F_{t+1}-F_t
 =\log\frac{C_{t+1,d}}{C_{t,d}}-\log\frac{\eta_d}{1-p}
 +k\log(1-(1-p)v_t)-(k-1)\log(1-v_t).
\]
As a function of real $t$,
$\partial_t\log C_{t,d}=\log[t/(t+d-1)]$ is nondecreasing.
Also, \eqref{eq:cb-two-outsider-products} implies
$\eta_d/(1-p)<1/(d+1)$. Thus the first two terms
\[
 \log\frac{C_{t+1,d}}{C_{t,d}}-\log\frac{\eta_d}{1-p}>\log\frac{t(d+1)}{t+d-1}\ge\log2.
\]
The last two terms 
\[
+k\log(1-(1-p)v_t)-(k-1)\log(1-v_t) > \log(1-v_t)>\log(5/6).
\]
Hence $F_{t+1}-F_t>\log(5/3)>0$.
Induction from $t=2$ proves every partial-size comparison when $M=2$.
For every $M\ge2$, \cref{lem:cb-size-reduction} shows that
the minimum size-two rate is attained by an alternative
consisting of two outsiders.
Its qualifying probability is the same as when $M=2$,
so the size-two comparison proved above applies to every
$M\ge2$.
\end{proof}

\begin{lemma}[A bound for intersecting families]
\label{lem:cb-intersecting-family}
Let $\Omega$ have $k+t$ elements, where $1\le t\le k$.
Suppose that $\mathcal F$ is a family of $t$-subsets of $\Omega$
such that any two members intersect. Then
\[
 \frac{|\mathcal F|}{\binom{k+t}{t}}\le\frac{t}{k+t}.
\]
\end{lemma}
\begin{proof}
Since $k+t\ge2t$, the Erd\H{o}s--Ko--Rado theorem
\citep{erdos1961intersection} gives
\[
 |\mathcal F|\le\binom{k+t-1}{t-1}.
\]
Dividing by $\binom{k+t}{t}$ proves the claim.
\end{proof}

\begin{lemma}[Probability bounds for smaller core alternatives]
\label{lem:cb-partial-probability-bounds}
For integers $s\ge2$ and $d\ge0$, define
\[
 b_s=\frac{\binom{2s}{s}}{4^s},\qquad
 \kappa_s=\frac{2s b_s}{(s+1)(1-b_s)}.
\]
Then
\begin{equation}\label{eq:cb-probability-penalty}
 \vartheta_{s,d}\le Q_s(1-p\kappa_s)^d
 \le Q_s e^{-9pd/(8\sqrt s)},\qquad
 \kappa_s>\frac9{8\sqrt s}.
\end{equation}
For each alternative size $2\le t\le k$, the reduced qualifying
probability $\eta_{\Core}^{(t)}(p)$ defined in
\cref{lem:cb-size-reduction} satisfies
\begin{equation}\label{eq:cb-probability-basic-bounds}
 \eta_{\Core}^{(t)}(p)\le\frac{t}{t+k},
 \qquad
 \eta_{\Core}^{(t)}(p)<\frac12.
\end{equation}
For fixed $s,d$, $\vartheta_{s,d}(p)$ is nonincreasing on $[1/2,1)$.
\end{lemma}
\begin{proof}
\emph{The central probability ratio.}
Let $f_s(j)=\Prb[D_s=j]$, where $D_s$ is the difference of
two independent $\operatorname{Bin}(s,p)$ variables.
By Newton's inequalities and symmetry, the normalized coefficients
of the real-rooted polynomial $[(1-p)+pz]^s[p+(1-p)z]^s$,
\[
 \frac{f_s(j)}{\binom{2s}{s+j}},
\]
are nonincreasing for $j\ge0$. Hence
\[
 \frac{Q_s}{f_s(1)}
 =\sum_{j=1}^s\frac{f_s(j)}{f_s(1)}
 \le\sum_{j=1}^s
       \frac{\binom{2s}{s+j}}{\binom{2s}{s+1}}
 =\frac1{\kappa_s}.
\]
Wallis integrals give
\[
 \frac\pi2 b_s=\int_0^{\pi/2}\sin^{2s}v\,dv
 >\int_0^{\pi/2}\sin^{2s+1}v\,dv
 =\frac1{(2s+1)b_s},
\]
so 
\[
b_s^{-1}<\sqrt{\pi(s+1/2)}.
\]
For $s\ge4$ we have
\[
 \sqrt{s+1/2}-\frac{s\sqrt s}{s+1}
 \le\frac1{4\sqrt s}+\frac{\sqrt s}{s+1}
 \le\frac{21}{40}<\frac9{16}.
\]
It follows that
$b_s^{-1}-1<16s\sqrt s/[9(s+1)]$, proving
\[
\kappa_s>\frac9{8\sqrt s}.
\]
By direct calculation, $\kappa_2=4/5$ and $\kappa_3=15/22$ satisfy the same bound.

\emph{The deficit penalty.}
Set $q_j=\Prb[D_s>j]$, so $q_0=Q_s$.
Log-concavity means that the ratios $f_s(v+1)/f_s(v)$
are nonincreasing in $v$. Consequently, each term in
\[
 \frac{q_j}{f_s(j+1)}
 =1+\frac{f_s(j+2)}{f_s(j+1)}
   +\frac{f_s(j+3)}{f_s(j+1)}+\cdots
\]
is nonincreasing as $j$ increases.
Thus, whenever $q_j>0$,
\[
 \frac{q_{j+1}}{q_j}
 =1-\frac{f_s(j+1)}{q_j}
 \le1-\frac{f_s(1)}{Q_s}=:\rho.
\]
If $q_j=0$, all later tails are zero as well.
Starting from $q_0=Q_s$ and applying this bound repeatedly gives
\[
 q_j\le Q_s\rho^j.
\]

The $d$ additional omitted winners contribute an independent
approval count $L_d\sim\operatorname{Bin}(d,p)$.
Qualification requires $D_s>L_d$, so
\[
 \begin{aligned}
 \vartheta_{s,d}
 &=\mathbb E[q_{L_d}]\\
 &\le Q_s\mathbb E[\rho^{L_d}]\\
 &=Q_s(1-p+p\rho)^d\\
 &=Q_s\left(1-p\frac{f_s(1)}{Q_s}\right)^d\\
 &\le Q_s(1-p\kappa_s)^d
 \le Q_s e^{-9pd/(8\sqrt s)}.
 \end{aligned}
\]
The final line uses $f_s(1)/Q_s\ge\kappa_s>9/(8\sqrt s)$
and $1-y\le e^{-y}$.

\emph{Bounds depending only on the alternative size.}
By \cref{lem:cb-size-reduction}, allowing $t$ gained outsiders
gives the auxiliary upper bound
\[
 \eta_{\Core}^{(t)}(p)\le\Prb[X>Y],
 \qquad
 X\sim\operatorname{Bin}(t,p),\quad
 Y\sim\operatorname{Bin}(k,p),
\]
with independent counts.

To bound this probability, consider $k+t$ positions with
independent Bernoulli$(p)$ approvals.
For a fixed set $B$ of approved positions, define
\[
 \mathcal F_B
 =\left\{U\subseteq\Omega:
 |U|=t,\quad |U\cap B|>\frac{|B|}{2}\right\}.
\]
Thus $U\in\mathcal F_B$ exactly when $U$ contains more approved
positions than its complement.
Any two members of $\mathcal F_B$ intersect, because each
contains more than half of $B$.
Hence \cref{lem:cb-intersecting-family} gives
\[
 \frac{|\mathcal F_B|}{\binom{k+t}{t}}\le\frac{t}{k+t}.
\]
By symmetry of the independent approvals, we may choose the
group of $t$ positions uniformly at random. Conditional on $B$,
its probability of qualifying is the fraction above.
Averaging over $B$ therefore yields
\[
 \Prb[X>Y]
 =\mathbb E\left[\frac{|\mathcal F_B|}{\binom{k+t}{t}}\right]
 \le\frac{t}{k+t}.
\]

For the strict bound by one-half, write
$Y=Y_t+Y_{k-t}$, where
$Y_t\sim\operatorname{Bin}(t,p)$ and
$Y_{k-t}\sim\operatorname{Bin}(k-t,p)$ are independent of $X$
and of each other. Since $Y_{k-t}\ge0$ and $X,Y_t$ are
identically distributed,
\[
 \eta_{\Core}^{(t)}(p)
 \le\Prb[X>Y]
 \le\Prb[X>Y_t]
 =\frac{1-\Prb[X=Y_t]}2<\frac12.
\]
\emph{Density monotonicity.}
Write $\zeta=p(1-p)$. Direct differentiation gives
\[
 \frac{\partial}{\partial\zeta}\Prb[D_s>j]
 =s[f_{s-1}(j)-f_{s-1}(j+1)]\ge0\qquad(j\ge0).
\]
As $p$ increases on $[1/2,1)$, $\zeta=p(1-p)$ decreases,
so the preceding derivative bound shows that
$\Prb[D_s>j]$ cannot increase for any fixed threshold $j\ge0$.
Meanwhile, approvals among the $d$ additional omitted winners
become more likely: their count
$L_d\sim\operatorname{Bin}(d,p)$ shifts toward larger values.
Thus the gain $D_s$ must exceed a larger threshold, while its
probability of exceeding any fixed threshold cannot increase.
Consequently, $\vartheta_{s,d}(p)=\Prb[D_s>L_d]$ is
nonincreasing on $[1/2,1)$.
\end{proof}

\begin{lemma}[The penultimate gap stays positive for large committees]
\label{lem:cb-large-penultimate-gap}
For every $k\ge256$ and $M\ge2$,
$g_{\Core}^{(k-1)}(p)>0$ for $p \in (0,p_{\mathrm{full}}^{\Core}(k,M)]$.
\end{lemma}
\begin{proof}
The case $M=2$ is already covered by
\cref{lem:cb-two-outsider-partial-gaps}, so assume $M\ge3$.
Moreover, \cref{lem:cb-low-density-comparison} proves the
required positivity for $0<p\le1/(k+1)$.
It remains to consider
\[
 \frac1{k+1}<p\le p_{\mathrm{full}}^{\Core}(k,M).
\]
By \cref{lem:cb-full-root-upper-bound},
$p_{\mathrm{full}}^{\Core}(k,M)<4/5$.
We divide the remaining densities into three ranges.

Put $s=\min(k-1,M)$ and $r=\min(k,M)$.
The deficit penalty in \eqref{eq:cb-probability-penalty},
together with $s\le r$ and $s\le k$, gives
\[
 \eta_{\Core}^{(k-1)}(p)
 =\vartheta_{s,1}(p)
 \le Q_r(p)e^{-9p/(8\sqrt k)}
 \le\frac12e^{-9p/(8\sqrt k)}.
\]
We also use
\[
 I_{\Core}^{(k-1)}(p)
 \ge\left(1-\frac1k\right)
       \log\frac1{\eta_{\Core}^{(k-1)}(p)}
       -h(1/k),
 \qquad
 h(1/k)\le\frac{1+\log k}{k}.
\]

\emph{First range: $1/(k+1)<p\le5/12$.}
By \eqref{eq:cb-probability-basic-bounds},
$\eta_{\Core}^{(k-1)}<1/2$.
Since the required voter fraction $1-1/k$ exceeds $1/2$,
monotonicity of binary divergence gives
\[
 \begin{aligned}
 I_{\Core}^{(k-1)}(p)
 &\ge D(1-1/k\|1/2)\\
 &=\log2-h(1/k)\\
 &>\log(12/7)\\
 &\ge-\log(1-p)>I_{\JR}(p).
 \end{aligned}
\]
The final inequality follows from
\cref{lem:cb-jr-upper-bound}.

\emph{Second range: $5/12\le p\le1/2$.}
The deficit penalty now gives
\[
 \eta_{\Core}^{(k-1)}(p)
 \le\frac12e^{-15/(32\sqrt k)}.
\]
Substituting this into the rate lower bound yields
\[
 I_{\Core}^{(k-1)}(p)-\log2
 \ge\frac1k\left[
 \frac{15(k-1)}{32\sqrt k}-\log2-1-\log k
 \right]>0.
\]
Since \cref{lem:cb-jr-upper-bound} gives
$I_{\JR}(p)<-\log(1-p)\le\log2$, the required gap is positive.

\emph{Third range: $1/2\le p\le p_{\mathrm{full}}^{\Core}(k,M)$.}
Here we compare the penultimate rate with the full-size rate.
The deficit penalty gives
\[
 \eta_{\Core}^{(k-1)}(p)
 \le Q_r(p)e^{-9/(16\sqrt k)}.
\]
Since $p\le p_{\mathrm{full}}^{\Core}(k,M)<4/5$,
density monotonicity and the outsider-count comparison imply
\[
 Q_r(p)\ge Q_2(4/5)=152/625,
 \qquad -\log Q_r(p)<3/2.
\]
Consequently,
\[
 I_{\Core}^{(k-1)}(p)+\log Q_r(p)
 \ge\frac1k\left[
 \frac{9(k-1)}{16\sqrt k}-\frac52-\log k
 \right]>0.
\]
Thus the penultimate rate strictly exceeds the full-size rate.
By \cref{lem:cb-full-crossing},
\[
 -\log Q_r(p)\ge I_{\JR}(p)
 \qquad\bigl(p\le p_{\mathrm{full}}^{\Core}(k,M)\bigr),
\]
so the penultimate rate also strictly exceeds JR.

Together with the previously established sparse prefix,
these three ranges cover every density in
$(0,p_{\mathrm{full}}^{\Core}(k,M)]$.
\end{proof}

The remaining cases are established by certificates (computer-assisted proofs):
we divide the parameter ranges into finitely many regions and
verify the required inequalities throughout each region using
exact arithmetic.

\begin{lemma}[Partial-size gaps stay positive for sizes forty-eight through 255~\certificatebadge]
\label{lem:cb-finite-large-prefix}
For every $48\le k\le255$ and $M\ge2$,
\[
 g_{\Core}^{(t)}(p)>0
 \qquad\left(2\le t<k,\quad 0<p\le p_{\mathrm{full}}^{\Core}(k,M)\right).
\]
In particular, the penultimate gap remains strictly positive
through the full-size crossing.
\end{lemma}
\begin{proof}
The certificate verification in \cref{cc:high} establishes
these comparisons.
\end{proof}

\begin{lemma}[First rate equalities for sizes three through forty-seven~\certificatebadge]
\label{lem:cb-finite-small-prefix}
Fix $3\le k\le47$ and $M\ge2$, and put
\[
 p_{\min}^{\Core}(k,M):=\min\{p_{\mathrm{full}}^{\Core}(k,M),p_{\mathrm{pen}}^{\Core}(k,M)\}.
\]
Then $p_{\min}^{\Core}(k,M)>1/2$, and
\[
 g_{\Core}^{(t)}(p)>0
 \qquad(2\le t\le k,\quad 0<p<p_{\min}^{\Core}(k,M)).
\]
At $p_{\min}^{\Core}(k,M)$, exactly one size $t_*\in\{k-1,k\}$ has zero gap:
\[
 g_{\Core}^{(t_*)}(p_{\min}^{\Core}(k,M))=0,\qquad
 g_{\Core}^{(t)}(p_{\min}^{\Core}(k,M))>0
 \quad\left(t\in\{2,\ldots,k\}\setminus\{t_*\}\right).
\]
Consequently, $p_{\mathrm{pen}}^{\Core}(k,M)\ne p_{\mathrm{full}}^{\Core}(k,M)$.
If $p_{\mathrm{pen}}^{\Core}(k,M)<p_{\mathrm{full}}^{\Core}(k,M)$, then
\[
 \begin{gathered}
 \bigl(g_{\Core}^{(k-1)}\bigr)'(p_{\mathrm{pen}}^{\Core}(k,M))<0,\\
 g_{\Core}^{(k-1)}(p)<0
 \qquad\left(p_{\mathrm{pen}}^{\Core}(k,M)<p\le p_{\mathrm{full}}^{\Core}(k,M)\right).
 \end{gathered}
\]
Thus there is no second penultimate equality before or at
the full-size crossing.
\end{lemma}
\begin{proof}
After excluding the cases already covered by \cref{lem:cb-two-outsider-partial-gaps},
the results are established by the certificate verification in \cref{cc:small}.
\end{proof}

\subsection{Smaller alternatives cannot cause the first rate equality}
\label{app:cb-smaller-size-exclusion}
This subsection supports \cref{lem:cb-smaller-size-exclusion}.
Write
\[
 a=t/k,\quad \mu=kp,\quad L=-\log(1-p),\quad
 h(a)=-a\log a-(1-a)\log(1-a),\quad c(a)=(1-\sqrt a)^2,
\]
with $0\log0=0$.  Throughout, $\eta=\eta_{\Core}^{(t)}(p)$.
The outsider-count reduction in \cref{lem:cb-size-reduction} gives
\[
 \eta\le q_{k,t}:=\Prb[X>Y],\qquad
 X\sim\operatorname{Bin}(t,p),\quad Y\sim\operatorname{Bin}(k,p),
\]
where the counts are independent.  Thus auxiliary padding never restricts
the actual outsider count $M\ge2$.

\begin{lemma}[A paired strict-tail bound]
\label{lem:cb-c3-paired-bound}
For $1\le t\le k$ and $0<p<1$,
\begin{equation}\label{eq:cb-c3-paired-bound}
 q_{k,t}<\frac{\sqrt a}{2}
       (1-p+p/\sqrt a)^t(1-p+p\sqrt a)^k
 \le U_\mu(a):=\frac{\sqrt a}{2}e^{-\mu c(a)}.
\end{equation}
Two further bounds, used for small fractions, are
\begin{equation}\label{eq:cb-c3-small-probability}
 \frac\eta a\le\mu e^{-\mu c(a)},\qquad
 \frac\eta a\le\mu e^{-\mu}
       \exp\!\left(\frac{a\mu^2}{2(1-p)}\right).
\end{equation}
\end{lemma}
\begin{proof}
Put $f_j=\Prb[X-Y=j]$.  For $j\ge1$ and $0\le i\le t-j$,
\[
 \frac{\Prb[X=i+j,Y=i]}{\Prb[X=i,Y=i+j]}
 =\prod_{v=0}^{j-1}\frac{t-i-v}{k-i-v}\le a^j.
\]
The negative-difference sum may have additional terms, so $f_j\le a^jf_{-j}$.
With $z=a^{-1/2}\ge1$, pairing the terms gives
\[
 \mathbb E[z^{X-Y}]
 =f_0+\sum_{j\ge1}(z^jf_j+z^{-j}f_{-j})
 \ge f_0+2\sum_{j\ge1}a^{-j/2}f_j
 >\frac2{\sqrt a}q_{k,t}.
\]
Here $f_0>0$.  Independence evaluates the expectation, and
$1+u\le e^u$ gives the last inequality in
\eqref{eq:cb-c3-paired-bound}.

For the first bound in \eqref{eq:cb-c3-small-probability}, use
$\mathbf1_{\{X>Y\}}\le Xz^{X-Y-1}$ and
\[
 \mathbb E[Xz^{X-Y-1}]
 =tp(1-p+pz)^{t-1}(1-p+p/z)^k
 \le tp e^{-\mu c(a)}.
\]
For the second, conditioning on $Y=j$ and using factorial moments gives
\[
 q_{k,t}\le tp(1-p)^k
 \sum_{j\ge0}\frac{[tkp^2/(1-p)]^j}{j!(j+1)!}
 \le tp(1-p)^k e^{tkp^2/[2(1-p)]}.
\]
Indeed, $\Prb[X\ge j+1]\le (tp)^{j+1}/(j+1)!$ and
$(j+1)!\ge2^j$.  Finally $(1-p)^k\le e^{-\mu}$.
\end{proof}

\begin{lemma}[Rate bounds for the low-density comparison]
\label{lem:cb-c3-rate-tools}
Define $\Psi(y)=-\log y+y-1$ for $y>0$, and put
$\rho=\mu e^{-\mu}$ and $A(\mu)=\Psi(\rho)$.
For $k\ge256$ and $p\le1/4$,
\begin{align}
 kI_{\JR}&\le A(\mu)+(\mu^2+2)/k,
       \label{eq:cb-c3-jr-mean}\\
 kI_{\JR}&<16/9 &&(1/2\le\mu\le4),
       \label{eq:cb-c3-jr-small}\\
 I_{\JR}&<(\mu-2)/192 &&(\mu\ge4).
       \label{eq:cb-c3-jr-affine}
\end{align}
\end{lemma}
\begin{proof}
Set $\rho_k=k\eta_{\JR}=\mu(1-\mu/k)^k\le\rho<1/2$.
Since $p\le1/4$, $\log(\rho/\rho_k)\le\mu^2/k$.
Now use the exact JR formula
\[
 kI_{\JR}=-\log\rho_k+
 (k-1)\log\frac{1-1/k}{1-\rho_k/k}
\]
To bound its second term, apply
$\log(1-v)\le-v$ and $-\log(1-v)\le v/(1-v)$:
\[
 \begin{aligned}
 (k-1)\log\frac{1-1/k}{1-\rho_k/k}
 &\le-\frac{k-1}{k}
      +\frac{(k-1)\rho_k}{k-\rho_k}\\
 &\le-1+\frac1k+\rho,
 \end{aligned}
\]
which proves \eqref{eq:cb-c3-jr-mean}.

Since $A$ decreases up to $1$ and increases thereafter, with
$A(1/2)<A(4)$, its maximum on $[1/2,4]$ is $A(4)$.
\[
 kI_{\JR}
 \le A(\mu)+\frac{\mu^2+2}{k}
 \le A(4)+\frac{\mu^2+2}{k} 
 <\frac{16}{9},
\]
proving \eqref{eq:cb-c3-jr-small}.

For $\mu\ge4$, $(k-1)\log\frac{1-1/k}{1-\rho_k/k} < -\frac 23$.
For $0<p\le1/4$, $L<7p/6$.
Together with $\log\mu\ge\log4>4/3$, this yields
\[
 kI_{\JR}<kL-\log\mu-2/3
 <7\mu/6-2\le\tfrac43(\mu-2).
\]
Division by $k\ge256$ proves \eqref{eq:cb-c3-jr-affine}.
\end{proof}

\begin{lemma}[The deficit penalty handles fractions at least one half]
\label{lem:cb-c3-half-to-full}
If $k\ge256$, $M\ge2$, $k/2\le t\le k$, $kp\ge12$, and
$p\le1/4$, then $I_{\Core}^{(t)}>7p/6>L>I_{\JR}$.
\end{lemma}
\begin{proof}
The earlier bound \cref{lem:cb-partial-probability-bounds}, with
$s=\min(t,M)\le k$ and $d=k-t$, gives
\[
 \eta\le\tfrac12 e^{-\beta(1-a)},\qquad
 \beta=\tfrac98\sqrt k\,p.
\]
The function $a-\tfrac12e^{-\beta(1-a)}$ is concave on $[1/2,1]$.
Its smaller endpoint value is $(1-e^{-\beta/2})/2>0$.
Pinsker's inequality, $D(a\|\eta)\ge2(a-\eta)^2$, therefore
gives the size-uniform bound
\begin{equation}\label{eq:cb-c3-deficit-pinsker}
 I_{\Core}^{(t)}\ge\tfrac12
       (1-e^{-(9/16)\sqrt k\,p})^2.
\end{equation}
It remains to compare this expression with $7p/6$.

Put $p_0^{\Core}=3/64$.  For $p\le p_0^{\Core}$, $kp\ge12$ implies
$(9/16)\sqrt k\,p\ge(9\sqrt3/8)\sqrt p$.
Since $(1-e^{-u})/u$ decreases for $u>0$, division of
\eqref{eq:cb-c3-deficit-pinsker} by $p$ gives
\[
 \frac{I_{\Core}^{(t)}}p
 \ge\frac{32}{3}(1-e^{-27/64})^2
 >\frac76.
\]

For $p_0^{\Core}\le p\le1/4$, use $\sqrt k\ge16$ instead.
The function $G(p)=(1-e^{-9p})^2/(2p)$ has no interior
minimum.
Its left endpoint exceeds $32/27$, and its right endpoint
exceeds $25/18$.
Thus $G>7/6$ throughout this interval as well.

Finally $kp\ge12$ implies $p>1/(k+1)$, so
\cref{lem:cb-jr-upper-bound} gives $L>I_{\JR}$.
\end{proof}

\begin{lemma}[Rate separation throughout $0<p\le1/4$]
\label{lem:cb-partial-low-quarter}
For $k\ge256$, $M\ge2$, $2\le t\le k$, and $0<p\le1/4$,
\[
 I_{\Core}^{(t)}(p)>I_{\JR}(p).
\]
\end{lemma}
\begin{proof}
Size two is covered by \cref{lem:cb-two-outsider-partial-gaps},
and $p\le1/(k+1)$ by \cref{lem:cb-low-density-comparison}.
Hence assume $t\ge3$ and $p>1/(k+1)$, so $\mu>1/2$ and
$I_{\JR}<L$.  Three fraction ranges suffice.

\emph{Small fractions: $3/k\le a\le1/16$.}
First suppose $\mu\le16$.  We will use
$A(\mu)>1/3$ and $\mu^2\le22A(\mu)$.
Indeed, $\rho\le e^{-1}$ and $\Psi$ decreases on $(0,1)$, so
$A(\mu)\ge\Psi(e^{-1})=1/e>1/3$.
This also gives $\mu^2\le22A(\mu)$ for $\mu\le2$.

For $2\le\mu\le16$, put
$g(\mu)=\mu-\log\mu-1-\mu^2/22$.
Its derivative has the sign of $-\mu^2+11\mu-11$, so $g$
has no interior minimum on $[2,16]$.
Both endpoint values are positive, using $\log2<7/10$ and
$\log16<14/5$.  Thus $A(\mu)-\mu^2/22=g(\mu)+\rho>0$ throughout this interval.

The factorial bound (the second bound in \eqref{eq:cb-c3-small-probability}) and $p\le1/16$ give
\[
 \eta/a\le\rho e^{(8/15)a\mu^2}=:\mathcal R<1.
\]
Using the elementary lower bound $D(a\|\eta)\ge a\Psi(\eta/a)$,
we obtain
\[
 kI_{\Core}^{(t)}-kI_{\JR}
 \ge[ka(1-176a/15)-1-22/k]A-2/k>0.
\]

For $\mu\ge16$, the other bound in
\eqref{eq:cb-c3-small-probability} and
$\log\mu+1\le\mu/4$ give
\[
 kI_{\Core}^{(t)}\ge\mu ka[c(a)-1/4]
 >\frac{99}{64}\mu>\frac76\mu>kI_{\JR}.
\]

\emph{Intermediate fractions: $1/16\le a\le1/2$.}
First suppose $\mu\le4$.  If $a\le1/4$, then $p\le1/64$ and
\[
 \eta/a\le\mu e^{-\mu+(8/63)\mu^2}
 \le4e^{-124/63}<7/12.
\]
As $\Psi(7/12)>1/9$ and $ka\ge16$,
$kI_{\Core}^{(t)}>16/9>kI_{\JR}$.

For $a\ge1/4$, use $\eta\le a/(1+a)$ and define
\begin{equation}\label{eq:cb-c3-cubic-bound}
 F(a):=D\!\left(a\middle\|\frac{a}{1+a}\right)
 =\log(1+a)+(1-a)\log(1-a)\ge\frac49a^3.
\end{equation}
To prove the last inequality, note that $F(0)=F'(0)=0$ and
\[
 F''(a)=\frac{a(3+a)}{(1-a)(1+a)^2}\ge\frac83a
 \qquad(0<a<1).
\]
Integrating twice gives \eqref{eq:cb-c3-cubic-bound}, including
$a=1$ by continuity.
Hence, for $a\ge1/4$, $I_{\Core}^{(t)}\ge F(a)\ge1/144>I_{\JR}$.

Now suppose $\mu\ge4$, keeping $a\in[1/16,1/2]$ fixed.
By \eqref{eq:cb-c3-paired-bound},
\[
 \eta\le U_\mu(a):=\frac{\sqrt a}{2}e^{-\mu c(a)}.
\]
We will prove
\[
 D(a\|U_\mu(a))>\frac{\mu-2}{192}>I_{\JR}.
\]
The second inequality is \eqref{eq:cb-c3-jr-affine}.
For the first, we check the starting value at $\mu=4$
and then bound its derivative.
We first show that $U_4(a)/a<13/25$.
Put $v=\sqrt a$, so
\[
 \frac14\le v\le\frac1{\sqrt2}<\frac57,
 \qquad
 \frac{U_4(a)}a=\frac1{2v}e^{-4(1-v)^2}.
\]
The logarithmic derivative of this last expression is
\[
 -\frac1v+8(1-v)
 =\frac{8v(1-v)-1}{v}>0
 \qquad\left(\frac14\le v\le\frac57\right).
\]
We may therefore bound it by its value at $v=5/7$:
\[
 \frac{U_4(a)}a
 \le\frac7{10}e^{-16/49}
 <\frac{16807}{33130}<\frac{13}{25}.
\]
Since $D(a\|q)\ge a\Psi(q/a)$ and $\Psi$ decreases on $(0,1)$,
we obtain
\[
 D(a\|U_4(a))
 >a\Psi(13/25)
 \ge\frac1{16}\Psi(13/25)
 >\frac1{96},
\]
where the last inequality uses $\Psi(13/25)>1/6$.
The envelope $U_\mu(a)$ decreases with $\mu$.
Thus $U_\mu(a)<13a/25$ for every $\mu\ge4$, and
\[
 \begin{aligned}
 \frac{\partial}{\partial\mu}D(a\|U_\mu(a))
 &=c(a)\frac{a-U_\mu(a)}{1-U_\mu(a)}\\
 &\ge c(a)\bigl(a-U_\mu(a)\bigr)\\
 &\ge\frac{12}{25}ac(a).
 \end{aligned}
\]
The factor $ac(a)$ has its minimum on $[1/16,1/2]$ at an
endpoint: its derivative is $(1-\sqrt a)(1-2\sqrt a)$, so
it increases up to $a=1/4$ and decreases thereafter.
Those endpoint values satisfy
\[
 \frac1{16}c(1/16)=\frac9{256},
 \qquad
 \frac12c(1/2)>\frac1{24}>\frac9{256}.
\]
Consequently,
\[
 \frac{\partial}{\partial\mu}D(a\|U_\mu(a))
 \ge\frac{27}{1600}>\frac1{192}.
\]
Integrating this derivative bound from $4$ to $\mu$ gives
\[
 \begin{aligned}
 D(a\|\eta)
 &\ge D(a\|U_\mu(a))\\
 &\ge D(a\|U_4(a))+\frac{\mu-4}{192}\\
 &>\frac1{96}+\frac{\mu-4}{192}
 =\frac{\mu-2}{192}
 >I_{\JR}.
 \end{aligned}
\]

\emph{Large fractions: $1/2\le a\le1$.}
For $\mu\le4$, $I_{\Core}^{(t)}\ge F(a)\ge1/18>I_{\JR}$.
For $4\le\mu\le12$, \eqref{eq:cb-c3-jr-affine} gives
$I_{\Core}^{(t)}\ge1/18>5/96\ge(\mu-2)/192>I_{\JR}$.  For $\mu\ge12$, apply
\cref{lem:cb-c3-half-to-full}.
\end{proof}

\begin{lemma}[Small alternatives at higher densities]
\label{lem:cb-high-small-size-gaps}
For $M\ge2$ and $3\le t\le\lfloor k/2\rfloor$,
\[
 I_{\Core}^{(t)}(p)>-\log(1-p)>I_{\JR}(p)
\]
holds both for $k\ge48$, $1/2\le p\le4/5$, and for
$k\ge256$, $1/4\le p\le4/5$.
\end{lemma}
\begin{proof}
Put $f(a)=a(1-a)^2/(1+a)$.  Hoeffding's inequality gives
$\eta\le e^{-2kp^2(1-a)^2/(1+a)}$.
Using $D(a\|\eta)\ge a\log(1/\eta)-h(a)$, we obtain
\[
 I_{\Core}^{(t)}-L\ge R_k(a,p):=2kp^2f(a)-h(a)+\log(1-p).
\]
We prove positivity at $(K,p_0^{\Core})=(48,1/2)$ and $(256,1/4)$,
and extend to $k\ge K$, $p\ge p_0^{\Core}$.
Since $f''(a)=2-8/(1+a)^3<0$ on $[0,1/2]$, endpoint
comparison gives, for $k\ge48$,
\[
 kf(a)\ge\min\left\{\frac{3(1-3/k)^2}{1+3/k},\frac{k}{12}\right\}
 \ge\frac{675}{272}.
\]
Thus for $p\in[p_0^{\Core},4/5]$,
\[
 \partial_pR_k=\frac{4kf(a)p(1-p)-1}{1-p}>0,
 \qquad 4kf(a)p(1-p)\ge\frac{27}{17}>1.
\]
It remains to check $p=p_0^{\Core}$.
Write $H(a)=8/(1+a)^3-2$.  Strict concavity of $R_k(\cdot,p_0^{\Core})$
is equivalent to $ka(1-a)H(a)>1/(2(p_0^{\Core})^2)$.
On $3/k\le a\le1/7$, the left side is at least $1935/224>8$.
On $1/7\le a\le1/2$, it is at least $20k/441$, which is
$\ge320/147>2$ for $k\ge48$ and $\ge5120/441>8$ for $k\ge256$.

Both endpoint values
\[
 \begin{aligned}
 R_k(3/k,p_0^{\Core})
 &=6(p_0^{\Core})^2\frac{(1-3/k)^2}{1+3/k}-h(3/k)+\log(1-p_0^{\Core}),\\
 R_k(1/2,p_0^{\Core})
 &=k(p_0^{\Core})^2/6-\log2+\log(1-p_0^{\Core})
 \end{aligned}
\]
increase with $k\ge K$.
At $(48,1/2)$ and at $(256,1/4)$, both endpoints are positive.
Concavity now proves positivity for every required fraction;
monotonicity in $p$ completes both density ranges.
Finally, \cref{lem:cb-jr-upper-bound} completes the proof.
\end{proof}

\begin{lemma}[Transfer from a benchmark probability]
\label{lem:cb-c3-deficit-transfer}
Suppose $1\le d\le k/2$, $\eta\le Qe^{-\lambda d}$,
$0<Q<1$, and $-\log Q\le B$.  Then
\[
 D(1-d/k\|\eta)+\log Q
 \ge\frac dk\bigl[(k-d)\lambda-B-1-\log(k/d)\bigr].
\]
The bracket is concave in $d$, so positivity at $d=1,k/2$
implies positivity throughout.
\end{lemma}
\begin{proof}
Apply the elementary bounds
\[
 D(1-d/k\|\eta)\ge(1-d/k)\log(1/\eta)-h(d/k),\qquad
 h(d/k)\le(d/k)[1+\log(k/d)].
\]
The bracket has second derivative $-1/d^2$.
\end{proof}

\begin{lemma}[All partial-size gaps stay positive for large committees]
\label{lem:cb-large-partial-prefix}
For every $k\ge256$ and $M\ge2$,
\[
 I_{\Core}^{(t)}(p)>I_{\JR}(p)
 \qquad\left(2\le t<k,\quad0<p\le p_{\mathrm{full}}^{\Core}(k,M)\right).
\]
\end{lemma}
\begin{proof}
Size two and $p\le1/4$ are covered by
\cref{lem:cb-two-outsider-partial-gaps,lem:cb-partial-low-quarter}.
For $p\ge1/4$, sizes $t\le k/2$ are covered by
\cref{lem:cb-high-small-size-gaps}, since
\cref{lem:cb-full-root-upper-bound} gives $p_{\mathrm{full}}^{\Core}<4/5$.
It remains to consider $t\ge k/2$, with $d=k-t\ge1$ and $z=d/k$.
Put $r=\min(k,M)$.  The earlier deficit penalty gives
\[
 \eta\le Q_r(p)e^{-9pd/(8\sqrt k)}\le\tfrac12e^{-9pd/(8\sqrt k)}.
\]

For $1/4\le p\le5/12$, this implies
\[
 I_{\Core}^{(t)}\ge B(z):=(1-z)(\log2+9z/2)-h(z).
\]
If $0<z\le1/4$, the entropy bound gives
\[
 B(z)\ge\log2+z[\log z+19/8-\log2]
 \ge\log2-2e^{-27/8}>\log(12/7).
\]
On the remaining interval $1/4\le z\le1/2$,
\[
 B''(z)=-9+\frac1{z(1-z)}\le-\frac{11}{3}<0.
\]
The endpoint values $B(1/4)$ and $B(1/2)$ exceed
$107/160$ and $31/40$, respectively, using
$h(1/4)\le\log2$ and $\log2<7/10$.
Both exceed $3/5>\log(12/7)$, so concavity gives
$B(z)>\log(12/7)$ throughout $[1/4,1/2]$.
Together with the preceding range $0<z\le1/4$, this proves
$I_{\Core}^{(t)}>L>I_{\JR}$ throughout this density range.

It remains to treat $5/12\le p\le p_{\mathrm{full}}^{\Core}$.
By \cref{lem:cb-c3-deficit-transfer}, if
\[
 \eta\le Qe^{-\lambda d},\qquad -\log Q\le B,
\]
then
\[
 I_{\Core}^{(t)}+\log Q
 \ge\frac dk\,\mathcal B_k(d),
 \qquad
 \mathcal B_k(d):=(k-d)\lambda-B-1-\log(k/d).
\]
Thus we need to choose a benchmark $-\log Q$ that is at
least the JR rate, and prove $\mathcal B_k(d)>0$.

For $5/12\le p\le1/2$, we compare with $\log2$.
The deficit penalty gives
\[
 \eta\le\frac12
       \exp\!\left(-\frac{15d}{32\sqrt k}\right).
\]
We therefore take
\[
 Q=\frac12,\qquad B=\log2,\qquad
 \lambda=\frac{15}{32\sqrt k}.
\]
This benchmark exceeds JR, since
$I_{\JR}<L\le\log2$.
At $k=256$, the two endpoint values of the bracket satisfy
\[
 \mathcal B_{256}(1)>\frac{437}{2560}>0,
 \qquad
 \mathcal B_{256}(128)>\frac{27}{20}>0.
\]

For $1/2\le p\le p_{\mathrm{full}}^{\Core}$, we compare with
the full-size rate.
The qualifying-probability bound in \cref{lem:cb-partial-probability-bounds} now gives
\[
 \eta\le Q_r(p)
       \exp\!\left(-\frac{9d}{16\sqrt k}\right).
\]
Moreover, $r\ge2$ and $p\le p_{\mathrm{full}}^{\Core}<4/5$ imply
\[
 Q_r(p)\ge Q_2(4/5)=\frac{152}{625}>e^{-3/2}.
\]
We may therefore take
\[
 Q=Q_r(p),\qquad B=\frac32,\qquad
 \lambda=\frac9{16\sqrt k}.
\]
The benchmark $-\log Q_r(p)$ is at least $I_{\JR}(p)$
throughout this interval, by \cref{lem:cb-full-crossing}.
At $k=256$, the bracket satisfies
\[
 \mathcal B_{256}(1)>\frac{1107}{1280}>0,
 \qquad
 \mathcal B_{256}(128)>\frac{13}{10}>0.
\]

We now extend these endpoint checks to every $k\ge256$.
For either choice of $\lambda$, the endpoint expressions are
\[
 \mathcal B_k(1)=(k-1)\lambda-B-1-\log k,
 \qquad
 \mathcal B_k(k/2)=\frac{k\lambda}{2}-B-1-\log2.
\]
Since $\lambda$ is a constant multiple of $k^{-1/2}$,
their derivatives are
\[
 \frac{d}{dk}\mathcal B_k(1)
 =\frac{(k+1)\lambda-2}{2k}>0,
 \qquad
 \frac{d}{dk}\mathcal B_k(k/2)=\frac{\lambda}{4}>0.
\]

The transfer lemma \cref{lem:cb-c3-deficit-transfer} consequently gives
\[
 I_{\Core}^{(t)}(p)>-\log Q\ge I_{\JR}(p)
\]
in both density ranges.
\end{proof}

\subsection{Rejection probabilities at the first core/JR rate equality}
\label{app:cb-first-rate-equality}
This subsection supplements \cref{lem:cb-separation-at-equality}
in the main text.
We reuse the binomial-tail coefficients $b_{\ell,\eta}(s)$ from
\cref{lem:residue-tail}.

\begin{proposition}[The boundary law along residue classes]
\label{prop:cb-first-equality-boundary-law}
Under \cref{setup:ic}, fix $m>k\ge3$, put $M=m-k\ge2$,
and set $p=p_{\min}^{\Core}(k,M)$.
Let $t_*\in\{k-1,k\}$ be the unique additional size whose
minimum rate equals $I:=I_{\JR}(p)$.
For $t\in\{k-1,k\}$, put
\[
 r_t=\min(t,M),\qquad
 \mathsf m_t=\binom{M}{r_t}\binom{k}{t-r_t}.
\]
Thus $\mathsf m_t$ counts the size-$t$ alternatives with the
maximum feasible number of outsiders.
All probabilities and coefficients below are evaluated at $p$.

If $t_*=k$, then, for each $s\in\{0,\ldots,k-1\}$ and
along $n\equiv s\pmod k$,
\[
 \frac{f_{\JR}(n,m,k,p)}{f_{\Core}(n,m,k,p)}
 \sim\frac{M b_{1,\eta_{\JR}}(s)}{\mathsf m_k}\,n^{-1/2},
 \qquad
 \Delta_{\Core\mid\JR}(\mathcal D_{n,m,k,p})\longrightarrow1.
\]

If $t_*=k-1$, abbreviate
\[
 \eta_1=\eta_{\JR}(p),\qquad
 \eta_{k-1}=\eta_{\Core}^{(k-1)}(p).
\]
For $\ell\in\{1,k-1\}$ and $s\in\{0,\ldots,k-1\}$, set
\[
 \theta_\ell=\log\frac{(\ell/k)(1-\eta_\ell)}
 {(1-\ell/k)\eta_\ell}>0,\qquad
 \delta_{\ell,s}
 =\left\lceil\frac{s\ell}{k}\right\rceil-\frac{s\ell}{k}.
\]
Using the coefficients from \cref{lem:residue-tail}, define
\begin{equation}\label{eq:cb-first-equality-capture-coefficient}
 \begin{aligned}
 \rho_s(k,M)&:=\frac{M b_{1,\eta_1}(s)}
 {M b_{1,\eta_1}(s)+\mathsf m_{k-1}b_{k-1,\eta_{k-1}}(s)},\\
 b_{\ell,\eta_\ell}(s)
 &=\frac{e^{-\theta_\ell\delta_{\ell,s}}}
 {(1-e^{-\theta_\ell})\sqrt{2\pi(\ell/k)(1-\ell/k)}}.
 \end{aligned}
\end{equation}
Then, along $n\equiv s\pmod k$,
\begin{equation}\label{eq:cb-first-equality-boundary-law}
 \begin{aligned}
 \frac{f_{\JR}(n,m,k,p)}{f_{\Core}(n,m,k,p)}
 &\longrightarrow\rho_s(k,M),\\
 \Delta_{\Core\mid\JR}(\mathcal D_{n,m,k,p})
 &\longrightarrow1-\rho_s(k,M)\in(0,1).
 \end{aligned}
\end{equation}
These additional rejection limits strictly decrease as $s$
increases through $1,\ldots,k-1$, so the unrestricted sequence
does not converge.
In both cases, the same additional rejection limits hold for
every $\mathcal R\in\Bblock$ in place of JR.
Unlike the P/B limits in \cref{prop:plus-first-equality-boundary-law},
the penultimate-size limits can depend on the actual outsider
count $M$ through the multiplicities above.
\end{proposition}
\begin{proof}
\emph{Identify and count the minimum-rate mechanisms.}
By \cref{prop:cb-first-rate-equality}, only JR and alternatives
of size $t_*$ can attain rate $I$.
The strict outsider-count comparison in the proof of
\cref{lem:cb-size-reduction} excludes alternatives of that
size with fewer than $r_{t_*}$ outsiders.
The remaining alternatives have qualifying probability
$\eta_{\Core}^{(t_*)}$, and their number is
$\mathsf m_{t_*}$: choose their $r_{t_*}$ outsiders and
$t_*-r_{t_*}$ winners independently.

We check that different nonempty core alternatives define
different qualifying sets. For an alternative $T$, write
\[
 C_T=\{\ApprovalPattern:\ApprovalPattern(T\setminus W)>\ApprovalPattern(W\setminus T)\}.
\]
The singleton approval patterns belonging to $C_T$ identify
exactly the outsiders in $T\setminus W$.
Choose one such outsider $c$.
For each $w\in W$, the pattern approving exactly $c$ and $w$
belongs to $C_T$ if and only if $w\in T\cap W$.
Thus $C_T$ determines both parts of $T$ and hence $T$ itself.
In particular, all the retained alternatives give distinct
mechanisms, also distinct from the singleton alternatives
that give JR rejection.

\emph{Compute the leading probabilities and take their ratio.}
As in the proof of \cref{prop:plus-first-equality-boundary-law},
we add the leading probabilities of the distinct minimum-rate
mechanisms.
The intersection bound \eqref{eq:shared-jr-merger:event-ratio}
and the first Bonferroni inequality justify this addition,
because there are finitely many mechanisms and each pairwise
intersection is negligible relative to either event.
Every other nonempty core mechanism has strictly larger rate
and contributes negligible probability by \cref{lem:count-tail}.

Applying \cref{lem:residue-tail}, along $n\equiv s\pmod k$,
gives
\[
 f_{\JR}\sim M b_{1,\eta_{\JR}}(s)n^{-1/2}e^{-nI}.
\]
If $t_*=k$, each retained full-size event has probability
$e^{-nI}$ exactly, so $f_{\Core}\sim\mathsf m_k e^{-nI}$.
Taking their ratio proves the full-size formula.
If $t_*=k-1$, the same tail lemma gives
\[
 f_{\Core}\sim
 \left[M b_{1,\eta_1}(s)
       +\mathsf m_{k-1}b_{k-1,\eta_{k-1}}(s)\right]
 n^{-1/2}e^{-nI}.
\]
Taking the ratio gives \eqref{eq:cb-first-equality-boundary-law}.
Both coefficients and multiplicities are positive, so
$0<\rho_s(k,M)<1$.

\emph{Show that the penultimate limits are not all equal.}
As in the P/B calculation, compare the two tail coefficients.
Put
\[
 \chi_s=\frac{\mathsf m_{k-1}b_{k-1,\eta_{k-1}}(s)}
 {M b_{1,\eta_1}(s)},\qquad
 \rho_s(k,M)=\frac1{1+\chi_s}.
\]
At $s=0$, both rounding offsets are zero.
For $1\le s\le k-1$, they are
\[
 \delta_{1,s}=1-s/k,\qquad \delta_{k-1,s}=s/k.
\]
Consequently,
\[
 \frac{\chi_s}{\chi_0}
 =\exp\!\left\{\theta_1
       -\frac{s}{k}(\theta_1+\theta_{k-1})\right\}.
\]
Both slopes are positive, so $\chi_s$ strictly decreases
with $s\in\{1,\ldots,k-1\}$.
Hence $\rho_s(k,M)$ strictly increases and the additional
rejection limit $1-\rho_s(k,M)$ strictly decreases.
Since $k\ge3$, the residues $1$ and $2$ already give different
limits.

\emph{Transfer the limits to the baseline class.}
For every $\mathcal R\in\Bblock$, core implies $\mathcal R$
and $\mathcal R$ implies JR.
By \cref{thm:universal-baseline}, $f_{\mathcal R}\sim f_{\JR}$.
Thus
\[
 \left|\Delta_{\Core\mid\mathcal R}
          -\Delta_{\Core\mid\JR}\right|
 =\frac{f_{\mathcal R}-f_{\JR}}{f_{\Core}}
 =o\!\left(\frac{f_{\JR}}{f_{\Core}}\right)=o(1),
\]
which proves the transfer claim.
\end{proof}

\subsection{The scale of the saturated core threshold}
\label{app:cb-threshold-scale}
This subsection supplements the proof of
\cref{prop:core-baseline-threshold-scale} in the main text.
The leading correction to the threshold comes from the
probability that the approved gained and lost candidates
have equal counts. We estimate this tie probability near
density one-half.

\begin{lemma}[The tie probability near density one-half]
\label{lem:cb-tie-near-half}
For independent $X,Y\sim\operatorname{Bin}(k,p)$, put
\[
 \eta_{\mathrm{tie},k}(p):=\Prb[X=Y].
\]
For every fixed $R>0$, uniformly over densities satisfying
$|2p-1|\le R/\sqrt k$,
\[
 \eta_{\mathrm{tie},k}(p)
 =\frac1{\sqrt{\pi k}}+O_R(k^{-1})
 \qquad(k\to\infty).
\]
\end{lemma}
\begin{proof}
Put $u=2p-1$ and
\[
 b_j=\frac{\binom{2j}{j}}{4^j}\qquad(j\ge0).
\]
Fourier inversion for the difference $X-Y$, followed by a
change of variable, gives
\[
 \eta_{\mathrm{tie},k}(p)
 =\frac2\pi\int_0^{\pi/2}
       (\cos^2 v+u^2\sin^2 v)^k\,dv.
\]
Expand the power and integrate each term. The identity
\[
 \frac2\pi\binom{k}{j}
 \int_0^{\pi/2}\sin^{2j}v\cos^{2(k-j)}v\,dv
 =b_jb_{k-j}
\]
gives
\[
 \eta_{\mathrm{tie},k}(p)
 =\sum_{j=0}^k b_jb_{k-j}u^{2j}.
\]
The term $j=0$ is $b_k$. Since $0<b_j\le1$,
for all sufficiently large $k$ we have
\[
 0\le\eta_{\mathrm{tie},k}(p)-b_k
 \le\sum_{j=1}^{\infty}u^{2j}
 =\frac{u^2}{1-u^2}
 =O_R(k^{-1}).
\]
Finally, the Wallis bounds give
\[
 \frac1{\sqrt{\pi(k+1)}}<b_k<\frac1{\sqrt{\pi k}},
\]
so $b_k=1/\sqrt{\pi k}+O(k^{-3/2})$.
Combining the two estimates proves the claim uniformly
on the stated density range.
\end{proof}

\section{Proof of the EJR/Baseline Results}
\label{app:ejr-baseline-transition}
\begingroup
\newcommand{\EBbin}{\operatorname{Bin}}
\newcommand{\EBkl}{D}
\newcommand{\EBproofblock}[1]{\subsubsection{#1}}
\allowdisplaybreaks[2]
\emergencystretch=2em

\subsection{Common estimates and finite verification}
\label{app:eb-common-estimates}
This subsection collects the shared ingredients for
\cref{lem:eb-penultimate-prefix,lem:eb-smaller-size-exclusion}:
a finite certificate for $k<256$ and a uniform analytical
argument for $k\ge256$.

\paragraph{Notation and inputs.}
Fix $k\ge3$, $M\ge2$, and $0<p<1$. Put
\[
 q=1-p,\qquad L=-\log q,\qquad
 \mathfrak h(a)=-a\log a-(1-a)\log(1-a).
\]
The JR qualifying probability and decay rate are
\[
 \eta_{\JR}(p)=pq^k,\qquad
 I_{\JR}(p)=D(1/k\|\eta_{\JR}(p)).
\]
For full-size EJR, put $r=\min(k,M)$ and write
\[
 \eta_{\EJR}^{(k)}(p)=p^k(1-p^r),\qquad
 I_{\EJR}^{(k)}(p)=-\log\eta_{\EJR}^{(k)}(p).
\]

For a partial size $2\le t<k$, put
$d=k-t$, $a=t/k$, and $r_t=\min(t,M)$.
To distinguish different outsider counts, define
\[
 \eta_{\EJR}^{(t,\nu)}(p)
 :=p^t\Prb[\EBbin(k-t+\nu,p)<\nu]
 \qquad(1\le\nu\le r_t).
\]
The reduced probability, rate, and gap from the main text are
\[
 \begin{aligned}
 \eta_{\EJR}^{(t)}(p)
 &=\eta_{\EJR}^{(t,r_t)}(p),\\
 I_{\EJR}^{(t)}(p)
 &=D(t/k\|\eta_{\EJR}^{(t)}(p)),\\
 g_{\EJR}^{(t)}(p)
 &=I_{\EJR}^{(t)}(p)-I_{\JR}(p).
 \end{aligned}
\]
By \cref{lem:eb-size-reduction},
\[
 0<\eta_{\EJR}^{(t,\nu)}(p)<t/k,
\]
and $\eta_{\EJR}^{(t,\nu)}(p)$ strictly increases with $\nu$.

For the remaining proofs, use the abbreviations
\[
 I_t(p):=I_{\EJR}^{(t)}(p),\qquad J(p):=I_{\JR}(p),\qquad
 H_s(p):=-\log[p^k(1-p^s)]\quad(1\le s\le k).
\]
We also use the auxiliary probability
\[
 \eta(t,\nu;p):=p^t\Prb[\EBbin(k-t+\nu,p)<\nu]
 \qquad(2\le t<k,\quad 1\le\nu\le t),
\]
even when $\nu$ exceeds the actual outsider count.
For $1\le\nu\le r_t$, it agrees with
$\eta_{\EJR}^{(t,\nu)}(p)$.

By
\cref{lem:eb-full-crossing}, the full-size gap has a unique root
$p_{\mathrm{full}}^{\EJR}(k,M)>1/2$,
$H_r\ge J$ exactly when $p\le p_{\mathrm{full}}^{\EJR}(k,M)$, and increasing $M$ lowers this root until saturation.

\begin{lemma}[Elementary exclusions]
\label{lem:eb-elementary-exclusions}
For every $k\ge3$ and $M\ge2$,
\[
 g_{\EJR}^{(2)}(p)>0
 \qquad(0<p<1).
\]
Moreover, when $M=2$,
\[
 g_{\EJR}^{(t)}(p)>0
 \qquad(2\le t<k,\quad 0<p<1).
\]
\end{lemma}
\begin{proof}
For $t=2$ with any $M\ge2$, or for $2\le t<k$ with $M=2$,
\eqref{eq:eb-core-rate-comparison} and
\cref{lem:cb-two-outsider-partial-gaps} give
\[
 I_{\EJR}^{(t)}(p)>I_{\Core}^{(t)}(p)>I_{\JR}(p).
\]
Thus $g_{\EJR}^{(t)}(p)>0$ in both cases.
\end{proof}

\begin{lemma}[Sparse positivity and the JR bound]
\label{ebedit:lem:sparse}\label{ebbounds:lem:KL}
For every $k\ge3$ and $M\ge2$,
\[
 g_{\EJR}^{(t)}(p)>0
 \qquad
 \left(2\le t\le k,\quad 0<p\le\frac1{k+1}\right).
\]
For $k\ge4$,
\begin{equation}\label{ebhybrid:eq:JR-bound}
 I_{\JR}(p)<-\log(1-p)
 \qquad\left(\frac1{k+1}\le p<1\right).
\end{equation}
Moreover, for $0<a\le1$ and $0<\eta<1$,
\[
 D(a\|\eta)\ge a\log(1/\eta)-\mathfrak h(a),
 \qquad
 \mathfrak h(a)\le a\log(\mathrm e/a).
\]
\end{lemma}
\begin{proof}
For $0<p\le1/(k+1)$, the same-size comparison
\eqref{eq:eb-core-rate-comparison} and
\cref{lem:cb-low-density-comparison} give
\[
 I_{\EJR}^{(t)}(p)>I_{\Core}^{(t)}(p)>I_{\JR}(p)
 \qquad(2\le t\le k).
\]
This proves sparse positivity.
The JR upper bound \eqref{ebhybrid:eq:JR-bound} is
\cref{lem:cb-jr-upper-bound}.

For the remaining inequalities, expand
\[
 D(a\|\eta)
 =a\log(1/\eta)-\mathfrak h(a)
  -(1-a)\log(1-\eta).
\]
The last term is nonnegative, proving the first bound.
Also, $-(1-a)\log(1-a)\le a$, so
\[
 \mathfrak h(a)
 \le-a\log a+a
 =a\log(\mathrm e/a).
\]
\end{proof}

\subsubsection{One global entropy test and the finite certificate}

\begin{lemma}[A density-independent entropy test]
\label{ebhybrid:lem:entropy}
For $k\ge4$ and $2\le t<k$, put
\[
 a=\frac tk,\qquad y=\frac{t-1}{k},
 \qquad
 A=\frac{t(2t-1)}k,\qquad
 B=\frac{(t-1)(k-t)}k,\qquad \Sigma=A+B,
\]
and define
\[
 \mathcal J_{k,t}
 :=\Sigma\mathfrak h(A/\Sigma)
   -t\mathfrak h(y)-\mathfrak h(a).
\]
If $\mathcal J_{k,t}>0$, then
\[
 g_{\EJR}^{(t)}(p)
 =I_{\EJR}^{(t)}(p)-I_{\JR}(p)>0
 \qquad(M\ge2,\quad 0<p<1).
\]
\end{lemma}
\begin{proof}
Sparse positivity in \cref{ebedit:lem:sparse} covers
$p\le1/(k+1)$. For the remaining densities,
\eqref{ebhybrid:eq:JR-bound} gives
$I_{\JR}(p)<-\log(1-p)$.

\emph{Case 1: $p\ge y$.}
Allowing the alternative to consist entirely of outsiders
increases its qualifying probability. The binomial Chernoff
bound therefore gives
\[
 \begin{aligned}
 \eta_{\EJR}^{(t)}(p)
 &\le p^t\Prb[\EBbin(k,p)\le t-1]\\
 &\le p^t e^{-kD(y\|p)}.
 \end{aligned}
\]
Using the KL lower bound in \cref{ebbounds:lem:KL}, we obtain
\[
 \begin{aligned}
 g_{\EJR}^{(t)}(p)
 &> \frac{t^2}{k}\log\frac1p
     +tD(y\|p)-\mathfrak h(a)+\log(1-p)\\
 &=A\log\frac1p+B\log\frac1{1-p}
     -t\mathfrak h(y)-\mathfrak h(a)\\
 &\ge\Sigma\mathfrak h(A/\Sigma)
     -t\mathfrak h(y)-\mathfrak h(a)
 =\mathcal J_{k,t}.
 \end{aligned}
\]
The last inequality follows by minimizing
$A\log(1/p)+B\log(1/(1-p))$ over $0<p<1$, and its minimum occurs at $p=A/\Sigma$.

\emph{Case 2: $1/(k+1)<p\le y$.}
Qualification requires approval of all $t$ alternative
candidates, so $\eta_{\EJR}^{(t)}(p)\le p^t$. Hence
\[
 g_{\EJR}^{(t)}(p)
 >\frac{t^2}{k}\log\frac1p
   -\mathfrak h(a)+\log(1-p).
\]
The expression on the right strictly decreases with $p$,
so its minimum on the present interval occurs at $p=y$.
Consequently,
\[
 \begin{aligned}
 \frac{t^2}{k}\log\frac1p-\mathfrak h(a)+\log(1-p)
 &\ge
 \frac{t^2}{k}\log\frac1y-\mathfrak h(a)+\log(1-y)\\
 &=A\log\frac1y+B\log\frac1{1-y}
   -t\mathfrak h(y)-\mathfrak h(a)\\
 &\ge\mathcal J_{k,t}.
 \end{aligned}
\]
\end{proof}

\begin{lemma}[Exact finite completion~\certificatebadge]
\label{ebhybrid:lem:finite}
All the following results hold:
\begin{enumerate}
\item For $3\le k<256$, $M\ge2$, $2\le t\le k-2$, and
$0<p\le p_{\mathrm{full}}^{\EJR}(k,M)$, one has $I_t(p)>J(p)$.
\item For $56\le k<256$ and $M\ge2$, the penultimate gap is
strictly positive at $p_{\mathrm{full}}^{\EJR}(k,M)$.
\item The penultimate gap is strictly positive throughout
$0<p\le p_{\mathrm{full}}^{\EJR}(k,M)$ when
\[
 (k,M)\in\{(k,3):4\le k<256\}
 \cup\{(4,4),(5,4),(5,5),(6,4)\}.
\]
For the pairs with $M=k$, the assertion also holds for every $M\ge k$.
\end{enumerate}
\end{lemma}
\begin{proof}
\Cref{cert:eb-1,cert:eb-2,cert:eb-3} establish the three claims, respectively.
\end{proof}

\subsubsection{A uniform analytical tail from committee size 256}

\begin{lemma}[Global positivity away from full size]
\label{ebhybrid:lem:global-tail}
Fix an integer $k\ge256$ and put
\[
 D_k=\frac{\log k}{\log2}-2.
\]
Then
\[
 g_{\EJR}^{(t)}(p)
 =I_{\EJR}^{(t)}(p)-I_{\JR}(p)>0
 \qquad
 (M\ge2,\quad 0<p<1,\quad 3\le t\le k-D_k).
\]
\end{lemma}
\begin{proof}
Put $a=t/k$, $d=k-t$, and $c=\log2$.
By \cref{ebhybrid:lem:entropy}, it suffices to prove
$\mathcal J_{k,t}>0$.
We treat $a\le3/4$ and $a\ge3/4$ separately, using the
following elementary numerical bounds:
\[
 \frac23<c<\frac7{10},\qquad
 1<\log3<\frac{11}{10},\qquad
 \log(3/2)>\frac25,\qquad
 \log(256/7)>\frac72.
\]

\emph{Step 1: a common entropy lower bound for $a\le3/4$.}
Define
\[
 f(a)=(1+a)\log(1+a)-2a\log2-a\log a.
\]
We first establish
\begin{equation}\label{ebhybrid:eq:entropy-lower}
 \mathcal J_{k,t}\ge
 t f(a)-\mathfrak h(a)
 -\log\!\left(1+\frac{2ta}{t(1-a)-1}\right).
\end{equation}
Here $t(1-a)-1>0$: if $a\le1/2$, then
$t(1-a)\ge t/2\ge3/2$; if $1/2<a\le3/4$, then
$t(1-a)=ka(1-a)\ge k/8\ge32$.

To prove the bound, write
\[
 \mathcal F(u,v)
 =(u+v)\log(u+v)-u\log u-v\log v.
\]
Use $A,B,\Sigma$ from \cref{ebhybrid:lem:entropy}, and put
$y=(t-1)/k$ and $p_{\mathrm{opt}}=A/\Sigma$.
The entropy test is the value of its density-dependent
expression at this minimizing density:
\[
 \mathcal J_{k,t}
 =tD(y\|p_{\mathrm{opt}})
  +ta\log\frac1{p_{\mathrm{opt}}}
  +\log(1-p_{\mathrm{opt}})-\mathfrak h(a).
\]
Moreover,
\[
 p_{\mathrm{opt}}-a
 =\frac{A-a\Sigma}{\Sigma}
 =\frac{ta(1-a)}{\Sigma}>0.
\]
Thus $y<a<p_{\mathrm{opt}}$.
For fixed $p_{\mathrm{opt}}$, the divergence
$D(v\|p_{\mathrm{opt}})$ decreases as $v$ increases toward
$p_{\mathrm{opt}}$. Hence
$D(y\|p_{\mathrm{opt}})\ge D(a\|p_{\mathrm{opt}})$.
Substitute this lower bound, then replace the resulting value
at $p_{\mathrm{opt}}$ by its minimum over all densities:
\[
 \begin{aligned}
 \mathcal J_{k,t}
 &\ge
 2ta\log\frac1{p_{\mathrm{opt}}}
 +[t(1-a)-1]\log\frac1{1-p_{\mathrm{opt}}}
 -(t+1)\mathfrak h(a)\\
 &\ge
 \min_{0<u<1}
 \left\{
 2ta\log\frac1u+[t(1-a)-1]\log\frac1{1-u}
 \right\}
 -(t+1)\mathfrak h(a)\\
 &=\mathcal F(2ta,t(1-a)-1)
   -(t+1)\mathfrak h(a).
 \end{aligned}
\]
Since $\partial_v\mathcal F(u,v)=\log(1+u/v)$ decreases with $v$,
\[
 \begin{aligned}
 &\mathcal F(2ta,t(1-a))
   -\mathcal F(2ta,t(1-a)-1)\\
 &\qquad=\int_{t(1-a)-1}^{t(1-a)}
       \log\left(1+\frac{2ta}{v}\right)\,dv
 \le\log\left(1+\frac{2ta}{t(1-a)-1}\right).
 \end{aligned}
\]
Finally,
$\mathcal F(2ta,t(1-a))=t f(a)+t\mathfrak h(a)$.
Combining these comparisons proves
\eqref{ebhybrid:eq:entropy-lower}.

We prepare two bounds for the size ranges in Step~2:
\begin{align}
 f(a)&\ge ca(1-a),
 \label{ebhybrid:eq:f-quadratic-bound}\\
 f(a)&\ge a[\log(1/a)+1-2c].
 \label{ebhybrid:eq:f-logarithmic-bound}
\end{align}
We use \eqref{ebhybrid:eq:f-quadratic-bound} for
$1/4\le a\le3/4$, and
\eqref{ebhybrid:eq:f-logarithmic-bound} for $a\le1/4$.
To prove the first, put $z=1-a$ and use
\[
 f(1-z)=cz-\sum_{j\ge2}
 \frac{1-2^{1-j}}{j(j-1)}z^j.
\]
The coefficients in the sum are positive and sum to $c$.
Since $z^j\le z^2$, this gives
$f(a)\ge cz-cz^2=ca(1-a)$.
The second bound follows from $(1+a)\log(1+a)\ge a$.

\emph{Step 2: apply the two bounds for $a\le3/4$.}
First suppose $1/4\le a\le3/4$.
Then
\[
 ta(1-a)=ka^2(1-a)\ge\frac{3k}{64}.
\]
Also $t\ge k/4\ge64$, so the logarithmic term in
\eqref{ebhybrid:eq:entropy-lower} satisfies
\[
 \log\left(1+\frac{2ta}{t(1-a)-1}\right)
 =\log\left(1+\frac{2a}{1-a-1/t}\right)
 \le\log(37/5)<\log9.
\]
Substituting \eqref{ebhybrid:eq:f-quadratic-bound} into
\eqref{ebhybrid:eq:entropy-lower}, and using
$\mathfrak h(a)\le c$, gives
\[
 \mathcal J_{k,t}
 >\frac{3ck}{64}-c-\log9
 >\frac{k}{32}-\frac{29}{10}>0.
\]

Now suppose $a\le1/4$.
Since $t\ge3$,
\[
 \log\left(1+\frac{2ta}{t(1-a)-1}\right)
 \le\frac{2a}{1-a-1/t}\le\frac{24}{5}a.
\]
Substitute this estimate and
\eqref{ebhybrid:eq:f-logarithmic-bound} into
\eqref{ebhybrid:eq:entropy-lower}.
Using $\mathfrak h(a)\le a\log(\mathrm e/a)$ then yields
\[
 \frac{\mathcal J_{k,t}}a
 \ge(t-1)\log(1/a)+t(1-2c)-\frac{29}{5}.
\]
For $t\ge8$, use $\log(1/a)\ge\log4=2c$ to obtain
\[
 \frac{\mathcal J_{k,t}}a
 \ge t-2c-\frac{29}{5}>0.
\]
For $3\le t\le7$, use
$\log(1/a)\ge\log(256/7)>7/2$ and $c<7/10$:
\[
 \frac{\mathcal J_{k,t}}a
 >\frac{31}{10}(t-3)\ge0.
\]
Thus $\mathcal J_{k,t}>0$ for every required size with $a\le3/4$.

\emph{Step 3: reduce the remaining sizes to two endpoints.}
Suppose $a\ge3/4$.
The assumed size range gives $d\ge D_k$.
Put $z=d/k$, so $D_k/k\le z\le1/4$, and define
\[
 F_k(z)
 =[kz(1-z)-z]\log(2(1-z))
 +(1+z)\log z-2z.
\]
Using
\[
 \mathcal F(A,B)\ge B\log(A/B)+B,\qquad
 \frac AB\ge\frac{2t}{d},\qquad
 \mathfrak h(w)\le w\log(\mathrm e/w),
\]
in the definition of $\mathcal J_{k,t}$ gives
\[
 \mathcal J_{k,t}\ge F_k(z)
 +\frac tk\bigl[(d+1)\log(1+1/d)-1\bigr]
 \ge F_k(z).
\]
The last inequality uses
$\log(1+1/d)>1/(d+1)$.

Direct differentiation gives
\[
 \begin{aligned}
 F_k''(z)
 ={}&k\left[-2\log(2(1-z))-\frac{2-3z}{1-z}\right]\\
 &+\frac2{1-z}+\frac z{(1-z)^2}+\frac{z-1}{z^2}\\
 <{}&-\frac{5k}{3}+\frac{28}{9}<0
 \qquad(0<z\le1/4).
 \end{aligned}
\]
Thus $F_k$ is strictly concave on $(0,1/4]$.
It suffices to prove positivity at $z=D_k/k$ and $z=1/4$.

\emph{Step 4: verify the endpoint bounds.}
At $z=1/4$, substitution and the elementary logarithm bounds give
\[
 F_k(1/4)>\frac{3k}{40}-\frac{47}{20}>0.
\]
For the other endpoint, write $D=D_k\ge6$.
Then $k=4e^{cD}$.
Using $\log(1-z)\ge-z/(1-z)$ yields
\[
 F_k(D/k)\ge\log(D/4)-\mathcal E(D),
 \qquad
 \mathcal E(D)
 =\frac{D[(1+2c)D+2+3c-\log D]}{4e^{cD}}.
\]
To bound this error uniformly, put
\[
 P(D)=D[(1+2c)D+2+3c-\log D].
\]
Then
\[
 \mathcal E'(D)=\frac{P'(D)-cP(D)}{4e^{cD}}.
\]
Using $\log D\le D$ and $2/3<c<7/10$ gives
\[
 cP(D)-P'(D)
 \ge\frac89D^2-2D-\frac{31}{10}>0
 \qquad(D\ge6).
\]
Therefore $\mathcal E$ decreases, and
\[
 \mathcal E(D)\le\mathcal E(6)
 =\frac3{128}(14c-\log3+8)<\frac{63}{160}.
\]
Since $\log(D/4)\ge\log(3/2)>2/5$, we obtain
\[
 F_k(D/k)>\frac25-\frac{63}{160}=\frac1{160}>0.
\]
Both endpoint values are positive, so concavity gives
$F_k(z)>0$ throughout $D_k/k\le z\le1/4$.
Together with Step~2, this proves
$\mathcal J_{k,t}>0$ for every required size.
\end{proof}

\begin{lemma}[A common comparison with full size]
\label{ebhybrid:lem:padding}
Fix $k\ge3$ and $M\ge2$. For $0<p<1$, define
\[
 u_k(p)=\frac{k(1-p)p^k}{1-p^k},\qquad
 V_k(p)=\log\frac{p}{1-u_k(p)},\qquad
 L=-\log(1-p).
\]
For every partial size $2\le t<k$, put $d=k-t$. Then
\begin{equation}\label{ebhybrid:eq:padding}
 \eta_{\EJR}^{(t)}(p)
 \le\eta_{\EJR}^{(k)}(p)e^{-dV_k(p)}.
\end{equation}
If $k\ge4$, $p\ge1/(k+1)$, and
$I_{\EJR}^{(k)}(p)\ge I_{\JR}(p)$, then
\begin{equation}\label{ebhybrid:eq:scalar-gap}
 g_{\EJR}^{(t)}(p)
 >\frac dk\left[tV_k(p)-L-\log(k/d)-1\right].
\end{equation}
Moreover, for $k\ge5$ and every fixed real $b\ge k/2$,
\[
 \frac{d}{dp}\bigl[bV_k(p)-L\bigr]>0
 \qquad(0<p<1).
\]
\end{lemma}
\begin{proof}
\emph{Step 1: compare the qualifying probabilities.}
Put $\nu=r_t=\min(t,M)$ and $r=\min(k,M)$.
Let $Z_\nu$ count the failures before the $\nu$th success
in independent Bernoulli$(p)$ trials. Its probabilities are
\[
 w_j:=\Prb(Z_\nu=j)
 =\binom{\nu+j-1}{j}p^\nu(1-p)^j,
 \qquad j\ge0.
\]
Write $T_j=\Prb(Z_\nu\ge j)$.
The binomial condition defining EJR qualification satisfies
\[
 \eta_{\EJR}^{(t)}(p)
 =p^t\Prb[\EBbin(d+\nu,p)<\nu]
 =p^tT_{d+1}.
\]

We bound $T_{d+1}$ using consecutive tail ratios.
The mass ratios
\[
 \frac{w_{j+1}}{w_j}
 =(1-p)\frac{\nu+j}{j+1}
\]
are nonincreasing in $j$. Hence
\[
 \frac{T_j}{w_j}
 =1+\sum_{h\ge1}\prod_{i=0}^{h-1}
       \frac{w_{j+i+1}}{w_{j+i}}
\]
is nonincreasing as well: every factor in each product
is nonincreasing in $j$.
Consequently,
\[
 \frac{T_{j+1}}{T_j}=1-\frac{w_j}{T_j}
\]
is nonincreasing. Multiplying the first $d$ tail ratios gives
\[
 T_{d+1}\le T_1\left(\frac{T_2}{T_1}\right)^d
 =(1-p^\nu)(1-u_\nu(p))^d,
\]
where
\[
 u_\nu(p)=\frac{\nu(1-p)p^\nu}{1-p^\nu}.
\]

For fixed $p$, the quantity $u_\nu(p)$ decreases with $\nu$.
Indeed, with $z=\nu\log(1/p)$,
\[
 u_\nu(p)
 =\frac{1-p}{\log(1/p)}\frac{z}{e^z-1},
\]
and $z/(e^z-1)$ decreases for $z>0$.
Since $\nu\le r\le k$, we therefore obtain
\[
 \begin{aligned}
 \eta_{\EJR}^{(t)}(p)
 &\le p^t(1-p^\nu)(1-u_\nu(p))^d\\
 &\le p^t(1-p^r)(1-u_k(p))^d\\
 &=p^k(1-p^r)
   \left(\frac{1-u_k(p)}p\right)^d\\
 &=\eta_{\EJR}^{(k)}(p)e^{-dV_k(p)}.
 \end{aligned}
\]
This proves \eqref{ebhybrid:eq:padding}.

\emph{Step 2: convert the probability comparison into a rate bound.}
Put $a=t/k=1-d/k$.
The entropy lower bound and
\eqref{ebhybrid:eq:padding} give
\[
 I_{\EJR}^{(t)}
 \ge aI_{\EJR}^{(k)}+adV_k-\mathfrak h(a).
\]
Under the assumption $I_{\EJR}^{(k)}\ge I_{\JR}$, this implies
\[
 \begin{aligned}
 g_{\EJR}^{(t)}
 &\ge\frac dk(tV_k-I_{\JR})-\mathfrak h(d/k)\\
 &>\frac dk(tV_k-L)-\mathfrak h(d/k)\\
 &\ge\frac dk\left[tV_k-L-\log(k/d)-1\right].
 \end{aligned}
\]
The strict inequality uses
\eqref{ebhybrid:eq:JR-bound}; the last inequality uses
$\mathfrak h(d/k)\le(d/k)\log(\mathrm e k/d)$.
This proves \eqref{ebhybrid:eq:scalar-gap}.

\emph{Step 3: prove the density monotonicity.}
Define the positive polynomials
\[
 S(p)=\sum_{i=0}^{k-1}p^i,\qquad
 R(p)=\sum_{i=0}^{k-1}(i+1)p^i.
\]
The identity $1-u_k=(1-p)R/S$ gives
\[
 p(1-p)SR\,\frac{d}{dp}(bV_k-L)
 =P(p),
\]
where
\[
 P(p)=(b-p)SR+bp(1-p)(S'R-SR').
\]
The multiplier on the left is positive, so it remains to
prove $P(p)>0$.

For $0\le m\le2k-2$, let
\[
 n_m=\bigl|\{(i,j):0\le i,j<k,\ i+j=m\}\bigr|.
\]
Convolution gives
\[
 [p^m]SR=\frac{n_m(m+2)}2,\qquad
 [p^m]p(S'R-SR')=-\frac{n_m(n_m^2-1)}6.
\]
Substituting these coefficients into $P$ yields
\[
 [p^m]P=
 \begin{cases}
 (m+1)(b-m/2),
   &0\le m\le k-1,\\
 b(k+1)n-(n+1)(m+1)/2,
   &k\le m\le2k-2,\quad n=2k-1-m,\\
 -k,&m=2k-1.
 \end{cases}
\]

All coefficients in the first range are positive because
$b\ge k/2$. In the second range, $1\le n\le k-1$, and
\[
 \begin{aligned}
 [p^m]P
 &\ge\frac{n(k^2-k+n+1)-2k}{2}\\
 &\ge\frac{(k-1)(k-2)}2
 \ge k,
 \end{aligned}
\]
where the final inequality uses $k\ge5$.
Thus only the leading coefficient is negative.
Pairing its term with the preceding term gives
\[
 [p^{2k-2}]P\,p^{2k-2}-kp^{2k-1}
 \ge kp^{2k-2}(1-p)>0.
\]
Every remaining term is positive as well.
Hence $P(p)>0$ for $0<p<1$, proving the claimed monotonicity.
\end{proof}

\begin{lemma}[One joining density for all remaining sizes]
\label{ebhybrid:lem:join}
For $k\ge256$, put
\[
 v=\log(k/4),\qquad
 p_b^{\EJR}=e^{-v/k},\qquad
 D_k=\frac{\log k}{\log2}-2.
\]
At $p=p_b^{\EJR}$, with $L=-\log(1-p)$,
\begin{equation}\label{ebhybrid:eq:join-tests}
 \begin{aligned}
 -\log[p^k(1-p^k)]&>I_{\JR}(p),\\
 (k-1)V_k(p)&>L+\log k+1,\\
 \frac{2k}{3}V_k(p)&>L+\log3+1.
 \end{aligned}
\end{equation}
Moreover, for every integer $1\le d<D_k$, the qualifying probability
of a size-$(k-d)$ EJR alternative consisting entirely of outsiders,
\[
 p^{k-d}\Prb[\EBbin(k,p)\le k-d-1],
\]
strictly increases on $0<p\le p_b^{\EJR}$.
\end{lemma}
\begin{proof}
\emph{Step 1: locate the joining density.}
By construction,
\[
 (p_b^{\EJR})^k=\frac4k.
\]
The inequality $1-e^{-x}\ge x-x^2/2$ gives
\[
 k(1-p_b^{\EJR})
 \ge\omega(k):=v-\frac{v^2}{2k}>4.
\]
Indeed, $\omega$ increases for $k\ge256$, and $\omega(256) > 4$.
Also $v/k<1/20$, so
\[
 p_b^{\EJR}=e^{-v/k}>1-v/k>\frac{19}{20}>
 \frac1{k+1}.
\]

\emph{Step 2: verify the three scalar comparisons.}
In this step, all quantities are evaluated at $p=p_b^{\EJR}$.
Since $1-p>4/k=e^{-v}$,
\[
 I_{\JR}(p)<L<v<
 v-\log(1-4/k)
 =-\log[p^k(1-p^k)].
\]
The first inequality is \eqref{ebhybrid:eq:JR-bound}.
This proves the first comparison in
\eqref{ebhybrid:eq:join-tests}.

Next, the definition of $u_k$ and Step~1 give
\[
 ku_k(p)=\frac{4k(1-p)}{1-4/k}
 >4v-\frac{2v^2}{k}.
\]
Using $-\log(1-u)>u$, we obtain
\[
 kV_k(p)
 =-v-k\log(1-u_k(p))
 >3v-\frac{2v^2}{k}.
\]
Together with $L<v$ and $\log k=v+2\log2$, this yields
\[
 \begin{aligned}
 (k-1)V_k-L-\log k-1
 &>v-\frac{3v+2v^2}{k}-2\log2-1,\\
 \frac{2k}{3}V_k-L-\log3-1
 &>v-\frac{4v^2}{3k}-\log3-1.
 \end{aligned}
\]
Both lower bounds increase with $k\ge256$:
$v$ increases, while $v^2/k$ and $(3v+2v^2)/k$ decrease.
At $k=256$, both are positive.
This proves the remaining comparisons in
\eqref{ebhybrid:eq:join-tests}.

\emph{Step 3: give a sufficient test for increasing qualification.}
Fix $1\le d<D_k$ and put $t=k-d$.
Write
\[
 F(p)=\Prb[\EBbin(k,p)\le t-1],\qquad
 w(p)=\Prb[\EBbin(k,p)=t-1].
\]
Differentiating the binomial CDF gives
\[
 F'(p)=-\frac{d+1}{1-p}w(p).
\]
Consequently,
\[
 \frac{d}{dp}[p^tF(p)]
 =p^{t-1}\left[tF(p)-\frac{p(d+1)}{1-p}w(p)\right].
\]
With $z=(1-p)/p$, this derivative is positive exactly when
\[
 \frac{tz}{d+1}\frac{F(p)}{w(p)}>1.
\]

We lower-bound $F(p)/w(p)$ by retaining its five largest
count indices, $t-1,\ldots,t-5$.
The ratios of their probabilities to $w(p)$ give
\[
 \frac{F(p)}{w(p)}
 \ge1+\sum_{j=1}^{4}\prod_{i=1}^{j}
       \frac{(t-i)z}{d+1+i}.
\]
Thus it suffices to show
\[
 \Pi(z):=\frac{tz}{d+1}
 \left[1+\sum_{j=1}^{4}\prod_{i=1}^{j}
       \frac{(t-i)z}{d+1+i}\right]>1.
\]
Every coefficient of this polynomial in $z$ is positive.
Since $z=(1-p)/p$ decreases with $p$, its smallest value
on $0<p\le p_b^{\EJR}$ occurs at $p=p_b^{\EJR}$.

\emph{Step 4: verify the test at the joining density.}
At $p=p_b^{\EJR}$,
\[
 z=e^{v/k}-1\ge\frac vk,\qquad
 d<D_k=\frac{v}{\log2}.
\]
Also $(D_k+4)/k$ decreases for $k\ge256$, so
\[
 \frac{D_k+4}{k}\le\frac{10}{256}.
\]
For each $0\le i\le4$, these bounds imply
\[
 \begin{aligned}
 \frac{(k-d-i)z}{d+1+i}
 &>\frac{123/128}{1/\log2+(1+i)/v}\\
 &>\frac{123/128}{100/69+50(1+i)/207}\\
 &=\frac{25461}{6400(i+7)}
 >\frac{39}{10(i+7)}.
 \end{aligned}
\]
The case $i=0$ bounds the prefactor $tz/(d+1)$;
the cases $i=1,\ldots,4$ bound the factors inside the sum.
Therefore
\[
 \begin{aligned}
 \Pi(z)
 &>
 \frac{39}{70}\left(
 1+\frac{39}{80}
 +\frac{39^2}{80\cdot90}
 +\frac{39^3}{80\cdot90\cdot100}
 +\frac{39^4}{80\cdot90\cdot100\cdot110}
 \right)\\
 &=\frac{621311301}{616000000}>1.
 \end{aligned}
\]
By Step~3, the qualifying probability strictly increases
throughout $0<p\le p_b^{\EJR}$.
\end{proof}

\begin{theorem}[Uniform analytical prefix for large committees]
\label{ebhybrid:thm:tail}
For every $k\ge256$, $M\ge2$, and $2\le t<k$,
\[
 I_{\EJR}^{(t)}(p)>I_{\JR}(p)
 \qquad
 \bigl(0<p\le p_{\mathrm{full}}^{\EJR}(k,M)\bigr).
\]
\end{theorem}
\begin{proof}
\emph{Step 1: identify the remaining sizes.}
\Cref{lem:eb-elementary-exclusions} handles $t=2$, and
\cref{ebhybrid:lem:global-tail} handles
$3\le t\le k-D_k$ at every density.
It remains to consider
\[
 1\le d=k-t<D_k.
\]
Since $D_k<k/3$ for $k\ge256$, these sizes satisfy $t>2k/3$.

For each fixed density $p$, define
\[
 B_p(d):=(k-d)V_k(p)-L(p)-\log(k/d)-1,
 \qquad L(p)=-\log(1-p).
\]
By \eqref{ebhybrid:eq:scalar-gap}, it suffices to prove
$B_p(d)>0$ whenever the full-size rate is at least the JR rate.
Moreover,
\[
 \frac{\partial^2 B_p}{\partial d^2}=-\frac1{d^2}<0.
\]
Thus positivity at $d=1$ and $d=k/3$ implies positivity
throughout $1\le d\le k/3$.

\emph{Step 2: prove positivity up to the joining density.}
First allow enough outsiders to form an all-outsider alternative,
so $M\ge k$.
At $p=p_b^{\EJR}$, \cref{ebhybrid:lem:join} gives
\[
 I_{\EJR}^{(k)}>I_{\JR},\qquad
 B_{p_b^{\EJR}}(1)>0,\qquad
 B_{p_b^{\EJR}}(k/3)>0.
\]
Concavity and \eqref{ebhybrid:eq:scalar-gap} therefore give
\[
 I_{\EJR}^{(t)}(p_b^{\EJR})
 >I_{\JR}(p_b^{\EJR})
 \qquad(1\le k-t<D_k).
\]

\Cref{ebhybrid:lem:join} also gives that the all-outsider qualifying probability $\eta_{\EJR}^{(t)}(p)$ strictly increases up to $p_b^{\EJR}$.
Since $\eta_{\EJR}^{(t)}(p)<t/k$, its rate
$D(t/k\|\eta_{\EJR}^{(t)}(p))$ consequently decreases there.
Meanwhile, the JR rate increases for $p\ge1/(k+1)$.
Hence, for $1/(k+1)\le p\le p_b^{\EJR}$,
\[
 I_{\EJR}^{(t)}(p)
 \ge I_{\EJR}^{(t)}(p_b^{\EJR})
 >I_{\JR}(p_b^{\EJR})
 \ge I_{\JR}(p).
\]
\Cref{ebedit:lem:sparse} covers $0<p\le1/(k+1)$.
Finally, reducing the outsider count decreases the qualifying
probability and increases the rate.
The same strict comparison therefore holds for every $M\ge2$
throughout $0<p\le p_b^{\EJR}$.

\emph{Step 3: extend positivity to the actual full-size crossing.}
Fix the actual outsider count $M$ and put $r=\min(k,M)$.
At the joining density,
\[
 I_{\EJR}^{(k)}(p_b^{\EJR};k,M)
 \ge I_{\EJR}^{(k)}(p_b^{\EJR};k,k)
 >I_{\JR}(p_b^{\EJR}).
\]
The unique full-size crossing therefore satisfies
\[
 p_b^{\EJR}<p_{\mathrm{full}}^{\EJR}(k,M).
\]

By \cref{ebhybrid:lem:padding}, both functions
\[
 (k-1)V_k-L,\qquad \frac{2k}{3}V_k-L
\]
strictly increase with $p$, since their coefficients are at least
$k/2$.
Thus the endpoint inequalities
$B_p(1)>0$ and $B_p(k/3)>0$, already proved at $p_b^{\EJR}$,
remain true for every $p\ge p_b^{\EJR}$.
Concavity again gives $B_p(d)>0$ for every remaining deficit.

Throughout
\[
 p_b^{\EJR}\le p\le p_{\mathrm{full}}^{\EJR}(k,M),
\]
the full-size rate is at least the JR rate.
Applying \eqref{ebhybrid:eq:scalar-gap} completes the proof.
\end{proof}

\subsection{The penultimate-size gap through the full-size crossing}
\label{app:eb-penultimate-prefix}
This subsection supplements \cref{lem:eb-penultimate-prefix}.

\begin{lemma}[A derivative bound for partial-size gaps]
\label{ebnew:lem:allprefix}
For $k\ge5$, $2\le t<k$, and $1\le\nu\le t$,
\[
 \frac{d}{dp}\{D(t/k\|\eta(t,\nu;p))-J(p)\}<0
 \qquad\left(\frac1{k+1}<p\le\frac tk\right).
\]
\end{lemma}
\begin{proof}
Put $d=k-t$, $a=t/k$, and
\[
 S_{d,\nu}(p)=\sum_{j=0}^{\nu-1}\binom{d+j}{j}p^j,
 \qquad \mu=\frac{pS'_{d,\nu}}{S_{d,\nu}}\ge0.
\]
The negative-binomial identity gives
$\eta:=\eta(t,\nu;p)=p^t(1-p)^{d+1}S_{d,\nu}(p)$.
Put $j:=\eta_{\JR}(p)=p(1-p)^k$.
In log-odds coordinate $z=\log(p/(1-p))$, write
\[
 \xi=\frac{d\log\eta}{dz}=t(1-p)-(d+1)p+(1-p)\mu,
 \qquad \xi_J=1-(k+1)p.
\]
For $g=D(a\|\eta)-J$, differentiation gives
\begin{equation}\label{ebnew:eq:gapder}
 \frac{dg}{dz}=-\frac{a-\eta}{1-\eta}\xi
 +\frac{1/k-j}{1-j}\xi_J.
\end{equation}
Above $1/(k+1)$, $\xi_J<0$. Thus $\xi\ge0$ gives the claim
immediately. If $\xi<0$, use $(a-\eta)/(1-\eta)<a$ and write
\[
 \frac{1/k-j}{1-j}\xi_J=\frac1k\xi_J+E_J,
 \qquad E_J=\frac{1-1/k}{1-j}j[(k+1)p-1].
\]
With $v=kp$ and $k\ge5$,
\[
 0<E_J<\frac1k v(6v/5-1)e^{-v}
 \le\frac{5e^{-5/2}}k<\frac1{2k}.
\]
The maximum on $v\ge5/6$ occurs at $v=5/2$.
Collecting terms in \eqref{ebnew:eq:gapder} yields the useful bound
\begin{equation}\label{ebnew:eq:derupper}
 \frac{dg}{dz}<\frac{t-1}{k}[d-(k+1)(1-p)]
             -a(1-p)\mu+E_J.
\end{equation}
If $p\le t/k$, then $1-p\ge d/k$ and $(t-1)d\ge k-2$, so
\[
 \frac{dg}{dz}<-\frac{k-2}{k^2}+\frac1{2k}
 =-\frac{k-4}{2k^2}<0.
\]
Since $dp/dz>0$, the derivative with respect to $p$ has the same sign.
\end{proof}

\begin{lemma}[A decreasing penultimate gap up to $b_k$]
\label{ebnew:lem:penprefix}
For $k\ge5$, $4\le\nu\le k-1$, and $b_k=(k+1)/(k+2)$,
\[
 \frac{d}{dp}\{D((k-1)/k\|\eta(k-1,\nu;p))-J(p)\}<0
 \qquad\left(\frac1{k+1}<p\le b_k\right).
\]
\end{lemma}
\begin{proof}
The preceding lemma covers $p\le(k-1)/k$.
It remains to consider
\[
 \frac{k-1}{k}<p\le b_k=\frac{k+1}{k+2}.
\]
Since $k\ge5$, this interval satisfies
$p\ge4/5$ and $1-p\ge1/(k+2)$.

We first bound the quantity
\[
 \mu=\frac{pS'_{1,\nu}(p)}{S_{1,\nu}(p)},
 \qquad
 S_{1,\nu}(p)=\sum_{j=0}^{\nu-1}(j+1)p^j.
\]
Normalize the terms of this sum by defining
\[
 w_j(p)=\frac{(j+1)p^j}{S_{1,\nu}(p)}
 \qquad(0\le j<\nu).
\]
These numbers are positive and sum to one, so they define
a probability distribution on the indices
$\{0,\ldots,\nu-1\}$. Its mean is precisely
\[
 \sum_{j=0}^{\nu-1}j w_j(p)
 =\frac{\sum_{j=0}^{\nu-1}j(j+1)p^j}
        {S_{1,\nu}(p)}
 =\mu.
\]

This mean increases with both $\nu$ and $p$.
Indeed, increasing $\nu$ adds a term at the new index $\nu$,
which exceeds every existing index and hence the existing mean.
For fixed $\nu$, differentiation gives
\[
 p\frac{d\mu}{dp}
 =\sum_{j=0}^{\nu-1}j^2w_j(p)
  -\left(\sum_{j=0}^{\nu-1}jw_j(p)\right)^2
 \ge0,
\]
because the right side is the variance of this distribution.
Since $\nu\ge4$ and $p\ge4/5$, we obtain
\[
 \mu\ge
 \left.
 \frac{2p+6p^2+12p^3}{1+2p+3p^2+4p^3}
 \right|_{p=4/5}
 =\frac{1448}{821}>\frac74.
\]

If $\xi\ge0$, \eqref{ebnew:eq:gapder} gives $dg/dz<0$
directly.
If $\xi<0$, apply \eqref{ebnew:eq:derupper} with
$t=k-1$, $d=1$, and $a=(k-1)/k$.
Using the preceding mean bound, $E_J<1/(2k)$, and
$1-p\ge1/(k+2)$ gives
\[
 \begin{aligned}
 \frac{dg}{dz}
 &<
 \frac{k-2}{k}\bigl[1-(k+1)(1-p)\bigr]
 -\frac{7(k-1)}{4k}(1-p)+\frac1{2k}\\
 &\le
 \frac{k-2}{k(k+2)}
 -\frac{7(k-1)}{4k(k+2)}+\frac1{2k}\\
 &=-\frac{k-3}{4k(k+2)}<0.
 \end{aligned}
\]
Finally, $dp/dz=p(1-p)>0$, so $dg/dp<0$ as well.
\end{proof}

\begin{lemma}[The full-size root lies inside the decreasing interval]
\label{ebnew:lem:fullprefix}
With $b_k=(k+1)/(k+2)$,
\[
 p_{\mathrm{full}}^{\EJR}(k,M)<b_k\quad(k\ge7,\ M\ge4),
 \qquad p_{\mathrm{full}}^{\EJR}(6,M)<7/8\quad(M\ge5).
\]
\end{lemma}
\begin{proof}
For four outsiders, \eqref{eq:eb-full-gap} gives
\[
 H_4(b_k)-J(b_k)<A(k):=
 \mathfrak h(1/k)+(k-1/k)\log\frac{k+2}{k+1}-\log G(b_k),
 \qquad G(p)=1+p+p^2+p^3.
\]
We show that $A(k)<0$ for $k\ge7$.
For $p\ge1/\sqrt3$,
\[
 \frac{G'(p)}{G(p)}-\frac32
 =\frac{(1-p)(3p^2-1)}{2G(p)}\ge0.
\]
Extending $k$ to reals for now, we have
\[
 \frac{d}{dk}\left[(k-1/k)\log\frac{k+2}{k+1}\right]
 \le\frac{2(k^2+k+1)}{k^2(k+1)(k+2)}<\frac2{k^2}.
\]
Since $d\mathfrak h(1/k)/dk=-\log(k-1)/k^2$ and
$b_k'=1/(k+2)^2$, it follows that
\[
 A'(k)<\frac{2-\log(k-1)}{k^2}-\frac3{2(k+2)^2}
 <\frac1{2k^2}-\frac3{2(k+2)^2}<0.
\]
Also, the starting value $A(7)$ is negative, completing the first case.

For $k=6$ and $M=5$, apply the same upper bound at $p=7/8$:
\[
 H_5(7/8)-J(7/8)
 <\frac16\log
 \frac{6^6\,8^{59}}{5^5\,7^{35}\,15961^6}<0.
\]

In both cases, the full-size gap is negative at the chosen
endpoint. Its unique crossing therefore occurs earlier, giving
\[
 p_{\mathrm{full}}^{\EJR}(k,4)<b_k
 \quad(k\ge7),
 \qquad
 p_{\mathrm{full}}^{\EJR}(6,5)<7/8.
\]

Finally, increasing $M$ increases the full-size qualifying
probability and hence decreases its rate, until the outsider count saturates at $M=k$.
Thus $p_{\mathrm{full}}^{\EJR}(k,M)$ is nonincreasing in $M$, completing the proof.
\end{proof}

\begin{theorem}[Penultimate attachment in every dimension]
\label{ebnew:thm:attachment}
Fix $k\ge3$ and $M\ge2$.
The penultimate-size gap
\[
 g_{\EJR}^{(k-1)}(p)
 :=I_{\EJR}^{(k-1)}(p)-I_{\JR}(p)
\]
has at most one zero in
$(0,p_{\mathrm{full}}^{\EJR}(k,M)]$.
At any such zero, its derivative is strictly negative.
Moreover, if
$p_{\mathrm{pen}}^{\EJR}(k,M)
 <p_{\mathrm{full}}^{\EJR}(k,M)$, then
\[
 g_{\EJR}^{(k-1)}(p)<0
 \qquad
 \bigl(
 p_{\mathrm{pen}}^{\EJR}(k,M)
 <p\le p_{\mathrm{full}}^{\EJR}(k,M)
 \bigr).
\]
\end{theorem}
\begin{proof}
\emph{Step 1: exclude the dimensions with no penultimate zero.}
The gap is strictly positive throughout the required interval
in each of the following cases:
\begin{itemize}
 \item $k\ge256$, by \cref{ebhybrid:thm:tail};
 \item $k=3$ or $M=2$, by
       \cref{lem:eb-elementary-exclusions};
 \item the finite exceptional cases in
       \cref{ebhybrid:lem:finite}(3), with larger outsider counts
       covered by saturation.
\end{itemize}

\emph{Step 2: prove a negative derivative in the remaining dimensions.}
It remains to consider
\[
 k=6,\ M\ge5,
 \qquad\text{or}\qquad
 7\le k\le255,\ M\ge4.
\]
In both ranges, the reduced penultimate outsider count
$\min(k-1,M)$ is at least four.
\Cref{ebnew:lem:fullprefix} places the full-size crossing
within the interval covered by \cref{ebnew:lem:penprefix}.
The latter gives
\[
 \frac{d}{dp}g_{\EJR}^{(k-1)}(p)<0
 \qquad
 \left(
 \frac1{k+1}<p\le
 p_{\mathrm{full}}^{\EJR}(k,M)
 \right).
\]
On the preceding interval $0<p\le1/(k+1)$, the gap is
strictly positive by \cref{ebedit:lem:sparse}.
\end{proof}

\subsection{Smaller alternatives cannot cause the first equality}
\label{app:eb-smaller-size-exclusion}
This subsection supplements \cref{lem:eb-smaller-size-exclusion}.
The finite and analytical comparisons in
\cref{app:eb-common-estimates} combine to give the required
smaller-size exclusion through the full-size root.

\begin{corollary}[The required smaller-size prefix]
\label{ebhybrid:cor:exclusion}
For every $k\ge3$, $M\ge2$, $2\le t\le k-2$, and
$0<p\le p_{\mathrm{full}}^{\EJR}(k,M)$, one has $I_t(p)>J(p)$.
\end{corollary}
\begin{proof}
Use \cref{ebhybrid:lem:finite} below $256$ and
\cref{ebhybrid:thm:tail} from $256$ onward. The size range is empty
at $k=3$.
\end{proof}

\subsection{Full size crosses first for committee sizes at least fifty-six}
\label{app:eb-eventual-full-size}
This subsection proves the $k\ge56$ conclusion of
\cref{lem:eb-penultimate-prefix}.

\begin{lemma}[A positive penultimate gap at the full-size root]
\label{lem:eb-eventual-positive-root-gap}
For every $k\ge56$ and $M\ge2$,
\[
 I_{k-1}(p_{\mathrm{full}}^{\EJR}(k,M))-J(p_{\mathrm{full}}^{\EJR}(k,M))>0.
\]
\end{lemma}
\begin{proof}
For $56\le k<256$, use \cref{ebhybrid:lem:finite}(2).
For $k\ge256$, use \cref{ebhybrid:thm:tail} with $t=k-1$.
\end{proof}

\subsection{Rejection probabilities at the first EJR/JR rate equality}
\label{app:eb-first-rate-equality}
This subsection supplements
\cref{lem:eb-separation-at-equality,rmk:ejr-baseline-boundary}.
We use the coefficients from \cref{lem:residue-tail} and follow
the C/B calculation in \cref{prop:cb-first-equality-boundary-law}.

\begin{proposition}[The boundary law along residue classes]
\label{prop:eb-first-equality-boundary-law}
Under \cref{setup:ic}, fix $m>k\ge3$, put $M=m-k\ge2$,
and set $p=p_{\min}^{\EJR}(k,M)$.
Put $I=I_{\JR}(p)$ and choose $t_*=k$ if full size attains
rate $I$; otherwise put $t_*=k-1$.
For $t\in\{k-1,k\}$, put
\[
 r_t=\min(t,M),\qquad
 \mathsf m_t=\binom{M}{r_t}\binom{k}{t-r_t}.
\]
Thus $\mathsf m_t$ counts the size-$t$ alternatives with the
maximum feasible number of outsiders.
All probabilities and coefficients below are evaluated at $p$.

If $t_*=k$, then, for each $s\in\{0,\ldots,k-1\}$ and
along $n\equiv s\pmod k$,
\[
 \frac{f_{\JR}(n,m,k,p)}{f_{\EJR}(n,m,k,p)}
 \sim\frac{M b_{1,\eta_{\JR}}(s)}{\mathsf m_k}\,n^{-1/2},
 \qquad
 \Delta_{\EJR\mid\JR}(\mathcal D_{n,m,k,p})\longrightarrow1.
\]

If $t_*=k-1$, abbreviate
\[
 \eta_1=\eta_{\JR}(p),\qquad
 \eta_{k-1}=\eta_{\EJR}^{(k-1)}(p).
\]
For $\ell\in\{1,k-1\}$ and $s\in\{0,\ldots,k-1\}$, set
\[
 \theta_\ell=\log\frac{(\ell/k)(1-\eta_\ell)}
 {(1-\ell/k)\eta_\ell}>0,\qquad
 \delta_{\ell,s}
 =\left\lceil\frac{s\ell}{k}\right\rceil-\frac{s\ell}{k}.
\]
Using the coefficients from \cref{lem:residue-tail}, define
\begin{equation}\label{eq:eb-first-equality-capture-coefficient}
 \begin{aligned}
 \rho_s^{\EJR}(k,M)&:=\frac{M b_{1,\eta_1}(s)}
 {M b_{1,\eta_1}(s)+\mathsf m_{k-1}b_{k-1,\eta_{k-1}}(s)},\\
 b_{\ell,\eta_\ell}(s)
 &=\frac{e^{-\theta_\ell\delta_{\ell,s}}}
 {(1-e^{-\theta_\ell})\sqrt{2\pi(\ell/k)(1-\ell/k)}}.
 \end{aligned}
\end{equation}
Then, along $n\equiv s\pmod k$,
\begin{equation}\label{eq:eb-first-equality-boundary-law}
 \begin{aligned}
 \frac{f_{\JR}(n,m,k,p)}{f_{\EJR}(n,m,k,p)}
 &\longrightarrow\rho_s^{\EJR}(k,M),\\
 \Delta_{\EJR\mid\JR}(\mathcal D_{n,m,k,p})
 &\longrightarrow1-\rho_s^{\EJR}(k,M)\in(0,1).
 \end{aligned}
\end{equation}
These additional rejection limits strictly decrease as $s$
increases through $1,\ldots,k-1$, so the unrestricted sequence
does not converge.
In both cases, the same additional rejection limits hold for
every $\mathcal R\in\Bblock$ in place of JR.
\end{proposition}
\begin{proof}
\emph{Identify and count the minimum-rate mechanisms.}
By \cref{prop:eb-first-rate-equality}, only JR and sizes $k-1,k$ can attain rate $I$.
If full size ties, its all-voter events dominate any tied
penultimate events by a factor of order $\sqrt n$.
Otherwise only JR and penultimate size attain rate $I$.
The strict outsider-count comparison in the proof of
\cref{lem:eb-size-reduction} excludes alternatives of that
size with fewer than $r_{t_*}$ outsiders.
The remaining alternatives have qualifying probability
$\eta_{\EJR}^{(t_*)}$, and their number is
$\mathsf m_{t_*}$: choose their $r_{t_*}$ outsiders and
$t_*-r_{t_*}$ winners independently.

We check that different nonempty EJR alternatives define
different qualifying sets. For an alternative $T$, write
\[
 B_T=\{\ApprovalPattern:\ApprovalPattern(W)<|T|=\ApprovalPattern(T)\}.
\]
Every qualifying approval pattern contains $T$, and the
pattern approving exactly $T$ itself qualifies, since $T$
contains an outsider. Thus $T$ is the intersection of all
qualifying approval sets. The qualifying set therefore
determines $T$, so the retained mechanisms are distinct.
This also distinguishes them from JR's singleton alternatives.

\emph{Compute the leading probabilities and take their ratio.}
As in the proof of \cref{prop:plus-first-equality-boundary-law},
we add the leading probabilities of the distinct minimum-rate
mechanisms.
The intersection bound \eqref{eq:shared-jr-merger:event-ratio}
and the first Bonferroni inequality justify this addition,
because there are finitely many mechanisms and each pairwise
intersection is negligible relative to either event.
Every discarded mechanism either has strictly larger rate
or, when full size ties, has the smaller $n^{-1/2}$ probability
factor. In either case its contribution is negligible by
\cref{lem:count-tail}.

Applying \cref{lem:residue-tail}, along $n\equiv s\pmod k$,
gives
\[
 f_{\JR}\sim M b_{1,\eta_{\JR}}(s)n^{-1/2}e^{-nI}.
\]
If $t_*=k$, each retained full-size event has probability
$e^{-nI}$ exactly, so $f_{\EJR}\sim\mathsf m_k e^{-nI}$.
Taking their ratio proves the full-size formula.
If $t_*=k-1$, the same tail lemma gives
\[
 f_{\EJR}\sim
 \left[M b_{1,\eta_1}(s)
       +\mathsf m_{k-1}b_{k-1,\eta_{k-1}}(s)\right]
 n^{-1/2}e^{-nI}.
\]
Taking the ratio gives \eqref{eq:eb-first-equality-boundary-law}.
Both coefficients and multiplicities are positive, so
$0<\rho_s^{\EJR}(k,M)<1$.

\emph{Show that the penultimate limits are not all equal.}
As in the P/B calculation, compare the two tail coefficients.
Put
\[
 \chi_s=\frac{\mathsf m_{k-1}b_{k-1,\eta_{k-1}}(s)}
 {M b_{1,\eta_1}(s)},\qquad
 \rho_s^{\EJR}(k,M)=\frac1{1+\chi_s}.
\]
At $s=0$, both rounding offsets are zero.
For $1\le s\le k-1$, they are
\[
 \delta_{1,s}=1-s/k,\qquad \delta_{k-1,s}=s/k.
\]
Consequently,
\[
 \frac{\chi_s}{\chi_0}
 =\exp\!\left\{\theta_1
       -\frac{s}{k}(\theta_1+\theta_{k-1})\right\}.
\]
Both slopes are positive, so $\chi_s$ strictly decreases
with $s\in\{1,\ldots,k-1\}$.
Hence $\rho_s^{\EJR}(k,M)$ strictly increases and the additional
rejection limit $1-\rho_s^{\EJR}(k,M)$ strictly decreases.
Since $k\ge3$, the residues $1$ and $2$ already give different
limits.

\emph{Transfer the limits to the baseline class.}
For every $\mathcal R\in\Bblock$, JR rejection is contained
in both EJR rejection and $\mathcal R$ rejection.
Universal baseline RRE gives $f_{\mathcal R}\sim f_{\JR}$.
Consequently,
\[
 f_{\JR}\le\Prb(F_{\EJR}\cap F_{\mathcal R})\le f_{\mathcal R}
 =f_{\JR}+o(f_{\JR}).
\]
Since $f_{\JR}\le f_{\EJR}$,
\[
 \Delta_{\EJR\mid\mathcal R}
 =1-\frac{\Prb(F_{\EJR}\cap F_{\mathcal R})}{f_{\EJR}}
 =1-\frac{f_{\JR}}{f_{\EJR}}+o(1).
\]
This gives the same limits without assuming logical
comparability of EJR and every baseline member.
\end{proof}

\endgroup

\section{Proof of the FJR/EJR Results}
\label{app:fjr-ejr-transition}
\begingroup
\allowdisplaybreaks[2]
\emergencystretch=2em
\newcommand{\FEsection}{\section}
\newcommand{\FEsubsection}{\subsection}
\newcommand{\FEsubsubsection}{\paragraph}
\newcommand{\FEexpect}{\mathbb E}
\newcommand{\FEBin}{\operatorname{Bin}}
\newcommand{\FEVar}{\operatorname{Var}}
\newcommand{\FEeps}{\varepsilon}
\newcommand{\FEexp}{\mathrm e}
\newcommand{\FEkl}[2]{D\!\left(#1\middle\|#2\right)}
\newcommand{\FEIJ}{I_J}
\newcommand{\FEIfull}{I_{F,\mathrm{full}}}
\newcommand{\FEPsi}{\Psi}
\newcommand{\FEasinh}{\operatorname{arsinh}}
\newcommand{\FEcode}[1]{\nolinkurl{#1}}
\crefalias{paragraph}{appendix}
\crefalias{subparagraph}{appendix}

\renewcommand{\FEsection}{\subsubsection}
\renewcommand{\FEsubsection}{\subsubsection}
\renewcommand{\FEsubsubsection}{\paragraph}
\subsection{Mechanism reduction}
\label{app:fe-mechanism-reduction}
We first prove the reduction in \cref{lem:fe-mechanism-reduction}.

\begin{lemma}[Reduction to one FJR rate for each size and level]
\label{lem:fe-mechanism-reduction-support}
Under \cref{setup:ic}, fix a size-$k$ committee $W$ and put $M=m-k$.
For an alternative $T$ of size $1\le t\le k$ and a level
$1\le\beta\le t$, put
\[
 \begin{aligned}
 H_{T,\beta}&=\{\ApprovalPattern\in\{0,1\}^m:\ApprovalPattern(W)<\beta\le \ApprovalPattern(T)\},\\
 \eta_{\FJR}^{(T,\beta)}(p)&=\Prb[\ApprovalPattern\in H_{T,\beta}].
 \end{aligned}
\]
The associated mechanism requires a fraction $t/k$ of voters.
At level $\beta=t$ it is an EJR mechanism, and every level-one
rejection implies JR rejection.

For fixed $(t,\beta,p)$, the qualifying probability strictly
increases with the number of outsiders in $T$.
Consequently, the largest probability and smallest rate among
nonempty size-$t$, level-$\beta$ mechanisms occur exactly when
\[
 |T\setminus W|=r_t:=\min(t,M).
\]
We call these mechanisms \emph{reduced} and write
\[
 \begin{aligned}
 \eta_{\FJR}^{(t,\beta)}(p)
 &=\Prb[Y_t+Z_t<\beta\le X_t+Z_t],\\
 I_{\FJR}^{(t,\beta)}(p)
 &=D\!\left(t/k\middle\|\eta_{\FJR}^{(t,\beta)}(p)\right),
 \end{aligned}
\]
where the independent approval counts satisfy
\begin{equation}\label{fedef:eq:approval-counts}
 X_t\sim\FEBin(r_t,p),\qquad
 Y_t\sim\FEBin(k-t+r_t,p),\qquad
 Z_t\sim\FEBin(t-r_t,p).
\end{equation}
In particular, $\eta_{\FJR}^{(t,t)}=\eta_{\EJR}^{(t)}$ and
$I_{\FJR}^{(t,t)}=I_{\EJR}^{(t)}$ for $2\le t\le k$.
\end{lemma}
\begin{proof}
\emph{Step 1: identify the shared levels.}
For $\beta=t$, the condition $\ApprovalPattern(T)\ge t$ means that the voter
approves every candidate in $T$, giving exactly the EJR condition.
At level one, each qualifying voter approves no winner and at
least one outsider in $T$.
If a group $S$ of at least $\lceil nt/k\rceil$ voters qualifies,
then
\[
 \sum_{c\in T\setminus W}|\{i\in S:c\in A_i\}|
 \ge |S|\ge\frac{nt}{k}.
\]
There are at most $t$ outsiders in $T$, so one of them has at
least $\lceil n/k\rceil$ supporters in $S$.
These voters witness JR rejection.
Thus only $2\le\beta<t\le k$ can add rejection beyond EJR.

\emph{Step 2: increase the outsider count by one.}
Under IC, alternatives with the same size and outsider count
have the same qualifying probability by candidate symmetry.
Suppose $T$ has $s<r_t$ outsiders.
Choose a shared winner $w\in T\cap W$ and an unused outsider
$c\in C\setminus(T\cup W)$, and put
\[
 T'=(T\setminus\{w\})\cup\{c\}.
\]
For a single voter's approval pattern $\ApprovalPattern$, write
\[
 U=\ApprovalPattern(T\setminus\{w\}),\qquad
 V=\ApprovalPattern(W\setminus\{w\}).
\]
The approval bits $x_w,x_c$ are independent Bernoulli$(p)$
variables, independent of $U,V$.
For fixed $U,V$, averaging over their four possible bit pairs gives
\[
 \begin{aligned}
 &\Prb[V+x_w<\beta\le U+x_c\mid U,V]\\
 &\qquad-\Prb[V+x_w<\beta\le U+x_w\mid U,V]
 =p(1-p)\mathbf1_{\{U=V=\beta-1\}}.
 \end{aligned}
\]
Hence
\[
 \eta_{\FJR}^{(T',\beta)}(p)-\eta_{\FJR}^{(T,\beta)}(p)
 =p(1-p)\Prb[U=V=\beta-1].
\]

This difference is strictly positive.
To see that the event on the right is possible, put
$j=|T\cap W|$ and choose approval counts
\[
 \sigma=\min(\beta-1,j-1),\qquad
 \rho=\beta-1-\sigma.
\]
Approve $\sigma$ candidates in $(T\cap W)\setminus\{w\}$,
$\rho$ candidates in $T\setminus W$, and $\rho$ candidates in
$W\setminus T$.
These choices are possible because
\[
 0\le\sigma\le j-1,\qquad
 0\le\rho\le t-j=s\le k-j.
\]
They give $U=V=\sigma+\rho=\beta-1$.
Every approval pattern has positive IC probability, so the
required event has positive probability.
Repeating the replacement proves strict increase up to $r_t$ outsiders.

\emph{Step 3: obtain the reduced probability and rate.}
At $r_t$ outsiders, $X_t,Y_t,Z_t$ count approvals among the
outsiders, omitted winners, and shared winners, respectively.
These candidate groups are disjoint, giving the stated independent
binomial distributions and qualifying condition.
For every nonempty mechanism, \cref{prop:mechanism-rare-regime}
gives $0<\eta_{\FJR}^{(T,\beta)}(p)<t/k$.
Since $D(t/k\|\eta)$ strictly decreases in $\eta$ on this interval,
maximizing the qualifying probability minimizes the rate.
\end{proof}

\paragraph{Notation.}
Now we can write probabilities $\eta_{\FJR}^{(t,\beta)}(p)$
and $\eta_{\EJR}^{(t)}(p)$. For JR,
$\eta_{\JR}(p)=p(1-p)^k$ and
$I_{\JR}(p)=D(1/k\|\eta_{\JR}(p))$.
For fixed $(k,M,p)$, their minimum rates are
\begin{align}
 I_{\EJR}(p)
 &=\min\{I_{\JR}(p),\min_{2\le t\le k}I_{\EJR}^{(t)}(p)\},
 \label{fewnew:eq:shared-rate}\\
 I_{\mathrm{extra}}(p)
 &=\min_{2\le\beta<t\le k}I_{\FJR}^{(t,\beta)}(p).
 \label{fewnew:eq:extra-rate}
\end{align}
An empty minimum equal to infinity.
We suppress fixed indices and arguments where they are clear from context.
for example, $\eta_{\FJR}=\eta_{\FJR}^{(t,\beta)}(p)$ for a fixed mechanism.
We write $\FEeps=1-p$ and $r=\min(k,M)$.
We use the candidate set of dimension pairs
$\mathcal S_{\mathrm{FE}}$ defined in
\eqref{eq:fe-candidate-domain}.

\subsection{Small committees and outsider pools}
This subsection supplies the two-outsider estimates for
\cref{lem:fe-small-cases}.

\begin{lemma}[An interior binomial count has probability at most one-half]
\label[lemma]{fewnew:lem:M2atom}
For integers $\nu\ge2$ and $1\le j\le\nu-1$, and every $0<p<1$,
\[
 \Prb\{\FEBin(\nu,p)=j\}\le\frac12.
\]
\end{lemma}
\begin{proof}
Write $f_i=\Prb\{\FEBin(\nu,p)=i\}$.
The adjacent probabilities satisfy
\[
 \frac{f_{j-1}f_{j+1}}{f_j^2}
 =\frac{j}{j+1}\frac{\nu-j}{\nu-j+1}\ge\frac14,
\]
because $j\ge1$ and $\nu-j\ge1$.
Therefore
\[
 f_{j-1}+f_{j+1}
 \ge2\sqrt{f_{j-1}f_{j+1}}\ge f_j.
\]
Since the total probability is one,
\[
 1\ge f_{j-1}+f_j+f_{j+1}\ge2f_j,
\]
proving the claim.
\end{proof}

\begin{lemma}[A common probability upper bound with two outsiders]
\label[lemma]{fefour:lem:M2probability}
Suppose $M=2$, and fix a reduced extra mechanism
$2\le\beta<t\le k$ and a density $0<p<1$.
Put $d=k-t$ and $\FEeps=1-p$.
Then
\begin{equation}\label{fer:eq:M2envelope}
 \eta_{\FJR}^{(t,\beta)}(p)<p\FEeps^{d+1}(1+dp/2)
 \le p\FEeps^{d/2+1}=:v<\frac tk.
\end{equation}
Thus $v$ bounds the qualifying probability from above while
remaining below the required voter fraction $t/k$.
\end{lemma}
\begin{proof}
\emph{Step 1: express the probability using an interior binomial count.}
A genuine extra level has $t\ge3$ and uses both outsiders in the
reduced overlap.
Put
\[
 y=\frac{\beta-1}{t-1}.
\]
Since $2\le\beta<t$, we have $1\le\beta-1\le t-2$
and $0<y<1$.
Expanding according to whether one or both outsiders are approved gives
\begin{align}
 \eta_{\FJR}^{(t,\beta)}(p)
 &=p^\beta\FEeps^{k-\beta+1}
 \left[(2-p)\binom{t-2}{\beta-1}
 +(1+(d+1)p)\binom{t-2}{\beta-2}\right]\label{fer:eq:M2exact}\\
 &=p\FEeps^{d+1}\Prb\{\FEBin(t-1,p)=\beta-1\}
 \left[(2-p)(1-y)+(1+(d+1)p)y\right].\label{fer:eq:M2atom}
\end{align}
It is easy to see $(2-p)(1-y)+(1+(d+1)p)y < 2+dp$.
Hence, by \cref{fewnew:lem:M2atom}, $\eta_{\FJR}^{(t,\beta)}(p)<p\FEeps^{d+1}(1+dp/2)$.

\emph{Step 2: simplify the bound and check that it stays below the quota.}
The function
\[
 \log(1+dp/2)+(d/2)\log(1-p)
\]
is zero at $p=0$ and has nonpositive derivative on $(0,1)$.
Thus $(1+dp/2)\FEeps^{d/2}\le1$, giving the upper bound
$v=p\FEeps^{d/2+1}$.
Its maximum over $p$ is strictly less than $2/(d+4)$.
Since $t\ge3$ and $d\ge0$,
\[
 \frac2{d+4}\le\frac{t}{t+d}=\frac tk.
\]
Hence $v<t/k$, completing \eqref{fer:eq:M2envelope}.
\end{proof}

By \cref{fefour:lem:M2probability}, we may replace the true
probability by $v=p(1-p)^{(k-t)/2+1}$ to obtain a lower bound
on its rate: $D(t/k\|\eta_{\FJR})>D(t/k\|v)$.
The next lemma proves that even this lower rate bound strictly
exceeds JR, uniformly over the density and alternative size.

\begin{lemma}[Uniform rate gap for the power-form probability bound]
\label[lemma]{fer:lem:power}
For every $k\ge t\ge3$ and $0<p<1$,
\[
 D\!\left(t/k\middle\|p(1-p)^{(k-t)/2+1}\right)-I_{\JR}(p)
 >\frac1k\log\frac{1323}{1024} > 0.
\]
\end{lemma}
\begin{proof}
\emph{Step 1: bound the exponential of the rate difference.}
Put
\[
 \nu=t-1\ge2,\quad d=k-t,\quad
 \lambda=\frac{(\nu-1)d}{2\nu},\quad v=p\FEeps^{d/2+1}.
\]
Since $\eta_{\JR}=p\FEeps^k<v$, the exact rate formula gives
\begin{align}
 e^{k(D(t/k\|v)-I_{\JR})}
 &=\frac{t^t d^d}{(k-1)^{k-1}}
   \frac{\eta_{\JR}(1-\eta_{\JR})^{k-1}}{v^t(1-v)^d}\\
 &\ge [(1-\eta_{\JR})\mathcal B_{\nu,d}]^\nu,\label{fer:eq:powerkey}
\end{align}
where
\[
 \mathcal B_{\nu,d}=
 \left[\frac{(\nu+1)^{\nu+1}d^d}{(\nu+d)^{\nu+d}}\right]^{1/\nu}
 \frac{(\lambda+1)^{\lambda+1}}{\lambda^\lambda}.
\]
To obtain the inequality, first use
\[
 \frac{(1-\eta_{\JR})^{k-1}}{(1-v)^d}\ge(1-\eta_{\JR})^\nu.
\]
Since $t=\nu+1$ and $k=t+d$,
\[
 \begin{aligned}
 \frac{\eta_{\JR}}{v^t}
 &=p^{1-t}\FEeps^{\,k-t(d/2+1)}\\
 &=p^{-\nu}\FEeps^{-(\nu-1)d/2}\\
 &=(p\FEeps^\lambda)^{-\nu},
 \qquad \lambda=\frac{(\nu-1)d}{2\nu}.
 \end{aligned}
\]
For $\lambda>0$, the function $p(1-p)^\lambda$ attains its
maximum at $p=1/(1+\lambda)$, giving
\[
 p(1-p)^\lambda
 \le\frac{\lambda^\lambda}{(1+\lambda)^{1+\lambda}}.
\]
Taking reciprocals and raising to the power $\nu$ therefore yields
\[
 \frac{\eta_{\JR}}{v^t}
 \ge
 \left[
 \frac{(1+\lambda)^{1+\lambda}}{\lambda^\lambda}
 \right]^\nu.
\]
Combining this with the preceding bound on
$(1-\eta_{\JR})^{k-1}/(1-v)^d$ gives
\[
 e^{k(D(t/k\|v)-I_{\JR})}
 \ge[(1-\eta_{\JR})\mathcal B_{\nu,d}]^\nu.
\]

When $d=0$, we also have $\lambda=0$.
The same bound holds by continuity, using
$d^d\to1$ and $\lambda^\lambda\to1$.
Equivalently, the supremum of $p(1-p)^0=p$ is one.
The factor $\mathcal B_{\nu,d}$ is independent of $p$.

\emph{Step 2: find a lower bound for $\mathcal B_{\nu,d}$ at each fixed $\nu$.}
Temporarily allow real $d>0$, and set $\omega=(\nu-1)/2$.
Differentiation gives
\[
 \frac{\partial}{\partial d}\log \mathcal B_{\nu,d}
 =\frac1\nu\left[-\log(1+\nu/d)+\omega\log(1+\nu/(\omega d))\right].
\]
For fixed $\chi>0$, the function $\omega\log(1+\chi/\omega)$ increases with $\omega$:
\[
 \frac{d}{d\omega}\{\omega\log(1+\chi/\omega)\}
 =\log(1+\chi/\omega)-\frac{\chi}{\omega+\chi}>0.
\]
The last sign follows from $\log(1+y)>y/(1+y)$ for $y>0$.
Applying this fact with $\chi=\nu/d$, the derivative of $\log \mathcal B_{\nu,d}$
compares that increasing function at $\omega=(\nu-1)/2$ and at $\omega=1$.
Therefore
\[
 \begin{array}{c|c|c}
 \nu&\text{Behavior of }\mathcal B_{\nu,d}\text{ as }d\text{ increases}
   &\text{Where its lower bound is obtained}\\\hline
 2&\text{decreases}&d\to\infty\\
 3&\text{constant}&d=0\\
 \nu>3&\text{increases}&d=0.
 \end{array}
\]
The real-variable calculation bounds all original integer deficits
$d\ge0$, including $d=0$ by continuity.

\emph{Step 3: evaluate the lower bounds and finish the rate comparison.}
For $\nu=2$,
\[
 \mathcal B_{2,d}=\frac{3\sqrt3}{4}\frac{d+4}{d+2}
 (1+2/d)^{-d/2}(1+4/d)^{d/4}
 \longrightarrow\frac{3\sqrt3}{4}.
\]
Also $\eta_{\JR}\le27/256<1/8$ for $k\ge3$:
its maximum over $p$ is $k^k/(k+1)^{k+1}$, which decreases with $k$.
Thus
\[
 [(1-\eta_{\JR})\mathcal B_{2,d}]^2
 >\left(\frac78\frac{3\sqrt3}{4}\right)^2
 =\frac{1323}{1024}.
\]
For $\nu\ge3$, Step~2 gives
$\mathcal B_{\nu,d}\ge(\nu+1)^{(\nu+1)/\nu}/\nu$.
Use $1-\eta_{\JR}>k/(k+1)\ge t/(t+1)$ and $\nu=t-1$ to obtain
\[
 [(1-\eta_{\JR})\mathcal B_{\nu,d}]^\nu
 >t\left(\frac{t^2}{t^2-1}\right)^{t-1}
 >t\ge4>\frac{1323}{1024}.
\]
Hence, by \eqref{fer:eq:powerkey},
$e^{k(D(t/k\|v)-I_{\JR})} \ge [(1-\eta_{\JR})\mathcal B_{\nu,d}]^\nu > 1323/1024$.
Taking logarithms and dividing by $k$ proves the lemma.
\end{proof}

The probability bound and rate comparison now exclude every extra
mechanism with $M=2$.
Reducing the outsider count to $M=1$ only decreases its qualifying
probability.

\begin{theorem}[All-density agreement with one or two outsiders]
\label{fer:thm:M2main}
Fix $M\in\{1,2\}$, $k\ge3$, and $0<p<1$.
Every reduced additional type $2\le\beta<t\le k$ satisfies
\[
 I_{\FJR}^{(t,\beta)}(p)-I_{\JR}(p)
 >\frac1k\log\frac{1323}{1024}.
\]
Consequently,
\[
 \Delta_{\FJR\mid\EJR}(\mathcal D_{n,m,k,p})\longrightarrow0,
\]
and the two axioms are RRE at every fixed density.
\end{theorem}
\begin{proof}
\emph{Step 1: bound every extra rate when $M=2$.}
Fix a genuine extra level $2\le\beta<t\le k$.
For its reduced overlap, \cref{fefour:lem:M2probability} gives
\[
 \eta_{\FJR}^{(t,\beta)}(p)<v:=p(1-p)^{(k-t)/2+1}<t/k.
\]
Because $D(t/k\|\eta)$ decreases as $\eta$ increases below $t/k$,
\cref{fer:lem:power} yields
\[
 I_{\FJR}^{(t,\beta)}(p)
 =D(t/k\|\eta_{\FJR}^{(t,\beta)}(p))
 >D(t/k\|v)
 >I_{\JR}(p)+\frac1k\log\frac{1323}{1024}.
\]
Any overlap using fewer outsiders has a still larger rate by
\cref{lem:fe-mechanism-reduction-support}.
Thus the stated gap holds for every extra mechanism with $M=2$.

\emph{Step 2: extend the comparison to $M=1$ and obtain RRE.}
Fix the same $k,t,\beta,p$ in both outsider-count cases.
The reduced alternative uses one outsider when $M=1$ and two
when $M=2$.
By \cref{lem:fe-mechanism-reduction-support}, replacing a shared
winner by the second outsider strictly increases qualification
and therefore decreases the rate.
Thus the same strict rate bound holds with one outsider.

Since FJR implies EJR, their rejection events satisfy
$F_{\EJR}\subseteq F_{\FJR}$.
The definition of the additional rejection ratio in
\cref{def:additional-rejection-share},
specifically \eqref{eq:setup-additional-share}, therefore gives
\begin{equation}\label{fedef:eq:capture-share}
 \frac{f_{\EJR}(n,m,k,p)}{f_{\FJR}(n,m,k,p)}
 =1-\Delta_{\FJR\mid\EJR}(\mathcal D_{n,m,k,p}).
\end{equation}
For either $M=1$ or $M=2$, the finitely many additional types
therefore satisfy
\[
 I_{\mathrm{extra}}(p)>I_{\JR}(p)\ge I_{\EJR}(p).
\]
By \cref{lem:count-tail,prop:dominant-mechanism-mass},
$\Delta_{\FJR\mid\EJR}\to0$, proving RRE at every fixed density.
\end{proof}

\subsection{Full-size probabilities and eventual reunion}
This subsection supplements \cref{lem:fe-terminal-comparison}.
Put $r=\min(k,M)$. At full size, the shared EJR level has probability
\[
 \eta_{\EJR}^{(k)}(p)=p^k(1-p^r).
\]

\FEsubsection{Deficit ratios for general alternative sizes}
\begin{lemma}[Closure properties of log-concave sequences]
\label{lem:fe-log-concavity-closure}
Let $(a_i)_{i=1}^n$ and $(b_i)_{i=1}^n$ be finite nonnegative sequences of the same length $n$.
Suppose neither sequence has a zero between two positive
entries: if $i<j$ and $a_i,a_j>0$, then $a_h>0$ for every
$i<h<j$, and likewise for $(b_i)$.
Suppose also that both sequences are log-concave:
\[
 a_i^2\ge a_{i-1}a_{i+1},\qquad
 b_i^2\ge b_{i-1}b_{i+1}\qquad(2\le i\le n-1).
\]
Then the following sequences are also log-concave:
\begin{enumerate}
 \item The pointwise product, whose entries are
 \[
  c_i=a_i b_i\qquad(1\le i\le n).
 \]
 \item The convolution, whose entries are
 \[
  d_j=\sum_{i=1}^n a_i b_{j-i}\qquad(2\le j\le2n),
 \]
 where $b_h=0$ whenever $h<1$ or $h>n$.
 \item The cumulative sums and survival sums, whose entries are
 \[
  A_j=\sum_{i=1}^j a_i,\qquad
  B_j=\sum_{i=j}^n a_i
  \qquad(1\le j\le n).
 \]
\end{enumerate}
\end{lemma}
\begin{proof}
For the formulas below, set $a_i=b_i=0$ whenever $i<1$ or $i>n$.

\emph{Pointwise products.}
For $2\le i\le n-1$, multiplying the two assumed inequalities gives
\[
 c_i^2=(a_i b_i)^2
 \ge(a_{i-1}a_{i+1})(b_{i-1}b_{i+1})
 =c_{i-1}c_{i+1}.
\]
Thus $(c_i)$ is log-concave.

\emph{Convolutions.}
We prove $d_j^2\ge d_{j-1}d_{j+1}$ for $3\le j\le2n-1$.
Expanding the three convolution values and grouping terms gives
\[
 d_j^2-d_{j-1}d_{j+1}
 =\sum_{r<s}(a_r a_{s-1}-a_{r-1}a_s)\times(b_{j-r}b_{j-s+1}-b_{j-r+1}b_{j-s}).
\]
For every $r<s$, we show that
\[
 a_r a_{s-1}-a_{r-1}a_s\ge0,\qquad
 b_{j-r}b_{j-s+1}-b_{j-r+1}b_{j-s}\ge0.
\]

For the first factor $a_r a_{s-1}-a_{r-1}a_s$, if $a_{r-1}a_s=0$, the claim is immediate.
Otherwise, both $a_{r-1}$ and $a_s$ are positive, the assumption of no zeros between positive entries makes all entries from $a_{r-1}$ through $a_s$ positive.
Log-concavity gives decreasing consecutive ratios, so
\[
 \frac{a_r}{a_{r-1}}\ge\frac{a_s}{a_{s-1}},
 \qquad\text{hence}\qquad
 a_r a_{s-1}-a_{r-1}a_s\ge0.
\]
Applying the same argument to $(b_i)$ gives
\[
 b_{j-r}b_{j-s+1}-b_{j-r+1}b_{j-s}\ge0.
\]
Hence, $d_j^2-d_{j-1}d_{j+1} \ge 0$.

\emph{Cumulative and survival sums.}
For $2\le j\le n-1$, expand
\[
 \begin{aligned}
 A_j^2-A_{j-1}A_{j+1}
 &=A_j a_j-A_{j-1}a_{j+1}\\
 &=a_1a_j+\sum_{i=1}^{j-1}
   (a_{i+1}a_j-a_i a_{j+1})
 \ge0.
 \end{aligned}
\]
Indeed, the first term is nonnegative, and the comparison
proved above gives
$a_{i+1}a_j\ge a_i a_{j+1}$ whenever $i<j$.
Thus $(A_j)$ is log-concave.

Applying this result to the reversed sequence
$(a_n,\ldots,a_1)$ proves log-concavity of the survival
sums $(B_j)$.
\end{proof}

\begin{lemma}[Log-concavity and control by the first deficit ratio]
\label[lemma]{fer:lem:LC}
Fix $k\ge2$, $M\ge1$, $1\le t\le k$, and $0<p<1$.
Use the reduced probabilities from
\cref{lem:fe-mechanism-reduction-support}.

\emph{Successive probability ratios decrease.}
The sequence $\bigl(\eta_{\FJR}^{(t,t-\ell)}\bigr)_{\ell=0}^{t-1}$ is positive and log-concave:
\[
 \bigl(\eta_{\FJR}^{(t,t-\ell)}\bigr)^2\ge \eta_{\FJR}^{(t,t-\ell+1)}\eta_{\FJR}^{(t,t-\ell-1)}
 \qquad(1\le\ell\le t-2).
\]
Equivalently, the ratios $\eta_{\FJR}^{(t,t-\ell-1)}/\eta_{\FJR}^{(t,t-\ell)}$ are
nonincreasing. For $t\ge2$, this gives
\begin{equation}\label{fer:eq:geometric}
 \frac{\eta_{\FJR}^{(t,t-\ell)}}{\eta_{\EJR}^{(t)}}\le\left(\frac{\eta_{\FJR}^{(t,t-1)}}{\eta_{\EJR}^{(t)}}\right)^\ell
 \qquad(0\le\ell\le t-1).
\end{equation}
Consequently, if
$\eta_{\FJR}^{(t,t-1)}\le\eta_{\EJR}^{(t)}$, then
\[
 \eta_{\FJR}^{(t,t-\ell)}\le\eta_{\EJR}^{(t)}
 \qquad(0\le\ell\le t-1).
\]
If the first inequality is strict, then
\[
 \eta_{\FJR}^{(t,t-\ell)}<\eta_{\EJR}^{(t)}
 \qquad(1\le\ell\le t-1).
\]
Thus EJR is the unique probability-maximizing level,
and hence the unique rate-minimizing level, at size $t$.

\emph{Only the first two levels can tie when the first ratio is one.}
If $\min(t,M)\ge2$ and $t\ge3$, then $\bigl(\eta_{\FJR}^{(t,t-1)}\bigr)^2>\eta_{\EJR}^{(t)}\eta_{\FJR}^{(t,t-2)}$.
Under these conditions, if $\eta_{\FJR}^{(t,t-1)}=\eta_{\EJR}^{(t)}$, then
\[
 \eta_{\FJR}^{(t,t-\ell)}<\eta_{\EJR}^{(t)}\qquad(2\le\ell\le t-1).
\]
Thus only deficits zero and one can attain the maximum
in this equality case.
\end{lemma}
\begin{proof}
\emph{Step 1: express the qualifying probability as a convolution.}
For a reduced alternative of size $t$, put
\begin{equation}\label{fedef:eq:reduced-overlap}
 s=\min(t,M),\qquad j=t-s,\qquad d=k-t.
\end{equation}
The alternative contains $s$ outsiders and $j$ shared winners,
and omits $d+s$ winners. Write $\FEeps=1-p$ and let $X,Y,Z$
count disapprovals in these three groups: outsiders, omitted
winners, and shared winners, respectively. They are independent,
with
\begin{equation}\label{fedef:eq:partial-failure-counts}
 X\sim\FEBin(s,\FEeps),\quad
 Y\sim\FEBin(d+s,\FEeps),\quad Z\sim\FEBin(j,\FEeps).
\end{equation}
The voter approves $t-X-Z$ candidates in the alternative and
$k-Y-Z$ winners. At level $\beta=t-\ell$, qualification is
therefore equivalent to
\[
 t-X-Z\ge t-\ell,\qquad k-Y-Z<t-\ell,
\]
or, rearranging,
\[
 X+Z\le\ell,\qquad Y+Z\ge d+\ell+1.
\]
If $Z=v$, the remaining conditions are
$X\le\ell-v$ and $Y\ge d+\ell-v+1$.
Their probability is $h_{\ell-v}$, where independence gives
\begin{equation}\label{fer:eq:hl}
 h_u=\Prb(X\le u)\Prb(Y\ge d+u+1)
 \quad(0\le u\le s-1),\qquad h_u=0\quad\text{otherwise}.
\end{equation}
For $u<0$ the first condition is impossible, and for $u\ge s$
the second is impossible. Averaging over the shared disapproval
count now gives
\begin{equation}\label{fer:eq:Ql}
 \eta_{\FJR}^{(t,t-\ell)}(p)
 =\sum_{v=0}^{j}b_vh_{\ell-v},\qquad b_v=\Prb(Z=v).
\end{equation}
Thus the qualifying probabilities are the convolution of
$(b_v)$ and $(h_u)$.

\emph{Step 2: apply the closure properties from
\cref{lem:fe-log-concavity-closure}.}
Binomial mass sequences are log-concave: their consecutive
ratios decrease, as illustrated by
\[
 \frac{\Prb(X=i+1)}{\Prb(X=i)}
 =\frac{s-i}{i+1}\frac{\FEeps}{p}.
\]
Define the cumulative and survival probabilities
\[
 C_u=\Prb(X\le u),\qquad H_u=\Prb(Y\ge d+u+1).
\]
By \cref{lem:fe-log-concavity-closure}, both sequences are
log-concave, and so is their product $h_u=C_uH_u$.
Here $C_u=0$ for $u<0$ and $H_u=0$ for $u\ge s$, agreeing
with the definition of $h_u$ in \eqref{fer:eq:hl}.
The sequence $h_u$ is positive exactly for $0\le u\le s-1$.
Similarly, the binomial masses $b_v$ are log-concave and positive
exactly for $0\le v\le j$.
The convolution part of the same lemma therefore applies to
\eqref{fer:eq:Ql}. It proves log-concavity of the qualifying
probabilities, which are positive for
$0\le\ell\le(s-1)+j=t-1$.

\emph{Step 3: bound every level by the first ratio.}
Since the probabilities are positive, log-concavity means that
successive ratios decrease as the deficit increases.
For $t\ge2$ and $1\le\ell\le t-1$, this gives
\[
 \begin{aligned}
 \frac{\eta_{\FJR}^{(t,t-\ell)}}{\eta_{\EJR}^{(t)}}
 &=\prod_{i=1}^{\ell}
   \frac{\eta_{\FJR}^{(t,t-i)}}{\eta_{\FJR}^{(t,t-i+1)}}\\
 &\le\left(
   \frac{\eta_{\FJR}^{(t,t-1)}}{\eta_{\EJR}^{(t)}}
 \right)^\ell.
 \end{aligned}
\]
For $\ell=0$, both sides equal one.
This proves \eqref{fer:eq:geometric}. If the first ratio is at
most one, every level has probability at most
$\eta_{\EJR}^{(t)}$. If it is strictly less than one, the same
comparison is strict for every positive deficit.

\emph{Step 4: prove strictness and exclude further ties.}
Suppose $s\ge2$ and $t\ge3$. We first show that the first three
terms of $(h_u)$ satisfy $h_1^2>h_0h_2$.
Write $m_i=\Prb(X=i)$. Since $m_1^2\ge m_0m_2$ and
$m_0,m_1>0$, we have
\[
 \begin{aligned}
 C_1^2-C_0C_2
 &=(m_0+m_1)^2-m_0(m_0+m_1+m_2)\\
 &=m_0m_1+(m_1^2-m_0m_2)>0.
 \end{aligned}
\]
Also, $H_1>0$ because $Y$ can take the value $d+2$ when
$s\ge2$. Its survival probabilities satisfy
$H_1^2\ge H_0H_2$ by Step~2. Consequently,
\[
 h_1^2=C_1^2H_1^2
 >C_0C_2H_1^2
 \ge C_0C_2H_0H_2=h_0h_2.
\]
This includes $s=2$, when $H_2=h_2=0$.

We now pass this strict inequality through the convolution.
Set $b_v=0$ outside $0\le v\le j$.
The first three terms of \eqref{fer:eq:Ql} are
\[
 \begin{aligned}
 \eta_{\EJR}^{(t)}&=b_0h_0,\\
 \eta_{\FJR}^{(t,t-1)}&=b_0h_1+b_1h_0,\\
 \eta_{\FJR}^{(t,t-2)}&=b_0h_2+b_1h_1+b_2h_0.
 \end{aligned}
\]
Expanding gives
\[
 \begin{aligned}
 &\bigl(\eta_{\FJR}^{(t,t-1)}\bigr)^2
   -\eta_{\EJR}^{(t)}\eta_{\FJR}^{(t,t-2)}\\
 &\quad=(b_1^2-b_0b_2)h_0^2+b_0b_1h_0h_1
       +b_0^2(h_1^2-h_0h_2)>0.
 \end{aligned}
\]
The first term is nonnegative by binomial log-concavity,
the second is nonnegative, and the last is positive because
$b_0>0$ and $h_1^2>h_0h_2$.

Finally, if $\eta_{\FJR}^{(t,t-1)}=\eta_{\EJR}^{(t)}$, the
strict inequality just proved gives
\[
 \frac{\eta_{\FJR}^{(t,t-2)}}{\eta_{\FJR}^{(t,t-1)}}
 <\frac{\eta_{\FJR}^{(t,t-1)}}{\eta_{\EJR}^{(t)}}=1.
\]
Every subsequent ratio is no larger by Step~2.
Thus every deficit $\ell\ge2$ has probability strictly below
$\eta_{\EJR}^{(t)}$, proving the final assertion.
\end{proof}

\FEsubsection{The full-size first ratio controls every size}
\begin{lemma}[Strict increase of the first ratio with alternative size]
\label[lemma]{fer:lem:Rmonotone}
Fix $k\ge2$, $M\ge2$, and $0<p<1$. For $2\le t\le k$, put
\[
 R_t(p):=\frac{\eta_{\FJR}^{(t,t-1)}(p)}{\eta_{\EJR}^{(t)}(p)}.
\]
Then
\[
 R_{t+1}(p)>R_t(p)\qquad(2\le t<k).
\]
In particular, $R_t(p)<R_k(p)$ for every $2\le t<k$.
If $R_k(p)\le1$, EJR is the unique probability-maximizing level,
and hence the unique rate-minimizing level, at every size
$2\le t<k$.
\end{lemma}
\begin{proof}
\emph{Step 1: express the first ratio using binomial tails.}
Fix $2\le t\le k$ and put $s=\min(t,M)$, $j=t-s$, and
$d=k-t$, as in \eqref{fedef:eq:reduced-overlap}.
Write $\FEeps=1-p$ and define the failure odds
\begin{equation}\label{fedef:eq:failure-odds}
 z=\FEeps/p.
\end{equation}
We suppress the argument $p$ in $R_t$ throughout the proof.
Using the disapproval counts and masses from
\eqref{fer:eq:Ql}, with $b_1=0$ when $j=0$, the first two
convolution terms give
\[
 R_t=\frac{b_1h_0+b_0h_1}{b_0h_0}
 =\frac{b_1}{b_0}+\frac{h_1}{h_0}.
\]
The binomial formulas give $b_1/b_0=jz$ and
$\Prb(X\le1)/\Prb(X=0)=1+sz$.
Substituting the definition of $h_u$ from \eqref{fer:eq:hl} yields
\begin{equation}\label{fer:eq:Rt}
 R_t=jz+(1+sz)
 \frac{\Prb\{\FEBin(d+s,\FEeps)\ge d+2\}}
      {\Prb\{\FEBin(d+s,\FEeps)\ge d+1\}}.
\end{equation}

We now compare consecutive sizes $t$ and $t+1$ for $2\le t<k$.
The two cases below distinguish adding an outsider from adding
a shared winner.

\emph{Step 2: when $t<M$, the larger alternative adds an outsider.}
Both alternatives consist entirely of outsiders, so $j=0$,
$s=t$ at size $t$, and $s=t+1$ at size $t+1$.
In both cases the omitted-winner count is $\FEBin(k,\FEeps)$.
Define its survival probabilities by
\[
 S_v=\Prb\{\FEBin(k,\FEeps)\ge v\},
 \qquad h=k-t+1.
\]
Equation~\eqref{fer:eq:Rt} becomes
\[
 R_t=(1+tz)\frac{S_{h+1}}{S_h},\qquad
 R_{t+1}=(1+(t+1)z)\frac{S_h}{S_{h-1}}.
\]
The binomial survival sequence is log-concave by
\cref{lem:fe-log-concavity-closure}. Hence
\[
 \frac{S_h}{S_{h-1}}\ge\frac{S_{h+1}}{S_h}>0.
\]
The tail ratio does not decrease, while the positive factor
strictly increases: $1+(t+1)z>1+tz$.
Thus $R_{t+1}>R_t$.

\emph{Step 3: when $t\ge M$, the larger alternative adds a shared winner.}
Here $s=M\ge2$ is fixed. Increasing $t$ by one changes
$(j,d)$ to $(j+1,d-1)$.
For $Y_d\sim\FEBin(d+s,\FEeps)$, denote the tail ratio in
\eqref{fer:eq:Rt} by
\[
 H_d:=\frac{\Prb(Y_d\ge d+2)}{\Prb(Y_d\ge d+1)}
 =1-\frac{\Prb(Y_d=d+1)}{\Prb(Y_d\ge d+1)}.
\]
To compare $H_d$ with $H_{d-1}$, divide each mass in the
denominator by the mass at $d+1$.
Adjacent binomial-mass ratios give
\[
 \frac{\Prb(Y_d=d+1+v)}{\Prb(Y_d=d+1)}
 =\prod_{i=0}^{v-1}\frac{(s-1-i)z}{d+2+i}
 \qquad(1\le v\le s-1).
\]
Consequently,
\[
 H_d=1-\left[
 1+\sum_{v=1}^{s-1}\prod_{i=0}^{v-1}
       \frac{(s-1-i)z}{d+2+i}
 \right]^{-1}.
\]
Since $t<k$, we have $d\ge1$.
Replacing $d$ by $d-1$ decreases every denominator in these
positive products. The sum increases and its reciprocal
decreases, so $H_{d-1}\ge H_d$.
Returning to \eqref{fer:eq:Rt}, we obtain
\[
 \begin{aligned}
 R_{t+1}-R_t
 &=(j+1)z+(1+sz)H_{d-1}
   -\bigl[jz+(1+sz)H_d\bigr]\\
 &=z+(1+sz)(H_{d-1}-H_d)\ge z>0.
 \end{aligned}
\]
This case includes the step from size $M$ to size $M+1$.
Together, the two cases prove the claimed increase.
For $k=2$ there are no consecutive sizes to compare.

\emph{Step 4: apply the first-ratio bound at every smaller size.}
If $R_k\le1$, then $R_t<R_k\le1$ for every $2\le t<k$.
By \eqref{fer:eq:geometric} in \cref{fer:lem:LC},
\[
 \frac{\eta_{\FJR}^{(t,\beta)}(p)}{\eta_{\EJR}^{(t)}(p)}
 \le R_t^{\,t-\beta}<1
 \qquad(1\le\beta<t).
\]
Thus EJR uniquely maximizes the qualifying probability at
size $t$. All levels require the same voter fraction $t/k$,
so EJR also uniquely minimizes the rate.
\end{proof}

\begin{lemma}[Odds characterization of the comparison density]
\label[lemma]{fer:lem:comparison-root}
Fix integers $k\ge2$ and $M\ge2$, and put $r=\min(k,M)$.
There is exactly one positive solution $z_{k,r}$ of
\begin{equation}\label{fer:eq:rootz}
 \begin{gathered}
 k\bigl((1+z_{k,r})^r-1\bigr)=r+r^2z_{k,r},\qquad z_{k,r}>0,\\
 p_+^{\mathrm{FE}}(k,M)=\frac1{1+z_{k,r}}.
 \end{gathered}
\end{equation}
Thus $z_{k,r}$ is the failure odds at the comparison density.
\end{lemma}
\begin{proof}
For $z>0$, put
\begin{equation}\label{fedef:eq:root-polynomial-factor}
 A=(1+z)^r-1.
\end{equation}
The root equation is $P(z)=0$, where
\[
 P(z):=kA-r-r^2z
 =-r+r(k-r)z+k\sum_{h=2}^{r}\binom rh z^h.
\]
Since $k\ge r\ge2$, this polynomial has negative constant
term, nonnegative remaining coefficients, and positive
quadratic coefficient. It therefore strictly increases
from $-r$ to infinity on $(0,\infty)$, giving exactly one
positive root $z_{k,r}$.

Substituting $z=(1-p)/p$ into $P(z)=0$ and multiplying by
$p^r>0$ gives
\[
 k(1-p^r)=rp^r+r^2(1-p)p^{r-1},
\]
or, equivalently,
\begin{equation}\label{few:eq:terminal}
 p^{r-1}\bigl[r^2+(k-r^2+r)p\bigr]=k.
\end{equation}
This is the main-text equation \eqref{eq:fjr-ejr-upper-root}.
The change of variables $p=(1+z)^{-1}$ is a bijection between
positive odds and densities in $(0,1)$, and the algebra is
reversible. Hence its comparison density is precisely
$p_+^{\mathrm{FE}}(k,M)=(1+z_{k,r})^{-1}$.
This also defines the same density for $k=2$.

For later use, the full-size ratio in \eqref{fer:eq:Rt}
can be expressed in these odds. At full size, $d=0$, $s=r$,
and $j=k-r$. For $Y\sim\FEBin(r,1-p)$,
\[
 \Prb(Y\ge1)=p^rA,\qquad
 \Prb(Y\ge2)=p^r(A-rz).
\]
Substitution gives
\begin{align}
 R_k(p)&=(k-r)z+(1+rz)\frac{A-rz}{A},\label{fer:eq:Rfull}\\
 R_k(p)-1&=\frac zA P(z).\label{fer:eq:Rroot}
\end{align}
Since $z/A>0$, $R_k(p)-1$ has the sign of $P(z)$.
In particular, $R_k=1$ at the comparison density and
$R_k<1$ above it, because $z=(1-p)/p$ decreases with $p$.
\end{proof}

\FEsubsection{Bounds for the comparison density}

\begin{lemma}[Explicit bounds for the comparison root]
\label[lemma]{fer:lem:rootbounds}
Fix integers $k\ge3$ and $M\ge2$, and put $r=\min(k,M)$.
Let $z_{k,r}$ and $p_+^{\mathrm{FE}}(k,M)=1/(1+z_{k,r})$ be the roots
from \cref{fer:lem:comparison-root}.
The odds root satisfies
\begin{equation}\label{fer:eq:zlower}
 z_{k,r}>\frac1{k-1}\qquad(k\ge3).
\end{equation}
For $k\ge8$, it also satisfies
\begin{equation}\label{fer:eq:zupper}
 z_{k,r}<\frac4{3k}\qquad(k\ge8).
\end{equation}
Equivalently, the comparison density satisfies
\[
 \begin{aligned}
  p_+^{\mathrm{FE}}(k,M)&<1-\frac1k &&(k\ge3),\\
  p_+^{\mathrm{FE}}(k,M)&>\frac{3k}{3k+4}>\frac34 &&(k\ge8).
 \end{aligned}
\]
\end{lemma}
\begin{proof}
Recall the polynomial from \cref{fer:lem:comparison-root}:
\[
 P(z)=k\bigl((1+z)^r-1\bigr)-r-r^2z.
\]
It strictly increases for $z>0$ and vanishes at $z=z_{k,r}$.
We therefore prove the lower odds bound by finding a negative
value of $P$, and the upper odds bound by finding a positive value.

\emph{Step 1: prove $z_{k,r}>1/(k-1)$ for $k\ge3$.}
Set $z_0=1/(k-1)$. We will show that $P(z_0)<0$.
Separate the linear term in the binomial expansion:
\[
 (1+z_0)^r-1=rz_0+T_0,\qquad
 T_0=\sum_{h=2}^{r}\binom rh z_0^h.
\]
To bound the remainder $T_0$ from above, compare consecutive
terms. For $2\le h<r$,
\[
 \frac{\binom r{h+1}z_0^{h+1}}{\binom rh z_0^h}
 =\frac{r-h}{h+1}z_0
 \le\frac{r-2}{3(k-1)}=:q<1.
\]
Here $0\le q\le(k-2)/[3(k-1)]<1$ because $r\le k$.
The first term of $T_0$ is $\binom r2z_0^2$, so summing
a geometric upper bound gives
\[
 T_0\le\binom r2z_0^2\sum_{i=0}^{\infty}q^i
 =\frac{\binom r2z_0^2}{1-q}.
\]
When $r=2$, the remainder has only this first term and the
same bound holds with $q=0$.
Using $(k-1)z_0=1$, we obtain
\[
 \begin{aligned}
 P(z_0)
 &=-r+r(k-r)z_0+kT_0\\
 &=-r(r-1)z_0+kT_0\\
 &\le r(r-1)z_0
       \left[-1+\frac{kz_0}{2(1-q)}\right].
 \end{aligned}
\]
The factor outside the brackets $r(r-1)z_0$ is positive. To prove that
the bracket $-1+\frac{kz_0}{2(1-q)}$ is negative, compute
\[
 \begin{aligned}
 2(1-q)-kz_0
 &=\frac{k-2-\frac23(r-2)}{k-1}\\
 &\ge\frac{k-2}{3(k-1)}>0.
 \end{aligned}
\]
Thus $kz_0/[2(1-q)]<1$, so $P(z_0)<0$.
Since $P$ is increasing and $P(z_{k,r})=0$, this proves
$z_{k,r}>z_0=1/(k-1)$, as required in \eqref{fer:eq:zlower}.

\emph{Step 2: prove $z_{k,r}<4/(3k)$ for $k\ge8$.}
Set $z_1=4/(3k)$. We now show that $P(z_1)>0$.
All terms in the binomial expansion are nonnegative, so
retaining those through degree three gives
\[
 P(z_1)\ge
 k\left[rz_1+\binom r2z_1^2+\binom r3z_1^3\right]
 -r-r^2z_1.
\]
Substituting $z_1=4/(3k)$ and multiplying by the positive
factor $81k^2/r$ yields
\[
 \frac{81k^2}{r}P(z_1)
 \ge32r^2-(36k+96)r+27k^2-72k+64.
\]
We bound this quadratic uniformly in $r$ by completing the square:
\[
 \begin{aligned}
 &32r^2-(36k+96)r+27k^2-72k+64\\
 &\quad=32\left(r-\frac{9k+24}{16}\right)^2
       +\frac{135}{8}k^2-126k-8\\
 &\quad\ge\frac{135}{8}k^2-126k-8\\
 &\quad=64+(k-8)\left(\frac{135}{8}k+9\right)
 \ge64>0.
 \end{aligned}
\]
Consequently $P(z_1)>0$, so its zero satisfies
$z_{k,r}<z_1=4/(3k)$, proving \eqref{fer:eq:zupper}.
\end{proof}

\subsection{The separable dimensions}
This subsection supplements \cref{prop:fe-complement}.

\FEsubsection{A sufficient condition for separation near the comparison density}
\begin{lemma}[Separation just below the comparison density]
\label{lem:fe-separation-criterion}
Fix $k\ge3$ and $M\ge3$. Suppose that at
$p=p_+^{\mathrm{FE}}(k,M)$,
\[
 I_{\EJR}^{(k)}(p)
 <\min\left\{I_{\JR}(p),\min_{2\le t<k}I_{\EJR}^{(t)}(p)\right\}.
\]
Then there exists $\rho\in(0,p_+^{\mathrm{FE}}(k,M))$ such that
\[
 I_{\FJR}^{(k,k-1)}(p)<I_{\EJR}(p)
 \qquad\bigl(p_+^{\mathrm{FE}}(k,M)-\rho<p<p_+^{\mathrm{FE}}(k,M)\bigr).
\]
At every fixed density in this interval,
$f_{\EJR}/f_{\FJR}\to0$, so FJR and EJR are not RRE.
\end{lemma}
\begin{proof}
At the comparison density, \eqref{eq:fe-upper-full-tie} gives
$I_{\FJR}^{(k,k-1)}=I_{\EJR}^{(k)}$.
By hypothesis, this common rate is strictly below JR and every
partial-size EJR rate. These rates are continuous on $(0,1)$,
and there are only finitely many alternative sizes.
Thus there is one neighborhood of $p_+^{\mathrm{FE}}(k,M)$ on
which $I_{\FJR}^{(k,k-1)}$ remains strictly below all these rates.
Choose $\rho>0$ small enough that the stated left interval lies
in this neighborhood and in $(0,1)$.

For every density in that interval, \eqref{eq:fe-before-upper}
also gives $I_{\FJR}^{(k,k-1)}<I_{\EJR}^{(k)}$.
This accounts for every term in the shared minimum
\eqref{fewnew:eq:shared-rate}, so
\[
 I_{\mathrm{extra}}(p)\le I_{\FJR}^{(k,k-1)}(p)<I_{\EJR}(p).
\]
The rate comparison in \cref{lem:fe-mechanism-reduction}
therefore gives $f_{\EJR}/f_{\FJR}\to0$.
Since FJR implies EJR, this means
$\Delta_{\FJR\mid\EJR}\to1$, proving separation.
\end{proof}

\FEsubsection{The sparse comparisons}
\begin{lemma}[A sparse rate comparison and an upper bound for JR]
\label[lemma]{few:lem:JR}
Fix $k\ge3$ and $M\ge3$.
\begin{enumerate}
 \item Every reduced FJR rate of size at least two exceeds JR
 throughout the sparse interval:
 \[
  I_{\FJR}^{(t,\beta)}(p)>I_{\JR}(p)
  \qquad\left(
  2\le t\le k,\ 1\le\beta\le t,\ 
  0<p\le\frac1{k+1}\right).
 \]
 \item The JR rate satisfies
 \[
  I_{\JR}(p)<-\log(1-p)
  \qquad\left(\frac1{k+1}\le p<1\right).
 \]
\end{enumerate}
\end{lemma}
\begin{proof}
\emph{The sparse comparison.}
For every alternative $T$ and level $\beta$,
\[
 \{\ApprovalPattern:\ApprovalPattern(W)<\beta\le \ApprovalPattern(T)\}
 \subseteq
 \{\ApprovalPattern:\ApprovalPattern(T)>\ApprovalPattern(W)\}.
\]
Thus the FJR qualifying set is contained in the core qualifying
set for the same alternative.
Both mechanisms require the same voter fraction $t/k$, so
\[
 I_{\FJR}^{(t,\beta)}(p)
 \ge I_{\Core}^{(t)}(p)>I_{\JR}(p),
\]
where the strict inequality is
\cref{lem:cb-low-density-comparison}.

\emph{The JR upper bound.}
For $k\ge4$, this is \cref{lem:cb-jr-upper-bound}.
For $k=3$, expand the JR rate:
\begin{equation}\label{few:eq:JRexact}
 \begin{aligned}
 k\bigl[I_{\JR}(p)+\log(1-p)\bigr]
 ={}&-\log(kp)+(k-1)\log(1-1/k)\\
 &-(k-1)\log(1-\eta_{\JR}(p)).
 \end{aligned}
\end{equation}
For $p\ge1/(k+1)$, both $-\log(kp)$ and
$\eta_{\JR}(p)=p(1-p)^k$ are decreasing, so the right side
is strictly decreasing.
It therefore suffices to check $p=1/(k+1)$.
At this endpoint, $\eta_{\JR}<1/(2k)$.
Using $\log(1+u)<u$ and
$\log(1-u)\le-2u/(2-u)$ gives
\[
 k\bigl[I_{\JR}(p)+\log(1-p)\bigr]
 <\frac1k-\frac{k-1}{2k-1}
 =-\frac1{15}<0
 \qquad(k=3).
\]
\end{proof}

\FEsubsection{Partial-size rate comparisons}
\label{few:sec:comparison}
This part supplements \cref{prop:fe-partial-bridge}.

\renewcommand{\FEsubsection}{\paragraph}
\FEsubsection{The full-size comparison used in the bridge.}

We write $Q_{m,r,\ell}(p)$ for the full-size qualifying probability at level $\beta=m-\ell$, computed for committee size $m$ and reduced outsider count $r = \min(k,M)$.
For the fixed committee size $k$, define
\begin{equation}\label{fedef:eq:barred-full-maximum}
 \begin{aligned}
 Q_{k,r,\ell}(p)&=\eta_{\FJR}^{(k,k-\ell)}(p),\\
 \overline Q_*(k,r;p)
 &:=\max_{0\le\ell\le k-1}Q_{k,r,\ell}(p)\\
 &=\max\{Q_*(p),\eta_{\FJR}^{(k,1)}(p)\}.
 \end{aligned}
\end{equation}
The next lemma shows that including level one leaves the comparison with JR unchanged.

\begin{lemma}[Including level one preserves the relevant comparison]
\label[lemma]{few:lem:level-one-maximum}
Fix integers $k\ge2$ and $1\le r\le k$.
For every $0<p<1$,
\[
 -\log\eta_{\FJR}^{(k,1)}(p)>I_{\JR}(p),
\]
and consequently
\begin{equation}\label{few:eq:barred-rate-equivalence}
 \min\{I_{\JR},-\log\overline Q_*\}
 =\min\{I_{\JR},-\log Q_*\}.
\end{equation}
If $-\log\overline Q_*\le I_{\JR}$, every level attaining
$\overline Q_*$ has $\beta\ge2$.

Moreover, for $1/2<p<1$,
\begin{equation}\label{few:eq:barred-dense-equivalence}
 \eta_{\EJR}^{(k)}>\eta_{\FJR}^{(k,1)},
 \qquad \overline Q_*=Q_*.
\end{equation}
\end{lemma}

\begin{proof}
\emph{Step 1: compare the level-one rate with JR.}
At level one, a voter qualifies by approving no winner
and at least one of the $r$ outsiders.
A union bound gives
\[
 \eta_{\FJR}^{(k,1)}
 \le r p(1-p)^k
 =r\eta_{\JR}
 \le k\eta_{\JR}.
\]
Since $0<\eta_{\JR}<1/k$, we have $k\eta_{\JR}<1$
and $I_{\JR}>0$.
Joint convexity of binary divergence gives
\[
 \begin{aligned}
 I_{\JR}
 &=D(1/k\|\eta_{\JR})\\
 &\le\frac1kD(1\|k\eta_{\JR})
       +\left(1-\frac1k\right)D(0\|0)\\
 &=-\frac1k\log(k\eta_{\JR}),
 \end{aligned}
\]
where $D(0\|0)=0$ by continuous extension.
Therefore
\[
 -\log\eta_{\FJR}^{(k,1)}
 \ge-\log(k\eta_{\JR})
 \ge kI_{\JR}
 >I_{\JR}.
\]

The enlarged maximum adds only level one, so
\[
 -\log\overline Q_*
 =\min\{-\log Q_*,-\log\eta_{\FJR}^{(k,1)}\}.
\]
The added rate is strictly above $I_{\JR}$.
Taking the minimum with $I_{\JR}$ therefore proves
\eqref{few:eq:barred-rate-equivalence}.
It also shows that level one cannot attain $\overline Q_*$
when $-\log\overline Q_*\le I_{\JR}$.

\emph{Step 2: compare level one with full-size EJR when $p>1/2$.}
Put $\FEeps=1-p$.
The two qualifying probabilities are
\[
 \eta_{\EJR}^{(k)}=p^k(1-p^r),
 \qquad
 \eta_{\FJR}^{(k,1)}=\FEeps^k(1-\FEeps^r).
\]
Factoring the two differences of powers gives
\[
 \frac{\eta_{\EJR}^{(k)}}{\eta_{\FJR}^{(k,1)}}
 =\left(\frac p\FEeps\right)^{k-1}
   \frac{1+p+\cdots+p^{r-1}}
        {1+\FEeps+\cdots+\FEeps^{r-1}}>1.
\]
Thus level $\beta=k$, already included in $Q_*$, has a larger qualifying probability than the added level $\beta=1$.
Including level one cannot increase the maximum, proving
\eqref{few:eq:barred-dense-equivalence}.
\end{proof}

Hence, it's enough to show that
\begin{equation}\label{few:eq:P}
 D(t/k\|\eta_{\FJR}^{(t,\beta)}(p))>\min\{I_{\JR},-\log\overline Q_*\},
 \qquad 2\le\beta\le t<k,\quad 0<p\le p_+^{\mathrm{FE}}(k,M),
\end{equation}
which, by \cref{few:lem:level-one-maximum}, implies the required comparison
\[
 I_{\FJR}^{(t,\beta)}(p)
 >\min\{I_{\JR}(p),-\log Q_*(p)\}
 =\min\{I_{\JR}(p),I_*(p)\}.
\]

\begin{lemma}[Size two never leads]\label{an128:thm:size2}
For $k\ge3$, $M\ge1$, and $0<p<1$,
$D(2/k\|\eta_{\FJR}^{(2,2)}(p))>I_{\JR}$.
\end{lemma}
\begin{proof}
\Cref{lem:eb-elementary-exclusions} covers $M \ge 2$.
For $M = 1$, keep $k,p$ fixed and allow a second outsider.
By \cref{lem:fe-mechanism-reduction-support}, this strictly
increases the qualifying probability.
Both probabilities lie below the required voter fraction $2/k$,
where $D(2/k\|\eta)$ strictly decreases as $\eta$ increases.
Thus allowing the second outsider decreases the FJR rate,
while leaving $I_{\JR}$ unchanged.
The resulting two-outsider rate is already strictly above
$I_{\JR}$ by the preceding case, so the original rate is strictly above it as well.
\end{proof}

We specialize the disapproval-count convolution in
\eqref{fer:eq:Ql}, proved in \cref{fer:lem:LC}, to a full-size
alternative. Here $t=k$, so the size deficit is $d=0$ and
both exclusive groups contain $r=\min(k,M)$ candidates.
We record the resulting notation and formula for the recurrence
and smoothing arguments.

Put
\begin{equation}\label{fedef:eq:full-failure-coordinates}
 \FEeps=1-p,\qquad r=\min(k,M),\qquad j=k-r.
\end{equation}
The alternative has $r$ outsiders, omits $r$ winners, and
shares $j$ winners with the committee.
Define
\begin{equation}\label{fedef:eq:full-kernels}
 \begin{aligned}
 f_v&=\Prb\{\FEBin(r,\FEeps)=v\},
 &F_v&=\sum_{i\le v}f_i,\\
 h_v&=F_v(1-F_v),
 &B_z&=\Prb\{\FEBin(j,\FEeps)=z\}.
 \end{aligned}
\end{equation}
Thus $h_v$ is the probability that the outsider disapproval
count is at most $v$ and the omitted-winner disapproval count
is greater than $v$, while $B_z$ is the probability of exactly
$z$ shared disapprovals.
We take $h_v=0$ outside $0\le v<r$ and $B_z=0$ outside
$0\le z\le j$.

Write $\ell=k-\beta$ for the level deficit.
Setting $t=k$ in \eqref{fer:eq:Ql} gives
\begin{equation}\label{few:eq:fullconv}
 \begin{aligned}
 \eta_{\FJR}^{(k,k-\ell)}(p)
 &=\sum_{v=0}^{r-1}B_{\ell-v}h_v,
 &&0\le\ell\le k-1,\\
 \eta_{\EJR}^{(k)}(p)
 &=\eta_{\FJR}^{(k,k)}(p)=p^k(1-p^r).
 \end{aligned}
\end{equation}
The general exclusive-count kernel in \eqref{fer:eq:hl}
becomes $h_v=F_v(1-F_v)$ because $d=0$ and the two
exclusive counts have the same distribution.

\begin{lemma}[Probability bounds and monotonicity]
\label[lemma]{few:lem:mono}
Every nonempty FJR qualifying condition has probability
\[
 0<\eta_{\FJR}<t/k,\qquad \eta_{\FJR}\le\frac14.
\]
For fixed $k,t,\beta,p$, the reduced qualifying probability
$\eta_{\FJR}^{(t,\beta)}(p)$, computed with $r_t=\min(t,M)$ outsiders, strictly increases with $M<t$ and is constant for $M\ge t$.
For fixed $k,M,p$, the largest qualifying probability over
levels $2\le\beta\le t$ is nondecreasing in $t$:
\[
 \max_{2\le\beta\le t}\eta_{\FJR}^{(t,\beta)}(p)
 \le\max_{2\le\beta\le t+1}\eta_{\FJR}^{(t+1,\beta)}(p)
 \qquad(2\le t<k).
\]
\end{lemma}
\begin{proof}
The strict inequalities $0<\eta_{\FJR}<t/k$ follow from
\cref{prop:mechanism-rare-regime}.
The comparison as $M$ increases follows from
\cref{lem:fe-mechanism-reduction-support}.

\emph{The bound $\eta_{\FJR}\le1/4$.}
By the same reduction, it suffices to prove this for a reduced
alternative. Put $s=\min(t,M)$ and use the independent approval
counts $X_t,Y_t,Z_t$ from \eqref{fedef:eq:approval-counts}.
Split the omitted-winner count as
\[
 Y_t=Y_0+L,\qquad
 Y_0\sim\FEBin(s,p),\qquad L\sim\FEBin(k-t,p),
\]
where $Y_0,L,X_t,Z_t$ are independent.
Conditional on $Z_t=v$, qualification implies
$Y_0<\beta-v\le X_t$, since $L\ge0$.
The counts $Y_0$ and $X_t$ have the same distribution.
Writing $F=\Prb\{\FEBin(s,p)<\beta-v\}$, we therefore have
\[
 \Prb\{Y_t+v<\beta\le X_t+v\}
 \le\Prb\{Y_0<\beta-v\le X_t\}
 =F(1-F)\le\frac14.
\]
Averaging over $Z_t$ proves the bound.

\emph{The comparison as $t$ increases.}
Choose nested reduced alternatives
$T_2\subset T_3\subset\cdots\subset T_k$, adding unused
outsiders first and then winners.
For every approval pattern $\ApprovalPattern$,
$\ApprovalPattern(T_t)\le \ApprovalPattern(T_{t+1})$, while $\ApprovalPattern(W)$ is unchanged.
Hence, for each $2\le\beta\le t$,
\[
 \{\ApprovalPattern:\ApprovalPattern(W)<\beta\le \ApprovalPattern(T_t)\}
 \subseteq\{\ApprovalPattern:\ApprovalPattern(W)<\beta\le \ApprovalPattern(T_{t+1})\}.
\]
Taking probabilities and then maxima, with the additional
level $\beta=t+1$ available at size $t+1$, proves the claim.
\end{proof}

We use the binary entropy
\begin{equation}\label{eq:fe-support-entropy}
 h(a)=-a\log a-(1-a)\log(1-a),\qquad 0\log0=0.
\end{equation}

\begin{lemma}[Entropy and disapproval bounds]
\label[lemma]{few:lem:rate-tools}
For $0<\eta<a\le1$,
\begin{equation}\label{few:eq:KLtools}
 D(a\|\eta)\ge-h(a)-a\log\eta.
\end{equation}
For a reduced size-$t$, level-$\beta$ mechanism, put
$s=\min(t,M)$ and $d=k-t$. Then
\begin{equation}\label{few:eq:factorial}
 \eta_{\FJR}^{(t,\beta)}(p)
 \le\binom{d+s}{s-1}(1-p)^{d+1}.
\end{equation}
\end{lemma}
\begin{proof}
\emph{The entropy bound.}
Expanding the divergence gives
\[
 D(a\|\eta)
 =-h(a)-a\log\eta-(1-a)\log(1-\eta)
 \ge-h(a)-a\log\eta,
\]
because the last term is nonnegative.

\emph{The disapproval bound.}
For the approval counts in \eqref{fedef:eq:approval-counts},
qualification implies
\[
 Y_t<\beta-Z_t\le X_t\le s.
\]
Thus $Y_t\le s-1$: among the $d+s$ omitted winners,
at least $d+1$ must be disapproved.
For each fixed subset of $d+1$ omitted winners, the probability
that all are disapproved is $(1-p)^{d+1}$.
A union bound over the $\binom{d+s}{d+1}=\binom{d+s}{s-1}$
possible subsets proves \eqref{few:eq:factorial}.
\end{proof}

\FEsubsection{Threshold loss and comparison with the full-size maximum.}
\label{support:sec:probability}\label{fewnew:sec:smoothing-new}

\begin{lemma}[A binomial atom bound]\label[lemma]{few:lem:atom}
For $X\sim\FEBin(n,p)$, $n\ge1$, put $V=np(1-p)$ and
$b=\max_v\Prb(X=v)$. Then
\begin{equation}\label{few:eq:atom}
 b\sqrt V<1/\sqrt{2\FEexp}.
\end{equation}
\end{lemma}
\begin{proof}
For $0\le v\le n$, define
\[
 M_v:=\max_{0<p<1}
 \left[\Prb\{\FEBin(n,p)=v\}\sqrt{np(1-p)}\right].
\]
The expression being maximized is
\[
 \sqrt n\binom nv p^{v+1/2}(1-p)^{n-v+1/2}.
\]
Its logarithmic derivative vanishes at
$p=(v+1/2)/(n+1)$, where it attains its maximum.
Substitution gives
\[
 M_v=\frac{\sqrt n\,n!}{(n+1)^{n+1}}g_vg_{n-v},
 \qquad
 g_v=\frac{(v+1/2)^{v+1/2}}{v!}.
\]

For real $z\ge0$, define
\[
 R(z):=
 \frac{(z+3/2)^{z+3/2}}
 {(z+1/2)^{z+1/2}(z+1)},
\]
so that $R(v)=g_{v+1}/g_v$ at integer indices.
Differentiating its logarithm gives
\[
 \frac{d}{dz}\log R(z)
 =\log\frac{z+3/2}{z+1/2}-\frac1{z+1}
 =\int_{z+1/2}^{z+3/2}\frac{dy}{y}-\frac1{z+1}>0.
\]

Thus $(\log g_v)$ is a convex sequence.
Consequently, $(\log g_v+\log g_{n-v})$ is also convex, with equal values at $v=0$ and $v=n$.
Every entry is therefore at most these endpoint values, giving
\[
 g_vg_{n-v}\le g_0g_n,
 \qquad\text{and hence}\qquad M_v\le M_0.
\]

Put $\tau=1/(n+1)$.
The formula for $M_0$ simplifies to
\[
 2M_0^2=(1-\tau)(1-\tau/2)^{2/\tau-1}.
\]
Using $\log(1-u)\le-u$ for $0<u<1$, we obtain
\[
 \begin{aligned}
 \log(2M_0^2)
 &=\log(1-\tau)
   +(2/\tau-1)\log(1-\tau/2)\\
 &\le-\tau-(2/\tau-1)\tau/2\\
 &=-1-\tau/2<-1.
 \end{aligned}
\]
Therefore $M_0<1/\sqrt{2\FEexp}$.
For the original density $p$, this yields
\[
 b\sqrt V
 \le\max_{0\le v\le n}M_v
 =M_0<\frac1{\sqrt{2\FEexp}},
\]
proving \eqref{few:eq:atom}.
\end{proof}

Fix
\begin{align}
 \kappa_0&=29/25<\sqrt{\FEexp/2},\label{few:eq:c}\\
 \rho_s&=\exp[-\operatorname{arsinh}(\kappa_0/\sqrt s)]
       =\sqrt{1+\kappa_0^2/s}-\kappa_0/\sqrt s .\label{few:eq:rho}
\end{align}
For a binomial count use
\begin{equation}\label{fedef:eq:binomial-cut-functions}
 f_n(v)=\Prb\{\FEBin(n,p)=v\},\quad
 F_n(v)=\Prb\{\FEBin(n,p)\le v\},\quad h_n(v)=F_n(v)(1-F_n(v)).
\end{equation}
Extend $f_n$ and $h_n$ by zero outside $\{0,\ldots,n\}$.
For the cumulative distribution, take $F_n(v)=0$ for $v<0$
and $F_n(v)=1$ for $v\ge n$.

\begin{lemma}[Separated binomial thresholds]\label[lemma]{few:lem:cheeger}
For $0\le v<n$,
\begin{equation}\label{few:eq:cheeger}
 f_{n-1}(v)>\frac{\kappa_0}{\sqrt{np(1-p)}}h_n(v).
\end{equation}
For integers $L\ge0$ and any integer $v$,
\begin{equation}\label{few:eq:crossodds}
 F_n(v)(1-F_n(v+L))\le\rho_n^L\sqrt{h_n(v)h_n(v+L)}.
\end{equation}
\end{lemma}
\begin{proof}
Let $X\sim\FEBin(n,p)$, put $V=np(1-p)$, and write
$b=\max_j\Prb(X=j)$.

\emph{Step 1: prove \eqref{few:eq:cheeger}.}
Fix $0\le v<n$ and place a cut at $v+1/2$.
The possible distances from this cut on either side are
$1/2,3/2,5/2,\ldots$, and each position carries probability
at most $b$.

Consider one side with total probability $\omega$.
Write $\omega=(j_0+\alpha)b$, where
$j_0\ge0$ is an integer and $0\le\alpha<1$.
Its probability-weighted distance from the cut is smallest
when the nearest $j_0$ positions each carry mass $b$ and
the next carries the remaining mass $\alpha b$.
Thus this distance is at least
\[
 b\sum_{i=0}^{j_0-1}(i+1/2)
 +\alpha b(j_0+1/2)
 =\frac{\omega^2}{2b}
  +\frac{b\alpha(1-\alpha)}2
 \ge\frac{\omega^2}{2b}.
\]
Apply this bound to the left and right sides, whose probabilities
are $F_n(v)$ and $1-F_n(v)$.
Dividing by these probabilities gives
\[
\begin{aligned}
 v+\frac12-\FEexpect[X\mid X\le v]
 &\ge\frac{F_n(v)}{2b},\\
 \FEexpect[X\mid X>v]-v-\frac12
 &\ge\frac{1-F_n(v)}{2b}.
\end{aligned}
\]
Adding the inequalities and using \cref{few:lem:atom} yields
\[
 \FEexpect[X\mid X>v]-\FEexpect[X\mid X\le v]
 \ge\frac1{2b}
 >\sqrt{\FEexp/2}\sqrt V
 >\kappa_0\sqrt V.
\]
The binomial identity $if_n(i)=npf_{n-1}(i-1)$, summed on
the two sides of the cut, gives
\[
 Vf_{n-1}(v)
 =h_n(v)\bigl(
 \FEexpect[X\mid X>v]-\FEexpect[X\mid X\le v]
 \bigr).
\]
Substituting the preceding lower bound and dividing by $V$
proves \eqref{few:eq:cheeger}.

\emph{Step 2: compare two consecutive cuts.}
For $0\le v<n-1$, put $g=f_n(v+1)$.
The adjacent binomial identities give
\[
 g=\frac{np}{v+1}f_{n-1}(v)
  =\frac{n(1-p)}{n-v-1}f_{n-1}(v+1).
\]
Applying \eqref{few:eq:cheeger} at both $v$ and $v+1$, we obtain
\[
\begin{aligned}
 \frac{g^2}{h_n(v)h_n(v+1)}
 &=\frac{n^2p(1-p)}{(v+1)(n-v-1)}
   \frac{f_{n-1}(v)}{h_n(v)}
   \frac{f_{n-1}(v+1)}{h_n(v+1)}\\
 &>\frac{\kappa_0^2n}{(v+1)(n-v-1)}
 \ge\frac{4\kappa_0^2}{n}.
\end{aligned}
\]
The last inequality uses
$(v+1)(n-v-1)\le n^2/4$.

Define the increase in log odds between these cuts by
\[
 \Delta_v
 :=\log\frac{F_n(v+1)}{1-F_n(v+1)}
   -\log\frac{F_n(v)}{1-F_n(v)}.
\]
Since $F_n(v+1)-F_n(v)=g$, direct algebra gives
\[
 2\sinh(\Delta_v/2)
 =\frac{g}{\sqrt{h_n(v)h_n(v+1)}}
 >\frac{2\kappa_0}{\sqrt n}.
\]
Therefore
\[
 \Delta_v>2\operatorname{arsinh}(\kappa_0/\sqrt n).
\]

\emph{Step 3: prove \eqref{few:eq:crossodds}.}
For $L=0$, the claimed inequality is equality.
If $v<0$ or $v+L\ge n$, both sides vanish.
It remains to consider $L\ge1$ and $0\le v<v+L<n$.

Summing the consecutive log-odds increments gives
\[
 \log\frac{F_n(v+L)}{1-F_n(v+L)}
 -\log\frac{F_n(v)}{1-F_n(v)}
 >2L\operatorname{arsinh}(\kappa_0/\sqrt n).
\]
Consequently,
\[
\begin{aligned}
 &\frac{F_n(v)(1-F_n(v+L))}
 {\sqrt{h_n(v)h_n(v+L)}}\\
 &\quad=
 \exp\!\left[
 -\frac12\left(
 \log\frac{F_n(v+L)}{1-F_n(v+L)}
 -\log\frac{F_n(v)}{1-F_n(v)}
 \right)\right]\\
 &\quad<
 \exp[-L\operatorname{arsinh}(\kappa_0/\sqrt n)]
 =\rho_n^L.
\end{aligned}
\]
Multiplying by $\sqrt{h_n(v)h_n(v+L)}$ proves
\eqref{few:eq:crossodds}.
\end{proof}

\begin{lemma}[Loss from omitted winners]\label[lemma]{few:lem:omitted-winner-loss}
For $k>t$, $s=\min(t,M)$, $d=k-t$, and $1\le\beta\le t$,
\begin{equation}\label{fe256:eq:omission}
 \eta_{\FJR}^{(t,\beta)}(p)\le(1-p+p\rho_s)^d\overline Q_*(t,s;p).
\end{equation}
In particular,
\begin{equation}\label{fe256:eq:saturated-loss}
 \eta_{\FJR}^{(t,\beta)}(p)\le\tfrac14(1-p+p\rho_t)^d.
\end{equation}
\end{lemma}
\begin{proof}
\emph{Step 1: express qualification in terms of disapprovals.}
Put $\FEeps=1-p$ and $\ell=t-\beta$.
Let $U,V\sim\FEBin(s,\FEeps)$ count disapprovals among the
outsiders and $s$ omitted winners, respectively, and let
$Z\sim\FEBin(t-s,\FEeps)$ count disapprovals among the shared
winners. Let $L\sim\FEBin(d,p)$ count approvals among the
remaining omitted winners. These four counts are independent.
The alternative and committee utilities are $t-U-Z$ and
$t-V-Z+L$, so qualification is equivalent to
\[
 U+Z\le\ell<V+Z-L.
\]
Write $B_z=\Prb[Z=z]$, and evaluate $F_s$ and $h_s$ at the
disapproval parameter $\FEeps$. Conditioning on $L$ and $Z$ gives
\[
 \Prb(\text{qualification}\mid L)
 =\sum_v B_{\ell-v}F_s(v)(1-F_s(v+L)).
\]

\emph{Step 2: bound the loss from the additional omitted winners.}
By \eqref{few:eq:crossodds} and Cauchy--Schwarz,
\[
\begin{aligned}
 &\sum_v B_{\ell-v}F_s(v)(1-F_s(v+L))\\
 &\quad\le\rho_s^L\sum_v B_{\ell-v}
             \sqrt{h_s(v)h_s(v+L)}\\
 &\quad\le\rho_s^L
 \sqrt{\left(\sum_v B_{\ell-v}h_s(v)\right)
       \left(\sum_v B_{\ell-v}h_s(v+L)\right)}\\
 &\quad=\rho_s^L\sqrt{Q_{t,s,\ell}Q_{t,s,\ell+L}}
 \le\rho_s^L\overline Q_*(t,s;p).
\end{aligned}
\]
The equality follows by reindexing the second sum; indices outside
the support contribute zero. Averaging over $L$ now gives
\[
 \eta_{\FJR}^{(t,\beta)}(p)
 \le\FEexpect[\rho_s^L]\overline Q_*(t,s;p)
 =(1-p+p\rho_s)^d\overline Q_*(t,s;p),
\]
proving \eqref{fe256:eq:omission}.
Finally, $s\le t$ implies $\rho_s\le\rho_t$, and
\cref{few:lem:mono} gives $\overline Q_*(t,s;p)\le1/4$.
Substituting these bounds proves \eqref{fe256:eq:saturated-loss}.
\end{proof}

\begin{lemma}[Full-size convolution recurrences]\label[lemma]{few:lem:rec}
Fix an intermediate size $m\ge r\ge1$. In the notation of
\eqref{fedef:eq:full-kernels}, put
$Q_{m,r,\ell}=\sum_v B_{\ell-v}h_v$, where
$B_z=\Prb\{\FEBin(m-r,\FEeps)=z\}$. Primes mean $\FEeps$ derivatives.
Then
\begin{align}
 ph_v'&=(r-v)(h_{v-1}-h_v+f_v^2),\\
 pQ_{m,r,\ell}'&=(m-\ell)(Q_{m,r,\ell-1}-Q_{m,r,\ell})+S_\ell,
 &S_\ell&=\sum_v(r-v)B_{\ell-v}f_v^2,\label{few:eq:rec}\\
 -\FEeps Q_{m,r,\ell}'&=(\ell+1)(Q_{m,r,\ell+1}-Q_{m,r,\ell})+T_\ell,
 &T_\ell&=\sum_v(v+1)B_{\ell-v}f_{v+1}^2.\label{fewnew:eq:reflected-rec}
\end{align}
Adding one shared winner gives
\begin{equation}\label{few:eq:shared-trial-convolution}
 Q_{m+1,r,\ell}=pQ_{m,r,\ell}+\FEeps Q_{m,r,\ell-1}.
\end{equation}
\end{lemma}
\begin{proof}
\emph{Step 1: differentiate the exclusive-winner kernel.}
All binomial probabilities in this proof use the disapproval
parameter $\FEeps$, with $p=1-\FEeps$.
The binomial CDF derivative and the identity $F_{v-1}=F_v-f_v$ give
\[
 pF_v'=-(r-v)f_v,\qquad
 h_{v-1}-h_v+f_v^2=f_v(2F_v-1).
\]
Therefore
\[
 ph_v'=pF_v'(1-2F_v)
 =(r-v)f_v(2F_v-1)
 =(r-v)(h_{v-1}-h_v+f_v^2).
\]

\emph{Step 2: differentiate the convolution.}
The shared-winner masses satisfy
\[
 pB_z'=(m-r-z+1)B_{z-1}-(m-r-z)B_z.
\]
Differentiate $Q_{m,r,\ell}=\sum_v B_{\ell-v}h_v$ and use Step~1.
In the term containing $h_{v-1}$, replace $v$ by $v+1$.
The coefficient of $B_{\ell-v-1}h_v$ becomes
\[
 (m-r-\ell+v+1)+(r-v-1)=m-\ell,
\]
and that of $-B_{\ell-v}h_v$ is also $m-\ell$.
The remaining square terms sum to $S_\ell$. Thus
\[
\begin{aligned}
 pQ_{m,r,\ell}'
 &=(m-\ell)\sum_v(B_{\ell-v-1}-B_{\ell-v})h_v+S_\ell\\
 &=(m-\ell)(Q_{m,r,\ell-1}-Q_{m,r,\ell})+S_\ell,
\end{aligned}
\]
which proves \eqref{few:eq:rec}.

For the other direction, the corresponding kernel identities are
\[
 \begin{aligned}
 -\FEeps h_v'&=(v+1)(h_{v+1}-h_v+f_{v+1}^2),\\
 -\FEeps B_z'&=(z+1)B_{z+1}-zB_z.
 \end{aligned}
\]
The first follows from $\FEeps F_v'=-(v+1)f_{v+1}$ and
$h_{v+1}-h_v+f_{v+1}^2=f_{v+1}(1-2F_v)$.
Differentiating the convolution again and reindexing the
$h_{v+1}$ term now gives
\[
\begin{aligned}
 -\FEeps Q_{m,r,\ell}'
 &=(\ell+1)\sum_v(B_{\ell-v+1}-B_{\ell-v})h_v+T_\ell\\
 &=(\ell+1)(Q_{m,r,\ell+1}-Q_{m,r,\ell})+T_\ell,
\end{aligned}
\]
proving \eqref{fewnew:eq:reflected-rec}.
Zero extension of the masses includes all endpoint terms.

\emph{Step 3: add one shared winner.}
The new candidate contributes zero disapprovals with probability
$p$ and one with probability $\FEeps$.
Its addition therefore replaces $B_z$ by $pB_z+\FEeps B_{z-1}$.
Substitution in the convolution gives
\eqref{few:eq:shared-trial-convolution}.
\end{proof}

\begin{lemma}[Quadratic shared-winner loss]\label[lemma]{few:lem:smoothing}
For $k>t\ge r\ge2$,
\begin{equation}\label{fewnew:eq:quadratic-new}
 \frac{\overline Q_*(t,r;p)}{\overline Q_*(k,r;p)}
 <\frac{k(k-1)}{t(t-1)}.
\end{equation}
\end{lemma}
\begin{proof}
\emph{Step 1: obtain a local variance bound.}
We first prove
\begin{equation}\label{fewnew:eq:point2-new}
 N_v:=\FEeps(r-v)f_v^2+p(v+1)f_{v+1}^2<2h_v
 \qquad(0\le v<r).
\end{equation}
All binomial masses here use the disapproval parameter $\FEeps$.
Put
\[
 \delta_v=v-(r-1)\FEeps,\qquad
 \zeta^2=\frac{\delta_v^2}{(r-1)\FEeps p},\qquad
 W_1=r\FEeps p\,f_{r-1}(v)^2.
\]
Let $X_1,\ldots,X_r$ be independent Bernoulli$(\FEeps)$ variables,
and define
\[
 \xi_i=\frac{X_i-\FEeps}{\sqrt{\FEeps p}},\qquad
 J=\mathbf1_{\{X_1+\cdots+X_r\le v\}}.
\]
The variables $\xi_i$ and $\xi_i\xi_j$ for $i<j$ have mean zero
and are mutually orthonormal. Conditioning on one or two of the
$X_i$ gives
\[
 \begin{aligned}
 \FEexpect[J\xi_i]
 &=-\sqrt{\FEeps p}\,f_{r-1}(v),\\
 \FEexpect[J\xi_i\xi_j]
 &=\FEeps p\,[f_{r-2}(v)-f_{r-2}(v-1)]
 =-\frac{\delta_v}{r-1}f_{r-1}(v).
 \end{aligned}
\]
Bessel's inequality, applied to $J-\FEexpect J$, therefore yields
\[
 \begin{aligned}
 h_v=\FEVar J
 &\ge r\FEeps p\,f_{r-1}(v)^2
   +\binom r2\frac{\delta_v^2}{(r-1)^2}f_{r-1}(v)^2\\
 &=W_1(1+\zeta^2/2).
 \end{aligned}
\]

\emph{Step 2: compare the local loss with this variance.}
The adjacent binomial-mass identities give
\[
 f_v=\frac{rp}{r-v}f_{r-1}(v),\qquad
 f_{v+1}=\frac{r\FEeps}{v+1}f_{r-1}(v).
\]
Consequently,
\[
 N_v=W_1\left(\frac{rp}{r-v}+\frac{r\FEeps}{v+1}\right).
\]
Replacing $(\FEeps,p,v)$ by $(p,\FEeps,r-1-v)$ preserves
$N_v,h_v,W_1,\zeta^2$ and changes the sign of $\delta_v$.
We may therefore assume $\delta_v\ge0$.
Put $\mu=(r-1)p$, so $0\le\delta_v\le\mu$ and
$\zeta^2=\delta_v^2/(\mu\FEeps)$.

We bound the two summands separately.
For the second summand, $v+1-r\FEeps=p+\delta_v>0$ gives
\[
 \frac{r\FEeps}{v+1}<1.
\]
For the first summand, we claim
\[
 \frac{rp}{r-v}
 =1+\frac{\delta_v-\FEeps}{\mu+1-\delta_v}
 \le1+\frac{\delta_v^2}{\mu\FEeps}.
\]
If $\delta_v\le\FEeps$, the fraction on the left is
nonpositive, so the inequality follows immediately.
Otherwise, clearing the positive denominators reduces the
claim to $\Delta\ge0$, where
\[
 \Delta=\delta_v^2(\mu+1-\delta_v)
         -\mu\FEeps(\delta_v-\FEeps).
\]
If $\FEeps<\delta_v\le1$, then $\mu+1-\delta_v\ge\mu$, so
\[
 \Delta\ge\mu(\delta_v^2-\FEeps\delta_v+\FEeps^2)>0.
\]
If $\delta_v\ge1$, use
\[
 \delta_v(\mu+1-\delta_v)-\mu
 =(\delta_v-1)(\mu-\delta_v)\ge0
\]
to obtain
\[
 \Delta\ge\mu\delta_v-\mu\FEeps(\delta_v-\FEeps)
 =\mu(p\delta_v+\FEeps^2)>0.
\]
Combining the two summand bounds gives
\[
 \frac{rp}{r-v}+\frac{r\FEeps}{v+1}
 <2+\frac{\delta_v^2}{\mu\FEeps}
 =2+\zeta^2.
\]
Step~1 therefore yields
\[
 N_v
 =W_1\left(\frac{rp}{r-v}+\frac{r\FEeps}{v+1}\right)
 <W_1(2+\zeta^2)\le2h_v,
\]
proving \eqref{fewnew:eq:point2-new}.

\emph{Step 3: bound the loss from adding one shared winner.}
Fix $m\ge r$, and choose a maximizing deficit $\ell$, so that
$Q_{m,r,\ell}=\overline Q_*(m,r;p)$.
The losses relative to its two neighboring levels are
\[
 L_-=\FEeps(Q_{m,r,\ell}-Q_{m,r,\ell-1})\ge0,\qquad
 L_+=p(Q_{m,r,\ell}-Q_{m,r,\ell+1})\ge0.
\]
Multiply \eqref{few:eq:rec} by $\FEeps$ and
\eqref{fewnew:eq:reflected-rec} by $p$, and add.
The derivative terms cancel, giving
\[
 \begin{aligned}
 (m-\ell)L_-+(\ell+1)L_+
 &=\FEeps S_\ell+pT_\ell\\
 &=\sum_v B_{\ell-v}N_v<2Q_{m,r,\ell}.
 \end{aligned}
\]
The two positive coefficients on the left sum to $m+1$, so
\[
 \min(L_-,L_+)<\frac{2Q_{m,r,\ell}}{m+1}.
\]
By \eqref{few:eq:shared-trial-convolution}, the two corresponding
levels after adding a shared winner have probabilities
\[
 Q_{m+1,r,\ell}=Q_{m,r,\ell}-L_-,\qquad
 Q_{m+1,r,\ell+1}=Q_{m,r,\ell}-L_+.
\]
Their maximum therefore proves
\begin{equation}\label{few:eq:smoothing}
 \overline Q_*(m+1,r;p)
 >\frac{m-1}{m+1}\overline Q_*(m,r;p).
\end{equation}
Finally, multiply \eqref{few:eq:smoothing} over
$m=t,\ldots,k-1$:
\[
 \overline Q_*(k,r;p)
 >\overline Q_*(t,r;p)
   \prod_{m=t}^{k-1}\frac{m-1}{m+1}
 =\frac{t(t-1)}{k(k-1)}\overline Q_*(t,r;p).
\]
Rearranging gives \eqref{fewnew:eq:quadratic-new}.
\end{proof}

\begin{theorem}[Partial-to-full comparison]\label{few:thm:partialratio}
For $k>t\ge3$, $M\ge3$, $s=\min(t,M)$, $r=\min(k,M)$,
and $1\le\beta\le t$,
\begin{equation}\label{few:eq:quadratic-partialratio}
 \frac{\eta_{\FJR}^{(t,\beta)}(p)}{\overline Q_*(k,r;p)}
 <\frac{k(k-1)}{t(t-1)}(1-p+p\rho_s)^{k-t}.
\end{equation}
\end{theorem}
\begin{proof}
Apply \cref{few:lem:omitted-winner-loss,few:lem:smoothing} with
$s\ge3$, then allow $r\ge s$ outsiders in the full-size maximum.
Outsider monotonicity in \cref{few:lem:mono} gives the asserted direction.
\end{proof}

\FEsubsection{A lower bound for the full-size maximum.}
\begin{lemma}[Resampling bound]\label[lemma]{few:lem:noise}
For $1\le r\le k$ and $0\le\ell<k$, with
$\mathcal F_\ell=\Prb\{\FEBin(k,\FEeps)\le\ell\}$,
\begin{equation}\label{fe256:eq:noise}
 Q_{k,r,\ell}\ge(r/k)\mathcal F_\ell(1-\mathcal F_\ell).
\end{equation}
\end{lemma}
\begin{proof}
\emph{Step 1: represent the qualifying probability by resampling.}
Let $X_1,\ldots,X_k$ be independent Bernoulli$(\FEeps)$
disapproval indicators, and put
\[
 J=\mathbf1_{\{X_1+\cdots+X_k\le\ell\}}.
\]
Thus $\FEexpect J=\mathcal F_\ell$ and
$\FEVar J=\mathcal F_\ell(1-\mathcal F_\ell)$.

Independently choose a uniformly random set
$\mathcal I\subseteq[k]$ of size $r$.
For each $i\in\mathcal I$, replace $X_i$ by an independent
Bernoulli$(\FEeps)$ draw; leave the other coordinates unchanged.
Write $\widetilde X_i$ for the resulting indicators and set
\[
 \widetilde J
 =\mathbf1_{\{\widetilde X_1+\cdots+\widetilde X_k\le\ell\}}.
\]
Conditional on $\mathcal I$, the unchanged coordinates have
total $Z\sim\FEBin(k-r,\FEeps)$.
The original and replacement totals on $\mathcal I$ are
independent $\FEBin(r,\FEeps)$ variables, also independent of $Z$.
Consequently,
\[
 \Prb(J=1,\widetilde J=0)
 =\sum_z\Prb[Z=z]F_r(\ell-z)(1-F_r(\ell-z))
 =Q_{k,r,\ell},
\]
where $F_r$ is evaluated at the disapproval parameter $\FEeps$.
Since $J$ and $\widetilde J$ have the same mean,
\[
 \begin{aligned}
 Q_{k,r,\ell}
 &=\FEexpect J-\FEexpect[J\widetilde J]\\
 &=\FEVar J-\operatorname{Cov}(J,\widetilde J).
 \end{aligned}
\]
It remains to bound this covariance.

\emph{Step 2: bound the dependence left after resampling.}
Define
\[
 \xi_i=\frac{X_i-\FEeps}{\sqrt{\FEeps p}},
 \qquad
 \xi_U=\prod_{i\in U}\xi_i
 \quad(U\subseteq[k]),
\]
with $\xi_\varnothing=1$.
Independence and the identities
$\FEexpect\xi_i=0$, $\FEexpect\xi_i^2=1$
show that these $2^k$ products form an orthonormal basis
for functions of $(X_1,\ldots,X_k)$.
We may therefore write
\[
 J=\mathcal F_\ell+
   \sum_{\varnothing\ne U\subseteq[k]}\widehat J(U)\xi_U,
 \qquad
 \FEVar J=\sum_{\varnothing\ne U\subseteq[k]}\widehat J(U)^2.
\]
The same expansion holds for $\widetilde J$ in the replacement
coordinates.

If a coordinate in $U$ is resampled, its original and replacement
standardized indicators are independent and have mean zero.
Thus the term indexed by $U$ contributes to the covariance
only when every coordinate in $U$ is left unchanged.
Orthogonality eliminates terms with different index sets, giving
\[
 \operatorname{Cov}(J,\widetilde J)
 =\sum_{\varnothing\ne U\subseteq[k]}
   \widehat J(U)^2\Prb(\mathcal I\cap U=\varnothing).
\]
For any nonempty $U$, choose an index $i\in U$.
Avoiding all of $U$ requires avoiding $i$, so
\[
 \Prb(\mathcal I\cap U=\varnothing)
 \le\Prb(i\notin\mathcal I)=1-\frac rk.
\]
Hence
\[
 \operatorname{Cov}(J,\widetilde J)
 \le\left(1-\frac rk\right)\FEVar J.
\]
Substituting this in Step~1 proves
\[
 Q_{k,r,\ell}\ge\frac rk\FEVar J
 =\frac rk\mathcal F_\ell(1-\mathcal F_\ell),
\]
as required.
\end{proof}

\begin{lemma}[Full-size floor]\label[lemma]{an128:lem:floor}
For $k\ge8$, $1\le r\le k$, and $1/k\le\FEeps\le1/4$,
\begin{equation}\label{an128:eq:floor5}
 \overline Q_*(k,r;p)>r/(5k).
\end{equation}
\end{lemma}
\begin{proof}
\emph{Step 1: bound every binomial probability by $2/5$.}
Let $X\sim\FEBin(k,\FEeps)$.
For the two endpoint counts, the assumed range of $\FEeps$ gives
\[
 \Prb[X=0]=(1-\FEeps)^k
 \le(1-1/k)^k<e^{-1}<\frac25,
 \qquad
 \Prb[X=k]=\FEeps^k\le4^{-k}<\frac25.
\]

For an interior count $1\le i\le k-1$, maximizing its probability
over all $0<\FEeps<1$ gives
\[
 \Prb[X=i]
 \le\binom ki\left(\frac ik\right)^i
               \left(\frac{k-i}{k}\right)^{k-i}
 =\frac{k!}{k^k}g_i g_{k-i},
 \qquad g_i=\frac{i^i}{i!}.
\]
The ratios
\[
 \frac{g_{i+1}}{g_i}=\left(1+\frac1i\right)^i
\]
increase with $i$, so $(g_i)$ is log-convex.
The sequence $(g_i g_{k-i})_{i=1}^{k-1}$ is therefore also
log-convex, and its maximum occurs at an endpoint.
The two endpoint values agree, yielding
\[
 \Prb[X=i]\le\left(1-\frac1k\right)^{k-1}.
\]
This last bound decreases with $k$, because
\[
 \frac{d}{dk}\left[(k-1)\log(1-1/k)\right]
 =\log(1-1/k)+\frac1k<0.
\]
Since $k\ge8$, we conclude that
\[
 \Prb[X=i]\le(7/8)^7<\frac25.
\]
Thus every possible count has probability strictly less than $2/5$.

\emph{Step 2: find a cumulative probability close to one-half.}
Let $v$ be the smallest count for which
$\mathcal F_v\ge1/2$.
The endpoint bounds imply
$\mathcal F_0<1/2$ and $\mathcal F_{k-1}>1/2$, so
$1\le v\le k-1$.
By the choice of $v$,
\[
 \mathcal F_{v-1}<\frac12\le\mathcal F_v,
 \qquad
 \mathcal F_v-\mathcal F_{v-1}=\Prb[X=v]<\frac25.
\]
The two distances from $1/2$ sum to this jump.
At least one is therefore strictly less than $1/5$.
Choose $\ell\in\{v-1,v\}$ with
$|\mathcal F_\ell-1/2|<1/5$. Then
\[
 \mathcal F_\ell(1-\mathcal F_\ell)
 =\frac14-\left(\mathcal F_\ell-\frac12\right)^2
 >\frac14-\frac1{25}
 =\frac{21}{100}>\frac15.
\]
Applying \cref{few:lem:noise} at this threshold gives
\[
 \overline Q_*(k,r;p)
 \ge Q_{k,r,\ell}
 \ge\frac rk\mathcal F_\ell(1-\mathcal F_\ell)
 >\frac r{5k},
\]
proving \eqref{an128:eq:floor5}.
\end{proof}

\FEsubsection{Rate comparisons above the cutoff.}
Throughout this subsection, write
\[
 \alpha=\frac tk,\qquad d=k-t,\qquad H=-\log(1-p),\qquad
 \Lambda_s(p)=-\log(1-p+p\rho_s).
\]
By \cref{few:lem:omitted-winner-loss},
\[
 \eta_{\FJR}^{(t,\beta)}(p)
 \le e^{-d\Lambda_s(p)}\overline Q_*(t,s;p),
 \qquad
 e^{-d\Lambda_s(p)}=(1-p+p\rho_s)^d.
\]

\begin{lemma}[Coarse loss bounds]\label[lemma]{fe256:lem:loss}
For $p\ge3/4$ and $t\ge64$,
\begin{equation}\label{fe256:eq:coarse-loss}
 \Lambda_t(p)>4/(5\sqrt t).
\end{equation}
For fixed $p\ge3/4$ and $t\ge128$, the function
$s\mapsto t\Lambda_s(p)+\log s$ decreases on $3\le s\le t$.
\end{lemma}
\begin{proof}
\emph{The lower bound for $\Lambda_t$.}
From the definition of $\rho_t$ and
$\sqrt{1+z^2}\le1+z^2/2$, we obtain
\[
 1-\rho_t\ge\frac{\kappa_0}{\sqrt t}-\frac{\kappa_0^2}{2t}.
\]
Since $-\log(1-u)\ge u$ for $0\le u<1$, the assumptions
$p\ge3/4$ and $\sqrt t\ge8$ give
\[
 \begin{aligned}
 \sqrt t\,\Lambda_t(p)
 &\ge\sqrt t\,p(1-\rho_t)\\
 &\ge\frac{3\kappa_0}{4}-\frac{3\kappa_0^2}{8\sqrt t}\\
 &\ge\frac{3\kappa_0}{4}-\frac{3\kappa_0^2}{64}
 =\frac{129108}{160000}>\frac45.
 \end{aligned}
\]
This proves \eqref{fe256:eq:coarse-loss}.

\emph{Monotonicity in the outsider count.}
Extend the formula for $\rho_s$ to real $s\ge3$, keeping $p$ fixed.
Differentiation with respect to $s$ gives
\[
 -s\frac{\partial\Lambda_s(p)}{\partial s}
 =\frac{\kappa_0}{2\sqrt{s+\kappa_0^2}}
  \frac{p\rho_s}{1-p+p\rho_s}.
\]
For $s\ge3$, the inequality $\kappa_0/\sqrt s<3/4$ implies
$\rho_s>1/2$. Since $p\ge3/4$, it follows that
\[
 \frac{p\rho_s}{1-p+p\rho_s}
 =\frac1{1+(1-p)/(p\rho_s)}>\frac35.
\]
Using $s\le t$, $\kappa_0>1$, and $\kappa_0^2<2$, we conclude that
\[
 -st\frac{\partial\Lambda_s(p)}{\partial s}
 >\frac{3t}{10\sqrt{t+\kappa_0^2}}
 >\frac{3\sqrt t}{10\sqrt2}>1
 \qquad(t\ge128).
\]
Therefore
\[
 \frac{\partial}{\partial s}[t\Lambda_s(p)+\log s]
 =\frac1s\left(1+st\frac{\partial\Lambda_s(p)}{\partial s}\right)<0,
\]
which proves the second assertion.
\end{proof}

\begin{proposition}[Small alternatives]\label{fe256:prop:small}
For $k\ge256$, $M\ge3$, $3\le t\le k/2$, $2\le\beta\le t$,
and every $0<p<1$, $D(t/k\|\eta_{\FJR}^{(t,\beta)}(p))>I_{\JR}$.
\end{proposition}
\begin{proof}
\emph{Step 1: use the core comparison up to $p=3/4$.}
Every FJR-qualifying pattern satisfies
$\ApprovalPattern(W)<\beta\le \ApprovalPattern(T)$, and hence $\ApprovalPattern(T)>\ApprovalPattern(W)$.
Its qualifying set is therefore contained in the corresponding
core qualifying set. The two mechanisms require the same voter
fraction $t/k$, and both qualifying probabilities lie below it.
Monotonicity of KL in its second argument consequently gives
\[
 I_{\FJR}^{(t,\beta)}(p)\ge I_{\Core}^{(t)}(p).
\]
For $0<p\le1/4$, \cref{lem:cb-partial-low-quarter} gives
$I_{\Core}^{(t)}>I_{\JR}$.
For $1/4\le p\le3/4$, the same conclusion follows from
\cref{lem:cb-high-small-size-gaps}, using its $k\ge256$ range.
Thus only $p\ge3/4$ remains.

\emph{Step 2: reduce the remaining densities to $p=3/4$.}
Qualification requires fewer than $t$ approved winners.
Since $\alpha\le1/2<p$, the binomial Chernoff bound gives
\[
 \eta_{\FJR}^{(t,\beta)}(p)
 \le\Prb[\FEBin(k,p)\le t-1]
 \le e^{-kD(\alpha\|p)}.
\]
The entropy bound in \cref{few:lem:rate-tools} therefore yields
\[
 I_{\FJR}^{(t,\beta)}(p)-H
 \ge W(p):=tD(\alpha\|p)-h(\alpha)-H.
\]
For fixed $k,t$, this lower bound increases with $p\ge3/4$, since
\[
 W'(p)=\frac{(t-1)p-t\alpha}{p(1-p)}>0.
\]
It thus suffices to prove $W(3/4)>0$.

\emph{Step 3: check the two extreme alternative sizes.}
Treating $\alpha$ as a real variable, put
\[
 W_k(\alpha)=k\alpha D(\alpha\|3/4)-h(\alpha)-\log4.
\]
This function is strictly concave on $[3/k,1/2]$:
\[
 \begin{aligned}
 \frac{W_k''(\alpha)}k
 &=2\log\frac{\alpha}{3(1-\alpha)}
   +\frac{1+1/(k\alpha)}{1-\alpha}\\
 &\le-2\log3+2+\frac4k<0.
 \end{aligned}
\]

At $\alpha=3/k$, we have $h(\alpha)<1/4$ and
$3\alpha\log3<1/20$. 
Using $\log2>2/3$, we obtain
\[
 W_k(3/k)=2\log4-3\alpha\log3-4h(\alpha)
 >\frac83-\frac1{20}-1>0.
\]
At the other endpoint, 
\[
 W_k(1/2)=\frac{k}{4}\log(4/3)-3\log2
 >\frac{k}{14}-\frac{21}{10}>0.
\]
Concavity now gives $W_k(\alpha)>0$ throughout $[3/k,1/2]$.
By Step~2, $I_{\FJR}^{(t,\beta)}(p)>H$ for all $p\ge3/4$.
Finally, \cref{few:lem:JR} gives $H>I_{\JR}$ on this density range.
Together with Step~1, this proves the proposition.
\end{proof}

\begin{proposition}[Large alternatives below three quarters]
\label{fe256:prop:large-low}
For $k\ge256$, $M\ge3$, $k/2\le t<k$, $2\le\beta\le t$,
and $0<p\le3/4$, $D(t/k\|\eta_{\FJR}^{(t,\beta)}(p))>I_{\JR}$.
\end{proposition}
\begin{proof}
\emph{Step 1: obtain a concave lower bound for the rate gap.}
By \cref{few:lem:JR}, the result already holds for
$0<p\le1/(k+1)$. Assume henceforth that
$1/(k+1)<p\le3/4$, where $I_{\JR}<H$.
Combining \eqref{fe256:eq:saturated-loss} with the entropy
bound in \cref{few:lem:rate-tools} gives
\[
 \begin{aligned}
 I_{\FJR}^{(t,\beta)}(p)-H
 &\ge f(p),\\
 f(p)&:=\alpha\log4-h(\alpha)
       +\alpha d\Lambda_t(p)+\log(1-p).
 \end{aligned}
\]
We will prove $f(p)>0$ throughout $0<p\le3/4$.
The bound $1-\rho_t<\kappa_0/\sqrt t$ implies
\[
 \alpha d(1-\rho_t)^2
 <\kappa_0^2(1-\alpha)\le\kappa_0^2/2<1.
\]
Consequently,
\[
 \begin{aligned}
 f''(p)
 &=\frac{\alpha d(1-\rho_t)^2}
         {[1-p(1-\rho_t)]^2}-\frac1{(1-p)^2}\\
 &=\frac1{(1-p)^2}
   \left[\alpha d(1-\rho_t)^2
     \left(\frac{1-p}{1-p(1-\rho_t)}\right)^2-1\right]<0.
 \end{aligned}
\]
Thus $f$ is strictly concave, and it suffices to check its values
at $p=0$ and $p=3/4$.

\emph{Step 2: verify the endpoint bounds.}
At zero, $h(\alpha)\le\log2$ and $\alpha\ge1/2$ give
\[
 f(0)=\alpha\log4-h(\alpha)\ge0.
\]
At $p=3/4$, expansion of the entropy gives
\[
 \frac{f(3/4)}{1-\alpha}
 =t\Lambda_t(3/4)
  +\frac{\alpha}{1-\alpha}\log\alpha
  +\log(1-\alpha)-\log4.
\]
Here $t\ge k/2\ge128$, so \cref{fe256:lem:loss} applies.
Also, $\log\alpha\ge-(1-\alpha)/\alpha$ and
$1-\alpha=d/k\ge1/k$. Hence
\[
 \frac{f(3/4)}{1-\alpha}
 >\frac45\sqrt{k/2}-1-\log(4k)=:L(k).
\]
This lower bound increases for real $k\ge256$, since
\[
 L'(k)=\frac{2}{5\sqrt{2k}}-\frac1k>0.
\]
At $k=256$, direct calculation gives
\[
 L(256)>0.
\]
Thus $f(3/4)>0$. Concavity and $f(0)\ge0$ now imply
$f(p)>0$ for every $0<p\le3/4$.
On the density range remaining after Step~1, we therefore have
$I_{\FJR}^{(t,\beta)}(p)>H>I_{\JR}(p)$, completing the proof.
\end{proof}

\begin{proposition}[Large alternatives on the remaining prefix]
\label{fe256:prop:large-dense}
For $k\ge256$, $M\ge3$, $k/2\le t<k$, $2\le\beta\le t$,
and $3/4\le p\le p_+^{\mathrm{FE}}(k,M)$, $r=\min(k,M)$,
\[
 D(t/k\|\eta_{\FJR}^{(t,\beta)}(p))>-\log\overline Q_*(k,r;p).
\]
\end{proposition}
\begin{proof}
\emph{Step 1: bound the rate gap using the partial-to-full comparison.}
Put $s=\min(t,M)$ and $Q=\overline Q_*(k,r;p)$.
Since $3/4\le p\le p_+^{\mathrm{FE}}(k,M)<1-1/k$, we have
$1/k<\FEeps\le1/4$.
Thus \cref{an128:lem:floor} gives
\[
 Q>\frac r{5k}\ge\frac s{5k}.
\]
By \eqref{few:eq:KLtools},
\[
 I_{\FJR}^{(t,\beta)}(p)
 \ge-\alpha\log\eta_{\FJR}^{(t,\beta)}(p)-h(\alpha).
\]
Adding $\log Q$ and regrouping gives
\[
 \begin{aligned}
 I_{\FJR}^{(t,\beta)}(p)+\log Q
 &\ge-\alpha\log\eta_{\FJR}^{(t,\beta)}(p)
      +\log Q-h(\alpha)\\
 &=-\alpha\log\frac{\eta_{\FJR}^{(t,\beta)}(p)}Q
      +(1-\alpha)\log Q-h(\alpha).
 \end{aligned}
\]
Apply \cref{few:thm:partialratio} to the probability ratio and
multiply by $k/d>0$. We obtain
\[
 \begin{aligned}
 &\frac{k}{d}\left[I_{\FJR}^{(t,\beta)}(p)+\log Q\right]\\
 &\quad>t\Lambda_s(p)
   -\frac{t}{d}\log\frac{k(k-1)}{t(t-1)}
   -\frac{k}{d}h(\alpha)-\log\frac{5k}{s}.
 \end{aligned}
\]
Our goal is to show that this normalized rate gap is positive.

\emph{Step 2: reduce the bound to a function of the size fraction.}
The combinatorial factor satisfies
\[
 \begin{aligned}
 \log\frac{k(k-1)}{t(t-1)}
 &=2\log(k/t)+\int_t^k\frac{dy}{y(y-1)}\\
 &\le2\log(k/t)+\frac{d}{t(t-1)}.
 \end{aligned}
\]
Substituting and expanding $h(\alpha)$ shows that the
normalized rate gap is strictly greater than
\[
 t\Lambda_s(p)+\frac{3t}{d}\log\alpha+\log(1-\alpha)
 -\log(5k/s)-\frac1{t-1}.
\]
Since $3\le s\le t$ and $t\ge128$, the monotonicity in
\cref{fe256:lem:loss} gives
\[
 t\Lambda_s(p)+\log s\ge t\Lambda_t(p)+\log t.
\]
Also, $\log\alpha\ge-(1-\alpha)/\alpha$ implies
$(3t/d)\log\alpha\ge-3$.
Applying the lower bound for $\Lambda_t$ in the same lemma,
we conclude that the normalized rate gap exceeds
\begin{equation}\label{fe256:eq:Phi}
 \Phi_k(\alpha):=\frac45\sqrt{k\alpha}
   +\log\alpha+\log(1-\alpha)-3-\log5-\frac1{k\alpha-1}.
\end{equation}
Each nonconstant summand is concave on
$[1/2,1-1/k]$, so $\Phi_k$ is concave there.
It remains to check the two endpoints.

\emph{Step 3: verify positivity at both endpoints.}
At the left endpoint,
\[
 \Phi_k(1/2)
 =\frac45\sqrt{k/2}-\log20-3-\frac1{k/2-1}.
\]
This expression increases with $k$.
At $k=256$, direct calculation gives
\[
 \Phi_{256}(1/2)
 >\frac{269}{100}>0.
\]
At the right endpoint, $\log(1-1/k)>-1/(k-1)$ gives
\[
 \Phi_k(1-1/k)>T(k):=
 \frac45\sqrt{k-1}-\log(5k)-3-\frac1{k-1}-\frac1{k-2}.
\]
This lower bound also increases for $k\ge256$, because
\[
 T'(k)=\frac{2}{5\sqrt{k-1}}-\frac1k
       +\frac1{(k-1)^2}+\frac1{(k-2)^2}>0.
\]
At $k=256$, 
\[
 T(256)>\frac{169}{100}>0.
\]

Concavity now gives $\Phi_k(\alpha)>0$ for every allowed
$\alpha=t/k$. Steps~1 and~2 therefore imply
$I_{\FJR}^{(t,\beta)}(p)+\log Q>0$, proving the proposition.
\end{proof}

\FEsubsection{Assembly and finite completion}
\label{few:sec:absolute}\label{few:cert:absolute}
\begin{theorem}[Analytical partial-size exclusion above the cutoff]
\label{few:thm:absolute}
For $k\ge256$, $M\ge3$, and $0<p\le p_+^{\mathrm{FE}}(k,M)$,
condition \eqref{few:eq:P} holds for every $2\le\beta\le t<k$.
\end{theorem}
\begin{proof}
\Cref{an128:thm:size2} covers $t=2$.
For $3\le t\le k/2$, \cref{fe256:prop:small} gives
\[
 I_{\FJR}^{(t,\beta)}(p)>I_{\JR}(p)
 \qquad(0<p<1).
\]
For $k/2\le t<k$, the two remaining propositions give
\[
 \begin{aligned}
 I_{\FJR}^{(t,\beta)}(p)&>I_{\JR}(p)
 &&(0<p\le3/4),\\
 I_{\FJR}^{(t,\beta)}(p)&>-\log\overline Q_*(k,r;p)
 &&(3/4\le p\le p_+^{\mathrm{FE}}(k,M)),
 \end{aligned}
\]
by \cref{fe256:prop:large-low,fe256:prop:large-dense},
respectively, where $r=\min(k,M)$.
Here $p_+^{\mathrm{FE}}(k,M)>3/4$ by
\cref{lem:fe-terminal-comparison}.
\end{proof}

\begin{lemma}[Finite completion\ \certificatebadge]\label[lemma]{few:cert:finite}
For $(k,r)\in\mathcal S_{\mathrm{FE}}$ with $8\le k\le255$, every actual $M$ with
$\min(k,M)=r$, and every $0<p<1$, the rate inequality in
\eqref{few:eq:P} holds for all $2\le\beta\le t<k$.
\end{lemma}
\begin{proof}
Fix $(k,r)\in\mathcal S_{\mathrm{FE}}$ with $8\le k\le255$.
The size-two comparison follows from \cref{an128:thm:size2}.
For every remaining size and level, \cref{few:lem:JR} gives
\[
 I_{\FJR}^{(t,\beta)}(p)>I_{\JR}(p)
 \qquad(0<p\le1/(k+1)),
\]
which implies \eqref{few:eq:P} on this sparse interval.
The range $p>1/(k+1)$ is covered in \cref{feedit:finite-exclusion}.
\end{proof}

\begin{theorem}[Partial-size bridge on the candidate domain]
\label{fewnew:thm:partial-all}
For every $(k,\min(k,M))\in\mathcal S_{\mathrm{FE}}$ and $0<p\le p_+^{\mathrm{FE}}(k,M)$,
condition \eqref{few:eq:P} holds.
\end{theorem}
\begin{proof}
Combining \cref{few:thm:absolute,few:cert:finite} completes the proof.
\end{proof}

\renewcommand{\FEsubsection}{\subsubsection}

\FEsubsection{The full-size EJR/JR crossing precedes the F/E comparison density}
\label{fewnew:sec:terminal-new}\label{support:sec:terminal}
Fix $k\ge3$ and $M\ge2$, and put $r=\min(k,M)$.
For $(k,r)\in\mathcal S_{\mathrm{FE}}$, we show that
\[
 p_{\mathrm{full}}^{\EJR}(k,M)<p_+^{\mathrm{FE}}(k,M).
\]
By \cref{lem:eb-full-crossing}, the full-size EJR/JR gap is
negative exactly above $p_{\mathrm{full}}^{\EJR}$.
Thus the required ordering is equivalent to proving that this
gap is negative at $p_+^{\mathrm{FE}}$.

Recall the qualifying probabilities
\[
 \eta_{\EJR}^{(k)}(p)=p^k(1-p^r),\qquad
 \eta_{\JR}(p)=p(1-p)^k.
\]
A full-size EJR mechanism requires every voter to qualify, so
$I_{\EJR}^{(k)}(p)=-\log\eta_{\EJR}^{(k)}(p)$.
We use the full-size EJR/JR gap from \eqref{eq:eb-full-gap},
restated here as
\begin{equation}\label{eq:fe-terminal-rate-gap}
 g_{\EJR}^{(k)}(p)
 :=I_{\EJR}^{(k)}(p)-I_{\JR}(p),\qquad
 I_{\JR}(p)=D(1/k\|\eta_{\JR}(p)).
\end{equation}
We therefore prove, for every $(k,r)\in\mathcal S_{\mathrm{FE}}$,
\begin{equation}\label{fewnew:eq:root-JR}
 g_{\EJR}^{(k)}\!\left(p_+^{\mathrm{FE}}(k,M)\right)<0.
\end{equation}

\FEsubsubsection{An upper bound for the full-size EJR/JR gap.}

The next lemma bounds the gap $g_{\EJR}^{(k)}$ from
\eqref{eq:fe-terminal-rate-gap} at $p_+^{\mathrm{FE}}(k,M)$.

\begin{lemma}[An upper bound for the full-size EJR/JR gap]
\label[lemma]{fewnew:lem:root-upper-gap}
Fix integers $k\ge3$ and $M\ge2$, and put $r=\min(k,M)$.
Let $z_{k,r}$ be the positive root in \eqref{fer:eq:rootz}:
\[
 z_{k,r}
 =\frac{1-p_+^{\mathrm{FE}}(k,M)}{p_+^{\mathrm{FE}}(k,M)}.
\]
Then
\begin{equation}\label{fewnew:eq:root-upper-gap}
 g_{\EJR}^{(k)}(p_+^{\mathrm{FE}}(k,M))
 <h(1/k)+\left(k+\frac{r-1}{2}-\frac1k\right)\log(1+z_{k,r})-\log r,
\end{equation}
where $h$ is the binary entropy from \eqref{eq:fe-support-entropy}:
\[
 h(a)=-a\log a-(1-a)\log(1-a),
 \qquad 0\log0:=0.
\]
\end{lemma}
\begin{proof}
Put $p=p_+^{\mathrm{FE}}(k,M)=(1+z_{k,r})^{-1}$, and $y=\log(1+z_{k,r})=-\log p$.
Expanding $I_{\JR}=D(1/k\|\eta_{\JR})$ and factoring
$1-p^r=(1-p)(1+p+\cdots+p^{r-1})$ gives
\begin{align*}
 g_{\EJR}^{(k)}(p)
 ={}&h(1/k)+(k-1/k)y-\log(1+p+\cdots+p^{r-1})\\
 &+(1-1/k)\log(1-\eta_{\JR}).
\end{align*}
The arithmetic--geometric mean inequality gives
$1+p+\cdots+p^{r-1}\ge r p^{(r-1)/2}$.
After taking logarithms, this gives
\[
 -\log(1+p+\cdots+p^{r-1})
 \le-\log r+\frac{r-1}{2}y.
\]
Hence,
\[
\begin{aligned}
 g_{\EJR}^{(k)}(p)
 &\le h(1/k)
   +\left(k+\frac{r-1}{2}-\frac1k\right)y-\log r
   +(1-1/k)\log(1-\eta_{\JR})\\
 &<h(1/k)
   +\left(k+\frac{r-1}{2}-\frac1k\right)y-\log r.
\end{aligned}
\]
The last inequality is strict because $0<\eta_{\JR}<1$.
Substituting $y=\log(1+z_{k,r})$ proves
\eqref{fewnew:eq:root-upper-gap}.
\end{proof}

\FEsubsubsection{Negativity above the cutoff.}
We first show that the upper bound is negative for every
$k\ge256$ and $3\le r\le k$.

\begin{lemma}[A negative gap bound above the cutoff]
\label[lemma]{feG4:lem:terminal-tail}
For every $k\ge256$ and $3\le r\le k$, the upper bound in
\eqref{fewnew:eq:root-upper-gap} is strictly negative.
\end{lemma}
\begin{proof}
With $k \ge 256$, \[
 h(1/k)\le h(1/256)
 <\frac{1+\log256}{256}<\frac{33}{1280}.
\]

\emph{Case 1: $3\le r\le8$.}
For the root equation \eqref{fer:eq:rootz}, define
\[
 P_{k,r}(z):=k\bigl((1+z)^r-1\bigr)-r-r^2z.
\]
Then $P_{k,r}(z_{k,r})=0$, and expansion gives
\[
 P_{k,r}(z)=-r+r(k-r)z
            +k\sum_{v=2}^{r}\binom rv z^v.
\]
At $z=1/(k-r)$ its constant and linear terms cancel and its remaining terms are positive. Strict increase of $P_{k,r}$ therefore gives $z_{k,r}<1/(k-r)$. Using $\log(1+z)<z$, the upper bound in
\eqref{fewnew:eq:root-upper-gap} is less than
\[
 h(1/k)+1+\frac{3r-1}{2(k-r)}-\log r.
\]
Since $k-r\ge248$, $3r-1\le23$, and
$\log r\ge\log3>109/100$, this expression satisfies
\[
 \begin{aligned}
 h(1/k)+1+\frac{3r-1}{2(k-r)}-\log r
 &<\frac{33}{1280}+\frac{23}{496}-\frac9{100}\\
 &=-\frac{3541}{198400}<0.
 \end{aligned}
\]

\emph{Case 2: $r\ge9$.}
By \cref{fer:lem:rootbounds}, $z_{k,r}<4/(3k)$.
Since $r\le k$ and $\log(1+z)<z$,
\[
 \left(k+\frac{r-1}{2}-\frac1k\right)\log(1+z_{k,r})
 <\frac{3k}{2}\frac4{3k}=2.
\]
Using also $\log r\ge\log9$, the upper bound is less than
\[
 \frac{33}{1280}+2-\log9
 <\frac{33}{1280}+2-\frac{109}{50}
 =-\frac{987}{6400}<0.
\]
\end{proof}

\FEsubsubsection{Negativity below the cutoff.}
The remaining candidate pairs have $8\le k\le255$.

\begin{lemma}[A negative gap bound below the cutoff\ \certificatebadge]
\label[lemma]{feG4:cert:terminal-finite}
For every $(k,r)\in\mathcal S_{\mathrm{FE}}$ with $8\le k\le255$,
the upper bound in \eqref{fewnew:eq:root-upper-gap} is strictly negative.
\end{lemma}
\begin{proof}
\Cref{feG4:sec:terminal-certificates} establishes the results.
\end{proof}

\begin{theorem}[The full-size EJR/JR crossing precedes the F/E comparison density]
\label{fewnew:lem:terminal-JR}
For every $k,M$ with $(k,\min(k,M))\in\mathcal S_{\mathrm{FE}}$,
\begin{equation}\label{eq:fe-ejr-full-root-order}
 p_{\mathrm{full}}^{\EJR}(k,M)<p_+^{\mathrm{FE}}(k,M).
\end{equation}
Equivalently, the full-size EJR rate at the F/E comparison
density is strictly below JR:
\[
 I_{\EJR}^{(k)}\!\left(p_+^{\mathrm{FE}}(k,M)\right)
 <I_{\JR}\!\left(p_+^{\mathrm{FE}}(k,M)\right).
\]
\end{theorem}
\begin{proof}
Apply \cref{feG4:cert:terminal-finite} for $8\le k\le255$ and
\cref{feG4:lem:terminal-tail} for $k\ge256$.
These ranges exhaust $\mathcal S_{\mathrm{FE}}$.
In both cases
\cref{fewnew:lem:root-upper-gap} gives
$g_{\EJR}^{(k)}(p_+^{\mathrm{FE}})<0$, as required in
\eqref{fewnew:eq:root-JR}.
By the gap signs in \cref{lem:eb-full-crossing}, this means
$p_+^{\mathrm{FE}}>p_{\mathrm{full}}^{\EJR}$, proving
\eqref{eq:fe-ejr-full-root-order} and the equivalent rate inequality.
\end{proof}

\FEsubsection{Separation on the separable domain}
\begin{lemma}[Every pair in the separable domain admits separation]
\label{lem:fe-separation-on-domain}
For every $(k, M)$ such that 
$(k,\min(k,M))\in\mathcal S_{\mathrm{FE}}$, there is a
$\rho\in(0,p_+^{\mathrm{FE}}(k,M))$ such that
\[
 I_{\FJR}^{(k,k-1)}(p)<I_{\EJR}(p)
 \qquad\bigl(p_+^{\mathrm{FE}}(k,M)-\rho<p<p_+^{\mathrm{FE}}(k,M)\bigr).
\]
Consequently, FJR and EJR are not RRE at any fixed density
in this nonempty interval.
\end{lemma}
\begin{proof}
Evaluate at $p=p_+^{\mathrm{FE}}(k,M)$.
By \eqref{eq:fe-upper-full-tie}, $Q_*(p)=\eta_{\EJR}^{(k)}(p)$,
so $-\log Q_*(p)=I_{\EJR}^{(k)}(p)$.
The terminal comparison in \cref{fewnew:lem:terminal-JR} gives
\[
 I_{\EJR}^{(k)}(p)<I_{\JR}(p).
\]
By \cref{few:lem:level-one-maximum}, including level one does
not change the minimum of the full-size and JR rates.
Hence the partial-size bridge in \cref{fewnew:thm:partial-all},
applied at the shared level $\beta=t$, gives
\[
 I_{\EJR}^{(t)}(p)
 >\min\{I_{\JR}(p),-\log Q_*(p)\}
 =I_{\EJR}^{(k)}(p)
 \qquad(2\le t<k).
\]
These are precisely the hypotheses of
\cref{lem:fe-separation-criterion}, which proves the assertion.
\end{proof}

\FEsubsection{No separation in the remaining dimensions}
For $k=3$ and $M\ge3$, the only reduced extra size and level
are $(t,\beta)=(3,2)$. The following comparison settles this
case at every density.

\begin{proposition}[All-density agreement for three-member committees]
\label[proposition]{an128:prop:k3}
Fix $k=3$, $M\ge3$, and $0<p<1$.
The only reduced extra size and level are $(t,\beta)=(3,2)$.
Their rate satisfies
\[
 I_{\FJR}^{(3,2)}(p)
 =-\log\eta_{\FJR}^{(3,2)}(p)
 >I_{\JR}(p)+\frac13\log\frac{1323}{256}>I_{\JR}(p).
\]
\end{proposition}
\begin{proof}

Since three outsiders are available, the reduced size-three
alternative is disjoint from the committee. Its qualifying
probability satisfies
\[
 \eta_{\FJR}^{(3,2)}(p)
 =[p(1-p)]^2\{3+4p(1-p)\}
 \le p(1-p).
\]
This mechanism requires all voters to qualify, so
\[
 I_{\FJR}^{(3,2)}(p)
 =-\log\eta_{\FJR}^{(3,2)}(p)
 \ge-\log[p(1-p)].
\]
Using $\eta_{\JR}=p(1-p)^3<1/8$, we obtain
\[
 e^{3(-\log[p(1-p)]-I_{\JR})}
 =\frac{27(1-\eta_{\JR})^2}{4p^2}
 >\frac{1323}{256}>1.
\]
Taking logarithms proves the stated gap.
By \cref{lem:fe-mechanism-reduction-support}, size-three
alternatives containing only one or two outsiders have
strictly smaller qualifying probabilities and hence larger rates.
\end{proof}

For $k\ge4$ and $M\ge3$, the reduced pairs outside
$\mathcal S_{\mathrm{FE}}$ are exactly the following 107 pairs:
\begin{equation}\label{fewnew:eq:nonsep-domain}
 \begin{array}{c|ccccc}
 r&3&4&5&6&7\\\hline
 k&4\le k \le 79&4\le k \le 19&5\le k \le 12&6\le k \le 10&7\le k \le 8.
 \end{array}
\end{equation}
The sparse comparison in \cref{few:lem:JR} and the dense
comparison \eqref{eq:fe-above-upper-gap} in \cref{lem:fe-terminal-comparison} already cover $p\le1/(k+1)$ and $p\ge1-1/k$, respectively.
It remains to compare the rates on the closed interval between them.

\begin{lemma}[Extra rates exceed EJR in the 107 remaining pairs~\certificatebadge]
\label[lemma]{fewnew:cert:nonsep}
Fix a pair $(k,r)$ in \eqref{fewnew:eq:nonsep-domain} and any
actual outsider count $M$ with $\min(k,M)=r$.
For every reduced extra size and level $2\le\beta<t\le k$
and every $1/(k+1)\le p\le1-1/k$,
\[
 I_{\FJR}^{(t,\beta)}(p)
 >\min\{I_{\JR}(p),I_{\EJR}^{(k)}(p)\}
 \ge I_{\EJR}(p).
\]
\end{lemma}
\begin{proof}
\Cref{feedit:nonseparation} establishes these results.

\end{proof}

\subsection{The unique full-size/JR crossing}
This subsection supplements \cref{lem:fe-full-crossing}.
Recall the full-size/JR gap
$g_{\mathrm{full}}^{\mathrm{FE}}$ from
\eqref{eq:fe-full-rate-gap}.
Here, we define
\begin{equation}\label{fedef:eq:full-rate-gap}
 \overline G(p):=-\log\overline Q_*(k,r;p)-I_{\JR}(p).
\end{equation}
By \eqref{few:eq:barred-dense-equivalence},
$\overline Q_*=Q_*$ for $p>1/2$, so
\[
 \overline G(p)=g_{\mathrm{full}}^{\mathrm{FE}}(p)
 \qquad(p>1/2).\]

\FEsubsection{Derivative bounds at a maximizing level}
A deficit $\ell$ is \emph{active} when $\eta_{\FJR}^{(k,k-\ell)}=\overline Q_*$. 

\begin{lemma}[Active-level derivatives under a kernel bound]
\label[lemma]{fe256:lem:active-derivative}
Suppose, for $0<\FEeps\le1/4$ and $0\le v<r$,
\begin{equation}\label{few:eq:kernel}
 Z_v:=\frac{(r-v)\FEeps f_v^2}{p h_v}\le1-\kappa\FEeps.
\end{equation}
Then every active deficit $\ell$ satisfies
\begin{equation}\label{few:eq:active-probability-derivative}
 \frac{\bigl(\eta_{\FJR}^{(k,k-\ell)}\bigr)'}{\eta_{\FJR}^{(k,k-\ell)}}\le\frac1\FEeps-\kappa,
 \qquad (\log(\eta_{\FJR}^{(k,k-\ell)}/\FEeps))'\le-\kappa.
\end{equation}
For $k\ge4$ its gap satisfies
\begin{equation}\label{few:eq:active-gap-derivative}
 (-\log \eta_{\FJR}^{(k,k-\ell)}-I_{\JR})'\ge\kappa-2/k.
\end{equation}
Primes denote derivatives with respect to $\FEeps=1-p$.
\end{lemma}
\begin{proof}
\emph{Step 1: bound the derivative of an active probability.}
At an active deficit $\ell$, the probability
$Q_{k,r,\ell}=\eta_{\FJR}^{(k,k-\ell)}$ attains the full-size
maximum. In particular,
\[
 Q_{k,r,\ell-1}\le Q_{k,r,\ell}.
\]
The recurrence \eqref{few:eq:rec} therefore gives
\[
 pQ_{k,r,\ell}'
 =(k-\ell)(Q_{k,r,\ell-1}-Q_{k,r,\ell})+S_\ell
 \le S_\ell.
\]
Using the definition of $Z_v$ and the assumed kernel bound,
we obtain
\[
 \begin{aligned}
 S_\ell
 &=\sum_v(r-v)B_{\ell-v}f_v^2\\
 &=\frac p{\FEeps}\sum_v B_{\ell-v}h_vZ_v\\
 &\le\frac p{\FEeps}(1-\kappa\FEeps)
       \sum_v B_{\ell-v}h_v\\
 &=p\left(\frac1{\FEeps}-\kappa\right)Q_{k,r,\ell}.
 \end{aligned}
\]
Dividing by $pQ_{k,r,\ell}>0$ yields
\[
 \frac{\bigl(\eta_{\FJR}^{(k,k-\ell)}\bigr)'}
      {\eta_{\FJR}^{(k,k-\ell)}}
 \le\frac1{\FEeps}-\kappa.
\]
Subtracting $1/\FEeps$ gives the equivalent logarithmic
inequality in \eqref{few:eq:active-probability-derivative}.

\emph{Step 2: bound the JR derivative.}
Assume now that $k\ge4$.
Differentiating the exact JR rate with respect to
$\FEeps$, with $p=1-\FEeps$, gives
\begin{equation}\label{fedef:eq:jr-failure-derivative}
 \begin{aligned}
 I_{\JR}'&=-\frac1{\FEeps}+T_\FEeps,\\
 T_\FEeps
 &:=\frac1{kp}
   +\left(1-\frac1k\right)
      \frac{\eta_{\JR}'}{1-\eta_{\JR}},
 \qquad \eta_{\JR}=p\FEeps^k.
 \end{aligned}
\end{equation}
Here
\[
 \eta_{\JR}'=\FEeps^{k-1}(kp-\FEeps)>0,
\]
so $T_\FEeps>0$.
For an upper bound, use
\[
 p\ge\frac34,\qquad
 \eta_{\JR}\le\FEeps^k\le4^{-k}<\frac14,\qquad
 \eta_{\JR}'\le k\FEeps^{k-1}\le k4^{-(k-1)}.
\]
Substitution gives
\[
 T_\FEeps
 \le\frac4{3k}+\frac{4k}{3}4^{-(k-1)}
 <\frac2k.
\]
The final inequality is equivalent to $2k^2<4^{k-1}$.
It holds at $k=4$ and persists as $k$ increases, because
\[
 \frac{2(k+1)^2}{2k^2}
 =\left(\frac{k+1}{k}\right)^2<4.
\]

\emph{Step 3: compare the derivatives of the two rates.}
Combining Step~1 with
\eqref{fedef:eq:jr-failure-derivative}, we conclude that
\[
 \begin{aligned}
 \bigl(-\log\eta_{\FJR}^{(k,k-\ell)}-I_{\JR}\bigr)'
 &=-\frac{\bigl(\eta_{\FJR}^{(k,k-\ell)}\bigr)'}
          {\eta_{\FJR}^{(k,k-\ell)}}-I_{\JR}'\\
 &\ge-\left(\frac1{\FEeps}-\kappa\right)
       +\frac1{\FEeps}-T_\FEeps\\
 &=\kappa-T_\FEeps
 >\kappa-\frac2k.
 \end{aligned}
\]
This proves \eqref{few:eq:active-gap-derivative}.
\end{proof}

\FEsubsection{The rate signs before proving uniqueness}
We compare the smallest full-size FJR rate with JR through
$\overline G(p)=-\log\overline Q_*(k,r;p)-I_{\JR}(p)$,
as defined in \eqref{fedef:eq:full-rate-gap}.

\begin{lemma}[The two signs of the full-size/JR rate gap]
\label[lemma]{fewstage:lem:endpoint-signs}
Fix integers $k\ge8$ and $3\le r\le k$.
Then
\[
 \overline G(p)>0\quad(0<p\le3/4),\qquad
 \lim_{p\uparrow1}\overline G(p)=h(1/k)-\log r<0.
\]
The same conclusions hold for $-\log Q_*(p)-I_{\JR}(p)$, where
$Q_*$ excludes level one.
Thus a full-size/JR rate crossing exists in $(3/4,1)$.
\end{lemma}
\begin{proof}
\emph{Step 1: prove positivity for $p\le3/4$.}
For $p\le1/(k+1)$, sparse safety in \cref{few:lem:JR}
puts every full-size rate strictly above JR.
For $1/(k+1)<p\le3/4$, \cref{few:lem:mono,few:lem:JR} give
\[
 -\log\overline Q_*\ge\log4,
 \qquad I_{\JR}<-\log(1-p)\le\log4.
\]
Hence $\overline G>0$ throughout this range as well.

\emph{Step 2: compute the limiting gap as $p\uparrow1$.}
Write $\FEeps=1-p$.
The full-size convolution \eqref{few:eq:fullconv} gives, for fixed $k,r$,
\[
 \frac{\eta_{\EJR}^{(k)}}{\FEeps}\longrightarrow r,
 \qquad \eta_{\FJR}^{(k,k-\ell)}=O(\FEeps^{\ell+1})\quad(\ell\ge1).
\]
Thus $\overline Q_*/\FEeps\to r$.
Expanding $I_{\JR}=D(1/k\|p\FEeps^k)$ also gives
$e^{-I_{\JR}}/\FEeps\to e^{h(1/k)}$.
Therefore
\[
 \overline G=\log\frac{e^{-I_{\JR}}}{\overline Q_*}
 \longrightarrow h(1/k)-\log r<0,
\]
since $h(1/k)\le\log2<\log r$.

For $p>1/2$, \cref{few:lem:level-one-maximum} gives
$\overline Q_*=Q_*$, so their dense-range gaps agree.
At smaller densities, $Q_*\le\overline Q_*$ preserves the
positive gap from Step~1.
Both gaps are continuous, so the opposite signs imply a zero
in $(3/4,1)$.
\end{proof}

\FEsubsection{Analytical reductions for the kernel bound}
\label{app:fe-kernel-reductions}
We establish the analytical estimates used to prove the second
kernel margin in \cref{few:lem:univkernel}.
Recall $\FEeps=1-p$, the binomial probabilities $f_v,F_v$ and
$h_v=F_v(1-F_v)$ from \eqref{fedef:eq:full-kernels}, and
\[
 Z_v=\frac{(r-v)\FEeps f_v^2}{p h_v}
\]
from \eqref{few:eq:kernel}.

\begin{lemma}[A kernel bound for small failure means]
\label{cc:fe3-small-mean}
For integers $r\ge3$, $0\le v<r$, and $0<\FEeps\le1/(r+1)$,
\begin{equation}\label{fewnew:eq:smallmean}
 Z_v<1-(r-1)\FEeps/6.
\end{equation}
\end{lemma}
\begin{proof}
Put $z=\FEeps/p$ and $w=rz\le1$. We consider the three possible
ranges of the cut index $v$.
For $v=0$,
\[
 Z_0=\frac{rp^{r-1}}{1+p+\cdots+p^{r-1}},\qquad
 1-Z_0\ge\frac{r-1}{2}\FEeps p^{r-2}>\frac{r-1}{6}\FEeps.
\]
The last inequality follows from
$(r/(r+1))^{r-2}>e^{-1}>1/3$, using
$\log(1+1/r)<1/r$ and $e<3$.
For $v=1$, retaining $f_2+f_3$ above the cut and $f_0+f_1$ below it gives
\[
 Z_1\le\frac{2rz}{(1+rz)(1+(r-2)z/3)}\le\frac{3r}{4r-2}.
\]
To justify the endpoint and its strict margin, write
$\gamma=(r-2)/(3r)$. The rational form is
$2w/[(1+w)(1+\gamma w)]$; its derivative has the sign of
$1-\gamma w^2>0$ for $0\le w\le1$. Thus substituting $w=1$
indeed gives an upper bound throughout the small-mean interval.
Its deficit at that endpoint exceeds $(r-1)/[6(r+1)]$: after clearing
the positive denominators, the difference has numerator
\[
 6(r+1)(r-2)-(4r-2)(r-1)=2(r^2-7)>0\qquad(r\ge3).
\]
Since $\FEeps\le1/(r+1)$, this proves the required cut-one margin.
For $v\ge2$, retaining $f_{v+1}$ above and $f_0+f_1$ below gives
\[
 Z_v\le\frac{(v+1)\binom rv z^v}{1+rz}
 \le\frac{(v+1)w^v}{v!(1+w)}
 \le\frac{v+1}{2v!}\le\frac34.
\]
Since $(r-1)\FEeps/6<1/6$, this proves
\eqref{fewnew:eq:smallmean} for these cuts as well.
For cuts $v\ge2$, the intermediate function $w^v/(1+w)$
is increasing on $[0,1]$, and $(v+1)/(2v!)$ decreases from
its value at $v=2$. These monotonicities justify the bounds for
every $v\ge2$.
\end{proof}

For $r\ge21$, $(r-1)/6>1/10$. Hence
\cref{cc:fe3-small-mean} gives $Z_v<1-\FEeps/10$ throughout
$0<\FEeps\le1/(r+1)$.
It remains to treat $r\ge21$, $0\le v<r$, and
$1/(r+1)\le\FEeps\le1/4$.

\begin{lemma}[Uniform bounds on normalized binomial parameters]
\label{lem:fe-kernel-normalization}
Fix integers $r\ge21$ and $0\le v<r$, and let
$1/(r+1)\le\FEeps\le1/4$ and $p=1-\FEeps$.
Put $\nu=r-1$ and define
\begin{equation}\label{eq:fe-kernel-normalization}
 \begin{aligned}
 u&=(\nu\FEeps p)^{-1/2},&
 z&=\frac{v-\nu\FEeps}{\sqrt{\nu\FEeps p}},\\
 \alpha&=1/\nu=\FEeps p u^2,&\nu&=r-1.
 \end{aligned}
\end{equation}
Then $\nu\ge20$, $0<\alpha\le1/20$, and
\begin{equation}\label{eq:fe-kernel-normalized-range}
 0<u^2\le\frac{(\nu+2)^2}{\nu(\nu+1)}\le\frac{484}{420}
 <\left(\frac{43}{40}\right)^2.
\end{equation}
\end{lemma}
\begin{proof}
Since $\FEeps\ge1/(\nu+2)$ and
$\FEeps(1-\FEeps)$ increases on $[0,1/2]$,
\[
 \nu\FEeps p
 \ge\frac{\nu(\nu+1)}{(\nu+2)^2}>0.
\]
Taking reciprocals gives the first upper bound on $u^2$.
For real $\nu>0$,
\[
 \frac{d}{d\nu}\frac{(\nu+2)^2}{\nu(\nu+1)}
 =-\frac{(\nu+2)(3\nu+2)}{\nu^2(\nu+1)^2}<0.
\]
Its maximum for $\nu\ge20$ is therefore $484/420$,
which is strictly below $(43/40)^2$.
Finally, $\alpha=1/\nu$ gives $0<\alpha\le1/20$.
\end{proof}

To express the threshold variance in the parameters of
\cref{lem:fe-kernel-normalization}, define the polynomials
\begin{equation}\label{few:eq:Krec}
 H_0=1,\quad H_1=z,\quad
 H_{l+1}=[z-l(1-2\FEeps)u]H_l-l[1-(l-1)\alpha]H_{l-1}
 \quad(l\ge1).
\end{equation}

\begin{lemma}[A finite variance expansion for a binomial threshold]
\label{cc:fe3-variance-expansion}
Fix integers $r\ge21$ and $0\le v<r$, and let
$1/(r+1)\le\FEeps\le1/4$. Use $p=1-\FEeps$, $\nu=r-1$,
and the normalized parameters in \eqref{eq:fe-kernel-normalization}.
Let $H_l$ be the polynomials defined by \eqref{few:eq:Krec}.
Put
\[
 \begin{aligned}
 F_v&=\Prb[\FEBin(r,\FEeps)\le v],&
 h_v&=F_v(1-F_v),\\
 f_\nu(v)&=\Prb[\FEBin(\nu,\FEeps)=v],&
 W_1&=r\FEeps p\,f_\nu(v)^2>0.
 \end{aligned}
\]
Then
\begin{equation}\label{few:eq:Bessel}
 \begin{aligned}
 \frac{h_v}{W_1}
 &=\sum_{l=0}^{\nu}
   \frac{H_l^2}{(l+1)!\prod_{i=0}^{l-1}(1-i/\nu)},\\
 \frac{h_v}{W_1}
 &\ge S_{19}:=\sum_{l=0}^{19}
   \frac{H_l^2}{(l+1)!\prod_{i=0}^{l-1}(1-i\alpha)}
 \ge1+\frac{z^2}{2}.
 \end{aligned}
\end{equation}
Empty products equal one.
\end{lemma}
\begin{proof}
\emph{Step 1: express the variance as a sum of squared coefficients.}
Let $X_1,\ldots,X_r$ be independent Bernoulli$(\FEeps)$
disapproval indicators, and define
\[
 J=\mathbf1_{\{X_1+\cdots+X_r\le v\}},\qquad
 \xi_i=\frac{X_i-\FEeps}{\sqrt{\FEeps p}}.
\]
Then $\FEexpect J=F_v$ and $\FEVar J=h_v$.
For every $U\subseteq[r]$, put
\[
 \xi_U=\prod_{i\in U}\xi_i,\qquad
 \widehat J(U)=\FEexpect[J\xi_U],\qquad \xi_\varnothing=1.
\]
The functions $\xi_U$ form an orthonormal basis.
Indeed, each $\xi_i$ has mean zero and second moment one;
independence gives $\FEexpect[\xi_U^2]=1$ and
$\FEexpect[\xi_U\xi_V]=0$ when $U\ne V$.
Expanding $J$ in this basis and omitting its constant coefficient gives
\begin{equation}\label{eq:fe-threshold-variance-coefficients}
 h_v=\sum_{\varnothing\ne U\subseteq[r]}\widehat J(U)^2.
\end{equation}
We next calculate these coefficients and group them by $|U|$.

\emph{Step 2: calculate a coefficient by conditioning on one indicator.}
Fix a nonempty $U$, choose $i\in U$, and write $|U|=l+1$.
Conditional on the other indicators,
\[
 \FEexpect\!\left[J\xi_i\mid(X_j)_{j\ne i}\right]
 =-\sqrt{\FEeps p}\,
   \mathbf1_{\{\sum_{j\ne i}X_j=v\}}.
\]
To see this, if the other indicators sum to $v$, changing $X_i$
from zero to one changes $J$ from one to zero.
For every other sum, $J$ is constant in $X_i$, so the
conditional expectation vanishes.
Consequently,
\begin{equation}\label{eq:fe-threshold-conditional-coefficient}
 \widehat J(U)
 =-\sqrt{\FEeps p}\,f_\nu(v)\,
 \FEexpect\!\left[
   \prod_{j\in U\setminus\{i\}}\xi_j
   \,\middle|\,\sum_{j\ne i}X_j=v\right].
\end{equation}
For $l=0$, the conditional product is one. Thus every
singleton coefficient is $-\sqrt{\FEeps p}\,f_\nu(v)$,
and the sum of their $r$ squares is exactly $W_1$.

For general $l$, conditioning on $\sum_{j\ne i}X_j=v$
leaves $v$ centered values equal to $p$ and $\nu-v$ equal to
$-\FEeps$, in uniformly random positions.
Define
\[
 G(w)=(1+pw)^v(1-\FEeps w)^{\nu-v},\qquad
 K_l=l![w^l]G(w),
\]
where $[w^l]G(w)$ denotes the coefficient of $w^l$.
This coefficient is the sum of the products over all
$l$-element subsets of those centered values.
There are $\binom\nu l$ such subsets, and symmetry gives
the same conditional expectation for every fixed subset.
Writing $(\nu)_l=\nu(\nu-1)\cdots(\nu-l+1)$ and $(\nu)_0=1$,
we therefore obtain
\[
 \FEexpect\!\left[
 \prod_{j\in U\setminus\{i\}}\xi_j
 \,\middle|\,\sum_{j\ne i}X_j=v\right]
 =\frac{[w^l]G(w)}{\binom\nu l(\FEeps p)^{l/2}}
 =\frac{K_l}{(\nu)_l(\FEeps p)^{l/2}}.
\]
Substitution in \eqref{eq:fe-threshold-conditional-coefficient} gives
\begin{equation}\label{eq:fe-threshold-coefficient}
 \widehat J(U)
 =-\sqrt{\FEeps p}\,f_\nu(v)
   \frac{K_l}{(\nu)_l(\FEeps p)^{l/2}}
 \qquad(|U|=l+1).
\end{equation}

\emph{Step 3: identify $K_l$ with the normalized polynomials $H_l$.}
Differentiating $G$ gives
\[
 [1+(1-2\FEeps)w-\FEeps p w^2]G'(w)
 =[v-\nu\FEeps-\nu\FEeps p w]G(w).
\]
For $1\le l<\nu$, comparing coefficients of $w^l$ and
multiplying by $l!$ yields
\[
 K_{l+1}=[v-\nu\FEeps-l(1-2\FEeps)]K_l
          -l(\nu-l+1)\FEeps pK_{l-1}.
\]
Here $K_0=1$ and $K_1=v-\nu\FEeps=\sqrt{\nu\FEeps p}\,z$.
Dividing the recurrence by $(\nu\FEeps p)^{(l+1)/2}$
gives exactly \eqref{few:eq:Krec}, because
$u=(\nu\FEeps p)^{-1/2}$ and $\alpha=1/\nu$.
The initial values also agree, so
\begin{equation}\label{eq:fe-threshold-normalized-polynomial}
 K_l=(\nu\FEeps p)^{l/2}H_l
 \qquad(0\le l\le\nu).
\end{equation}

\emph{Step 4: sum the coefficients of each size.}
For each $l$, there are $\binom r{l+1}$ subsets $U$ of size
$l+1$, all having the coefficient in
\eqref{eq:fe-threshold-coefficient}.
By \eqref{eq:fe-threshold-variance-coefficients} and the definition
of $W_1$,
\[
 \begin{aligned}
 \frac{h_v}{W_1}
 &=\sum_{l=0}^{\nu}
   \frac{\binom r{l+1}}{r}\,
   \frac{K_l^2}{(\nu)_l^2(\FEeps p)^l}\\
 &=\sum_{l=0}^{\nu}
   \frac{\nu^lH_l^2}{(l+1)!(\nu)_l}\\
 &=\sum_{l=0}^{\nu}
   \frac{H_l^2}{(l+1)!\prod_{i=0}^{l-1}(1-i/\nu)}.
 \end{aligned}
\]
The second equality uses
$\binom r{l+1}/r=(\nu)_l/(l+1)!$ and
\eqref{eq:fe-threshold-normalized-polynomial}.
The third uses
$(\nu)_l=\nu^l\prod_{i=0}^{l-1}(1-i/\nu)$.
This proves the exact expansion.

Every denominator factor is positive and every numerator is a square.
Since $\nu\ge20$, retaining terms $0\le l\le19$ gives $S_{19}$.
Finally, $H_0=1$ and $H_1=z$ make its first two terms
$1$ and $z^2/2$. This proves all of \eqref{few:eq:Bessel}.
\end{proof}

\par\smallskip\noindent\emph{Returning to the target kernel ratio.}\enspace
\Cref{cc:fe3-variance-expansion} bounds $h_v/W_1$ from below.
To turn this into the required upper bound on $Z_v$, use
\begin{equation}\label{few:eq:ZFourier}
 \begin{aligned}
 Z_v&=\frac r{r-v}\frac{W_1}{h_v},\\
 \frac{r-v}{r}
 &=\frac{p(1+\FEeps u^2-z\FEeps u)}{1+\alpha}.
 \end{aligned}
\end{equation}
The first identity follows by substituting
$f_v=rp f_\nu(v)/(r-v)$ into the definition of $Z_v$.
The second follows from the normalization in
\eqref{eq:fe-kernel-normalization}.
Since all factors are positive, the first identity gives
\[
 Z_v<1-\FEeps/10
 \quad\Longleftrightarrow\quad
 (1-\FEeps/10)\frac{r-v}{r}\frac{h_v}{W_1}>1.
\]
For the outer cuts, we use the first two variance terms,
$h_v/W_1\ge1+z^2/2$. It therefore suffices to prove
\begin{equation}\label{eq:fe-kernel-outer-test}
 (1-\FEeps/10)\frac{r-v}{r}(1+z^2/2)>1.
\end{equation}
For the central cuts, we use the stronger bound
$h_v/W_1\ge S_{19}$. Substituting the second identity in
\eqref{few:eq:ZFourier}, the sufficient condition becomes
\begin{equation}\label{eq:fe-kernel-central-test}
 (1-\FEeps/10)p(1+\FEeps u^2-z\FEeps u)S_{19}>1+\alpha.
\end{equation}

\begin{lemma}[The normalized outer cuts satisfy the kernel bound]
\label{cc:fe3-outer-cuts}
Fix integers $r\ge21$ and $0\le v<r$, and let
$1/(r+1)\le\FEeps\le1/4$.
Define $z$ by \eqref{eq:fe-kernel-normalization}.
Whenever $|z|\ge2$,
\begin{equation}\label{eq:fe-outer-cut-bound}
 Z_v<1-\FEeps/10.
\end{equation}
\end{lemma}
\begin{proof}
Put $\nu=r-1$, $\alpha=1/\nu$, and
$\xi=1-v/\nu$. Then
\[
 0\le\xi\le1,\qquad 0<\alpha\le1/20,\qquad
 \frac{r-v}{r}=\frac{\xi+\alpha}{1+\alpha}.
\]
We shall prove the common lower bound
\begin{equation}\label{eq:fe-outer-product-bound}
 (\xi+\alpha)(1+z^2/2)\ge\frac32.
\end{equation}
This is sufficient for \eqref{eq:fe-kernel-outer-test}, because
\[
 \begin{aligned}
 (1-\FEeps/10)\frac{r-v}{r}(1+z^2/2)
 &\ge\frac{39}{40}\frac{3/2}{1+\alpha}\\
 &\ge\frac{39}{40}\frac{3/2}{21/20}
 =\frac{39}{28}>1.
 \end{aligned}
\]
Here $\FEeps\le1/4$ gives $1-\FEeps/10\ge39/40$.
It remains to establish \eqref{eq:fe-outer-product-bound} in
two ranges of $\xi$.

\emph{Case 1: $\xi\ge1/2$.}
The assumption $|z|\ge2$ gives $1+z^2/2\ge3$.
Hence
\[
 (\xi+\alpha)(1+z^2/2)\ge\frac12\cdot3=\frac32.
\]

\emph{Case 2: $0\le\xi<1/2$.}
Using $v/\nu=1-\xi$ in the definition of $z$, we obtain
\[
 z^2=\frac{(1-\xi-\FEeps)^2}{\alpha\FEeps(1-\FEeps)}.
\]
Since $\FEeps\le1/4$,
\[
 1-\xi-\FEeps\ge\frac34-\xi>\frac14,
 \qquad \FEeps(1-\FEeps)\le\frac3{16}.
\]
These bounds give
\[
 z^2\ge\frac{16}{3\alpha}\left(\frac34-\xi\right)^2.
\]
Consequently,
\[
 \begin{aligned}
 (\xi+\alpha)(1+z^2/2)
 &\ge(\xi+\alpha)
       \left[1+\frac8{3\alpha}(3/4-\xi)^2\right]\\
 &=\frac32+\alpha-3\xi+\frac83\xi^2
       +\frac{8\xi}{3\alpha}(3/4-\xi)^2\\
 &\ge\frac32+\alpha-3\xi+\frac83\xi^2
       +\frac{\xi}{6\alpha}\\
 &\ge\frac32+\alpha+\frac{\xi}{3}+\frac83\xi^2
 \ge\frac32.
 \end{aligned}
\]
The bound on the squared term uses $(3/4-\xi)^2\ge1/16$.
Next, $1/(6\alpha)\ge10/3$ gives
$-3\xi+\xi/(6\alpha)\ge\xi/3$.
All the remaining terms are nonnegative.
Thus both cases prove \eqref{eq:fe-outer-product-bound}.
By \eqref{eq:fe-kernel-outer-test}, this proves
\eqref{eq:fe-outer-cut-bound}.
\end{proof}

\FEsubsection{Two kernel margins and one active-level slope}

\begin{lemma}[Uniform kernel margins~\certificatebadge]
\label[lemma]{few:lem:univkernel}
For every integer $r\ge3$, every $0<\FEeps\le1/4$, and every
$0\le v<r$, the ratio in \eqref{few:eq:kernel} satisfies
\begin{equation}\label{fewnew:eq:newkernel}
 Z_v<\begin{cases}
 1-3\FEeps/10,&3\le r\le20,\\
 1-\FEeps/10,&r\ge21.
 \end{cases}
\end{equation}
\end{lemma}
\begin{proof}
\Cref{few:cert:finitekernel} establishes the first bound.
For the second, \cref{cc:fe3-small-mean} covers
$0<\FEeps\le1/(r+1)$.
For the remaining means, \cref{cc:fe3-outer-cuts} covers $|z|\ge2$.
The normalization bound \eqref{eq:fe-kernel-normalized-range}
places all remaining cuts in the constrained central box of
\cref{few:cert:Bessel}.
By \eqref{few:eq:ZFourier} and \cref{cc:fe3-variance-expansion},
its certified inequality gives $Z_v<1-\FEeps/10$ there as well.
The ranges include their common boundaries, so together they
cover every $r\ge21$ and $0<\FEeps\le1/4$.
\end{proof}

\begin{lemma}[Active slopes control the full-size rate gap]
\label[lemma]{fewstage:lem:active-slopes}
Fix $k\ge8$ and $3\le r\le k$. For $0\le\ell<k$, write
\[
 g_\ell(\FEeps)
 =-\log\eta_{\FJR}^{(k,k-\ell)}(1-\FEeps)
  -I_{\JR}(1-\FEeps).
\]
Suppose that, throughout an interval $J\subseteq(0,1/4]$,
every active gap satisfies $g_\ell'(\FEeps)\ge\gamma$
for some constant $\gamma>0$. Then
\[
 \overline G(1-\FEeps_2)-\overline G(1-\FEeps_1)
 \ge\gamma(\FEeps_2-\FEeps_1)
 \qquad(\FEeps_1<\FEeps_2\text{ in }J).
\]
In particular, \cref{few:lem:univkernel,fe256:lem:active-derivative}
give the common bound $\gamma=1/210$ throughout $(0,1/4]$.
\end{lemma}
\begin{proof}
\emph{Step 1: pass from active slopes to the minimum gap.}
By definition,
\[
 \overline G(1-\FEeps)=\min_{0\le\ell<k}g_\ell(\FEeps).
\]
Thus a deficit is active exactly when its gap attains this minimum.

Fix $\FEeps_1<\FEeps_2$ in $J$.
Each gap is continuously differentiable, and hence Lipschitz,
on $[\FEeps_1,\FEeps_2]$.
Their finite minimum is therefore also Lipschitz and absolutely
continuous on this interval.

At any interior point where the minimum is differentiable,
choose an active deficit $\ell$.
The difference
\[
 g_\ell(\FEeps)-\overline G(1-\FEeps)
\]
is nonnegative and vanishes at that point, so its derivative
there is zero. Consequently,
\[
 \frac{d}{d\FEeps}\overline G(1-\FEeps)
 =g_\ell'(\FEeps)\ge\gamma
\]
at almost every point of the interval.
Absolute continuity now allows us to integrate:
\[
 \begin{aligned}
 \overline G(1-\FEeps_2)-\overline G(1-\FEeps_1)
 &=\int_{\FEeps_1}^{\FEeps_2}
   \frac{d}{du}\overline G(1-u)\,du\\
 &\ge\gamma(\FEeps_2-\FEeps_1).
 \end{aligned}
\]
This argument allows ties and changes of active deficit.

\emph{Step 2: obtain a common positive slope.}
By \cref{few:lem:univkernel}, the kernel bound holds with
\[
 \kappa_r=
 \begin{cases}
 3/10,&3\le r\le20,\\
 1/10,&r\ge21.
 \end{cases}
\]
Applying \eqref{few:eq:active-gap-derivative} from
\cref{fe256:lem:active-derivative}, every active gap satisfies
\[
 g_\ell'(\FEeps)\ge\kappa_r-\frac2k.
\]
If $3\le r\le20$, then $k\ge8$ gives
\[
 g_\ell'(\FEeps)\ge\frac3{10}-\frac28
 =\frac1{20}>\frac1{210}.
\]
If $r\ge21$, then $k\ge r\ge21$ gives
\[
 g_\ell'(\FEeps)\ge\frac1{10}-\frac2{21}
 =\frac1{210}.
\]
Thus $\gamma=1/210$ works throughout $(0,1/4]$.
\end{proof}

\begin{proposition}[The full-size/JR gap decreases with approval density]
\label[proposition]{feedit:prop:strong-monotonicity}
For $k\ge8$ and $3\le r\le k$, $-\log Q_*(p)-I_{\JR}(p)$ strictly
decreases on $[3/4,1)$, including through all ties and changes
of maximizing level. In fact, for $3/4\le p_1<p_2<1$,
\[
 [-\log Q_*(p_1)-I_{\JR}(p_1)]-[-\log Q_*(p_2)-I_{\JR}(p_2)]
 \ge(p_2-p_1)/210.
\]
\end{proposition}
\begin{proof}
For $p\ge3/4$, \cref{few:lem:level-one-maximum} gives
$\overline Q_*(p)=Q_*(p)$, so
\[
 \overline G(p)=-\log Q_*(p)-I_{\JR}(p).
\]
Fix $3/4\le p_1<p_2<1$. Then
$0<1-p_2<1-p_1\le1/4$.
Applying \cref{fewstage:lem:active-slopes} with
$\gamma=1/210$ at these two failure probabilities yields
\[
 \overline G(p_1)-\overline G(p_2)
 \ge\frac{(1-p_1)-(1-p_2)}{210}
 =\frac{p_2-p_1}{210}>0.
\]
\end{proof}

\begin{theorem}[A unique full-size/JR rate crossing]
\label{few:thm:full}
Fix integers $k\ge8$ and $M\ge3$, and put $r=\min(k,M)$.
There is a unique density $p_-^{\mathrm{FE}}(k,M)\in(3/4,1)$
satisfying
\[
 -\log Q_*\bigl(p_-^{\mathrm{FE}}(k,M)\bigr)
 =I_{\JR}\bigl(p_-^{\mathrm{FE}}(k,M)\bigr).
\]
Moreover,
\[
 -\log Q_*(p)-I_{\JR}(p)
 \begin{cases}
 >0,&0<p<p_-^{\mathrm{FE}}(k,M),\\
 <0,&p_-^{\mathrm{FE}}(k,M)<p<1.
 \end{cases}
\]
These conclusions hold through ties and changes of maximizing
full-size level. On $\mathcal S_{\mathrm{FE}}$, this crossing
is the lower separation boundary, as established in
\cref{prop:fe-window-cover}.
\end{theorem}
\begin{proof}
The maximum $Q_*(p)$ is a finite maximum of positive continuous
qualifying probabilities. Hence the gap
$-\log Q_*(p)-I_{\JR}(p)$ is continuous on $(0,1)$.

By \cref{fewstage:lem:endpoint-signs}, the gap is strictly
positive on $(0,3/4]$ and strictly negative sufficiently close
to one. The intermediate value theorem therefore gives a zero
$p_-^{\mathrm{FE}}(k,M)\in(3/4,1)$.

By \cref{feedit:prop:strong-monotonicity}, the gap strictly
decreases on $[3/4,1)$, including through ties and changes of
maximizing level. Its zero is therefore unique, with positive
gap before it and negative gap after it. Together with positivity
on $(0,3/4]$, this proves the asserted signs throughout $(0,1)$.
\end{proof}

\subsection{The first-order boundary scales}
This subsection supplements \cref{prop:fjr-ejr-threshold-scale}.

Write
\begin{equation}\label{fedef:eq:poisson-maximum}
 \pi_j(\lambda)=e^{-\lambda}\frac{\lambda^j}{j!}
 \quad(j\ge0),\qquad
 P_*(\lambda)=\max_{j\ge1}\pi_j(\lambda).
\end{equation}
Thus $P_*(\lambda)$ is the largest Poisson probability among
positive counts.

\begin{lemma}[The Poisson crossing constant]
\label[lemma]{fewnew:lem:poisson-constant}
Fix an integer $r\ge3$.
There is a unique $\lambda_r>\log r$ satisfying
$rP_*(\lambda_r)=1$. This is the constant in
\eqref{eq:fjr-ejr-poisson-constant} with $M=r$.
Moreover, there are constants $\delta_r,\nu_r>0$ such that
\begin{equation}\label{fedef:eq:poisson-left-stability}
 -\log(rP_*(\lambda))\le-\nu_r(\lambda_r-\lambda)
 \qquad(\lambda_r-\delta_r\le\lambda\le\lambda_r).
\end{equation}
\end{lemma}
\begin{proof}
\emph{Step 1: locate the unique crossing above one.}
The ratio of consecutive Poisson masses is
\[
 \frac{\pi_{j+1}(\lambda)}{\pi_j(\lambda)}
 =\frac{\lambda}{j+1}.
\]
For noninteger $\lambda>1$, the unique maximizing index is
$j=\lfloor\lambda\rfloor$.
At an integer $h>1$, exactly the indices $h-1$ and $h$ tie.
The maximizing masses agree at these integer transitions, so
$P_*$ is continuous on $(1,\infty)$.
Between consecutive integers, its logarithmic derivative is
\[
 \frac{d}{d\lambda}\log P_*(\lambda)=\frac j\lambda-1<0.
\]
Thus $P_*$ is strictly decreasing on $(1,\infty)$.
At $\lambda=\log r>1$, the mass at count one gives
\[
 rP_*(\log r)\ge r\pi_1(\log r)=\log r>1.
\]

We also have $P_*(\lambda)\to0$ as $\lambda\to\infty$.
To see this directly, take $\lambda\ge4$ and put
\[
 j=\lfloor\lambda\rfloor,\qquad
 d=\lfloor\sqrt\lambda/2\rfloor.
\]
For $0\le i\le d$, comparison with the maximizing mass gives
\[
 \begin{aligned}
 \pi_{j-i}(\lambda)
 &=P_*(\lambda)\prod_{b=0}^{i-1}\frac{j-b}{\lambda}\\
 &\ge P_*(\lambda)(1-d/\lambda)^d\\
 &\ge P_*(\lambda)(1-d^2/\lambda)
 \ge\frac34 P_*(\lambda).
 \end{aligned}
\]
These $d+1$ masses sum to at most one, so
\[
 P_*(\lambda)\le\frac4{3(d+1)}\longrightarrow0.
\]
Continuity and strict decrease now give a unique crossing
$\lambda_r>\log r$.

\emph{Step 2: control the gap to the left of the crossing.}
Put $j_0=\lceil\lambda_r\rceil-1$.
Choose $\delta_r>0$ small enough that
$j_0<\lambda_r-\delta_r$ and the same index $j_0$ maximizes
throughout $[\lambda_r-\delta_r,\lambda_r]$.
If $\lambda_r$ is an integer, this is the lower of the two tied
indices at the right endpoint.
On this interval,
\[
 P_*(\lambda)=\pi_{j_0}(\lambda),\qquad
 \frac{d}{d\lambda}[-\log(r\pi_{j_0}(\lambda))]
 =1-\frac{j_0}{\lambda}\ge\nu_r>0
\]
for some constant $\nu_r$.
Since $-\log(rP_*(\lambda_r))=0$, integration gives
\[
 \log(rP_*(\lambda))
 =\int_\lambda^{\lambda_r}\left(1-\frac{j_0}{u}\right)du
 \ge\nu_r(\lambda_r-\lambda),
\]
which is \eqref{fedef:eq:poisson-left-stability}.
\end{proof}

\begin{lemma}[The lower boundary to first order]
\label{lem:fe-lower-first-order}
For fixed $M=r\ge3$, as $k\to\infty$,
\[
 p_-^{\mathrm{FE}}(k,r)
 =1-\frac{\lambda_r}{k}
  +O_r\!\left(\frac{\log k}{k^2}\right).
\]
\end{lemma}
\begin{proof}
Fix a closed interval $I\subset(1,\infty)$ containing $\lambda_r$
in its interior, and put
\[
 \FEeps=\frac\lambda k,\qquad p=1-\frac\lambda k.
\]
All estimates below hold uniformly for $\lambda\in I$ as
$k\to\infty$, with $r$ fixed.

\emph{Step 1: reduce the full-size convolution to the shared count.}
In \eqref{few:eq:fullconv}, write
\[
 B_\ell=\Prb\{\FEBin(k-r,\FEeps)=\ell\},
\]
with $B_\ell=0$ outside the binomial support.
The kernels $h_v$ use the disapproval parameter $\FEeps$.
Their leading term is $h_0$.
We bound the total contribution of all other terms.
Let $U\sim\FEBin(r,\FEeps)$ and put
$b=\Prb[U\ge1]=1-p^r$.
The union bound and its two-term inclusion--exclusion lower bound give
\[
 r\FEeps-\binom r2\FEeps^2\le b\le r\FEeps.
\]
Since $h_0=b(1-b)$, it follows that
\[
 0\le r\FEeps-h_0
 =r\FEeps-b+b^2
 \le\left(r^2+\binom r2\right)\FEeps^2.
\]
For the remaining kernels, $h_v\le\Prb[U>v]$, so
\[
 \sum_{v\ge1}h_v
 \le\sum_{v\ge1}\Prb[U>v]
 =\FEexpect U-\Prb[U\ge1]
 =r\FEeps-b
 \le\binom r2\FEeps^2.
\]
Thus, for every deficit $\ell$, the convolution satisfies
\[
 \begin{aligned}
 \left|
 \frac{\eta_{\FJR}^{(k,k-\ell)}(p)}{r\FEeps}-B_\ell
 \right|
 &\le\frac{r\FEeps-h_0+\sum_{v\ge1}h_v}{r\FEeps}\\
 &\le(2r-1)\FEeps.
 \end{aligned}
\]
Here the full-size probability sequence is extended by zero
outside $0\le\ell<k$.

\emph{Step 2: approximate the shared count by a Poisson variable.}
We first approximate the binomial count by a Poisson variable
with the same mean, then adjust that mean to $\lambda$.
For a single summand, the total variation distance between
Bernoulli$(\FEeps)$ and Poisson$(\FEeps)$ is
\[
 \FEeps(1-e^{-\FEeps})\le\FEeps^2.
\]
Total variation bounds the change in the probability of any event.
Replacing the $k-r$ independent Bernoulli summands one at a
time adds at most $\FEeps^2$ per replacement.
Thus $\FEBin(k-r,\FEeps)$ is within total variation distance
$(k-r)\FEeps^2$ of Poisson$((k-r)\FEeps)$.
To adjust the mean, let
\[
 Y\sim\operatorname{Pois}((k-r)\FEeps),\qquad
 Z\sim\operatorname{Pois}(r\FEeps)
\]
be independent. Then $Y+Z$ has the Poisson$(\lambda)$
distribution, since $k\FEeps=\lambda$.
The counts $Y$ and $Y+Z$ agree whenever $Z=0$, so this
adjustment changes the probability of any event by at most
\[
 \Prb[Z>0]=1-e^{-r\FEeps}\le r\FEeps.
\]
Combining the two errors gives
\[
 \sup_{\ell\ge0}|B_\ell-\pi_\ell(\lambda)|
 \le(k-r)\FEeps^2+r\FEeps
 \le\frac{\lambda^2+r\lambda}{k}.
\]
Together with Step~1, this proves
\[
 \sup_{\ell\ge0}\left|
 \frac{\eta_{\FJR}^{(k,k-\ell)}(p)}{r\FEeps}
 -\pi_\ell(\lambda)\right|
 \le\frac{\lambda^2+(3r-1)\lambda}{k},
\]
where the full-size probability sequence is extended by zero
outside its valid deficit range.
We now pass from individual probabilities to their maxima.
The difference of two maxima is at most the largest difference
between corresponding terms.
On the Poisson side, $\lambda>1$ gives
$\pi_1(\lambda)>\pi_0(\lambda)$, so
\[
 \max_{\ell\ge0}\pi_\ell(\lambda)=P_*(\lambda).
\]
On the FJR side, the maximum over all deficits is
$\overline Q_*(k,r;p)$.
For sufficiently large $k$, we have $p=1-\lambda/k>1/2$
uniformly on $I$, so \cref{few:lem:level-one-maximum} gives
$\overline Q_*(k,r;p)=Q_*(p)$.
Taking maxima therefore yields
\begin{equation}\label{fedef:eq:poisson-envelope-error}
 \left|\frac{Q_*(1-\lambda/k)}{r\lambda/k}-P_*(\lambda)\right|
 \le\frac{\lambda^2+(3r-1)\lambda}{k}.
\end{equation}
Finally, $P_*$ is positive and continuous on the closed interval
$I$, so it has a positive minimum there.
The additive $O_r(k^{-1})$ approximation in
\eqref{fedef:eq:poisson-envelope-error} is therefore also a
relative $O_r(k^{-1})$ approximation:
\[
 Q_*(1-\lambda/k)
 =\frac{r\lambda}{k}P_*(\lambda)
   \bigl[1+O_r(k^{-1})\bigr].
\]
Taking negative logarithms gives
\[
 -\log Q_*(1-\lambda/k)
 =\log(k/\lambda)-\log(rP_*(\lambda))+O_r(k^{-1}),
\]
uniformly for $\lambda\in I$.

\emph{Step 3: locate the finite crossing to the left of $\lambda_r$.}
Let $h$ be the binary entropy from \eqref{eq:fe-support-entropy}.
Expanding the exact JR divergence gives
\[
 \begin{aligned}
 I_{\JR}(1-\lambda/k)
 &=\log(k/\lambda)-h(1/k)+O_r(k^{-2})\\
 &=\log(k/\lambda)-\frac{\log k+1}{k}+O_r(k^{-2}).
 \end{aligned}
\]
Indeed, the additional terms in the exact divergence are
$-k^{-1}\log(1-\lambda/k)=O_r(k^{-2})$ and
$-(1-1/k)\log(1-\eta_{\JR})$, where
\[
 \eta_{\JR}=(1-\lambda/k)(\lambda/k)^k
\]
is smaller than every fixed inverse power of $k$ uniformly on $I$.
Put $g(\lambda)=-\log(rP_*(\lambda))$.
Subtracting the two rate expansions gives
\begin{equation}\label{fedef:eq:poisson-signed-gap}
 g_{\mathrm{full}}^{\mathrm{FE}}(1-\lambda/k)
 =g(\lambda)+\frac{\log k+1}{k}+O_r(k^{-1}).
\end{equation}
At $\lambda=\lambda_r$, the limiting term $g(\lambda_r)$ is zero.
The positive correction $(\log k+1)/k$ dominates the
$O_r(k^{-1})$ error, so the finite gap is positive for large $k$.
Shrink $\delta_r$ from \cref{fewnew:lem:poisson-constant} so that
$[\lambda_r-\delta_r,\lambda_r]\subset I$.
At the fixed left endpoint, \eqref{fedef:eq:poisson-left-stability}
gives $g(\lambda_r-\delta_r)\le-\nu_r\delta_r<0$.
The finite gap is therefore negative there for large $k$.

By \cref{few:thm:full}, there is a unique crossing between
these two scaled locations.
For fixed $r$, the pair $(k,r)$ eventually belongs to
$\mathcal S_{\mathrm{FE}}$, and \cref{prop:fe-window-cover}
identifies this crossing as the lower boundary.
Writing its scaled distance from one as
\[
 \lambda(k):=k(1-p_-^{\mathrm{FE}}(k,r)),
\]
we have $\lambda_r-\delta_r<\lambda(k)<\lambda_r$.

\emph{Step 4: bound the displacement and recover the density.}
At the crossing, \eqref{fedef:eq:poisson-signed-gap} gives
\[
 -g(\lambda(k))=\frac{\log k+1}{k}+O_r(k^{-1}).
\]
The one-sided slope estimate \eqref{fedef:eq:poisson-left-stability}
therefore implies
\[
 0<\nu_r(\lambda_r-\lambda(k))
 \le-g(\lambda(k))
 =O_r(\log k/k).
\]
Thus $\lambda(k)=\lambda_r+O_r(\log k/k)$.
Substituting in $p_-^{\mathrm{FE}}(k,r)=1-\lambda(k)/k$
proves the stated expansion.
\end{proof}

\begin{lemma}[The upper boundary to first order]
\label{lem:fe-upper-first-order}
For fixed $M=r\ge3$, as $k\to\infty$,
\[
 p_+^{\mathrm{FE}}(k,r)=1-\frac1k+O_r(k^{-2}).
\]
\end{lemma}
\begin{proof}
\emph{Step 1: obtain an equation that is regular at $u=0$.}
Put $u=1/k$ and $1-p=uv$ in \eqref{eq:fjr-ejr-upper-root}.
Rearranging gives
\[
 \frac{(1-uv)^{-r}-1}{u}
 =r\left(1+\frac{ruv}{1-uv}\right).
\]
The finite geometric-sum identity gives
\[
 \frac{(1-uv)^{-r}-1}{u}
 =\frac{v\sum_{j=0}^{r-1}(1-uv)^j}{(1-uv)^r}.
\]
Thus, after clearing the denominator, the root equation becomes
\[
 v\sum_{j=0}^{r-1}(1-uv)^j
 =r(1-uv)^{r-1}\bigl[1+(r-1)uv\bigr].
\]
Both sides are polynomials in $u,v$, so this equation remains
well-defined at $u=0$. There it reduces to $rv=r$, giving $v=1$.

\emph{Step 2: solve near $(u,v)=(0,1)$ and recover the boundary.}
At $(0,1)$, the derivative of left minus right with respect
to $v$ is $r\ne0$.
The implicit function theorem therefore gives an analytic
solution $v(u)$ near $u=0$, with
\[
 v(0)=1,\qquad v(u)=1+O_r(u).
\]
For sufficiently small positive $u$, we have $0<uv(u)<1$.
Hence $p=1-uv(u)$ lies in $(0,1)$ and solves the original
root equation.
By uniqueness in \cref{lem:fe-terminal-comparison}, this is
$p_+^{\mathrm{FE}}(k,r)$ when $u=1/k$.
Consequently,
\[
 1-p_+^{\mathrm{FE}}(k,r)
 =uv(u)=u+O_r(u^2)
 =\frac1k+O_r(k^{-2}),
\]
which proves the assertion.
\end{proof}
\endgroup

\clearpage
\section[Additional Details for the Real-Election Experiments]{Additional Details for the Real-Election Experiments\\(Supplementing \cref{sec:empirical-results})}
\label{app:empirical}
This appendix supplements \cref{sec:empirical-results}.
Its four subsections correspond to \cref{sec:empirical-design,sec:empirical-agreement,sec:empirical-layers,sec:empirical-density}.

\subsection{Data Sources, Sampling, and Profile Statistics}
\label{app:empirical-protocol}
\paragraph{Source collection.}
We use a collection of approval profiles from PrefLib~\citep{mattei2013preflib} and
Pabulib~\citep{stolicki2020pabulib}.
We collect 204 PrefLib profiles and 857 Pabulib profiles.
Requiring at least 200 voter instances and 12 candidates leaves 32 PrefLib and 491 Pabulib profiles (we call them \emph{parents}).
The eligible PrefLib collection includes French approval elections
(6 parents), Pol.is consultations (17), Voter Autrement in situ (6),
Voter Autrement online (1), and policy approvals (2).
For Pabulib, the approval sets are retained, while original project costs and budgets are omitted, so that we have binary approvals considered in this work.

\paragraph{Sampling.}
Each parent (i.e., original full profile) selected above supplies three independently sampled \emph{subelections}.
We sample 200 voter instances and 12 candidates uniformly without
replacement and restrict the approval matrix to the sampled rows
and columns.
This gives 1,569 subelections in total.

\begin{figure}[t!]
\centering
\includegraphics[width=\linewidth,trim=0 16bp 0 0,clip]{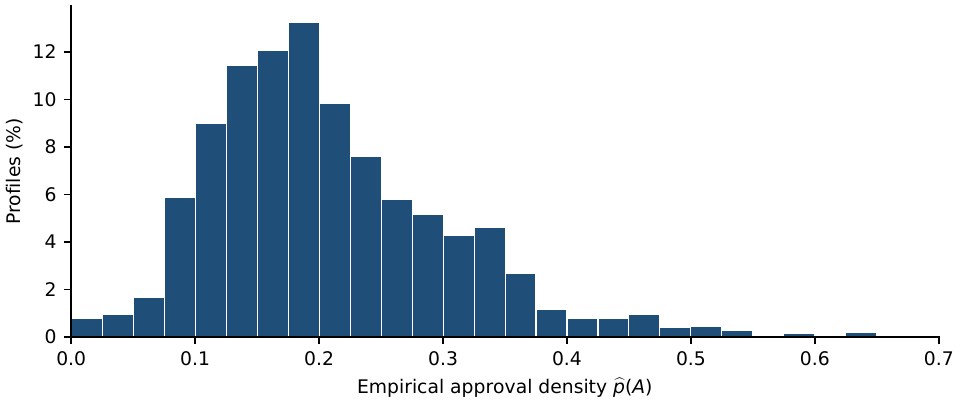}\par
{\small\sffamily Empirical approval density $\widehat p(\ApprovalMatrix)$\par}
\caption{\textbf{Empirical approval-density distribution.}
Bins have width $0.025$. 
The vertical axis is the percentage of profiles in each bin.}
\label{fig:real-profile-density}
\end{figure}

\paragraph{Density distribution and evaluation.}
\Cref{tab:real-profile-statistics,fig:real-profile-density} summarize the empirical approval densities $\widehat p(\ApprovalMatrix)$ across the induced profiles. The density range is $0.00458$--$0.64667$, with median $0.19042$.
For $k=2,5,8,10$, there are respectively 66, 792, 495, and 66 committees
per profile. Exhaustive enumeration gives
$1{,}569(66+792+495+66)=2{,}226{,}411$ profile--committee evaluations.
All ten axioms are verified for every committee.

\subsection{Additional Agreement Comparisons and Ratio Distributions}
\label{app:empirical-agreement}
\paragraph{All baseline-block pairs.}
\Cref{tab:baseline-all-pairs} extends \cref{tab:real-agreement} to
all six pairs within $\Bblock$.
For the five logically comparable pairs, we show the additional
rejection ratio of the stronger axiom over the weaker one.
PJR+ and FPJR are logically incomparable~\citep{kalayci2025fpjr},
so both directions are shown.
Means and standard deviations give equal weight to informative profiles.
Standard deviations use the population convention, dividing the sum of squared deviations by the informative count $N$.

\begin{table}[b!]
\centering
\small
\begin{tabular}{@{}lrrrrrr@{}}
\toprule
Source & Parents & Profiles & Mean $\pm$ SD & Q1 & Median & Q3\\
\midrule
PrefLib & 32 & 96 & $0.160\pm0.103$ & 0.079 & 0.177 & 0.207 \\
Pabulib & 491 & 1,473 & $0.211\pm0.095$ & 0.141 & 0.192 & 0.264 \\
All & 523 & 1,569 & $0.208\pm0.096$ & 0.140 & 0.190 & 0.261 \\
\bottomrule
\end{tabular}

\caption{\textbf{Source counts and empirical density statistics.}
\emph{Parents} are full original profiles, and \emph{profiles} are their three induced subelections.
Density summaries refer to $\widehat p(\ApprovalMatrix)$ on the $n=200,m=12$ subelections. SD is the population standard deviation,
and Q1 and Q3 are the 25th and 75th percentiles.}
\label{tab:real-profile-statistics}
\end{table}

\begin{table}[t!]
\centering
\small
\setlength{\tabcolsep}{4pt}
\begin{tabular}{@{}lrrrrrr@{}}
\toprule
Comparison & $k$ & $N$ & Mean $\pm$ SD & $\le1\%$ & $\le5\%$ & $\le10\%$\\
\midrule
$\PJR/\JR$ & 2 & 159 & $0.000\pm0.000$ & 100.0 & 100.0 & 100.0 \\
$\PJR/\JR$ & 5 & 1,087 & $0.512\pm5.067$ & 98.3 & 98.5 & 98.8 \\
$\PJR/\JR$ & 8 & 1,071 & $2.186\pm12.292$ & 95.8 & 95.9 & 96.5 \\
$\PJR/\JR$ & 10 & 821 & $3.029\pm16.009$ & 96.2 & 96.2 & 96.3 \\
\addlinespace
$\Pp/\JR$ & 2 & 159 & $0.000\pm0.000$ & 100.0 & 100.0 & 100.0 \\
$\Pp/\JR$ & 5 & 1,087 & $1.882\pm8.761$ & 91.4 & 93.5 & 95.1 \\
$\Pp/\JR$ & 8 & 1,071 & $4.817\pm16.980$ & 88.0 & 89.8 & 90.6 \\
$\Pp/\JR$ & 10 & 827 & $6.861\pm22.417$ & 90.1 & 90.1 & 90.2 \\
\addlinespace
$\FPJR/\JR$ & 2 & 159 & $0.000\pm0.000$ & 100.0 & 100.0 & 100.0 \\
$\FPJR/\JR$ & 5 & 1,087 & $0.512\pm5.067$ & 98.3 & 98.5 & 98.8 \\
$\FPJR/\JR$ & 8 & 1,071 & $2.186\pm12.292$ & 95.8 & 95.9 & 96.5 \\
$\FPJR/\JR$ & 10 & 821 & $3.029\pm16.009$ & 96.2 & 96.2 & 96.3 \\
\addlinespace
$\Pp/\PJR$ & 2 & 159 & $0.000\pm0.000$ & 100.0 & 100.0 & 100.0 \\
$\Pp/\PJR$ & 5 & 1,087 & $1.493\pm6.883$ & 91.7 & 93.8 & 95.5 \\
$\Pp/\PJR$ & 8 & 1,071 & $3.271\pm12.275$ & 89.2 & 91.0 & 91.8 \\
$\Pp/\PJR$ & 10 & 827 & $4.173\pm16.637$ & 92.9 & 92.9 & 93.0 \\
\addlinespace
$\FPJR/\PJR$ & 2 & 159 & $0.000\pm0.000$ & 100.0 & 100.0 & 100.0 \\
$\FPJR/\PJR$ & 5 & 1,087 & $0.000\pm0.000$ & 100.0 & 100.0 & 100.0 \\
$\FPJR/\PJR$ & 8 & 1,071 & $0.000\pm0.000$ & 100.0 & 100.0 & 100.0 \\
$\FPJR/\PJR$ & 10 & 821 & $0.000\pm0.000$ & 100.0 & 100.0 & 100.0 \\
\addlinespace
$\Pp/\FPJR$ & 2 & 159 & $0.000\pm0.000$ & 100.0 & 100.0 & 100.0 \\
$\Pp/\FPJR$ & 5 & 1,087 & $1.493\pm6.883$ & 91.7 & 93.8 & 95.5 \\
$\Pp/\FPJR$ & 8 & 1,071 & $3.271\pm12.275$ & 89.2 & 91.0 & 91.8 \\
$\Pp/\FPJR$ & 10 & 827 & $4.173\pm16.637$ & 92.9 & 92.9 & 93.0 \\
\addlinespace
$\FPJR/\Pp$ & 2 & 159 & $0.000\pm0.000$ & 100.0 & 100.0 & 100.0 \\
$\FPJR/\Pp$ & 5 & 1,087 & $0.000\pm0.000$ & 100.0 & 100.0 & 100.0 \\
$\FPJR/\Pp$ & 8 & 1,071 & $0.000\pm0.000$ & 100.0 & 100.0 & 100.0 \\
$\FPJR/\Pp$ & 10 & 821 & $0.000\pm0.000$ & 100.0 & 100.0 & 100.0 \\
\addlinespace
\bottomrule
\end{tabular}
\caption{\textbf{All baseline-block comparisons.}
Each directional ratio conditions on rejections by the first axiom.
$N$ counts informative profiles. Means and population standard deviations
are percentages; the last columns give the percentage of profiles with
ratio at most the indicated tolerance. Both directions are shown for
PJR+/FPJR, which are logically incomparable.}
\label{tab:baseline-all-pairs}

\end{table}

\begin{figure}[t!]
\centering
\color{black}
\includegraphics[width=\linewidth]{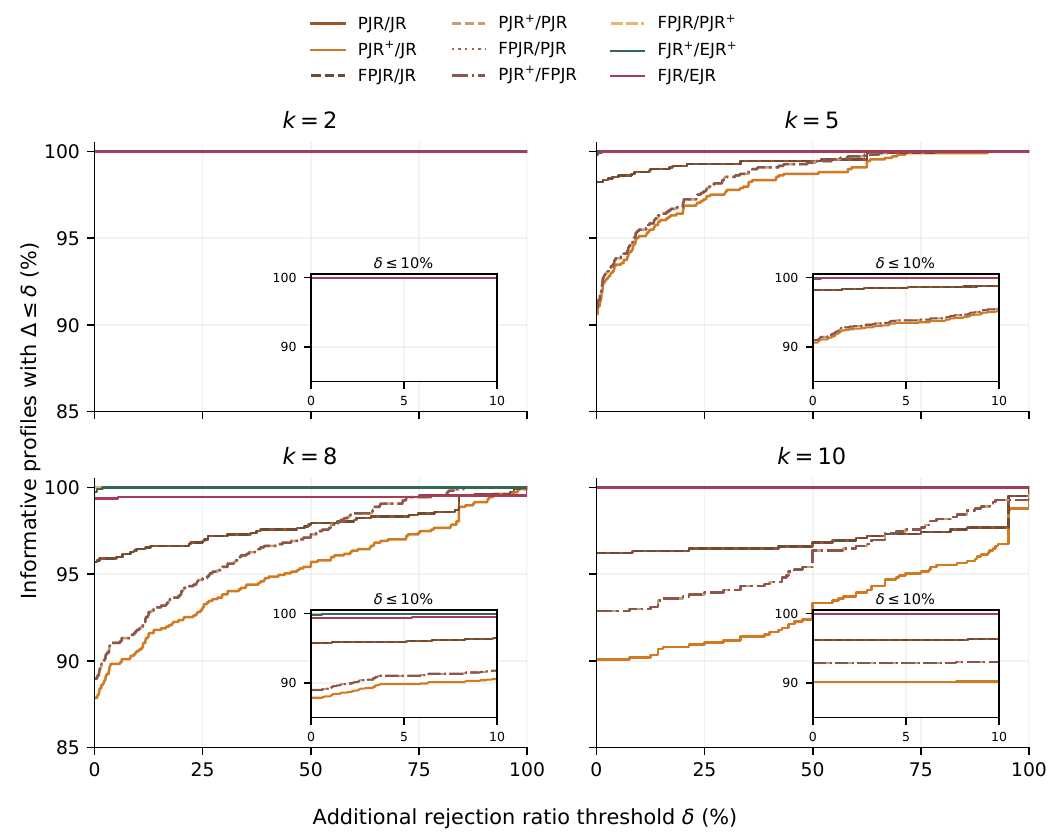}
\caption{\textbf{Cumulative distributions of additional rejection ratios.}
The horizontal axis is $\delta$ and the vertical axis is the percentage
of informative profiles with additional rejection ratio at most
$\delta$, as defined in \cref{eq:empirical-share-cdf}.
Each panel fixes $k$; each comparison conditions separately on
rejections by its first axiom.
The vertical range is restricted to 85--100\% to distinguish the
high-agreement curves; all curves start above 87.8\% at $\delta=0$.
Insets magnify $\delta\in[0,10\%]$. At $k=2$, every curve is 100\%
throughout.}
\label{fig:real-agreement-cdfs}
\end{figure}

\paragraph{Cumulative distributions of additional rejection ratios.}
For a fixed $k$, let $\mathcal A_{\mathcal R_1,k}$ be the collection
of profiles with at least one $\mathcal R_1$ rejection, counting sampled
subelections separately.
The empirical cumulative distribution for the directional comparison
is
\begin{equation}\label{eq:empirical-share-cdf}
\widehat G_{\mathcal R_1\mid\mathcal R_2,k}(\delta)
=
\frac{1}{|\mathcal A_{\mathcal R_1,k}|}
\sum_{\ApprovalMatrix\in\mathcal A_{\mathcal R_1,k}}
\mathbf 1\!\left\{\Delta_{\mathcal R_1\mid\mathcal R_2}(\ApprovalMatrix)\le\delta\right\},
\qquad 0\le\delta\le1.
\end{equation}
This is a CDF.
Its value at zero measures the fraction of informative profiles
with no additional rejection in the indicated direction.
For incomparable axioms, zero additional rejection in one direction
alone does not establish equality of their rejection sets.
\Cref{fig:real-agreement-cdfs} includes the seven baseline directions,
FJR+/EJR+, and FJR/EJR at every evaluated committee size.

\subsection{Detailed Separation Results and Statistical Assessment}
\label{app:empirical-layers}
\paragraph{Descriptive ratios and uncertainty.}
\Cref{tab:real-separation-statistics} gives the underlying statistics
for \cref{fig:real-additional-share}.
Each mean conditions on profiles where its first axiom rejects at
least one committee. The corresponding informative sets can differ.
SD is the standard deviation of the additional rejection ratios
across these profiles. The separation frequency counts ratios strictly above 5\%.

\begin{table}[t!]
\centering
\color{black}
\small
\setlength{\tabcolsep}{4pt}
\begin{tabular}{@{}lrrrrr@{}}
\toprule
Comparison & $k$ & $N$ & Mean $\pm$ SD & 95\% CI & $\Delta>5\%$\\
\midrule
$\Cp/\JR$ & 2 & 229 & $70.886\pm30.487$ & [65.31, 76.29] & 92.6 \\
$\Fp/\JR$ & 2 & 159 & $0.000\pm0.000$ & [0.00, 0.00] & 0.0 \\
$\Core/\JR$ & 2 & 159 & $0.000\pm0.000$ & [0.00, 0.00] & 0.0 \\
$\Cp/\JR$ & 5 & 1,397 & $73.998\pm32.688$ & [71.36, 76.49] & 91.2 \\
$\Fp/\JR$ & 5 & 1,103 & $15.172\pm27.960$ & [12.65, 17.74] & 30.2 \\
$\Core/\JR$ & 5 & 1,096 & $5.811\pm17.607$ & [4.30, 7.43] & 14.2 \\
$\Cp/\JR$ & 8 & 1,528 & $77.183\pm31.189$ & [74.91, 79.39] & 93.0 \\
$\Fp/\JR$ & 8 & 1,202 & $34.624\pm40.877$ & [31.15, 38.14] & 49.3 \\
$\Core/\JR$ & 8 & 1,108 & $13.305\pm28.402$ & [10.89, 15.84] & 23.9 \\
$\Cp/\JR$ & 10 & 1,540 & $80.347\pm29.240$ & [78.30, 82.32] & 94.3 \\
$\Fp/\JR$ & 10 & 1,094 & $41.562\pm45.022$ & [37.60, 45.49] & 50.6 \\
$\Core/\JR$ & 10 & 873 & $12.227\pm30.352$ & [9.49, 15.09] & 15.8 \\
\bottomrule
\end{tabular}

\caption{\textbf{Additional rejection ratios over JR.}
Means, population SDs, and confidence-interval endpoints are percentages.
$N$ counts informative profiles. The final column gives the percentage
of those profiles with additional rejection ratio above 5\%.
Intervals use the parent-cluster bootstrap described below.}
\label{tab:real-separation-statistics}
\end{table}

To account for the three subelections from each parent, we resample
523 parents with replacement, retaining all three subelections of
every selected parent. We use 20,000 resamples, and the same parent multiplicities across axioms and committee sizes.
Each resample recomputes each axiom's mean using only its informative
subelections, with equal subelection weight.
The 95\% intervals are the 2.5th and 97.5th percentiles of the
resampled means, using linear interpolation.
Every resample has positive informative counts for the reported means.

\paragraph{Testing the FJR+/core ordering.}
The informative comparison is between FJR+ and core, which are
logically incomparable. At each $k\in\{5,8,10\}$, define
\begin{equation}\label{eq:empirical-separation-gap}
\widehat d_k
=
\overline\Delta_{\Fp\mid\JR}
-
\overline\Delta_{\Core\mid\JR}.
\end{equation}
The two means retain their respective informative sets.
Paired resampling means using the same selected parents for both,
not replacing the informative sets by their intersection.
Let $d^*_{k,b}$ be the difference in resample $b$.
For the one-sided null $d_k\le0$ against $d_k>0$, we report the
approximate, null-centered bootstrap value
\begin{equation}\label{eq:empirical-bootstrap-p}
 p_k=
 \frac{1+\sum_{b=1}^{B}
 \mathbf 1\{d^*_{k,b}-\widehat d_k\ge\widehat d_k\}}{B+1},
 \qquad B=20{,}000.
\end{equation}
Holm correction treats the three committee sizes as one family.
We do not test $k=2$, where both ratios are zero on the evaluated profiles.

\begin{table}[t!]
\centering
\color{black}
\small
\begin{tabular}{@{}rrrrr@{}}
\toprule
$k$ & Mean difference (pp) & 95\% CI (pp) & Raw $p$ & Holm $p$\\
\midrule
5 & 9.36 & [7.76, 11.01] & $<10^{-4}$ & 0.00015 \\
8 & 21.32 & [18.91, 23.78] & $<10^{-4}$ & 0.00015 \\
10 & 29.33 & [26.07, 32.62] & $<10^{-4}$ & 0.00015 \\
\bottomrule
\end{tabular}

\caption{\textbf{FJR+/core mean-ratio differences.}
Mean gaps and confidence intervals are percentage points.
Raw and Holm-adjusted values refer to the one-sided bootstrap tests
in \cref{eq:empirical-bootstrap-p}.}
\label{tab:real-separation-tests}
\end{table}

All three gap intervals exclude zero, supporting the mean-ratio
ordering in the observed catalog.
The resampling analysis treats parents as empirical clusters.

\subsection{Density Measures and Analytical Threshold Comparisons}
\label{app:empirical-density}
\paragraph{Spearman correlation and AUROC.}
For each comparison and $k$, we retain informative profiles and
correlate $\widehat p(\ApprovalMatrix)$ with $\Delta_{\mathcal R\mid\JR}(\ApprovalMatrix)$.
For AUROC, density is the score, profiles with ratio above 5\%
are positive, and profiles with ratio at most 5\% are negative.
If $\mathcal A_+$ and $\mathcal A_-$ denote these two collections,
\begin{equation}\label{eq:empirical-density-auroc}
\operatorname{AUROC}
=
\frac{\displaystyle\sum_{\ApprovalMatrix\in\mathcal A_+}\sum_{\mathbf{B}\in\mathcal A_-}
\left(\mathbf 1\{\widehat p(\ApprovalMatrix)>\widehat p(\mathbf{B})\}
+\tfrac12\mathbf 1\{\widehat p(\ApprovalMatrix)=\widehat p(\mathbf{B})\}\right)}
{|\mathcal A_+|\,|\mathcal A_-|}.
\end{equation}
Both classes are nonempty in every reported setting.

\paragraph{Approximately equal density groups.}
Within each comparison--$k$ setting, the cutoffs $c_1,c_2$ are the
one-third and two-thirds quantiles of informative-profile densities.
Quantiles use linear interpolation at zero-based position $(N-1)\alpha$
in the sorted densities for $\alpha\in\{1/3,2/3\}$.
The low group has $\widehat p\le c_1$, the middle group has
$c_1<\widehat p\le c_2$, and the high group has $\widehat p>c_2$.
Ties remain together, so the group sizes are approximately equal.
Group means give equal weight to the informative profiles in each group.
\Cref{tab:real-density-protocol} reports the resulting cutoffs and counts.

\begin{table}[t!]
\centering
\color{black}
\small
\setlength{\tabcolsep}{4pt}
\begin{tabular}{@{}lrrrrrr@{}}
\toprule
Comparison & $k$ & $c_1$ & $c_2$ & Low $N$ & Middle $N$ & High $N$\\
\midrule
$\Cp/\JR$ & 5 & 0.17083 & 0.24000 & 467 & 467 & 463 \\
$\Cp/\JR$ & 8 & 0.16125 & 0.23292 & 512 & 508 & 508 \\
$\Cp/\JR$ & 10 & 0.16042 & 0.23292 & 516 & 516 & 508 \\
$\Fp/\JR$ & 5 & 0.16542 & 0.22528 & 369 & 366 & 368 \\
$\Fp/\JR$ & 8 & 0.15625 & 0.21444 & 402 & 399 & 401 \\
$\Fp/\JR$ & 10 & 0.15556 & 0.21458 & 365 & 365 & 364 \\
$\Core/\JR$ & 5 & 0.16542 & 0.22417 & 369 & 363 & 364 \\
$\Core/\JR$ & 8 & 0.15083 & 0.20500 & 373 & 366 & 369 \\
$\Core/\JR$ & 10 & 0.14278 & 0.19500 & 291 & 292 & 290 \\
\bottomrule
\end{tabular}

\caption{\textbf{Comparison-specific density groups.} The three counts sum to the informative count for that row.}
\label{tab:real-density-protocol}
\end{table}

\paragraph{Analytical thresholds.}
We evaluate EJR+/JR, FJR+/JR, and core/JR at $m=12$ and $k=5,8,10$.
Both plus comparisons use $p_*^{\Ep}(k)$.
Core/JR uses $p_*^{\Core}(k,12-k)$.
We numerically evaluate the proved threshold characterizations in
\cref{thm:plus-baseline-transition,prop:plus-baseline-threshold-scale,thm:core-baseline-transition}.
The displayed values are numerical evaluations of the asymptotic
formulas.
At $k=2$, these pairs have all-density RRE and no separating threshold.

Write $p_*^{\Fp}=p_*^{\Ep}$ for FJR+/JR, by
\cref{thm:universal-plus}. For each
$\mathcal R\in\{\Ep,\Fp,\Core\}$, compare its threshold
with finite-profile behavior by predicting
agreement when $\widehat p(\ApprovalMatrix)<p_*^{\mathcal R}$ and separation when
$\widehat p(\ApprovalMatrix)\ge p_*^{\mathcal R}$, then compare this label with the empirical
criterion $\Delta_{\mathcal R\mid\JR}(\ApprovalMatrix)\le0.05$.
The mismatch frequency is the fraction of informative profiles on
which these binary classifications differ.
No profile lies in the numerical root brackets used by the calculation,
so these labels are unaffected by the numerical threshold uncertainty.

\begin{table}[t!]
\centering
\color{black}
\small
\setlength{\tabcolsep}{4pt}
\begin{tabular}{@{}lrrrrrr@{}}
\toprule
Comparison & $k$ & $M$ & IC threshold & $N$ & Mismatches & (\%)\\
\midrule
$\Ep/\JR$ & 5 & 7 & 0.384835 & 1,103 & 341 & 30.9 \\
$\Ep/\JR$ & 8 & 4 & 0.253085 & 1,202 & 509 & 42.3 \\
$\Ep/\JR$ & 10 & 2 & 0.206499 & 1,094 & 448 & 41.0 \\
$\Fp/\JR$ & 5 & 7 & 0.384835 & 1,103 & 341 & 30.9 \\
$\Fp/\JR$ & 8 & 4 & 0.253085 & 1,202 & 509 & 42.3 \\
$\Fp/\JR$ & 10 & 2 & 0.206499 & 1,094 & 448 & 41.0 \\
$\Core/\JR$ & 5 & 7 & 0.778509 & 1,096 & 156 & 14.2 \\
$\Core/\JR$ & 8 & 4 & 0.763123 & 1,108 & 265 & 23.9 \\
$\Core/\JR$ & 10 & 2 & 0.845953 & 873 & 138 & 15.8 \\
\bottomrule
\end{tabular}

\caption{\textbf{Analytical IC thresholds and finite-profile agreement.}
$N$ counts informative profiles.
Mismatches compare the asymptotic IC classification with additional rejection ratio at most 5\% as finite-profile agreement.}
\label{tab:real-density-mismatches}
\end{table}

All observed densities are below the three core/JR thresholds;
its mismatches therefore correspond to finite-profile separation
below an asymptotic transition.
EJR+/JR and FJR+/JR have the same mismatch frequencies in this census.
These comparisons quantify the calibration gap discussed in
\cref{sec:empirical-density}.

\clearpage
\section{Exact-arithmetic certificates}
\label{app:certificates}
This appendix presents computer-assisted proofs using
exact-arithmetic certificates. 
The verification code and certificate data are
available in the reproducibility
repository~\citep{bu2026rejectionequivalence}.
All file paths below are relative to its
\nolinkurl{certificates/} directory.

\subsection{Comparing decay rates using integer arithmetic}
\label{app:certificate-tools}\label{cc:arithmetic}
\begingroup
\allowdisplaybreaks[2]
\emergencystretch=2em

\paragraph{Comparing decay rates by integer arithmetic.}
For $1\le t\le k$ and $0<\eta<1$, the binary KL formula gives
\begin{equation}\label{fer:eq:key}
 \mathcal K_{k,t}(\eta)=e^{kD(t/k\|\eta)}
 =\frac{t^t(k-t)^{k-t}}
 {k^k\eta^t(1-\eta)^{k-t}},\qquad 0^0=1.
\end{equation}

\begin{proposition}[Exact integer comparison of decay rates]
\label[proposition]{cc:integer-rate-comparison}
Let $k\ge2$, $1\le t\le k$, and $d=k-t$.
Let $B,Q,J$ be integers with $0<Q,J<B$.
Put
\begin{equation}\label{cb16r:integer-sign}
 \Xi=t^t d^d J(B-J)^{k-1}-(k-1)^{k-1}Q^t(B-Q)^d,
 \qquad 0^0=1.
\end{equation}
Then $D(t/k\|Q/B)-D(1/k\|J/B)$ has the sign of $\Xi$.
\end{proposition}
\begin{proof}
By \eqref{fer:eq:key},
\[
 \exp\!\left\{k\left[D(t/k\|Q/B)-D(1/k\|J/B)\right]\right\}
 =
 \frac{t^t d^d J(B-J)^{k-1}}
 {(k-1)^{k-1}Q^t(B-Q)^d}.
\]
The denominator is positive, so subtracting one gives a
quantity with the sign of $\Xi$.
\end{proof}

This allows us to compare decay rates at rational qualifying probabilities using only integer arithmetic.

\paragraph{Rounding to preserve rigorous bounds.}

\begin{proposition}[Rational intervals for logarithms]
\label[proposition]{cc:rational-logarithm}
Fix an integer $N\ge1$. For $0\le z<1$, define
\[
 P_N(z)=2\sum_{j=0}^{N-1}\frac{z^{2j+1}}{2j+1},
 \qquad
 R_N(z)=\frac{2z^{2N+1}}{(2N+1)(1-z^2)}.
\]
Then
\[
 P_N(z)\le\log\frac{1+z}{1-z}\le P_N(z)+R_N(z).
\]
In particular, let $1\le y_-\le y_+$ be rational and put
\[
 z_-=\frac{y_--1}{y_-+1},
 \qquad
 z_+=\frac{y_+-1}{y_++1}.
\]
For every real $y\in[y_-,y_+]$,
\[
 \log y\in
 \left[P_N(z_-),\,P_N(z_+)+R_N(z_+)\right].
\]
\end{proposition}
\begin{proof}
For $0\le z<1$, the logarithm has the convergent expansion
\[
 \log\frac{1+z}{1-z}
 =2\sum_{j=0}^{\infty}\frac{z^{2j+1}}{2j+1}.
\]
Subtracting the first $N$ terms leaves a nonnegative tail.
Every denominator in that tail is at least $2N+1$, so
\[
 \begin{aligned}
 0\le\log\frac{1+z}{1-z}-P_N(z)
 &=2\sum_{j=N}^{\infty}\frac{z^{2j+1}}{2j+1}\\
 &\le\frac{2z^{2N+1}}{2N+1}
       \sum_{j=0}^{\infty}z^{2j}\\
 &=R_N(z).
 \end{aligned}
\]
This proves the first pair of bounds.

For the interval statement, monotonicity gives
$\log y_-\le\log y\le\log y_+$.
Since $y_\pm=(1+z_\pm)/(1-z_\pm)$, applying the lower
bound at $z_-$ and the upper bound at $z_+$ yields
\[
 P_N(z_-)\le\log y\le P_N(z_+)+R_N(z_+).
\]
The endpoints use only rational operations on rational inputs.
Rounding them outward can only enlarge the interval.
\end{proof}

\begin{proposition}[Rational intervals for exponentials]
\label[proposition]{cc:rational-exponential}
Fix an integer $m\ge0$. For $0\le y<m+2$, define
\[
 E_m(y)=\sum_{j=0}^{m}\frac{y^j}{j!},
 \qquad
 T_m(y)=\frac{y^{m+1}}{(m+1)!}\frac1{1-y/(m+2)}.
\]
Then
\[
 E_m(y)\le e^y\le E_m(y)+T_m(y).
\]
In particular, let $0\le y_-\le y_+<m+2$ be rational.
For every real $y\in[y_-,y_+]$,
\[
 e^y\in
 \left[E_m(y_-),\,E_m(y_+)+T_m(y_+)\right].
\]
\end{proposition}
\begin{proof}
Subtracting the first $m+1$ terms of the exponential series gives
\[
 e^y-E_m(y)=\sum_{j=m+1}^{\infty}\frac{y^j}{j!}\ge0.
\]
For $j\ge m+1$, consecutive terms satisfy
\[
 \frac{y^{j+1}/(j+1)!}{y^j/j!}
 =\frac{y}{j+1}\le\frac{y}{m+2}<1
 \qquad(y>0).
\]
Thus the omitted tail is bounded by a geometric series:
\[
 \begin{aligned}
 0\le e^y-E_m(y)
 &\le\frac{y^{m+1}}{(m+1)!}
       \sum_{j=0}^{\infty}\left(\frac{y}{m+2}\right)^j\\
 &=T_m(y).
 \end{aligned}
\]
The same bounds hold at $y=0$, where the tail is zero.

For $y\in[y_-,y_+]$, monotonicity gives
$e^{y_-}\le e^y\le e^{y_+}$.
Applying the lower bound at $y_-$ and the upper bound at $y_+$
proves the interval statement. Its endpoints use only rational
operations, and rounding them outward can only enlarge the interval.
\end{proof}

\begin{proposition}[Rational intervals for binomial probabilities]
\label[proposition]{cc:rational-binomial}
Fix an integer $b\ge0$, rational endpoints
$0<p_-\le p_+<1$, and a reference index $v\in\{0,\ldots,b\}$.
For each $p\in[p_-,p_+]$, set $w_v(p)=1$ and define the
remaining weights by
\[
 \begin{aligned}
 w_{j+1}(p)
 &=w_j(p)\frac{b-j}{j+1}\frac p{1-p}
 &&(v\le j<b),\\
 w_{j-1}(p)
 &=w_j(p)\frac j{b-j+1}\frac{1-p}{p}
 &&(1\le j\le v).
 \end{aligned}
\]
Suppose outward evaluation gives rational bounds
\[
 0\le\ell_j\le w_j(p)\le u_j
 \qquad(p\in[p_-,p_+],\ 0\le j\le b),
\]
with $\ell_v=u_v=1$. Put
\[
 Z_-=\sum_{j=0}^{b}\ell_j,\qquad
 Z_+=\sum_{j=0}^{b}u_j.
\]
Then $Z_+\ge Z_-\ge1$, and throughout $[p_-,p_+]$,
\[
 \Prb[\operatorname{Bin}(b,p)=j]
 \in\left[\frac{\ell_j}{Z_+},\frac{u_j}{Z_-}\right]
 \qquad(0\le j\le b).
\]
\end{proposition}
\begin{proof}
Fix $p\in[p_-,p_+]$ and write
\[
 \pi_j(p)=\binom bj p^j(1-p)^{b-j}.
\]
Since $0<p<1$, every $\pi_j(p)$ is positive.
The adjacent binomial masses satisfy
\[
 \frac{\pi_{j+1}(p)}{\pi_j(p)}
 =\frac{b-j}{j+1}\frac p{1-p},
 \qquad
 \frac{\pi_{j-1}(p)}{\pi_j(p)}
 =\frac j{b-j+1}\frac{1-p}{p}.
\]
These are exactly the defining recurrences for the weights.
Starting from $w_v(p)=1$ therefore gives
\[
 w_j(p)=\frac{\pi_j(p)}{\pi_v(p)}
 \qquad(0\le j\le b).
\]
Consequently, the normalizing sum
\[
 Z(p):=\sum_{j=0}^{b}w_j(p)
 =\frac1{\pi_v(p)}
\]
recovers each probability through $\pi_j(p)=w_j(p)/Z(p)$.

Summing the assumed weight bounds gives
\[
 Z_-\le Z(p)\le Z_+.
\]
The reference weight contributes one to both sums, so
$Z_+\ge Z_-\ge1$; in particular, all denominators below
are positive. Combining the weight and normalization bounds,
we obtain
\[
 \frac{\ell_j}{Z_+}
 \le\frac{w_j(p)}{Z(p)}
 =\pi_j(p)
 \le\frac{u_j}{Z_-}.
\]
This holds for every $p$ in the input interval.
Outward rounding of the final quotients preserves the inequalities.
\end{proof}

Together, these results allow us to enclose qualifying probabilities
and decay rates in rational intervals guaranteed to contain their
true values.

\endgroup

\subsection{Core versus Baseline}\label{app:core-baseline-certificates}\label{app:cb-certificate-replay}
\begingroup
\newcommand{\CBRPr}{\Prb}
\newcommand{\CBRBin}{\operatorname{Bin}}
\newcommand{\CBRE}{\mathbb E}
\setlength{\emergencystretch}{2em}
\allowdisplaybreaks[2]

This subsection collects the certificates for the results on core versus baseline.

\paragraph{Integer evaluation of the C/B qualifying probabilities.}
For a reduced core alternative of size $t$, put
$s=r_t=\min(t,M)$ and $d=k-t$.
Its qualifying probability, defined in \cref{lem:cb-size-reduction}, is
\[
 \eta_{\Core}^{(t)}(p)
 =\Prb[\CBRBin(s,p)>\CBRBin(s+d,p)],
\]
where the two binomial counts are independent.
The JR qualifying probability is $\eta_{\JR}(p)=p(1-p)^k$.

At a rational density $p=v/w\in(0,1)$, these probabilities have denominators $w^{2s+d}$ and $w^{k+1}$, respectively.
To put them over a common denominator, define
\[
 L=\max(2s+d,k+1),\qquad B=w^L.
\]
Expanding the binomial probabilities gives the integer numerators
\[
 \begin{aligned}
 Q&=w^{L-2s-d}\sum_{j=0}^{s+d}\sum_{i=j+1}^{s}
 \binom si\binom{s+d}j v^{i+j}(w-v)^{2s+d-i-j},\\
 J&=v(w-v)^k w^{L-k-1}.
 \end{aligned}
\]
Thus
\[
 \eta_{\Core}^{(t)}(p)=\frac QB,\qquad
 \eta_{\JR}(p)=\frac JB,\qquad 0<Q,J<B.
\]
Substituting these integers into
\cref{cc:integer-rate-comparison} determines the sign of
\[
 g_{\Core}^{(t)}(p)=I_{\Core}^{(t)}(p)-I_{\JR}(p).
\]
using integer arithmetic alone.
Specifically,
\begin{equation}\label{cc:eq:integer-core-gap-sign}
 g_{\Core}^{(t)}(p)
 \begin{cases}
 >0,&t^t d^d J(B-J)^{k-1}>
       (k-1)^{k-1}Q^t(B-Q)^d,\\
 =0,&t^t d^d J(B-J)^{k-1}=
       (k-1)^{k-1}Q^t(B-Q)^d,\\
 <0,&t^t d^d J(B-J)^{k-1}<
       (k-1)^{k-1}Q^t(B-Q)^d,
 \end{cases}
\end{equation}
where $0^0=1$.

\subsubsection{C/B-1: positive rate gaps for densities at most \texorpdfstring{$1/2$}{1/2}}\label{cc:lower}

\paragraph{Target claim.}
C/B-1 supplies the low-density comparisons needed in
\cref{lem:cb-finite-large-prefix,lem:cb-finite-small-prefix}.
After excluding the ranges already covered in 
\cref{lem:cb-two-outsider-partial-gaps,lem:cb-full-crossing,lem:cb-low-density-comparison}, we need to establish
\begin{equation}\label{cc:eq:cb1-target}
 g_{\Core}^{(t)}(p)
 =I_{\Core}^{(t)}(p)-I_{\JR}(p)>0
 \qquad
 \left(
 \begin{gathered}
3\le k\le255,\qquad M\ge3,\\
 3\le t<k,\qquad \frac1{k+1}<p\le\frac12.
 \end{gathered}
 \right).
\end{equation}

\paragraph{Sufficient inequalities.}
Consider a parameter region
\[
 k_l\le k\le k_u,\qquad
 a=t/k\in[a_l,a_u],\qquad p\in[p_l,p_u].
\]

Since only $3\le t<k$ needs to be checked, we can define the lower and upper quota bounds by
\begin{equation}\label{cc:eq:c2-quota-bounds}
\begin{aligned}
 \underline a
 &:=
 \begin{cases}
 \displaystyle\frac{\max(3,\lceil k_la_l\rceil)}{k_l},
     & k_l=k_u,\\[6pt]
 \max(a_l,3/k_u), & k_l<k_u,
 \end{cases}\\[6pt]
 \overline a
 &:=
 \begin{cases}
 \displaystyle\frac{\min(k_l,\lfloor k_la_u\rfloor)}{k_l},
     & k_l=k_u,\\[6pt]
 \min(a_u,1), & k_l<k_u.
 \end{cases}
\end{aligned}
\end{equation}

If $\underline a>\overline a$, no allowed committee size $k$
and alternative size $3\le t\le k$ give a ratio $t/k$ in this
region, so there is nothing to check.
Otherwise, every ratio $t/k$ that needs checking lies in
$[\underline a,\overline a]$.

\begin{proposition}[A sufficient test for positive rate gaps on a region]
\label[proposition]{cc:positive-region-test}
Consider a parameter region
\[
 k\in\{k_l,\ldots,k_u\},\qquad
 t/k\in[a_l,a_u],\qquad p\in[p_l,p_u],
\]
with $3\le t\le k$.
Let $\underline a$ be the lower quota bound from
\eqref{cc:eq:c2-quota-bounds}.

Suppose that constants $\overline\eta$ and $\overline I$ satisfy
the following bounds for every allowed $k,t,p$ in the region:
\begin{equation}\label{cc:eq:c2-uniform-bounds}
 \eta_{\Core}^{(t)}(p)\le\overline\eta,
 \qquad
 I_{\JR}(p)\le\overline I.
\end{equation}
Suppose also that
\begin{equation}\label{cc:eq:c2-rate-checks}
 \overline\eta<\underline a,
 \qquad
 D(\underline a\|\overline\eta)>\overline I.
\end{equation}
Then every required core rate in the region strictly exceeds
the corresponding JR rate. More precisely,
\[
 g_{\Core}^{(t)}(p)
 \ge D(\underline a\|\overline\eta)-\overline I>0
\]
for every allowed $k,t,p$.
\end{proposition}

\begin{proof}
If the region contains no allowed parameter choices, there is
nothing to prove.
Otherwise, fix an allowed $k,t,p$ and put $a=t/k$.
The definition of $\underline a$ and the assumed bounds give
\[
 0<\eta_{\Core}^{(t)}(p)\le\overline\eta<\underline a\le a\le1.
\]
For a qualifying probability below the required voter fraction,
binary KL divergence decreases when that probability increases.
Thus replacing $\eta_{\Core}^{(t)}(p)$ by its upper bound gives
\[
 D(a\|\eta_{\Core}^{(t)}(p))\ge D(a\|\overline\eta).
\]
With the probability fixed at $\overline\eta$, the divergence
increases with the required fraction above $\overline\eta$.
Since $a\ge\underline a>\overline\eta$, it follows that
\[
 D(a\|\overline\eta)\ge D(\underline a\|\overline\eta).
\]
Finally, $I_{\JR}(p)\le\overline I$, so
\[
 \begin{aligned}
 g_{\Core}^{(t)}(p)
 &=D(a\|\eta_{\Core}^{(t)}(p))-I_{\JR}(p)\\
 &\ge D(\underline a\|\overline\eta)-\overline I
 >0.
 \end{aligned}
\]
The same bounds apply to every allowed choice in the region,
which proves the assertion.
\end{proof}

\paragraph{Certificate construction and coverage.}
We repeatedly split the initial parameter region into smaller regions.
We stop splitting a region once it contains no required parameter choices,
is covered by an analytical result, or has bounds proving the required
strict rate comparisons throughout it. A region settled in one of these
ways becomes a \emph{leaf}; otherwise, it is split again.
The completed certificate must settle every region.
Each split retains both halves, so the leaves cover the initial region
without gaps.
Integer ranges are split at their middle integer; continuous intervals
are split at their midpoint, with other coordinates unchanged.

For $\textup{C/B-1}$, the initial region, in coordinate order $(k,a,p)$, is
\[
 B_0=\{3,\ldots,255\}\times[0,1]\times[1/256,1/2].
\]
This region covers the required range in \eqref{cc:eq:cb1-target}.

\paragraph{Verification on each leaf.}
We now explain how the certificate settles each leaf using
\cref{cc:positive-region-test}.
A leaf containing no required parameter choices needs no comparison.
Points satisfying $p\le1/(k+1)$ are already covered by
\cref{lem:cb-low-density-comparison}.
For the remaining points, the verifier constructs the upper bounds
required by \eqref{cc:eq:c2-uniform-bounds}, then checks
\eqref{cc:eq:c2-rate-checks}.

\emph{An upper bound on the core qualifying probability.}
The following lemma supplies the probability bound required in
\eqref{cc:eq:c2-uniform-bounds}.

\begin{lemma}[A uniform upper bound on core qualification]
\label[lemma]{cc:c2-core-upper-bound}
Consider a parameter region
\[
 k_l \le k \le k_u,\qquad
 t/k\in[a_l,a_u],\qquad p\in[p_l,p_u],
\]
where $3\le k_l\le k_u$ are integers,
$0\le a_l\le a_u\le1$, and $0<p_l\le p_u<1$.
Let $\overline a$ be the upper quota bound from
\eqref{cc:eq:c2-quota-bounds}, and define
\begin{equation}\label{cc:eq:c2-core-upper-bound}
 \overline\eta
 =\min\left\{
 \frac12,\;
 \frac{\overline a}{1+\overline a},\;
 \frac12\exp\!\left[-\frac98p_l(1-\overline a)\sqrt{k_l}\right],
 \;B_{\mathrm{bin}}
 \right\},
\end{equation}
where
\begin{equation}\label{cc:eq:c2-binomial-upper-bound}
 b_{\max}=\lfloor\overline a k_u\rfloor,
 \qquad B_{\mathrm{bin}}=\CBRPr[X>Y],
\end{equation}
with independent $X\sim\CBRBin(b_{\max},p_u)$ and
$Y\sim\CBRBin(k_l,p_l)$.
For every allowed $k,t,p$ with $3\le t\le k$ and every
outsider count $M\ge2$,
\[
 \eta_{\Core}^{(t)}(p)\le\overline\eta.
\]
\end{lemma}
\begin{proof}
Fix any allowed $k,t,p$, and put $a=t/k$.
We show that each of the four terms bounds $\eta_{\Core}^{(t)}(p)$.

\emph{The first two terms.}
By \cref{lem:cb-partial-probability-bounds},
\[
 \eta_{\Core}^{(t)}(p)<\frac12,
 \qquad
 \eta_{\Core}^{(t)}(p)\le\frac{a}{1+a}
 \le\frac{\overline a}{1+\overline a},
\]
since $a\le\overline a$ and $a/(1+a)$ increases with $a$.

\emph{The exponential term.}
Here $r_t=\min(t,M)\ge2$, so \cref{lem:cb-partial-probability-bounds} applies and gives
\[
 \eta_{\Core}^{(t)}(p)
 \le\frac12\exp\!\left[-\frac98p(1-a)\sqrt{k}\right].
\]
Throughout the region, $p\ge p_l$, $a\le\overline a\le1$,
and $k\ge k_l$. Hence
\[
 p(1-a)\sqrt{k}
 \ge p_l(1-\overline a)\sqrt{k_l}.
\]
Substituting this lower bound in the negative exponent proves
that the third term is an upper bound.

\emph{The binomial term.}
By \cref{lem:cb-size-reduction}, allowing $t$ outsiders gives
\[
 \eta_{\Core}^{(t)}(p)
 \le\CBRPr[X_0>Y_0],
 \qquad
 X_0\sim\CBRBin(t,p),\quad Y_0\sim\CBRBin(k,p),
\]
with independent counts.
Since $t/k\le\overline a$ and $k\le k_u$, the integer $t$
satisfies $t\le b_{\max}$.
Also, $p\le p_u$, $k\ge k_l$, and $p\ge p_l$.
Thus $X$ is stochastically larger than $X_0$, while $Y$ is
stochastically smaller than $Y_0$. Consequently,
\[
 \eta_{\Core}^{(t)}(p)\le\CBRPr[X_0>Y_0]
 \le\CBRPr[X>Y]=B_{\mathrm{bin}}.
\]
Every term in \eqref{cc:eq:c2-core-upper-bound} is therefore
an upper bound, so their minimum is an upper bound as well.
\end{proof}

\emph{An upper bound on the JR rate.}
The next lemma supplies the rate bound required in
\eqref{cc:eq:c2-uniform-bounds}.

\begin{lemma}[A uniform upper bound on the JR rate]
\label[lemma]{cc:c2-jr-upper-bound}
Let $3\le k_l\le k_u$ be integers and $0<p_l\le p_u<1$.
Define
\begin{equation}\label{cc:eq:c2-jr-probability-lower-bound}
 \eta_*=
 \min\left\{
 p_l(1-p_l)^{k_u},\;
 p_u(1-p_u)^{k_u}
 \right\}
\end{equation}
and
\begin{equation}\label{cc:eq:c2-jr-upper-bound}
 \overline I=
 \begin{cases}
 D(1/k_l\|\eta_*), & k_l=3,\\[3pt]
 \min\{D(1/k_l\|\eta_*),-\log(1-p_u)\}, & k_l\ge4.
 \end{cases}
\end{equation}
For every integer $k\in\{k_l,\ldots,k_u\}$ and every
$p\in[p_l,p_u]$ satisfying $p\ge1/(k+1)$, the JR rate satisfies
\[
 I_{\JR}(p)=D(1/k\|p(1-p)^k)\le\overline I.
\]
When $k_l=3$, this bound also holds without the restriction
$p\ge1/(k+1)$.
\end{lemma}
\begin{proof}
\emph{Step 1: bound the JR qualifying probability from below.}
Put $f(q)=q(1-q)^{k_u}$. Its derivative is
\[
 f'(q)=(1-q)^{k_u-1}\bigl[1-(k_u+1)q\bigr].
\]
Thus $f$ increases up to $q=1/(k_u+1)$ and decreases thereafter.
Its minimum on $[p_l,p_u]$ must therefore occur at an endpoint,
so $f(p)\ge\eta_*$ throughout that interval.
Since $k\le k_u$ and $0<1-p<1$, we obtain
\[
 \eta_{\JR}(k,p)=p(1-p)^k
 \ge p(1-p)^{k_u}=f(p)\ge\eta_*.
\]

\emph{Step 2: convert this into an upper bound on the JR rate.}
The maximum of $p(1-p)^k$ on $(0,1)$ occurs at $p=1/(k+1)$
and is less than $1/(k+1)$. Consequently,
\[
 0<\eta_*\le\eta_{\JR}(k,p)<\frac1k\le\frac1{k_l}.
\]
Below the required fraction, decreasing the qualifying probability
increases binary KL divergence. Increasing the required fraction
also increases it. Hence
\[
 \begin{aligned}
 I_{\JR}(p)
 &=D(1/k\|\eta_{\JR}(k,p))\\
 &\le D(1/k\|\eta_*)\\
 &\le D(1/k_l\|\eta_*).
 \end{aligned}
\]
This bound holds for every $p\in[p_l,p_u]$ and proves the
$k_l=3$ case.

\emph{Step 3: use the additional bound when $k_l\ge4$.}
Now $k\ge4$. If $p\ge1/(k+1)$, \cref{lem:cb-jr-upper-bound} gives
\[
 I_{\JR}(p)<-\log(1-p)\le-\log(1-p_u).
\]
Both terms in the minimum defining $\overline I$ are therefore
upper bounds on $I_{\JR}(p)$, so their minimum is an upper bound as well.
\end{proof}

\emph{The final checks.}
Using the outward arithmetic of \cref{cc:arithmetic},
the verifier establishes
\[
 \overline\eta<\underline a,
 \qquad
 D(\underline a\|\overline\eta)>\overline I
\]
on every leaf requiring a rate comparison.
The bounds in \cref{cc:c2-core-upper-bound,cc:c2-jr-upper-bound}
establish \eqref{cc:eq:c2-uniform-bounds} on the remaining points;
the strict checks establish
\eqref{cc:eq:c2-rate-checks}.
By \cref{cc:positive-region-test}, every required rate gap on
such a leaf is therefore positive.

\subsubsection{C/B-2: positive partial-size gaps up to the full root}\label{cc:high}

\paragraph{Target claim.}
C/B-2 supplies the remaining comparisons in
\cref{lem:cb-finite-large-prefix}. C/B-1 covers $p\le1/2$,
and \cref{lem:cb-two-outsider-partial-gaps} covers size two and $M=2$.
The smaller alternatives are covered by
\cref{lem:cb-high-small-size-gaps}, since
\cref{lem:cb-full-root-upper-bound} gives
$p_{\mathrm{full}}^{\Core}(k,M)<4/5$.
It therefore remains to establish
\begin{equation}\label{cc:eq:cb2-target}
 g_{\Core}^{(t)}(p)>0
 \qquad\left(
 \begin{gathered}
 48\le k\le255,\quad M\ge3,\quad k/2<t<k,\\
 1/2\le p\le p_{\mathrm{full}}^{\Core}(k,M)
 \end{gathered}\right).
\end{equation}

\paragraph{Sufficient inequalities.}
\emph{The same interval test as in C/B-1.}
Fix $k,M,t$ and a closed density interval $[p_l,p_u]\subset[1/2,4/5]$.
By \cref{lem:cb-partial-probability-bounds,lem:cb-jr-upper-bound},
the qualifying probability is nonincreasing on this interval,
whereas the JR rate increases. Thus, throughout $[p_l,p_u]$,
\[
 \eta_{\Core}^{(t)}(p)\le\overline\eta
 :=\eta_{\Core}^{(t)}(p_l),\qquad
 I_{\JR}(p)\le\overline I:=I_{\JR}(p_u).
\]
These are precisely the bounds required by
\cref{cc:positive-region-test}, with the fixed required voter fraction $a=t/k$.
It therefore suffices to verify
\begin{equation}\label{cb16r:pos-leaf}
 \overline\eta<t/k,\qquad
 D(t/k\|\overline\eta)-\overline I
 =D(t/k\|\eta_{\Core}^{(t)}(p_l))-I_{\JR}(p_u)>0.
\end{equation}
Indeed, KL monotonicity gives
\[
 g_{\Core}^{(t)}(p)
 \ge D(t/k\|\overline\eta)-\overline I>0
 \qquad(p_l\le p\le p_u).
\]
The verifier evaluates the endpoint quantities outward, using
an upper probability bound and an upper JR-rate bound.
These bounds must satisfy the same two strict checks.

\emph{A shortcut for covering several deficits at once.}
The following lemma establishes positivity for a range of deficits
using two scalar checks whenever its endpoint conditions hold.

\begin{lemma}[A sufficient test for a range of deficits]
\label{cc:cb2-deficit-test}
Fix $48\le k\le255$ and $3\le s\le k-1$.
Let $\kappa_s$ be as in \cref{lem:cb-partial-probability-bounds},
and put
\[
 \begin{aligned}
 Q_s(p)&=\Prb[\CBRBin(s,p)>\CBRBin(s,p)],\\
 d_{\max}&=\min(\lfloor k/2\rfloor,k-s),\qquad
 \lambda_s=-\log(1-\kappa_s/2),\\
 H_{k,s}(d)&=(k-d)\lambda_s+\log Q_s(4/5)-1-\log(k/d),
 \end{aligned}
\]
where the two binomial counts are independent.
Suppose integers $1\le d_l\le d_u\le d_{\max}$ satisfy
\begin{equation}\label{cc:eq:cb2-deficit-checks}
 H_{k,s}(d_l)>0,\qquad H_{k,s}(d_u)>0.
\end{equation}
Then, for every integer $d_l\le d\le d_u$ and every outsider
count $M$ with $\min(k-d,M)=s$,
\[
 g_{\Core}^{(k-d)}(p)>0
 \qquad(1/2\le p\le p_{\mathrm{full}}^{\Core}(k,M)).
\]
\end{lemma}
\begin{proof}
Put $t=k-d$ and $r=\min(k,M)\ge s$.
By \cref{lem:cb-full-root-upper-bound}, every required density satisfies
$p\le p_{\mathrm{full}}^{\Core}(k,M)<4/5$.
The probability penalty in \eqref{eq:cb-probability-penalty},
with $p\ge1/2$, gives
\[
 \eta_{\Core}^{(t)}(p)
 \le Q_s(p)(1-p\kappa_s)^d
 \le Q_s(p)e^{-d\lambda_s}.
\]
Using $h(d/k)\le(d/k)[1+\log(k/d)]$ and
$Q_s(p)\ge Q_s(4/5)$, the entropy bound yields
\[
 \begin{aligned}
 I_{\Core}^{(t)}(p)+\log Q_s(p)
 &\ge\frac dk\log Q_s(p)
       +\frac{td}{k}\lambda_s-h(d/k)\\
 &\ge\frac dk H_{k,s}(d).
 \end{aligned}
\]
Before and at the full-size crossing,
\[
 I_{\JR}(p)\le I_{\Core}^{(k)}(p)
 =-\log Q_r(p)\le-\log Q_s(p).
\]
Consequently,
\begin{equation}\label{cc:eq:cb2-deficit-bound}
 g_{\Core}^{(t)}(p)
 \ge I_{\Core}^{(t)}(p)+\log Q_s(p)
 \ge\frac dk H_{k,s}(d).
\end{equation}
Finally, $H_{k,s}''(d)=-1/d^2<0$.
Concavity and \eqref{cc:eq:cb2-deficit-checks} give
$H_{k,s}(d)>0$ throughout $[d_l,d_u]$, proving the claim.
\end{proof}

\paragraph{Certificate construction and coverage.}
\emph{Settling a range of deficits.}
For every integer $48\le k\le255$ and $3\le s\le k-1$,
the certificate specifies a cutoff
$1\le d_{\mathrm{cut}}\le d_{\max}+1$.
If $d_{\mathrm{cut}}\le d_{\max}$, the verifier checks
\[
 H_{k,s}(d_{\mathrm{cut}})>0,\qquad H_{k,s}(d_{\max})>0.
\]
By \cref{cc:cb2-deficit-test}, these checks establish positive
gaps for every $d_{\mathrm{cut}}\le d\le d_{\max}$
throughout the required density prefix.
If $d_{\mathrm{cut}}=d_{\max}+1$, no deficit is settled this way.

\emph{Subdividing the remaining density intervals.}
For each remaining $1\le d<d_{\mathrm{cut}}$, the verifier
checks opposite strict full-gap signs at rational endpoints $l,u$.
By \cref{cc:integer-rate-comparison,lem:cb-full-crossing}, these give
\[
 1/2<l<p_{\mathrm{full}}^{\Core}(k,s)<u<4/5.
\]
It then repeatedly bisects $[1/2,u]$, retaining both closed
halves, until every leaf satisfies \eqref{cb16r:pos-leaf}.
The leaf intervals therefore cover the entire prefix.

For an actual alternative with $r_t=s$ and $r=\min(k,M)\ge s$,
outsider monotonicity gives
\[
 p_{\mathrm{full}}^{\Core}(k,M)
 \le p_{\mathrm{full}}^{\Core}(k,s)<u.
\]
Thus the verified prefix includes the full-size root for
every actual outsider count producing $s$.

Every required deficit is settled by either the deficit-range
test or the interval comparisons.
Together with the analytical exclusions and C/B-1, this proves
\eqref{cc:eq:cb2-target} and hence
\cref{lem:cb-finite-large-prefix}.

\subsubsection{C/B-3: first departure and the negative penultimate gap}\label{cc:small}

\paragraph{Target claim.}
C/B-3 establishes the first-root conclusions in
\cref{lem:cb-finite-small-prefix} for $3\le k\le47$ and $3\le M\le k$.
The case $M=2$ is covered by \cref{lem:cb-two-outsider-partial-gaps},
and saturation extends the finite outsider range to every $M\ge k$.
C/B-1 already gives positivity up to $p=1/2$.
Writing $p_{\min}^{\Core}=\min\{p_{\mathrm{full}}^{\Core},p_{\mathrm{pen}}^{\Core}\}$,
we must show that exactly one size $t_*\in\{k-1,k\}$ reaches JR first:
\begin{equation}\label{cc:eq:cb3-target}
 \begin{aligned}
 g_{\Core}^{(t)}(p)&>0
 &&(2\le t\le k,\quad 0<p<p_{\min}^{\Core}),\\
 g_{\Core}^{(t_*)}(p_{\min}^{\Core})&=0,\qquad
 g_{\Core}^{(t)}(p_{\min}^{\Core})>0
 &&(2\le t\le k,\quad t\ne t_*).
 \end{aligned}
\end{equation}
If $t_*=k-1$, we also need
\begin{equation}\label{cc:eq:cb3-continuation}
 \begin{aligned}
 \bigl(g_{\Core}^{(k-1)}\bigr)'(p_{\mathrm{pen}}^{\Core})&<0,\\
 g_{\Core}^{(k-1)}(p)&<0
 \qquad(p_{\mathrm{pen}}^{\Core}<p\le p_{\mathrm{full}}^{\Core}).
 \end{aligned}
\end{equation}
These conditions imply that the first root is simple and that
$p_{\mathrm{pen}}^{\Core}\ne p_{\mathrm{full}}^{\Core}$.

\paragraph{Sufficient inequalities.}
Positive gaps are checked by \cref{cc:positive-region-test} and
\eqref{cb16r:pos-leaf}, as in C/B-2.
For negative gaps, we instead bound the core rate from above and
the JR rate from below. The following lemma states the sufficient test.

\begin{lemma}[A sufficient test for a negative penultimate gap]
\label{cc:cb3-negative-test}
Fix $k\ge3$, $M\ge2$, and $1/2\le p_l\le p_u<1$.
Suppose constants $\underline\eta,\underline I$ satisfy
\begin{equation}\label{cc:eq:cb3-negative-bounds}
 0<\underline\eta\le\eta_{\Core}^{(k-1)}(p_u),
 \qquad \underline I\le I_{\JR}(p_l).
\end{equation}
If
\begin{equation}\label{cb16r:neg-leaf}
 D((k-1)/k\|\underline\eta)-\underline I<0,
\end{equation}
then
\[
 g_{\Core}^{(k-1)}(p)<0\qquad(p_l\le p\le p_u).
\]
\end{lemma}
\begin{proof}
By \cref{lem:cb-partial-probability-bounds,lem:cb-jr-upper-bound},
qualification is nonincreasing and the JR rate increases on $[1/2,1)$.
Together with \cref{prop:mechanism-rare-regime}, this gives
\[
 \underline\eta\le\eta_{\Core}^{(k-1)}(p_u)
 \le\eta_{\Core}^{(k-1)}(p)<(k-1)/k,
 \qquad I_{\JR}(p)\ge\underline I.
\]
KL monotonicity therefore yields
\[
 g_{\Core}^{(k-1)}(p)
 \le D((k-1)/k\|\underline\eta)-\underline I<0.
\]
\end{proof}

The positive and negative interval tests establish the gap conditions
in the following proposition. Its root signs are checked by
\eqref{cc:eq:integer-core-gap-sign}. 
The derivative condition is
bounded over the entire root bracket as explained below.

\begin{proposition}[Sufficient tests for the first rate equality]
\label{cc:cb3-first-root-test}
Fix $3\le k\le47$ and $3\le M\le k$.
Suppose rational endpoints $l_F,u_F$ satisfy
\begin{equation}\label{cc:eq:cb3-full-bracket}
 g_{\Core}^{(k)}(l_F)>0>g_{\Core}^{(k)}(u_F),\qquad
 1/2<l_F<u_F<1.
\end{equation}
Then the following implications hold.
\begin{enumerate}
\item If
\begin{equation}\label{cc:eq:cb3-full-first-check}
 g_{\Core}^{(t)}(p)>0
 \qquad(3\le t\le k-1,\quad 1/2\le p\le u_F),
\end{equation}
then full size is the unique first size to reach JR:
\[
 p_{\min}^{\Core}=p_{\mathrm{full}}^{\Core}
 <p_{\mathrm{pen}}^{\Core}.
\]

\item Suppose rational $1/2<l<u<u_F$ satisfy
\begin{equation}\label{cc:eq:cb3-root-checks}
 \begin{gathered}
 g_{\Core}^{(k-1)}(l)>0>g_{\Core}^{(k-1)}(u),\qquad
 g_{\Core}^{(k)}(u)>0,\\
 \bigl(g_{\Core}^{(k-1)}\bigr)'(p)<0\qquad(l\le p\le u).
 \end{gathered}
\end{equation}
Suppose also that
\begin{equation}\label{cc:eq:cb3-pen-first-checks}
 \begin{aligned}
 g_{\Core}^{(k-1)}(p)&>0
 &&(1/2\le p\le l),\\
 g_{\Core}^{(t)}(p)&>0
 &&(3\le t\le k-2,\quad 1/2\le p\le u),\\
 g_{\Core}^{(k-1)}(p)&<0
 &&(u\le p\le u_F).
 \end{aligned}
\end{equation}
Then penultimate size is the unique first size to reach JR:
\[
 l<p_{\min}^{\Core}=p_{\mathrm{pen}}^{\Core}
 <u<p_{\mathrm{full}}^{\Core}.
\]
Its first root has strictly negative derivative, and
\[
 g_{\Core}^{(k-1)}(p)<0
 \qquad(p_{\mathrm{pen}}^{\Core}<p\le p_{\mathrm{full}}^{\Core}).
\]
\end{enumerate}
In either case, \eqref{cc:eq:cb3-target} holds.
\end{proposition}
\begin{proof}
The full-size sign checks and \cref{lem:cb-full-crossing} give
\[
 l_F<p_{\mathrm{full}}^{\Core}<u_F.
\]
C/B-1 and the analytical size-two and full-size comparisons already
exclude equalities at or below $1/2$.

In the first case, all partial-size gaps remain positive through
the full-size root, so only full size reaches JR there.
Its root is simple by \cref{lem:cb-full-crossing}.

In the second case, the penultimate endpoint signs give a root in $(l,u)$.
The strictly negative derivative makes it unique within that bracket
and simple. The positive prefix excludes an earlier penultimate root,
while the competing-size comparisons exclude every other size.
Since $g_{\Core}^{(k)}(u)>0$, the full-size root lies above $u$.
The derivative condition gives negative penultimate gaps from its
root through $u$; the final interval comparison extends this
negativity through the full-size root.
\end{proof}

\emph{Verifying the derivative condition.}
The following lemma gives the derivative formula and the sufficient
test used on each penultimate root bracket.

\begin{lemma}[A sufficient test for a negative penultimate derivative]
\label{cc:cb3-derivative-test}
Fix $k\ge3$ and $M\ge2$, and put
$s=\min(k-1,M)$ and $a=(k-1)/k$.
For every $0<p<1$,
\[
 \begin{aligned}
 \bigl(\eta_{\Core}^{(k-1)}\bigr)'(p)
 ={}&s\CBRPr[\CBRBin(s-1,p)=\CBRBin(s+1,p)]\\
 &-(s+1)\CBRPr[\CBRBin(s,p)=\CBRBin(s,p)+1],
 \end{aligned}
\]
where the two counts in each probability are independent.
Moreover,
\begin{equation}\label{cc:eq:cb3-gap-derivative}
 \begin{aligned}
 \bigl(g_{\Core}^{(k-1)}\bigr)'(p)
 ={}&\bigl(\eta_{\Core}^{(k-1)}\bigr)'(p)
 \frac{\eta_{\Core}^{(k-1)}(p)-a}
      {\eta_{\Core}^{(k-1)}(p)(1-\eta_{\Core}^{(k-1)}(p))}\\
 &-\frac{\eta_{\JR}(p)-1/k}{1-\eta_{\JR}(p)}
  \left(\frac1p-\frac{k}{1-p}\right).
 \end{aligned}
\end{equation}
Let $1/2<l<u<1$.
If outward evaluation of the right-hand side throughout $[l,u]$
gives an upper bound $U<0$, then
\[
 \bigl(g_{\Core}^{(k-1)}\bigr)'(p)\le U<0
 \qquad(l\le p\le u).
\]
If also $g_{\Core}^{(k-1)}(l)>0>g_{\Core}^{(k-1)}(u)$,
the bracket contains exactly one zero, and that zero is simple.
\end{lemma}
\begin{proof}
The penultimate alternative gains $s$ outsiders and omits $s+1$ winners.
Differentiate the approval probabilities of these two groups separately.
Adding one approved outsider changes qualification precisely when
the remaining gained and lost approval counts are equal, giving
the first term in the probability derivative.
Adding one approved omitted winner removes qualification precisely
when gains exceed the remaining losses by one, giving the second term.

For the rate derivative, use
\[
 \frac{\partial}{\partial\eta}D(a\|\eta)
 =\frac{\eta-a}{\eta(1-\eta)},\qquad
 \eta_{\JR}'(p)=\eta_{\JR}(p)
 \left(\frac1p-\frac{k}{1-p}\right).
\]
The chain rule gives \eqref{cc:eq:cb3-gap-derivative}.

A valid upper bound $U<0$ proves that the gap strictly decreases
throughout $[l,u]$. Opposite endpoint signs then give a unique
zero by continuity. Its derivative is strictly negative, so it is simple.
\end{proof}

\paragraph{Certificate construction and coverage.}
For every integer $3\le k\le47$ and $3\le M\le k$, the verifier
checks the hypotheses of \cref{cc:cb3-first-root-test}, using either
its full-size or its penultimate-size case.
The intervals requiring comparison are summarized below.
\begin{center}\small
\begin{tabular}{@{}lll@{}}
\toprule
First size & Required comparison & Density interval\\\midrule
$k$ & $g_{\Core}^{(t)}>0$, $3\le t\le k-1$ & $[1/2,u_F]$\\[3pt]
$k-1$ & $g_{\Core}^{(t)}>0$, $3\le t\le k-2$ & $[1/2,u]$\\[3pt]
$k-1$ & $g_{\Core}^{(k-1)}>0$ & $[1/2,l]$\\[3pt]
$k-1$ & $\bigl(g_{\Core}^{(k-1)}\bigr)'<0$ & $[l,u]$\\[3pt]
$k-1$ & $g_{\Core}^{(k-1)}<0$ & $[u,u_F]$\\
\bottomrule
\end{tabular}
\end{center}
Each positive- or negative-gap interval is repeatedly bisected,
retaining both closed halves. Positive leaves satisfy
\eqref{cb16r:pos-leaf}; negative leaves satisfy
\cref{cc:eq:cb3-negative-bounds,cb16r:neg-leaf}.
By \cref{cc:positive-region-test,cc:cb3-negative-test}, these checks
establish the required sign throughout each leaf.
The leaves therefore cover the whole initial interval, including
all shared endpoints. The derivative condition on $[l,u]$ is established
by \cref{cc:cb3-derivative-test}, using a strictly negative upper bound
for \eqref{cc:eq:cb3-gap-derivative} on that whole bracket.
In the penultimate case, the positive prefix,
derivative bracket, and negative continuation meet at $l$ and $u$,
so no density is left unchecked.

All required sizes are included in these comparisons or covered
analytically. The hypotheses of \cref{cc:cb3-first-root-test} therefore
hold for every finite pair, proving
\cref{cc:eq:cb3-target,cc:eq:cb3-continuation}.
The analytical $M=2$ result and saturation give the remaining outsider
counts in \cref{lem:cb-finite-small-prefix}.

\paragraph{Certificate data and verification.}
The three C/B certificates and their verifiers are
\begin{center}\small
\begin{tabular}{@{}lll@{}}
\toprule
Family & Certificate data & Verification code\\\midrule
C/B-1 & \nolinkurl{cb/data/cb_1.json} & \nolinkurl{cb/code/verify_bounds.py}\\[4pt]
C/B-2 & \nolinkurl{cb/data/cb_2.json} & \nolinkurl{cb/code/verify_high.py}\\[4pt]
C/B-3 & \nolinkurl{cb/data/cb_3.json} & \nolinkurl{cb/code/verify_small.py}\\
\bottomrule
\end{tabular}
\end{center}
To reproduce all three C/B verifications, run from the repository root:
\begin{verbatim}
python -B certificates/verify.py --family cb \
  --workers 4 --output /tmp/certificate-cb
\end{verbatim}
\endgroup

\subsection{EJR versus Baseline}\label{app:eb-hybrid-certificate}
\begingroup
\newcommand{\EBbin}{\operatorname{Bin}}
\allowdisplaybreaks[2]
\emergencystretch=2em
This subsection collects the certificates for the results on EJR versus baseline.
We use the probabilities $\eta_{\EJR}^{(t)}$, rates $I_{\EJR}^{(t)}$,
and gaps $g_{\EJR}^{(t)}=I_{\EJR}^{(t)}-I_{\JR}$ from the main text.
For bounds that vary the outsider count separately, define, for
integers $1\le\nu\le t\le k$,
\[
 \eta_{\EJR}^{(t,\nu)}(p)
 :=p^t\Prb[\EBbin(k-t+\nu,p)<\nu].
\]
Thus $\eta_{\EJR}^{(t)}=\eta_{\EJR}^{(t,r_t)}$ for
$r_t=\min(t,M)$, by \cref{lem:eb-size-reduction}.

\paragraph{Sufficient inequalities on a density interval.}
\label{app:eb-certificate-predicates}
All three families use the following test. It bounds the qualifying
probability from above and the JR rate from above, giving a lower
bound on the rate gap throughout a closed density interval.

\begin{lemma}[A sufficient test for a positive EJR gap on an interval]
\label{lem:eb-certificate-cell}
Fix integers $k\ge4$, $2\le t<k$, and $1\le\nu\le t$.
Let $1/(k+1)\le p_l\le p_u<1$. For every $p\in[p_l,p_u]$,
\begin{equation}\label{ebhybrid:eq:cell}
 \eta_{\EJR}^{(t,\nu)}(p)\le
 p_u^t\Prb[\EBbin(k-t+\nu,p_l)<\nu],
 \qquad I_{\JR}(p)\le I_{\JR}(p_u).
\end{equation}
Let $\bar\eta$ and $\bar I$ be upper bounds on the two
right-hand sides, respectively. If
\begin{equation}\label{ebhybrid:eq:cell-test}
 0<\bar\eta<t/k,\qquad D(t/k\|\bar\eta)-\bar I>0,
\end{equation}
then
\begin{equation}\label{cc:eq:eb-positive-interval}
 D(t/k\|\eta_{\EJR}^{(t,\nu)}(p))-I_{\JR}(p)
 \ge D(t/k\|\bar\eta)-\bar I>0
 \qquad(p_l\le p\le p_u).
\end{equation}
The simpler probability bound $\eta_{\EJR}^{(t,\nu)}(p)\le p_u^t$
is also valid.
\end{lemma}
\begin{proof}
The factor $p^t$ increases with $p$, whereas
$\Prb[\EBbin(k-t+\nu,p)<\nu]$ decreases.
Bounding the first factor at $p_u$ and the second at $p_l$
proves the first inequality in \eqref{ebhybrid:eq:cell}.
Also,
\[
 \eta_{\JR}'(p)=(1-p)^{k-1}[1-(k+1)p]\le0
 \qquad(p\ge1/(k+1)).
\]
Since $0<\eta_{\JR}<1/k$, this makes $I_{\JR}$ nondecreasing
on the interval, proving the second inequality.
Under \eqref{ebhybrid:eq:cell-test},
$0<\eta_{\EJR}^{(t,\nu)}(p)\le\bar\eta<t/k$.
Binary KL decreases in its second argument below $t/k$, so
\eqref{cc:eq:eb-positive-interval} follows.
Dropping the binomial factor gives the simpler bound $p_u^t$.
\end{proof}

\paragraph{Integer evaluation of the qualifying probabilities.}
\label{app:eb-certificate-arithmetic}
For $d=k-t$, the binomial tail can be written as
\begin{equation}\label{cc:eq:eb-finite-tail}
 \Prb[\EBbin(d+\nu,p)<\nu]
 =1-p^\nu\sum_{j=0}^{d}\binom{\nu+j-1}{j}(1-p)^j.
\end{equation}
At rational endpoints, \eqref{cc:eq:eb-finite-tail} uses only
rational operations. Together with \cref{cc:rational-logarithm},
it supplies rigorous upper bounds $\bar\eta$ and $\bar I$ for
\cref{lem:eb-certificate-cell}. A strictly positive lower bound
in \eqref{ebhybrid:eq:cell-test} therefore proves a positive gap
throughout the closed density interval.

\paragraph{Locating the full-size root.}\label{app:eb-certificate-coverage}
By \cref{lem:eb-full-crossing}, opposite full-gap signs at rational
endpoints locate the unique full-size root:
\begin{equation}\label{cert:eb-root-bracket}
 g_{\EJR}^{(k)}(p_l)>0>g_{\EJR}^{(k)}(p_u)
 \quad\Longrightarrow\quad
 p_l<p_{\mathrm{full}}^{\EJR}(k,M)<p_u.
\end{equation}
At these endpoints, the qualifying probabilities are rational.
The signs can therefore be established by
\cref{cc:integer-rate-comparison} or by rigorous rate enclosures
using \cref{cc:rational-logarithm}. 

\subsubsection{E/B-1: intermediate-size prefixes}\label{cert:eb-1}

\paragraph{Target claim.}
E/B-1 establishes item~(1) of \cref{ebhybrid:lem:finite},
used in \cref{lem:eb-smaller-size-exclusion}.
After the elementary and sparse exclusions, it remains to prove
\begin{equation}\label{cert:eb1-target}
 g_{\EJR}^{(t)}(p)>0
 \qquad\left(
 \begin{gathered}
 4\le k<256,\quad 3\le t\le k-2,\quad 3\le M\le t,\\
 1/(k+1)\le p\le p_{\mathrm{full}}^{\EJR}(k,M)
 \end{gathered}\right).
\end{equation}
For $M\ge t$, the size-$t$ probability is unchanged, while the full-size
root is no larger than at $M=t$. Thus the displayed outsider range
also covers every larger actual $M$.

\paragraph{Sufficient inequalities.}
For each $(k,t)$, the density-independent entropy test in
\cref{ebhybrid:lem:entropy} may already establish positivity for
every density and outsider count. The following test covers
ranges of outsider counts for the remaining pairs.

\begin{lemma}[A sufficient test for a range of outsider counts]
\label{cc:eb-outsider-prefix-test}
Fix integers $k\ge4$, $2\le t<k$, and $3\le M_l\le M_u\le k$.
Suppose rational endpoints $p_l,p_u$ satisfy the full-gap signs
in \eqref{cert:eb-root-bracket} for outsider count $M_l$, with
$1/(k+1)\le p_l<p_u<1$.
Suppose closed intervals cover $[1/(k+1),p_u]$, and on every
interval the bounds and sufficient inequalities in
\cref{lem:eb-certificate-cell} hold with $\nu=\min(t,M_u)$.
Then
\begin{equation}\label{cc:eq:eb-outsider-prefix}
 g_{\EJR}^{(t)}(p)>0
 \qquad\left(
 \begin{gathered}
 M_l\le M\le M_u,\quad M\text{ an integer},\\
 1/(k+1)\le p\le p_{\mathrm{full}}^{\EJR}(k,M)
 \end{gathered}\right).
\end{equation}
\end{lemma}
\begin{proof}
For every integer $M$ in this range, outsider monotonicity gives
\[
 \begin{aligned}
 \eta_{\EJR}^{(t)}(p)
 &\le\eta_{\EJR}^{(t,\min(t,M_u))}(p),\\
 p_{\mathrm{full}}^{\EJR}(k,M)
 &\le p_{\mathrm{full}}^{\EJR}(k,M_l)<p_u.
 \end{aligned}
\]
The probability inequality follows from \cref{lem:eb-size-reduction}.
For the root inequality, increasing $M$ increases the full-size
qualifying probability and hence decreases its gap; the unique
crossing in \cref{lem:eb-full-crossing} can therefore only move
to a smaller density.
The interval tests prove
$D(t/k\|\eta_{\EJR}^{(t,\min(t,M_u))}(p))>I_{\JR}(p)$
on the entire cover. Their probability bounds are below $t/k$,
so decreasing the probability to the actual size-$t$ qualifying
probability can only increase the rate. This proves
\eqref{cc:eq:eb-outsider-prefix}.
\end{proof}

\paragraph{Certificate construction and coverage.}
For every required integer pair $(k,t)$, the verifier either
checks the positive entropy test or covers $3\le M\le t$ by
consecutive integer ranges $M_l\le M\le M_u$.
For each range, it brackets the full-size root at $M_l$ and
checks \eqref{ebhybrid:eq:cell-test} with $\nu=M_u$ on closed
intervals covering $[1/(k+1),p_u]$.
The intervals meet at their endpoints, so no density is omitted;
in particular, the full-size root is covered.
By \cref{cc:eb-outsider-prefix-test}, these checks prove
\eqref{cert:eb1-target} for every required outsider count.
The elementary and sparse exclusions, together with saturation
at $M=t$, give item~(1) of \cref{ebhybrid:lem:finite}.
The separate analytical comparison for $k\ge256$ is
\cref{ebhybrid:thm:tail}.

\subsubsection{E/B-2: penultimate positivity at the full root}\label{cert:eb-2}

\paragraph{Target claim.}
E/B-2 establishes item~(2) of \cref{ebhybrid:lem:finite},
used in \cref{lem:eb-eventual-positive-root-gap}.
The remaining finite comparison is
\begin{equation}\label{cert:eb2-target}
 g_{\EJR}^{(k-1)}(p_{\mathrm{full}}^{\EJR}(k,M))>0
 \qquad(56\le k<256,\quad 3\le M\le k).
\end{equation}
The $M=2$ cases are analytical, $M\ge k$ uses saturation,
and \cref{ebhybrid:thm:tail} covers $k\ge256$.

\paragraph{Sufficient inequalities.}
Here it is enough to prove positivity on a bracket containing
the full-size root; a cover of the preceding densities is not needed.

\begin{lemma}[A sufficient test for positivity at the full-size root]
\label{cc:eb-positive-at-root-test}
Fix integers $k\ge4$ and $M\ge2$.
Suppose rational endpoints $1/(k+1)\le p_l<p_u<1$ satisfy
the full-gap signs in \eqref{cert:eb-root-bracket}.
If \eqref{ebhybrid:eq:cell-test} holds on $[p_l,p_u]$ with
$t=k-1$ and $\nu=\min(k-1,M)$, using the bounds in
\cref{lem:eb-certificate-cell}, then
\begin{equation}\label{cc:eq:eb-positive-at-root}
 g_{\EJR}^{(k-1)}(p_{\mathrm{full}}^{\EJR}(k,M))>0.
\end{equation}
\end{lemma}
\begin{proof}
The root bracket places $p_{\mathrm{full}}^{\EJR}(k,M)$ inside
$[p_l,p_u]$. By \cref{lem:eb-certificate-cell}, the penultimate
gap is strictly positive throughout that interval, hence also
at the root.
\end{proof}

\paragraph{Certificate construction and coverage.}
For every integer pair in \eqref{cert:eb2-target}, the verifier
checks both full-gap signs in \eqref{cert:eb-root-bracket} and
the sufficient inequalities \eqref{ebhybrid:eq:cell-test} on
the whole bracket.
By \cref{cc:eb-positive-at-root-test}, these checks establish
the required positivity at every full-size root.
No monotonicity of the penultimate gap evaluated along those
roots is assumed. Together with the analytical $M=2$ cases
and saturation at $M=k$, this proves item~(2) of
\cref{ebhybrid:lem:finite}.

\subsubsection{E/B-3: selected penultimate attachments}\label{cert:eb-3}

\paragraph{Target claim.}
E/B-3 establishes item~(3) of \cref{ebhybrid:lem:finite},
used in \cref{ebnew:thm:attachment}.
For the pairs
\[
 (k,M)\in\{(k,3):4\le k<256\}
 \cup\{(4,4),(5,4),(5,5),(6,4)\},
\]
the remaining density range requires
\begin{equation}\label{cert:eb3-target}
 g_{\EJR}^{(k-1)}(p)>0
 \qquad(1/(k+1)\le p\le p_{\mathrm{full}}^{\EJR}(k,M)).
\end{equation}
Sparse positivity supplies smaller densities. A pair with $M=k$
also covers every actual $M\ge k$ by saturation.

\paragraph{Sufficient inequalities.}
Apply \cref{cc:eb-outsider-prefix-test} with $t=k-1$.
For a single outsider count, take $M_l=M_u=M$.
The sufficient conditions are the full-root bracket
\eqref{cert:eb-root-bracket} and the interval inequalities
\eqref{ebhybrid:eq:cell-test} on a closed cover of
$[1/(k+1),p_u]$, with $\nu=\min(k-1,M_u)$.
They imply \eqref{cert:eb3-target} for every outsider count
in the checked range.

\paragraph{Certificate construction and coverage.}
For each integer $4\le k<256$, the required outsider counts are
\[
 \begin{cases}
 3\le M\le k,&k=4,5,\\
 3\le M\le4,&k=6,\\
 M=3,&7\le k<256.
 \end{cases}
\]
These are exactly the pairs in the target claim.
The verifier covers each required integer range and, for each
range, checks the root bracket at its smallest outsider count
and the interval inequalities at its largest reduced outsider count.
The closed density intervals meet consecutively from $1/(k+1)$
to $p_u$, so they include every density in
\eqref{cert:eb3-target}, including the full-size root itself.
By \cref{cc:eb-outsider-prefix-test}, this proves the target
throughout the required prefix. Sparse positivity and saturation
complete item~(3) of \cref{ebhybrid:lem:finite}.
The three-outsider cases with $k\ge256$ follow separately from
\cref{ebhybrid:thm:tail}.

\paragraph{Certificate data and verification.}
All three E/B families share \nolinkurl{eb/data/eb_shared.json},
verified by \nolinkurl{eb/code/verify_certificate.py}.
Their logical parts are
\begin{center}\small
\begin{tabular}{@{}ll@{}}
\toprule
Family & Parts of the shared certificate\\\midrule
E/B-1 & \nolinkurl{global}, \nolinkurl{intermediate}, \nolinkurl{roots}\\[4pt]
E/B-2 & \nolinkurl{penultimate}, \nolinkurl{roots}\\[4pt]
E/B-3 & \nolinkurl{attachment}, \nolinkurl{roots}\\
\bottomrule
\end{tabular}
\end{center}
To reproduce all three E/B verifications, run from the repository root:
\begin{verbatim}
python -B certificates/verify.py --family eb \
  --workers 4 --output /tmp/certificate-eb
\end{verbatim}
\endgroup

\subsection{FJR versus EJR}\label{app:fjr-ejr-certificates}\label{fewnew:sec:replay}\label{companion:fjrejr:start}
\begingroup
\allowdisplaybreaks[2]
\emergencystretch=2em

\renewcommand{\FEsection}{\subsubsection}
\renewcommand{\FEsubsection}{\paragraph}
\renewcommand{\FEsubsubsection}[1]{\par\smallskip\noindent\emph{#1.}\enspace}
This subsection collects the certificates for the results on FJR versus EJR.
We use the reduced probabilities $\eta_{\FJR}^{(t,\beta)}$ and rates
$I_{\FJR}^{(t,\beta)}$ from \cref{lem:fe-mechanism-reduction}.

\paragraph{Qualifying probabilities.}\label{feedit:certificate-setup}
Put $r=\min(k,M)$ and $\FEeps=1-p$.
For an alternative of size $t$, let $s=\min(t,M)$,
$d=k-t$, and $j=t-s$.
The barred full-size probability $\overline Q_*(k,r;p)$ is defined in
\eqref{fedef:eq:barred-full-maximum}.
By \eqref{few:eq:barred-rate-equivalence}, this leaves its minimum
rate comparison with JR unchanged.

\paragraph{Integer evaluation of the F/E qualifying probabilities.}
The following positive-coefficient formula gives rational probabilities
at rational densities and interval bounds between them.
For a fixed alternative $T$ and approval pattern $\ApprovalPattern$, let $i_o$, $i_l$, and $i_s$ count approvals of
its outsiders $T\setminus W$, omitted winners $W\setminus T$, and
shared winners $T\cap W$, respectively. Their ranges are
$0\le i_o\le s$, $0\le i_l\le k-j$, and $0\le i_s\le j$.
The qualifying condition is $i_l+i_s<\beta\le i_o+i_s$.
It implies $\beta\le i_o+i_l+i_s\le\beta+s-1$, so each qualifying
pattern on these $k+s$ candidates has $\beta+h$ approvals for
some $0\le h<s$.
The lower bound follows from $i_o+i_s\ge\beta$ and $i_l\ge0$;
the upper bound follows from $i_l+i_s\le\beta-1$ and $i_o\le s$.
Thus the coefficient range contains exactly $s$ possible approval
counts, indexed by $0\le h<s$.
The qualifying probability is therefore
\begin{equation}\label{fer:eq:positivepoly}
 \eta_{\FJR}^{(t,\beta)}(p)=\sum_{h=0}^{s-1}\gamma_h p^{\beta+h}(1-p)^{k+s-\beta-h},
\end{equation}
where $\gamma_h$ is the sum of
$\binom j{i_s}\binom s{i_o}\binom{k-j}{i_l}$ over
$i_l+i_s<\beta\le i_o+i_s$ and $i_o+i_l+i_s=\beta+h$. This constructs every coefficient as a nonnegative integer by counting
qualifying approval patterns.
For EJR, $\gamma_h=\binom{k-j}h$.
Indeed $\beta=t=j+s$ forces approval of all $s$ outsiders
and all $j$ shared winners. The only choice is which $h$ omitted
winners to approve, and the upper utility condition requires
$h\le s-1$.

The rate keys in \eqref{fer:eq:key} then convert these probability
bounds into integer or rational rate comparisons.
The conditions ensuring that each probability bound stays below its
required voter fraction are stated in the corresponding family.

\subsubsection{F/E-1: finite partial-size bridge}\label{support:sec:arithmetic}\label{feedit:finite-exclusion}
\FEsubsection{Target claim.}
F/E-1 supplies the finite comparison in \cref{few:cert:finite},
used for the partial-size bridge in \cref{prop:fe-partial-bridge}.
Size two and the sparse prefix are covered by
\cref{an128:thm:size2,few:lem:JR}.
The remaining comparison is
\begin{equation}\label{cert:fe1-target}
 I_{\FJR}^{(t,\beta)}(p)>
 \min\{I_{\JR}(p),-\log\overline Q_*(k,r;p)\}
 \quad\left(
 \begin{gathered}
 (k,r)\in\mathcal S_{\mathrm{FE}},\quad 8\le k\le255,\\
 3\le t<k,\quad 2\le\beta\le t,\quad 1/(k+1)\le p<1
 \end{gathered}\right),
\end{equation}
where $r=\min(k,M)$.
The analytical comparison for $k\ge256$ is \cref{few:thm:absolute}.

\FEsubsection{Sufficient inequalities.}
A partial-size rate need exceed only one of the two reference
rates in \eqref{cert:fe1-target}. 

\begin{lemma}[A sufficient rate comparison on a parameter box]
\label{cc:fe1-box-test}
Fix integers $k\ge3$, $2\le t_l\le t_u<k$, and
$1\le r_l\le r_u\le k$.
Let $1/(k+1)\le p_l\le p_u<1$.
Suppose that, throughout $[p_l,p_u]$, $\bar\eta$ bounds from above
all size-$t_u$ qualifying probabilities with reduced outsider
count $r_u$, and $\underline Q$ satisfies
\begin{equation}\label{cc:eq:fe1-box-bounds}
 \max_{2\le\beta\le t_u}\eta_{\FJR}^{(t_u,\beta)}(p)
 \le\bar\eta,
 \qquad 0<\underline Q\le\overline Q_*(k,r_l;p).
\end{equation}
The probabilities on the left use outsider count $M=r_u$.
If $0<\bar\eta<t_l/k$ and at least one of
\begin{equation}\label{cc:eq:fe1-box-checks}
 D(t_l/k\|\bar\eta)>\bar I,\qquad
 D(t_l/k\|\bar\eta)>-\log\underline Q
\end{equation}
holds, where $\bar I\ge I_{\JR}(p_u)$, then
\eqref{cert:fe1-target} holds for every integer
$t_l\le t\le t_u$, every $2\le\beta\le t$, every actual $M$
with $r_l\le\min(k,M)\le r_u$, and every $p\in[p_l,p_u]$.
\end{lemma}
\begin{proof}
By \cref{few:lem:mono}, the probability bound at $(t_u,r_u)$
bounds all qualifying probabilities in the box. Since
$\eta_{\FJR}^{(t,\beta)}\le\bar\eta<t_l/k\le t/k$, KL
monotonicity in its two arguments gives
\[
 I_{\FJR}^{(t,\beta)}(p)
 \ge D(t_l/k\|\bar\eta).
\]
The JR rate is nondecreasing for $p\ge1/(k+1)$, so
$I_{\JR}(p)\le I_{\JR}(p_u)\le\bar I$.
The full-size maximum is nondecreasing in the outsider count;
thus $\overline Q_*(k,r;p)\ge\underline Q$ and
$-\log\overline Q_*(k,r;p)\le-\log\underline Q$.
Either comparison in \eqref{cc:eq:fe1-box-checks} therefore
puts the partial rate strictly above one of its reference rates.
\end{proof}

A separate test covers the density interval approaching one.

\begin{lemma}[A sufficient comparison on a terminal density interval]
\label{cc:fe1-terminal-test}
Fix the integer ranges of \cref{cc:fe1-box-test} and let
$1/(k+1)\le p_l<1$. Put
\[
 a=t_l/k,\qquad d=k-t_u,\qquad s=\min(t_u,r_u),\qquad
 C_{\mathrm{tail}}=\binom{d+s}{s-1}.
\]
If
\begin{equation}\label{few:eq:finiteray}
 a(d+1)>1,\qquad
 [a(d+1)-1](-\log(1-p_l))
 -a\log C_{\mathrm{tail}}-h(a)>0,
\end{equation}
then every mechanism in these integer ranges satisfies
\begin{equation}\label{cc:eq:fe1-terminal-gap}
 I_{\FJR}^{(t,\beta)}(p)>-\log(1-p)>I_{\JR}(p)
 \qquad(p_l\le p<1).
\end{equation}
\end{lemma}
\begin{proof}
The disapproval bound in \cref{few:lem:rate-tools}, followed by
\cref{few:lem:mono}, bounds every qualifying probability by
\[
 \eta_U(p)=C_{\mathrm{tail}}(1-p)^{d+1}.
\]
The expression in \eqref{few:eq:finiteray} increases as $p_l$
is replaced by $p\ge p_l$, because $a(d+1)-1>0$.
Its positivity rearranges to
\[
 a\log\eta_U(p)<\log(1-p)-h(a)\le a\log a,
\]
where $h(a)\ge-a\log a$. Hence $\eta_U(p)<a$.
KL monotonicity and the entropy bound \eqref{few:eq:KLtools} give
\[
 \begin{aligned}
 I_{\FJR}^{(t,\beta)}(p)
 &\ge D(a\|\eta_U(p))\\
 &\ge-h(a)-a\log\eta_U(p)\\
 &>-\log(1-p)>I_{\JR}(p).
 \end{aligned}
\]
The last comparison is \cref{few:lem:JR}. This proves the whole
terminal interval.
\end{proof}

\FEsubsubsection{Obtaining the probability bounds}
\begin{lemma}[Uniform bounds on partial-size and full-size probabilities]
\label{cc:fe1-probability-bounds}
Fix $k\ge3$, $M\ge1$, and $0<p_l\le p_u<1$.
Put $r=\min(k,M)$.

For a partial size $2\le t<k$, put
$s=\min(t,M)$, $d=k-t$, and $j=t-s$.
Define
\[
 \bar B_z
 :=\max_{p_l\le p\le p_u}
   \Prb[\FEBin(j,p)=z]
 \qquad(0\le z\le j).
\]
For every $2\le\beta\le t$ and $p\in[p_l,p_u]$,
\begin{equation}\label{cc:eq:fe1-partial-upper-bound}
 \begin{aligned}
 \eta_{\FJR}^{(t,\beta)}(p)
 &\le \bar\eta_\beta,\\
 \bar\eta_\beta
 &:=\sum_{z=0}^{j}\bar B_z
   \Prb[\FEBin(s,p_u)\ge\beta-z]
   \Prb[\FEBin(s+d,p_l)\le\beta-z-1].
 \end{aligned}
\end{equation}
Consequently, $\bar\eta:=\max_{2\le\beta\le t}\bar\eta_\beta$
bounds every qualifying probability at size $t$.

For full size, define
\[
 \begin{aligned}
 \underline C_z
 &:=\min_{p_l\le p\le p_u}
       \Prb[\FEBin(k-r,1-p)=z]
       &&(0\le z\le k-r),\\
 F_{v,l}&:=\Prb[\FEBin(r,1-p_l)\le v]
       &&(0\le v<r),\\
 F_{v,u}&:=\Prb[\FEBin(r,1-p_u)\le v]
       &&(0\le v<r),\\
 \underline h_v
 &:=\min\{F_{v,l}(1-F_{v,l}),
           F_{v,u}(1-F_{v,u})\}
       &&(0\le v<r).
 \end{aligned}
\]
Set $\underline C_z=0$ outside $0\le z\le k-r$.
Then, throughout $[p_l,p_u]$,
\begin{equation}\label{cc:eq:fe1-full-lower-bound}
 \overline Q_*(k,r;p)
 \ge
 \underline Q
 :=
 \max_{0\le\ell<k}
 \sum_{v=0}^{r-1}
 \underline C_{\ell-v}\,\underline h_v.
\end{equation}
Alternatively, any uniform lower bound $\underline Q_k$ on
$\overline Q_*(k,k;p)$ gives
\begin{equation}\label{cc:eq:fe1-noise-lower-bound}
 \overline Q_*(k,r;p)\ge\frac rk\,\underline Q_k.
\end{equation}
\end{lemma}
\begin{proof}
\emph{Partial-size upper bounds.}
Independence of the approval counts gives
\begin{equation}\label{cc:eq:fe1-partial-convolution}
 \begin{aligned}
 \eta_{\FJR}^{(t,\beta)}(p)
 =\sum_{z=0}^{j}
 &\Prb[\FEBin(j,p)=z]\,
 \Prb[\FEBin(s,p)\ge\beta-z]\\
 &\cdot\Prb[\FEBin(s+d,p)\le\beta-z-1].
 \end{aligned}
\end{equation}
The survival probability increases with $p$, whereas the
lower-tail probability decreases.
Their upper bounds therefore occur at $p_u$ and $p_l$,
respectively.
Bounding the shared-winner atom by $\bar B_z$ proves
\eqref{cc:eq:fe1-partial-upper-bound}.
Every factor is nonnegative, so these separate bounds remain
valid after multiplication and summation.
Taking the maximum over $\beta$ gives the common bound
$\bar\eta$.

\emph{Full-size lower bounds.}
Write
\[
 F_v(p)=\Prb[\FEBin(r,1-p)\le v].
\]
This CDF increases with $p$, so
$F_{v,l}\le F_v(p)\le F_{v,u}$.
Since $F(1-F)$ is concave,
\[
 F_v(p)(1-F_v(p))\ge\underline h_v.
\]
The full-size convolution in \eqref{few:eq:fullconv}
therefore gives, for every $0\le\ell<k$,
\[
 Q_{k,r,\ell}(p)
 \ge\sum_{v=0}^{r-1}
       \underline C_{\ell-v}\,\underline h_v.
\]
Taking the maximum over $\ell$ proves
\eqref{cc:eq:fe1-full-lower-bound}.
Each cutwise lower bound holds throughout the interval, so
this step remains valid when the maximizing cut changes.
The alternative bound
\eqref{cc:eq:fe1-noise-lower-bound} follows from
\cref{few:lem:noise}, taking the maximum over its cut index.

\emph{Evaluating the atom bounds.}
For $n>0$,
\[
 \frac{d}{dp}\log\{p^i(1-p)^{n-i}\}
 =\frac{i-np}{p(1-p)}.
\]
Thus an atom has its minimum at an interval endpoint and
its maximum at an endpoint or at $p=i/n$ when that point
belongs to the interval.
For $n=0$, the only atom is identically one.
These observations determine the extrema used above;
the rational bounds in \cref{app:certificate-tools}
allow their rigorous outward evaluation.
\end{proof}

Allowing $t$ outsiders gives another valid partial-probability
upper bound by \cref{few:lem:mono}.
These choices give the five certificate methods:
\begin{center}\small
\begin{tabular}{@{}cll@{}}\toprule
Method & Partial probability bound & Reference comparison\\\midrule
1 & Disapproval bound & Terminal interval, \eqref{few:eq:finiteray}\\[3pt]
2 & Allow $t$ outsiders & JR\\[3pt]
3 & Allow $t$ outsiders & Full size, using \cref{few:lem:noise}\\[3pt]
4 & Use outsider endpoint $r_u$ & JR\\[3pt]
5 & Use outsider endpoint $r_u$ & Full size at $r_l$\\\bottomrule
\end{tabular}
\end{center}
The bounds in \cref{cc:fe1-probability-bounds} supply
$\bar\eta$ and $\underline Q$ for methods 2--5.
Their sufficient rate comparisons are given by
\cref{cc:fe1-box-test}.
Method 1 instead uses the terminal-interval test in
\cref{cc:fe1-terminal-test}.

\FEsubsection{Certificate construction and coverage.}
For every integer $8\le k\le255$, the initial region, in
coordinate order $(t,r,p)$, is
\[
 \{2,\ldots,k-1\}\times\{r_0(k),\ldots,k\}
 \times[1/(k+1),1],
\]
where
\begin{equation}\label{fewnew:eq:bridge-domain}
 r_0(k)=\begin{cases}
 8,&k=8,\\7,&9\le k\le10,\\6,&11\le k\le12,\\
 5,&13\le k\le19,\\4,&20\le k\le79,\\3,&80\le k\le255.
 \end{cases}
\end{equation}

Integer ranges are divided into consecutive integer subranges.
Density intervals are bisected with the common endpoint retained
in both halves. The verifier checks that both parts of every
split are present and that each final region satisfies one of
the sufficient tests above. Regions ending at the formal endpoint
$p=1$ use \cref{cc:fe1-terminal-test}, whose conclusion applies
to every density below one.

Within each region, the common partial probability bound applies
to every level $2\le\beta\le t$.
Thus \cref{cc:fe1-box-test,cc:fe1-terminal-test} prove the target
on every final region, and the complete cover proves
\eqref{cert:fe1-target}. The analytical size-two and sparse
comparisons complete \cref{few:cert:finite} for every actual $M$
with the prescribed reduced outsider count.

\subsubsection{F/E-2: finite polynomial kernel}\label{feedit:finite-kernel}
\FEsubsection{Target claim.}
F/E-2 supplies the first kernel bound in \cref{few:lem:univkernel},
used in the full-size crossing proof. For $Z_v$ from
\eqref{few:eq:kernel}, the target is
\begin{equation}\label{cert:fe2-target}
 Z_v<1-3\FEeps/10
 \qquad(3\le r\le20,\quad 0\le v<r,\quad 0<\FEeps\le1/4).
\end{equation}
The following transformation turns each continuous-density
comparison into finitely many integer sign checks.

\FEsubsection{Sufficient inequalities.}
Recall the binomial quantities in \eqref{few:eq:kernel}:
\begin{equation}\label{cc:eq:fe-kernel-notation}
 \begin{aligned}
 f_v&=\Prb[\FEBin(r,\FEeps)=v],&
 F_v&=\Prb[\FEBin(r,\FEeps)\le v],\\
 h_v&=F_v(1-F_v),&
 Z_v&=\frac{(r-v)\FEeps f_v^2}{p h_v},\qquad p=1-\FEeps.
 \end{aligned}
\end{equation}
Put $z=\FEeps/p$. The required interval
is $0<z\le1/3$. Define
\[
 L_{r,v}(z)=\sum_{i=0}^v\binom ri z^i,\qquad
 U_{r,v}(z)=\sum_{i=0}^{r-v-1}\binom r{v+1+i}z^i.
\]
These polynomials express the binomial lower and upper tails:
\[
 F_v=\frac{L_{r,v}(z)}{(1+z)^r},\quad
 1-F_v=\frac{z^{v+1}U_{r,v}(z)}{(1+z)^r},\quad
 f_v=\frac{\binom rv z^v}{(1+z)^r}.
\]
Substitution into \eqref{few:eq:kernel} gives
\[
 Z_v=\frac{(r-v)\binom rv^2z^v}{L_{r,v}(z)U_{r,v}(z)},
 \qquad 1-3\FEeps/10=\frac{10+7z}{10(1+z)}.
\]
All denominators are positive. The target is therefore equivalent to
\begin{equation}\label{few:eq:kernelpoly}
 g_{r,v}(z):=(10+7z)L_{r,v}(z)U_{r,v}(z)
 -10(r-v)\binom rv^2z^v(1+z)>0.
\end{equation}

\begin{lemma}[A sufficient coefficient test for polynomial positivity]
\label{cc:fe2-polynomial-test}
Let $g(z)=\sum_{i=0}^r g_i z^i$ and define
\begin{equation}\label{few:eq:kernelcoeff}
 \gamma_j=\sum_{i=0}^j g_i3^{r-i}\binom{r-i}{j-i}
 \qquad(0\le j\le r).
\end{equation}
If
\begin{equation}\label{cc:eq:fe2-coefficient-checks}
 \gamma_j\ge0\quad(0\le j\le r),\qquad \gamma_r>0,
\end{equation}
then $g(z)>0$ throughout $0<z\le1/3$.
\end{lemma}
\begin{proof}
For $u>0$ and $w\ge0$, expansion gives
\[
 [3(u+w)]^r g\!\left(\frac{u}{3(u+w)}\right)
 =\sum_{j=0}^r\gamma_j u^jw^{r-j}
 \ge\gamma_r u^r>0.
\]
Indeed, the term $g_i z^i$ contributes
$g_i3^{r-i}u^i(u+w)^{r-i}$, whose coefficient of
$u^jw^{r-j}$ is the summand in \eqref{few:eq:kernelcoeff}.
Every $0<z\le1/3$ is represented by $u=3z$ and $w=1-3z$.
The multiplier is positive, proving the claim, including $z=1/3$.
\end{proof}

\FEsubsection{Certificate construction and coverage.}
\begin{lemma}[Finite polynomial kernel~\certificatebadge]
\label[lemma]{few:cert:finitekernel}
For every integer $3\le r\le20$ and $0\le v<r$, the polynomial
$g_{r,v}$ in \eqref{few:eq:kernelpoly} satisfies the coefficient
conditions \eqref{cc:eq:fe2-coefficient-checks}.
\end{lemma}
\begin{proof}
The binomial sums defining $L_{r,v}$ and $U_{r,v}$ have integer
coefficients. Thus \cref{few:eq:kernelpoly,few:eq:kernelcoeff}
determine all the transformed coefficients using integer arithmetic.
The verifier reconstructs each coefficient and checks the signs
in \eqref{cc:eq:fe2-coefficient-checks}.
There are
\[
 \sum_{r=3}^{20}r=207\text{ polynomials},\qquad
 \sum_{r=3}^{20}r(r+1)=3\,072\text{ coefficients}.
\]
Enumerating all these integer indices includes every required
outsider count, cut, and coefficient.
\end{proof}

By \cref{cc:fe2-polynomial-test}, these signs prove
\eqref{few:eq:kernelpoly} throughout $0<z\le1/3$, and hence
\eqref{cert:fe2-target} throughout $0<\FEeps\le1/4$.

\subsubsection{F/E-3: central Fourier kernel and its uniform reduction}\label{feedit:fourier-kernel}
\FEsubsection{Target claim.}
F/E-3 supplies the central-box comparison needed for the second
kernel margin in \cref{few:lem:univkernel}:
\begin{equation}\label{cert:fe3-target}
 Z_v<1-\FEeps/10
 \qquad(r\ge21,\quad0\le v<r,\quad0<\FEeps\le1/4).
\end{equation}
\Cref{cc:fe3-small-mean} already settles
$0<\FEeps\le1/(r+1)$.
For the remaining means, \cref{cc:fe3-outer-cuts} settles
$|z|\ge2$.
Thus only the normalized central cuts $|z|\le2$ remain.
We use the variables in \eqref{eq:fe-kernel-normalization},
the polynomials in \eqref{few:eq:Krec}, and the finite sum
$S_{19}$ in \eqref{few:eq:Bessel}.

\FEsubsection{Sufficient inequalities.}
By the reduction in \eqref{eq:fe-kernel-central-test}, it remains
to verify
\[
 (1-\FEeps/10)p(1+\FEeps u^2-z\FEeps u)S_{19}>1+\alpha.
\]
\Cref{lem:fe-kernel-normalization} bounds $u$ and $\alpha$
independently of $r$. Consequently, every remaining actual
parameter lies in $B_0\cap\mathcal C$, where
\begin{equation}\label{cc:eq:fe3-central-domain}
 \begin{aligned}
 B_0&=[0,1/4]\times[0,43/40]\times[-2,2],\\
 \mathcal C&=\{\FEeps(1-\FEeps)u^2\le1/20\},
 \end{aligned}
\end{equation}
where the coordinates are $(\FEeps,u,z)$.
Throughout this region, put $p=1-\FEeps$ and
$\alpha=\FEeps p u^2$.
The region also contains limiting parameters with $u=0$ or
$\FEeps=0$; the recurrence and the finite sum remain well defined
at these points.
Moreover,
\[
 1+\FEeps u^2-z\FEeps u
 \ge1+\FEeps(u^2-2u)
 \ge1-\FEeps\ge3/4.
\]
Thus the prefactor multiplying $S_{19}$ is positive on the whole
region. The following tests either exclude a box from the region
or establish the required inequality on its constrained portion.

\begin{lemma}[Sufficient tests on a constrained central box]
\label{cc:fe3-central-test}
Let $B$ be a closed box contained in $B_0$ from
\eqref{cc:eq:fe3-central-domain}.
A uniform lower bound $\underline\alpha>1/20$ for $\alpha$ on $B$
implies $B\cap\mathcal C=\varnothing$.
Otherwise, suppose bounds on $B\cap\mathcal C$ satisfy
\begin{equation}\label{cc:eq:fe3-central-bounds}
 \begin{gathered}
 0<\underline P\le(1-\FEeps/10)p(1+\FEeps u^2-z\FEeps u),\\
 0\le\underline S\le S_{19},\qquad
 \alpha\le\bar\alpha\le1/20.
 \end{gathered}
\end{equation}
If
\begin{equation}\label{cc:eq:fe3-central-check}
 \underline P\,\underline S-(1+\bar\alpha)>0,
\end{equation}
then \eqref{eq:fe-kernel-central-test} holds throughout
$B\cap\mathcal C$.
\end{lemma}
\begin{proof}
For the first test, every point of $B$ has
$\alpha\ge\underline\alpha>1/20$, so no point lies in $\mathcal C$.
For the second, positivity of the factors gives
\[
 (1-\FEeps/10)p(1+\FEeps u^2-z\FEeps u)S_{19}-(1+\alpha)
 \ge\underline P\,\underline S-(1+\bar\alpha)>0.
\]
The lower bound $\underline S$ may use a shorter partial sum,
because every omitted summand is nonnegative.
\end{proof}

\FEsubsection{Certificate construction and coverage.}
\begin{lemma}[Central full-weight Fourier box~\certificatebadge]
\label[lemma]{few:cert:Bessel}
For every $(\FEeps,u,z)\in B_0\cap\mathcal C$, with the region
defined in \eqref{cc:eq:fe3-central-domain}, put
$p=1-\FEeps$ and $\alpha=\FEeps p u^2$.
Define $H_l$ by \eqref{few:eq:Krec} and $S_{19}$ by the finite
sum in \eqref{few:eq:Bessel}. Then
\begin{equation}\label{few:eq:Besselbox}
 (1-\FEeps/10)p(1+\FEeps u^2-z\FEeps u)S_{19}
 >1+\FEeps p u^2.
\end{equation}
\end{lemma}
\begin{proof}
\emph{Step 1: cover the required parameter region.}
The certificate specifies a finite subdivision of $B_0$ into
closed boxes. The verifier reconstructs every split and checks
that both halves are present, including their common boundary.
Thus the final boxes cover all of $B_0$.

A final box $B$ is excluded only when a uniform lower bound
$\underline\alpha$ satisfies
\[
 \alpha\ge\underline\alpha>1/20
 \qquad\text{throughout }B.
\]
Such a box has $B\cap\mathcal C=\varnothing$.
Boxes with $\underline\alpha=1/20$ remain in the cover.
Consequently, the remaining boxes cover
$B_0\cap\mathcal C$.

\emph{Step 2: verify the inequality on each remaining box.}
Fix a remaining box $B$.
We need bounds valid throughout $B\cap\mathcal C$.
Restrict the interval for $\alpha$ to $[0,1/20]$ and evaluate
the polynomial recurrence \eqref{few:eq:Krec} using rational
interval bounds.

Every denominator factor appearing in $S_{19}$ satisfies
\[
 1-i\alpha\ge1-\frac{18}{20}>0
 \qquad(0\le i\le18).
\]
Each summand therefore has a nonnegative rational lower bound;
summing these bounds gives $\underline S\le S_{19}$.
Bounding the positive prefactor from below and $\alpha$
from above supplies the other bounds in
\eqref{cc:eq:fe3-central-bounds}.

For every remaining box, the verifier confirms
\eqref{cc:eq:fe3-central-check}. Hence, throughout
$B\cap\mathcal C$,
\[
 \begin{aligned}
 &(1-\FEeps/10)p(1+\FEeps u^2-z\FEeps u)S_{19}
       -(1+\alpha)\\
 &\qquad\ge
 \underline P\,\underline S-(1+\bar\alpha)>0.
 \end{aligned}
\]
By \cref{cc:fe3-central-test}, this proves
\eqref{few:eq:Besselbox} on the constrained portion of $B$.

\emph{Step 3: combine the boxwise comparisons.}
Every point of $B_0\cap\mathcal C$ belongs to a remaining box,
and Step~2 proves the required strict inequality there.
Because the boxes are closed, their shared boundaries are
included as well. This establishes
\eqref{few:eq:Besselbox} throughout $B_0\cap\mathcal C$.
\end{proof}

The certified inequality \eqref{few:eq:Besselbox} is exactly
the sufficient condition \eqref{eq:fe-kernel-central-test},
since $\alpha=\FEeps p u^2$. It therefore proves
\eqref{cert:fe3-target} for every remaining central cut.
Together with \cref{cc:fe3-small-mean,cc:fe3-outer-cuts}, this
covers every $r\ge21$, $0\le v<r$, and $0<\FEeps\le1/4$.
The ranges include the joining boundaries
$\FEeps=1/(r+1)$, $|z|=2$, and $\alpha=1/20$.

\subsubsection{F/E-4: complementary-dimension exclusion}\label{feedit:nonseparation}
\FEsubsection{Target claim.}
F/E-4 supplies the comparisons in \cref{fewnew:cert:nonsep}
for the remaining dimensions outside $\mathcal S_{\mathrm{FE}}$.
The 107 reduced pairs in \eqref{fewnew:eq:nonsep-domain} are
\[
\begin{array}{c|ccccc}
 r&3&4&5&6&7\\\hline
 k&4,\ldots,79&4,\ldots,19&5,\ldots,12&6,\ldots,10&7,8.
\end{array}
\]
For each pair and every actual $M$ with $\min(k,M)=r$, the target is
\begin{equation}\label{cert:fe4-target}
 I_{\FJR}^{(t,\beta)}(p)>
 \min\{I_{\JR}(p),I_{\EJR}^{(k)}(p)\}
 \quad\left(
 \begin{gathered}
 2\le\beta<t\le k,\\
 1/(k+1)\le p\le1-1/k
 \end{gathered}\right).
\end{equation}
The sparse and dense exterior ranges are covered by
\cref{few:lem:JR,lem:fe-terminal-comparison}.
The elementary dimensions are covered by
\cref{fer:thm:M2main,an128:prop:k3}.

\FEsubsection{Sufficient inequalities.}
The rate must exceed JR or full-size EJR, as either reference rate
is at least the shared minimum $I_{\EJR}$.
The following test uses an upper probability bound for the extra
mechanism and a lower probability bound for the chosen reference.

\begin{lemma}[A sufficient comparison with a shared reference rate]
\label{cc:fe4-reference-test}
Fix $k\ge3$, $M\ge2$, and $2\le\beta<t\le k$.
Let $[p_l,p_u]\subset(0,1)$ and choose $b\in\{1,k\}$, with
\[
 \eta_{\mathrm{ref}}(p)=
 \begin{cases}
 \eta_{\JR}(p),&b=1,\\
 \eta_{\EJR}^{(k)}(p),&b=k.
 \end{cases}
\]
Suppose rational numbers $\bar\eta,\underline\eta$ satisfy
\begin{equation}\label{cc:eq:fe4-probability-bounds}
 \eta_{\FJR}^{(t,\beta)}(p)\le\bar\eta,\qquad
 \underline\eta\le\eta_{\mathrm{ref}}(p)
 \qquad(p_l\le p\le p_u).
\end{equation}
If
\begin{equation}\label{feedit:eq:nonsep-leaf}
 0<\bar\eta<t/k,\qquad 0<\underline\eta<b/k,\qquad
 \mathcal K_{k,t}(\bar\eta)>\mathcal K_{k,b}(\underline\eta),
\end{equation}
then throughout the interval,
\begin{equation}\label{cc:eq:fe4-reference-gap}
 I_{\FJR}^{(t,\beta)}(p)>
 \begin{cases}
 I_{\JR}(p),&b=1,\\
 I_{\EJR}^{(k)}(p),&b=k.
 \end{cases}
\end{equation}
\end{lemma}
\begin{proof}
By \eqref{fer:eq:key}, the rate-key inequality in
\eqref{feedit:eq:nonsep-leaf} is equivalent to
$D(t/k\|\bar\eta)>D(b/k\|\underline\eta)$.
Both actual qualifying probabilities are below their required
fractions, by \cref{prop:mechanism-rare-regime}.
KL monotonicity therefore gives
\[
 \begin{aligned}
 I_{\FJR}^{(t,\beta)}(p)
 &\ge D(t/k\|\bar\eta)\\
 &>D(b/k\|\underline\eta)\\
 &\ge D(b/k\|\eta_{\mathrm{ref}}(p)).
 \end{aligned}
\]
The last expression is the selected reference rate.
When $t=b=k$, the rate-key comparison is equivalently
$\bar\eta<\underline\eta$, because full-size rates are negative
logarithms of the qualifying probabilities.
\end{proof}

\FEsubsubsection{Obtaining the probability bounds}
Fix a closed interval $[p_l,p_u]\subset(0,1)$ with rational
endpoints. For each monomial in
\eqref{fer:eq:positivepoly}, write
\[
 \phi_i(p)=p^i(1-p)^{k+s-i}.
\]
Its logarithmic derivative is
\[
 \frac{\phi_i'(p)}{\phi_i(p)}
 =\frac{i-(k+s)p}{p(1-p)}.
\]
Thus $\phi_i$ increases before $i/(k+s)$ and decreases
afterwards. Its minimum on $[p_l,p_u]$ is therefore attained
at an endpoint. Its maximum is attained at an endpoint or
at $i/(k+s)$ when that point belongs to the interval.
All these candidate points, and the monomial values there,
are rational.

To obtain $\bar\eta$, replace each monomial of the extra
mechanism's qualifying probability by its interval maximum,
then sum with the nonnegative coefficients in
\eqref{fer:eq:positivepoly}.
For $\underline\eta$, apply the same procedure to the selected
reference probability, using its own monomial exponents
and replacing each monomial by its interval minimum.
These constructions give
\[
 \eta_{\FJR}^{(t,\beta)}(p)\le\bar\eta,
 \qquad
 \underline\eta\le\eta_{\mathrm{ref}}(p)
 \qquad(p_l\le p\le p_u).
\]
The individual extrema may occur at different densities.
Each monomial bound holds throughout the interval, so their
nonnegative weighted sum does as well.

The resulting probability bounds are rational.
By \eqref{fer:eq:key}, their rate keys use only integer
powers of rational numbers. After clearing positive
denominators, the sufficient comparison
\eqref{feedit:eq:nonsep-leaf} therefore reduces to an integer
inequality. Each key uses its mechanism's required voter
fraction, so the same test applies when the two fractions differ.

\FEsubsection{Certificate construction and coverage.}
For every listed $(k,r)$ and every extra size and level
$3\le t\le k$, $2\le\beta<t$, start from
$[1/(k+1),1-1/k]$ and repeatedly bisect the density interval.
A final interval is accepted when \cref{cc:fe4-reference-test}
proves a strict comparison with one of the two references.
The selected reference may differ between intervals.

For each fixed $(k,r,t,\beta)$, the verifier checks that these
closed intervals cover the whole initial interval: their sorted
endpoints meet consecutively, starting at $1/(k+1)$ and ending
at $1-1/k$. Shared endpoints are included in both adjacent
intervals. It separately enumerates all required integer pairs,
sizes, and levels, so no mechanism or dimension is omitted.
These two checks establish \eqref{cert:fe4-target} at every
required density, including the joining endpoints.

The sparse and dense comparisons cover the remaining densities.
For each fixed actual $M$, the same reduced rates apply and
there are finitely many labeled mechanisms. Thus the strict
rate comparisons imply all-density RRE, as used in
\cref{prop:fe-complement}.

\subsubsection{F/E-5: finite terminal/JR comparison}\label{feG4:sec:terminal-certificates}
\FEsubsection{Target claim.}
F/E-5 supplies \cref{feG4:cert:terminal-finite}, used to order
the full-size EJR/JR crossing and the F/E reunion density.
The remaining finite comparison is
\begin{equation}\label{cert:fe5-target}
 g_{\EJR}^{(k)}(p_+^{\mathrm{FE}}(k,M))<0
 \qquad((k,r)\in\mathcal S_{\mathrm{FE}},\quad 8\le k\le255),
\end{equation}
where $r=\min(k,M)$.
The analytical comparison for $k\ge256$ is
\cref{feG4:lem:terminal-tail}.

\FEsubsection{Sufficient inequalities.}
The root equation \eqref{fer:eq:rootz} characterizes
\[
 z_{k,r}=\frac{1-p_+^{\mathrm{FE}}(k,M)}{p_+^{\mathrm{FE}}(k,M)}
\]
as the unique positive zero of
\[
 P_{k,r}(z)=k((1+z)^r-1)-r-r^2z.
\]
A rational upper bound on this root gives an upper bound on the gap.

\begin{lemma}[A sufficient test for a negative gap at reunion]
\label{cc:fe5-root-gap-test}
Fix integers $k\ge3$, $M\ge2$, and put $r=\min(k,M)$.
Define
\[
 B_{k,r}(z)=h(1/k)+
 \left(k+\frac{r-1}{2}-\frac1k\right)\log(1+z)-\log r.
\]
If rational endpoints $0<z_l<z_u$ satisfy
\begin{equation}\label{feG4:eq:terminal-certificate}
 P_{k,r}(z_l)<0<P_{k,r}(z_u),\qquad B_{k,r}(z_u)<0,
\end{equation}
then
\begin{equation}\label{cc:eq:fe5-root-gap}
 z_l<z_{k,r}<z_u,\qquad
 g_{\EJR}^{(k)}(p_+^{\mathrm{FE}}(k,M))<0.
\end{equation}
\end{lemma}
\begin{proof}
The polynomial $P_{k,r}$ is strictly increasing on $z>0$,
so its two endpoint signs locate its unique positive root.
Also, $k+(r-1)/2-1/k>0$, so $B_{k,r}$ strictly increases.
By \cref{fewnew:lem:root-upper-gap},
\[
 g_{\EJR}^{(k)}(p_+^{\mathrm{FE}}(k,M))
 <B_{k,r}(z_{k,r})<B_{k,r}(z_u)<0.
\]
This proves both conclusions.
\end{proof}

\FEsubsubsection{Checking the sufficient inequalities}
The two conditions in \eqref{feG4:eq:terminal-certificate}
are verified as follows.

First, the bracket endpoints $z_l,z_u$ are rational, so
$P_{k,r}(z_l)$ and $P_{k,r}(z_u)$ are rational.
Multiplying each value by its positive integer denominator
reduces the required polynomial signs to integer sign checks.

Second, to prove $B_{k,r}(z_u)<0$, expand the entropy term using
\[
 2k h(1/k)=2k\log k-2(k-1)\log(k-1).
\]
Substitution into the definition of $B_{k,r}$ gives
\begin{equation}\label{cc:eq:fe5-logarithmic-expansion}
 \begin{aligned}
 2kB_{k,r}(z_u)
 ={}&2k\log k-2(k-1)\log(k-1)\\
 &+\bigl(2k^2+k(r-1)-2\bigr)\log(1+z_u)
   -2k\log r.
 \end{aligned}
\end{equation}
All logarithm arguments are positive rational numbers,
and all coefficients are integers.
To obtain an upper bound on the whole expression, use
\cref{cc:rational-logarithm} to bound $\log k$ and
$\log(1+z_u)$ from above, and $\log(k-1)$ and $\log r$
from below. These choices account for the signs of their
coefficients.

The verifier requires the resulting rational upper bound
to be strictly negative. Since $2k>0$, this proves
$B_{k,r}(z_u)<0$.
Together with the polynomial sign checks,
\cref{cc:fe5-root-gap-test} then gives the negative gap at
the true reunion density $p_+^{\mathrm{FE}}(k,M)$.

\FEsubsection{Certificate construction and coverage.}
For each pair $(k,r)\in\mathcal S_{\mathrm{FE}}$ with
$8\le k\le255$, the certificate supplies one rational root bracket.
The verifier enumerates these pairs from the six ranges in
\eqref{eq:fe-candidate-domain} and checks both conditions in
\eqref{feG4:eq:terminal-certificate} for each pair.
By \cref{cc:fe5-root-gap-test}, this proves
\eqref{cert:fe5-target} for every required finite dimension.
The analytical comparison in \cref{feG4:lem:terminal-tail}
covers all $k\ge256$, completing the candidate domain.

\paragraph{Certificate data and verification.}
The five F/E families use the following data and checking sources:
\begin{center}\small
\setlength{\tabcolsep}{3pt}
\begin{tabular}{@{}>{\raggedright\arraybackslash}p{.09\linewidth}>{\raggedright\arraybackslash}p{.30\linewidth}>{\raggedright\arraybackslash}p{.57\linewidth}@{}}
\toprule
Family & Certificate data & Verification code\\\midrule
F/E-1 & \nolinkurl{fe/data/fe_1/}
 & \nolinkurl{fe/code/finite_bridge.py}; \nolinkurl{fe/code/independent_bridge.py}\\[5pt]
F/E-2 & \nolinkurl{fe/data/fe_2.json}
 & \nolinkurl{fe/code/kernel.py}; \nolinkurl{fe/code/independent_kernel.py}\\[5pt]
F/E-3 & \nolinkurl{fe/data/fe_3.json}
 & The same two kernel implementations\\[5pt]
F/E-4 & \nolinkurl{fe/data/fe_4/}
 & \nolinkurl{fe/code/fe_4/interval_covers.py}; \nolinkurl{fe/code/replay_families.py}\\[5pt]
F/E-5 & \nolinkurl{fe/data/fe_5.json}
 & \nolinkurl{fe/code/fe_5/verify_terminal.py}; \nolinkurl{fe/code/fe_5/audit_terminal.py}\\
\bottomrule
\end{tabular}
\end{center}

To reproduce all five F/E verifications, run from the repository root:
\begin{verbatim}
python -B certificates/verify.py --family fe \
  --workers 4 --output /tmp/certificate-fe
\end{verbatim}

\label{companion:fjrejr:end}
\endgroup

\stopcontents[appendices]
\end{document}